\documentclass[aps,prx,twocolumn,10pt,superscriptaddress,english,showpacs,longbibliography,nofootinbib,floatfix]{revtex4-1}
\usepackage{amsmath}
\usepackage{amssymb}
\usepackage{amsthm}
\usepackage{amsfonts}
\usepackage{listings}
\usepackage{longtable}
\usepackage{enumerate}
\usepackage{latexsym}
\usepackage{color}
\usepackage{multirow}
\usepackage[figuresright]{rotating}
\usepackage[table]{xcolor}
\usepackage{setspace}
\usepackage{blindtext}
\usepackage{dcolumn}
\usepackage{booktabs}
\usepackage{bbding}
\usepackage{geometry}
\usepackage{braket}
\usepackage{bbm}
\usepackage{array,etoolbox}
\usepackage{chemformula}
\usepackage{soul}
\usepackage{bm}
\usepackage{hyperref}
\usepackage{graphicx}
\usepackage{subfigure}
\usepackage{appendix}
\usepackage{comment}
\usepackage[utf8]{inputenc}

\hypersetup{
 pdfnewwindow=true, colorlinks=true,
 linkcolor=blue, anchorcolor=blue,
 citecolor=blue, filecolor=blue,
 menucolor=blue, urlcolor=blue}
\definecolor{red}{rgb}{1,0,0}
\definecolor{blue}{rgb}{0,0,1}
\definecolor{black}{rgb}{0,0,0}
\let\ce\ch
\preto\tabular{\setcounter{magicrownumbers}{0}}
\newcounter{magicrownumbers}
\newcommand\rownumber{\stepcounter{magicrownumbers}\arabic{magicrownumbers}}

\def\ZZ{\mathbb{Z}}
\def\ie{{\it i.e.},\ }
\def\eg{{\it e.g.}\ }
\def\ea{{\it et al.}}
\def\bq{\textbf{q}}
\DeclareRobustCommand{\revision}[1]{{\hypersetup{linkcolor=red,citecolor=red}\color{red}#1}}
\def\red{\color{red}}
\def\blue{\color{blue}}
\def\black{\color{black}}

\makeatletter
\patchcmd{\@bibdataout@aps}{author="00"}{author="48"}{}{\PackageError{bibliography}{APS author format could not be set}{}}
\makeatother
\newcommand*{\referencehref}[1]{\expandafter\originalreferencehref\expandafter{#1}}
\AtBeginEnvironment{thebibliography}{\let\originalreferencehref\href
  \let\href\referencehref
  \def\doibase{https://doi.org/}}

\newcommand{\CPMDBLink}[1]{\href{https://materialsfingerprint.com/}{#1}}
\newcommand{\webChiralphonon}{\CPMDBLink{Chiral Phonon Materials Database}}
\newcommand{\CPMDBHome}{\CPMDBLink{CPMDB}}
\newcommand{\PhonixHome}{\href{https://phonix-db.org/}{Phonix database}}

\newcommand{\PhonixScreenCount}{6,812}
\newcommand{\SurveyCount}{1,060}
\newcommand{\IdealAlphaCount}{167}
\newcommand{\IdealAlphaWithChiCount}{144}
\newcommand{\IdealAlphaWithoutChiCount}{23}
\newcommand{\AllowedAlphaCount}{687}
\newcommand{\ForbiddenAlphaCount}{373}
\newcommand{\PlotAlphaThreshold}{10^{-16}}
\newcommand{\MinPeakTemperature}{1}
\newcommand{\ColdPeakTemperature}{5}
\newcommand{\StrongAlphaThreshold}{10^{-14}}
\newcommand{\SurveyChiCount}{847}
\newcommand{\PlotChiThreshold}{10^{-12}}
\newcommand{\PlotWhiskerIQR}{1.5}

\newcommand{\SurveySWave}{120}
\newcommand{\SurveySWavePercent}{11.3}
\newcommand{\SurveyDWave}{272}
\newcommand{\SurveyDWavePercent}{25.7}
\newcommand{\SurveyIWave}{424}
\newcommand{\SurveyIWavePercent}{40.0}
\newcommand{\SurveyCThreeHCount}{7}
\newcommand{\SurveyCThreeHPercent}{0.7}
\newcommand{\SurveyDThreeHCount}{56}
\newcommand{\SurveyDThreeHPercent}{5.3}
\newcommand{\SurveyTdCount}{310}
\newcommand{\SurveyTdPercent}{29.2}
\newcommand{\SurveyGWave}{244}
\newcommand{\SurveyGWavePercent}{23.0}
\newcommand{\SurveyTypeTwoCount}{120}
\newcommand{\SurveyTypeThreeCount}{940}
\newcommand{\SurveyChiTypeTwoCount}{93}
\newcommand{\SurveyChiTypeThreeCount}{754}
\newcommand{\SurveyChiSWave}{93}
\newcommand{\SurveyChiDWave}{223}
\newcommand{\SurveyChiGWave}{200}
\newcommand{\SurveyChiIWave}{331}

\newcommand{\BulkAlphaSWave}{115}
\newcommand{\BulkAlphaDWave}{270}
\newcommand{\BulkAlphaGWave}{141}
\newcommand{\BulkAlphaIWave}{106}
\newcommand{\BulkAlphaCount}{632}
\newcommand{\BulkAlphaSpearmanRho}{0.456}
\newcommand{\BulkAlphaSpearmanP}{8.80\times10^{-34}}
\newcommand{\BulkAlphaForbiddenMedian}{1.01\times10^{-19}}
\newcommand{\BulkAlphaAllowedMedian}{2.44\times10^{-14}}
\newcommand{\BulkAlphaMedianSeparationOrders}{5.4}
\newcommand{\BulkAlphaSGMedianRatio}{12.8}
\newcommand{\BulkAlphaKappaMedianMin}{2.01\times10^{3}}
\newcommand{\BulkAlphaKappaMedianMaxMantissa}{2.53}
\newcommand{\BulkAlphaKappaMedianMaxScale}{\times10^{3}}
\newcommand{\BulkAlphaColdPeakPercent}{60.4}
\newcommand{\BulkAlphaMedianPeakTempMin}{4}
\newcommand{\BulkAlphaMedianPeakTempMax}{6}

\newcommand{\QuartzPeakDifferenceApprox}{13}
\newcommand{\QuartzBulkPeakKappa}{5839}
\newcommand{\QuartzBulkKappaPeakTemperature}{4}
\newcommand{\QuartzBoundaryPeakKappa}{1763}
\newcommand{\QuartzBoundaryKappaPeakTemperature}{6}
\newcommand{\QuartzReferencePeakKappa}{2390}
\newcommand{\QuartzExperimentalPeakKappa}{2493}
\newcommand{\QuartzReferenceKappaPeakTemperature}{10}
\newcommand{\QuartzBulkPeakAlpha}{-4.21\times10^{-14}}
\newcommand{\QuartzBulkAlphaPeakTemperature}{5}
\newcommand{\QuartzBoundaryPeakAlpha}{-0.57\times10^{-14}}
\newcommand{\QuartzBoundaryAlphaPeakTemperature}{5}
\newcommand{\QuartzReferencePeakAlpha}{-0.66\times10^{-14}}
\newcommand{\QuartzReferenceAlphaPeakTemperature}{8.5}

\newcommand{\OneMmAlphaCount}{628}
\newcommand{\OneMmAlphaKappaRho}{0.053}
\newcommand{\OneMmAlphaKappaP}{0.184}
\newcommand{\OneMmAlphaKappaBandCount}{24}
\newcommand{\OneMmAlphaKappaBandLow}{500}
\newcommand{\OneMmAlphaKappaBandHigh}{550}
\newcommand{\OneMmAlphaKappaBandFold}{135}
\newcommand{\OneMmAlphaSWaveMedian}{8.46\times10^{-15}}
\newcommand{\OneMmAlphaGWaveMedian}{2.44\times10^{-15}}
\newcommand{\OneMmAlphaKappaMedianLow}{508}
\newcommand{\OneMmAlphaKappaMedianHigh}{762}
\newcommand{\OneMmAlphaLowTemperatureCount}{481}
\newcommand{\OneMmAlphaLowTemperaturePercent}{76.6}
\newcommand{\OneMmAlphaLowTemperatureCutoff}{10}
\newcommand{\OneMmAlphaSDMedianTemperature}{7}
\newcommand{\OneMmAlphaGWaveMedianTemperature}{6}
\newcommand{\OneMmAlphaSDGMedianTemperature}{7}
\newcommand{\OneMmAlphaIWaveMedianTemperature}{8.5}
\newcommand{\BiTeIOneMmPeakAlpha}{6.82\times10^{-14}}
\newcommand{\BiTeIOneMmPeakTemperature}{3}
\newcommand{\OneMmAlphaSWave}{115}
\newcommand{\OneMmAlphaDWave}{270}
\newcommand{\OneMmAlphaGWave}{139}
\newcommand{\OneMmAlphaIWave}{104}

\newcommand{\ChiKappaCount}{523}
\newcommand{\ChiKappaRho}{0.408}
\newcommand{\ChiKappaLowPeakCount}{263}
\newcommand{\ChiKappaLowPeakPercent}{50.3}
\newcommand{\ChiKappaSWave}{84}
\newcommand{\ChiKappaDWave}{206}
\newcommand{\ChiKappaGWave}{137}
\newcommand{\ChiKappaIWave}{96}
\newcommand{\ChiKappaP}{2.22 \times 10^{-22}}

\newcommand{\ChiAlphaForbiddenCount}{287}
\newcommand{\ChiAlphaCount}{560}
\newcommand{\ChiAlphaRho}{0.608}
\newcommand{\ChiAlphaDifferentPeakCount}{258}
\newcommand{\ChiAlphaDGMedianTemperature}{5}
\newcommand{\ChiAlphaSIMedianTemperature}{6}
\newcommand{\ChiAlphaSWave}{93}
\newcommand{\ChiAlphaDWave}{223}
\newcommand{\ChiAlphaGWave}{141}
\newcommand{\ChiAlphaIWave}{103}

\newcommand{\IdealAlphaSpaceGroups}{42}
\newcommand{\IdealAlphaPointGroups}{16}
\newcommand{\IdealAlphaTypeTwoCount}{50}
\newcommand{\IdealAlphaTypeTwoPercent}{29.9}
\newcommand{\IdealAlphaTypeThreeCount}{117}
\newcommand{\IdealAlphaTypeThreePercent}{70.1}
\newcommand{\IdealAlphaDWave}{88}
\newcommand{\IdealAlphaGWave}{10}
\newcommand{\IdealAlphaIWave}{19}
\newcommand{\IdealAlphaDtwodCount}{46}
\newcommand{\IdealAlphaDtwodPercent}{27.5}
\newcommand{\IdealAlphaCtwovCount}{33}
\newcommand{\IdealAlphaCtwovPercent}{19.8}
\newcommand{\IdealAlphaCsixCount}{22}
\newcommand{\IdealAlphaCsixPercent}{13.2}
\newcommand{\IdealAlphaCsixvCount}{19}
\newcommand{\IdealAlphaCsixvPercent}{11.4}

\providecommand{\sgsymb}[1]{\ensuremath{\csname CatalogSG#1\endcsname}}
\providecommand{\CatalogPeak}[3]{\ensuremath{#1\times10^{#2}\,(#3\,\mathrm{K})}}
\providecommand{\AlphaModelMark}[1]{\textsuperscript{#1}}
\providecommand{\CatalogFig}[1]{Fig.~\ref{#1}}

\expandafter\def\csname CatalogSG1\endcsname{\mathrm{P}1}
\expandafter\def\csname CatalogSG3\endcsname{\mathrm{P}2}
\expandafter\def\csname CatalogSG4\endcsname{\mathrm{P}2_{1}}
\expandafter\def\csname CatalogSG5\endcsname{\mathrm{C}2}
\expandafter\def\csname CatalogSG6\endcsname{\mathrm{Pm}}
\expandafter\def\csname CatalogSG7\endcsname{\mathrm{Pc}}
\expandafter\def\csname CatalogSG8\endcsname{\mathrm{Cm}}
\expandafter\def\csname CatalogSG9\endcsname{\mathrm{Cc}}
\expandafter\def\csname CatalogSG17\endcsname{\mathrm{P}222_{1}}
\expandafter\def\csname CatalogSG18\endcsname{\mathrm{P}2_{1}2_{1}2}
\expandafter\def\csname CatalogSG19\endcsname{\mathrm{P}2_{1}2_{1}2_{1}}
\expandafter\def\csname CatalogSG20\endcsname{\mathrm{C}222_{1}}
\expandafter\def\csname CatalogSG25\endcsname{\mathrm{Pmm}2}
\expandafter\def\csname CatalogSG26\endcsname{\mathrm{Pmc}2_{1}}
\expandafter\def\csname CatalogSG29\endcsname{\mathrm{Pca}2_{1}}
\expandafter\def\csname CatalogSG31\endcsname{\mathrm{Pmn}2_{1}}
\expandafter\def\csname CatalogSG33\endcsname{\mathrm{Pna}2_{1}}
\expandafter\def\csname CatalogSG34\endcsname{\mathrm{Pnn}2}
\expandafter\def\csname CatalogSG35\endcsname{\mathrm{Cmm}2}
\expandafter\def\csname CatalogSG36\endcsname{\mathrm{Cmc}2_{1}}
\expandafter\def\csname CatalogSG37\endcsname{\mathrm{Ccc}2}
\expandafter\def\csname CatalogSG38\endcsname{\mathrm{Amm}2}
\expandafter\def\csname CatalogSG40\endcsname{\mathrm{Ama}2}
\expandafter\def\csname CatalogSG41\endcsname{\mathrm{Aea}2}
\expandafter\def\csname CatalogSG44\endcsname{\mathrm{Imm}2}
\expandafter\def\csname CatalogSG45\endcsname{\mathrm{Iba}2}
\expandafter\def\csname CatalogSG46\endcsname{\mathrm{Ima}2}
\expandafter\def\csname CatalogSG79\endcsname{\mathrm{I}4}
\expandafter\def\csname CatalogSG80\endcsname{\mathrm{I}4_{1}}
\expandafter\def\csname CatalogSG82\endcsname{\mathrm{I}\overline{4}}
\expandafter\def\csname CatalogSG91\endcsname{\mathrm{P}4_{1}22}
\expandafter\def\csname CatalogSG92\endcsname{\mathrm{P}4_{1}2_{1}2}
\expandafter\def\csname CatalogSG95\endcsname{\mathrm{P}4_{3}22}
\expandafter\def\csname CatalogSG96\endcsname{\mathrm{P}4_{3}2_{1}2}
\expandafter\def\csname CatalogSG98\endcsname{\mathrm{I}4_{1}22}
\expandafter\def\csname CatalogSG99\endcsname{\mathrm{P}4\mathrm{mm}}
\expandafter\def\csname CatalogSG100\endcsname{\mathrm{P}4\mathrm{bm}}
\expandafter\def\csname CatalogSG102\endcsname{\mathrm{P}4_{2}\mathrm{nm}}
\expandafter\def\csname CatalogSG107\endcsname{\mathrm{I}4\mathrm{mm}}
\expandafter\def\csname CatalogSG108\endcsname{\mathrm{I}4\mathrm{cm}}
\expandafter\def\csname CatalogSG109\endcsname{\mathrm{I}4_{1}\mathrm{md}}
\expandafter\def\csname CatalogSG111\endcsname{\mathrm{P}\overline{4}2\mathrm{m}}
\expandafter\def\csname CatalogSG112\endcsname{\mathrm{P}\overline{4}2\mathrm{c}}
\expandafter\def\csname CatalogSG113\endcsname{\mathrm{P}\overline{4}2_{1}\mathrm{m}}
\expandafter\def\csname CatalogSG114\endcsname{\mathrm{P}\overline{4}2_{1}\mathrm{c}}
\expandafter\def\csname CatalogSG115\endcsname{\mathrm{P}\overline{4}\mathrm{m}2}
\expandafter\def\csname CatalogSG118\endcsname{\mathrm{P}\overline{4}\mathrm{n}2}
\expandafter\def\csname CatalogSG119\endcsname{\mathrm{I}\overline{4}\mathrm{m}2}
\expandafter\def\csname CatalogSG120\endcsname{\mathrm{I}\overline{4}\mathrm{c}2}
\expandafter\def\csname CatalogSG121\endcsname{\mathrm{I}\overline{4}2\mathrm{m}}
\expandafter\def\csname CatalogSG122\endcsname{\mathrm{I}\overline{4}2\mathrm{d}}
\expandafter\def\csname CatalogSG143\endcsname{\mathrm{P}3}
\expandafter\def\csname CatalogSG146\endcsname{\mathrm{R}3}
\expandafter\def\csname CatalogSG150\endcsname{\mathrm{P}321}
\expandafter\def\csname CatalogSG151\endcsname{\mathrm{P}3_{1}12}
\expandafter\def\csname CatalogSG152\endcsname{\mathrm{P}3_{1}21}
\expandafter\def\csname CatalogSG154\endcsname{\mathrm{P}3_{2}21}
\expandafter\def\csname CatalogSG155\endcsname{\mathrm{R}32}
\expandafter\def\csname CatalogSG156\endcsname{\mathrm{P}3\mathrm{m}1}
\expandafter\def\csname CatalogSG157\endcsname{\mathrm{P}31\mathrm{m}}
\expandafter\def\csname CatalogSG159\endcsname{\mathrm{P}31\mathrm{c}}
\expandafter\def\csname CatalogSG160\endcsname{\mathrm{R}3\mathrm{m}}
\expandafter\def\csname CatalogSG161\endcsname{\mathrm{R}3\mathrm{c}}
\expandafter\def\csname CatalogSG173\endcsname{\mathrm{P}6_{3}}
\expandafter\def\csname CatalogSG174\endcsname{\mathrm{P}\overline{6}}
\expandafter\def\csname CatalogSG180\endcsname{\mathrm{P}6_{2}22}
\expandafter\def\csname CatalogSG183\endcsname{\mathrm{P}6\mathrm{mm}}
\expandafter\def\csname CatalogSG185\endcsname{\mathrm{P}6_{3}\mathrm{cm}}
\expandafter\def\csname CatalogSG186\endcsname{\mathrm{P}6_{3}\mathrm{mc}}
\expandafter\def\csname CatalogSG187\endcsname{\mathrm{P}\overline{6}\mathrm{m}2}
\expandafter\def\csname CatalogSG188\endcsname{\mathrm{P}\overline{6}\mathrm{c}2}
\expandafter\def\csname CatalogSG189\endcsname{\mathrm{P}\overline{6}2\mathrm{m}}
\expandafter\def\csname CatalogSG190\endcsname{\mathrm{P}\overline{6}2\mathrm{c}}
\expandafter\def\csname CatalogSG196\endcsname{\mathrm{F}23}
\expandafter\def\csname CatalogSG197\endcsname{\mathrm{I}23}
\expandafter\def\csname CatalogSG198\endcsname{\mathrm{P}2_{1}3}
\expandafter\def\csname CatalogSG199\endcsname{\mathrm{I}2_{1}3}
\expandafter\def\csname CatalogSG212\endcsname{\mathrm{P}4_{3}32}
\expandafter\def\csname CatalogSG213\endcsname{\mathrm{P}4_{1}32}
\expandafter\def\csname CatalogSG214\endcsname{\mathrm{I}4_{1}32}
\expandafter\def\csname CatalogSG215\endcsname{\mathrm{P}\overline{4}3\mathrm{m}}
\expandafter\def\csname CatalogSG216\endcsname{\mathrm{F}\overline{4}3\mathrm{m}}
\expandafter\def\csname CatalogSG217\endcsname{\mathrm{I}\overline{4}3\mathrm{m}}
\expandafter\def\csname CatalogSG218\endcsname{\mathrm{P}\overline{4}3\mathrm{n}}
\expandafter\def\csname CatalogSG220\endcsname{\mathrm{I}\overline{4}3\mathrm{d}}

\newcommand{\StartExtendedData}{\renewcommand{\thesection}{Extended Data}\setcounter{figure}{0}}
\newcommand{\ExtendedDataFigureName}[1]{\renewcommand{\figurename}{Extended Data #1}\renewcommand*{\theHfigure}{extendeddata.\arabic{figure}}}

\makeatletter
\newcommand{\HideArticleEntries}{\let\SavedContentsLine\contentsline\let\contentsline\@gobblefour}
\newcommand{\ShowSupplementEntries}{\let\contentsline\SavedContentsLine}
\newcommand{\beginsupplement}{\renewcommand{\thesection}{\Alph{section}}\renewcommand{\thesubsection}{\Roman{subsection}}\renewcommand{\p@subsection}{}\setcounter{table}{0}\renewcommand{\thetable}{S\arabic{table}}\setcounter{figure}{0}\renewcommand{\thefigure}{S\arabic{figure}}\renewcommand*{\theHfigure}{supp.\arabic{figure}}\renewcommand*{\theHtable}{supp.\arabic{table}}}
\makeatother
\newcommand{\AlphaAppendixSelection}{}

\newcommand{\SymmetryTableSetup}{\small
  \setlength{\tabcolsep}{2.6pt}\setlength{\arraycolsep}{2pt}\renewcommand{\arraystretch}{1.12}\setlength{\LTcapwidth}{\linewidth}}

\newcommand{\TransportStackedCell}[3]{\(\vcenter{\offinterlineskip
  \hbox to #1{\hss\rule[-3.4pt]{0pt}{11.6pt}#2\hss}\hbox to #1{\hss\vrule width \dimexpr#1+2\tabcolsep\relax height \arrayrulewidth depth 0pt\hss}\hbox to #1{\hss\rule[-3.4pt]{0pt}{11.6pt}#3\hss}}\)}
\makeatletter
\newcommand{\TransportTableSetup}{\setlength{\LTleft}{0pt plus 1fill}\setlength{\LTright}{0pt plus 1fill}\setlength{\tabcolsep}{3pt}\setlength{\LTcapwidth}{\textwidth}\@ifclassloaded{revtex4-1}{\appto\@mkpream@relax{\let\@endpbox\relax\let\ar@align@mcell\relax}}{}}
\makeatother

\makeatletter
\newcommand{\MaterialFigureSetup}{\@ifundefined{onecolumngrid}{}{\onecolumngrid
    \setlength{\linewidth}{\textwidth}\setlength{\columnwidth}{\textwidth}\setlength{\hsize}{\textwidth}}\ifdefined\captionsetup
    \captionsetup{font=small,labelfont=bf,skip=5pt}\fi
  \setlength{\floatsep}{10pt}}
\makeatother

\begin{document}

\title{Mapping the phonon Edelstein and magnetization effects across chiral phonon materials}
\author{Yu Mao}
\thanks{These authors contributed equally}
\affiliation{Center for Correlated Matter and School of Physics, Zhejiang University, Hangzhou 310058, China}

\author{Jin Yang}
\thanks{These authors contributed equally}
\affiliation{Center for Correlated Matter and School of Physics, Zhejiang University, Hangzhou 310058, China}
\affiliation{State Key Laboratory of Silicon and Advanced Semiconductor Materials and School of Materials Science and Engineering,
Zhejiang University, Hangzhou, Zhejiang 310027, China}
\affiliation{Institute of Advanced Semiconductors, ZJU-Hangzhou Global Scientific and Technological Innovation Center,
Zhejiang University, Hangzhou, Zhejiang 311200, China}

\author{Yue Yang}
\affiliation{Center for Correlated Matter and School of Physics, Zhejiang University, Hangzhou 310058, China}

\author{Tianqi Deng}
\email{dengtq@zju.edu.cn}
\affiliation{State Key Laboratory of Silicon and Advanced Semiconductor Materials and School of Materials Science and Engineering,
Zhejiang University, Hangzhou, Zhejiang 310027, China}
\affiliation{Institute of Advanced Semiconductors, ZJU-Hangzhou Global Scientific and Technological Innovation Center,
Zhejiang University, Hangzhou, Zhejiang 311200, China}

\author{Yuanfeng Xu}
\email{y.xu@zju.edu.cn}
\affiliation{Center for Correlated Matter and School of Physics, Zhejiang University, Hangzhou 310058, China}

\begin{abstract}
Chiral phonons can transfer angular momentum between the lattice and other degrees of freedom, providing microscopic routes to phenomena such as the Einstein–de Haas effect and the spin and orbital Seebeck effects. How much angular momentum they accumulate under a temperature gradient, and which materials develop an appreciable phonon magnetization, remain poorly quantified. Here we develop a first-principles Boltzmann transport framework that incorporates three-phonon, isotope, and boundary scattering to predict both responses. Using anharmonic force constants from the Phonix database, we calculate phonon transport properties, including thermal conductivity, Edelstein susceptibility, and magnetic susceptibility, for {\SurveyCount} chiral phonon materials. All data are compiled in the thermal transport section of the \webChiralphonon. Assuming an effective boundary length of 1~mm, we identify {\IdealAlphaCount} candidates whose peak Edelstein susceptibilities all exceed that of $\alpha$-quartz, making them promising targets for future experimental studies. Our statistical analysis reveals that strong phonon Edelstein responses also occur in crystallographically achiral materials, and that these responses vary widely even among crystals with comparable thermal conductivities. This work provides theoretical tools and candidate material platforms to advance chiral-phonon research from spectroscopic characterization toward functional applications.
\end{abstract}

\maketitle

\section{Introduction}
\begin{figure}
    \centering
    \includegraphics[width=1\linewidth]{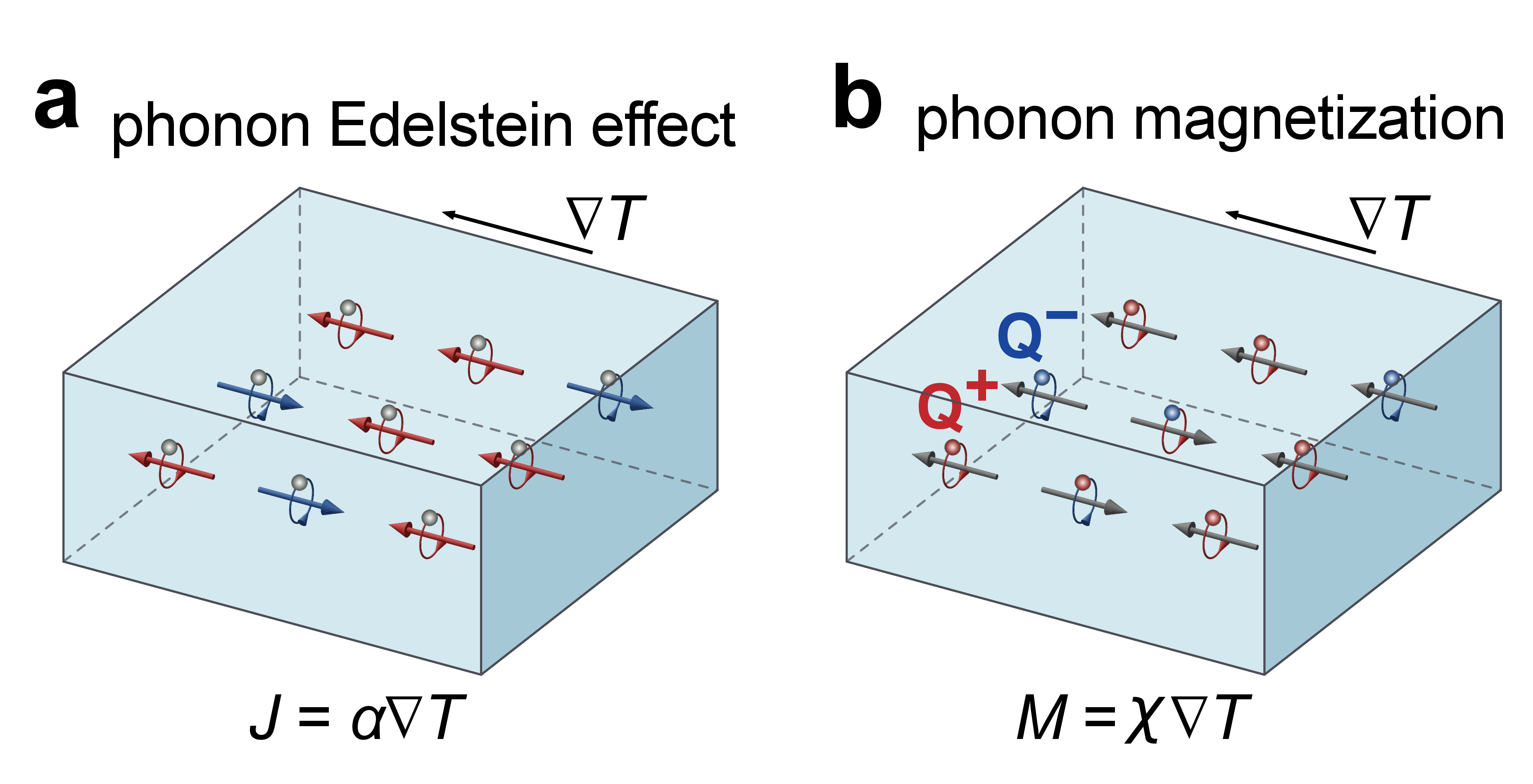}
    \caption{\textbf{Phonon Edelstein and magnetization effects.}
\textbf{a}, A temperature gradient ($\mathbf{\nabla T}$) creates a population imbalance between phonon modes carrying opposite angular momenta, generating a net phAM density. Red and blue circular trajectories indicate opposite senses of ionic rotation, and the corresponding straight arrows show the angular-momentum directions.
\textbf{b}, Circular ionic motion in a polar crystal produces orbital magnetic moments whose directions depend on both the direction of phAM and the sign of ionic charge. Red and blue spheres denote positive and negative ionic charges, respectively; trajectory colours retain the convention in \textbf{a}, while grey straight arrows indicate magnetic-moment directions. The nonequilibrium phonon population produces a net magnetization.}
    \label{fig:transport}
\end{figure}

Chiral phonons provide a microscopic route for lattice dynamics to exchange angular momentum with electronic, spin, valley, and photonic degrees of freedom~\cite{ZhangNiu2014,ZhangNiu2015,Coh2023,Chen2019,yang2026symmetry,zhang2026chirality}. During the past decade, they have evolved from a symmetry-based concept into an experimentally accessible quasiparticle platform~\cite{juraschek2025chiral,Wang2024Review,Sun2026Review}, with evidence emerging from polarized Raman spectroscopy, ultrafast measurements, and inelastic scattering~\cite{Zhu2018,Ishito2023,Tauchert2022,Oishi2024,luo2023large,Zhang2025Measurement,SiO2}. Phonons carry most of the heat in insulating and semiconducting crystals, so their angular momentum can also leave a measurable signature in thermal transport. In analogy with the electronic Edelstein effect in non-centrosymmetric metals~\cite{EDELSTEIN1990233}, a temperature gradient drives the phonon population out of equilibrium, producing an imbalance between counterpropagating modes that carry opposite angular momenta. This yields a net phonon angular momentum (phAM) density, and in polar crystals, an associated ionic orbital magnetization (Fig.~\ref{fig:transport})~\cite{Hamada2018,yang2026symmetry}. This angular momentum can be transferred to spins, magnetic moments, and other excitations~\cite{Fransson2023,Tauchert2022,Choi2024}, generating a range of phenomena such as the Einstein--de Haas effect~\cite{ZhangNiu2014,Tauchert2022,Dornes2019,Choi2024,Zhang2025Measurement,chen2022chiral,Hamada2018}, the spin  and orbital Seebeck effects~\cite{Uchida2008,Kim2023,adachi2013theory,Fransson2023,li2024chiral,nishimura2025theory}, chiral-induced spin selectivity~\cite{Naaman2012,Naaman2019,liu2021chirality,evers2022theory}, the thermal Hall effect~\cite{strohm2005phenomenological,kagan2008anomalous,Qin2012,grissonnanche2020chiral}, and phononic magnetism~\cite{Nova2017,xiong2022effective,long2018intrinsic,luo2023large,PhysRevB.107.L020406,Juraschek2022,PhysRevLett.128.075901,hernandez2023observation,yao2025theory,PhysRevB.110.094401,chaudhary2026anomalous,mustafa2025origin,JuraschekSpaldin2019}. 

Understanding the contribution of chiral phonons to these thermally driven phenomena requires quantifying the angular momentum generated by a temperature gradient. We describe this phonon Edelstein response and the associated ionic orbital magnetization through $\mathbf{J}=\alpha\nabla T$ and $\mathbf{M}=\chi\nabla T$, where the susceptibility tensors $\alpha$ and $\chi$ characterize the magnitude and anisotropy of the induced steady-state phAM density and magnetization, respectively (Fig.~\ref{fig:transport}). Previous studies have established symmetry classifications and examined mode-resolved helicity and model descriptions of thermally induced angular momentum~\cite{Coh2023,Hamada2018,yang2026symmetry}, but a systematic first-principles framework for predicting these responses across materials remains lacking. A predictive treatment must combine mode-resolved angular and magnetic moments with phonon velocities, thermal occupations, and scattering rates. The computational cost of obtaining these quantities, particularly anharmonic phonon lifetimes, further restricts quantitative predictions for real materials. As chiral phonons occur widely, including in crystallographically achiral materials~\cite{yang2026symmetry}, such predictions are needed to distinguish materials with strong macroscopic responses from those that merely host chiral modes.

Here, we develop a framework that combines Boltzmann transport theory with first-principles lattice dynamics to calculate the Edelstein and magnetic susceptibility tensors.
Our high-throughput survey of {\SurveyCount} noncentrosymmetric insulators over 1--50~K shows that neither helicity classification nor thermal conductivity reliably predicts the susceptibility magnitude, and that strong responses also occur in crystallographically achiral materials.
At an effective boundary length of 1~mm, we identify {\IdealAlphaCount} candidates with strong phonon Edelstein responses and calculate their magnetic susceptibility, providing concrete material targets for low-temperature thermal transport experiments.

\section{Thermal transport of chiral phonons}\label{main:theory}
\subsection{Phonon Edelstein effect and phonon magnetization}
\label{sec:edelstein-magnetization}
In thermal equilibrium, phonon modes related by time reversal at $\mathbf q$ and $-\mathbf q$ are equally populated and carry opposite angular momenta, so their contributions to the phAM density cancel.
A temperature gradient drives a heat current by shifting these populations in opposite directions, leaving an imbalance between modes carrying opposite angular momenta (Fig.~\ref{fig:transport}a).
The resulting steady-state phAM density constitutes the phonon Edelstein effect, $J_i=\alpha_{ij}\nabla_jT$.
Within linearized Boltzmann transport theory and the single-mode relaxation-time approximation (SMRTA), as derived in the Methods section, its susceptibility is
\begin{equation}
\alpha_{ij}=-\frac{\hbar}{VN_{\mathbf q}}\sum_\lambda
J_{\lambda i}^{\rm ph}v_{\lambda j}\tau_\lambda
\frac{\partial n_\lambda}{\partial T},
\label{eq:alpha-main}
\end{equation}
where $\lambda=(\mathbf q,\nu)$ labels a phonon wavevector and branch, $\hbar J_{\lambda i}^{\rm ph}$ is the angular momentum per phonon, $v_{\lambda j}$ is the group-velocity component, $\tau_\lambda$ is the relaxation time, and $n_\lambda$ is the Bose--Einstein occupation.
Here $V$ is the primitive-cell volume, $N_{\mathbf q}$ is the number of sampled wavevectors, and $i,j$ denote Cartesian components.

Equation~\eqref{eq:alpha-main} shows that the response depends on how the angular momentum of each thermally populated mode is correlated with its velocity along the temperature gradient, weighted by its lifetime.
Time-reversed partners contribute with the same sign because both angular momentum and velocity reverse under time reversal.
Contributions from different branches and wavevector directions, however, can reinforce or cancel one another.
Unlike the positive contributions to the diagonal thermal conductivity, a long lifetime or large velocity alone therefore does not ensure a strong net phAM response.

In polar crystals, circular ionic motion also produces orbital magnetic moments, allowing the same population imbalance to generate a magnetization $M_i=\chi_{ij}\nabla_jT$ (Fig.~\ref{fig:transport}b).
The thermally induced magnetic susceptibility is
\begin{equation}
\chi_{ij}=-\frac{\hbar}{VN_{\mathbf q}}\sum_\lambda
\tau_\lambda v_{\lambda j}\frac{\partial n_\lambda}{\partial T}
\sum_\mu\gamma_{\mu,i}J_{\lambda,\mu,i}^{\rm ph},
\label{eq:magnetization}
\end{equation}
where $J_{\lambda,\mu,i}^{\rm ph}$ is the contribution of ion $\mu$ to the dimensionless mode angular momentum and $\gamma_{\mu,i}$ is its ionic gyromagnetic factor in the adopted description.
The magnetic response weights each ionic contribution by its gyromagnetic factor, which depends on the ionic effective charge and mass.
It therefore need not scale with the total phAM: ionic contributions can reinforce or cancel differently in $\chi$ and $\alpha$.

Both phAM density and magnetization are axial vectors, whereas the temperature gradient is polar.
Consequently, $\alpha$ and $\chi$ are axial second-rank tensors and obey the same point-group constraints~\cite{yang2026symmetry}.
For $\alpha$, these take the form
\begin{equation}
\alpha=\det(\mathcal R)\,\mathcal R\alpha\mathcal R^{\mathsf T},\qquad \mathcal R\in G,
\label{eq:alpha-symmetry-main}
\end{equation}
where $G$ is the crystal point group and $\det(\mathcal R)=+1$ ($-1$) for proper (improper) operations; an identical relation holds for $\chi$.
Inversion forces both tensors to vanish.
Among noncentrosymmetric point groups, $C_{3h}$, $D_{3h}$, and $T_d$ also forbid these tensors, whereas the remaining groups permit longitudinal and/or transverse components.
These constraints determine the allowed tensor forms, while the mode sums in Eqs.~\eqref{eq:alpha-main} and~\eqref{eq:magnetization} determine their magnitudes.
More theoretical background and the full symmetry representations of $\alpha$ and $\kappa$ are provided in Appendix~\ref{sec:theory_methods}.

\subsection{Phonon scattering rate and lifetime}
\label{sec:methods-scattering}
The susceptibilities in Eqs.~\eqref{eq:alpha-main} and~\eqref{eq:magnetization} depend on both the angular momentum carried by each mode and its relaxation. Harmonic force constants determine the frequencies, eigenvectors, group velocities, and mode angular momenta, while anharmonic and elastic scattering determine the lifetimes. 
Our framework is aimed at single-crystal insulating and low-carrier-density semiconducting materials. We include three-phonon and natural-isotope scattering, together with boundary scattering when phonon mean free paths become comparable to the sample dimensions. We do not include static disorder or defect scattering, electron--phonon scattering, or higher-order anharmonic processes. These channels depend either on sample-specific information or on additional higher-order force constants and are outside the scope of the present intrinsic-phonon treatment. Within this approximation, the total scattering rate is written as
\begin{equation}
\tau_\lambda^{-1}(L_{\rm eff})
=2[\Gamma_\lambda^{\rm 3ph}
+\Gamma_\lambda^{\rm iso}
+\Gamma_\lambda^{\rm bd}(L_{\rm eff})],
\label{eq:tau-main}
\end{equation}
where $\Gamma_\lambda^{\rm 3ph}$, $\Gamma_\lambda^{\rm iso}$ and $\Gamma_\lambda^{\rm bd}$ are the three-phonon, isotope and boundary-scattering linewidths, respectively, and $L_{\rm eff}$ is a geometry-dependent characteristic dimension of the sample that limits the mode mean
free path to approximately $L_{\mathrm{eff}}$ when intrinsic scattering is
weak. The microscopic scattering rates are described in the Methods.

\nocite{ZellerPohl1971}
We benchmark this framework against the typical chiral phonon material $\alpha$-\ce{SiO2}~\cite{SiO2}, for which thermal-conductivity measurements and an experiment-calibrated angular-momentum response model are available in ref.~\cite{ohe_chirality-induced_2024}.
Including boundary scattering improves agreement with the measured thermal conductivity and brings the peak Edelstein susceptibility to within ~\QuartzPeakDifferenceApprox\% of the experimental estimate (see Extended Data).
Although the calculated peaks occur at lower temperatures, this comparison supports the predicted response magnitude and demonstrates that finite sample dimensions are essential for quantitative comparisons with the experiment.

\section{High-throughput calculations}\label{main:high-th}
\subsection{Workflow}

\begin{figure*}[t]
\centering
\includegraphics[width=\textwidth]{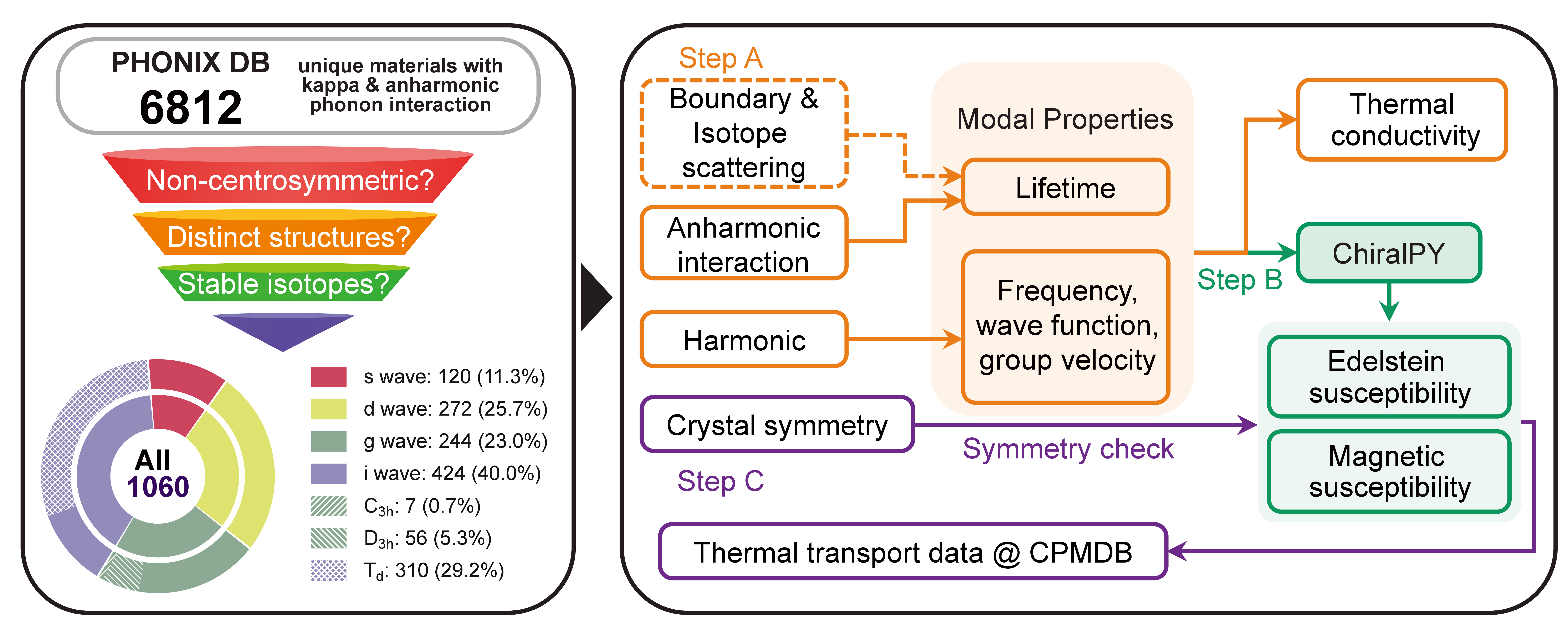}
\caption{\textbf{Workflow of the high-throughput calculations.} Starting from \PhonixScreenCount{} unique materials in the \PhonixHome\
with lattice-thermal-conductivity and anharmonic phonon-interaction data,
we retained non-centrosymmetric, structurally distinct entries composed
of elements with stable isotopes, yielding a final cohort of {\SurveyCount}
materials. The inner ring summarizes the helicity composition of this
cohort: {\SurveySWave} $s$-wave ({\SurveySWavePercent}\%), {\SurveyDWave} $d$-wave ({\SurveyDWavePercent}\%), {\SurveyGWave} $g$-wave
({\SurveyGWavePercent}\%) and {\SurveyIWave} $i$-wave ({\SurveyIWavePercent}\%) materials. Hatched sectors in the
outer ring identify the $C_{3h}$ ({\SurveyCThreeHCount}; {\SurveyCThreeHPercent}\%), $D_{3h}$ ({\SurveyDThreeHCount}; {\SurveyDThreeHPercent}\%) and
$T_d$ ({\SurveyTdCount}; {\SurveyTdPercent}\%) point-group subsets, for which crystal symmetry
enforces $\alpha=0$. In step A (orange), harmonic and anharmonic
lattice-dynamical data yield the phonon dispersions, wave functions,
lifetimes and lattice thermal-conductivity tensor $\kappa$. Boundary scattering is further incorporated to evaluate the effective lifetimes and $\kappa$ for specified sample sizes. In step B
(green), ChiralPY combines the mode-resolved quantities to evaluate the
phonon Edelstein susceptibility tensor $\alpha$ and the
magnetic susceptibility $\chi$. In step C (purple), the
calculated $\alpha$ and $\chi$ tensors are checked against the symmetry-allowed tensor forms of the crystal. We then collect all the thermal transport data into the Chiral Phonon Materials Database (\CPMDBHome).}
\label{fig:ht-workflow}
\end{figure*}

The computation methods in Sec. \ref{main:theory}, combined with the symmetry classification of
chiral phonon materials in ref.~\cite{yang2026symmetry}, enable a
systematic evaluation of the thermal response tensors $\alpha$ and $\chi$ for
semiconducting crystals. We draw on the \PhonixScreenCount{} semiconductors in the
\PhonixHome\ (see more details about Phonix in Appendix~\ref{sec:theory_methods}) for which harmonic and cubic interatomic force constants
(IFCs) have been computed from first
principles~\cite{Ohnishi2026Phonix}. 
From this set, we retain only
non-centrosymmetric crystals, discard entries that are structurally equivalent, and
require all constituent elements to possess stable isotopes so that the
isotope scattering rate is tractable for every material.
After these cuts, {\SurveyCount} materials remain, and each one goes through the three steps shown in Fig.~\ref{fig:ht-workflow}.

Step A determines the phonon properties and relaxation times that govern the response to a temperature gradient. Harmonic IFCs yield the phonon frequencies, wave functions, and group velocities, while three-phonon, isotope, and boundary scattering determine the mode lifetimes. Solving the Boltzmann equation then gives the thermal conductivity and the nonequilibrium mode populations used to evaluate the Edelstein and magnetization responses (see Methods).

Step B evaluates the susceptibility tensors $\alpha$ and $\chi$ using the mode-resolved phonon data. An in-house postprocessor, ChiralPY \cite{yang2026symmetry}, computes the total and ion-resolved angular momenta of each mode from its polarization vector. The total mode angular momentum is combined with $\omega_\lambda$, $\mathbf{v}_\lambda$ and $\tau_\lambda$ through Eq.~\eqref{eq:alpha-main} to obtain $\alpha_{ij}(T)$. To calculate $\chi_{ij}(T)$, the ion-resolved angular momenta are weighted by the corresponding gyromagnetic factors and summed to obtain the ionic orbital magnetic moment of each mode. These moments enter Eq.~\eqref{eq:magnetization} with the same thermal and transport weights used for $\alpha_{ij}(T)$. The mode-resolved contributions are stored alongside the final tensors, allowing both responses to be traced to their microscopic origins.

In step C, we check the susceptibility tensors against crystal symmetry for each material. Space and
point groups are redetermined from the relaxed primitive structures using spglib \cite{Togo2024Spglib}. Each entry is then assigned to one of the $s$-,
$d$-, $g$-, and $i$-wave helicity families, following the classification framework from our previous work~\cite{yang2026symmetry}.
We then verify that $\alpha$ and $\chi$ satisfy the symmetry constraints imposed by every operation of the corresponding point group.

\subsection{Results and statistical analysis}

\begin{figure*}[t]
\centering
\includegraphics[width=\textwidth]{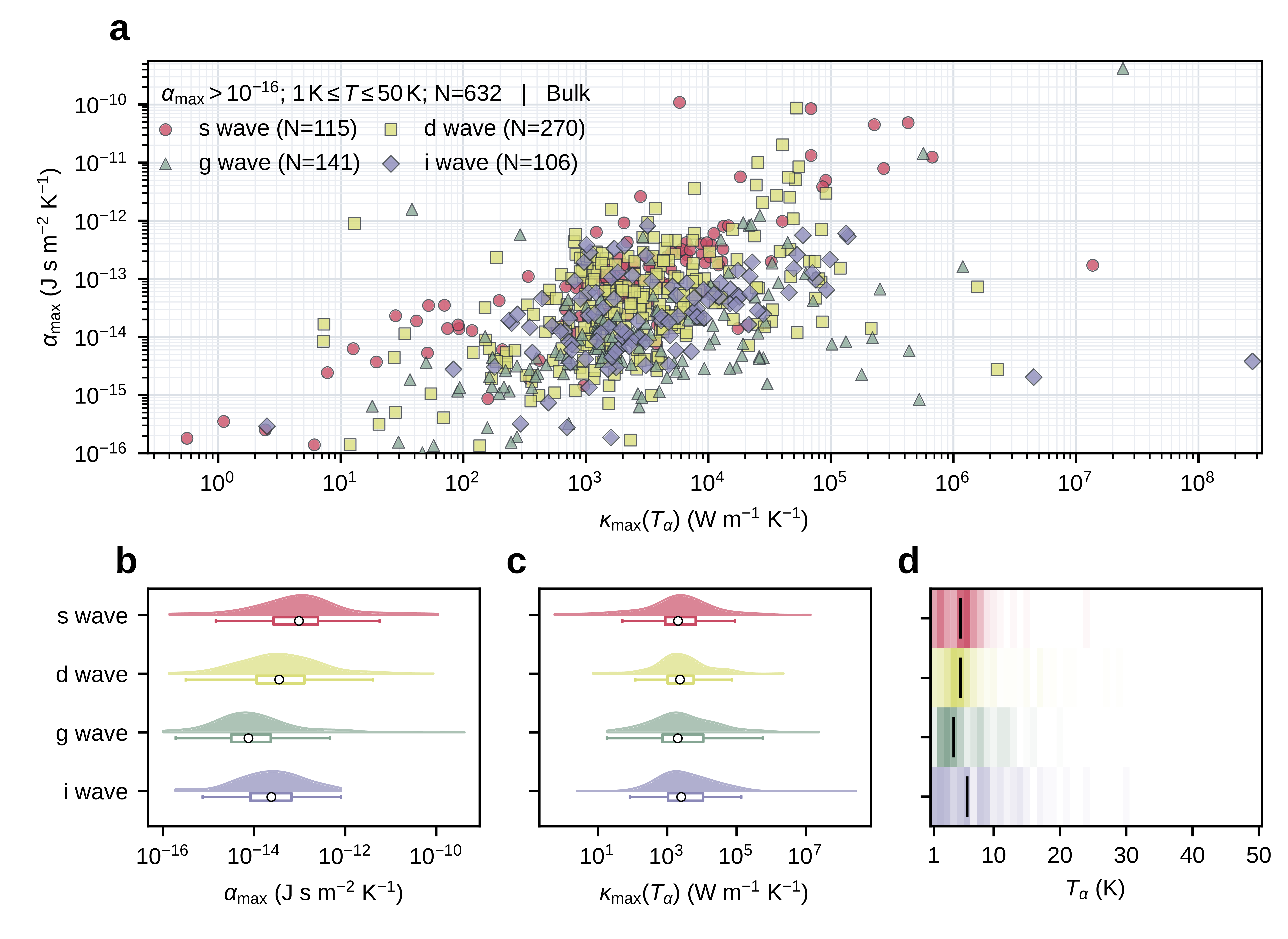}
\caption{\textbf{Statistical analysis of the phonon Edelstein susceptibilities.} 
\textbf{a}, Peak Edelstein susceptibility $\alpha_{\max}=\max_{ij,T}|\alpha_{ij}(T)|$ versus the largest absolute thermal-conductivity component $\kappa_{\max}(T_{\alpha})=\max_{ij}|\kappa_{ij}(T_{\alpha})|$, evaluated at the susceptibility peak temperature $T_{\alpha}$. Each point represents one material. Red circles, yellow squares, green triangles, and purple diamonds denote the $s$-wave ($n={\BulkAlphaSWave}$), $d$-wave ($n={\BulkAlphaDWave}$), $g$-wave ($n={\BulkAlphaGWave}$), and $i$-wave ($n={\BulkAlphaIWave}$) helicity classes, respectively. Both axes are logarithmic. The Spearman rank correlation coefficient is $\rho={\BulkAlphaSpearmanRho}$ with the two-sided $p$-value, $P={\BulkAlphaSpearmanP}$.
\textbf{b-c}, Distributions of $\alpha_{\max}$ and $\kappa_{\max}(T_{\alpha})$ within each helicity class. Half-violin widths show Gaussian kernel density estimates in $\log_{10}$ space. Boxes indicate the interquartile range, white circles mark medians, and whiskers extend to the most extreme data points within \PlotWhiskerIQR{} interquartile ranges of the box edges.
\textbf{d}, Distributions of $T_{\alpha}$ on the 1~K temperature grid. Colour intensity indicates the fraction of materials within each class peaking at each temperature; black lines mark class medians.
All panels use the same set of {\BulkAlphaCount} materials with $\alpha_{\max}>\PlotAlphaThreshold$~J\,s\,m$^{-2}$\,K$^{-1}$ and $T_{\alpha} \geq \MinPeakTemperature$~K, excluding the symmetry-forbidden point groups $C_{3h}$, $D_{3h}$, and $T_d$. Peak susceptibilities are evaluated over 1--50~K.}
\label{fig:peak-alpha-kappa}
\end{figure*}

The {\SurveyCount} chiral phonon materials span all four helicity classes (Fig.~\ref{fig:ht-workflow}). See Appendix~\ref{app:All_materials} for the chiral phonon materials list. Before comparing their phonon Edelstein responses, we assess numerical consistency using the {\ForbiddenAlphaCount} materials in $C_{3h}$, $D_{3h}$ and $T_d$, which support chiral phonons but require $\alpha=0$ by symmetry.
Their numerical median peak response, defined as $\alpha_{\max}=\max_{ij,T}|\alpha_{ij}(T)|$, is ${\BulkAlphaForbiddenMedian}$~J\,s\,m$^{-2}$\,K$^{-1}$, approximately {\BulkAlphaMedianSeparationOrders} orders of magnitude below the ${\BulkAlphaAllowedMedian}$~J\,s\,m$^{-2}$\,K$^{-1}$ median of symmetry-allowed materials, confirming that the numerical residuals are small relative to typical allowed responses.
To examine the relationship between helicity classification and response magnitude, we exclude these symmetry-forbidden groups and retain materials with $\alpha_{\max}>\PlotAlphaThreshold$~J\,s\,m$^{-2}$\,K$^{-1}$ and peak temperature $T_{\alpha} \geq \MinPeakTemperature$~K.
These criteria remove the materials with weak responses.
The resulting statistical sample comprises {\BulkAlphaCount} materials: {\BulkAlphaSWave} $s$-, {\BulkAlphaDWave} $d$-, {\BulkAlphaGWave} $g$- and {\BulkAlphaIWave} $i$-wave entries.

Figure~\ref{fig:peak-alpha-kappa}a shows a moderate correlation (Spearman’s correlation coefficient $\rho={\BulkAlphaSpearmanRho}$) between $\alpha_{\max}$ and the thermal conductivity at the response peak, $\kappa_{\max}(T_{\alpha})$, consistent with their shared dependence on phonon velocities and lifetimes.
Nevertheless, Edelstein responses at comparable thermal conductivity span several orders of magnitude.
Unlike the positive $v_{\lambda i}^{2}$ contributions to $\kappa_{ii}$, the signed products $J_{\lambda i}^{\rm ph}v_{\lambda j}$ in $\alpha_{ij}$ allow cancellations between modes. Efficient heat transport therefore does not guarantee a large net angular-momentum response.

Across helicity classes, the response distributions overlap substantially, despite an approximately {\BulkAlphaSGMedianRatio}-fold difference between the $s$- and $g$-wave medians; variations within each class span several orders of magnitude (Fig.~\ref{fig:peak-alpha-kappa}b).
The thermal-conductivity medians likewise vary little across classes, ranging from ${\BulkAlphaKappaMedianMin}$ to ${\BulkAlphaKappaMedianMaxMantissa}\BulkAlphaKappaMedianMaxScale$~W\,m$^{-1}$\,K$^{-1}$ (Fig.~\ref{fig:peak-alpha-kappa}c).
Thus, although the helicity family constrains the form of the phonon Edelstein susceptibility tensor, it has little bearing on the magnitude of the response.
Strong chiral-phonon thermal responses are therefore not restricted to chiral crystal structures and can also occur in crystallographically achiral materials whose symmetry permits a nonzero susceptibility.

The responses peak predominantly at cryogenic temperatures, with {\BulkAlphaColdPeakPercent\%} of the materials reaching their maxima at or below \ColdPeakTemperature~K and median peak temperatures ranging from \BulkAlphaMedianPeakTempMin{} to {\BulkAlphaMedianPeakTempMax}~K across the helicity classes (Fig.~\ref{fig:peak-alpha-kappa}d).
This concentration is consistent with a competition between longer phonon lifetimes as anharmonic scattering weakens on cooling and the diminishing thermal population available to carry angular momentum.
The similar peak temperatures across helicity classes suggest that this balance is governed primarily by phonon occupation and relaxation rather than helicity symmetry alone.

These statistical results show that, although the phonon Edelstein effect is constrained by crystal symmetry, neither thermal conductivity nor structural chirality alone provides a reliable criterion for identifying materials with large susceptibilities. The response magnitude depends on mode-resolved angular momenta, velocities, and lifetimes, whose combined contributions vary substantially among materials. Material-specific first-principles transport calculations are therefore necessary to identify strong Edelstein effects.
These statistical conclusions also hold for an effective boundary length of $L_{\rm eff}=1$~mm  (see Extended Data). Even so, the four helicity classes still overlap in peak susceptibility, most peaks remain at cryogenic temperatures, and the correlation with thermal conductivity is weaker than in the bulk.

\section{Screening of high-quality materials}
Among the {\AllowedAlphaCount} material entries with symmetry-allowed phonon Edelstein susceptibilities, we identify {\IdealAlphaCount} high-quality candidates (including {\IdealAlphaWithChiCount} for which we calculate $\chi$) whose peak susceptibility, $\alpha_{\max}=\max_{ij,T}|\alpha_{ij}(T)|$, exceeds $\StrongAlphaThreshold$~J\,s\,m$^{-2}$\,K$^{-1}$ over 1--50~K when boundary scattering is included with $L_{\rm eff}=1$~mm. See Appendix \ref{app:high_quality_materials} for the list of high-quality materials.
These materials retain sizable responses despite the suppression of long-mean-free-path phonon contributions by sample boundaries, making them promising candidates for experimental detection of the phonon Edelstein effect.

\begin{figure*}[t]
\centering
\includegraphics[width=\textwidth]{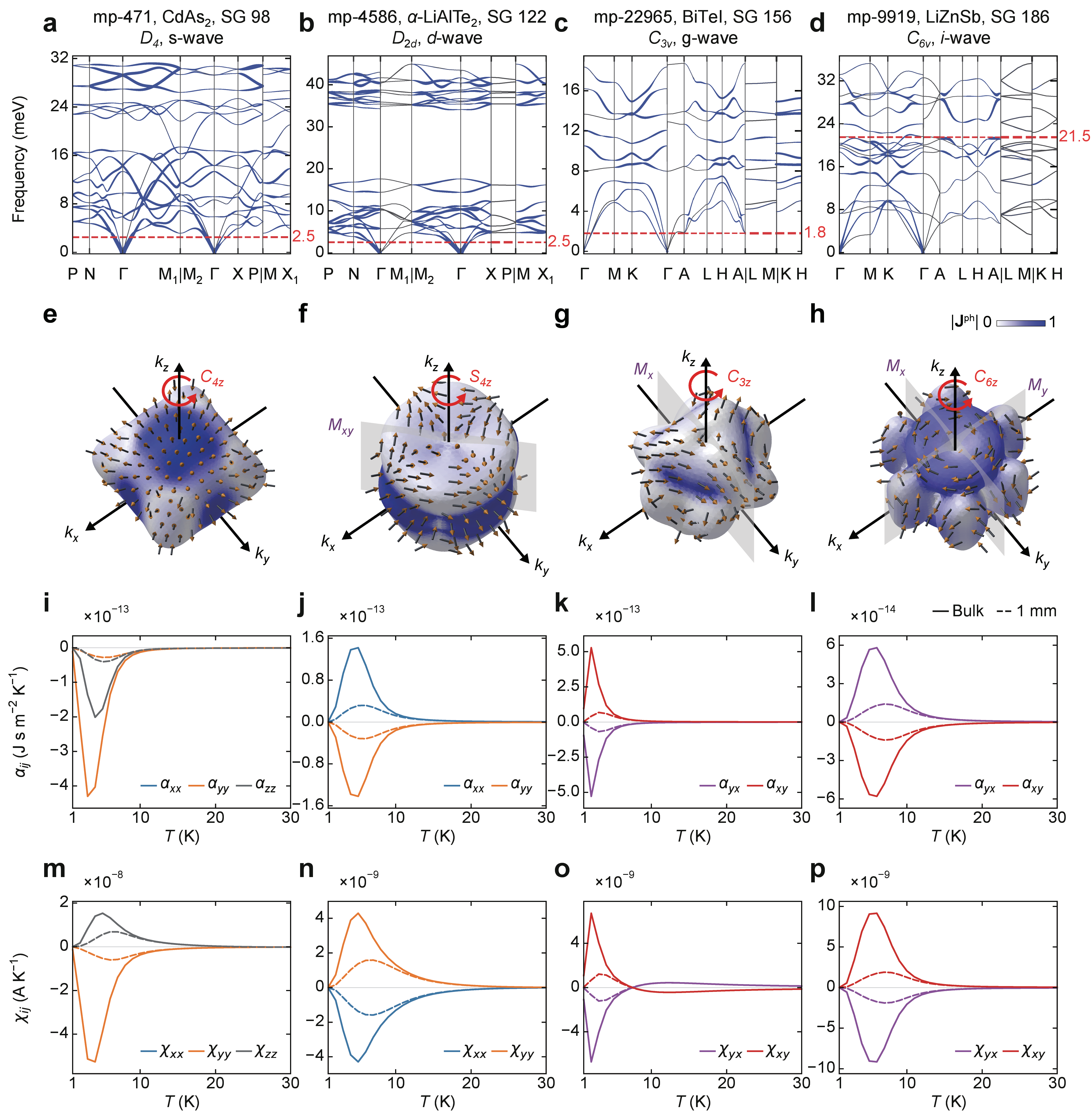}
\caption{
\textbf{Phonon angular-momentum textures, Edelstein susceptibilities, and magnetic susceptibilities of four representative materials.}
Columns correspond to CdAs$_2$ (\texttt{mp-471}, SG~98, $D_4$, $s$-wave), $\alpha$-LiAlTe$_2$ (\texttt{mp-4586}, SG~122, $D_{2d}$, $d$-wave), BiTeI (\texttt{mp-22965}, SG~156, $C_{3v}$, $g$-wave), and LiZnSb (\texttt{mp-9919}, SG~186, $C_{6v}$, $i$-wave).
\textbf{a-d}, Phonon dispersions with blue marker areas proportional to the phAM magnitude. Red horizontal dashed lines indicate the energies selected for the textures: 2.5, 2.5, 1.8, and 21.5~meV, respectively.
\textbf{e-h,} phAM textures on the corresponding constant-energy surfaces. Colour gives the phAM magnitude in units of $\hbar$, and arrows show its direction. Red curved arrows and grey planes indicate selected rotational or roto-inversion axes and mirror planes, respectively.
\textbf{i-l}, Symmetry-allowed phonon Edelstein susceptibilities.
\textbf{m-p}, Symmetry-allowed magnetic susceptibilities. Both rows show the signed components over 1-30~K in the bulk limit (solid lines) and with boundary length $L_{\rm eff}=1$~mm (dashed lines).}
\label{fig:four-materials}
\end{figure*}

In Fig.~\ref{fig:four-materials}, four representatives illustrate how distinct helicity textures give rise to different tensor forms: CdAs$_2$ (\texttt{mp-471}, $s$-wave), $\alpha$-LiAlTe$_2$ (\texttt{mp-4586}, $d$-wave), BiTeI (\texttt{mp-22965}, $g$-wave), and LiZnSb (\texttt{mp-9919}, $i$-wave). At low temperature and $L_{\rm eff}= 1 $~mm, the maximum Edelstein susceptibilities of all four materials exceed that of $\alpha$-\ce{SiO2}.
In CdAs$_2$, the proper rotations of $D_4$ relate angular momenta in the same way as polar vectors, permitting a predominantly radial basal-plane texture.
In the other three materials, mirror or roto-inversion operations act differently on the axial phAM and the polar wavevector, producing distinct angular patterns.
For example, $\alpha$-LiAlTe$_2$ exhibits alternating inward and outward in-plane orientations, whereas BiTeI has mirror-related out-of-plane components of opposite sign.
These selected constant-energy textures illustrate the symmetry of the phAM; the macroscopic response additionally depends on the transport weights and contributions from all thermally active modes.

For each of the four materials, we calculate the temperature dependence of the phonon Edelstein susceptibility $\alpha_{ij}$ and the magnetic susceptibility $\chi_{ij}$ in the bulk limit and at $L_{\rm eff}=1$~mm (Figs.~\ref{fig:four-materials}(i-p)). Because the two tensors obey the same point-group constraints, we describe their structure using $\alpha_{ij}$; the same relations hold for $\chi_{ij}$.
CdAs$_2$ supports longitudinal responses with $\alpha_{xx}=\alpha_{yy}$ and an independent $\alpha_{zz}$, whereas $\alpha$-LiAlTe$_2$ exhibits opposite longitudinal responses, $\alpha_{xx}=-\alpha_{yy}$.
By contrast, BiTeI and LiZnSb exhibit transverse responses with $\alpha_{xy}=-\alpha_{yx}$, demonstrating finite angular-momentum generation in achiral crystal structures. Comparing the bulk results with those at $L_{\rm eff}=1$~mm, we find that boundary scattering reduces the peak magnitudes of the responses and modifies their temperature dependence. Since boundary scattering mainly suppresses the contributions of phonons with long mean free path, the different degrees of suppression indicate that the weight of these phonons in the bulk response differs from material to material.

\section{Discussions}
The theoretical framework and the high-throughput survey of the {\SurveyCount} noncentrosymmetric crystals establish a quantitative materials basis for the phonon Edelstein and magnetization effects.
The statistical analysis shows that strong phAM generation is neither restricted to structurally chiral crystals nor guaranteed by efficient heat transport. Quantitative predictions require the material-specific balance of mode angular momentum, velocities, occupations, and lifetime.

We solve the linearized phonon Boltzmann equation within the SMRTA, which treats each phonon mode as relaxing independently.
When momentum-conserving normal scattering dominates, accounting for collective relaxation modes (relaxons) can yield substantially higher thermal conductivities~\cite{PhysRevX.6.041013} and may also alter the phonon Edelstein susceptibility.
Given the high computational cost of solving the Boltzmann equation with the full collision operator, future calculations could quantify these corrections in selected materials where collective transport is expected.

The screened candidates provide a starting point for testing the predicted responses.
For an imposed temperature gradient, the angular-momentum density can be used to estimate an Einstein-de Haas rotation or torque~\cite{Zhang2025Measurement}, given the sample geometry and angular-momentum transfer dynamics.
In polar crystals, the same nonequilibrium chiral phonon populations give rise to an ionic orbital magnetization~\cite{JuraschekSpaldin2019}, which could be detected with a superconducting quantum interference device (SQUID) magnetometer.
The predicted anisotropy and sensitivity to boundary scattering can guide the choice of thermal-gradient direction and sample dimensions for detecting these signals and assessing their potential for mechanical actuation and magnetic control.

\clearpage
\onecolumngrid
\begin{center}
    {\large\bfseries Methods\par}
    \smallskip
\end{center}

{\bf Linearized Boltzmann transport and response tensors.} The phonon distribution $f_\lambda(\mathbf r,t)$ evolves through propagation and scattering according to
\begin{equation}
\frac{\partial f_\lambda}{\partial t}
+\mathbf v_\lambda\!\cdot\!\nabla_{\mathbf r}f_\lambda
=\left.\frac{\partial f_\lambda}{\partial t}\right|_{\rm coll},
\label{eq:bte-main}
\end{equation}
where $\lambda=(\mathbf q,\nu)$, $\omega_\lambda$ is the mode frequency, and $\mathbf v_\lambda=\nabla_{\mathbf q}\omega_\lambda$ is the group velocity.
For a weak, stationary temperature gradient, we expand about local equilibrium as $f_\lambda=n_\lambda+\delta f_\lambda$, with $n_\lambda=[\exp(\hbar\omega_\lambda/k_{\rm B}T)-1]^{-1}$.
To first order in the gradient, the drift term is $\mathbf v_\lambda\cdot\nabla T\,(\partial n_\lambda/\partial T)$.
Approximating the collision term as $-\delta f_\lambda/\tau_\lambda$ gives the SMRTA solution~\cite{Peierls1929BTE,Fugallo2013BTE,Chernatynskiy2010BTE}
\begin{equation}
\delta f_\lambda=-\tau_\lambda\,\mathbf v_\lambda\!\cdot\!\nabla T\,
\frac{\partial n_\lambda}{\partial T}.
\label{eq:deltaf-main}
\end{equation}
The lifetimes include the scattering channels specified in Sec.~\ref{sec:methods-scattering}.

The heat-current density is
\begin{equation}
j_i^Q=\frac{1}{VN_{\mathbf q}}\sum_\lambda
\hbar\omega_\lambda v_{\lambda i}\delta f_\lambda
=-\kappa_{ij}\nabla_jT,
\label{eq:heat-current-methods}
\end{equation}
where repeated Cartesian indices are summed.
Substituting Eq.~\eqref{eq:deltaf-main} yields the lattice thermal conductivity~\cite{Tadano2014ALAMODE,Broido2005BTE}
\begin{equation}
\kappa_{ij}=\frac{1}{VN_{\mathbf q}}\sum_\lambda
C_\lambda v_{\lambda i}v_{\lambda j}\tau_\lambda,
\label{eq:kappa-main}
\end{equation}
with $C_\lambda=\hbar\omega_\lambda(\partial n_\lambda/\partial T)$ the mode heat capacity.

The induced angular-momentum density and ionic orbital magnetization follow from the same nonequilibrium occupations,
\begin{align}
J_i&=\frac{\hbar}{VN_{\mathbf q}}\sum_\lambda
J_{\lambda i}^{\rm ph}\delta f_\lambda,
\label{eq:pam-density-methods}\\
M_i&=\frac{1}{VN_{\mathbf q}}\sum_\lambda
m_{\lambda i}^{\rm ion}\delta f_\lambda,
\label{eq:magnetization-density-methods}
\end{align}
where the ionic orbital moment per phonon in the adopted gyromagnetic description is
\begin{equation}
m_{\lambda i}^{\rm ion}
=\hbar\sum_\mu\gamma_{\mu,i}J_{\lambda,\mu,i}^{\rm ph},
\quad
\gamma_{\mu,i}=\frac{e\mathbf Z_\mu^*}{2M_\mu}.
\label{eq:ionic-moment-methods}
\end{equation}
For a fixed Cartesian direction $i$, the gyromagnetic factor $\gamma_{\mu,i}$
uses the corresponding diagonal element of the Born effective charge tensor
$\mathbf Z_\mu^*$ of ion $\mu$. Here $M_\mu$ is the ionic mass and $e$ is
the elementary charge.
The contribution of ion $\mu$ to the $i$ component of the mode angular momentum,
in units of $\hbar$, is
$J_{\lambda,\mu,i}^{\rm ph}
=\langle\phi_{\nu\mu}^{\mathbf q}|\hat J_{\mu,i}^{\rm ph}|
\phi_{\nu\mu}^{\mathbf q}\rangle$.
Inserting Eq.~\eqref{eq:deltaf-main} into these expressions gives the susceptibility tensors in Eqs.~\eqref{eq:alpha-main} and~\eqref{eq:magnetization}.
Thus heat conduction, phAM generation, and ionic orbital magnetization are evaluated with the same mode occupations and scattering treatment, but with different microscopic observables weighting each mode.
\\

{\bf Microscopic scattering rates.} In the first-principles calculation, the cubic interatomic force constants are transformed into reciprocal space to obtain the three-phonon matrix elements $V^{(3)}$. Fermi's golden rule then gives
\begin{equation}
\Gamma_\lambda^{\mathrm{3ph}}
= \frac{\pi}{2\hbar^2}\sum_{\lambda'\lambda''}
\left|V^{(3)}_{-\lambda,\lambda',\lambda''}\right|^2
\Big[
(n_{\lambda'}+n_{\lambda''}+1)
\delta(\omega_\lambda-\omega_{\lambda'}-\omega_{\lambda''})
+ 2(n_{\lambda'}-n_{\lambda''})
\delta(\omega_\lambda+\omega_{\lambda'}-\omega_{\lambda''})
\Big]
\label{eq:threephonon-rate}
\end{equation}
where $\lambda'$ and $\lambda''$ label the two final (or initial) modes, $n_{\lambda'}$ and $n_{\lambda''}$ are their Bose occupations, and the two terms describe decay and coalescence, respectively~\cite{MaradudinFein1962,Tadano2014ALAMODE,FengRuan2016FourPhonon}. The sum is restricted by crystal-momentum conservation, and the delta functions impose energy conservation.

Natural-isotope scattering is evaluated with the Tamura mass-variance model~\cite{Tamura1983Isotope}, while the boundary contribution is taken as $\Gamma_\lambda^{\rm bd}=|\mathbf v_\lambda|/2L_{\rm eff}$~\cite{McGaughey2019Phonon}. These rates give the mode-resolved lifetime used in Eq.~\eqref{eq:deltaf-main}; inserting the same lifetime into Eqs.~\eqref{eq:kappa-main}, \eqref{eq:alpha-main}, and \eqref{eq:magnetization} yields, respectively, the lattice thermal conductivity, the Edelstein susceptibility, and the magnetic susceptibility.
\\

{\bf First-principles calculations.} For each Phonix entry, phonon frequencies, polarization vectors and group velocities are obtained from the archived harmonic IFCs, while the cubic IFCs determine the three-phonon scattering rates. Natural-isotope and boundary scattering are included as described above, and the rates are combined according to Eq.~\eqref{eq:tau-main}. At cryogenic temperatures, the suppression of anharmonic scattering can make isotope and boundary scattering important in determining the mode lifetimes. The linearized Boltzmann equation is solved within the SMRTA using ALAMODE~\cite{Tadano2014ALAMODE}, yielding $\kappa_{ij}(T)$ and the nonequilibrium occupation corrections $\delta f_\lambda$ used in step B.

For polar crystals with available Born effective charges and dielectric tensors, long-range dipole--dipole interactions are included through a mixed-space or Ewald non-analytical correction~\cite{Wang2010MixedSpace,Gonze1997Ewald}. Brillouin-zone integrations use the densest wavevector mesh archived for each entry; an $18\times18\times18$ mesh is adopted when no mesh is specified. All transport quantities are evaluated over 1--50~K in 1~K increments.

\clearpage
\hypertarget{extended-data}{}
\begingroup
\StartExtendedData
\refstepcounter{section}\label{sec:extended-data-quartz}
\pdfbookmark[1]{Extended Data: Computational setup and benchmark for alpha-SiO2}{extended-data-quartz}
\begin{center}
    {\large\bfseries Extended Data\par}
    \smallskip
    {\bfseries Thermal transport calculations of $\alpha$-\ce{SiO2}\par}
\end{center}

We benchmark the thermal conductivity $\kappa_{zz}$ and the phonon Edelstein susceptibility $\alpha_{zz}$ of $\alpha$-\ce{SiO2} along the [001] direction. Interatomic force constants are extracted from displacement--force datasets by linear regression, as implemented in ALAMODE~\cite{Tadano2014ALAMODE}. Harmonic force constants are computed in a $5\times5\times5$ supercell; with the non-analytic correction included, the resulting phonon dispersion is dynamically stable, in agreement with previous reports~\cite{lange_negative_2024,mizokami_lattice_2018}. Because cubic interactions decay over a shorter range, the cubic force constants are computed in a smaller $2\times2\times2$ supercell to reduce the computational cost. Brillouin-zone integrals are evaluated on a dense $31\times31\times27$ $q$-point mesh, which gives converged transport properties down to cryogenic temperatures.

With an effective boundary length of $L_{\rm eff}=10$~mm, boundary scattering lowers the calculated $\kappa_{zz}$ peak from \QuartzBulkPeakKappa{} to \QuartzBoundaryPeakKappa{}~W\,m$^{-1}$\,K$^{-1}$. This brings it closer to the experimental value of \QuartzExperimentalPeakKappa{}~W\,m$^{-1}$\,K$^{-1}$~\cite{ZellerPohl1971}. 
The magnitude of the calculated $\alpha_{zz}$ peak differs by approximately \QuartzPeakDifferenceApprox{}\% from the estimate of the experiment-calibrated model for L-quartz~\cite{ohe_chirality-induced_2024}, with peaks at approximately \QuartzBoundaryAlphaPeakTemperature{} and \QuartzReferenceAlphaPeakTemperature{}~K, respectively (Extended Data Fig.~\ref{fig:benchmark_tensor}).

\ExtendedDataFigureName{FIG.}
\begin{figure}[!hp]
    \centering
    \includegraphics[width=\columnwidth]{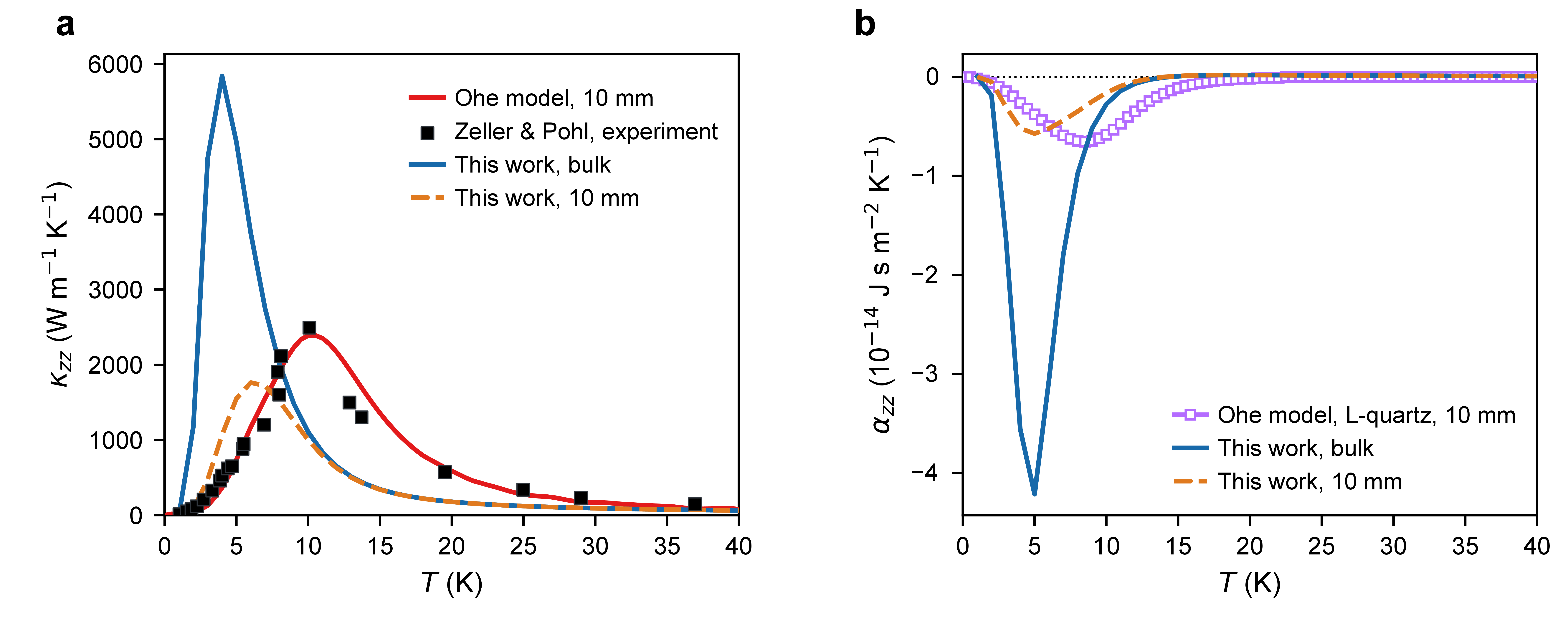}
    \caption{\textbf{Thermal conductivity and phonon Edelstein susceptibility of $\alpha$-\ce{SiO2}.} Temperature dependence of \textbf{a}, the thermal conductivity $\kappa_{zz}$ and \textbf{b}, the phonon Edelstein susceptibility $\alpha_{zz}$ along the [001] ($z$) direction. In both panels, solid blue and dashed orange curves show our calculations for the bulk crystal and for a finite sample size ($L_{\rm eff}=10$~mm), respectively. Black squares in \textbf{a} are the experimental thermal conductivity data of Zeller and Pohl~\cite{ZellerPohl1971}. For comparison, we also replot the results of Ohe \textit{et al.}~\cite{ohe_chirality-induced_2024}, who used a Boltzmann transport model fitted to the data of ref.~\cite{ZellerPohl1971} for a 10~mm sample: the red curve in \textbf{a} is their thermal conductivity, and the purple open squares in \textbf{b} are their Edelstein susceptibility for L-quartz.}
    \label{fig:benchmark_tensor}
\end{figure}
\endgroup

\clearpage
\begingroup
\pdfbookmark[1]{Extended Data: Phonon Edelstein susceptibility at an effective boundary length of 1 mm}{extended-data-edelstein-1mm}
\begin{center}
    {\large\bfseries Extended Data\par}
    \smallskip
    {\bfseries Statistical analysis of the phonon Edelstein susceptibility with boundary length of 1~mm\par}
\end{center}

We repeat the analysis of Fig.~\ref{fig:peak-alpha-kappa} with boundary scattering at $L_{\rm eff}=1$~mm included in both $\alpha$ and $\kappa$.
Applying the same selection criteria gives a sample of \OneMmAlphaCount{} materials.
The rank correlation between peak Edelstein susceptibility and thermal conductivity is weak (Spearman $\rho=\OneMmAlphaKappaRho{}$, two-sided $P=\OneMmAlphaKappaP{}$, Extended Data Fig.~\ref{fig:edelstein-1mm}a).
The distributions of both quantities overlap across the four helicity classes (Extended Data Fig.~\ref{fig:edelstein-1mm}b,c).
The $s$- and $g$-wave classes have the highest and lowest median peak susceptibilities, respectively ($\OneMmAlphaSWaveMedian$ and $\OneMmAlphaGWaveMedian$~J\,s\,m$^{-2}$\,K$^{-1}$), while median thermal conductivities across the classes range from \OneMmAlphaKappaMedianLow{} to \OneMmAlphaKappaMedianHigh{}~W\,m$^{-1}$\,K$^{-1}$.

The peak-temperature distribution shifts towards higher temperatures relative to the bulk distribution (Extended Data Fig.~\ref{fig:edelstein-1mm}d).
Even with boundary scattering, \OneMmAlphaLowTemperatureCount{} materials (\OneMmAlphaLowTemperaturePercent{}\%) peak at or below \OneMmAlphaLowTemperatureCutoff{}~K.
The median $T_\alpha$ is \OneMmAlphaSDMedianTemperature{}~K for the $s$- and $d$-wave classes, \OneMmAlphaGWaveMedianTemperature{}~K for the $g$-wave class, and \OneMmAlphaIWaveMedianTemperature{}~K for the $i$-wave class (Extended Data Fig.~\ref{fig:edelstein-1mm}d).

\ExtendedDataFigureName{Fig.}
\begin{figure}[!h]
    \centering
    \includegraphics[width=0.88\textwidth]{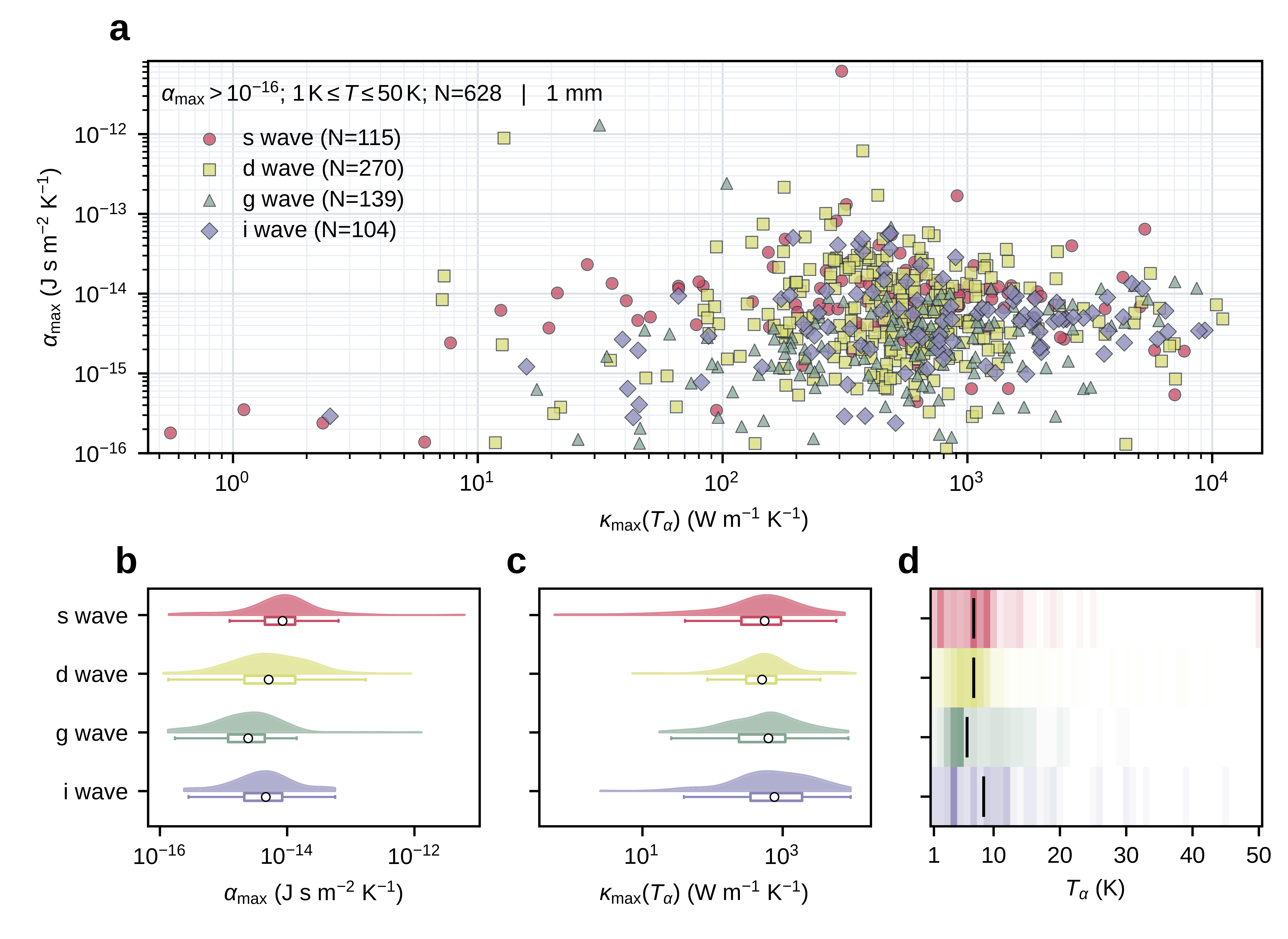}
    \caption{\textbf{Statistical analysis of the phonon Edelstein susceptibilities at $L_{\rm eff}=1$~mm.}
    All panels show the \OneMmAlphaCount{} materials with $\alpha_{\max}>\PlotAlphaThreshold$~J\,s\,m$^{-2}$\,K$^{-1}$ and $T_\alpha \geq \MinPeakTemperature$~K over the 1--50~K grid.
    \textbf{a,} Peak susceptibility $\alpha_{\max}=\max_{ij,T}|\alpha_{ij}(T)|$ versus $\kappa_{\max}(T_\alpha)=\max_{ij}|\kappa_{ij}(T_\alpha)|$ at the susceptibility peak temperature, on logarithmic axes. The Spearman rank correlation is $\rho=\OneMmAlphaKappaRho$ (two-sided $P=\OneMmAlphaKappaP$).
    Circles, squares, triangles and diamonds denote the $s$-wave ($n=\OneMmAlphaSWave$), $d$-wave ($n=\OneMmAlphaDWave$), $g$-wave ($n=\OneMmAlphaGWave$) and $i$-wave ($n=\OneMmAlphaIWave$) classes, respectively.
    \textbf{b,c,} Distributions of $\alpha_{\max}$ and $\kappa_{\max}(T_\alpha)$, respectively, by helicity class. Half-violins show Gaussian kernel densities in $\log_{10}$ space. Boxes span the interquartile range, white circles mark medians, and whiskers extend to the most extreme observations within \PlotWhiskerIQR{} interquartile ranges of the box edges on the logarithmic scale.
    \textbf{d,} Colour intensity indicates the fraction of each class peaking at each temperature on the 1~K grid. Black lines mark class medians.}

    \label{fig:edelstein-1mm}
\end{figure}

\endgroup

\clearpage
{\bf Acknowledgments}
This work was supported by the National Key R\&D Program of China (Grant No. 2025YFA1411500), the Zhejiang Provincial Natural Science Foundation of China (Grant Nos. LR26A040003, LJXSZ26A040002), and the National Natural Science Foundation of China (Grant Nos. 12550401, 12374163). 

{\bf Author Contributions}
Y.X. conceived and supervised the project. Y.M. and J.Y. developed the classification method and performed the high-throughput calculations under the supervision of Y.X. Y.M., Y.Y., and Y.X. built the materials database. T.D. and Y.X. analyzed and discussed the results. Y.X., Y.M., J.Y. and Y.Y. drafted the manuscript and supplementary files, and all authors contributed to revising the final version.

{\bf Competing Interests} 
The authors declare no competing interests.

\bibliography{ref}

\clearpage
\appendix
\pdfbookmark[0]{Supplementary Information}{supplement}

\begin{center}
{\bf Supplementary Information for ``Mapping the phonon Edelstein and magnetization effects across chiral phonon materials''}
\end{center}

\beginsupplement

\begingroup
\HideArticleEntries
\tableofcontents
\endgroup

\clearpage

\addtocontents{toc}{\protect\ShowSupplementEntries}
\addtocontents{toc}{\protect\setcounter{tocdepth}{3}}
\addtocontents{lot}{\protect\setcounter{lotdepth}{3}}

\appendix

\section{Theory and computational methods}
\label{sec:theory_methods}

\subsection{Harmonic phonons and mode angular momentum}
\label{sec:appendix-mode-angular-momentum}

For atoms $\mu$ and $\nu$ in unit cells translated by the Bravais lattice
vectors $\mathbf R$ and $\mathbf R'$, respectively, the harmonic force
constant is the second derivative of the total energy,
\begin{equation}
\mathcal F_{\alpha\mu,\beta\nu}(\mathbf R-\mathbf R')
=
\left.
\frac{\partial^2 E}
{\partial u_{\alpha\mu}(\mathbf R)
 \partial u_{\beta\nu}(\mathbf R')}
\right|_{\mathbf u=0}.
\label{eq:harmonic_force_constant}
\end{equation}
Here $u_{\alpha\mu}(\mathbf R)$ is the displacement of atom $\mu$ along
$\alpha\in\{x,y,z\}$ in cell $\mathbf R$.  Its mass-reduced discrete
Fourier transform gives the dynamical matrix
\begin{equation}
\mathcal D_{\alpha\mu,\beta\nu}(\mathbf q)
=\frac{1}{N_R\sqrt{M_\mu M_\nu}}
\sum_{\mathbf R}e^{i\mathbf q\cdot\mathbf R}
\mathcal F_{\alpha\mu,\beta\nu}(\mathbf R),
\label{eq:dynamical_matrix}
\end{equation}
where $N_R$ is the number of unit cells and $M_\mu$ is the mass of atom
$\mu$.  The corresponding basis is
\begin{align}
|u_{\alpha\mu}(\mathbf q)\rangle
&=\frac{1}{\sqrt{N_R}}\sum_{\mathbf R}
e^{-i\mathbf q\cdot\mathbf R}|u_{\alpha\mu}(\mathbf R)\rangle
\nonumber\\
&=\frac{1}{\sqrt{N_R}}\sum_{\mathbf R}
e^{-i\mathbf q\cdot\mathbf R}
|u_\alpha(\mathbf R+\boldsymbol\tau_\mu)\rangle ,
\label{eq:bloch_displacement_basis}
\end{align}
with $\boldsymbol\tau_\mu$ the position of atom $\mu$ in the unit cell.
For a primitive cell containing $N$ atoms, diagonalization at wave vector
$\mathbf q$ gives
\begin{align}
\mathcal D(\mathbf q)|\phi_n^{\mathbf q}\rangle
&=\omega_n^2(\mathbf q)|\phi_n^{\mathbf q}\rangle ,
\qquad n=1,\ldots,3N,
\label{eq:dynamical_eigenproblem}\\
|\phi_n^{\mathbf q}\rangle
&=\sum_{\alpha\mu}C_{\alpha\mu}^{n}(\mathbf q)
|u_{\alpha\mu}(\mathbf q)\rangle 
\label{eq:eigenvector_expansion}
\end{align}
Thus $\omega_n(\mathbf q)$ is the angular frequency and
$|\phi_n^{\mathbf q}\rangle$ is the normalized polarization vector of
mode $(\mathbf q,n)$.\cite{yang2026symmetry}

For a polar crystal, the long-range dipole--dipole interaction adds the
nonanalytic contribution
\begin{equation}
\mathcal D_{\alpha\mu,\beta\nu}^{\mathrm{NA}}(\mathbf q\rightarrow0)
=
\frac{4\pi e^2}{V_{\mathrm{cell}}\sqrt{M_\mu M_\nu}}
\times
\frac{(\mathbf q\cdot\mathbf Z_\mu^*)_\alpha
      (\mathbf q\cdot\mathbf Z_\nu^*)_\beta}
{\mathbf q\cdot\boldsymbol\epsilon^\infty\cdot\mathbf q},
\label{eq:nonanalytic_dynamical_matrix}
\end{equation}
where $V_{\mathrm{cell}}$ is the unit-cell volume,
$\boldsymbol\epsilon^\infty$ is the high-frequency dielectric tensor,
and $\mathbf Z_\mu^*$ is the Born effective-charge tensor,
\begin{equation}
Z_{\mu,\alpha\beta}^*
=\left.
\Omega\frac{\partial\mathcal P_\beta}
{\partial\tau_{\mu,\alpha}}
\right|_{\mathbf E=0}.
\label{eq:born_effective_charge}
\end{equation}
Here $\boldsymbol{\mathcal P}$ and $\mathbf E$ are the macroscopic
polarization and electric field.  The directional long-wavelength
dynamical matrix is therefore
\begin{equation}
\mathcal D^{\mathrm{Total}}(\mathbf q\rightarrow0)
=\mathcal D(\mathbf q)+\mathcal D^{\mathrm{NA}}(\mathbf q),
\label{eq:total_dynamical_matrix}
\end{equation}
whereas the nonanalytic term is set to zero exactly at
$\mathbf q=0$.\cite{yang2026symmetry}

Eq.~(\ref{eq:bloch_displacement_basis}) can be converted to the right- and
left-handed circular states of atom $\mu$ about the $\gamma$ axis by
\begin{align}
|R_{\gamma\mu}(\mathbf q)\rangle
&=\frac{\epsilon_{\alpha\beta\gamma}}{\sqrt 2}
\left[
|u_{\alpha\mu}(\mathbf q)\rangle
+i|u_{\beta\mu}(\mathbf q)\rangle
\right],\\
|L_{\gamma\mu}(\mathbf q)\rangle
&=\frac{\epsilon_{\alpha\beta\gamma}}{\sqrt 2}
\left[
|u_{\alpha\mu}(\mathbf q)\rangle
-i|u_{\beta\mu}(\mathbf q)\rangle
\right].
\label{eq:circular_basis}
\end{align}
No summation over $\alpha$, $\beta$, and $\gamma$ is implied in
Eq.~(\ref{eq:circular_basis}).  The phonon angular-momentum operator at
$\mathbf q$, summed over all atoms in one unit cell, is
\begin{equation}
\begin{aligned}
\hat J_{\gamma}^{\mathrm{ph}}(\mathbf q)
=\sum_\mu\Big[
|R_{\gamma\mu}(\mathbf q)\rangle
\langle R_{\gamma\mu}(\mathbf q)|
-|L_{\gamma\mu}(\mathbf q)\rangle
\langle L_{\gamma\mu}(\mathbf q)|
\Big].
\end{aligned}
\label{eq:pam_operator}
\end{equation}
Its expectation value for a normal mode is
\begin{equation}
J_{n,\gamma}^{\mathrm{ph}}(\mathbf q)
=\langle\phi_n^{\mathbf q}|
\hat J_{\gamma}^{\mathrm{ph}}(\mathbf q)
|\phi_n^{\mathbf q}\rangle .
\label{eq:mode_pam}
\end{equation}
The quantity $\mathbf J_n^{\mathrm{ph}}$ is dimensionless; the physical
angular momentum per phonon is
$\hbar\mathbf J_n^{\mathrm{ph}}$.\cite{yang2026symmetry}

The equilibrium Bose--Einstein occupation and its derivative are
\begin{align}
f_0[\omega_n(\mathbf q),T]
&=\left[
\exp\!\left(\frac{\hbar\omega_n(\mathbf q)}
{k_{\mathrm B}T}\right)-1
\right]^{-1},\\
\frac{\partial f_0}{\partial T}
&=\frac{\hbar\omega_n(\mathbf q)}{k_{\mathrm B}T^2}
f_0(f_0+1),
\label{eq:bose_derivative}
\end{align}
where $T$, $k_{\mathrm B}$, and $\hbar$ are the temperature, Boltzmann
constant, and reduced Planck constant, respectively.  The equilibrium
angular-momentum density is therefore
\begin{equation}
J_i^{\mathrm{ph,eq}}
=\frac{\hbar}{N_qV_{\mathrm{cell}}}
\sum_{\mathbf qn}J_{n,i}^{\mathrm{ph}}(\mathbf q)
\left[f_0[\omega_n(\mathbf q),T]+\frac{1}{2}\right],
\label{eq:equilibrium_pam}
\end{equation}
for a uniform $N_q$-point mesh. Time-reversal symmetry requires
\begin{align}
\omega_n(-\mathbf q)&=\omega_n(\mathbf q),&
\mathbf J_n^{\mathrm{ph}}(-\mathbf q)
&=-\mathbf J_n^{\mathrm{ph}}(\mathbf q).
\label{eq:time_reversal_pam}
\end{align}
Both the thermal and zero-point terms in Eq.~(\ref{eq:equilibrium_pam})
thus cancel pairwise, giving
$\mathbf J^{\mathrm{ph,eq}}=\mathbf 0$.\cite{Hamada2018}

\clearpage
\subsection[Representations of angular momentum--velocity and velocity--velocity tensors]
  {\upshape Representations of angular momentum--velocity and velocity--velocity tensors}
\label{sec:appendix-tensor-representations}

The group velocity of a phonon mode \(\lambda=(\mathbf q,\nu)\) has components \(v_{\lambda j}=\partial\omega_\lambda/\partial q_j\), where \(\omega_\lambda\) is the frequency of branch \(\nu\) at wavevector \(\mathbf q\).
The products \(J_{\lambda i}^{\rm ph}v_{\lambda j}\) enter the phonon Edelstein susceptibility \(\alpha_{ij}\), with \(\hbar J_{\lambda i}^{\rm ph}\) the \(i\)th component of the angular momentum per phonon.
Since the group velocity transforms like \(\mathbf q\) and angular momentum is an axial vector, these products form the components of a second-rank pseudotensor.
Table~\ref{tab:pg-pam} gives its decomposition into irreducible representations for the 21 noncentrosymmetric point groups and lists the combinations of \(J_{\lambda i}^{\rm ph}v_{\lambda j}\) that form a basis for each representation. We follow the symmetry analysis of Yang \textit{et al.}~\cite{yang2026symmetry} but reverse the tensor-product order from \(\mathbf{v}\otimes\mathbf{J}^{\mathrm{ph}}\) to \(\mathbf{J}^{\mathrm{ph}}\otimes\mathbf{v}\) so that the indices of \(\alpha_{ij}\) label the angular-momentum and temperature-gradient directions, respectively.
For the lattice thermal conductivity \(\kappa_{ij}\), Table~\ref{tab:pg-ltc} gives the corresponding decomposition of the symmetric tensor with components \(v_{\lambda i}v_{\lambda j}\) for all 32 point groups.

\begingroup
\SymmetryTableSetup
\begin{longtable}{|c|l|c|l|c|}
\caption{\textbf{Phonon angular-momentum response in the 21 noncentrosymmetric crystallographic point groups.}
For each point group (PG) listed in the first column, the representations of the tensor
$J^{\mathrm{ph}}_{\lambda i} v_{\lambda j}$ are given as a direct sum of irreps.
For each irrep, all associated basis functions are listed and separated by commas.
If an irrep is two- or three-dimensional, the corresponding basis functions are grouped within braces,
and the subscript ``r`` denotes a complex-conjugate pair in a real basis.
Identity irreps are highlighted in red.
For clarity, we write $J_i$ and $v_j$ for $J^{\mathrm{ph}}_{\lambda i}$ and $v_{\lambda j}$ in the basis-function column.
The last column gives the symmetry-allowed form of the response tensor $\alpha$, defined by
$J_i = \alpha_{ij} \nabla_j T$, where the row index labels the angular-momentum density
and the column index labels the temperature gradient.
We use the following axis conventions.
In $C_2$, the twofold axis is along $z$.
In $C_s$ ($m$), the mirror plane is $xy$.
In the trigonal, tetragonal, and hexagonal groups, the principal axis is along $z$.
In $C_{nv}$, $xz$ is a mirror plane.
In $D_3$, $D_4$, $D_6$, $D_{2d}$, and $D_{3h}$, $x$ is a twofold axis.
In the cubic groups, the axes follow the cube edges.}
\label{tab:pg-pam}\\
\hline
\textbf{PG} & \textbf{Reps. of} \(J_{\lambda i}^{\rm ph}v_{\lambda j}\) & \makebox[26pt]{\textbf{Irrep}} & \textbf{Basis functions} & \textbf{Allowed} \(\alpha\) \\
\hline
\endfirsthead
\hline
\textbf{PG} & \textbf{Reps. of} \(J_{\lambda i}^{\rm ph}v_{\lambda j}\) & \makebox[26pt]{\textbf{Irrep}} & \textbf{Basis functions} & \textbf{Allowed} \(\alpha\) \\
\hline
\endhead
\(C_1\;(\mathrm{1})\)
  & \parbox[c]{76pt}{\raggedright \(9A\)}
  & \multicolumn{2}{@{}c@{}|}{\begin{tabular}{c|l}
      \makebox[26pt]{\rule[-11pt]{0pt}{33pt}\textcolor[RGB]{167,22,35}{\(A\)}} & \parbox[c]{183pt}{\raggedright \mbox{\(J_x v_x,\)} \mbox{\(J_x v_y,\)} \mbox{\(J_x v_z,\)} \mbox{\(J_y v_x,\)} \mbox{\(J_y v_y,\)} \mbox{\(J_y v_z,\)} \mbox{\(J_z v_x,\)} \mbox{\(J_z v_y,\)} \mbox{\(J_z v_z\)}}
    \end{tabular}}
  & \(\begin{pmatrix}\alpha_{xx} & \alpha_{xy} & \alpha_{xz}\\
\alpha_{yx} & \alpha_{yy} & \alpha_{yz}\\
\alpha_{zx} & \alpha_{zy} & \alpha_{zz}\end{pmatrix}\) \\
\hline

\(C_2\;(\mathrm{2})\)
  & \parbox[c]{76pt}{\raggedright \(5A \oplus\,4B\)}
  & \multicolumn{2}{@{}c@{}|}{\begin{tabular}{c|l}
      \makebox[26pt]{\rule[-5pt]{0pt}{16.5pt}\textcolor[RGB]{167,22,35}{\(A\)}} & \parbox[c]{183pt}{\raggedright \mbox{\(J_x v_x,\)} \mbox{\(J_x v_y,\)} \mbox{\(J_y v_x,\)} \mbox{\(J_y v_y,\)} \mbox{\(J_z v_z\)}} \\ \hline
      \makebox[26pt]{\rule[-5pt]{0pt}{16.5pt}\(B\)} & \parbox[c]{183pt}{\raggedright \mbox{\(J_x v_z,\)} \mbox{\(J_y v_z,\)} \mbox{\(J_z v_x,\)} \mbox{\(J_z v_y\)}}
    \end{tabular}}
  & \(\begin{pmatrix}\alpha_{xx} & \alpha_{xy} & 0\\
\alpha_{yx} & \alpha_{yy} & 0\\
0 & 0 & \alpha_{zz}\end{pmatrix}\) \\
\hline
\end{longtable}
\endgroup

\clearpage

\begingroup
\SymmetryTableSetup
\begin{longtable}{|c|l|c|l|c|}
\caption{\textbf{Lattice thermal conductivity in all 32 crystallographic point groups.}
For each point group (PG) listed in the first column, the representations of the six symmetric products
$v_{\lambda i} v_{\lambda j}$ are given as a direct sum of irreps.
For each irrep, all associated basis functions are listed and separated by commas.
If an irrep is two- or three-dimensional, the corresponding basis functions are grouped within braces.
Identity irreps are highlighted in red.
For clarity, we omit the band index $\lambda$ in the basis-function column and follow the notation of Table~\ref{tab:pg-pam}.
The subscript $g$ denotes even parity under inversion.
The last column gives the symmetry-allowed form of the thermal conductivity tensor $\kappa$, defined by
$j^{Q}_i = -\kappa_{ij} \nabla_j T$, where the row index labels the heat current
and the column index labels the temperature gradient.
We use the following axis conventions.
The first 21 groups follow the axis conventions of Table~\ref{tab:pg-pam}.
In $C_{2h}$ ($2/m$), the twofold axis and the mirror-plane normal are both along $z$.
In the centrosymmetric trigonal, tetragonal, and hexagonal groups, the principal axis is along $z$.
In $D_{3d}$, $D_{4h}$, and $D_{6h}$, $x$ is a twofold axis.
In the cubic groups, the axes follow the cube edges.}
\label{tab:pg-ltc}\\
\hline
\textbf{PG} & \textbf{Reps. of} \(v_{\lambda i}v_{\lambda j}\) & \makebox[26pt]{\textbf{Irrep}} & \textbf{Basis functions} & \textbf{Allowed} \(\kappa\) \\
\hline
\endfirsthead
\hline
\textbf{PG} & \textbf{Reps. of} \(v_{\lambda i}v_{\lambda j}\) & \makebox[26pt]{\textbf{Irrep}} & \textbf{Basis functions} & \textbf{Allowed} \(\kappa\) \\
\hline
\endhead
\(C_1\;(\mathrm{1})\)
  & \parbox[c]{76pt}{\raggedright \(6A\)}
  & \multicolumn{2}{@{}c@{}|}{\begin{tabular}{c|l}
      \makebox[26pt]{\rule[-11pt]{0pt}{33pt}\textcolor[RGB]{167,22,35}{\(A\)}} & \parbox[c]{183pt}{\raggedright \mbox{\(v_x^2,\)} \mbox{\(v_y^2,\)} \mbox{\(v_z^2,\)} \mbox{\(v_x v_y,\)} \mbox{\(v_x v_z,\)} \mbox{\(v_y v_z\)}}
    \end{tabular}}
  & \(\begin{pmatrix}\kappa_{xx} & \kappa_{xy} & \kappa_{xz}\\
\kappa_{xy} & \kappa_{yy} & \kappa_{yz}\\
\kappa_{xz} & \kappa_{yz} & \kappa_{zz}\end{pmatrix}\) \\
\hline

\(C_2\;(\mathrm{2})\)
  & \parbox[c]{76pt}{\raggedright \(4A \oplus\,2B\)}
  & \multicolumn{2}{@{}c@{}|}{\begin{tabular}{c|l}
      \makebox[26pt]{\rule[-5pt]{0pt}{16.5pt}\textcolor[RGB]{167,22,35}{\(A\)}} & \parbox[c]{183pt}{\raggedright \mbox{\(v_x^2,\)} \mbox{\(v_y^2,\)} \mbox{\(v_z^2,\)} \mbox{\(v_x v_y\)}} \\ \hline
      \makebox[26pt]{\rule[-5pt]{0pt}{16.5pt}\(B\)} & \parbox[c]{183pt}{\raggedright \mbox{\(v_x v_z,\)} \mbox{\(v_y v_z\)}}
    \end{tabular}}
  & \(\begin{pmatrix}\kappa_{xx} & \kappa_{xy} & 0\\
\kappa_{xy} & \kappa_{yy} & 0\\
0 & 0 & \kappa_{zz}\end{pmatrix}\) \\
\hline

\(D_2\;(\mathrm{222})\)
  & \parbox[c]{76pt}{\raggedright \(3A \oplus\,B_1 \oplus\,B_2 \oplus\,B_3\)}
  & \multicolumn{2}{@{}c@{}|}{\begin{tabular}{c|l}
      \makebox[26pt]{\textcolor[RGB]{167,22,35}{\(A\)}} & \parbox[c]{183pt}{\raggedright \mbox{\(v_x^2,\)} \mbox{\(v_y^2,\)} \mbox{\(v_z^2\)}} \\ \hline
      \makebox[26pt]{\(B_1\)} & \parbox[c]{183pt}{\raggedright \mbox{\(v_x v_y\)}} \\ \hline
      \makebox[26pt]{\(B_2\)} & \parbox[c]{183pt}{\raggedright \mbox{\(v_x v_z\)}} \\ \hline
      \makebox[26pt]{\(B_3\)} & \parbox[c]{183pt}{\raggedright \mbox{\(v_y v_z\)}}
    \end{tabular}}
  & \(\begin{pmatrix}\kappa_{xx} & 0 & 0\\
0 & \kappa_{yy} & 0\\
0 & 0 & \kappa_{zz}\end{pmatrix}\) \\
\hline
\end{longtable}
\endgroup

\subsection{Phonix data and phonon calculations}
\label{sec:phonix}

\PhonixHome\ is an open-access materials database of first-principles anharmonic phonon properties for inorganic crystals~\cite{Ohnishi2026Phonix,Phonix20260328}. The database was generated using the automated \texttt{auto-kappa} workflow~\cite{AutoKappaRepository}, which combines density-functional-theory calculations in VASP~\cite{Kresse1996VASP,KresseJoubert1999} with lattice-dynamics calculations in ALAMODE~\cite{Tadano2014ALAMODE}. In these automated first principles calculations, the cutoff energy, supercell size, convergence criteria, $k$-point density, and displacement amplitude were set up in a standardized and consistent manner. Structure relaxation and electronic convergence were performed with tight criteria. The employment of this automated and standardized open-source workflow ensures consistency and reproducibility of the results across different crystals.

For the materials investigated in this work, we obtained the harmonic and cubic interatomic force constants (IFC) and Born effective charge (BEC) tensors from Phonix. Before the subsequent phonon calculations, we identified and corrected the symmetry issue of the BEC tensors for some materials in Phonix. These issues led to BEC tensors that break the symmetry of the dynamical matrix, phonon eigenvector, and scattering process which should have followed the crystal's symmetry. The broken symmetry arose from a rotation-related bug in early version of \texttt{auto-kappa} which is already fixed. While such symmetry breaking behavior may have limited impact on the thermal properties, the chiral response studied in this work is sensitive to the symmetry. Therefore, we have recomputed the BEC by fixing the bug which now complies with the crystal symmetry.

Using the IFCs and the corrected BEC tensors, we then recomputed the mode-resolved phonon group velocities, $\mathbf{v}_{\lambda}$, and scattering times, $\tau_{\lambda}$, at a low temperature range from 1 K to 50 K which was not present in the Phonix database. The resulting group velocities, eigenvectors, and scattering times were subsequently used to evaluate the transport properties including $\kappa$ and $\alpha$.
\ifdefined\AlphaAppendixSelection
\section{Full list of chiral phonon materials}
\label{app:All_materials}
In Table~\ref{tab:transport-phaseref}, we summarize all the \SurveyCount{} noncentrosymmetric chiral phonon materials in our survey,
counted by distinct Materials Project identifiers (MPIDs).
Of these, \SurveyTypeTwoCount{} belong to type-II point groups and \SurveyTypeThreeCount{} to type-III point groups.
By phonon helicity anisotropy, \SurveySWave{} entries are classified as $s$-wave, \SurveyDWave{} as $d$-wave,
\SurveyGWave{} as $g$-wave, and \SurveyIWave{} as $i$-wave.

For each compound, the table lists the chemical formula, MPID, space group, and point group,
together with the electronic band gap from \textit{ab initio} calculations,
taken from Phonix~\cite{Phonix20260328,Ohnishi2026Phonix}
and the Materials Project~\cite{Jain2013MaterialsProject}.
The last two columns give the peak values of the phonon Edelstein coefficient $\alpha$
and the thermally induced magnetic susceptibility $\chi$, each evaluated in the bulk limit
and at $L_{\rm eff} = 1\,\mathrm{mm}$.
For each system size, the peak is defined as the maximum of $|\alpha_{ij}|$ or $|\chi_{ij}|$
over all tensor components and over temperatures from 1 to 50~K.
For each nonzero peak, the corresponding temperature is given in parentheses.

\fi
\ifdefined\AlphaAppendixSelection
\section{High-quality chiral phonon materials}
\label{app:high_quality_materials}

Table~\ref{tab:ideal-transport} and Figs.~\ref{fig:response-mp-676110}--\ref{fig:ideal-chi-mp-757613} present \IdealAlphaCount{} distinct chiral phonon materials that we recommend for experimental studies of the phonon Edelstein effect. These materials satisfy $\alpha_{\max}(L_{\mathrm{eff}} = 1\,\mathrm{mm}) > \StrongAlphaThreshold{}\,\mathrm{J\,s\,m^{-2}\,K^{-1}}$, where $\alpha_{\max}(L_{\mathrm{eff}}) = \max_{T,i,j} |\alpha_{ij}(T; L_{\mathrm{eff}})|$ is the maximum over all tensor components and over the calculated temperature grid from 1 to 50~K.

The \IdealAlphaCount{} materials span \IdealAlphaSpaceGroups{} space groups and \IdealAlphaPointGroups{} point groups. Of these materials, \IdealAlphaTypeTwoCount{} (\IdealAlphaTypeTwoPercent{}\%) belong to type-II point groups and \IdealAlphaTypeThreeCount{} (\IdealAlphaTypeThreePercent{}\%) to type-III point groups. The type-III subset contains \IdealAlphaDWave{} $d$-wave, \IdealAlphaGWave{} $g$-wave, and \IdealAlphaIWave{} $i$-wave cases. The most common point groups are $D_{2d}$ ($\bar{4}2m$), $C_{2v}$ ($mm2$), $C_6$ ($6$), and $C_{6v}$ ($6mm$), with \IdealAlphaDtwodCount{} (\IdealAlphaDtwodPercent{}\%), \IdealAlphaCtwovCount{} (\IdealAlphaCtwovPercent{}\%), \IdealAlphaCsixCount{} (\IdealAlphaCsixPercent{}\%), and \IdealAlphaCsixvCount{} (\IdealAlphaCsixvPercent{}\%) materials, respectively.

For each material, Table~\ref{tab:ideal-transport} lists the chemical formula, MPID, space group, point group, electronic band gap, and helicity anisotropy. It also gives the peak values of $\alpha$ and, where available, $\chi$ in the bulk limit and at $L_{\mathrm{eff}} = 1\,\mathrm{mm}$. The figures show all nine signed components $\alpha_{ij}$ and the components of the lattice thermal conductivity in the bulk limit and at $L_{\mathrm{eff}} = 1\,\mathrm{mm}$ and $1\,\mu\mathrm{m}$.

\clearpage
\fi

\clearpage

\begingroup
\TransportTableSetup
\begin{longtable}[c]{|>{\fontsize{6pt}{7.2pt}\selectfont\raggedright\arraybackslash}m{16pt}|>{\fontsize{6pt}{7.2pt}\selectfont\raggedright\arraybackslash}m{68pt}|>{\fontsize{6pt}{7.2pt}\selectfont\raggedright\arraybackslash}m{33pt}|>{\fontsize{6pt}{7.2pt}\selectfont\raggedright\arraybackslash}m{44pt}|>{\fontsize{6pt}{7.2pt}\selectfont\raggedright\arraybackslash}m{39pt}|>{\fontsize{6pt}{7.2pt}\selectfont\raggedright\arraybackslash}m{21pt}|>{\fontsize{6pt}{7.2pt}\selectfont\centering\arraybackslash}m{16pt}|>{\fontsize{6pt}{7.2pt}\selectfont\centering\arraybackslash}m{69pt}|>{\fontsize{6pt}{7.2pt}\selectfont\centering\arraybackslash}m{69pt}|}
\caption{Chiral phonon materials of type-II and type-III point groups on \CPMDBHome. For each material entry, the table lists the chemical formula, identification number (ID), space group (SG), associated point group (PG), and electronic band gap (BG, in eV). The Ani. column indicates the anisotropy of the phonon helicity pattern in the presence of time-reversal symmetry (TRS). The last two columns give the peak values for bulk and 1 mm, with the corresponding temperatures in parentheses (K). The first row gives $\alpha_{\max}$ (in $\mathrm{J\,s\,m^{-2}\,K^{-1}}$) and the second gives $\chi_{\max}$ (in $\mathrm{A\,K^{-1}}$), both over 1--50~K. The $\chi$ results are provided only for the materials with Born effective charges.}\label{tab:transport-phaseref}\label{tab:alpha-phaseref}\label{tab:chi-phaseref}\\
\hline
\textbf{\#} & \textbf{Chem. form} & \textbf{ID} & \textbf{SG} &
\textbf{PG} & \textbf{BG} (eV) & \textbf{Ani.} &
\shortstack[c]{$\alpha_{\max}(\mathrm{bulk})(T_\alpha)$\\
  $[\mathrm{J\,s\,m^{-2}\,K^{-1}}]\;(\mathrm{K})$\\[-1pt]
  \rule{67pt}{\arrayrulewidth}\\[1pt]
  $\chi_{\max}(\mathrm{bulk})(T_\chi)$\\
  $[\mathrm{A\,K^{-1}}]\;(\mathrm{K})$} &
\shortstack[c]{$\alpha_{\max}(1\,\mathrm{mm})(T_\alpha)$\\
  $[\mathrm{J\,s\,m^{-2}\,K^{-1}}]\;(\mathrm{K})$\\[-1pt]
  \rule{67pt}{\arrayrulewidth}\\[1pt]
  $\chi_{\max}(1\,\mathrm{mm})(T_\chi)$\\
  $[\mathrm{A\,K^{-1}}]\;(\mathrm{K})$} \\
\hline
\endfirsthead
\hline
\textbf{\#} & \textbf{Chem. form} & \textbf{ID} & \textbf{SG} &
\textbf{PG} & \textbf{BG} (eV) & \textbf{Ani.} &
\shortstack[c]{$\alpha_{\max}(\mathrm{bulk})(T_\alpha)$\\
  $[\mathrm{J\,s\,m^{-2}\,K^{-1}}]\;(\mathrm{K})$\\[-1pt]
  \rule{67pt}{\arrayrulewidth}\\[1pt]
  $\chi_{\max}(\mathrm{bulk})(T_\chi)$\\
  $[\mathrm{A\,K^{-1}}]\;(\mathrm{K})$} &
\shortstack[c]{$\alpha_{\max}(1\,\mathrm{mm})(T_\alpha)$\\
  $[\mathrm{J\,s\,m^{-2}\,K^{-1}}]\;(\mathrm{K})$\\[-1pt]
  \rule{67pt}{\arrayrulewidth}\\[1pt]
  $\chi_{\max}(1\,\mathrm{mm})(T_\chi)$\\
  $[\mathrm{A\,K^{-1}}]\;(\mathrm{K})$} \\
\hline
\endhead
1 & \ch{Li$_{2}$Mo$_{3}$S$_{4}$} & \texttt{mp-675779} & 1 (\sgsymb{1}) & $C_1$ ($1$) & 1.430 & $s$ & \TransportStackedCell{69pt}{\CatalogPeak{8.688}{-16}{4}}{\CatalogPeak{3.511}{-9}{4}} & \TransportStackedCell{69pt}{\CatalogPeak{3.441}{-16}{5}}{\CatalogPeak{1.920}{-9}{4}} \\
\hline
2 & \ch{Tb$_{14}$(PbSe$_{8}$)$_{3}$} & \texttt{mp-676110} & 5 (\sgsymb{5}) & $C_2$ ($2$) & 1.730 & $s$ & \TransportStackedCell{69pt}{\CatalogPeak{1.301}{-13}{4}}{\CatalogPeak{2.867}{-9}{3}} & \TransportStackedCell{69pt}{\CatalogPeak{1.118}{-14}{5}}{\CatalogPeak{5.610}{-10}{6}} \\
\hline
3 & \ch{Na$_{5}$SbO$_{5}$} & \texttt{mp-759876} & 5 (\sgsymb{5}) & $C_2$ ($2$) & 1.790 & $s$ & \TransportStackedCell{69pt}{\CatalogPeak{1.713}{-13}{5}}{\CatalogPeak{3.018}{-9}{5}} & \TransportStackedCell{69pt}{\CatalogPeak{3.635}{-15}{14}}{\CatalogPeak{5.270}{-10}{9}} \\
\hline
4 & \ch{SrCa$_{3}$(BrN)$_{2}$} & \texttt{mp-1218377} & 6 (\sgsymb{6}) & $C_s$ ($\mathrm{m}$) & 2.140 & $d$ & \TransportStackedCell{69pt}{\CatalogPeak{2.743}{-15}{6}}{\CatalogPeak{1.067}{-9}{5}} & \TransportStackedCell{69pt}{\CatalogPeak{7.258}{-16}{8}}{\CatalogPeak{4.775}{-10}{10}} \\
\hline
5 & \ch{PrBrCl$_{2}$} & \texttt{mp-1219679} & 6 (\sgsymb{6}) & $C_s$ ($\mathrm{m}$) & 3.860 & $d$ & \TransportStackedCell{69pt}{\CatalogPeak{7.261}{-14}{2}}{\CatalogPeak{1.864}{-9}{3}} & \TransportStackedCell{69pt}{\CatalogPeak{1.157}{-14}{4}}{\CatalogPeak{7.876}{-10}{6}} \\
\hline
6 & \ch{NdBr$_{2}$Cl} & \texttt{mp-1220195} & 6 (\sgsymb{6}) & $C_s$ ($\mathrm{m}$) & 3.480 & $d$ & \TransportStackedCell{69pt}{\CatalogPeak{1.400}{-14}{3}}{\CatalogPeak{9.719}{-10}{4}} & \TransportStackedCell{69pt}{\CatalogPeak{4.905}{-15}{4}}{\CatalogPeak{5.048}{-10}{5}} \\
\hline
7 & \ch{Ag$_{3}$P$_{11}$} & \texttt{mp-27821} & 8 (\sgsymb{8}) & $C_s$ ($\mathrm{m}$) & 0.830 & $d$ & \TransportStackedCell{69pt}{\CatalogPeak{4.075}{-14}{6}}{\CatalogPeak{6.062}{-9}{7}} & \TransportStackedCell{69pt}{\CatalogPeak{3.416}{-15}{9}}{\CatalogPeak{1.344}{-9}{9}} \\
\hline
\end{longtable}
\endgroup

\begingroup
\TransportTableSetup
\begin{longtable}[c]{|>{\fontsize{6pt}{7.2pt}\selectfont\raggedright\arraybackslash}m{16pt}|>{\fontsize{6pt}{7.2pt}\selectfont\raggedright\arraybackslash}m{68pt}|>{\fontsize{6pt}{7.2pt}\selectfont\raggedright\arraybackslash}m{33pt}|>{\fontsize{6pt}{7.2pt}\selectfont\raggedright\arraybackslash}m{44pt}|>{\fontsize{6pt}{7.2pt}\selectfont\raggedright\arraybackslash}m{39pt}|>{\fontsize{6pt}{7.2pt}\selectfont\raggedright\arraybackslash}m{21pt}|>{\fontsize{6pt}{7.2pt}\selectfont\centering\arraybackslash}m{16pt}|>{\fontsize{6pt}{7.2pt}\selectfont\centering\arraybackslash}m{27pt}|>{\fontsize{6pt}{7.2pt}\selectfont\centering\arraybackslash}m{69pt}|>{\fontsize{6pt}{7.2pt}\selectfont\centering\arraybackslash}m{69pt}|}
\caption{The ideal chiral phonon materials on \CPMDBHome. For each material entry, the table lists the chemical formula, identification number (ID), space group (SG), associated point group (PG), and electronic band gap (BG, in eV). The Ani. column indicates the anisotropy of the phonon helicity pattern in the presence of time-reversal symmetry (TRS). The Fig. column links to the corresponding $\alpha$ figure on the first row and the $\chi$ figure on the second row. The last two columns give the peak values for bulk and 1 mm, with the corresponding temperatures in parentheses (K). The first row gives $\alpha_{\max}$ (in $\mathrm{J\,s\,m^{-2}\,K^{-1}}$) and the second gives $\chi_{\max}$ (in $\mathrm{A\,K^{-1}}$), both over 1--50~K. Materials are selected by $\alpha_{\max}>\StrongAlphaThreshold{}\,\mathrm{J\,s\,m^{-2}\,K^{-1}}$ at 1 mm. The $\chi$ results are shown for the selected materials with Born effective charges.}\label{tab:ideal-transport}\label{tab:ideal-alpha-threshold}\label{tab:ideal-chi-threshold}\\
\hline
\textbf{\#} & \textbf{Chem. form} & \textbf{ID} & \textbf{SG} &
\textbf{PG} & \textbf{BG} (eV) & \textbf{Ani.} & \textbf{Fig.} &
\shortstack[c]{$\alpha_{\max}(\mathrm{bulk})(T_\alpha)$\\
  $[\mathrm{J\,s\,m^{-2}\,K^{-1}}]\;(\mathrm{K})$\\[-1pt]
  \rule{67pt}{\arrayrulewidth}\\[1pt]
  $\chi_{\max}(\mathrm{bulk})(T_\chi)$\\
  $[\mathrm{A\,K^{-1}}]\;(\mathrm{K})$} &
\shortstack[c]{$\alpha_{\max}(1\,\mathrm{mm})(T_\alpha)$\\
  $[\mathrm{J\,s\,m^{-2}\,K^{-1}}]\;(\mathrm{K})$\\[-1pt]
  \rule{67pt}{\arrayrulewidth}\\[1pt]
  $\chi_{\max}(1\,\mathrm{mm})(T_\chi)$\\
  $[\mathrm{A\,K^{-1}}]\;(\mathrm{K})$} \\
\hline
\endfirsthead
\hline
\textbf{\#} & \textbf{Chem. form} & \textbf{ID} & \textbf{SG} &
\textbf{PG} & \textbf{BG} (eV) & \textbf{Ani.} & \textbf{Fig.} &
\shortstack[c]{$\alpha_{\max}(\mathrm{bulk})(T_\alpha)$\\
  $[\mathrm{J\,s\,m^{-2}\,K^{-1}}]\;(\mathrm{K})$\\[-1pt]
  \rule{67pt}{\arrayrulewidth}\\[1pt]
  $\chi_{\max}(\mathrm{bulk})(T_\chi)$\\
  $[\mathrm{A\,K^{-1}}]\;(\mathrm{K})$} &
\shortstack[c]{$\alpha_{\max}(1\,\mathrm{mm})(T_\alpha)$\\
  $[\mathrm{J\,s\,m^{-2}\,K^{-1}}]\;(\mathrm{K})$\\[-1pt]
  \rule{67pt}{\arrayrulewidth}\\[1pt]
  $\chi_{\max}(1\,\mathrm{mm})(T_\chi)$\\
  $[\mathrm{A\,K^{-1}}]\;(\mathrm{K})$} \\
\hline
\endhead
1 & \ch{Tb$_{14}$(PbSe$_{8}$)$_{3}$} & \texttt{mp-676110} & 5 (\sgsymb{5}) & $C_2$ ($2$) & 1.73 & $s$ & \TransportStackedCell{27pt}{\hyperref[fig:response-mp-676110]{Fig.~\ref*{fig:response-mp-676110}}}{\hyperref[fig:ideal-chi-mp-676110]{Fig.~\ref*{fig:ideal-chi-mp-676110}}} & \TransportStackedCell{69pt}{\CatalogPeak{1.301}{-13}{4}}{\CatalogPeak{2.867}{-9}{3}} & \TransportStackedCell{69pt}{\CatalogPeak{1.118}{-14}{5}}{\CatalogPeak{5.610}{-10}{6}} \\
\hline
2 & \ch{PrBrCl$_{2}$} & \texttt{mp-1219679} & 6 (\sgsymb{6}) & $C_s$ ($\mathrm{m}$) & 3.86 & $d$ & \TransportStackedCell{27pt}{\hyperref[fig:response-mp-1219679]{Fig.~\ref*{fig:response-mp-1219679}}}{\hyperref[fig:ideal-chi-mp-1219679]{Fig.~\ref*{fig:ideal-chi-mp-1219679}}} & \TransportStackedCell{69pt}{\CatalogPeak{7.261}{-14}{2}}{\CatalogPeak{1.864}{-9}{3}} & \TransportStackedCell{69pt}{\CatalogPeak{1.157}{-14}{4}}{\CatalogPeak{7.876}{-10}{6}} \\
\hline
3 & \ch{Cu$_{2}$SiS$_{3}$} & \texttt{mp-15895} & 9 (\sgsymb{9}) & $C_s$ ($\mathrm{m}$) & 1.22 & $d$ & \TransportStackedCell{27pt}{\hyperref[fig:response-mp-15895]{Fig.~\ref*{fig:response-mp-15895}}}{\hyperref[fig:ideal-chi-mp-15895]{Fig.~\ref*{fig:ideal-chi-mp-15895}}} & \TransportStackedCell{69pt}{\CatalogPeak{5.716}{-14}{7}}{\CatalogPeak{8.737}{-9}{7}} & \TransportStackedCell{69pt}{\CatalogPeak{1.344}{-14}{10}}{\CatalogPeak{9.727}{-10}{11}} \\
\hline
4 & \ch{BaS$_{3}$} & \texttt{mp-556296} & 18 (\sgsymb{18}) & $D_2$ ($222$) & 0.94 & $s$ & \TransportStackedCell{27pt}{\hyperref[fig:response-mp-556296]{Fig.~\ref*{fig:response-mp-556296}}}{\hyperref[fig:ideal-chi-mp-556296]{Fig.~\ref*{fig:ideal-chi-mp-556296}}} & \TransportStackedCell{69pt}{\CatalogPeak{7.004}{-14}{4}}{\CatalogPeak{1.233}{-8}{4}} & \TransportStackedCell{69pt}{\CatalogPeak{1.412}{-14}{5}}{\CatalogPeak{2.158}{-9}{6}} \\
\hline
\end{longtable}
\endgroup

\clearpage
\begingroup
\MaterialFigureSetup

\begin{figure}[!p]
  \centering
  \includegraphics[width=\linewidth]{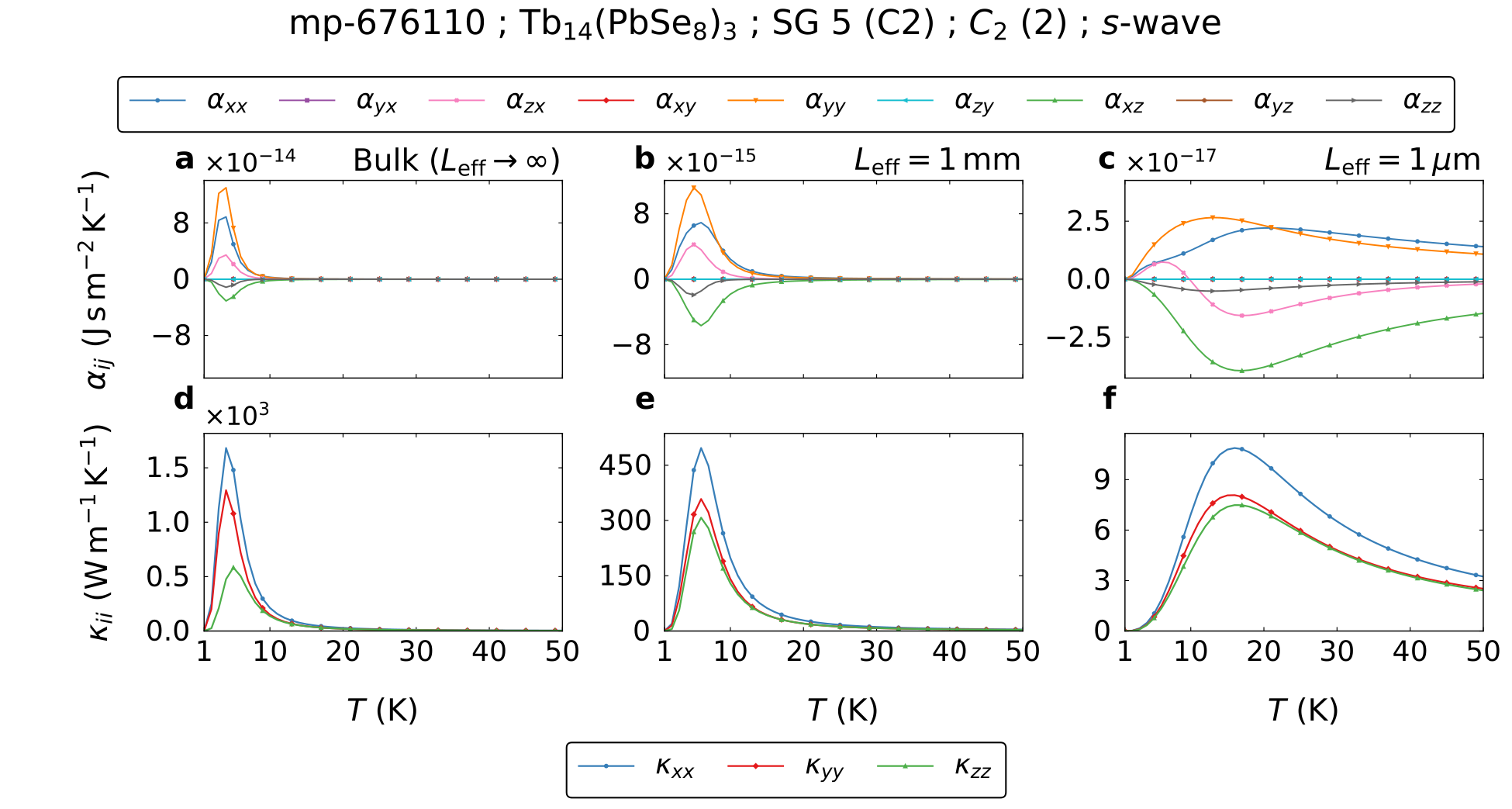}
  \caption{Temperature dependence of the phonon Edelstein susceptibility and lattice thermal conductivity of $\mathrm{Tb_{14}(PbSe_{8})_{3}}$ (\texttt{mp-676110}) in SG 5 (see Table~\ref{tab:ideal-transport}). (a)--(c) Signed components of the phonon Edelstein tensor $\alpha_{ij}$ for bulk, $L_{\rm eff} = 1$\,mm, and $L_{\rm eff} = 1$\,$\mu$m, respectively. (d)--(f) Diagonal lattice thermal conductivity components $\kappa_{xx}$, $\kappa_{yy}$, and $\kappa_{zz}$ for the same sizes. Colors and markers distinguish the tensor components.}
  \label{fig:response-mp-676110}
  \end{figure}

\begin{figure}[!p]
  \centering
  \includegraphics[width=\linewidth]{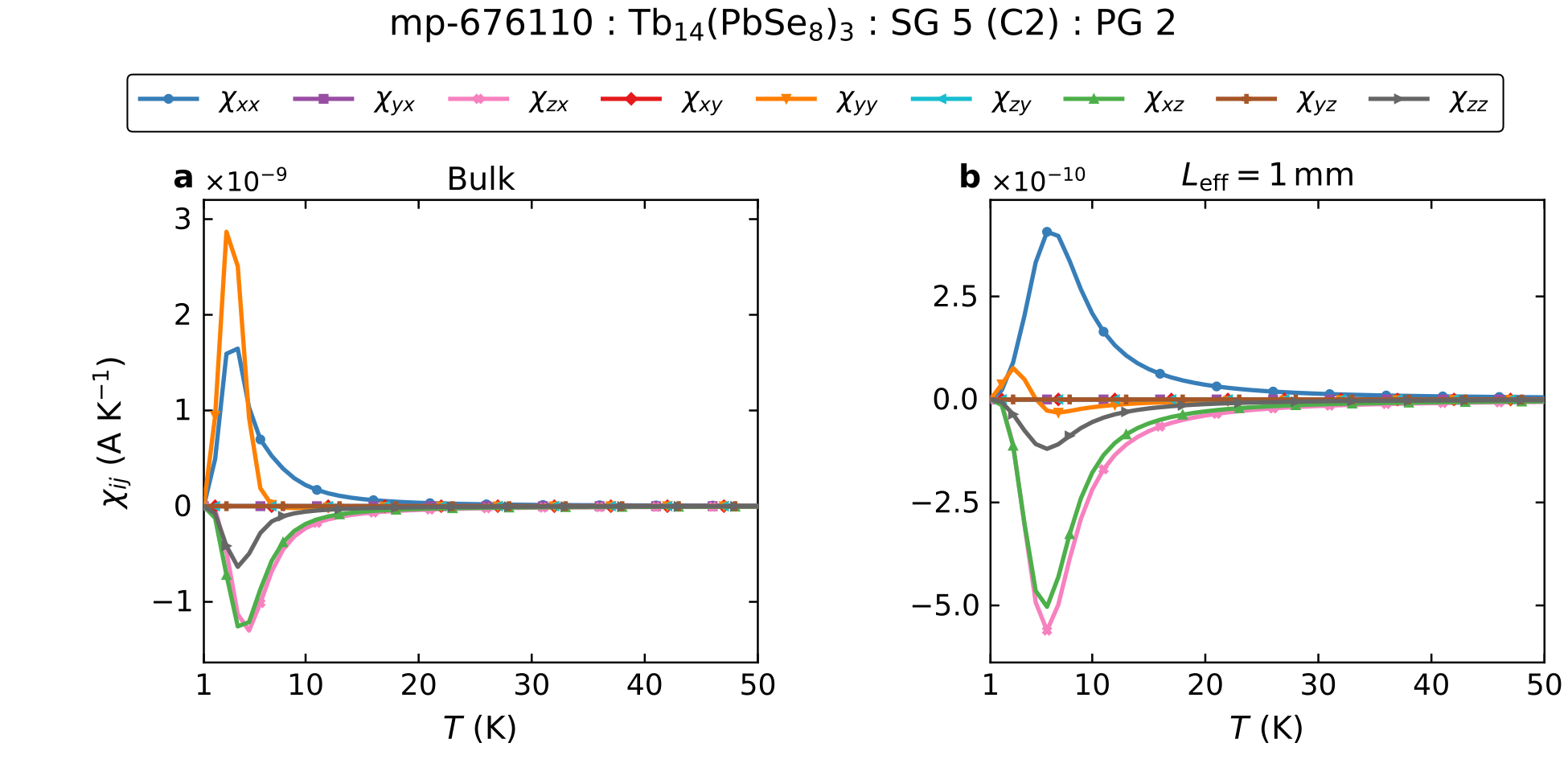}
  \caption{Temperature dependence of the phonon magnetic  susceptibility  of $\mathrm{Tb_{14}(PbSe_{8})_{3}}$ (\texttt{mp-676110}) in SG 5 (see Table~\ref{tab:ideal-transport}). The left and right panels show the nine signed components of $\chi_{ij}$ for bulk and $L_{\rm eff} = 1$\,mm, respectively. Colors and markers distinguish the tensor components.}
  \label{fig:ideal-chi-mp-676110}
  \end{figure}

\begin{figure}[!p]
  \centering
  \includegraphics[width=\linewidth]{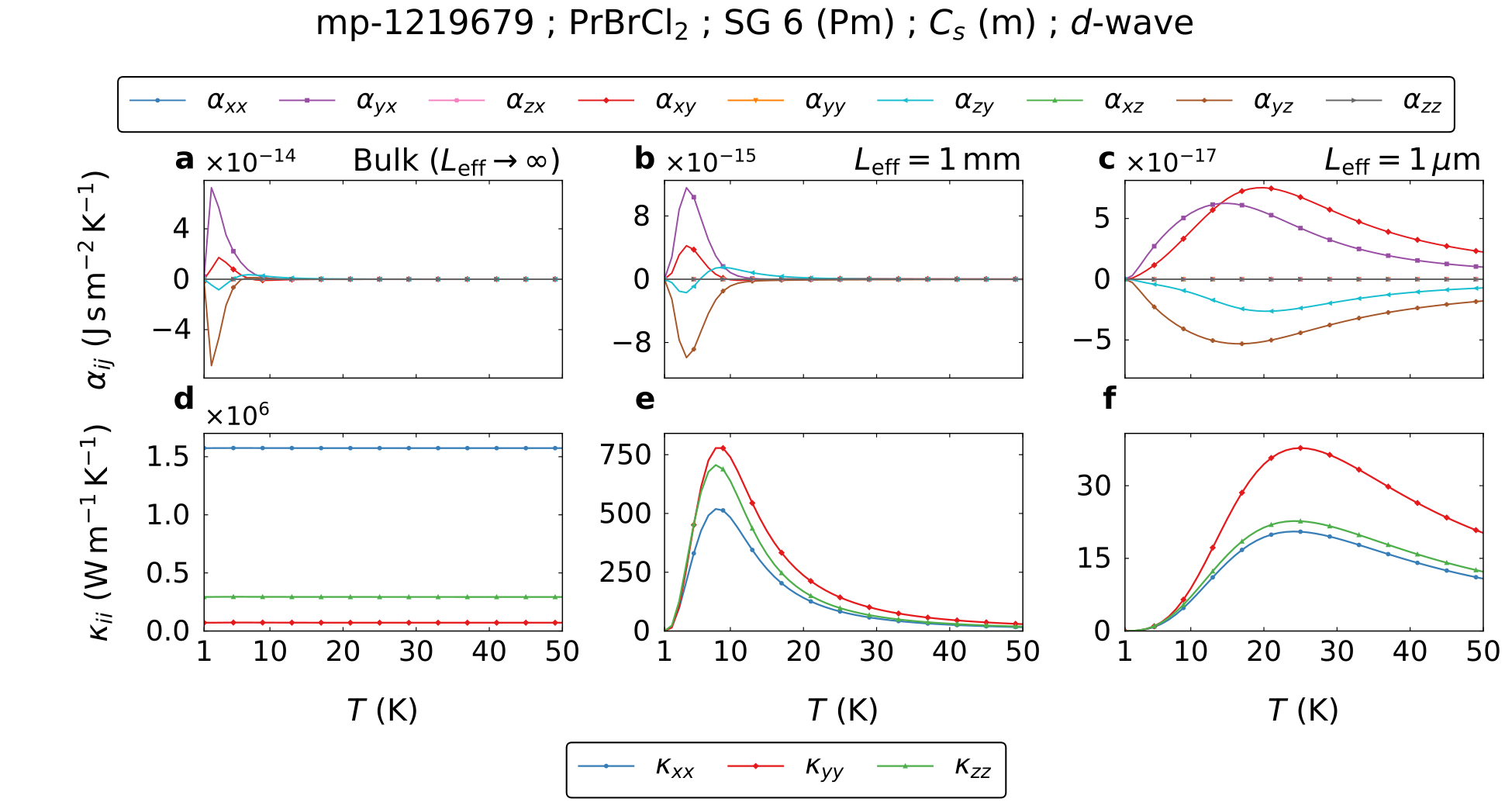}
  \caption{Temperature dependence of the phonon Edelstein susceptibility and lattice thermal conductivity of $\mathrm{PrBrCl_{2}}$ (\texttt{mp-1219679}) in SG 6 (see Table~\ref{tab:ideal-transport}). (a)--(c) Signed components of the phonon Edelstein tensor $\alpha_{ij}$ for bulk, $L_{\rm eff} = 1$\,mm, and $L_{\rm eff} = 1$\,$\mu$m, respectively. (d)--(f) Diagonal lattice thermal conductivity components $\kappa_{xx}$, $\kappa_{yy}$, and $\kappa_{zz}$ for the same sizes. Colors and markers distinguish the tensor components.}
  \label{fig:response-mp-1219679}
  \end{figure}

\begin{figure}[!p]
  \centering
  \includegraphics[width=\linewidth]{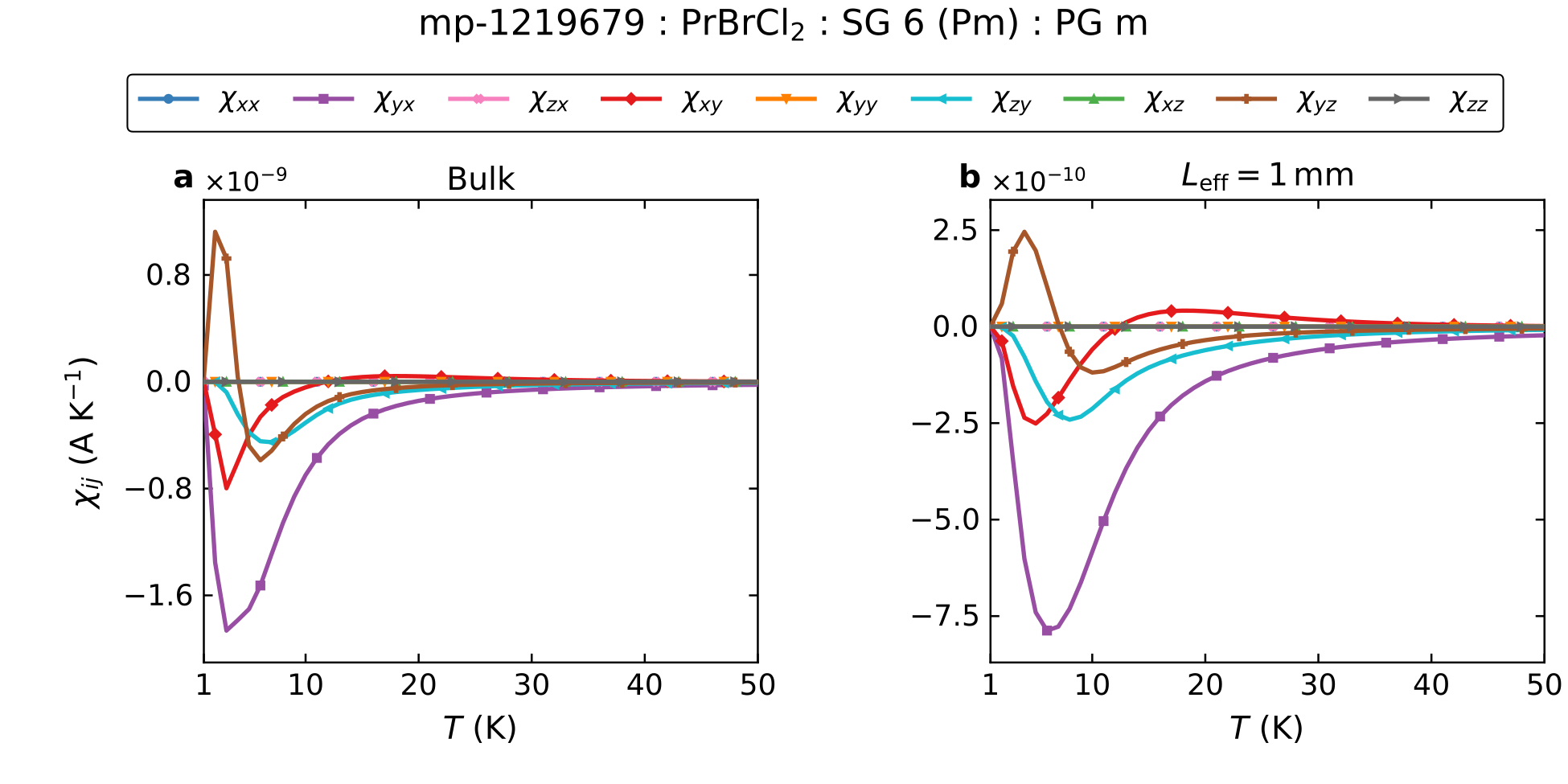}
  \caption{Temperature dependence of the phonon magnetic  susceptibility  of $\mathrm{PrBrCl_{2}}$ (\texttt{mp-1219679}) in SG 6 (see Table~\ref{tab:ideal-transport}). The left and right panels show the nine signed components of $\chi_{ij}$ for bulk and $L_{\rm eff} = 1$\,mm, respectively. Colors and markers distinguish the tensor components.}
  \label{fig:ideal-chi-mp-1219679}
  \end{figure}

\begin{figure}[!p]
  \centering
  \includegraphics[width=\linewidth]{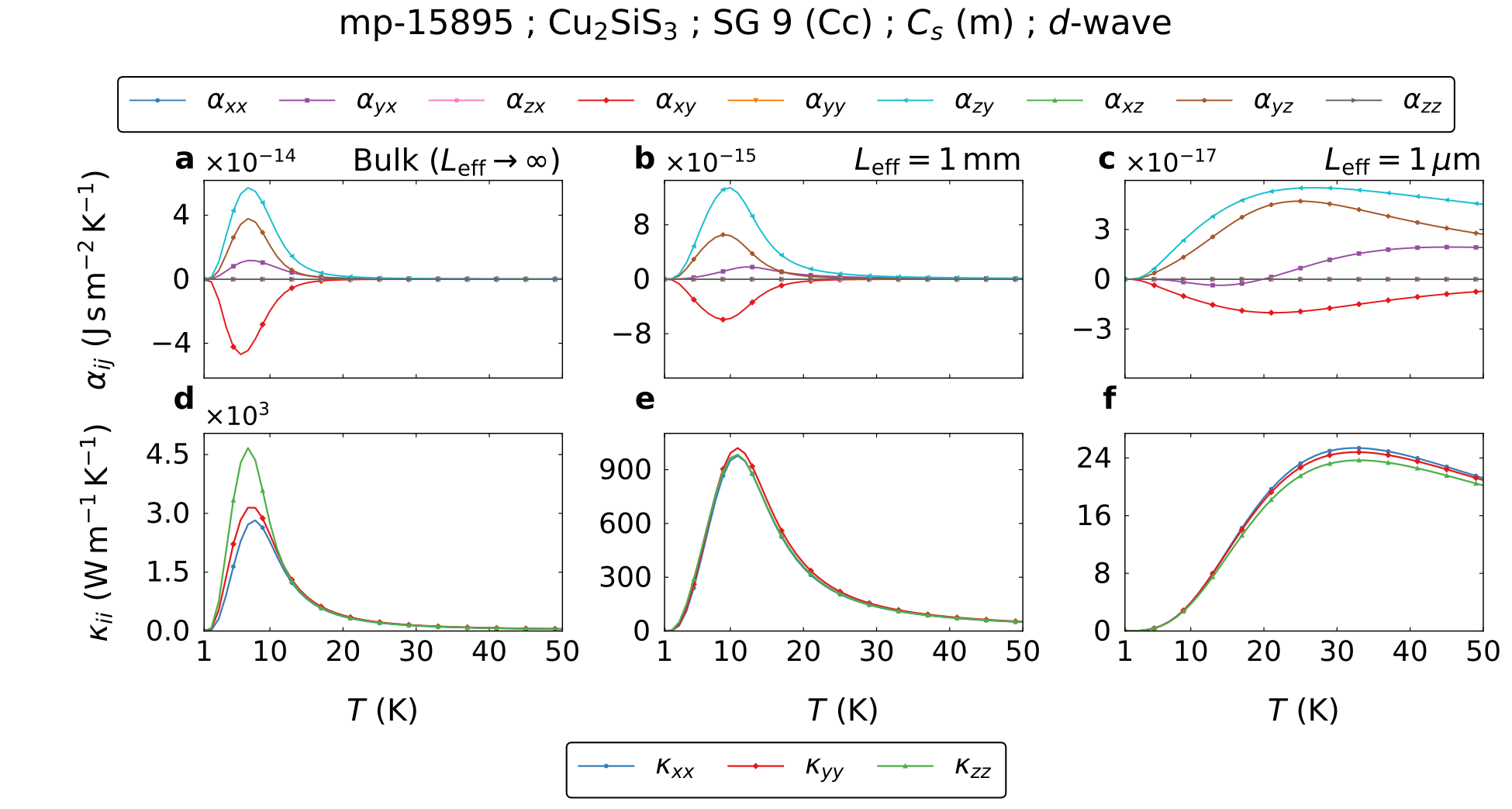}
  \caption{Temperature dependence of the phonon Edelstein susceptibility and lattice thermal conductivity of $\mathrm{Cu_{2}SiS_{3}}$ (\texttt{mp-15895}) in SG 9 (see Table~\ref{tab:ideal-transport}). (a)--(c) Signed components of the phonon Edelstein tensor $\alpha_{ij}$ for bulk, $L_{\rm eff} = 1$\,mm, and $L_{\rm eff} = 1$\,$\mu$m, respectively. (d)--(f) Diagonal lattice thermal conductivity components $\kappa_{xx}$, $\kappa_{yy}$, and $\kappa_{zz}$ for the same sizes. Colors and markers distinguish the tensor components.}
  \label{fig:response-mp-15895}
  \end{figure}

\begin{figure}[!p]
  \centering
  \includegraphics[width=\linewidth]{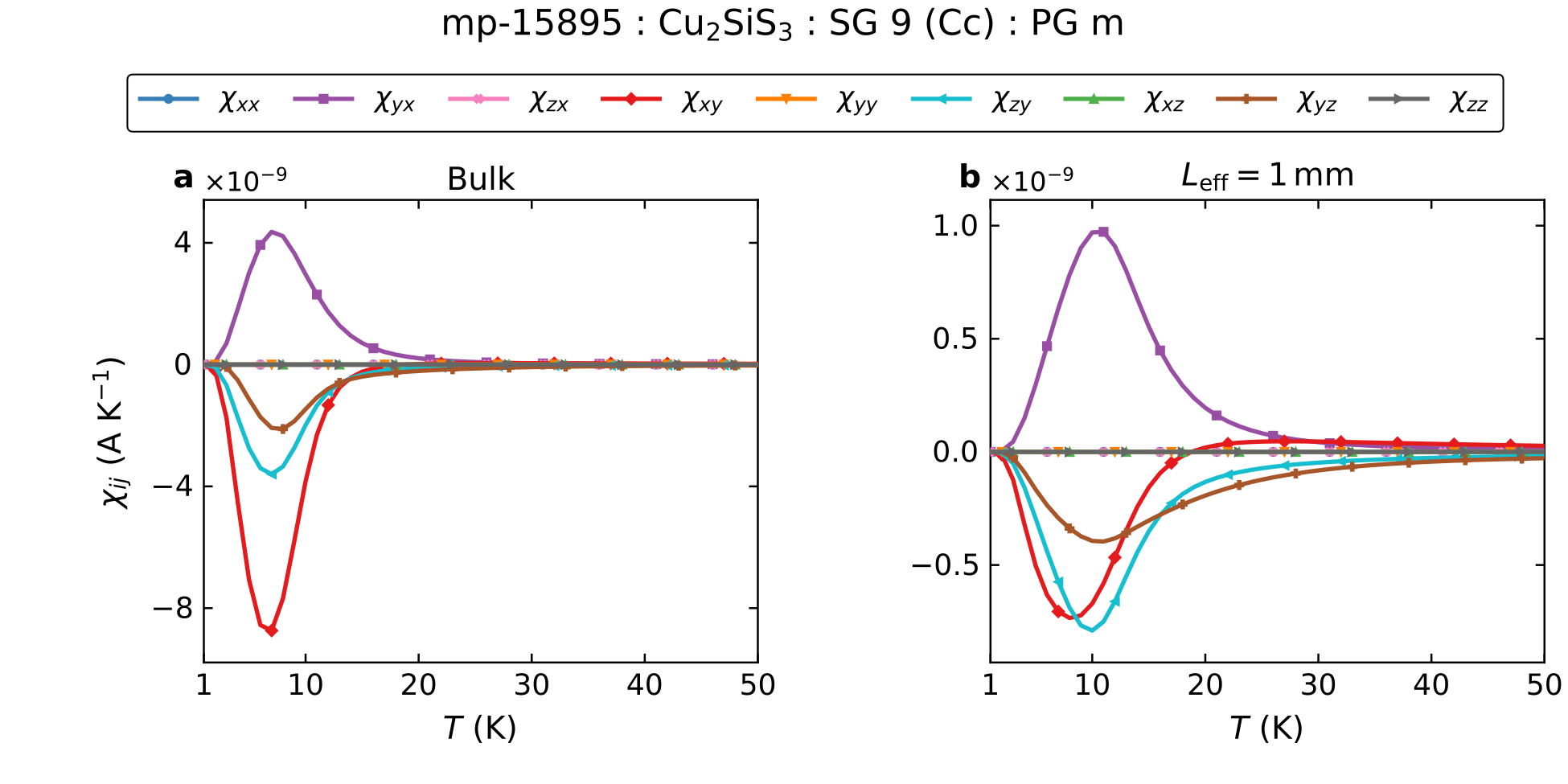}
  \caption{Temperature dependence of the phonon magnetic  susceptibility  of $\mathrm{Cu_{2}SiS_{3}}$ (\texttt{mp-15895}) in SG 9 (see Table~\ref{tab:ideal-transport}). The left and right panels show the nine signed components of $\chi_{ij}$ for bulk and $L_{\rm eff} = 1$\,mm, respectively. Colors and markers distinguish the tensor components.}
  \label{fig:ideal-chi-mp-15895}
  \end{figure}

\begin{figure}[!p]
  \centering
  \includegraphics[width=\linewidth]{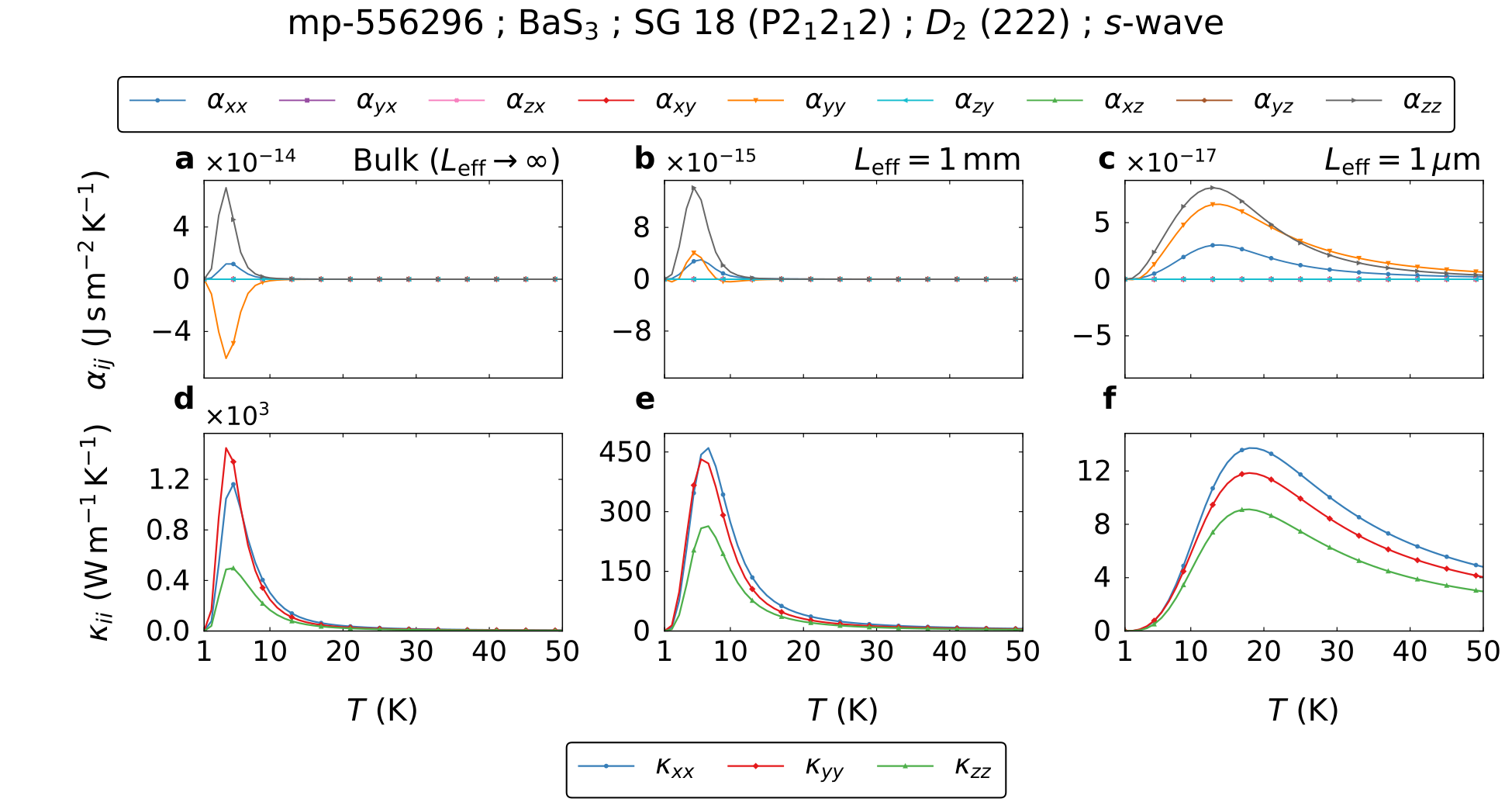}
  \caption{Temperature dependence of the phonon Edelstein susceptibility and lattice thermal conductivity of $\mathrm{BaS_{3}}$ (\texttt{mp-556296}) in SG 18 (see Table~\ref{tab:ideal-transport}). (a)--(c) Signed components of the phonon Edelstein tensor $\alpha_{ij}$ for bulk, $L_{\rm eff} = 1$\,mm, and $L_{\rm eff} = 1$\,$\mu$m, respectively. (d)--(f) Diagonal lattice thermal conductivity components $\kappa_{xx}$, $\kappa_{yy}$, and $\kappa_{zz}$ for the same sizes. Colors and markers distinguish the tensor components.}
  \label{fig:response-mp-556296}
  \end{figure}

\begin{figure}[!p]
  \centering
  \includegraphics[width=\linewidth]{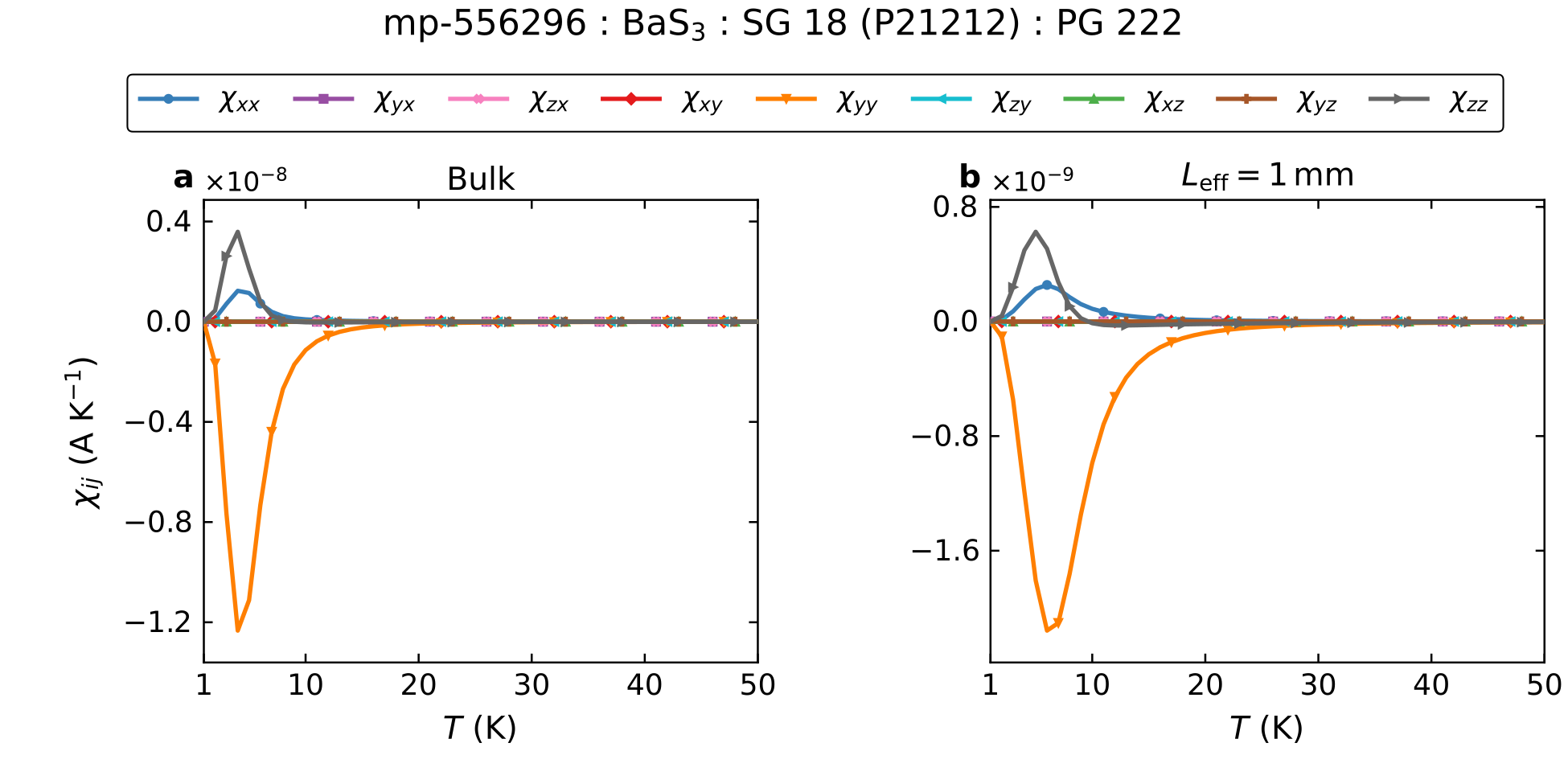}
  \caption{Temperature dependence of the phonon magnetic  susceptibility  of $\mathrm{BaS_{3}}$ (\texttt{mp-556296}) in SG 18 (see Table~\ref{tab:ideal-transport}). The left and right panels show the nine signed components of $\chi_{ij}$ for bulk and $L_{\rm eff} = 1$\,mm, respectively. Colors and markers distinguish the tensor components.}
  \label{fig:ideal-chi-mp-556296}
  \end{figure}

\begin{figure}[!p]
  \centering
  \includegraphics[width=\linewidth]{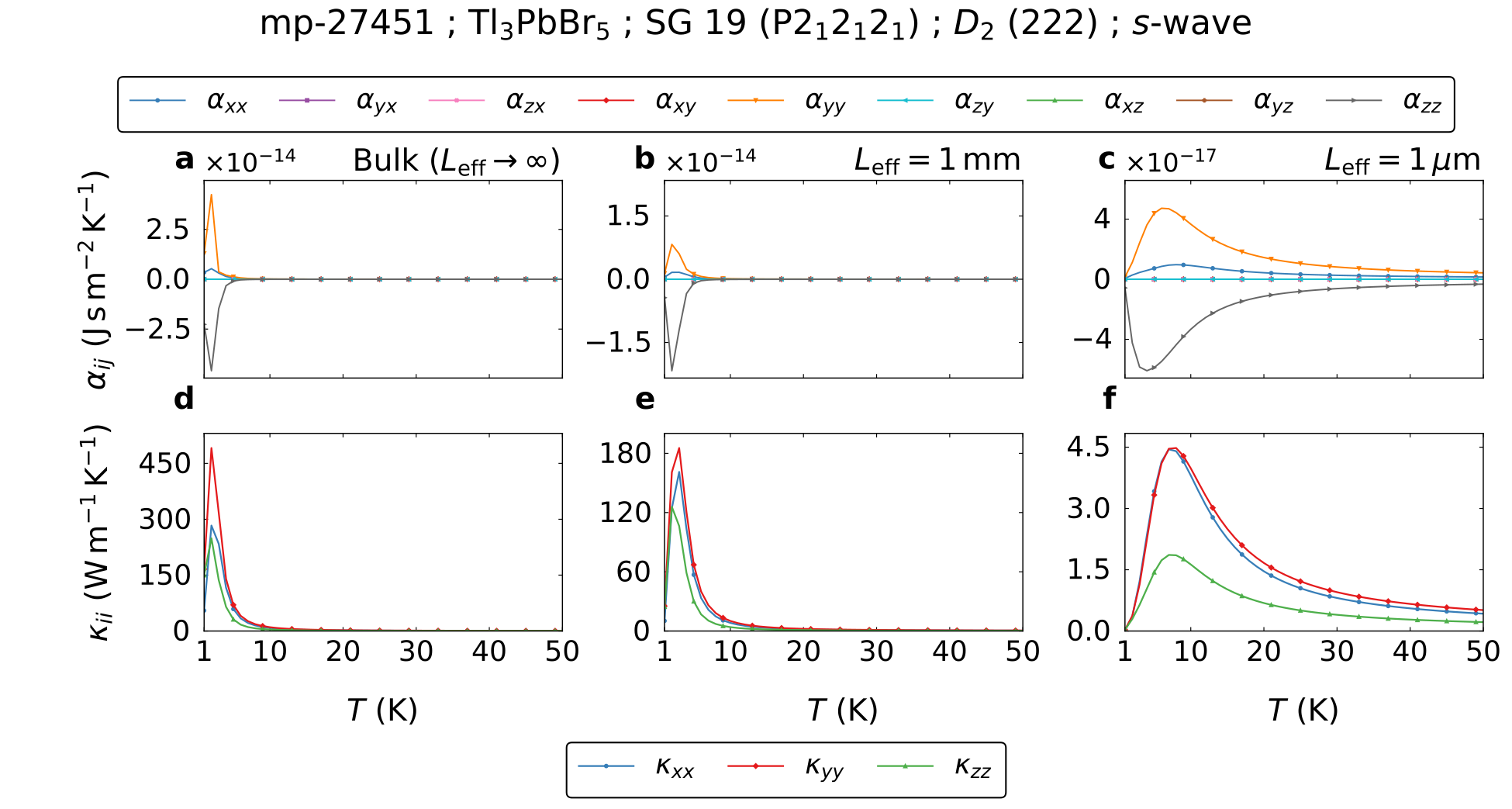}
  \caption{Temperature dependence of the phonon Edelstein susceptibility and lattice thermal conductivity of $\mathrm{Tl_{3}PbBr_{5}}$ (\texttt{mp-27451}) in SG 19 (see Table~\ref{tab:ideal-transport}). (a)--(c) Signed components of the phonon Edelstein tensor $\alpha_{ij}$ for bulk, $L_{\rm eff} = 1$\,mm, and $L_{\rm eff} = 1$\,$\mu$m, respectively. (d)--(f) Diagonal lattice thermal conductivity components $\kappa_{xx}$, $\kappa_{yy}$, and $\kappa_{zz}$ for the same sizes. Colors and markers distinguish the tensor components.}
  \label{fig:response-mp-27451}
  \end{figure}

\begin{figure}[!p]
  \centering
  \includegraphics[width=\linewidth]{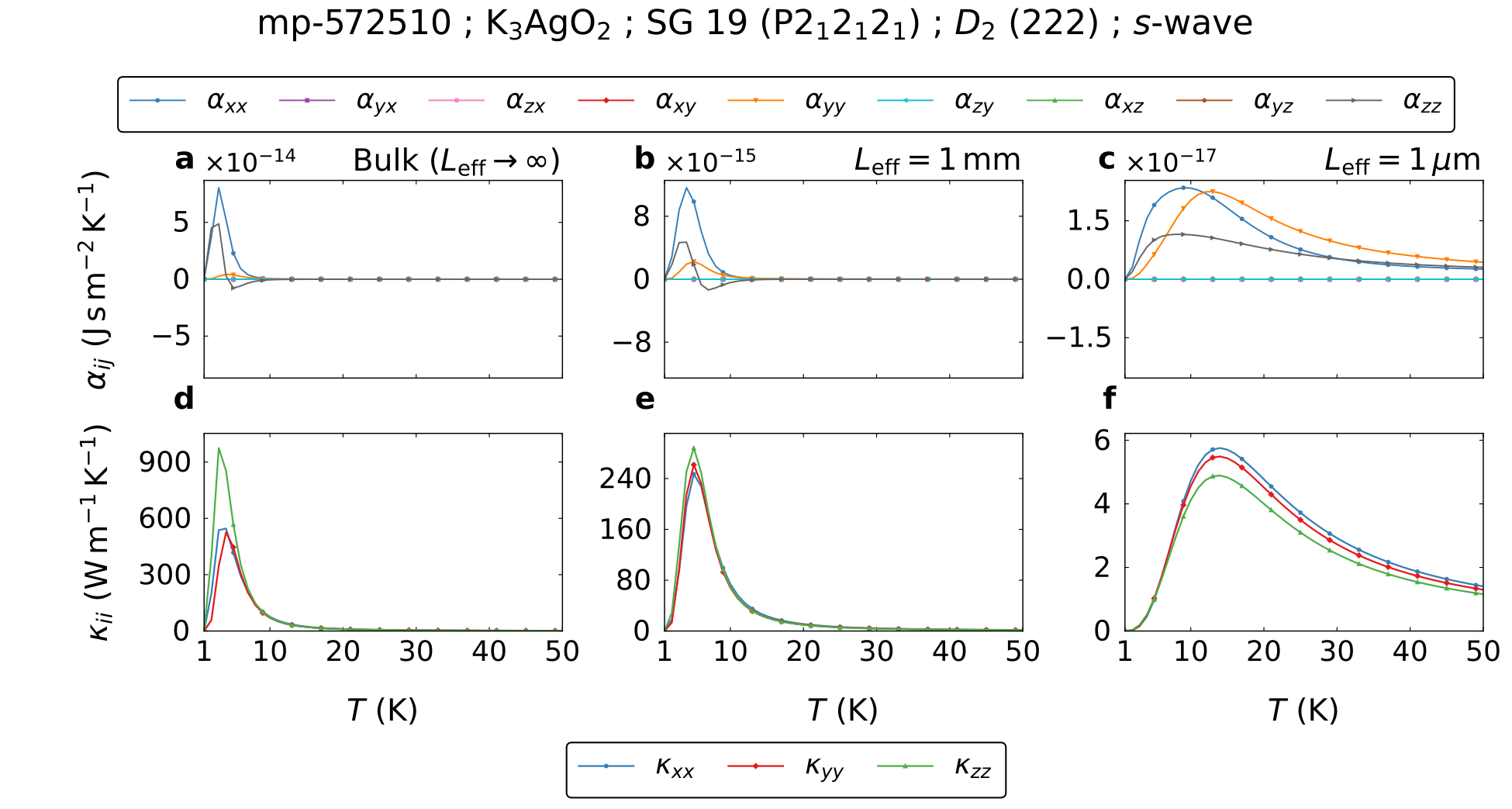}
  \caption{Temperature dependence of the phonon Edelstein susceptibility and lattice thermal conductivity of $\mathrm{K_{3}AgO_{2}}$ (\texttt{mp-572510}) in SG 19 (see Table~\ref{tab:ideal-transport}). (a)--(c) Signed components of the phonon Edelstein tensor $\alpha_{ij}$ for bulk, $L_{\rm eff} = 1$\,mm, and $L_{\rm eff} = 1$\,$\mu$m, respectively. (d)--(f) Diagonal lattice thermal conductivity components $\kappa_{xx}$, $\kappa_{yy}$, and $\kappa_{zz}$ for the same sizes. Colors and markers distinguish the tensor components.}
  \label{fig:response-mp-572510}
  \end{figure}

\begin{figure}[!p]
  \centering
  \includegraphics[width=\linewidth]{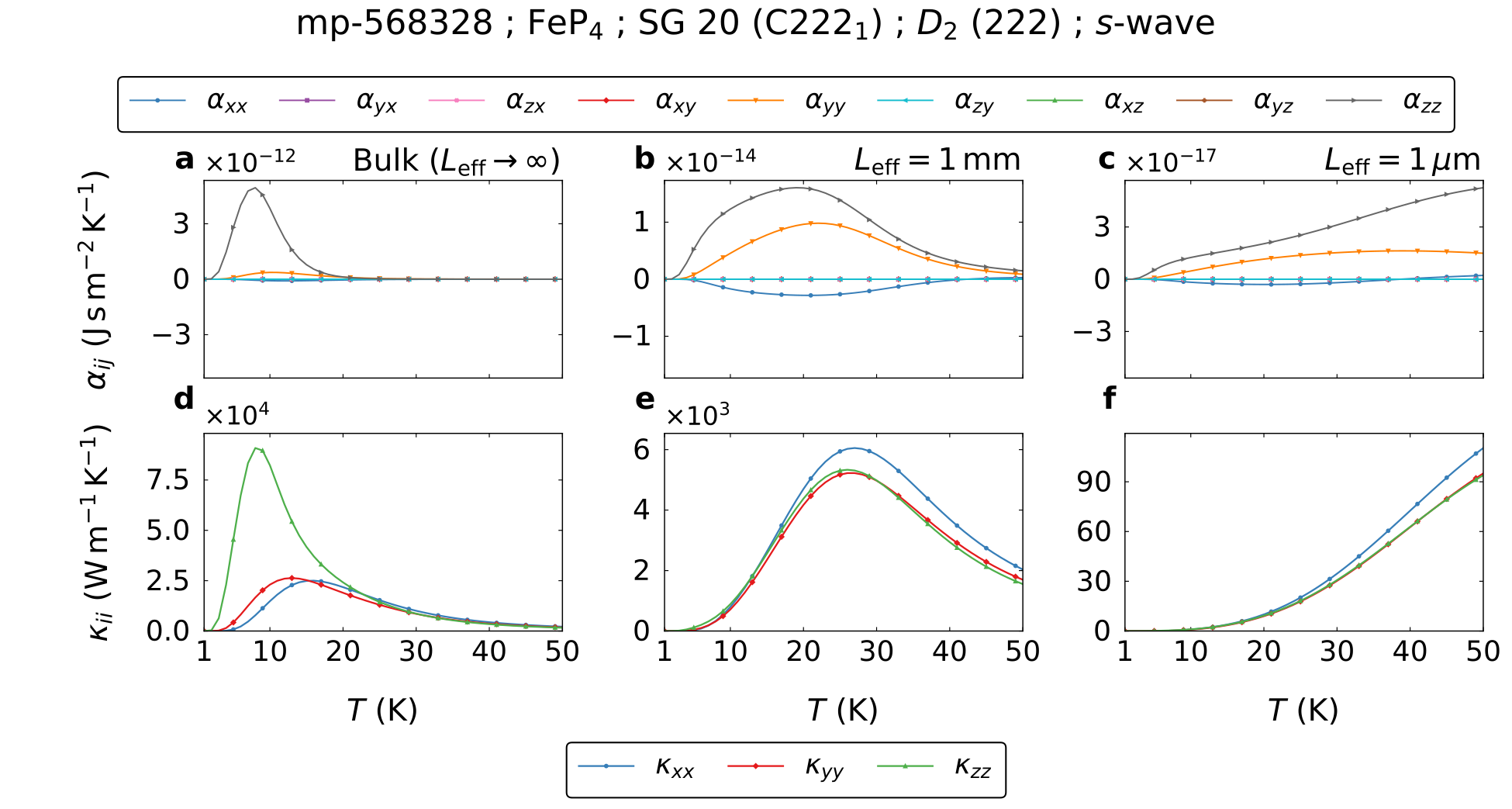}
  \caption{Temperature dependence of the phonon Edelstein susceptibility and lattice thermal conductivity of $\mathrm{FeP_{4}}$ (\texttt{mp-568328}) in SG 20 (see Table~\ref{tab:ideal-transport}). (a)--(c) Signed components of the phonon Edelstein tensor $\alpha_{ij}$ for bulk, $L_{\rm eff} = 1$\,mm, and $L_{\rm eff} = 1$\,$\mu$m, respectively. (d)--(f) Diagonal lattice thermal conductivity components $\kappa_{xx}$, $\kappa_{yy}$, and $\kappa_{zz}$ for the same sizes. Colors and markers distinguish the tensor components.}
  \label{fig:response-mp-568328}
  \end{figure}

\begin{figure}[!p]
  \centering
  \includegraphics[width=\linewidth]{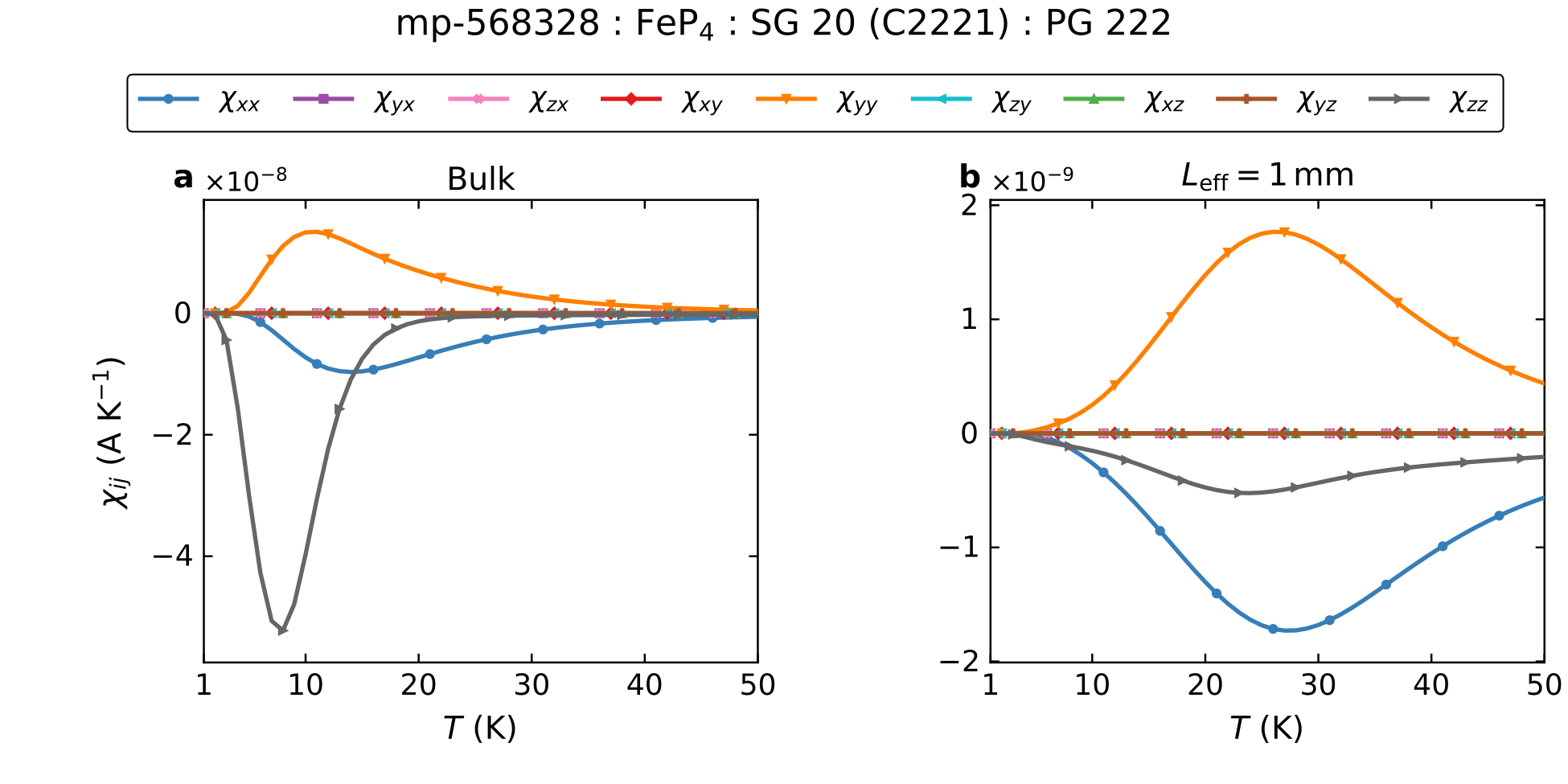}
  \caption{Temperature dependence of the phonon magnetic  susceptibility  of $\mathrm{FeP_{4}}$ (\texttt{mp-568328}) in SG 20 (see Table~\ref{tab:ideal-transport}). The left and right panels show the nine signed components of $\chi_{ij}$ for bulk and $L_{\rm eff} = 1$\,mm, respectively. Colors and markers distinguish the tensor components.}
  \label{fig:ideal-chi-mp-568328}
  \end{figure}

\begin{figure}[!p]
  \centering
  \includegraphics[width=\linewidth]{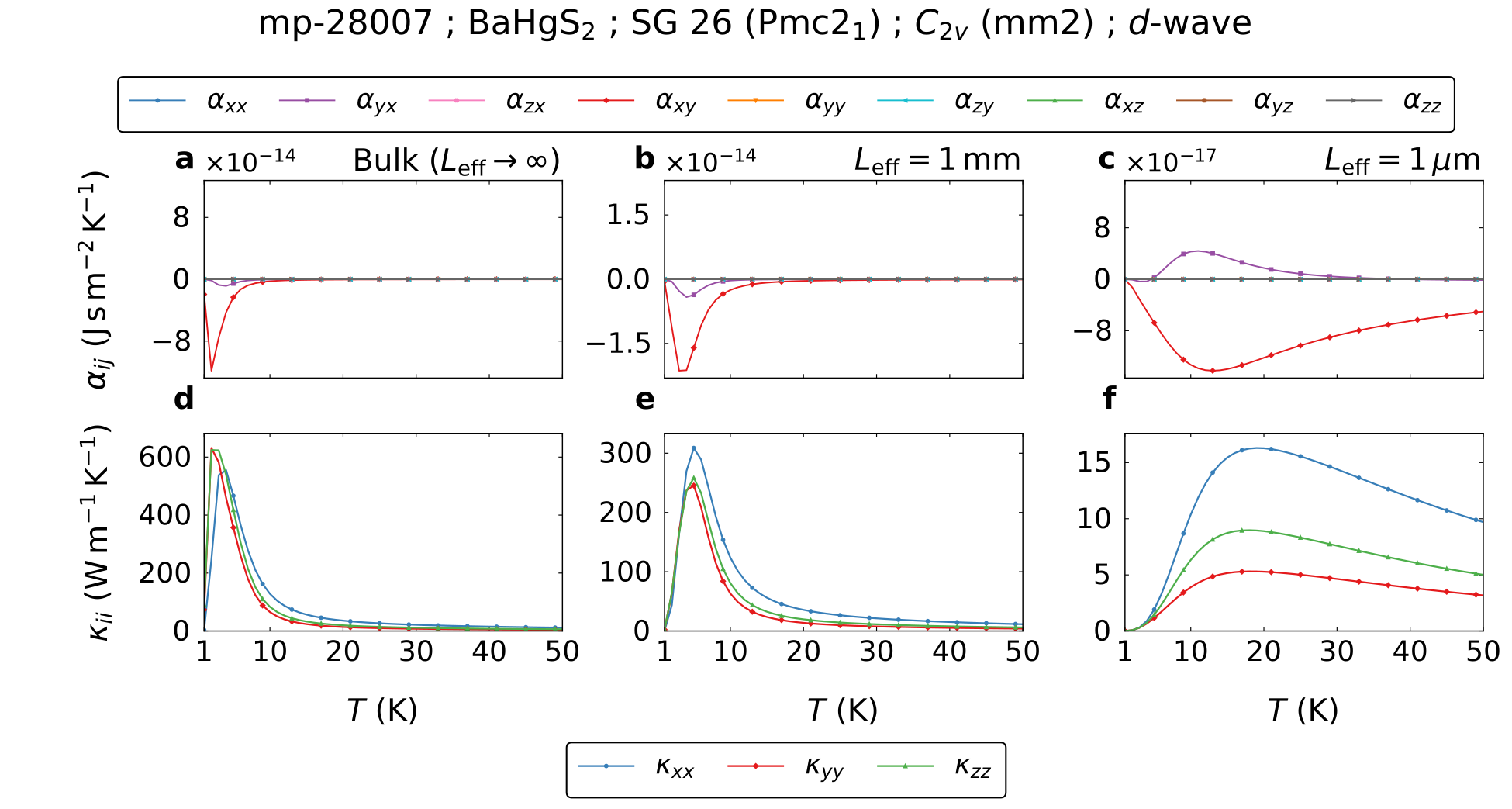}
  \caption{Temperature dependence of the phonon Edelstein susceptibility and lattice thermal conductivity of $\mathrm{BaHgS_{2}}$ (\texttt{mp-28007}) in SG 26 (see Table~\ref{tab:ideal-transport}). (a)--(c) Signed components of the phonon Edelstein tensor $\alpha_{ij}$ for bulk, $L_{\rm eff} = 1$\,mm, and $L_{\rm eff} = 1$\,$\mu$m, respectively. (d)--(f) Diagonal lattice thermal conductivity components $\kappa_{xx}$, $\kappa_{yy}$, and $\kappa_{zz}$ for the same sizes. Colors and markers distinguish the tensor components.}
  \label{fig:response-mp-28007}
  \end{figure}

\begin{figure}[!p]
  \centering
  \includegraphics[width=\linewidth]{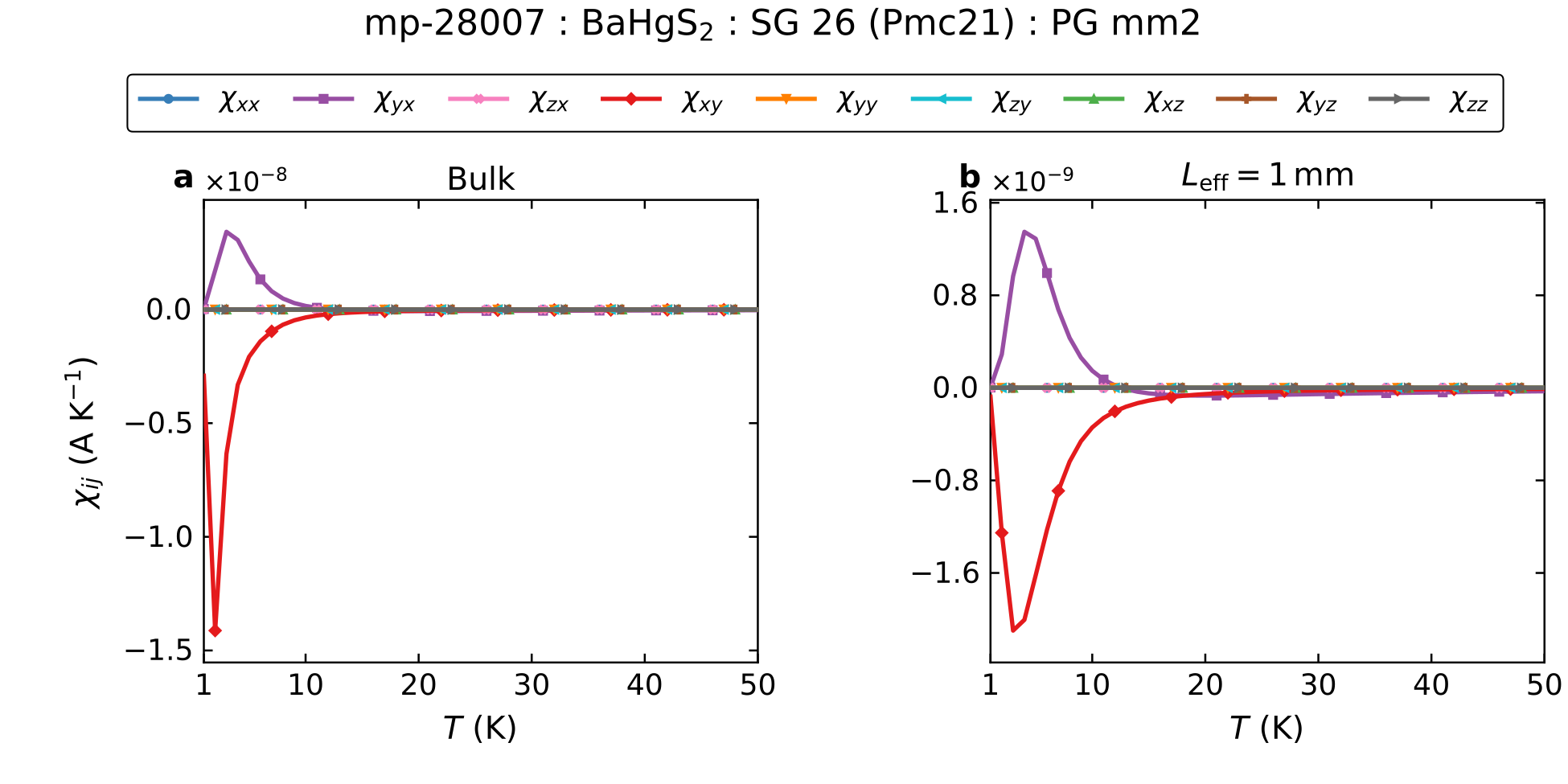}
  \caption{Temperature dependence of the phonon magnetic  susceptibility  of $\mathrm{BaHgS_{2}}$ (\texttt{mp-28007}) in SG 26 (see Table~\ref{tab:ideal-transport}). The left and right panels show the nine signed components of $\chi_{ij}$ for bulk and $L_{\rm eff} = 1$\,mm, respectively. Colors and markers distinguish the tensor components.}
  \label{fig:ideal-chi-mp-28007}
  \end{figure}

\begin{figure}[!p]
  \centering
  \includegraphics[width=\linewidth]{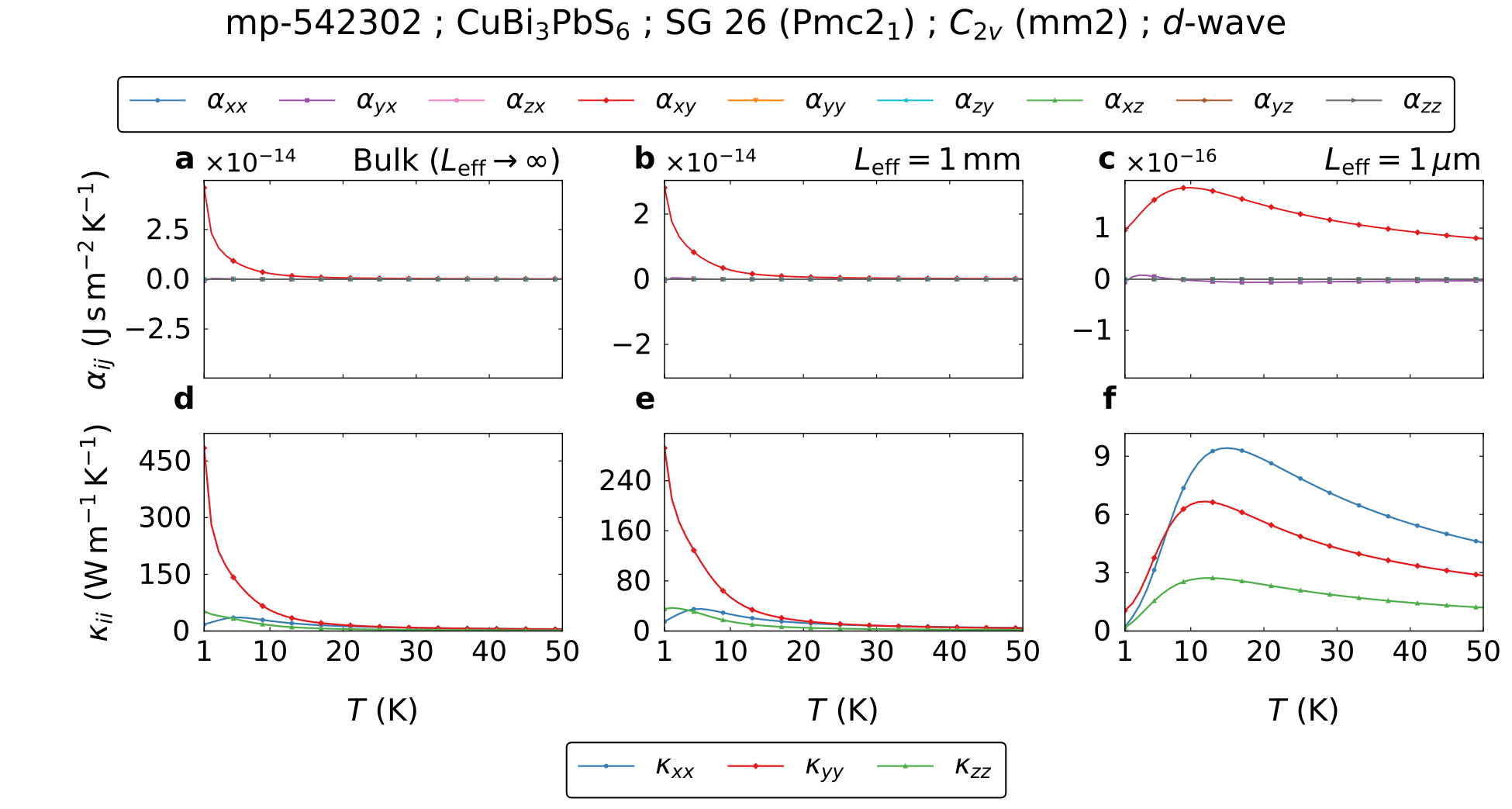}
  \caption{Temperature dependence of the phonon Edelstein susceptibility and lattice thermal conductivity of $\mathrm{CuBi_{3}PbS_{6}}$ (\texttt{mp-542302}) in SG 26 (see Table~\ref{tab:ideal-transport}). (a)--(c) Signed components of the phonon Edelstein tensor $\alpha_{ij}$ for bulk, $L_{\rm eff} = 1$\,mm, and $L_{\rm eff} = 1$\,$\mu$m, respectively. (d)--(f) Diagonal lattice thermal conductivity components $\kappa_{xx}$, $\kappa_{yy}$, and $\kappa_{zz}$ for the same sizes. Colors and markers distinguish the tensor components.}
  \label{fig:response-mp-542302}
  \end{figure}

\begin{figure}[!p]
  \centering
  \includegraphics[width=\linewidth]{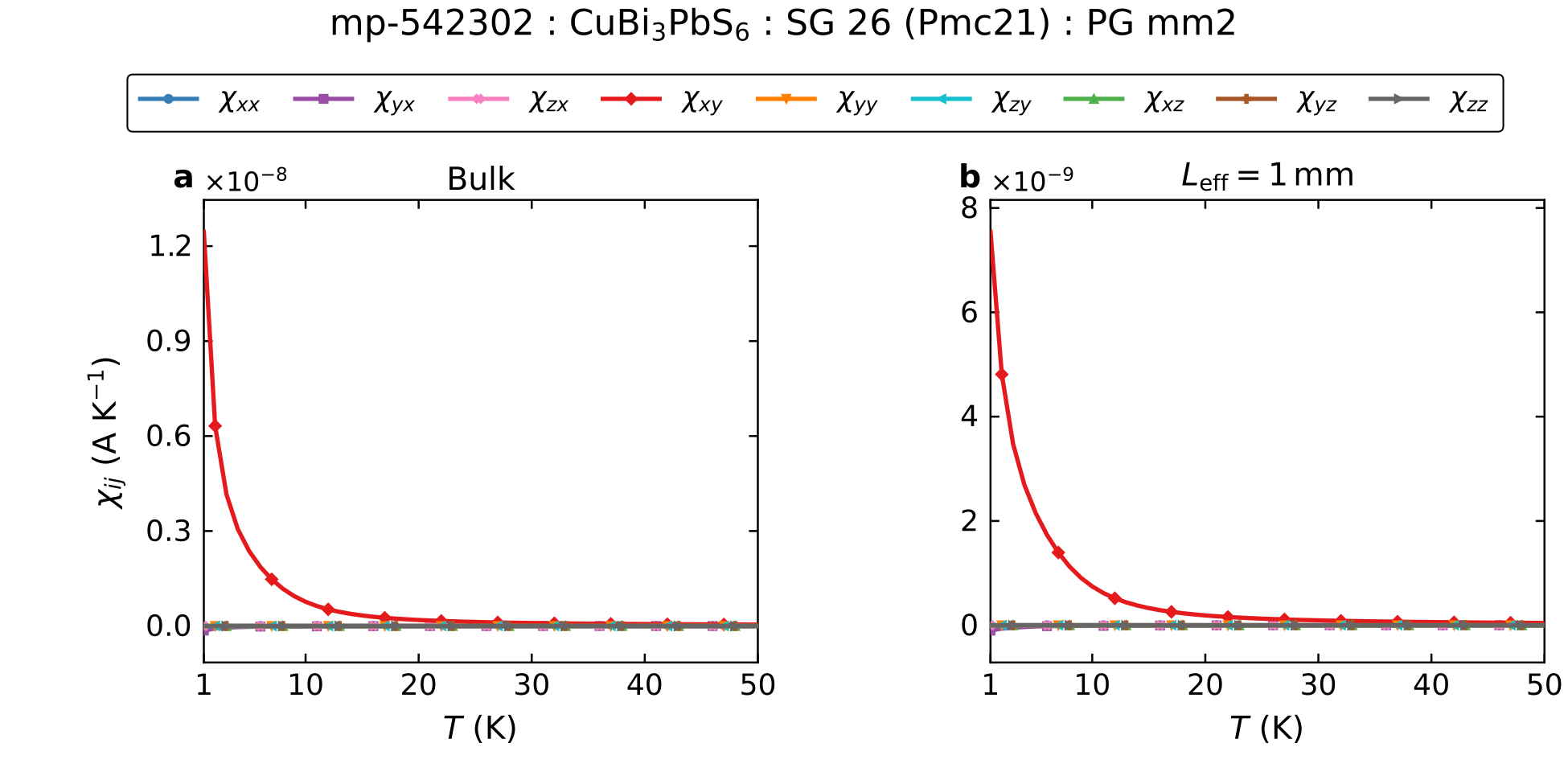}
  \caption{Temperature dependence of the phonon magnetic  susceptibility  of $\mathrm{CuBi_{3}PbS_{6}}$ (\texttt{mp-542302}) in SG 26 (see Table~\ref{tab:ideal-transport}). The left and right panels show the nine signed components of $\chi_{ij}$ for bulk and $L_{\rm eff} = 1$\,mm, respectively. Colors and markers distinguish the tensor components.}
  \label{fig:ideal-chi-mp-542302}
  \end{figure}

\begin{figure}[!p]
  \centering
  \includegraphics[width=\linewidth]{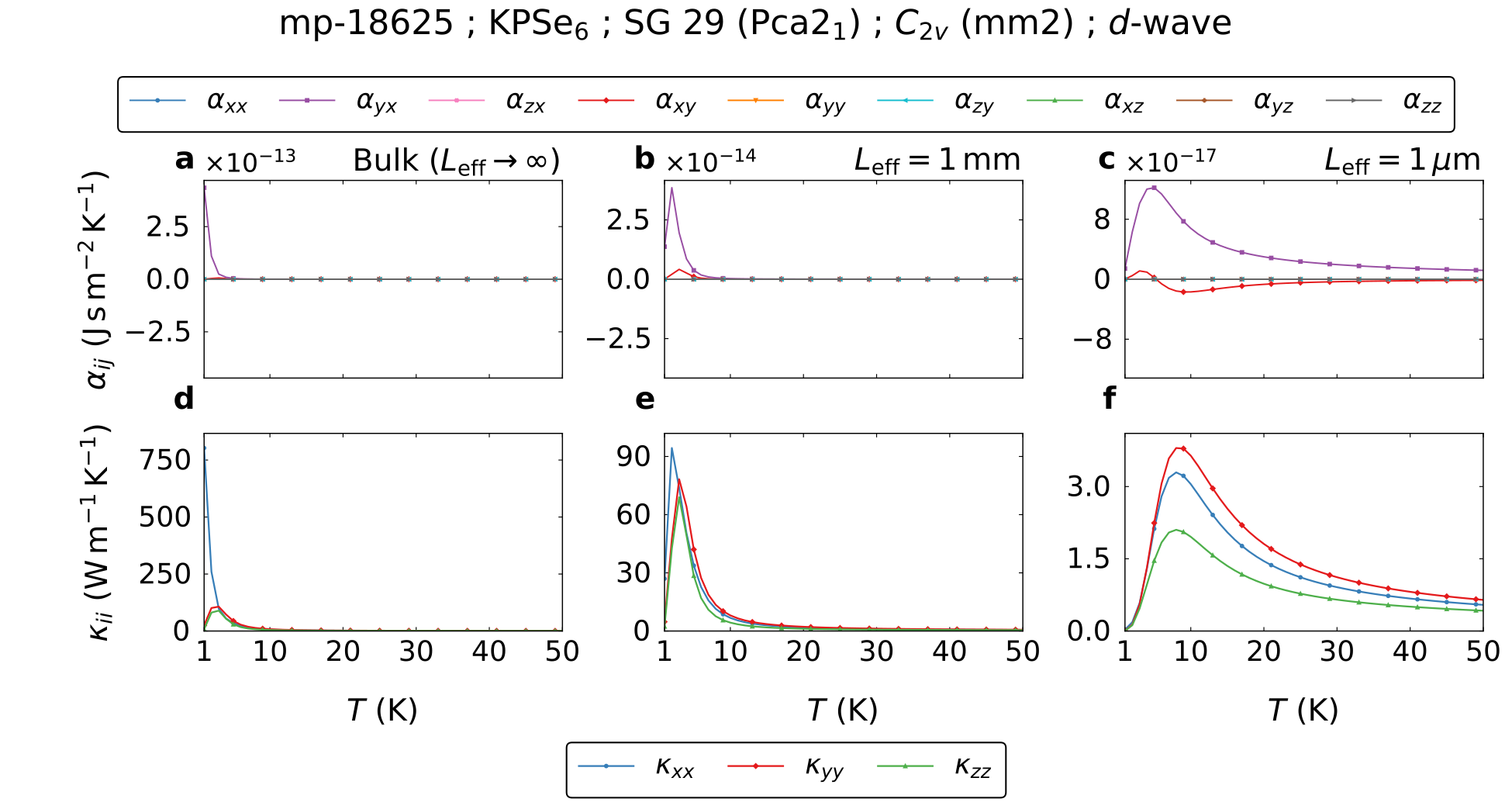}
  \caption{Temperature dependence of the phonon Edelstein susceptibility and lattice thermal conductivity of $\mathrm{KPSe_{6}}$ (\texttt{mp-18625}) in SG 29 (see Table~\ref{tab:ideal-transport}). (a)--(c) Signed components of the phonon Edelstein tensor $\alpha_{ij}$ for bulk, $L_{\rm eff} = 1$\,mm, and $L_{\rm eff} = 1$\,$\mu$m, respectively. (d)--(f) Diagonal lattice thermal conductivity components $\kappa_{xx}$, $\kappa_{yy}$, and $\kappa_{zz}$ for the same sizes. Colors and markers distinguish the tensor components.}
  \label{fig:response-mp-18625}
  \end{figure}

\begin{figure}[!p]
  \centering
  \includegraphics[width=\linewidth]{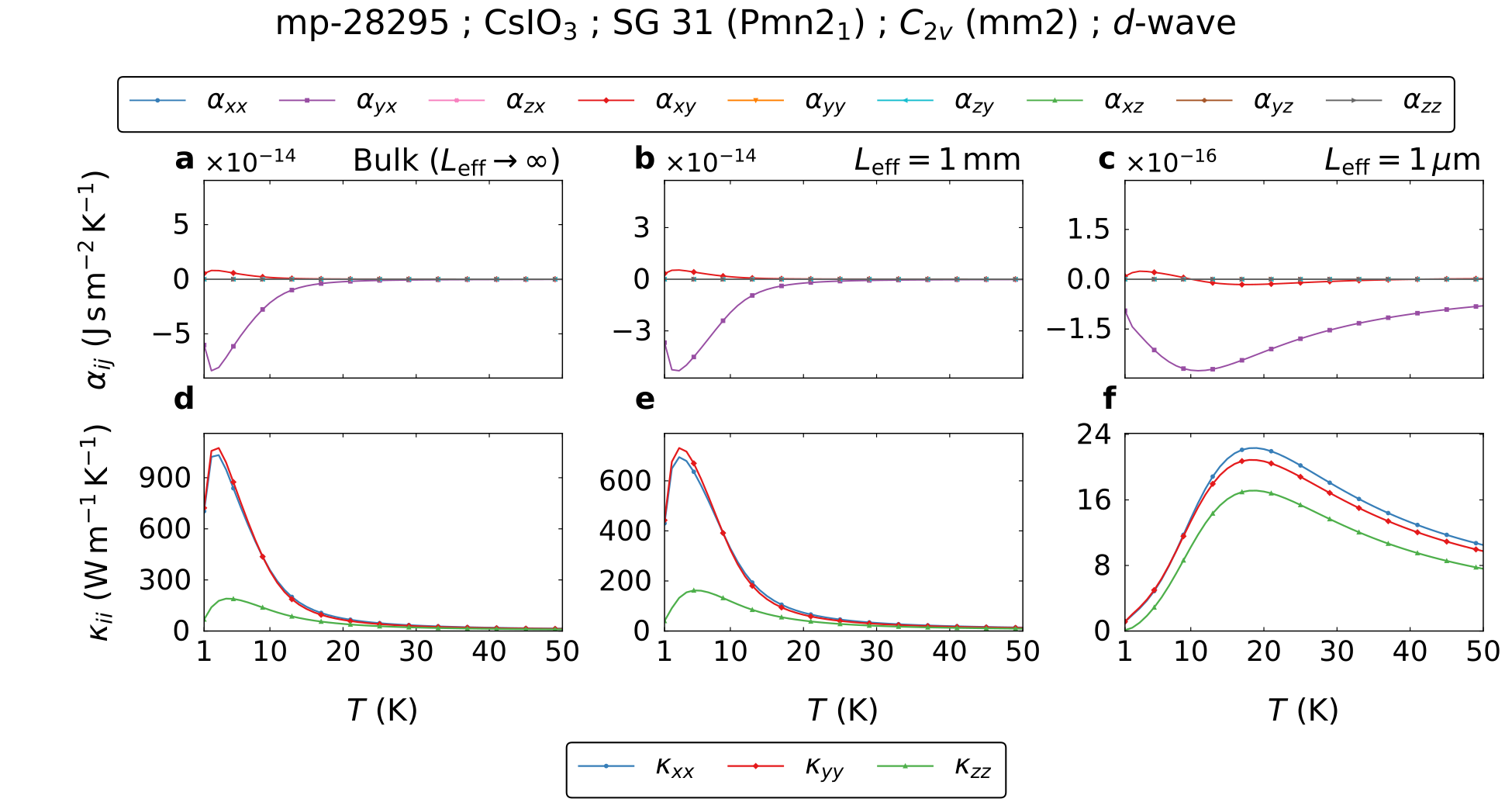}
  \caption{Temperature dependence of the phonon Edelstein susceptibility and lattice thermal conductivity of $\mathrm{CsIO_{3}}$ (\texttt{mp-28295}) in SG 31 (see Table~\ref{tab:ideal-transport}). (a)--(c) Signed components of the phonon Edelstein tensor $\alpha_{ij}$ for bulk, $L_{\rm eff} = 1$\,mm, and $L_{\rm eff} = 1$\,$\mu$m, respectively. (d)--(f) Diagonal lattice thermal conductivity components $\kappa_{xx}$, $\kappa_{yy}$, and $\kappa_{zz}$ for the same sizes. Colors and markers distinguish the tensor components.}
  \label{fig:response-mp-28295}
  \end{figure}

\begin{figure}[!p]
  \centering
  \includegraphics[width=\linewidth]{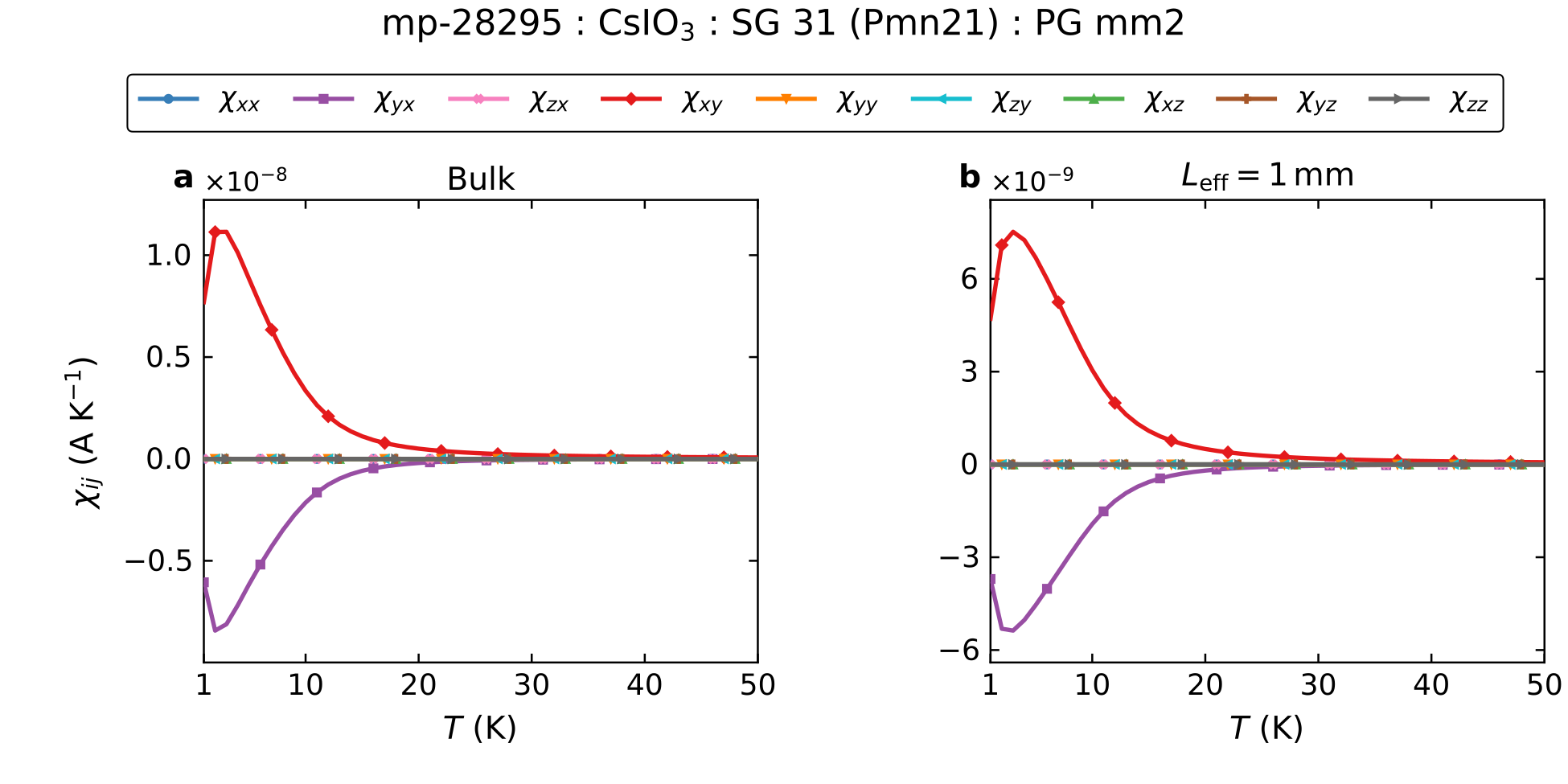}
  \caption{Temperature dependence of the phonon magnetic  susceptibility  of $\mathrm{CsIO_{3}}$ (\texttt{mp-28295}) in SG 31 (see Table~\ref{tab:ideal-transport}). The left and right panels show the nine signed components of $\chi_{ij}$ for bulk and $L_{\rm eff} = 1$\,mm, respectively. Colors and markers distinguish the tensor components.}
  \label{fig:ideal-chi-mp-28295}
  \end{figure}

\begin{figure}[!p]
  \centering
  \includegraphics[width=\linewidth]{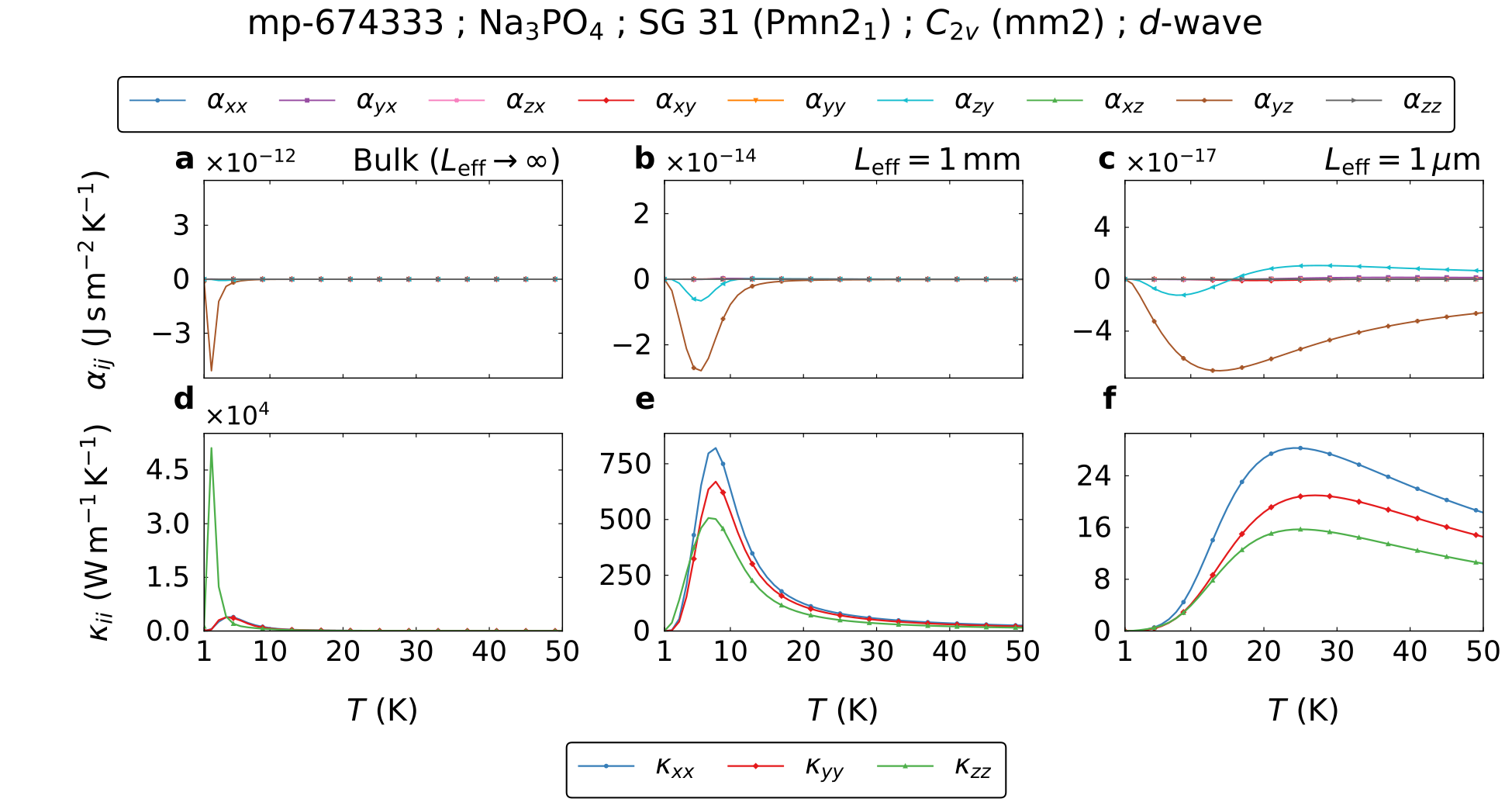}
  \caption{Temperature dependence of the phonon Edelstein susceptibility and lattice thermal conductivity of $\mathrm{Na_{3}PO_{4}}$ (\texttt{mp-674333}) in SG 31 (see Table~\ref{tab:ideal-transport}). (a)--(c) Signed components of the phonon Edelstein tensor $\alpha_{ij}$ for bulk, $L_{\rm eff} = 1$\,mm, and $L_{\rm eff} = 1$\,$\mu$m, respectively. (d)--(f) Diagonal lattice thermal conductivity components $\kappa_{xx}$, $\kappa_{yy}$, and $\kappa_{zz}$ for the same sizes. Colors and markers distinguish the tensor components.}
  \label{fig:response-mp-674333}
  \end{figure}

\begin{figure}[!p]
  \centering
  \includegraphics[width=\linewidth]{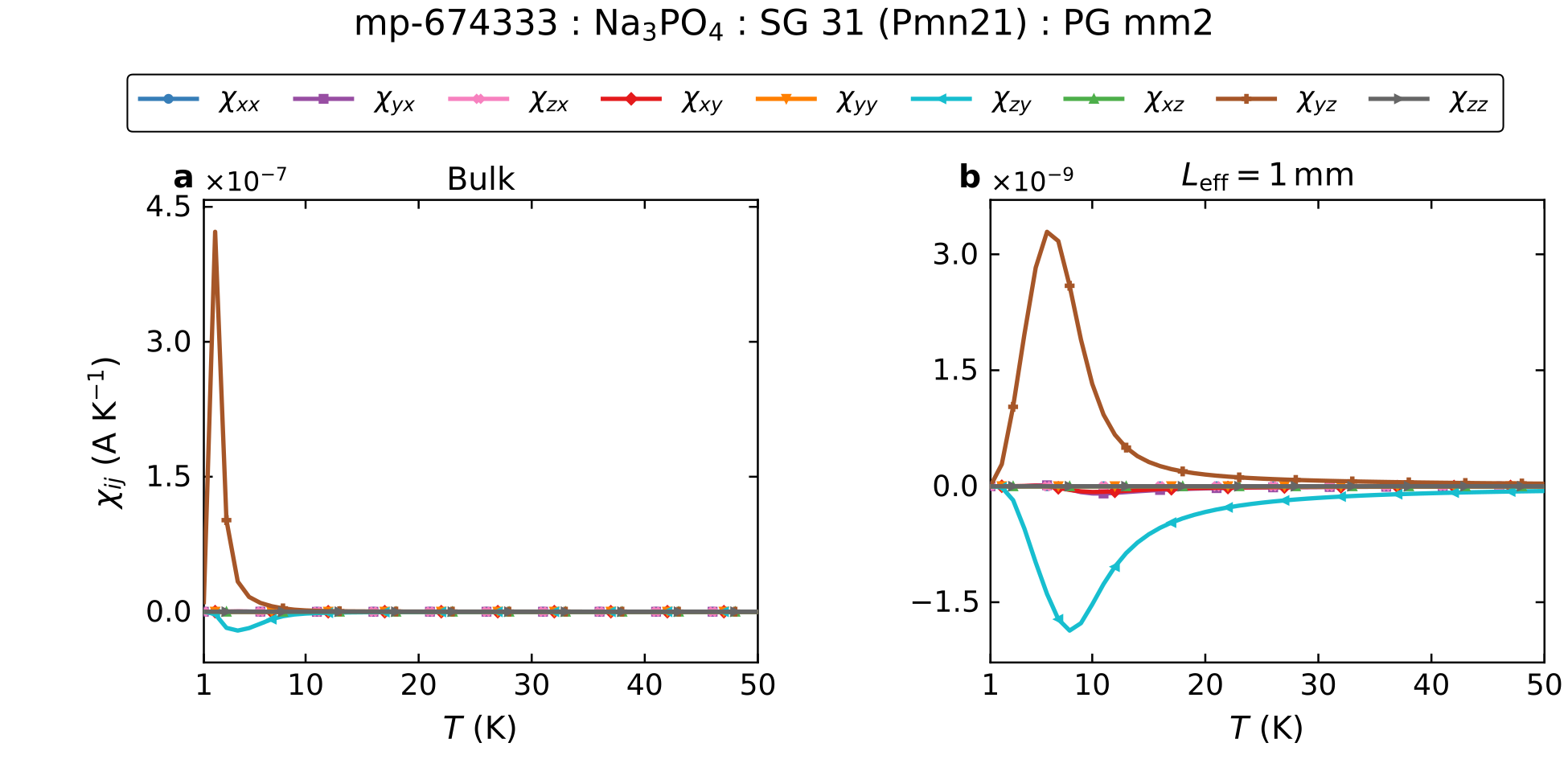}
  \caption{Temperature dependence of the phonon magnetic  susceptibility  of $\mathrm{Na_{3}PO_{4}}$ (\texttt{mp-674333}) in SG 31 (see Table~\ref{tab:ideal-transport}). The left and right panels show the nine signed components of $\chi_{ij}$ for bulk and $L_{\rm eff} = 1$\,mm, respectively. Colors and markers distinguish the tensor components.}
  \label{fig:ideal-chi-mp-674333}
  \end{figure}

\begin{figure}[!p]
  \centering
  \includegraphics[width=\linewidth]{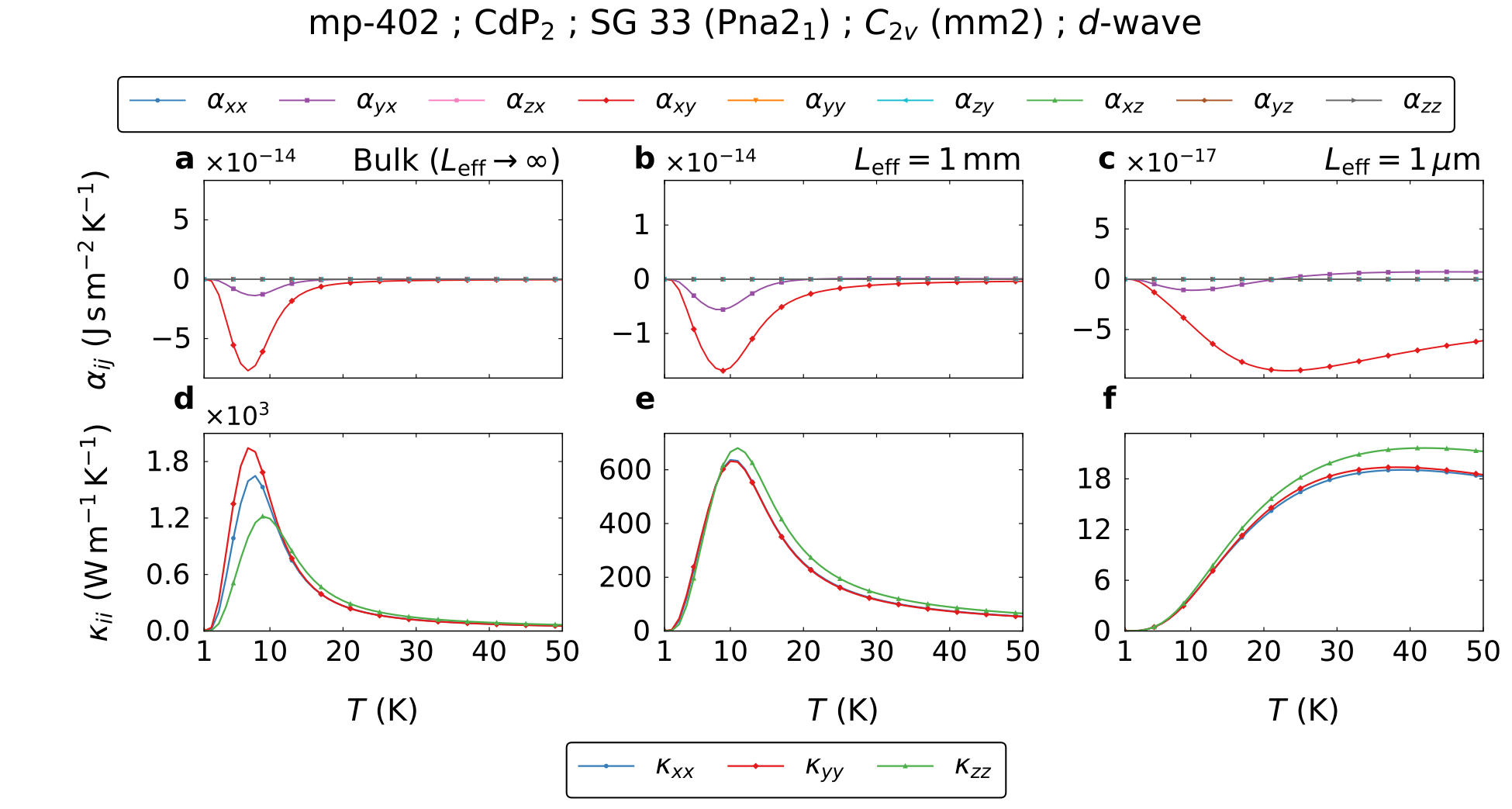}
  \caption{Temperature dependence of the phonon Edelstein susceptibility and lattice thermal conductivity of $\mathrm{CdP_{2}}$ (\texttt{mp-402}) in SG 33 (see Table~\ref{tab:ideal-transport}). (a)--(c) Signed components of the phonon Edelstein tensor $\alpha_{ij}$ for bulk, $L_{\rm eff} = 1$\,mm, and $L_{\rm eff} = 1$\,$\mu$m, respectively. (d)--(f) Diagonal lattice thermal conductivity components $\kappa_{xx}$, $\kappa_{yy}$, and $\kappa_{zz}$ for the same sizes. Colors and markers distinguish the tensor components.}
  \label{fig:response-mp-402}
  \end{figure}

\begin{figure}[!p]
  \centering
  \includegraphics[width=\linewidth]{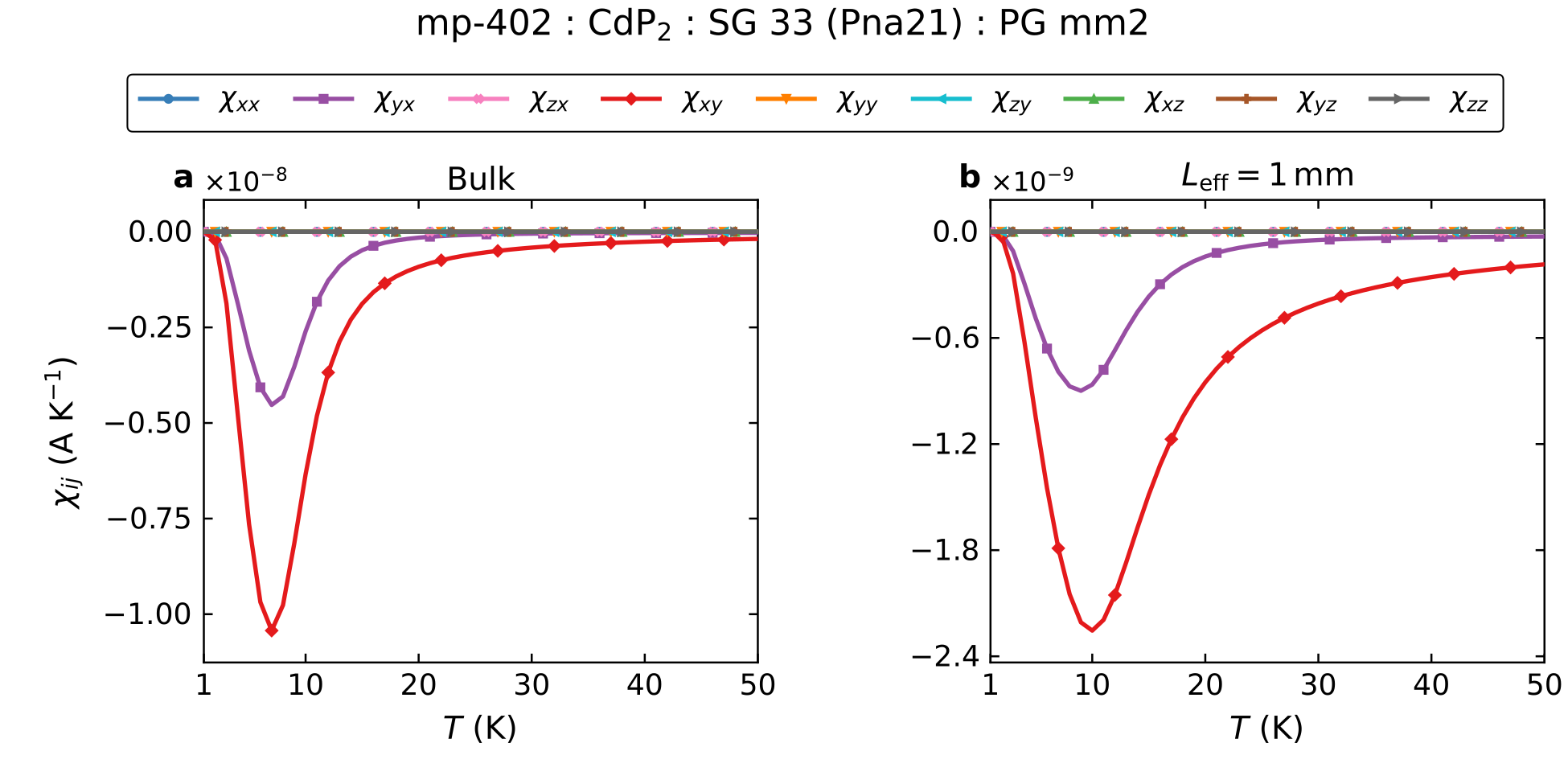}
  \caption{Temperature dependence of the phonon magnetic  susceptibility  of $\mathrm{CdP_{2}}$ (\texttt{mp-402}) in SG 33 (see Table~\ref{tab:ideal-transport}). The left and right panels show the nine signed components of $\chi_{ij}$ for bulk and $L_{\rm eff} = 1$\,mm, respectively. Colors and markers distinguish the tensor components.}
  \label{fig:ideal-chi-mp-402}
  \end{figure}

\begin{figure}[!p]
  \centering
  \includegraphics[width=\linewidth]{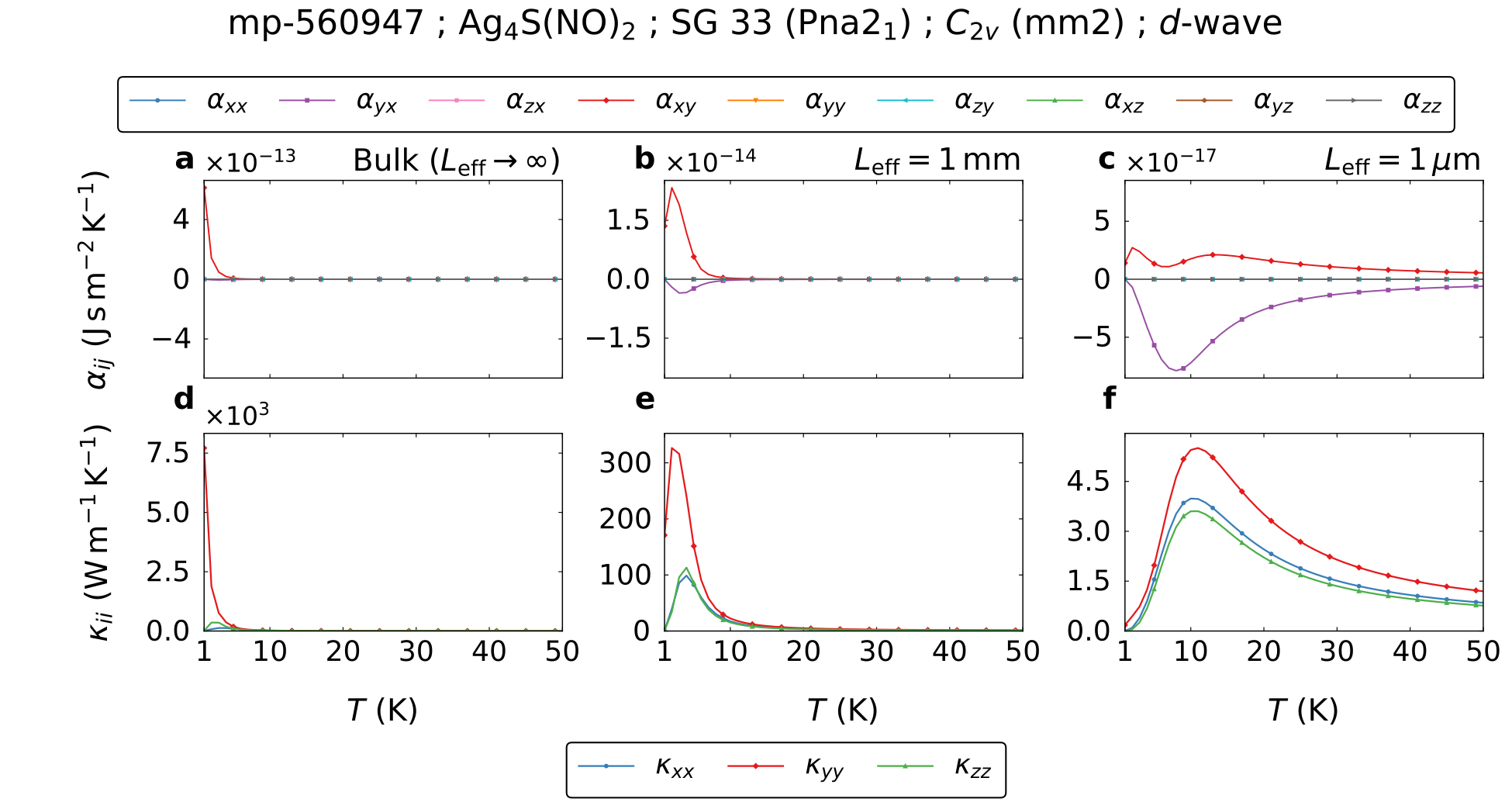}
  \caption{Temperature dependence of the phonon Edelstein susceptibility and lattice thermal conductivity of $\mathrm{Ag_{4}S(NO)_{2}}$ (\texttt{mp-560947}) in SG 33 (see Table~\ref{tab:ideal-transport}). (a)--(c) Signed components of the phonon Edelstein tensor $\alpha_{ij}$ for bulk, $L_{\rm eff} = 1$\,mm, and $L_{\rm eff} = 1$\,$\mu$m, respectively. (d)--(f) Diagonal lattice thermal conductivity components $\kappa_{xx}$, $\kappa_{yy}$, and $\kappa_{zz}$ for the same sizes. Colors and markers distinguish the tensor components.}
  \label{fig:response-mp-560947}
  \end{figure}

\begin{figure}[!p]
  \centering
  \includegraphics[width=\linewidth]{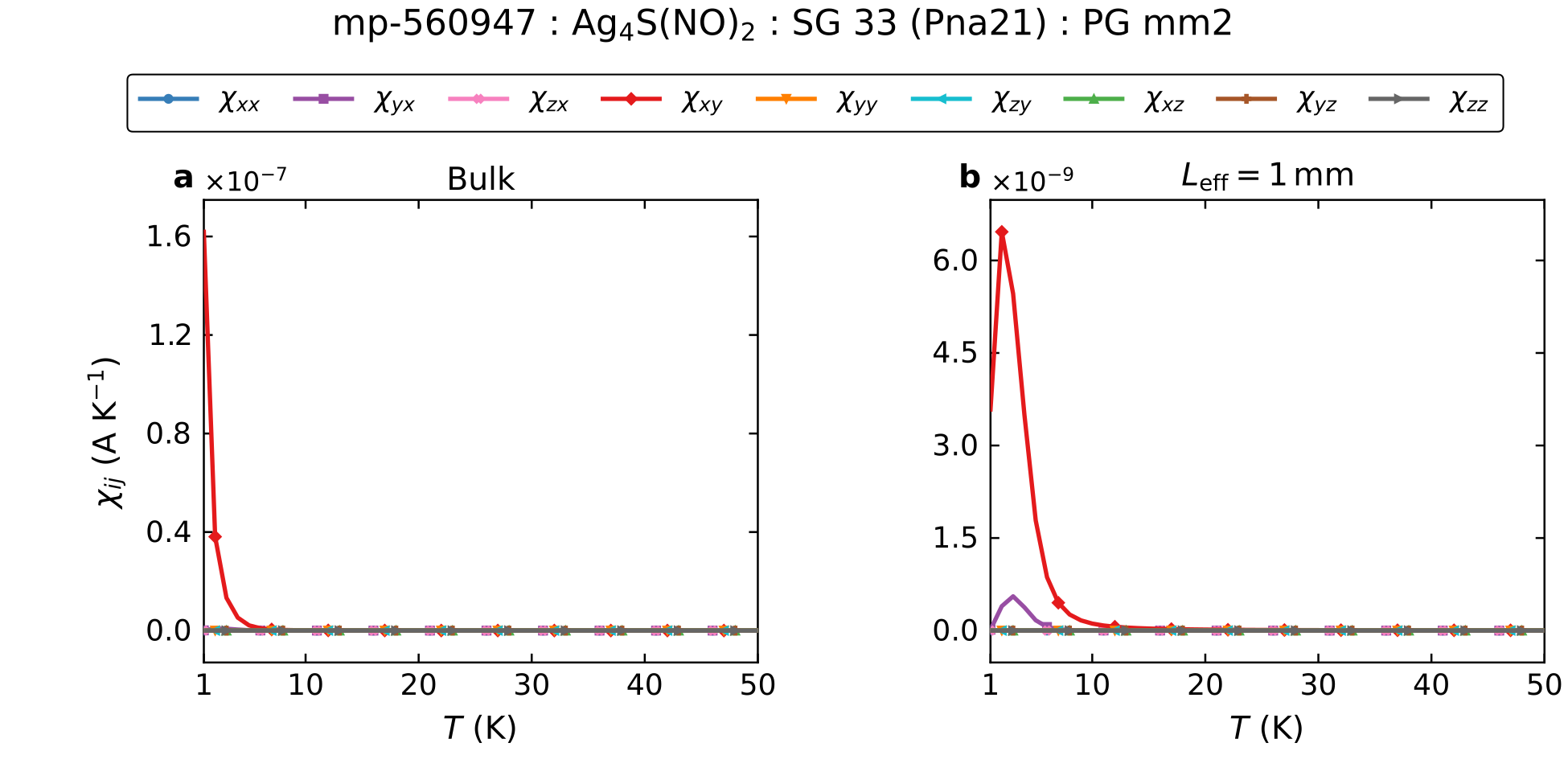}
  \caption{Temperature dependence of the phonon magnetic  susceptibility  of $\mathrm{Ag_{4}S(NO)_{2}}$ (\texttt{mp-560947}) in SG 33 (see Table~\ref{tab:ideal-transport}). The left and right panels show the nine signed components of $\chi_{ij}$ for bulk and $L_{\rm eff} = 1$\,mm, respectively. Colors and markers distinguish the tensor components.}
  \label{fig:ideal-chi-mp-560947}
  \end{figure}

\begin{figure}[!p]
  \centering
  \includegraphics[width=\linewidth]{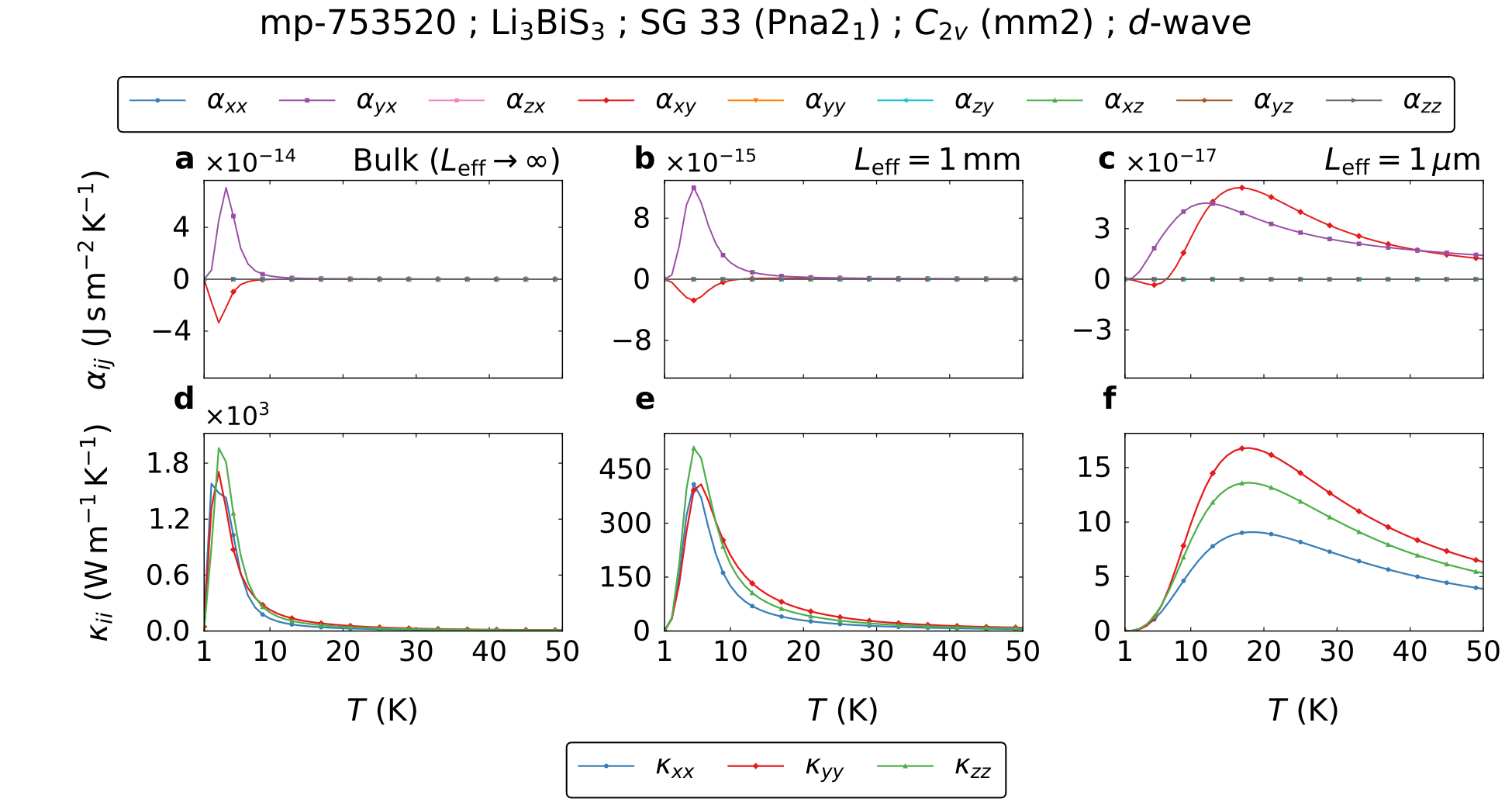}
  \caption{Temperature dependence of the phonon Edelstein susceptibility and lattice thermal conductivity of $\mathrm{Li_{3}BiS_{3}}$ (\texttt{mp-753520}) in SG 33 (see Table~\ref{tab:ideal-transport}). (a)--(c) Signed components of the phonon Edelstein tensor $\alpha_{ij}$ for bulk, $L_{\rm eff} = 1$\,mm, and $L_{\rm eff} = 1$\,$\mu$m, respectively. (d)--(f) Diagonal lattice thermal conductivity components $\kappa_{xx}$, $\kappa_{yy}$, and $\kappa_{zz}$ for the same sizes. Colors and markers distinguish the tensor components.}
  \label{fig:response-mp-753520}
  \end{figure}

\begin{figure}[!p]
  \centering
  \includegraphics[width=\linewidth]{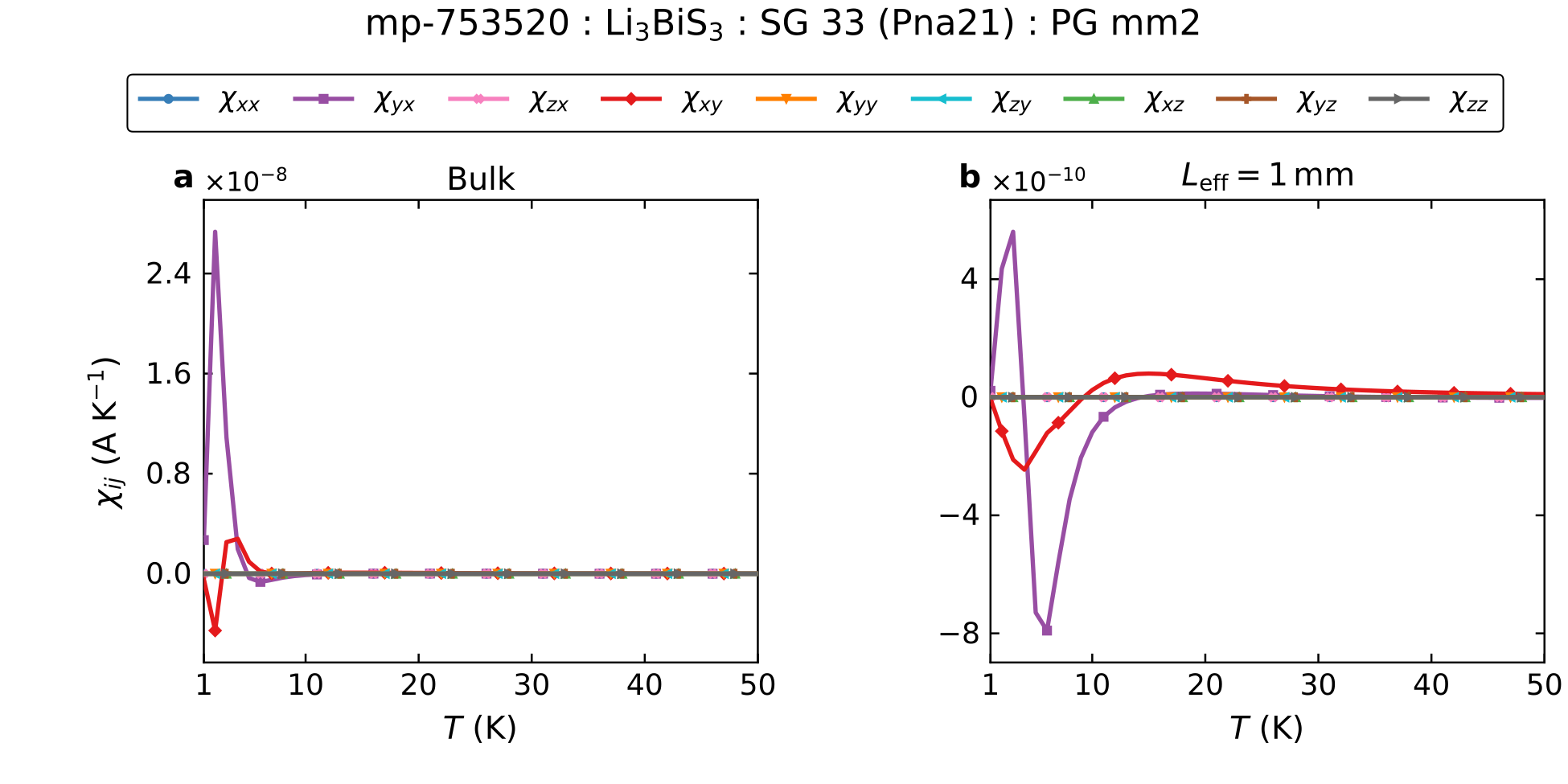}
  \caption{Temperature dependence of the phonon magnetic  susceptibility  of $\mathrm{Li_{3}BiS_{3}}$ (\texttt{mp-753520}) in SG 33 (see Table~\ref{tab:ideal-transport}). The left and right panels show the nine signed components of $\chi_{ij}$ for bulk and $L_{\rm eff} = 1$\,mm, respectively. Colors and markers distinguish the tensor components.}
  \label{fig:ideal-chi-mp-753520}
  \end{figure}

\begin{figure}[!p]
  \centering
  \includegraphics[width=\linewidth]{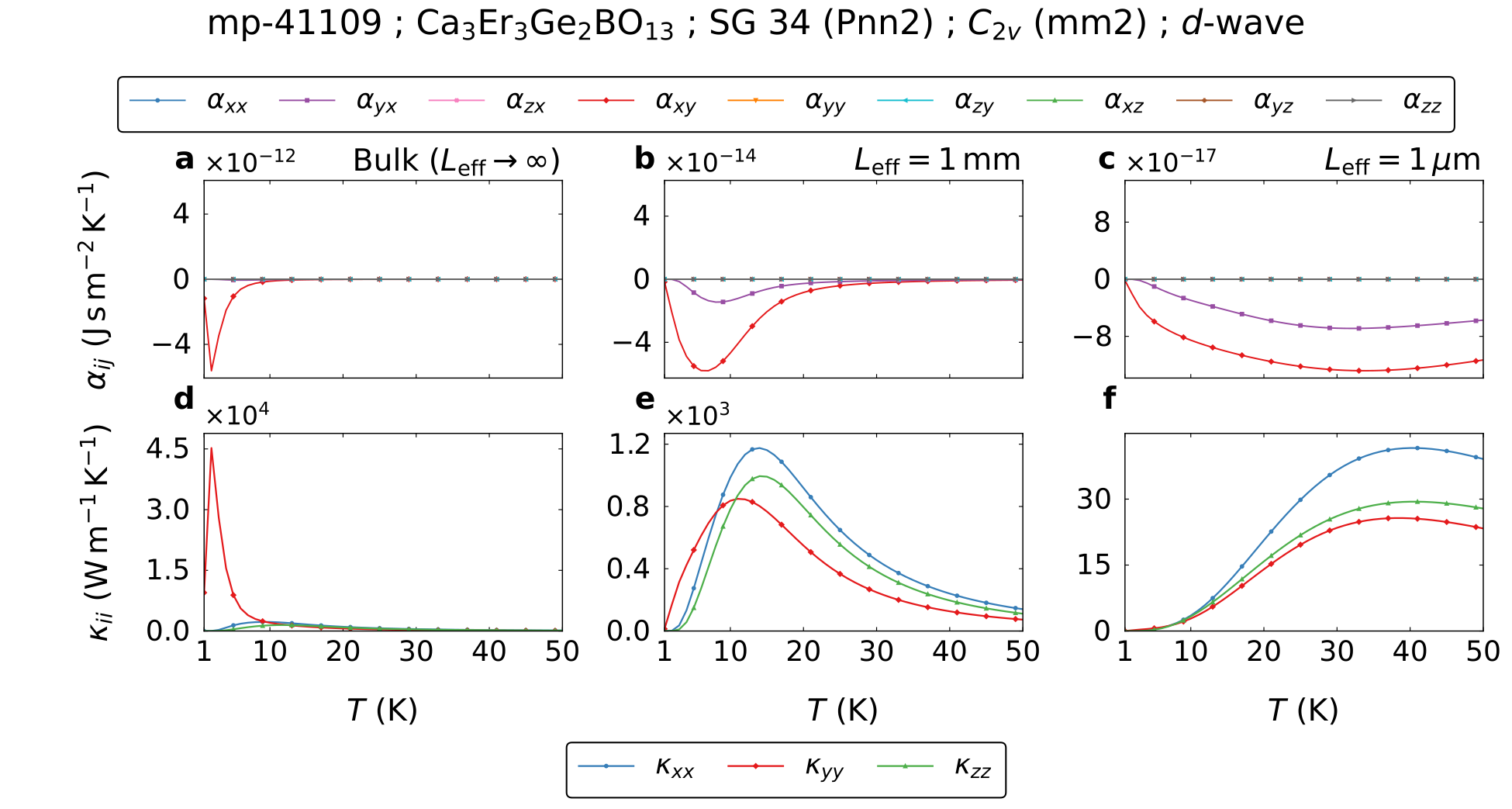}
  \caption{Temperature dependence of the phonon Edelstein susceptibility and lattice thermal conductivity of $\mathrm{Ca_{3}Er_{3}Ge_{2}BO_{13}}$ (\texttt{mp-41109}) in SG 34 (see Table~\ref{tab:ideal-transport}). (a)--(c) Signed components of the phonon Edelstein tensor $\alpha_{ij}$ for bulk, $L_{\rm eff} = 1$\,mm, and $L_{\rm eff} = 1$\,$\mu$m, respectively. (d)--(f) Diagonal lattice thermal conductivity components $\kappa_{xx}$, $\kappa_{yy}$, and $\kappa_{zz}$ for the same sizes. Colors and markers distinguish the tensor components.}
  \label{fig:response-mp-41109}
  \end{figure}

\begin{figure}[!p]
  \centering
  \includegraphics[width=\linewidth]{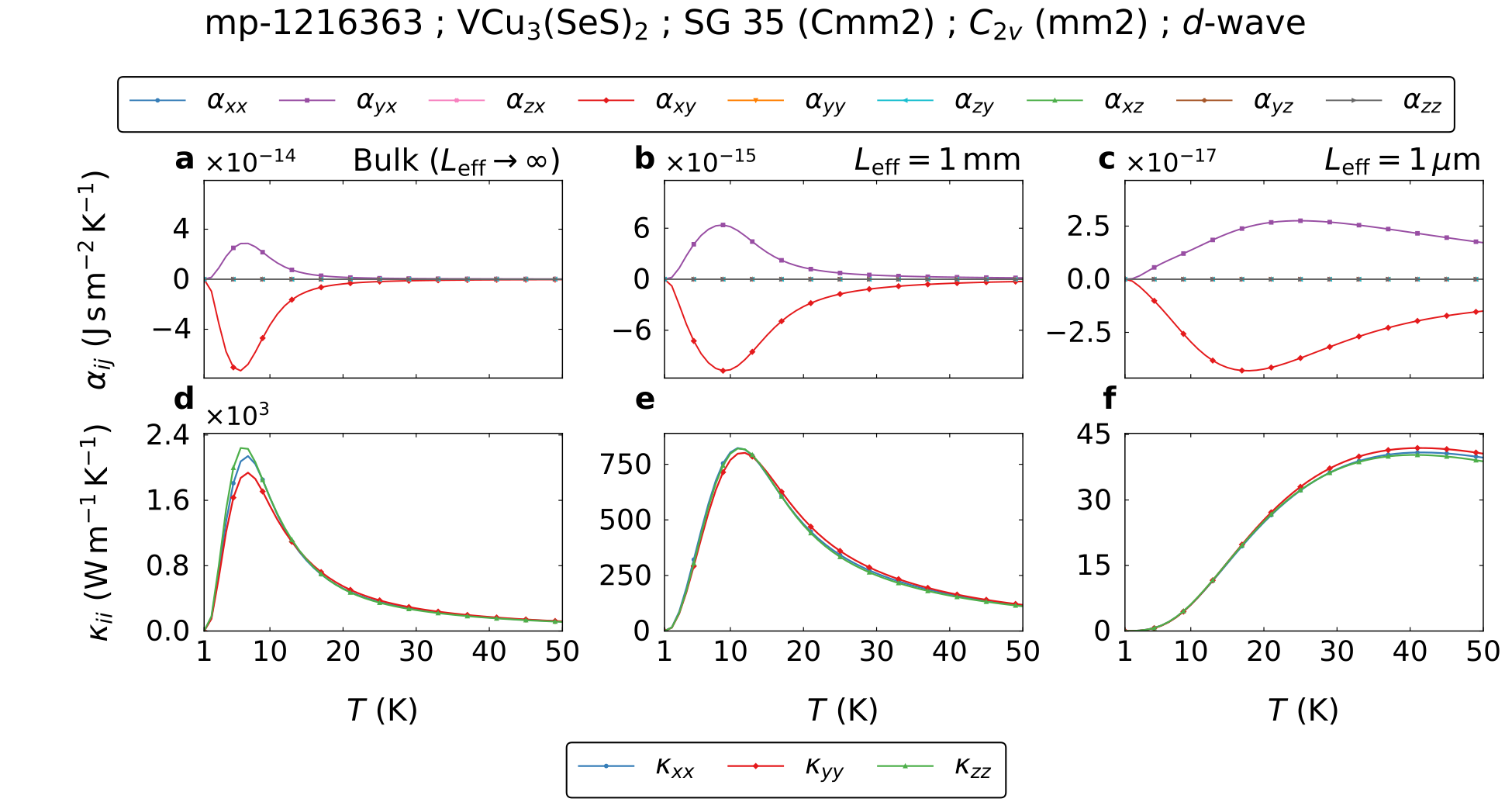}
  \caption{Temperature dependence of the phonon Edelstein susceptibility and lattice thermal conductivity of $\mathrm{VCu_{3}(SeS)_{2}}$ (\texttt{mp-1216363}) in SG 35 (see Table~\ref{tab:ideal-transport}). (a)--(c) Signed components of the phonon Edelstein tensor $\alpha_{ij}$ for bulk, $L_{\rm eff} = 1$\,mm, and $L_{\rm eff} = 1$\,$\mu$m, respectively. (d)--(f) Diagonal lattice thermal conductivity components $\kappa_{xx}$, $\kappa_{yy}$, and $\kappa_{zz}$ for the same sizes. Colors and markers distinguish the tensor components.}
  \label{fig:response-mp-1216363}
  \end{figure}

\begin{figure}[!p]
  \centering
  \includegraphics[width=\linewidth]{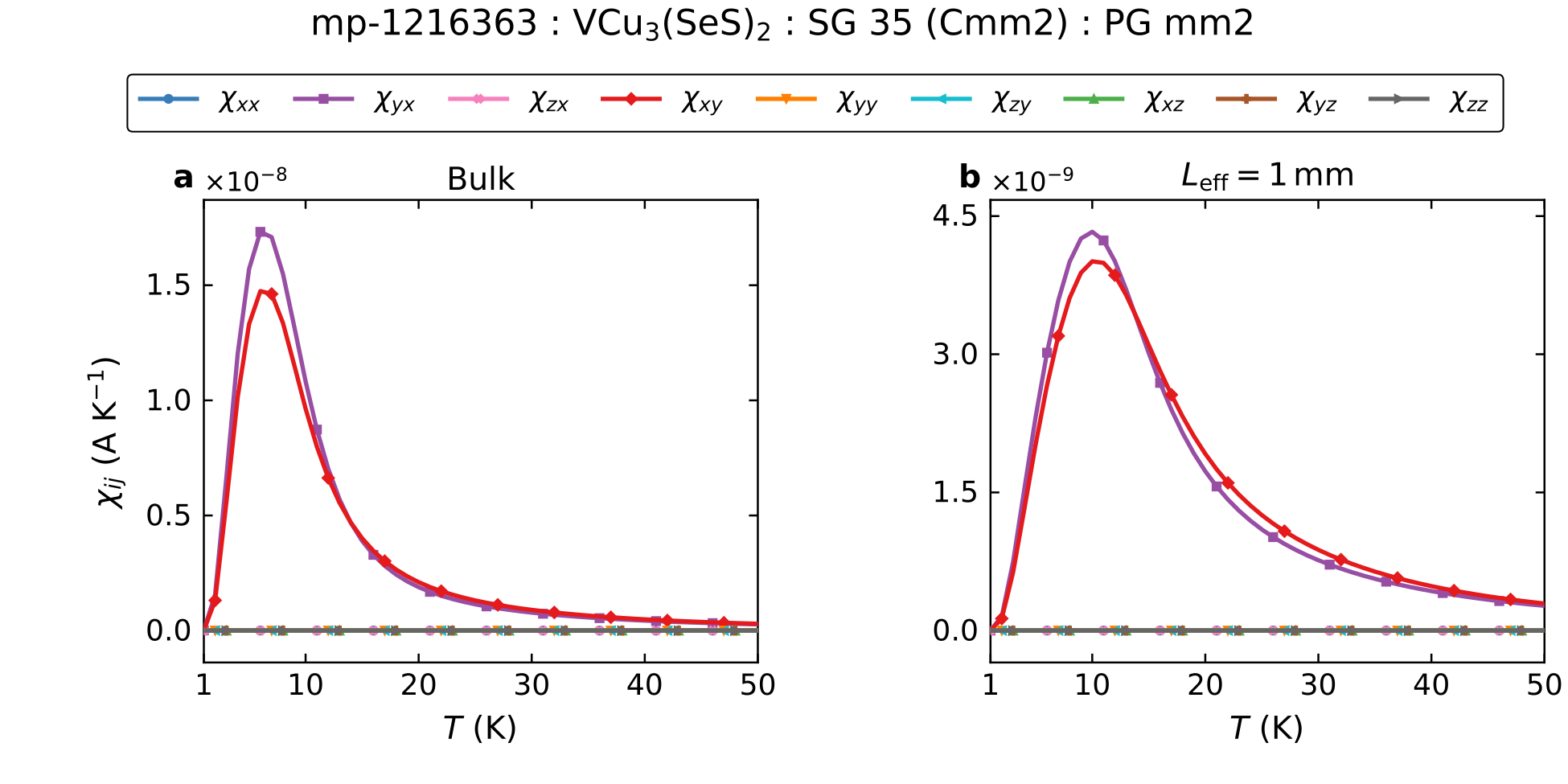}
  \caption{Temperature dependence of the phonon magnetic  susceptibility  of $\mathrm{VCu_{3}(SeS)_{2}}$ (\texttt{mp-1216363}) in SG 35 (see Table~\ref{tab:ideal-transport}). The left and right panels show the nine signed components of $\chi_{ij}$ for bulk and $L_{\rm eff} = 1$\,mm, respectively. Colors and markers distinguish the tensor components.}
  \label{fig:ideal-chi-mp-1216363}
  \end{figure}

\begin{figure}[!p]
  \centering
  \includegraphics[width=\linewidth]{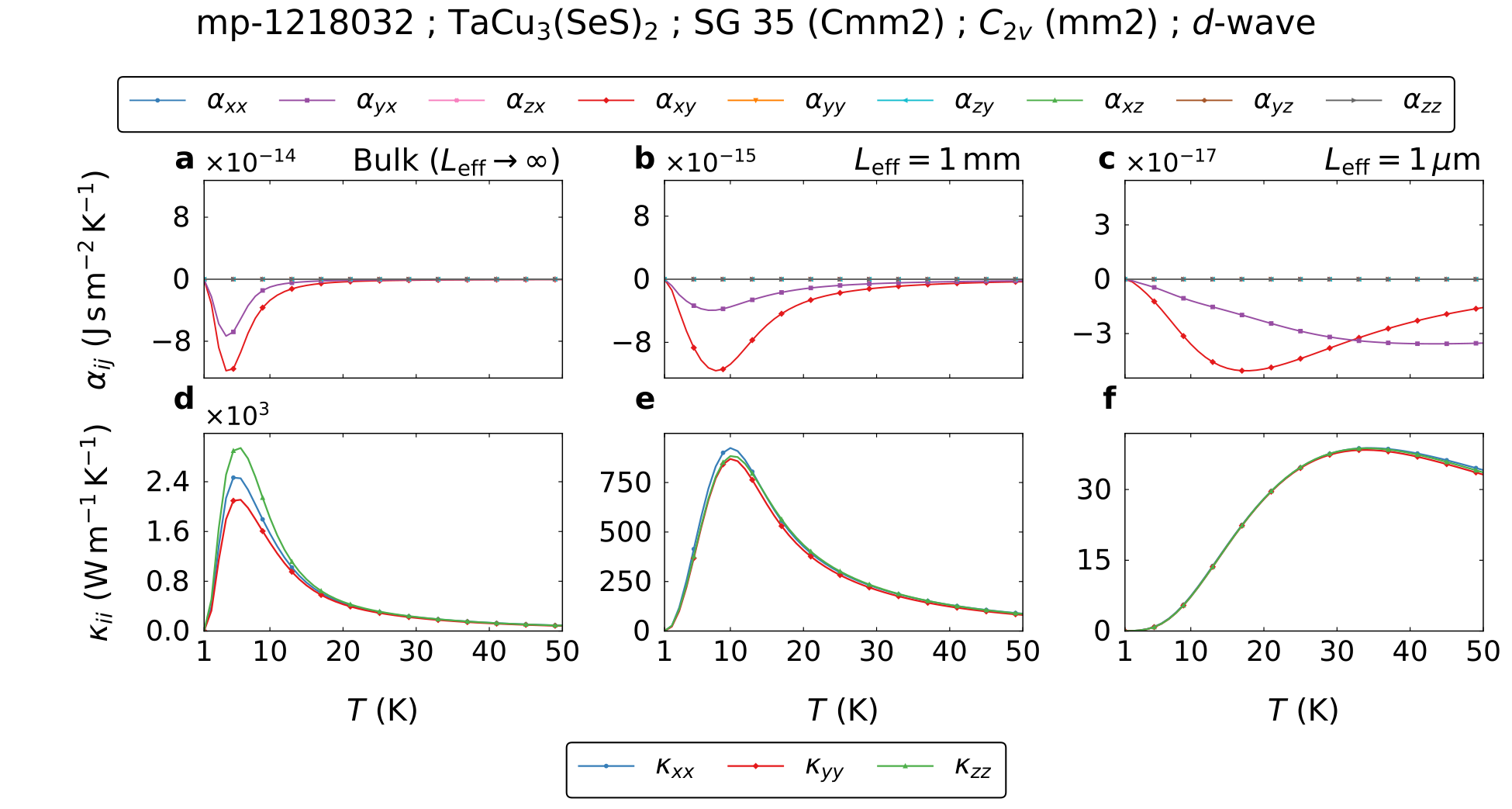}
  \caption{Temperature dependence of the phonon Edelstein susceptibility and lattice thermal conductivity of $\mathrm{TaCu_{3}(SeS)_{2}}$ (\texttt{mp-1218032}) in SG 35 (see Table~\ref{tab:ideal-transport}). (a)--(c) Signed components of the phonon Edelstein tensor $\alpha_{ij}$ for bulk, $L_{\rm eff} = 1$\,mm, and $L_{\rm eff} = 1$\,$\mu$m, respectively. (d)--(f) Diagonal lattice thermal conductivity components $\kappa_{xx}$, $\kappa_{yy}$, and $\kappa_{zz}$ for the same sizes. Colors and markers distinguish the tensor components.}
  \label{fig:response-mp-1218032}
  \end{figure}

\begin{figure}[!p]
  \centering
  \includegraphics[width=\linewidth]{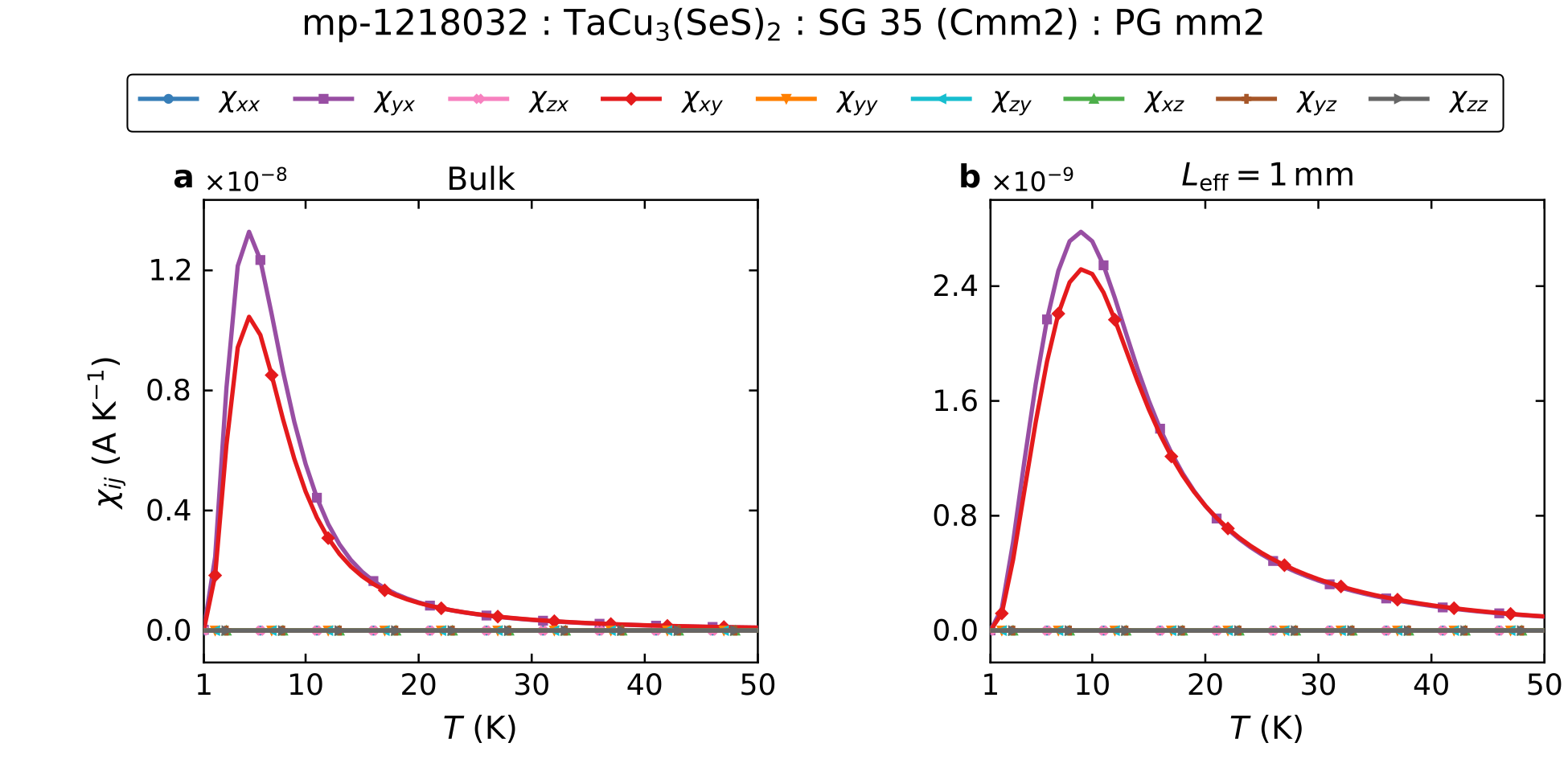}
  \caption{Temperature dependence of the phonon magnetic  susceptibility  of $\mathrm{TaCu_{3}(SeS)_{2}}$ (\texttt{mp-1218032}) in SG 35 (see Table~\ref{tab:ideal-transport}). The left and right panels show the nine signed components of $\chi_{ij}$ for bulk and $L_{\rm eff} = 1$\,mm, respectively. Colors and markers distinguish the tensor components.}
  \label{fig:ideal-chi-mp-1218032}
  \end{figure}

\begin{figure}[!p]
  \centering
  \includegraphics[width=\linewidth]{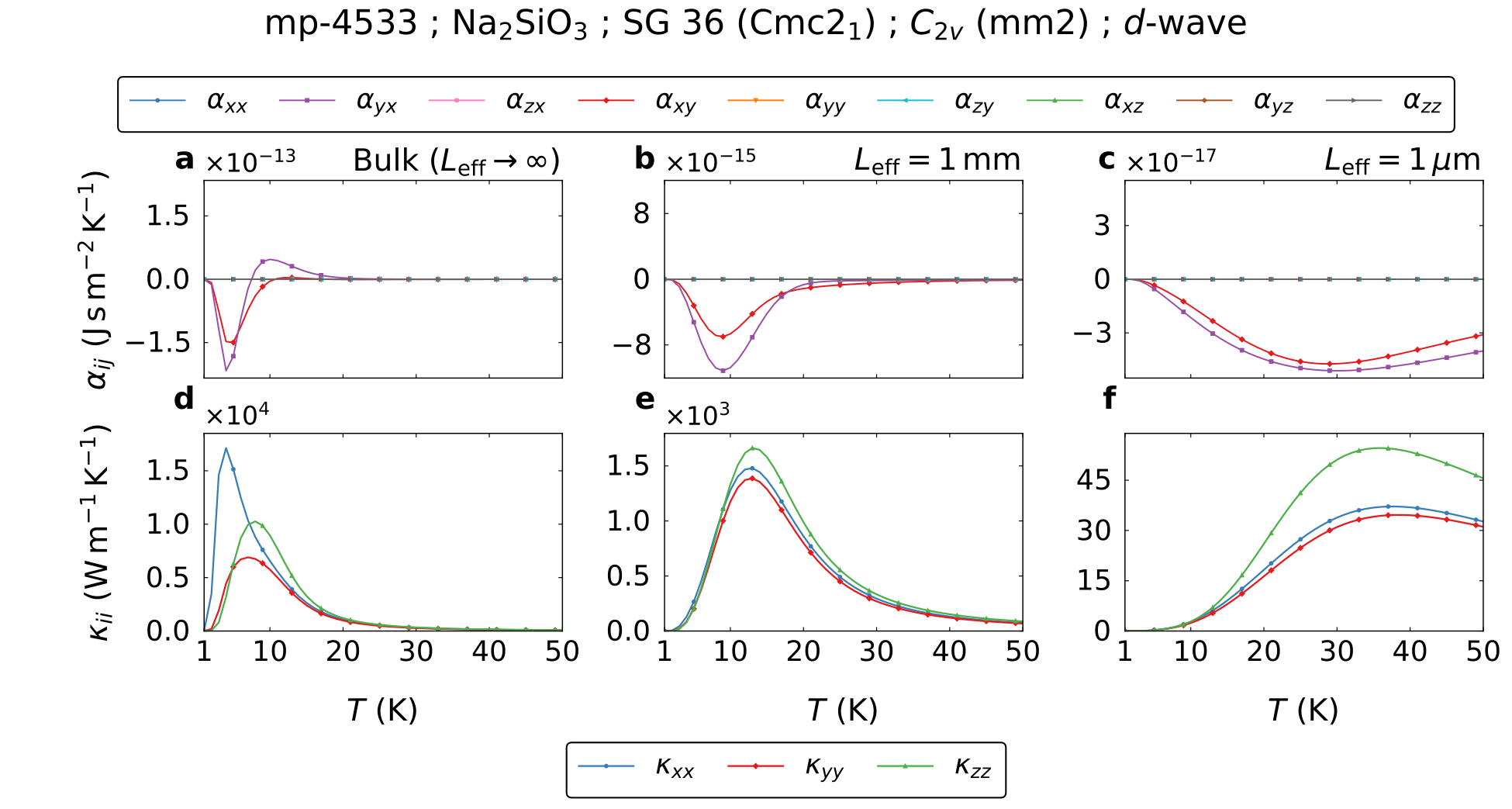}
  \caption{Temperature dependence of the phonon Edelstein susceptibility and lattice thermal conductivity of $\mathrm{Na_{2}SiO_{3}}$ (\texttt{mp-4533}) in SG 36 (see Table~\ref{tab:ideal-transport}). (a)--(c) Signed components of the phonon Edelstein tensor $\alpha_{ij}$ for bulk, $L_{\rm eff} = 1$\,mm, and $L_{\rm eff} = 1$\,$\mu$m, respectively. (d)--(f) Diagonal lattice thermal conductivity components $\kappa_{xx}$, $\kappa_{yy}$, and $\kappa_{zz}$ for the same sizes. Colors and markers distinguish the tensor components.}
  \label{fig:response-mp-4533}
  \end{figure}

\begin{figure}[!p]
  \centering
  \includegraphics[width=\linewidth]{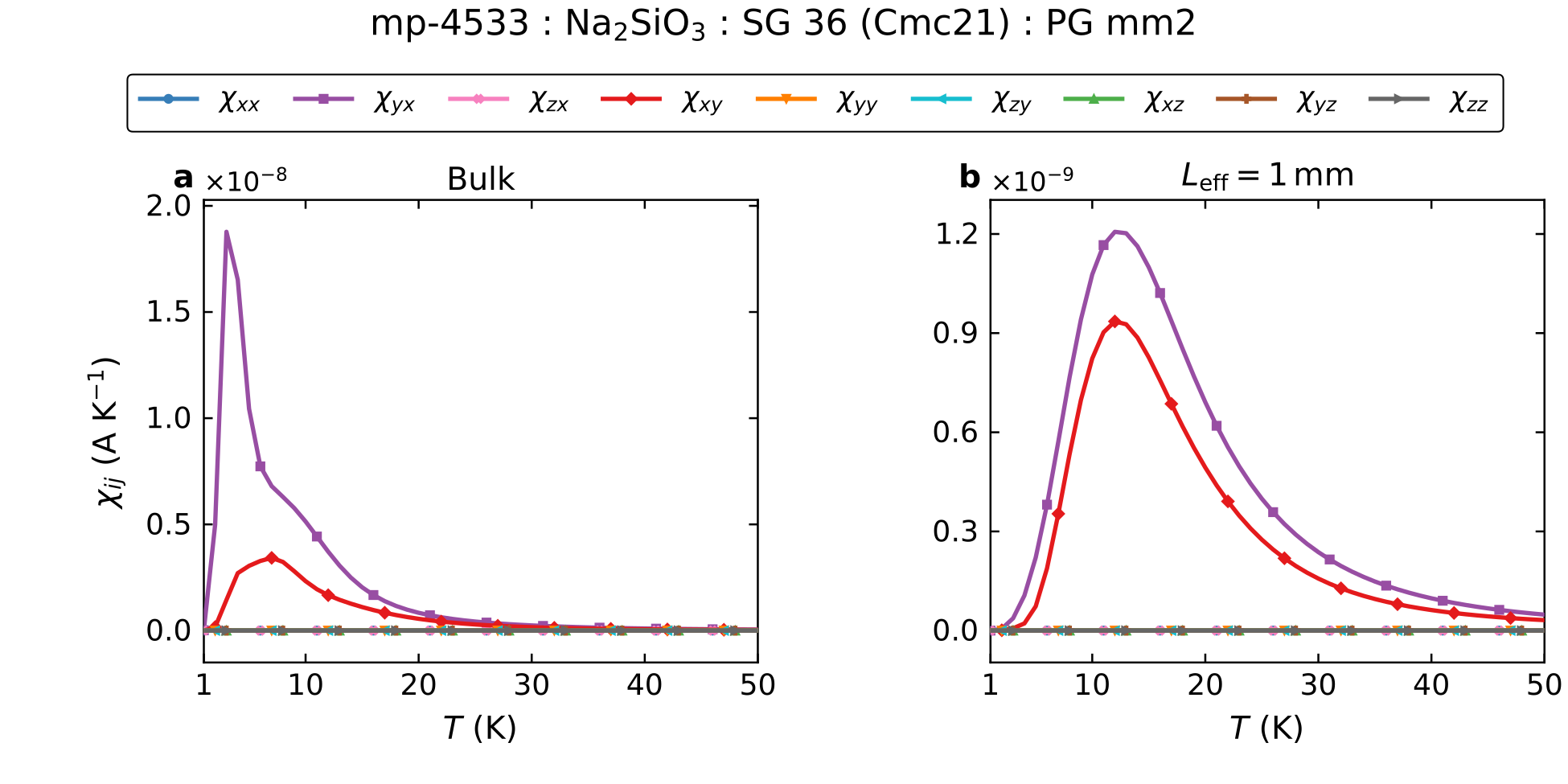}
  \caption{Temperature dependence of the phonon magnetic  susceptibility  of $\mathrm{Na_{2}SiO_{3}}$ (\texttt{mp-4533}) in SG 36 (see Table~\ref{tab:ideal-transport}). The left and right panels show the nine signed components of $\chi_{ij}$ for bulk and $L_{\rm eff} = 1$\,mm, respectively. Colors and markers distinguish the tensor components.}
  \label{fig:ideal-chi-mp-4533}
  \end{figure}

\begin{figure}[!p]
  \centering
  \includegraphics[width=\linewidth]{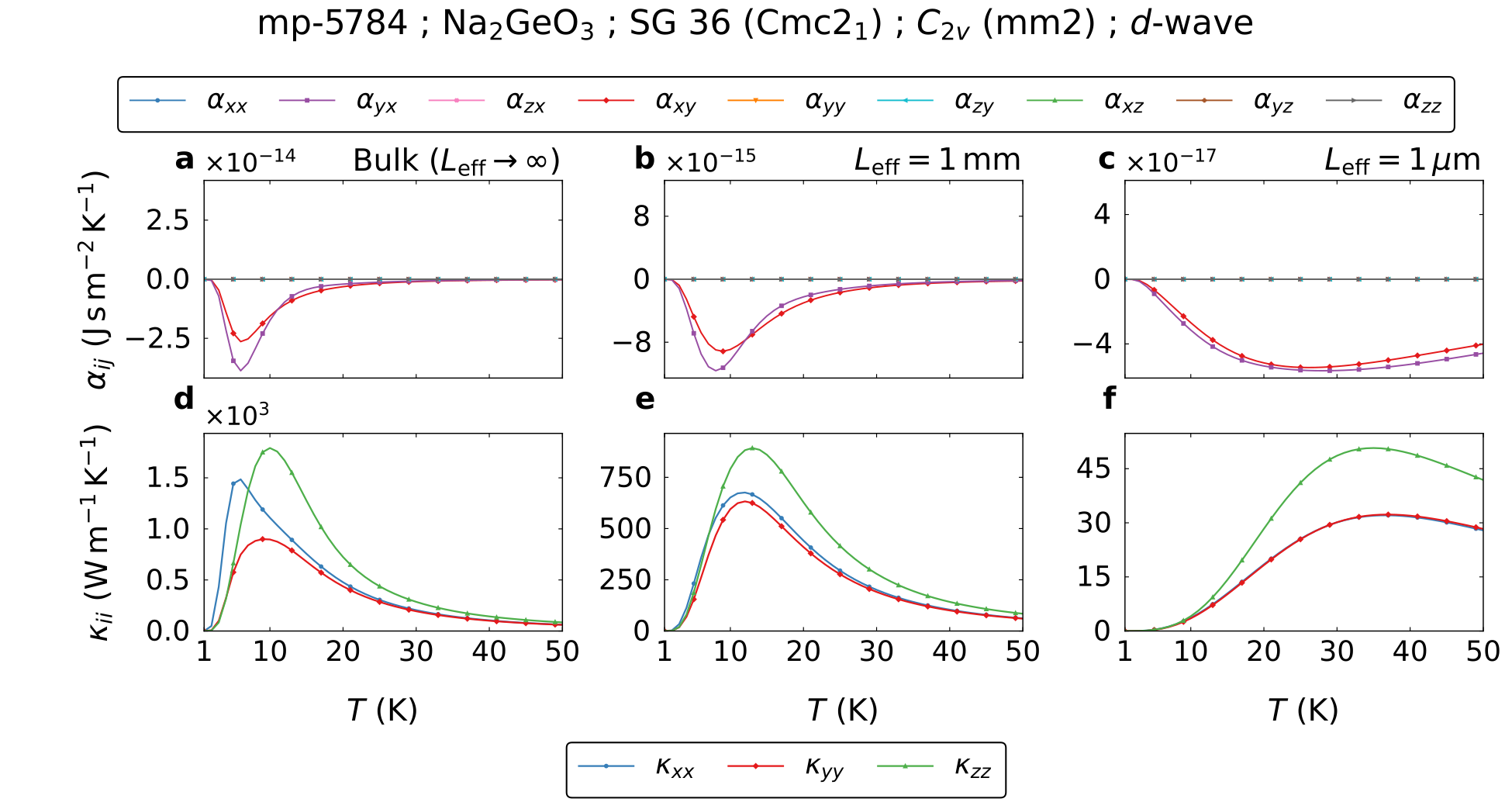}
  \caption{Temperature dependence of the phonon Edelstein susceptibility and lattice thermal conductivity of $\mathrm{Na_{2}GeO_{3}}$ (\texttt{mp-5784}) in SG 36 (see Table~\ref{tab:ideal-transport}). (a)--(c) Signed components of the phonon Edelstein tensor $\alpha_{ij}$ for bulk, $L_{\rm eff} = 1$\,mm, and $L_{\rm eff} = 1$\,$\mu$m, respectively. (d)--(f) Diagonal lattice thermal conductivity components $\kappa_{xx}$, $\kappa_{yy}$, and $\kappa_{zz}$ for the same sizes. Colors and markers distinguish the tensor components.}
  \label{fig:response-mp-5784}
  \end{figure}

\begin{figure}[!p]
  \centering
  \includegraphics[width=\linewidth]{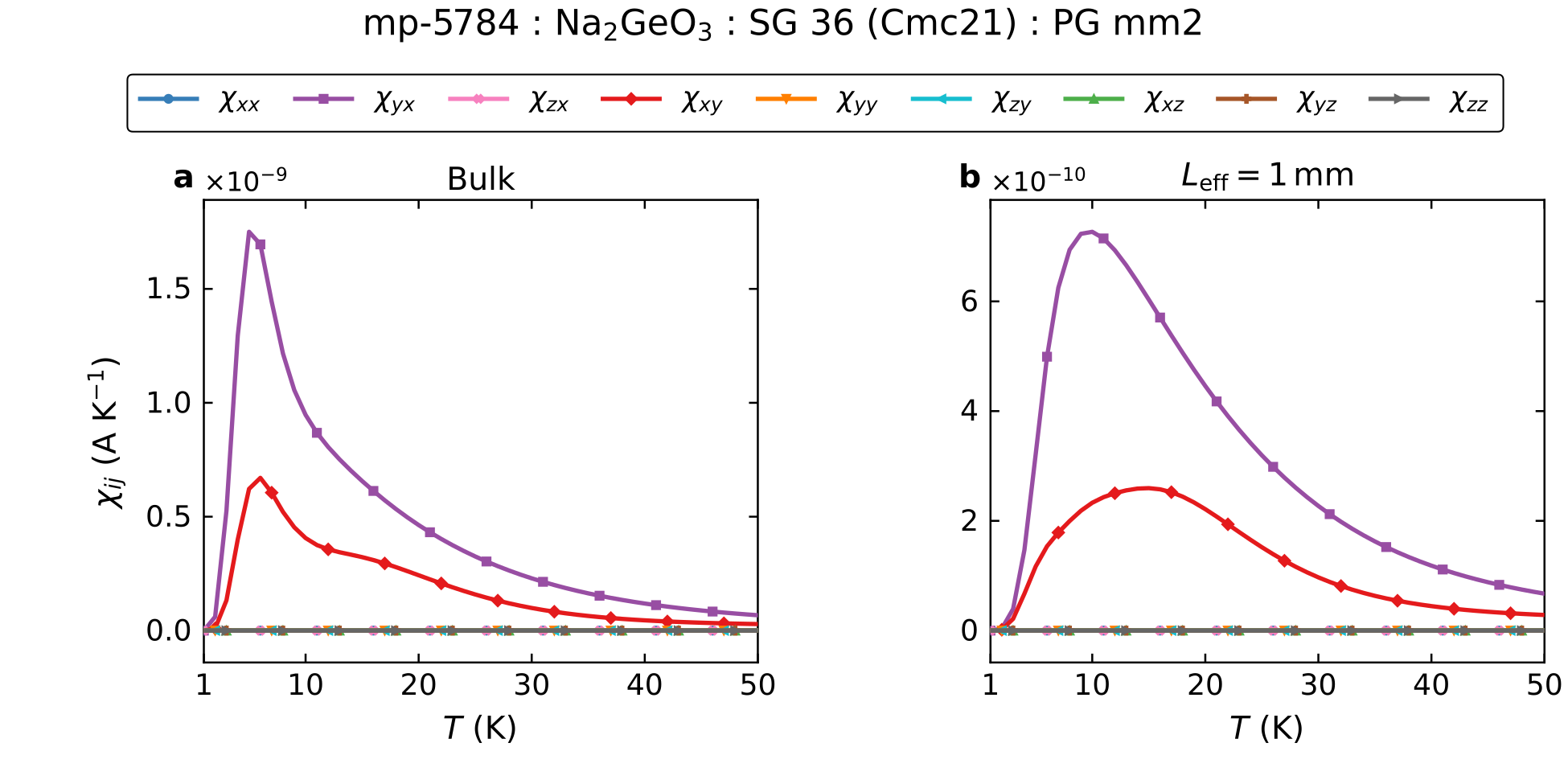}
  \caption{Temperature dependence of the phonon magnetic  susceptibility  of $\mathrm{Na_{2}GeO_{3}}$ (\texttt{mp-5784}) in SG 36 (see Table~\ref{tab:ideal-transport}). The left and right panels show the nine signed components of $\chi_{ij}$ for bulk and $L_{\rm eff} = 1$\,mm, respectively. Colors and markers distinguish the tensor components.}
  \label{fig:ideal-chi-mp-5784}
  \end{figure}

\begin{figure}[!p]
  \centering
  \includegraphics[width=\linewidth]{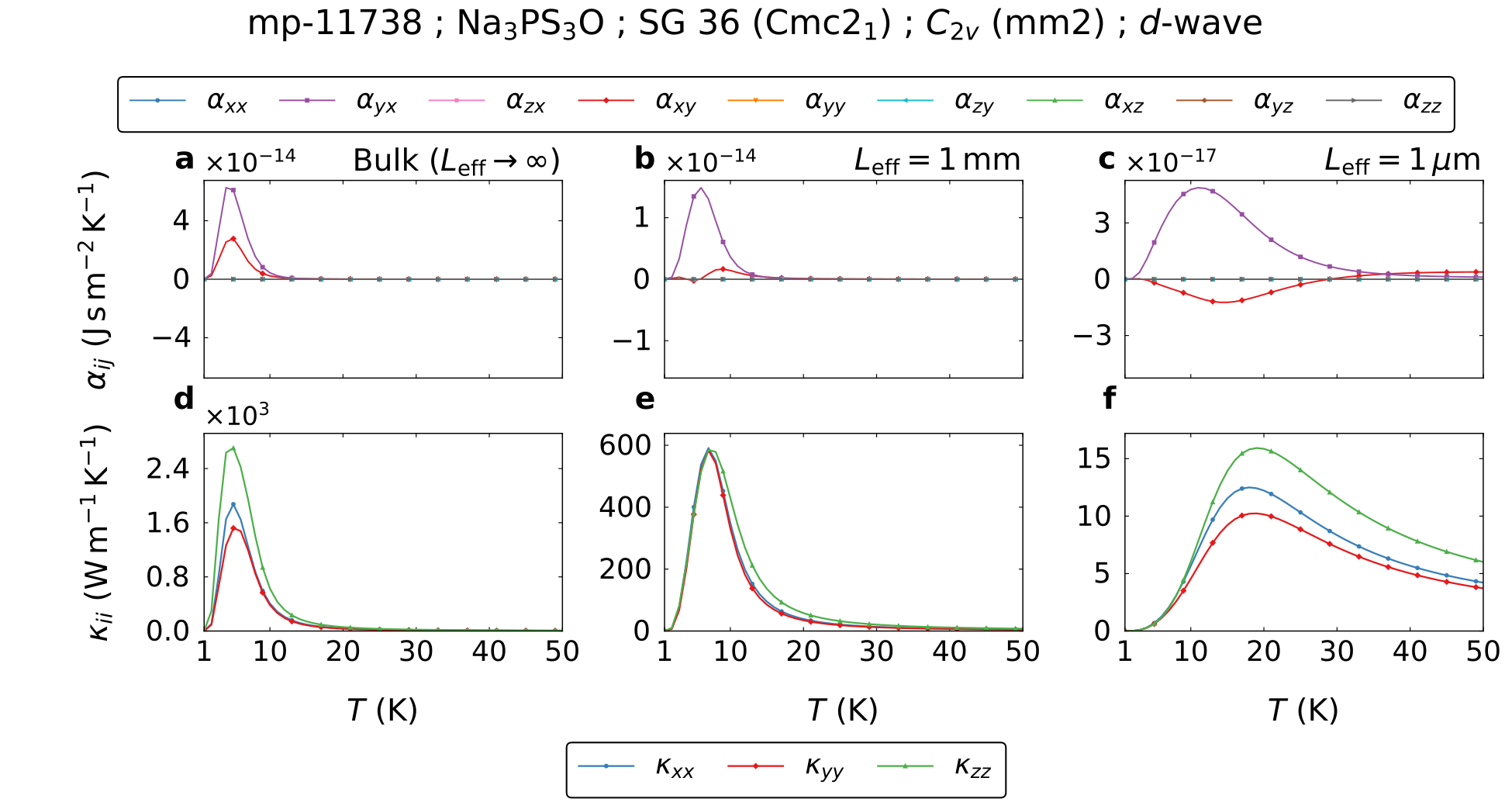}
  \caption{Temperature dependence of the phonon Edelstein susceptibility and lattice thermal conductivity of $\mathrm{Na_{3}PS_{3}O}$ (\texttt{mp-11738}) in SG 36 (see Table~\ref{tab:ideal-transport}). (a)--(c) Signed components of the phonon Edelstein tensor $\alpha_{ij}$ for bulk, $L_{\rm eff} = 1$\,mm, and $L_{\rm eff} = 1$\,$\mu$m, respectively. (d)--(f) Diagonal lattice thermal conductivity components $\kappa_{xx}$, $\kappa_{yy}$, and $\kappa_{zz}$ for the same sizes. Colors and markers distinguish the tensor components.}
  \label{fig:response-mp-11738}
  \end{figure}

\begin{figure}[!p]
  \centering
  \includegraphics[width=\linewidth]{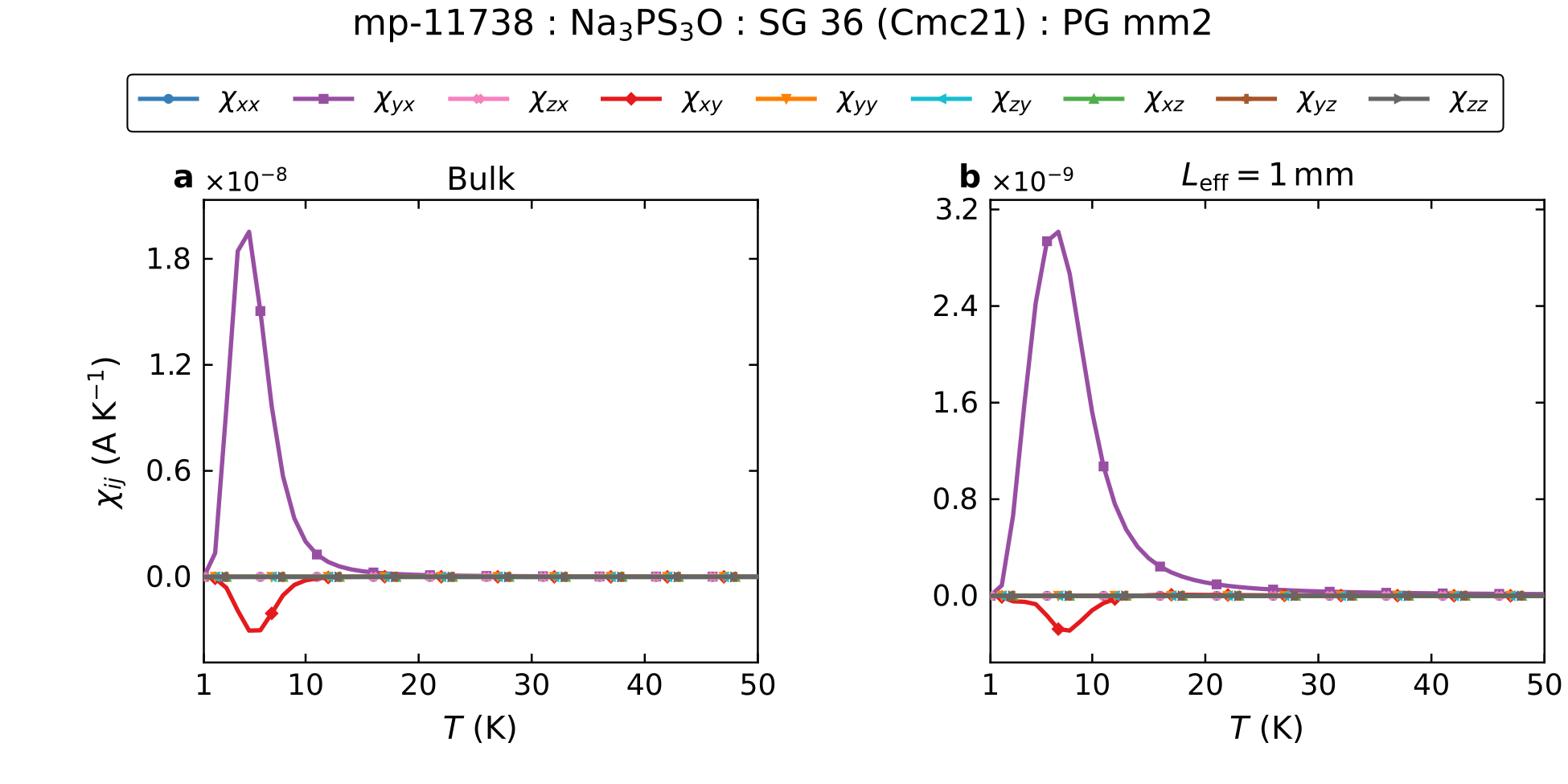}
  \caption{Temperature dependence of the phonon magnetic  susceptibility  of $\mathrm{Na_{3}PS_{3}O}$ (\texttt{mp-11738}) in SG 36 (see Table~\ref{tab:ideal-transport}). The left and right panels show the nine signed components of $\chi_{ij}$ for bulk and $L_{\rm eff} = 1$\,mm, respectively. Colors and markers distinguish the tensor components.}
  \label{fig:ideal-chi-mp-11738}
  \end{figure}

\begin{figure}[!p]
  \centering
  \includegraphics[width=\linewidth]{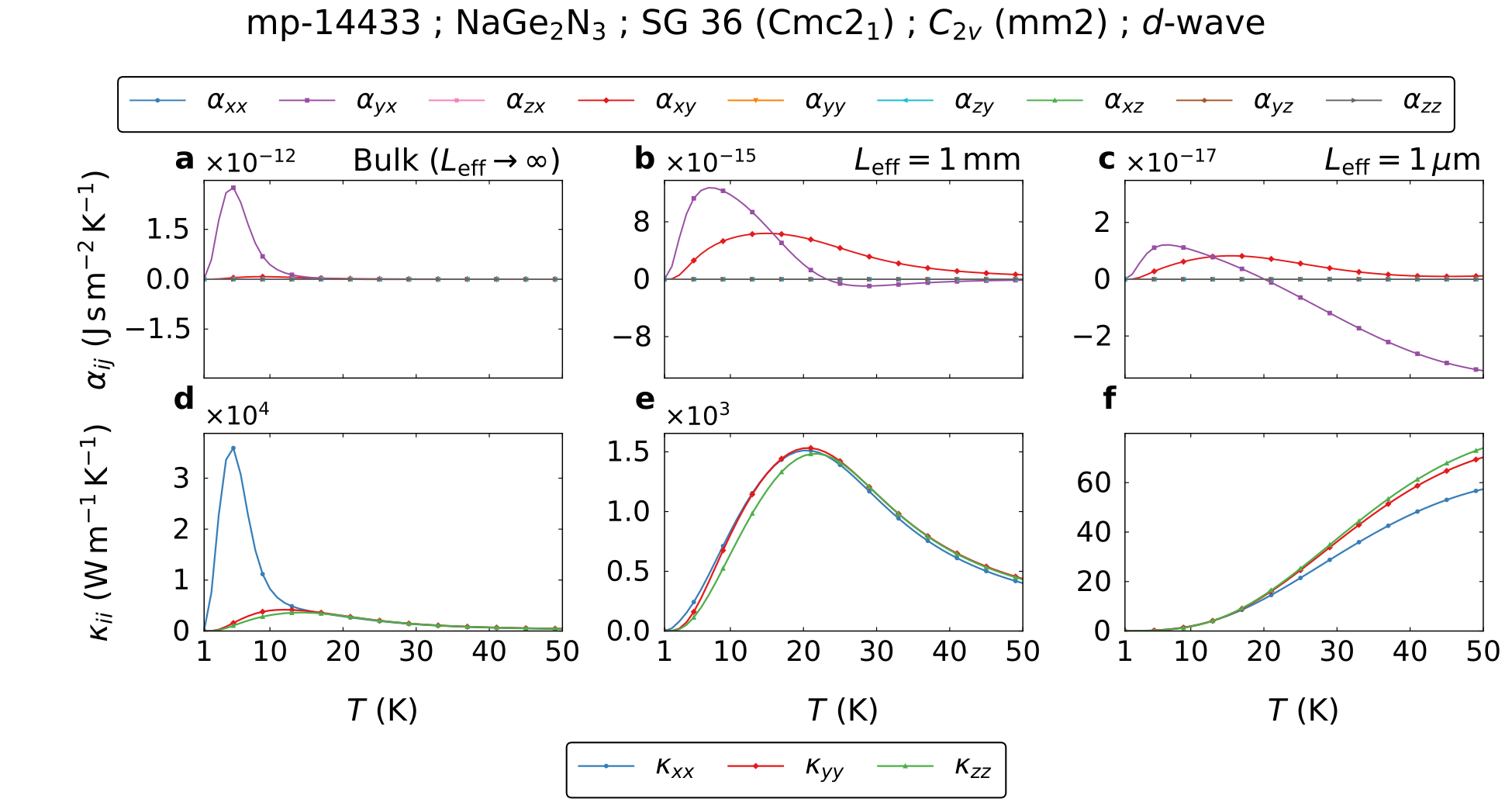}
  \caption{Temperature dependence of the phonon Edelstein susceptibility and lattice thermal conductivity of $\mathrm{NaGe_{2}N_{3}}$ (\texttt{mp-14433}) in SG 36 (see Table~\ref{tab:ideal-transport}). (a)--(c) Signed components of the phonon Edelstein tensor $\alpha_{ij}$ for bulk, $L_{\rm eff} = 1$\,mm, and $L_{\rm eff} = 1$\,$\mu$m, respectively. (d)--(f) Diagonal lattice thermal conductivity components $\kappa_{xx}$, $\kappa_{yy}$, and $\kappa_{zz}$ for the same sizes. Colors and markers distinguish the tensor components.}
  \label{fig:response-mp-14433}
  \end{figure}

\begin{figure}[!p]
  \centering
  \includegraphics[width=\linewidth]{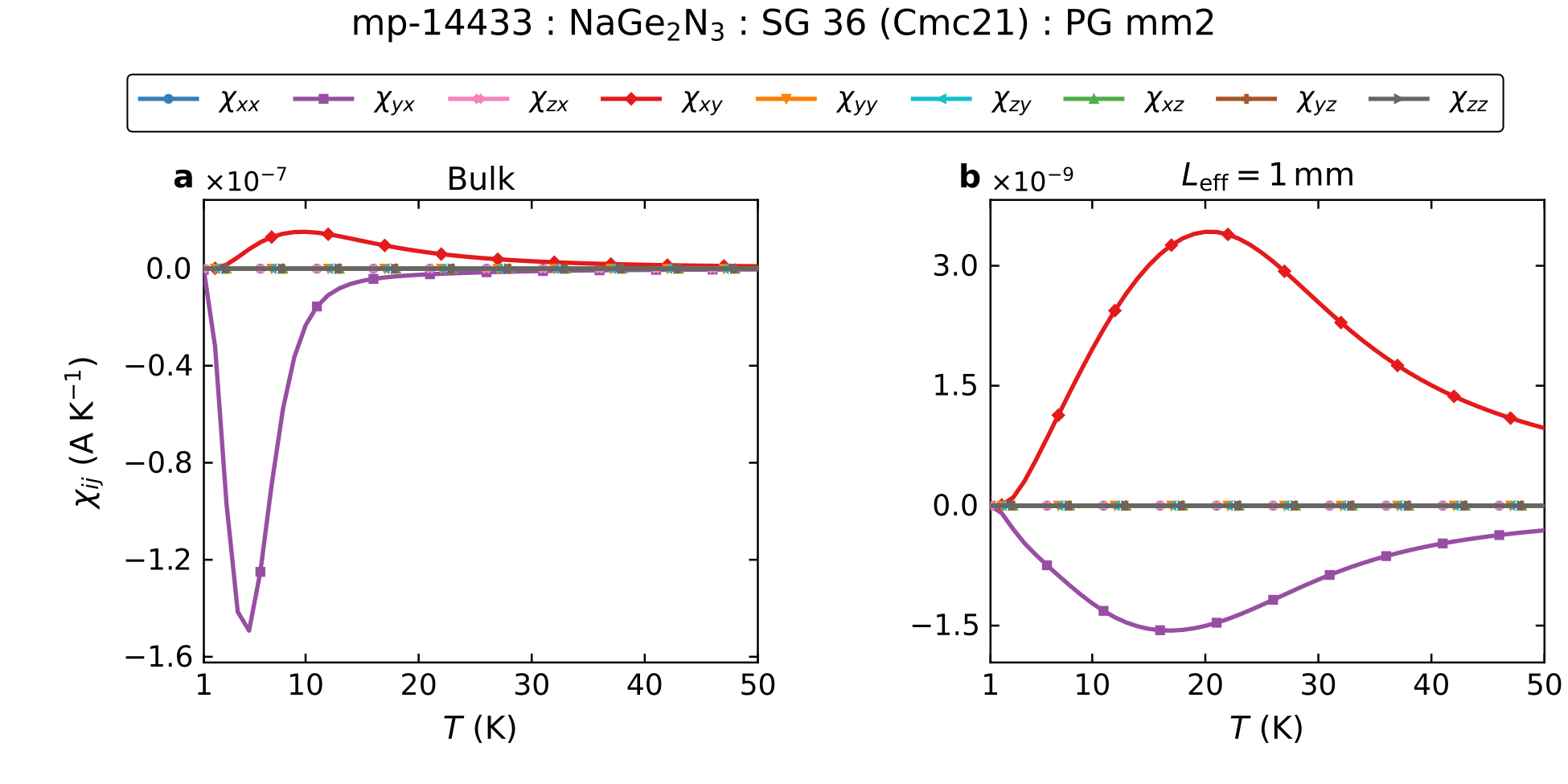}
  \caption{Temperature dependence of the phonon magnetic  susceptibility  of $\mathrm{NaGe_{2}N_{3}}$ (\texttt{mp-14433}) in SG 36 (see Table~\ref{tab:ideal-transport}). The left and right panels show the nine signed components of $\chi_{ij}$ for bulk and $L_{\rm eff} = 1$\,mm, respectively. Colors and markers distinguish the tensor components.}
  \label{fig:ideal-chi-mp-14433}
  \end{figure}

\begin{figure}[!p]
  \centering
  \includegraphics[width=\linewidth]{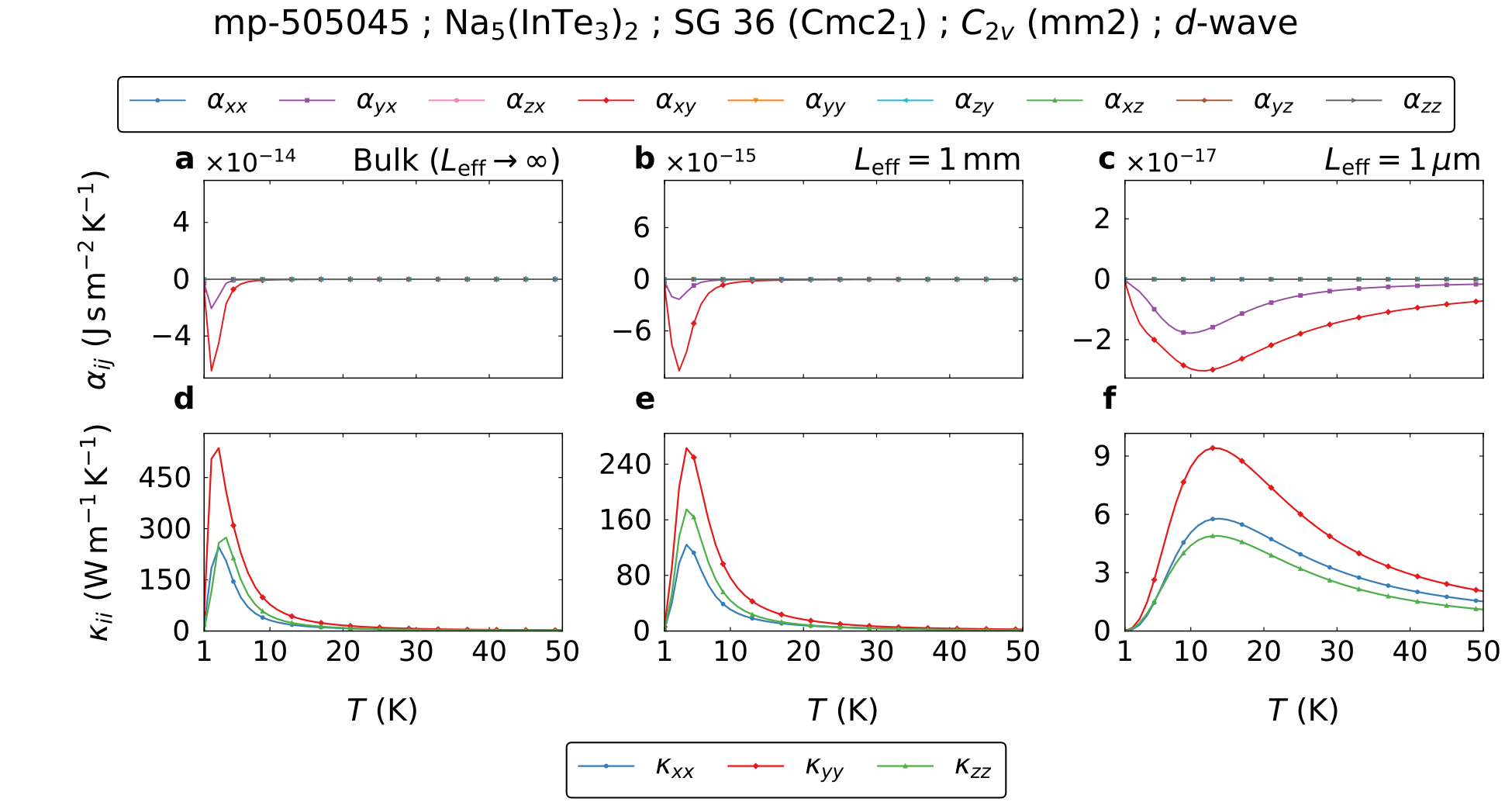}
  \caption{Temperature dependence of the phonon Edelstein susceptibility and lattice thermal conductivity of $\mathrm{Na_{5}(InTe_{3})_{2}}$ (\texttt{mp-505045}) in SG 36 (see Table~\ref{tab:ideal-transport}). (a)--(c) Signed components of the phonon Edelstein tensor $\alpha_{ij}$ for bulk, $L_{\rm eff} = 1$\,mm, and $L_{\rm eff} = 1$\,$\mu$m, respectively. (d)--(f) Diagonal lattice thermal conductivity components $\kappa_{xx}$, $\kappa_{yy}$, and $\kappa_{zz}$ for the same sizes. Colors and markers distinguish the tensor components.}
  \label{fig:response-mp-505045}
  \end{figure}

\begin{figure}[!p]
  \centering
  \includegraphics[width=\linewidth]{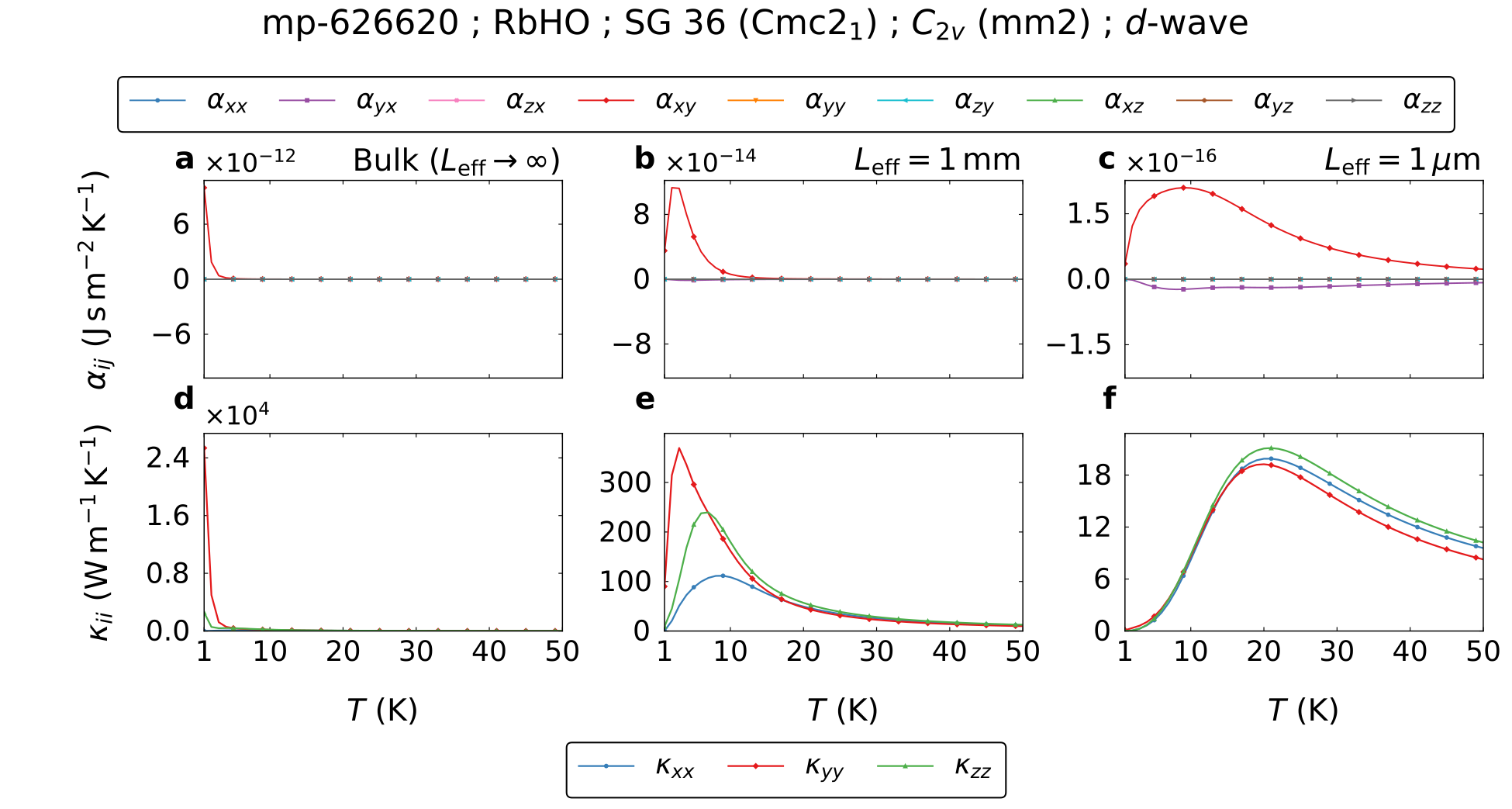}
  \caption{Temperature dependence of the phonon Edelstein susceptibility and lattice thermal conductivity of $\mathrm{RbHO}$ (\texttt{mp-626620}) in SG 36 (see Table~\ref{tab:ideal-transport}). (a)--(c) Signed components of the phonon Edelstein tensor $\alpha_{ij}$ for bulk, $L_{\rm eff} = 1$\,mm, and $L_{\rm eff} = 1$\,$\mu$m, respectively. (d)--(f) Diagonal lattice thermal conductivity components $\kappa_{xx}$, $\kappa_{yy}$, and $\kappa_{zz}$ for the same sizes. Colors and markers distinguish the tensor components.}
  \label{fig:response-mp-626620}
  \end{figure}

\begin{figure}[!p]
  \centering
  \includegraphics[width=\linewidth]{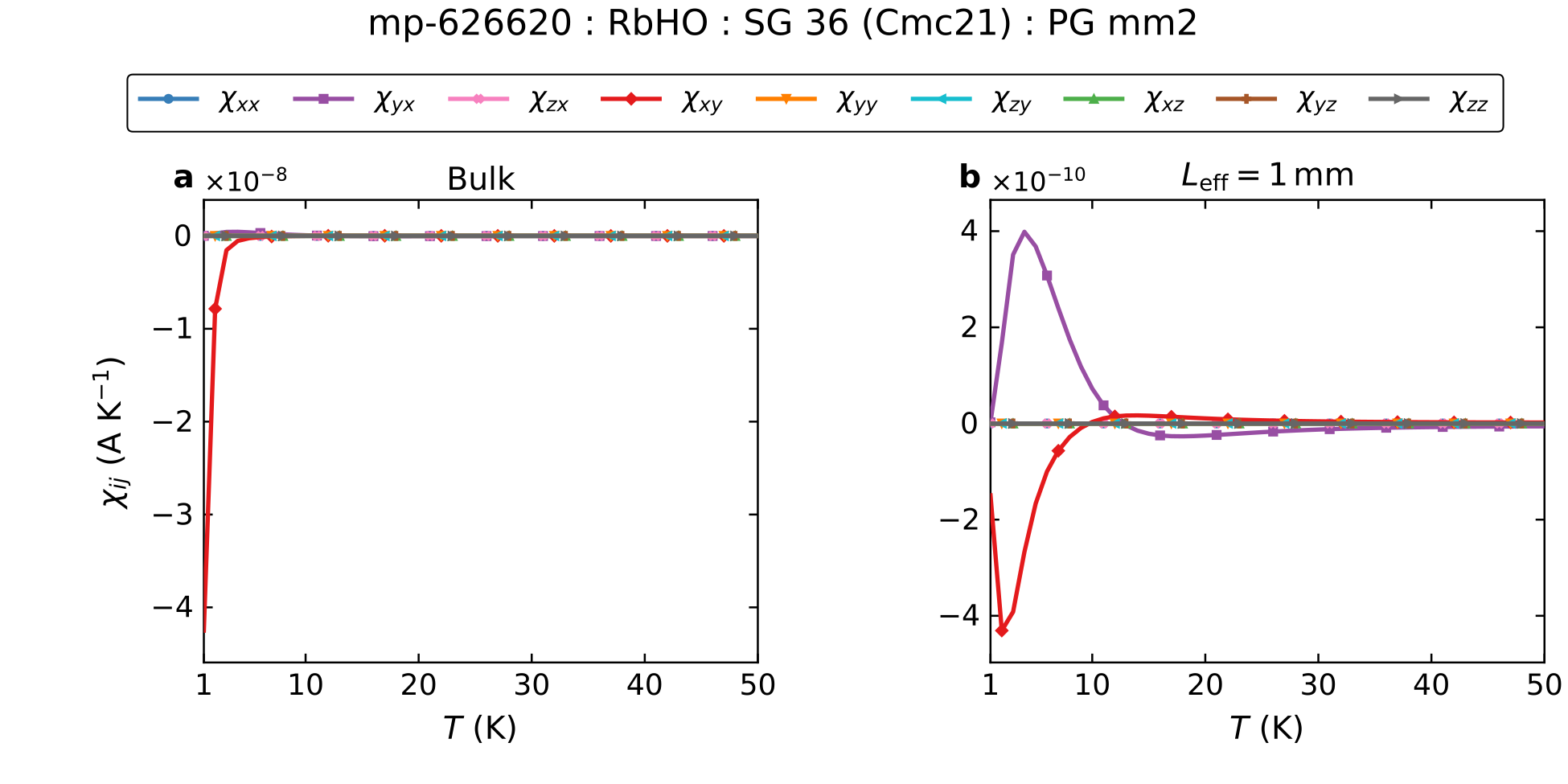}
  \caption{Temperature dependence of the phonon magnetic  susceptibility  of $\mathrm{RbHO}$ (\texttt{mp-626620}) in SG 36 (see Table~\ref{tab:ideal-transport}). The left and right panels show the nine signed components of $\chi_{ij}$ for bulk and $L_{\rm eff} = 1$\,mm, respectively. Colors and markers distinguish the tensor components.}
  \label{fig:ideal-chi-mp-626620}
  \end{figure}

\begin{figure}[!p]
  \centering
  \includegraphics[width=\linewidth]{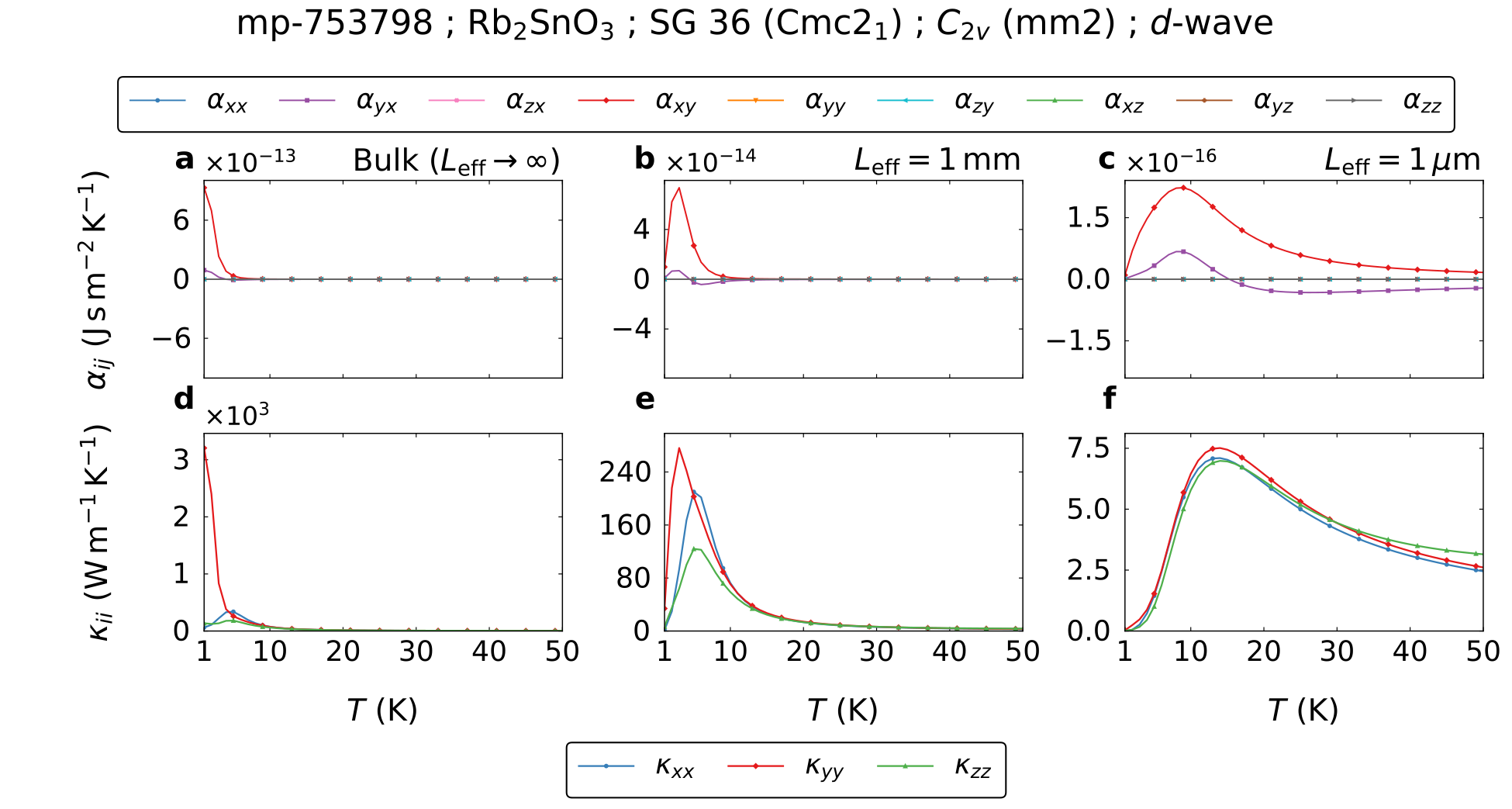}
  \caption{Temperature dependence of the phonon Edelstein susceptibility and lattice thermal conductivity of $\mathrm{Rb_{2}SnO_{3}}$ (\texttt{mp-753798}) in SG 36 (see Table~\ref{tab:ideal-transport}). (a)--(c) Signed components of the phonon Edelstein tensor $\alpha_{ij}$ for bulk, $L_{\rm eff} = 1$\,mm, and $L_{\rm eff} = 1$\,$\mu$m, respectively. (d)--(f) Diagonal lattice thermal conductivity components $\kappa_{xx}$, $\kappa_{yy}$, and $\kappa_{zz}$ for the same sizes. Colors and markers distinguish the tensor components.}
  \label{fig:response-mp-753798}
  \end{figure}

\begin{figure}[!p]
  \centering
  \includegraphics[width=\linewidth]{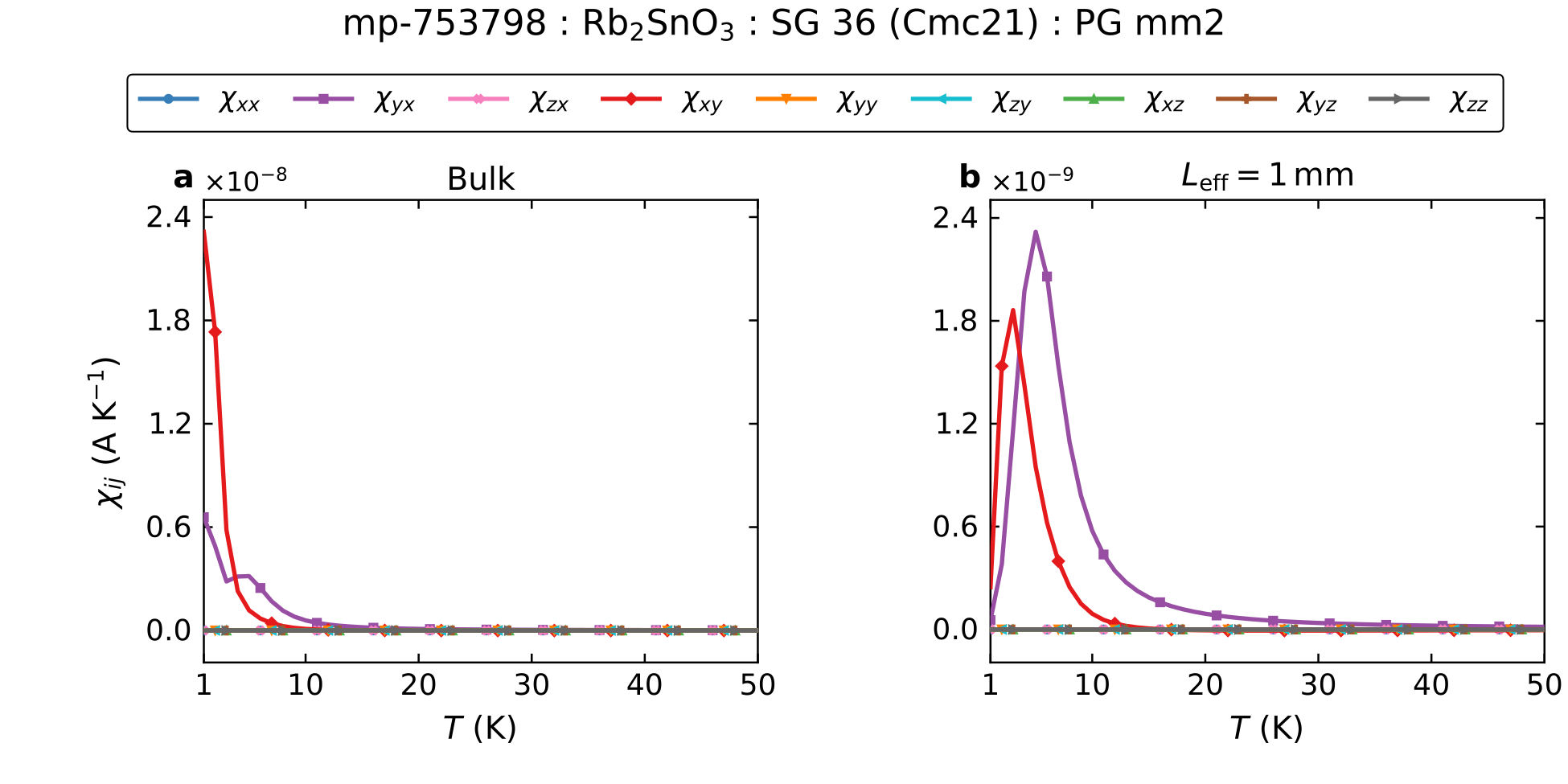}
  \caption{Temperature dependence of the phonon magnetic  susceptibility  of $\mathrm{Rb_{2}SnO_{3}}$ (\texttt{mp-753798}) in SG 36 (see Table~\ref{tab:ideal-transport}). The left and right panels show the nine signed components of $\chi_{ij}$ for bulk and $L_{\rm eff} = 1$\,mm, respectively. Colors and markers distinguish the tensor components.}
  \label{fig:ideal-chi-mp-753798}
  \end{figure}

\begin{figure}[!p]
  \centering
  \includegraphics[width=\linewidth]{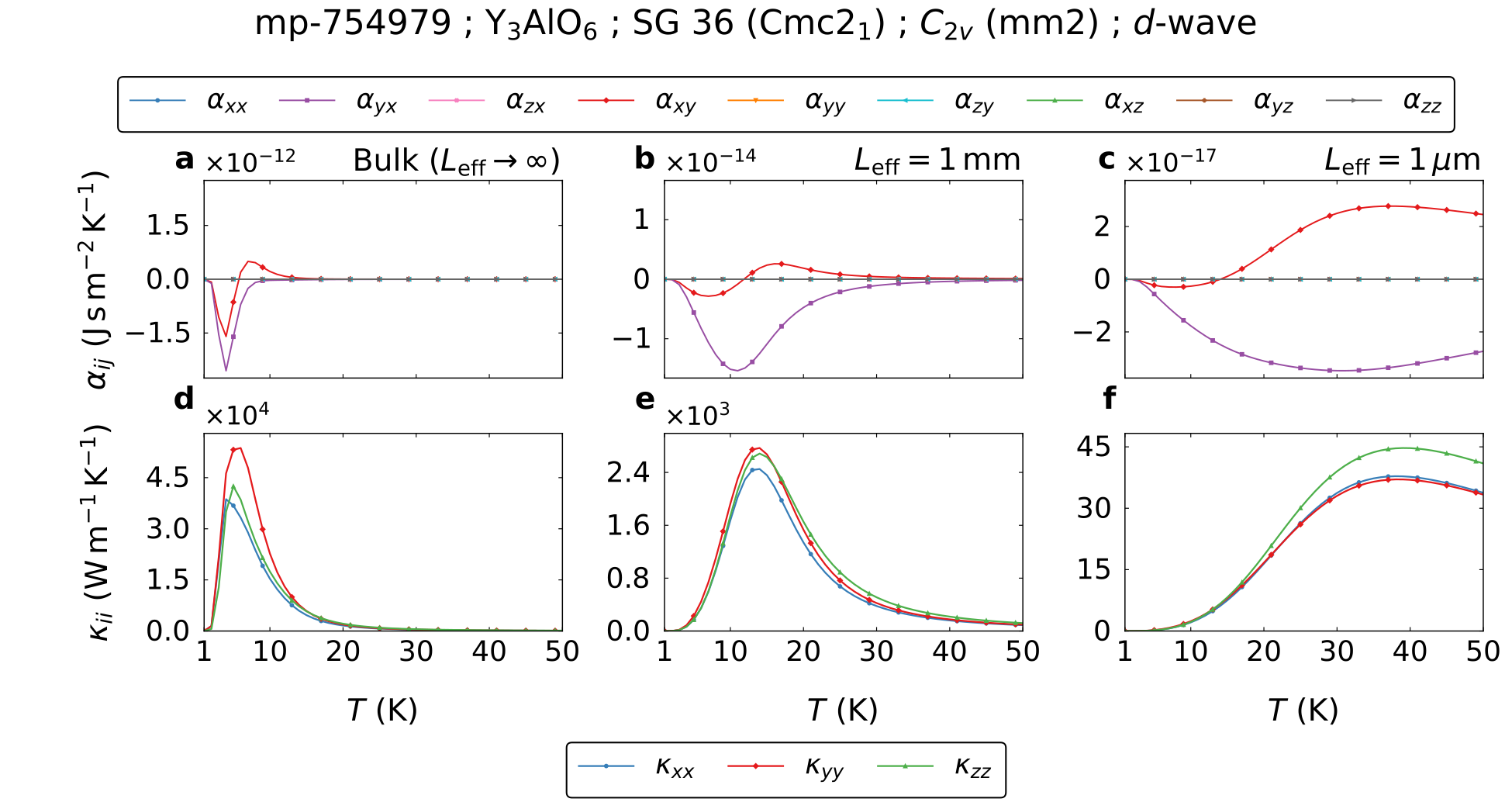}
  \caption{Temperature dependence of the phonon Edelstein susceptibility and lattice thermal conductivity of $\mathrm{Y_{3}AlO_{6}}$ (\texttt{mp-754979}) in SG 36 (see Table~\ref{tab:ideal-transport}). (a)--(c) Signed components of the phonon Edelstein tensor $\alpha_{ij}$ for bulk, $L_{\rm eff} = 1$\,mm, and $L_{\rm eff} = 1$\,$\mu$m, respectively. (d)--(f) Diagonal lattice thermal conductivity components $\kappa_{xx}$, $\kappa_{yy}$, and $\kappa_{zz}$ for the same sizes. Colors and markers distinguish the tensor components.}
  \label{fig:response-mp-754979}
  \end{figure}

\begin{figure}[!p]
  \centering
  \includegraphics[width=\linewidth]{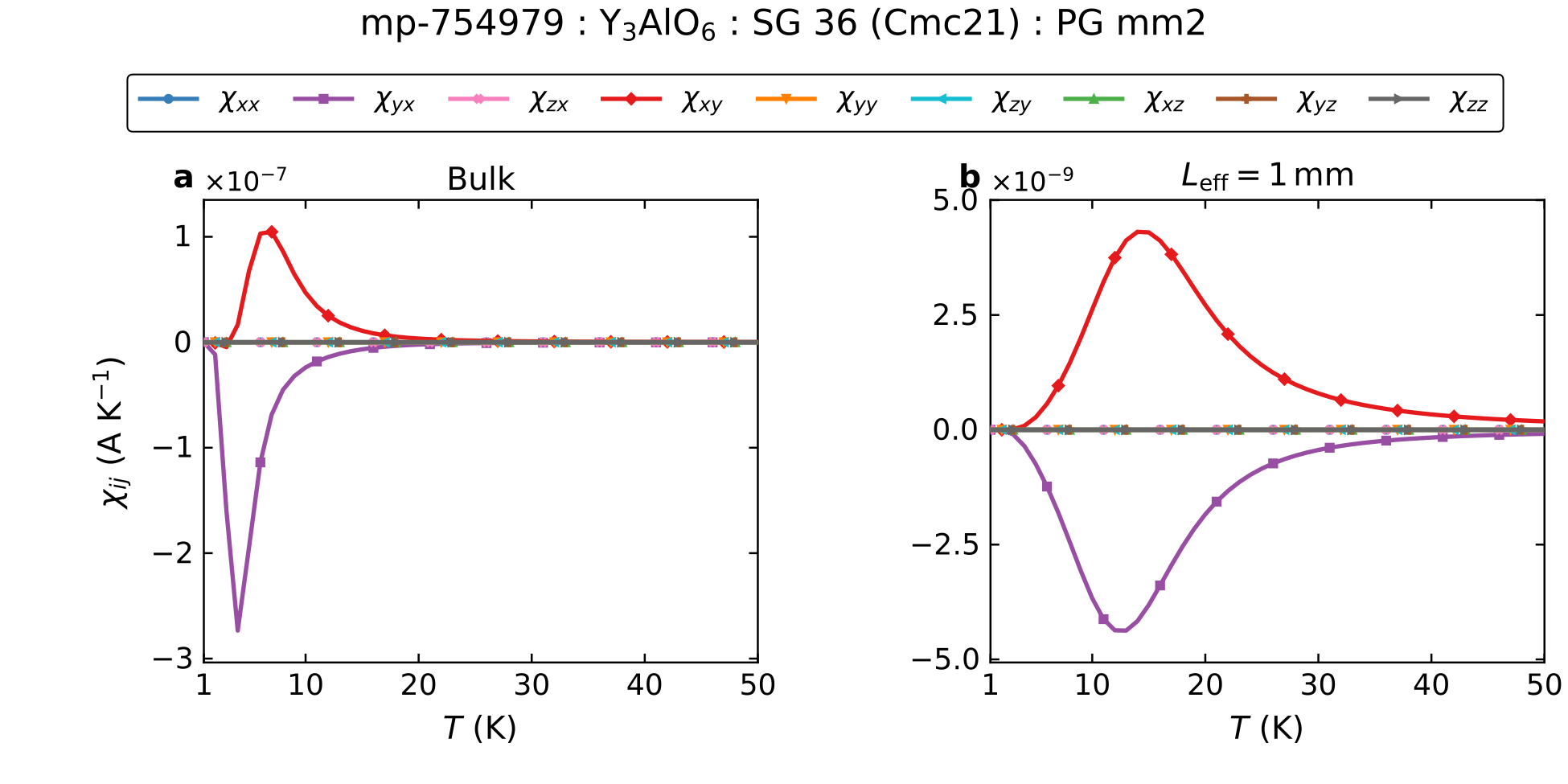}
  \caption{Temperature dependence of the phonon magnetic  susceptibility  of $\mathrm{Y_{3}AlO_{6}}$ (\texttt{mp-754979}) in SG 36 (see Table~\ref{tab:ideal-transport}). The left and right panels show the nine signed components of $\chi_{ij}$ for bulk and $L_{\rm eff} = 1$\,mm, respectively. Colors and markers distinguish the tensor components.}
  \label{fig:ideal-chi-mp-754979}
  \end{figure}

\begin{figure}[!p]
  \centering
  \includegraphics[width=\linewidth]{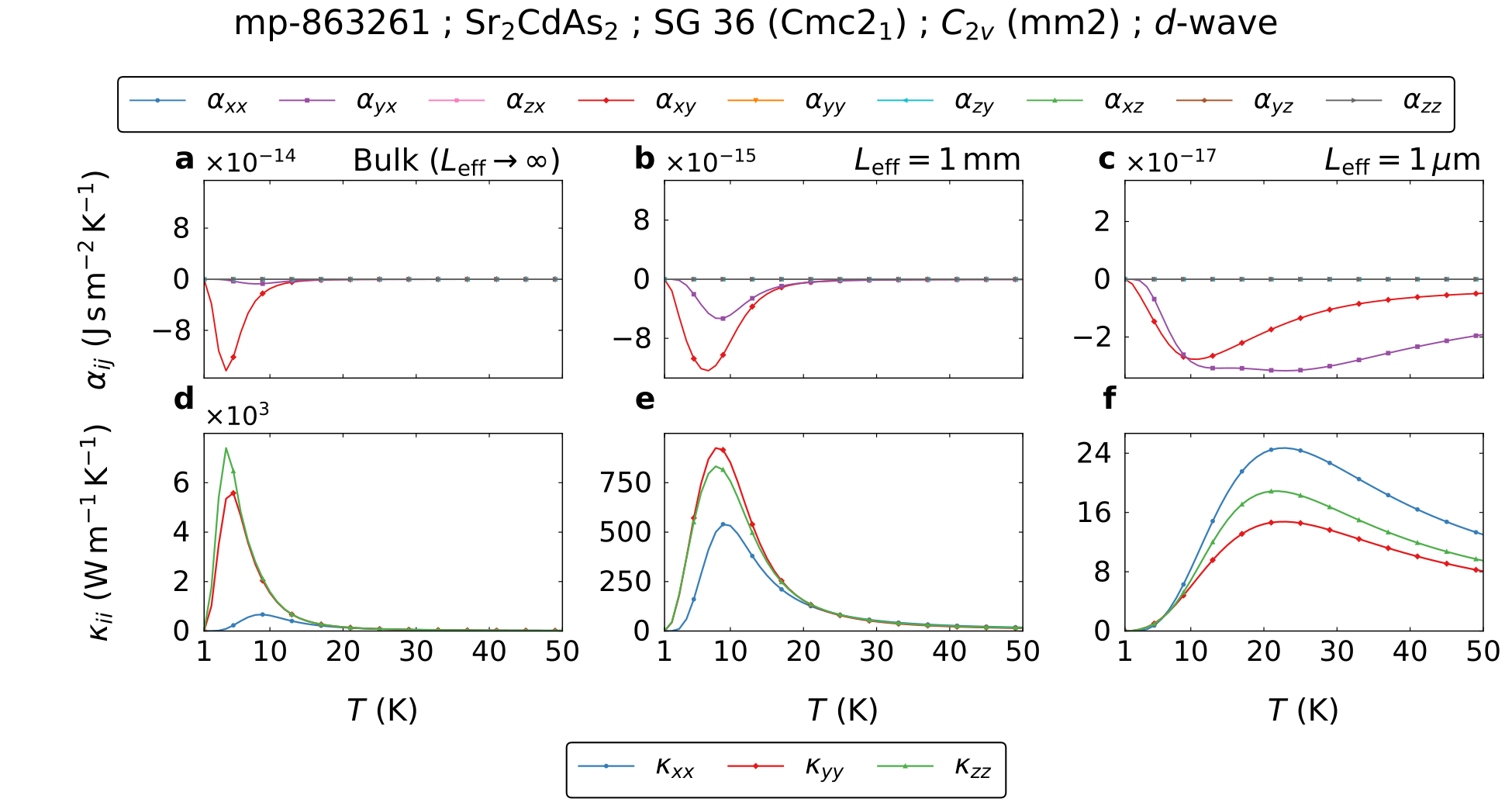}
  \caption{Temperature dependence of the phonon Edelstein susceptibility and lattice thermal conductivity of $\mathrm{Sr_{2}CdAs_{2}}$ (\texttt{mp-863261}) in SG 36 (see Table~\ref{tab:ideal-transport}). (a)--(c) Signed components of the phonon Edelstein tensor $\alpha_{ij}$ for bulk, $L_{\rm eff} = 1$\,mm, and $L_{\rm eff} = 1$\,$\mu$m, respectively. (d)--(f) Diagonal lattice thermal conductivity components $\kappa_{xx}$, $\kappa_{yy}$, and $\kappa_{zz}$ for the same sizes. Colors and markers distinguish the tensor components.}
  \label{fig:response-mp-863261}
  \end{figure}

\begin{figure}[!p]
  \centering
  \includegraphics[width=\linewidth]{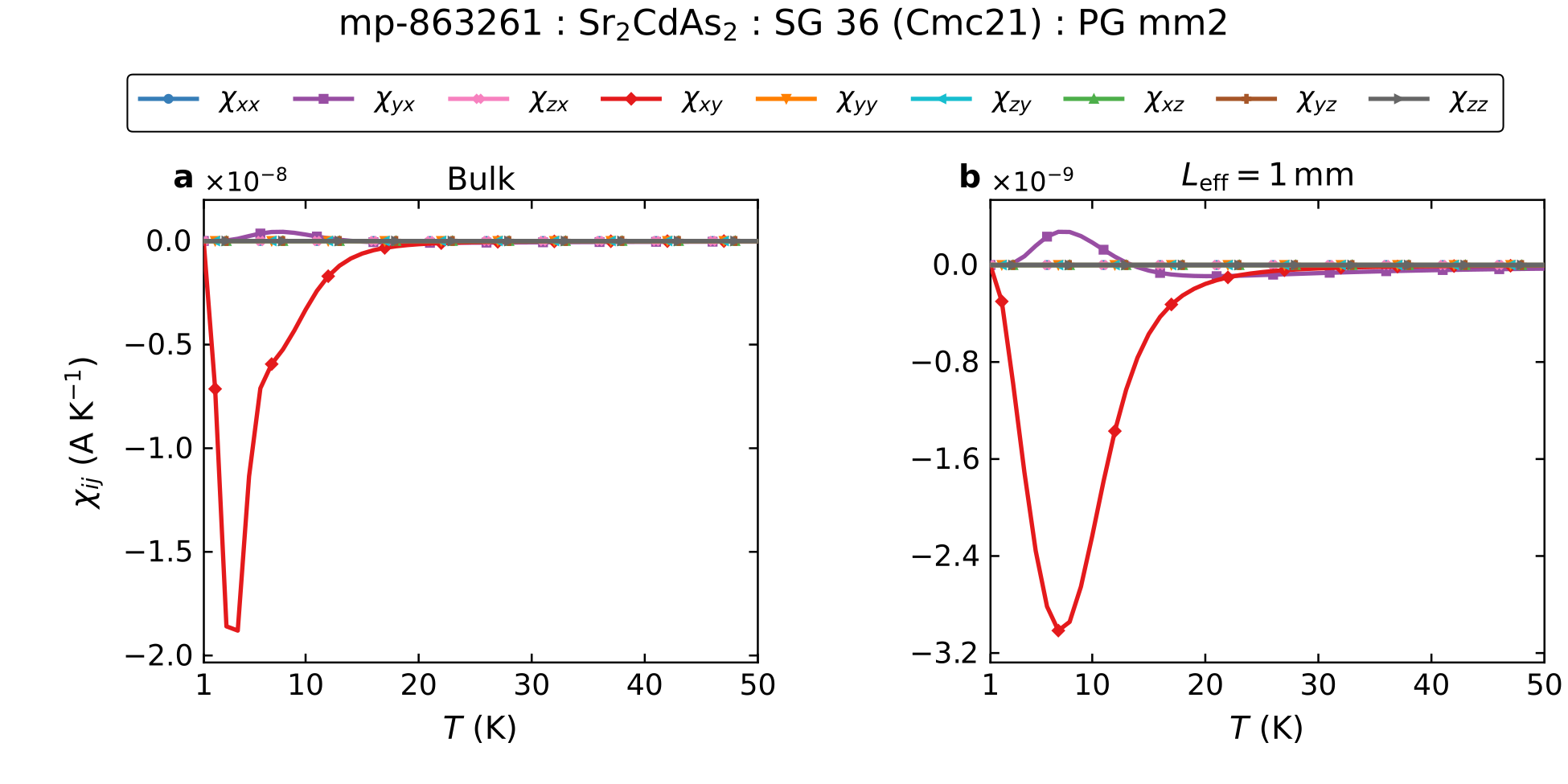}
  \caption{Temperature dependence of the phonon magnetic  susceptibility  of $\mathrm{Sr_{2}CdAs_{2}}$ (\texttt{mp-863261}) in SG 36 (see Table~\ref{tab:ideal-transport}). The left and right panels show the nine signed components of $\chi_{ij}$ for bulk and $L_{\rm eff} = 1$\,mm, respectively. Colors and markers distinguish the tensor components.}
  \label{fig:ideal-chi-mp-863261}
  \end{figure}

\begin{figure}[!p]
  \centering
  \includegraphics[width=\linewidth]{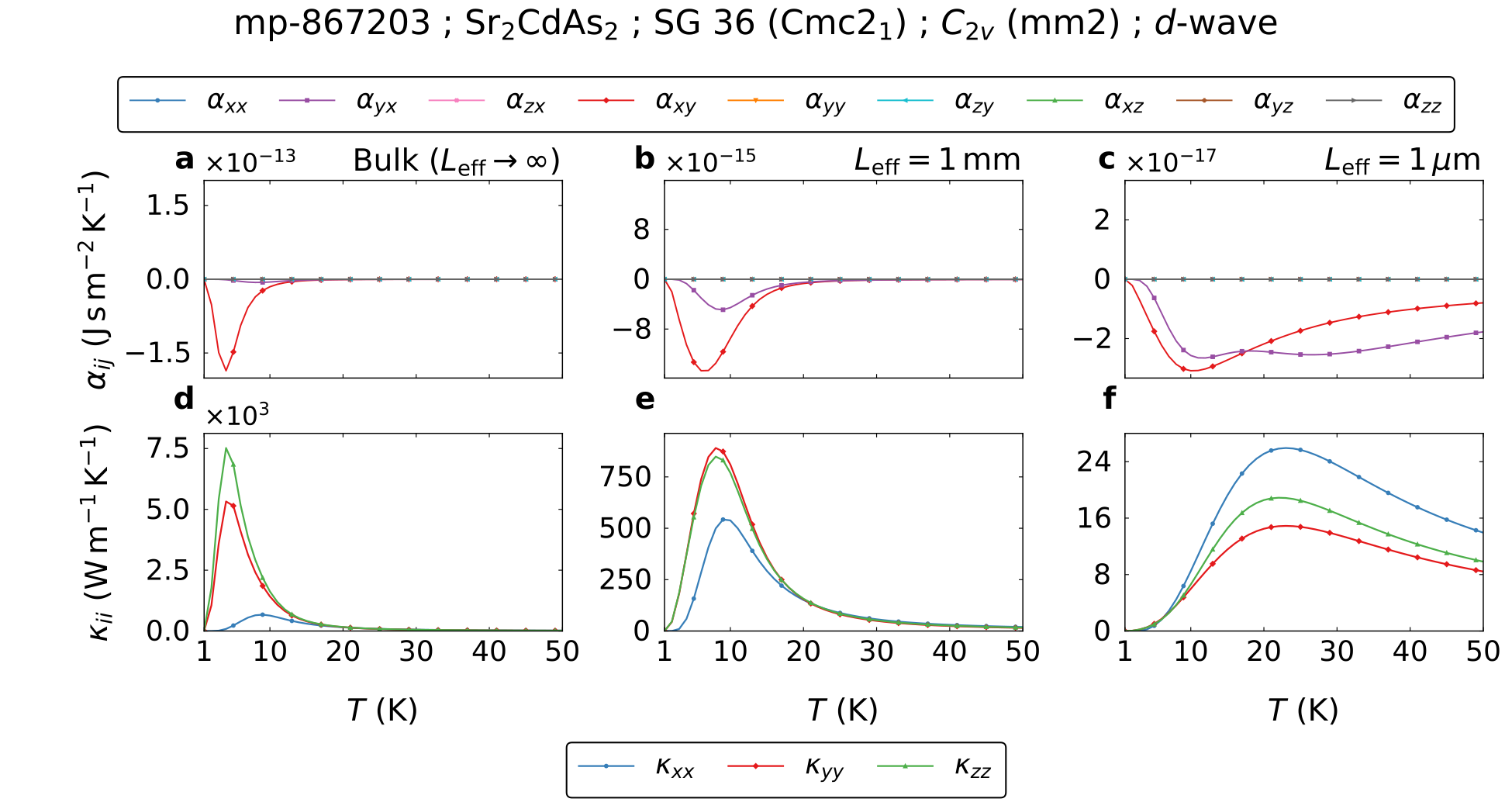}
  \caption{Temperature dependence of the phonon Edelstein susceptibility and lattice thermal conductivity of $\mathrm{Sr_{2}CdAs_{2}}$ (\texttt{mp-867203}) in SG 36 (see Table~\ref{tab:ideal-transport}). (a)--(c) Signed components of the phonon Edelstein tensor $\alpha_{ij}$ for bulk, $L_{\rm eff} = 1$\,mm, and $L_{\rm eff} = 1$\,$\mu$m, respectively. (d)--(f) Diagonal lattice thermal conductivity components $\kappa_{xx}$, $\kappa_{yy}$, and $\kappa_{zz}$ for the same sizes. Colors and markers distinguish the tensor components.}
  \label{fig:response-mp-867203}
  \end{figure}

\begin{figure}[!p]
  \centering
  \includegraphics[width=\linewidth]{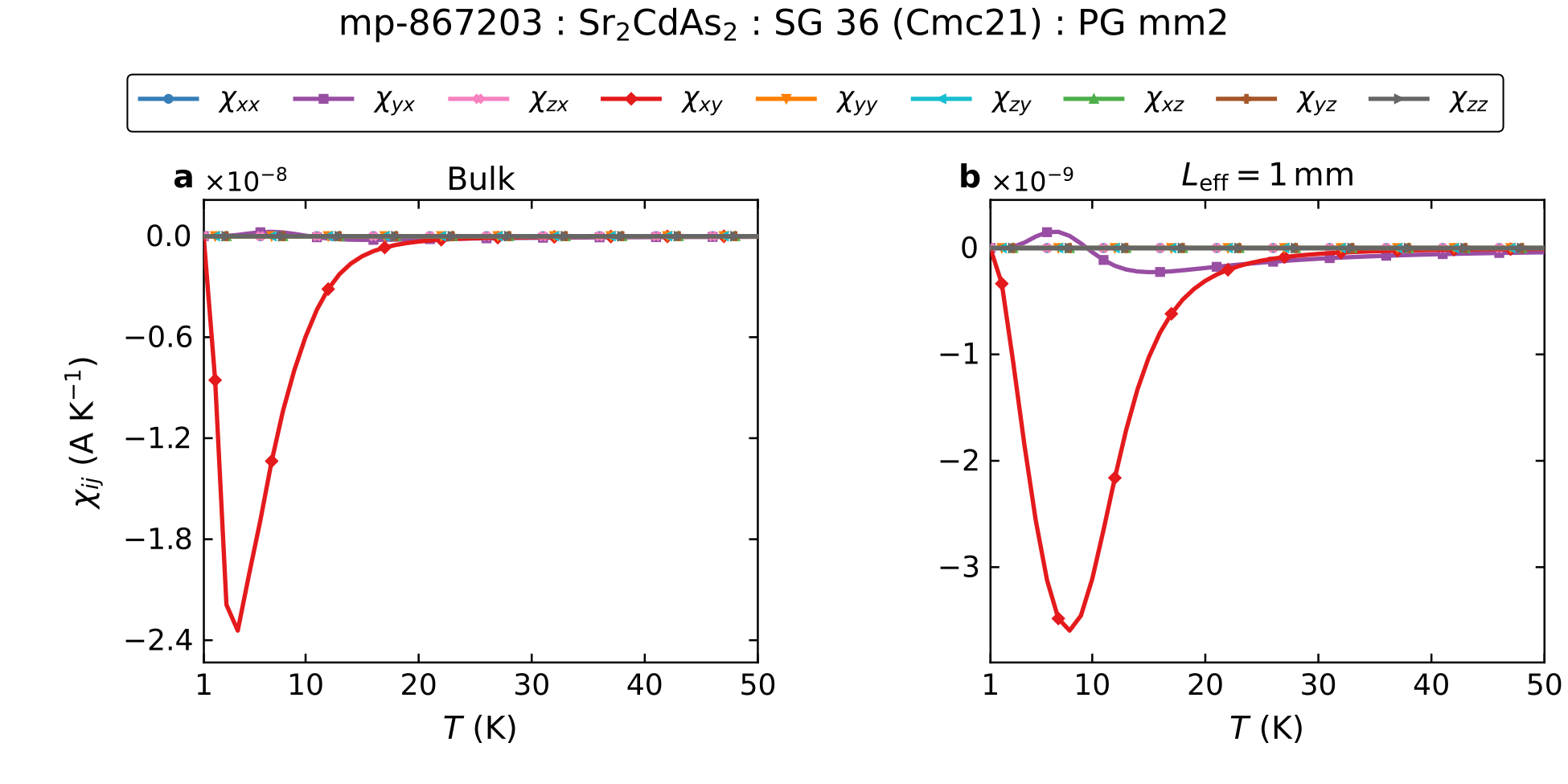}
  \caption{Temperature dependence of the phonon magnetic  susceptibility  of $\mathrm{Sr_{2}CdAs_{2}}$ (\texttt{mp-867203}) in SG 36 (see Table~\ref{tab:ideal-transport}). The left and right panels show the nine signed components of $\chi_{ij}$ for bulk and $L_{\rm eff} = 1$\,mm, respectively. Colors and markers distinguish the tensor components.}
  \label{fig:ideal-chi-mp-867203}
  \end{figure}

\begin{figure}[!p]
  \centering
  \includegraphics[width=\linewidth]{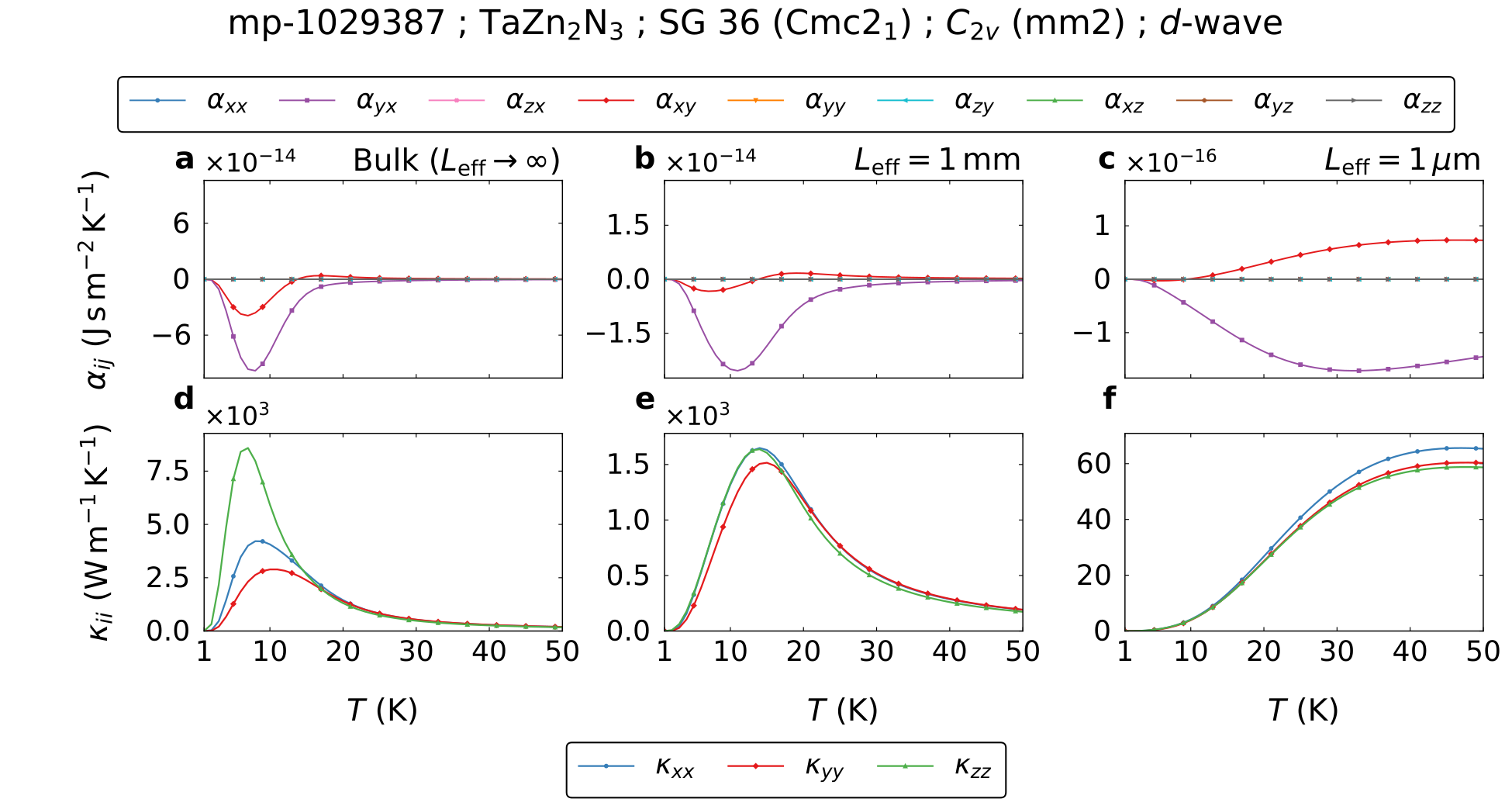}
  \caption{Temperature dependence of the phonon Edelstein susceptibility and lattice thermal conductivity of $\mathrm{TaZn_{2}N_{3}}$ (\texttt{mp-1029387}) in SG 36 (see Table~\ref{tab:ideal-transport}). (a)--(c) Signed components of the phonon Edelstein tensor $\alpha_{ij}$ for bulk, $L_{\rm eff} = 1$\,mm, and $L_{\rm eff} = 1$\,$\mu$m, respectively. (d)--(f) Diagonal lattice thermal conductivity components $\kappa_{xx}$, $\kappa_{yy}$, and $\kappa_{zz}$ for the same sizes. Colors and markers distinguish the tensor components.}
  \label{fig:response-mp-1029387}
  \end{figure}

\begin{figure}[!p]
  \centering
  \includegraphics[width=\linewidth]{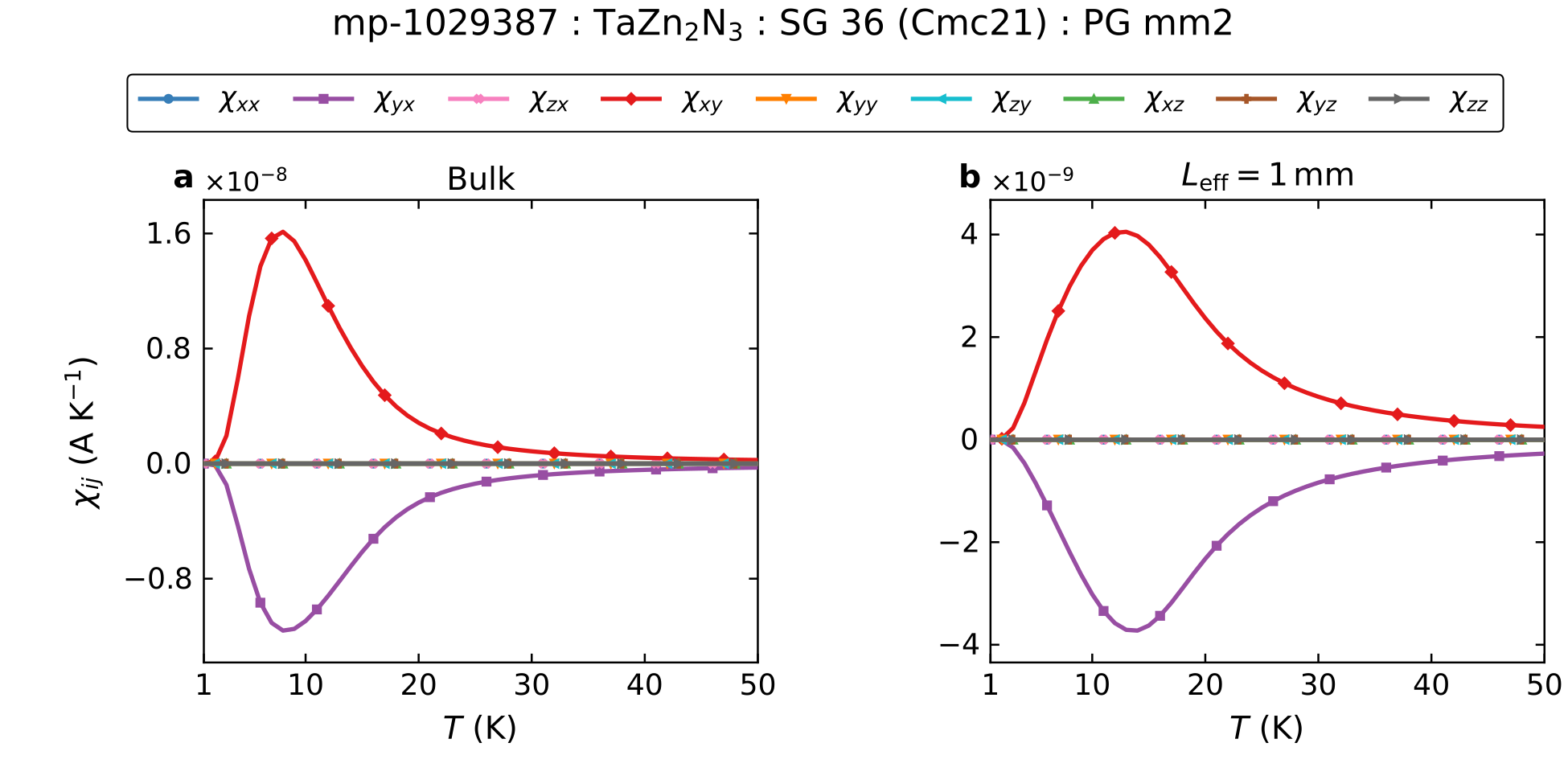}
  \caption{Temperature dependence of the phonon magnetic  susceptibility  of $\mathrm{TaZn_{2}N_{3}}$ (\texttt{mp-1029387}) in SG 36 (see Table~\ref{tab:ideal-transport}). The left and right panels show the nine signed components of $\chi_{ij}$ for bulk and $L_{\rm eff} = 1$\,mm, respectively. Colors and markers distinguish the tensor components.}
  \label{fig:ideal-chi-mp-1029387}
  \end{figure}

\begin{figure}[!p]
  \centering
  \includegraphics[width=\linewidth]{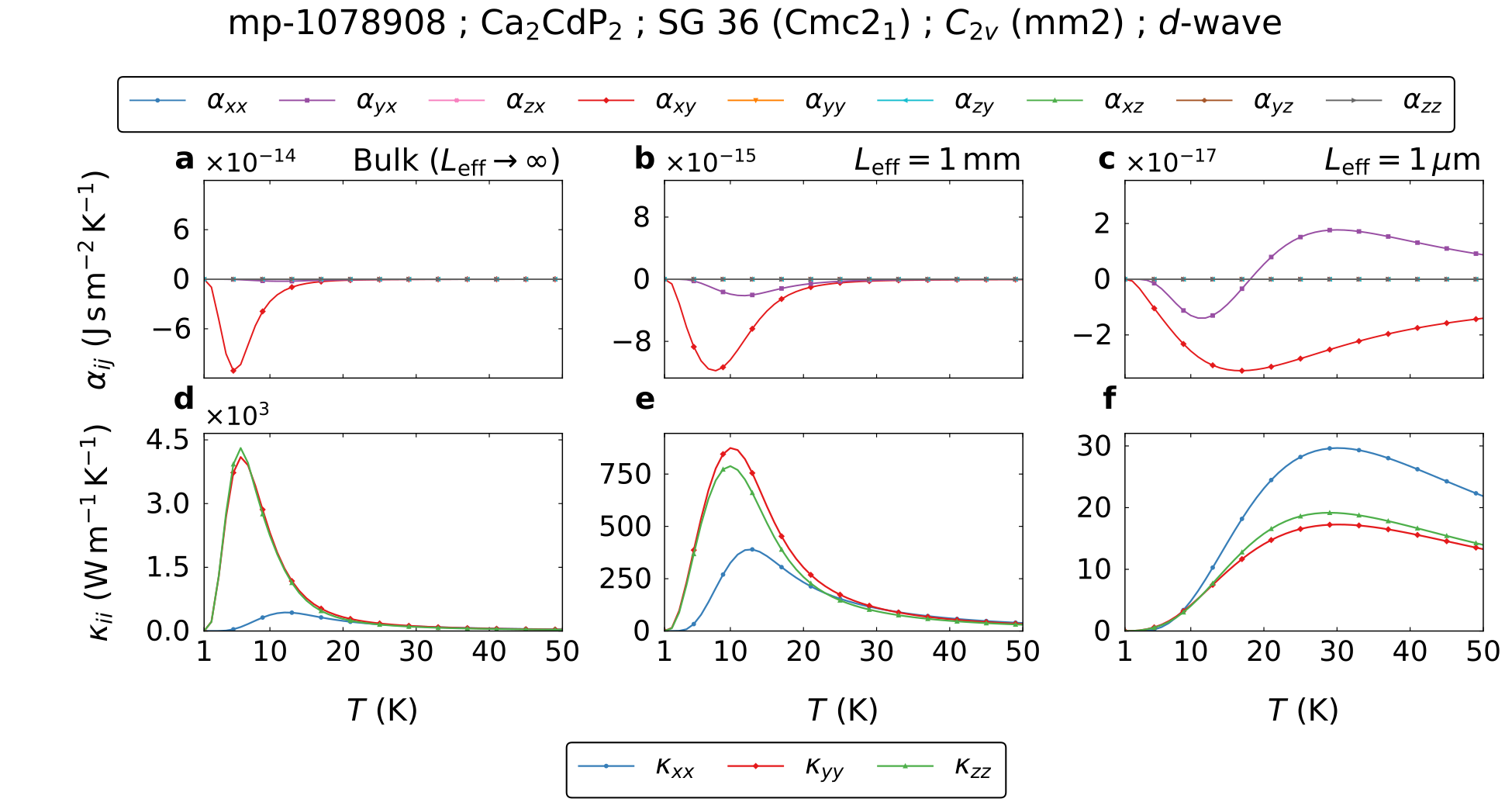}
  \caption{Temperature dependence of the phonon Edelstein susceptibility and lattice thermal conductivity of $\mathrm{Ca_{2}CdP_{2}}$ (\texttt{mp-1078908}) in SG 36 (see Table~\ref{tab:ideal-transport}). (a)--(c) Signed components of the phonon Edelstein tensor $\alpha_{ij}$ for bulk, $L_{\rm eff} = 1$\,mm, and $L_{\rm eff} = 1$\,$\mu$m, respectively. (d)--(f) Diagonal lattice thermal conductivity components $\kappa_{xx}$, $\kappa_{yy}$, and $\kappa_{zz}$ for the same sizes. Colors and markers distinguish the tensor components.}
  \label{fig:response-mp-1078908}
  \end{figure}

\begin{figure}[!p]
  \centering
  \includegraphics[width=\linewidth]{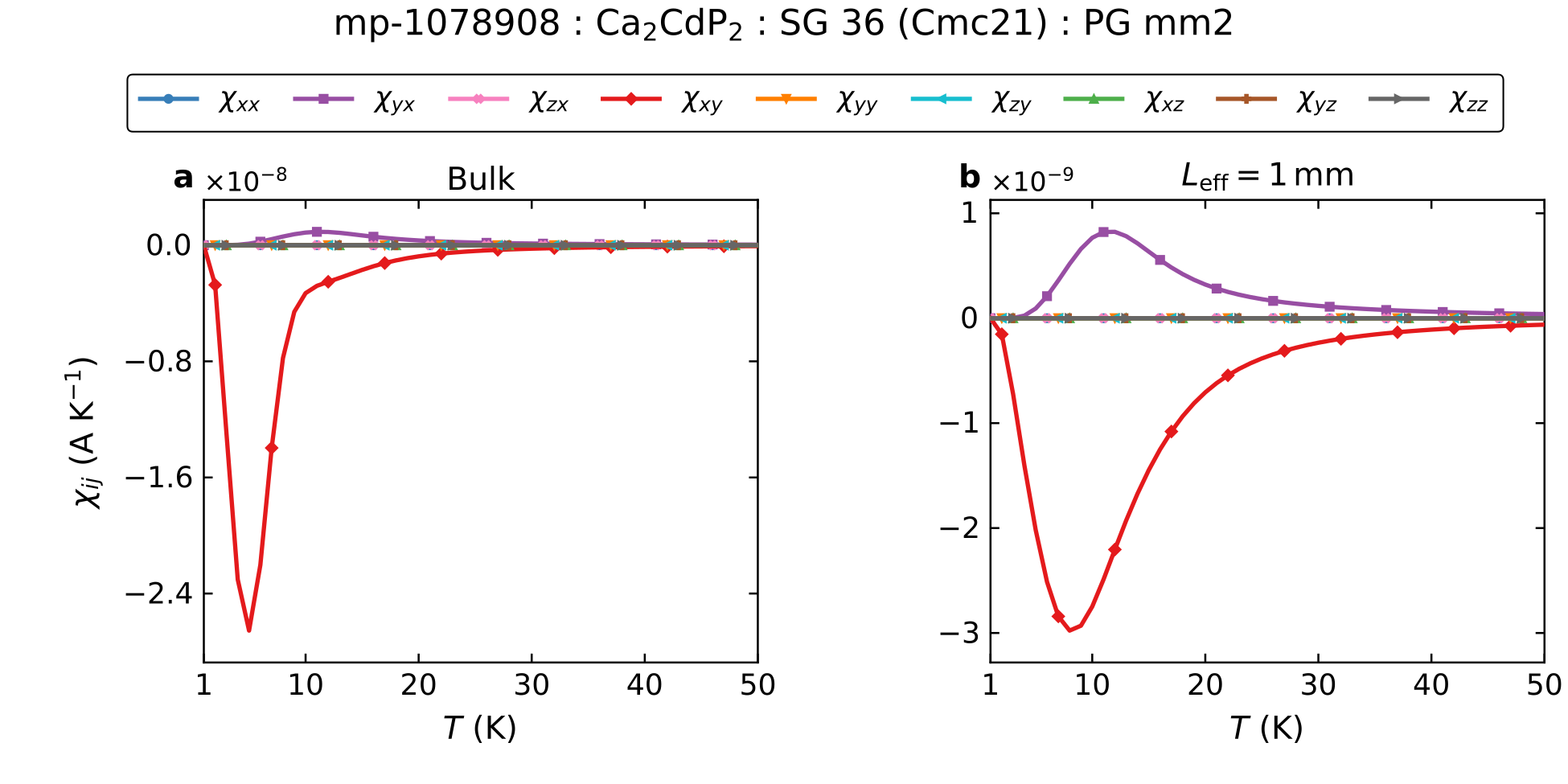}
  \caption{Temperature dependence of the phonon magnetic  susceptibility  of $\mathrm{Ca_{2}CdP_{2}}$ (\texttt{mp-1078908}) in SG 36 (see Table~\ref{tab:ideal-transport}). The left and right panels show the nine signed components of $\chi_{ij}$ for bulk and $L_{\rm eff} = 1$\,mm, respectively. Colors and markers distinguish the tensor components.}
  \label{fig:ideal-chi-mp-1078908}
  \end{figure}

\begin{figure}[!p]
  \centering
  \includegraphics[width=\linewidth]{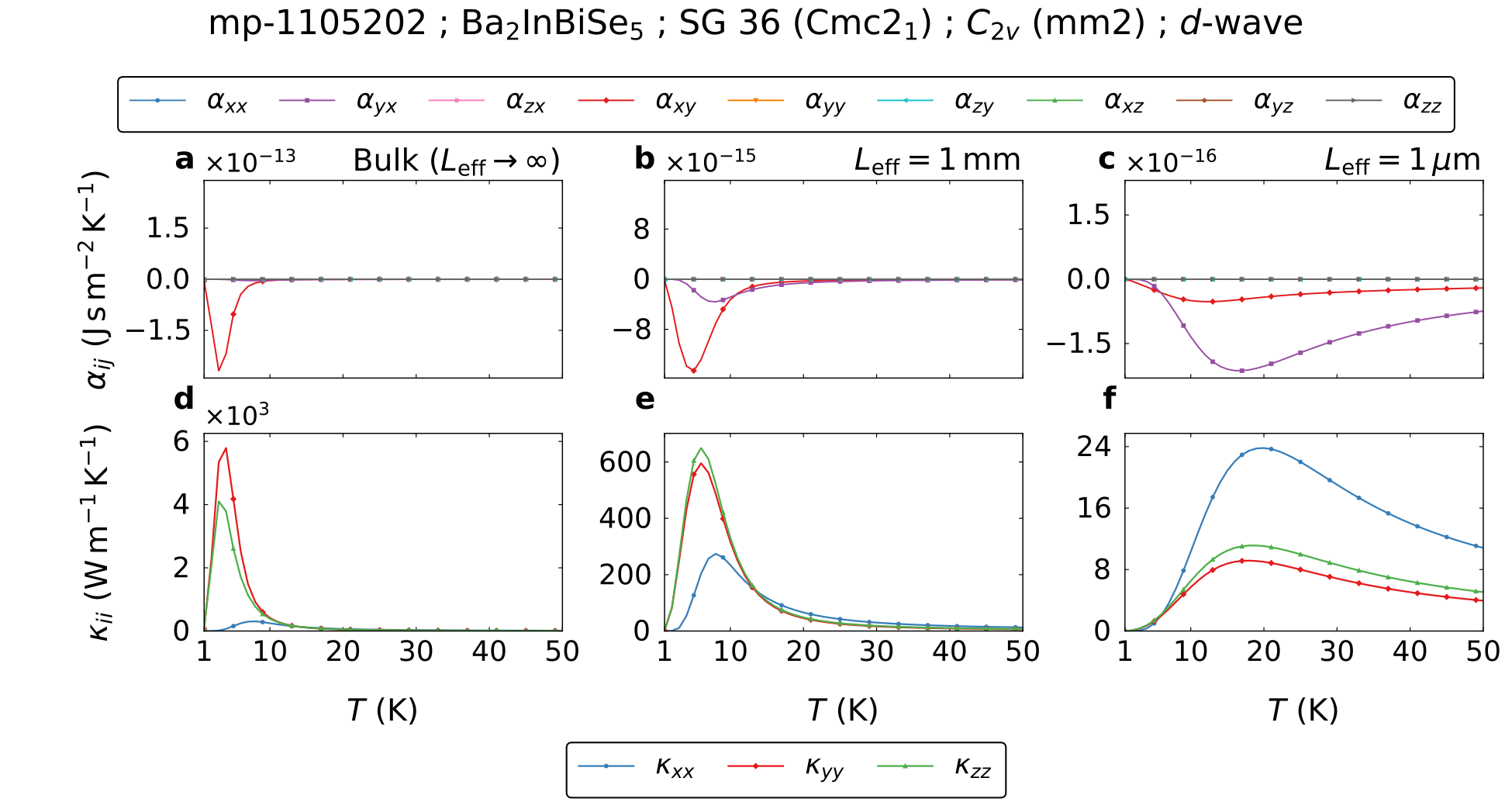}
  \caption{Temperature dependence of the phonon Edelstein susceptibility and lattice thermal conductivity of $\mathrm{Ba_{2}InBiSe_{5}}$ (\texttt{mp-1105202}) in SG 36 (see Table~\ref{tab:ideal-transport}). (a)--(c) Signed components of the phonon Edelstein tensor $\alpha_{ij}$ for bulk, $L_{\rm eff} = 1$\,mm, and $L_{\rm eff} = 1$\,$\mu$m, respectively. (d)--(f) Diagonal lattice thermal conductivity components $\kappa_{xx}$, $\kappa_{yy}$, and $\kappa_{zz}$ for the same sizes. Colors and markers distinguish the tensor components.}
  \label{fig:response-mp-1105202}
  \end{figure}

\begin{figure}[!p]
  \centering
  \includegraphics[width=\linewidth]{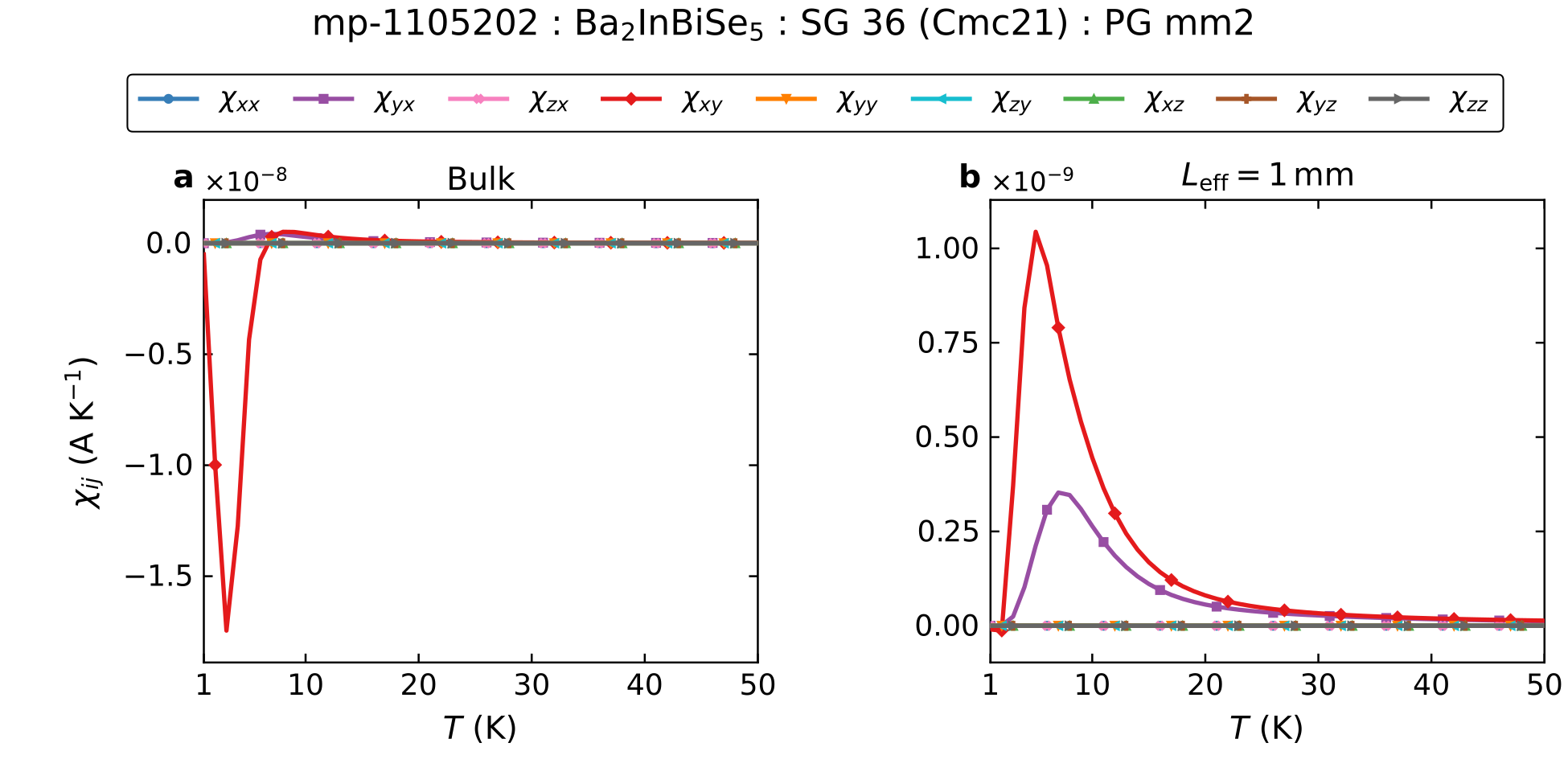}
  \caption{Temperature dependence of the phonon magnetic  susceptibility  of $\mathrm{Ba_{2}InBiSe_{5}}$ (\texttt{mp-1105202}) in SG 36 (see Table~\ref{tab:ideal-transport}). The left and right panels show the nine signed components of $\chi_{ij}$ for bulk and $L_{\rm eff} = 1$\,mm, respectively. Colors and markers distinguish the tensor components.}
  \label{fig:ideal-chi-mp-1105202}
  \end{figure}

\begin{figure}[!p]
  \centering
  \includegraphics[width=\linewidth]{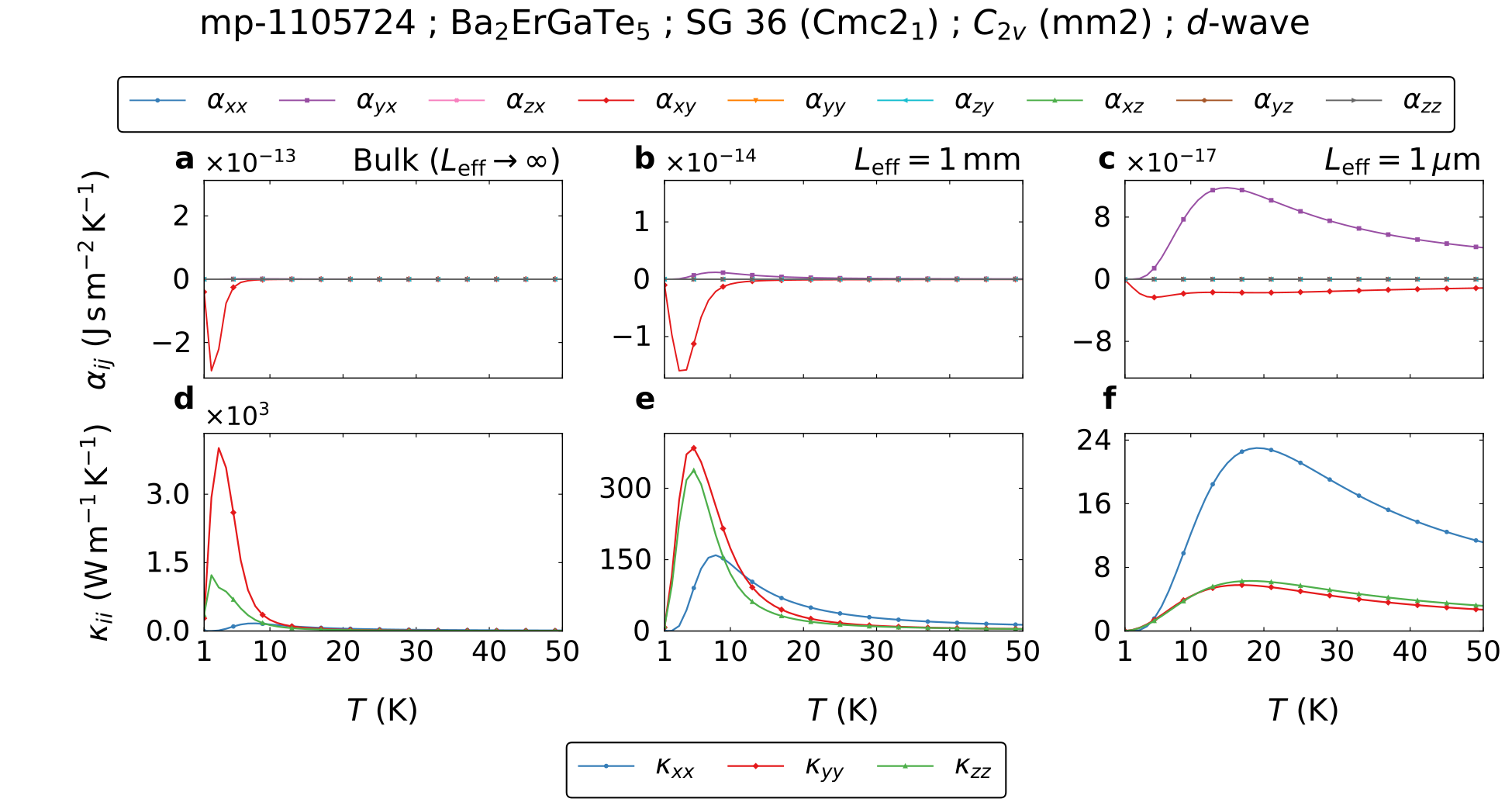}
  \caption{Temperature dependence of the phonon Edelstein susceptibility and lattice thermal conductivity of $\mathrm{Ba_{2}ErGaTe_{5}}$ (\texttt{mp-1105724}) in SG 36 (see Table~\ref{tab:ideal-transport}). (a)--(c) Signed components of the phonon Edelstein tensor $\alpha_{ij}$ for bulk, $L_{\rm eff} = 1$\,mm, and $L_{\rm eff} = 1$\,$\mu$m, respectively. (d)--(f) Diagonal lattice thermal conductivity components $\kappa_{xx}$, $\kappa_{yy}$, and $\kappa_{zz}$ for the same sizes. Colors and markers distinguish the tensor components.}
  \label{fig:response-mp-1105724}
  \end{figure}

\begin{figure}[!p]
  \centering
  \includegraphics[width=\linewidth]{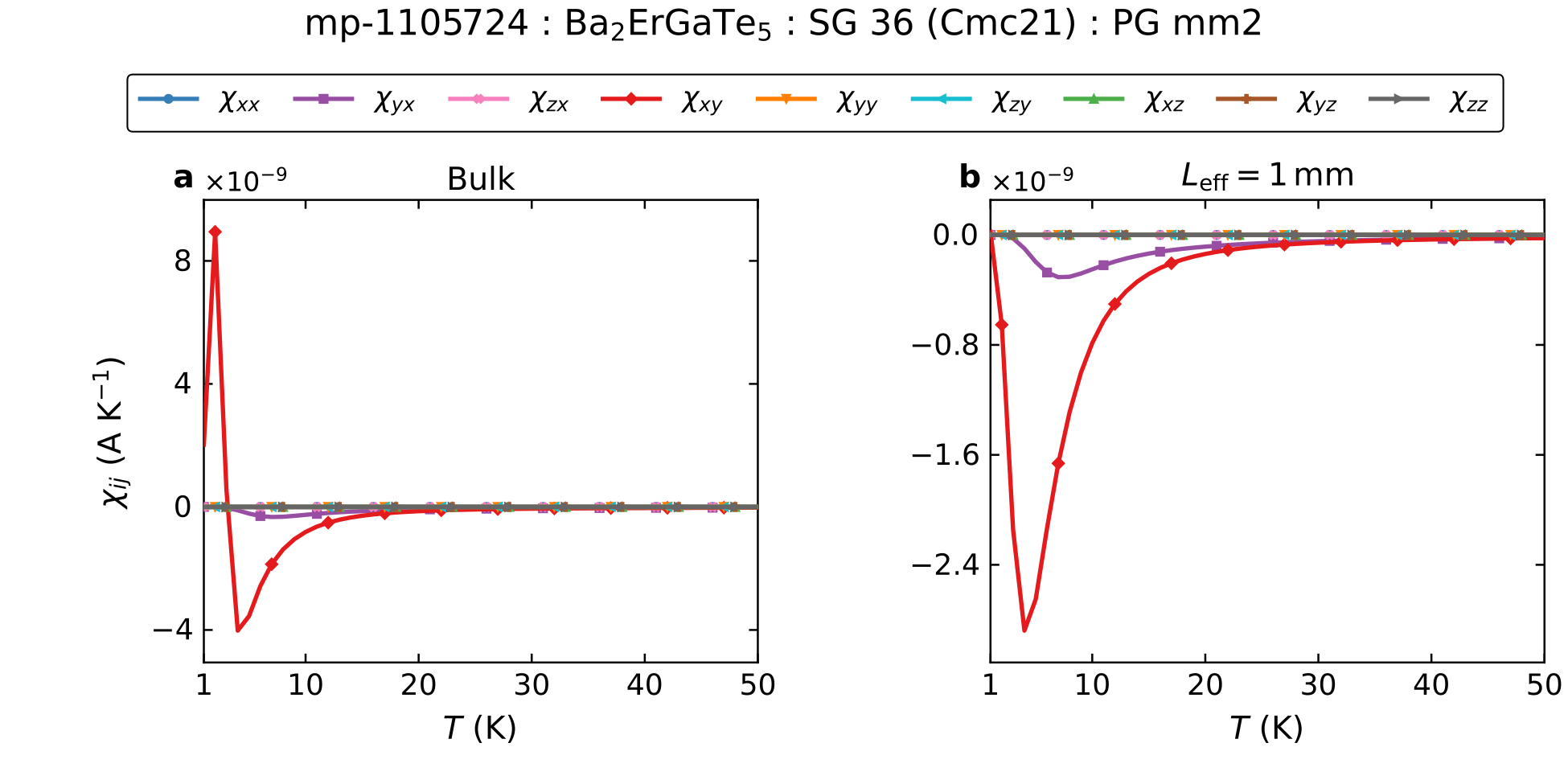}
  \caption{Temperature dependence of the phonon magnetic  susceptibility  of $\mathrm{Ba_{2}ErGaTe_{5}}$ (\texttt{mp-1105724}) in SG 36 (see Table~\ref{tab:ideal-transport}). The left and right panels show the nine signed components of $\chi_{ij}$ for bulk and $L_{\rm eff} = 1$\,mm, respectively. Colors and markers distinguish the tensor components.}
  \label{fig:ideal-chi-mp-1105724}
  \end{figure}

\begin{figure}[!p]
  \centering
  \includegraphics[width=\linewidth]{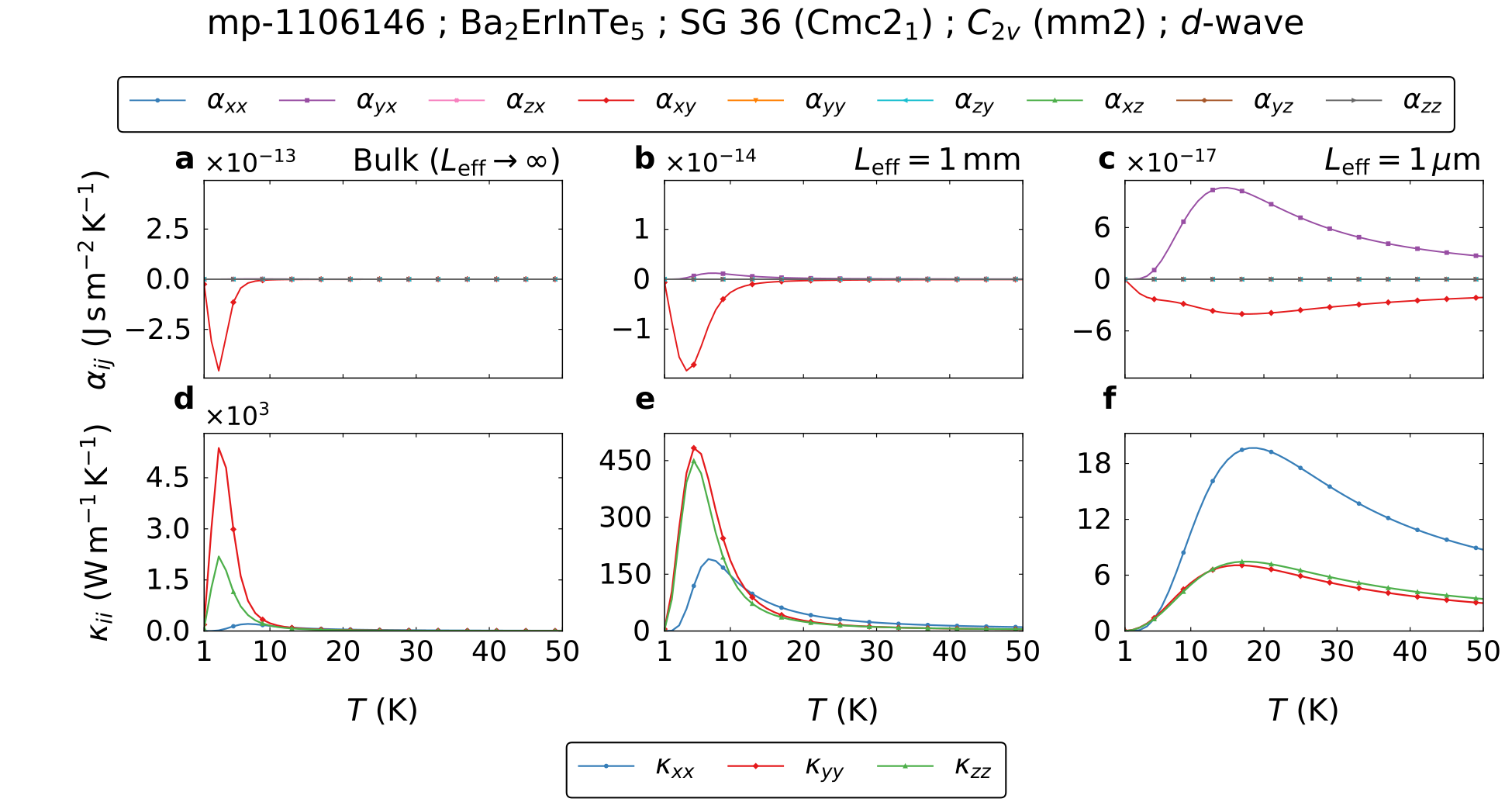}
  \caption{Temperature dependence of the phonon Edelstein susceptibility and lattice thermal conductivity of $\mathrm{Ba_{2}ErInTe_{5}}$ (\texttt{mp-1106146}) in SG 36 (see Table~\ref{tab:ideal-transport}). (a)--(c) Signed components of the phonon Edelstein tensor $\alpha_{ij}$ for bulk, $L_{\rm eff} = 1$\,mm, and $L_{\rm eff} = 1$\,$\mu$m, respectively. (d)--(f) Diagonal lattice thermal conductivity components $\kappa_{xx}$, $\kappa_{yy}$, and $\kappa_{zz}$ for the same sizes. Colors and markers distinguish the tensor components.}
  \label{fig:response-mp-1106146}
  \end{figure}

\begin{figure}[!p]
  \centering
  \includegraphics[width=\linewidth]{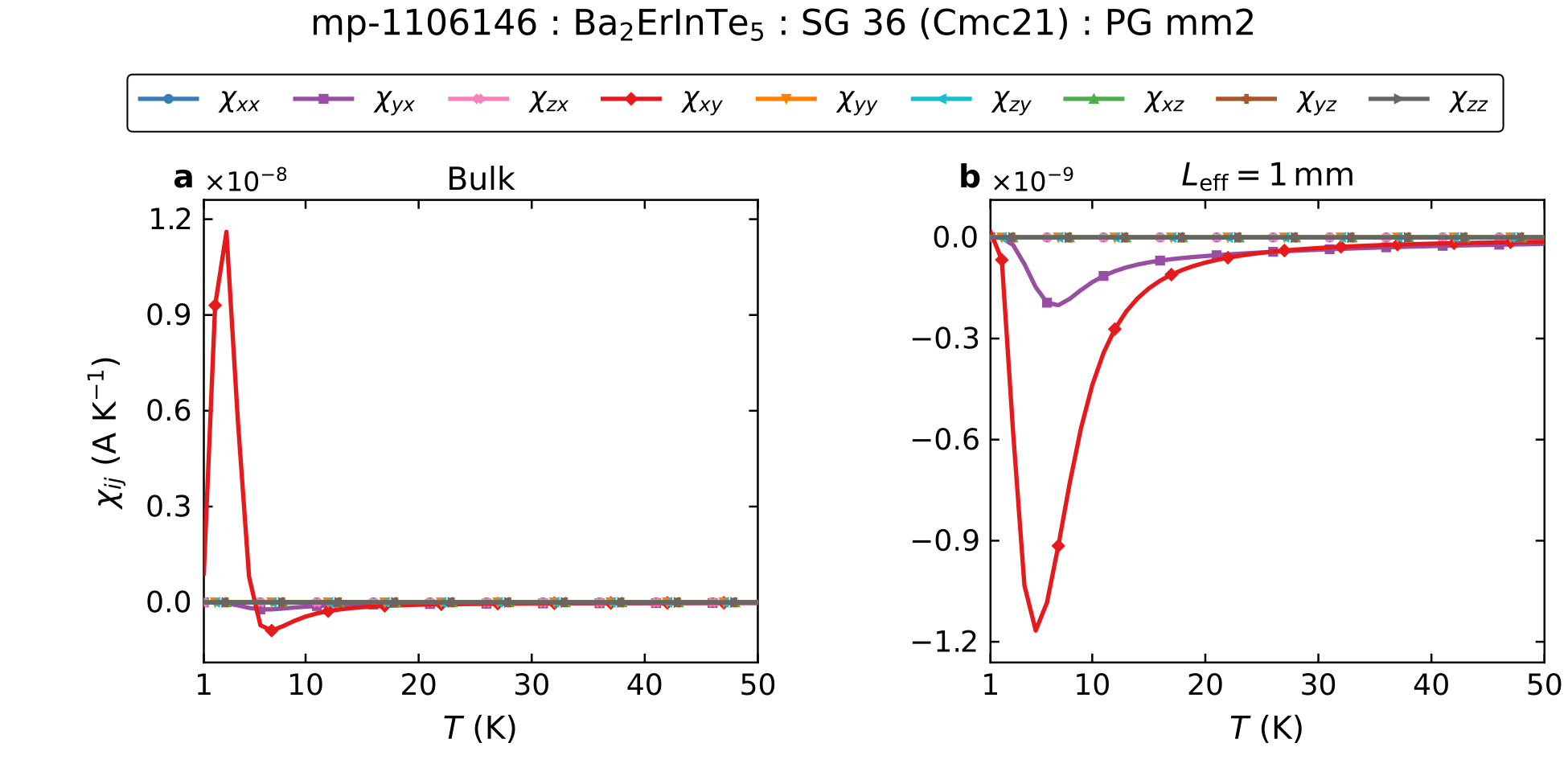}
  \caption{Temperature dependence of the phonon magnetic  susceptibility  of $\mathrm{Ba_{2}ErInTe_{5}}$ (\texttt{mp-1106146}) in SG 36 (see Table~\ref{tab:ideal-transport}). The left and right panels show the nine signed components of $\chi_{ij}$ for bulk and $L_{\rm eff} = 1$\,mm, respectively. Colors and markers distinguish the tensor components.}
  \label{fig:ideal-chi-mp-1106146}
  \end{figure}

\begin{figure}[!p]
  \centering
  \includegraphics[width=\linewidth]{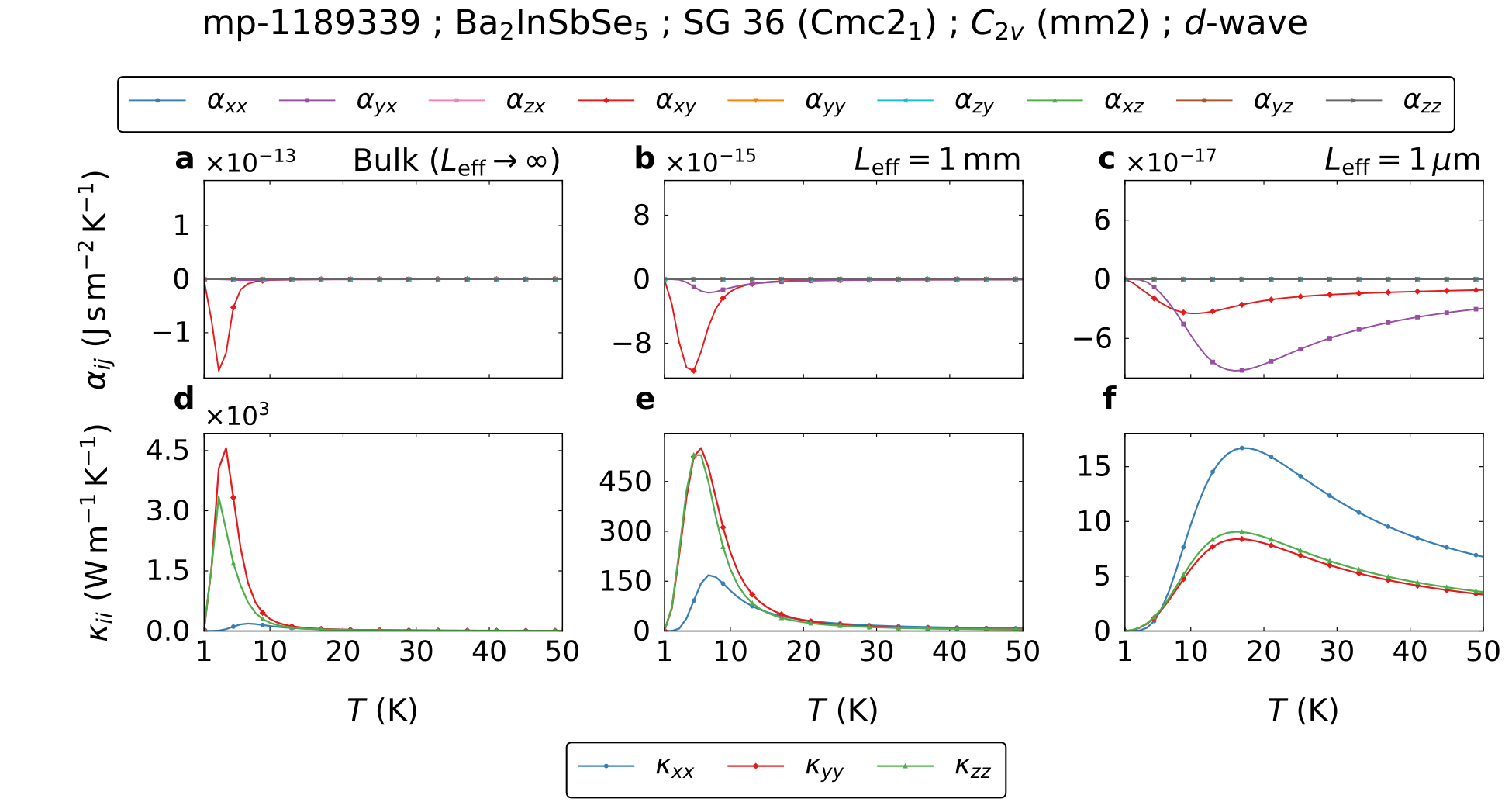}
  \caption{Temperature dependence of the phonon Edelstein susceptibility and lattice thermal conductivity of $\mathrm{Ba_{2}InSbSe_{5}}$ (\texttt{mp-1189339}) in SG 36 (see Table~\ref{tab:ideal-transport}). (a)--(c) Signed components of the phonon Edelstein tensor $\alpha_{ij}$ for bulk, $L_{\rm eff} = 1$\,mm, and $L_{\rm eff} = 1$\,$\mu$m, respectively. (d)--(f) Diagonal lattice thermal conductivity components $\kappa_{xx}$, $\kappa_{yy}$, and $\kappa_{zz}$ for the same sizes. Colors and markers distinguish the tensor components.}
  \label{fig:response-mp-1189339}
  \end{figure}

\begin{figure}[!p]
  \centering
  \includegraphics[width=\linewidth]{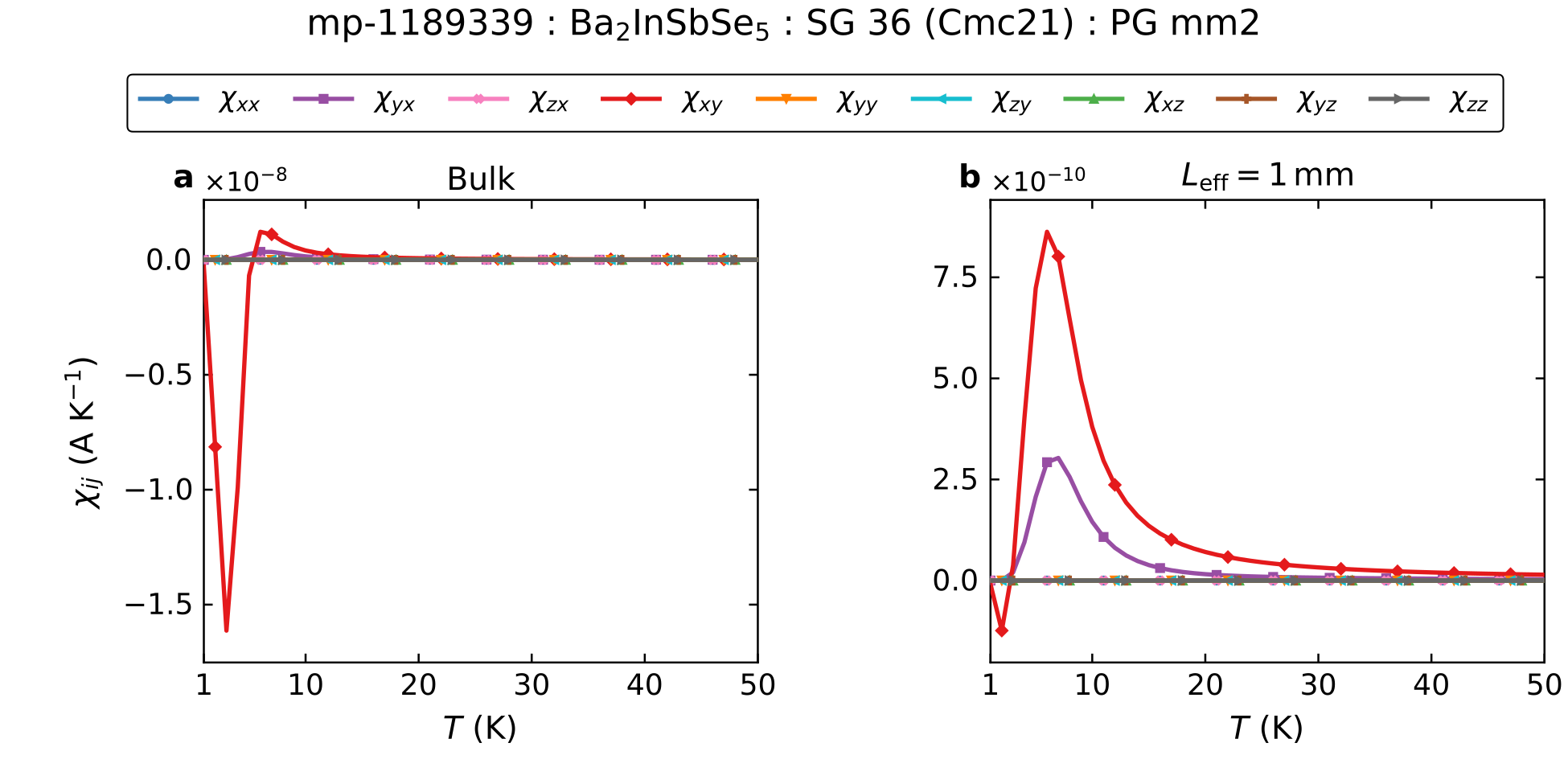}
  \caption{Temperature dependence of the phonon magnetic  susceptibility  of $\mathrm{Ba_{2}InSbSe_{5}}$ (\texttt{mp-1189339}) in SG 36 (see Table~\ref{tab:ideal-transport}). The left and right panels show the nine signed components of $\chi_{ij}$ for bulk and $L_{\rm eff} = 1$\,mm, respectively. Colors and markers distinguish the tensor components.}
  \label{fig:ideal-chi-mp-1189339}
  \end{figure}

\begin{figure}[!p]
  \centering
  \includegraphics[width=\linewidth]{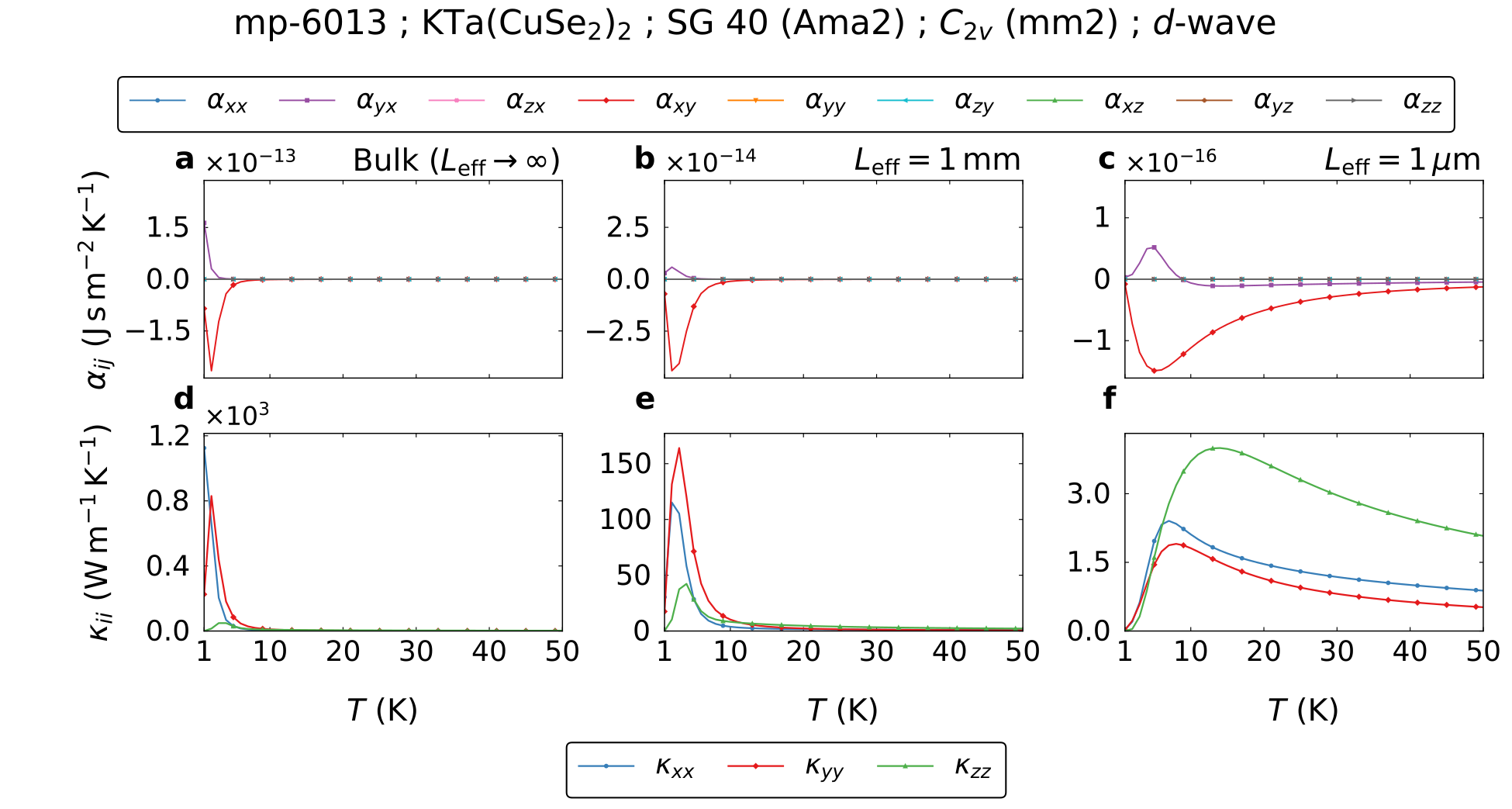}
  \caption{Temperature dependence of the phonon Edelstein susceptibility and lattice thermal conductivity of $\mathrm{KTa(CuSe_{2})_{2}}$ (\texttt{mp-6013}) in SG 40 (see Table~\ref{tab:ideal-transport}). (a)--(c) Signed components of the phonon Edelstein tensor $\alpha_{ij}$ for bulk, $L_{\rm eff} = 1$\,mm, and $L_{\rm eff} = 1$\,$\mu$m, respectively. (d)--(f) Diagonal lattice thermal conductivity components $\kappa_{xx}$, $\kappa_{yy}$, and $\kappa_{zz}$ for the same sizes. Colors and markers distinguish the tensor components.}
  \label{fig:response-mp-6013}
  \end{figure}

\begin{figure}[!p]
  \centering
  \includegraphics[width=\linewidth]{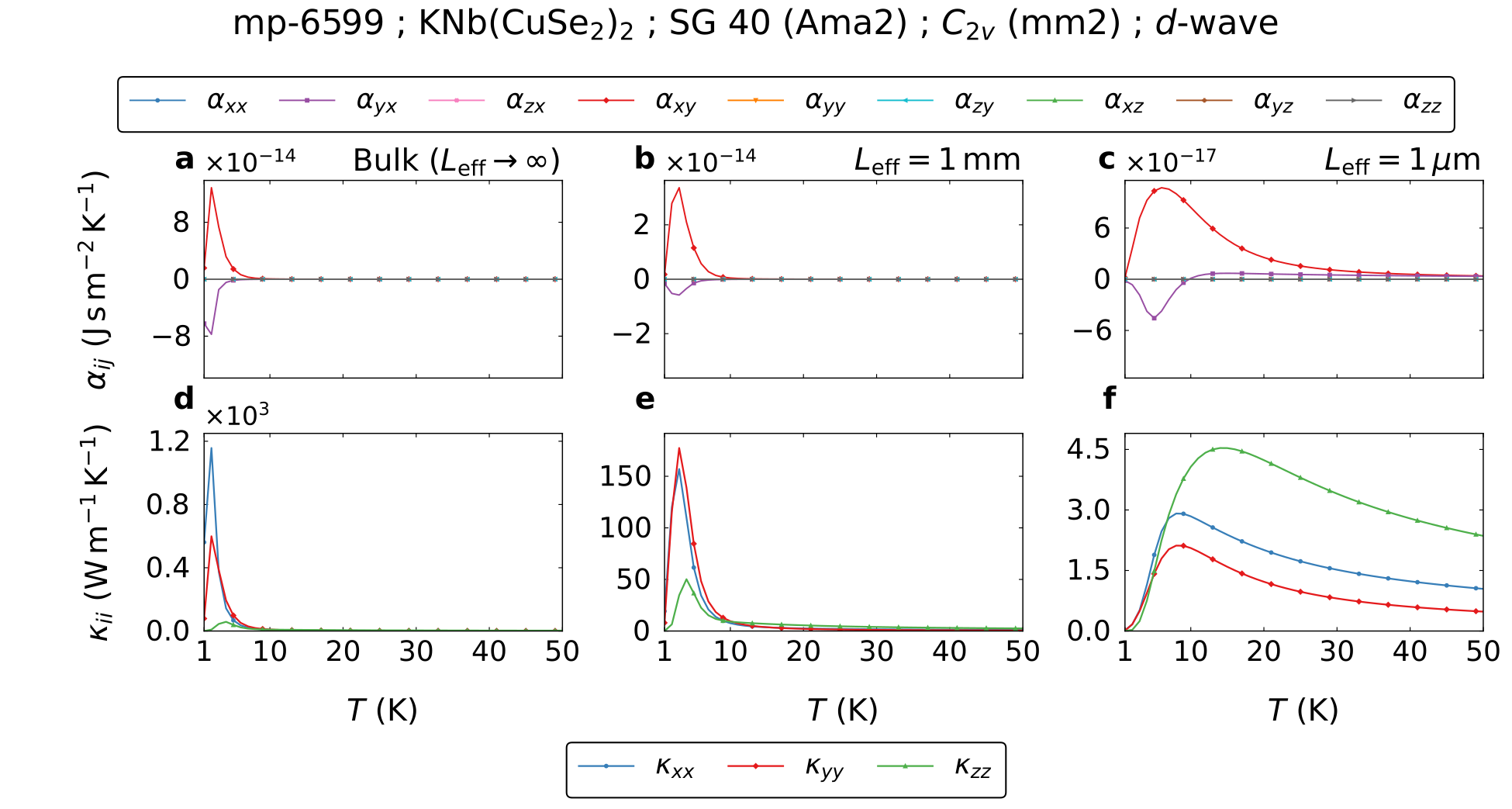}
  \caption{Temperature dependence of the phonon Edelstein susceptibility and lattice thermal conductivity of $\mathrm{KNb(CuSe_{2})_{2}}$ (\texttt{mp-6599}) in SG 40 (see Table~\ref{tab:ideal-transport}). (a)--(c) Signed components of the phonon Edelstein tensor $\alpha_{ij}$ for bulk, $L_{\rm eff} = 1$\,mm, and $L_{\rm eff} = 1$\,$\mu$m, respectively. (d)--(f) Diagonal lattice thermal conductivity components $\kappa_{xx}$, $\kappa_{yy}$, and $\kappa_{zz}$ for the same sizes. Colors and markers distinguish the tensor components.}
  \label{fig:response-mp-6599}
  \end{figure}

\begin{figure}[!p]
  \centering
  \includegraphics[width=\linewidth]{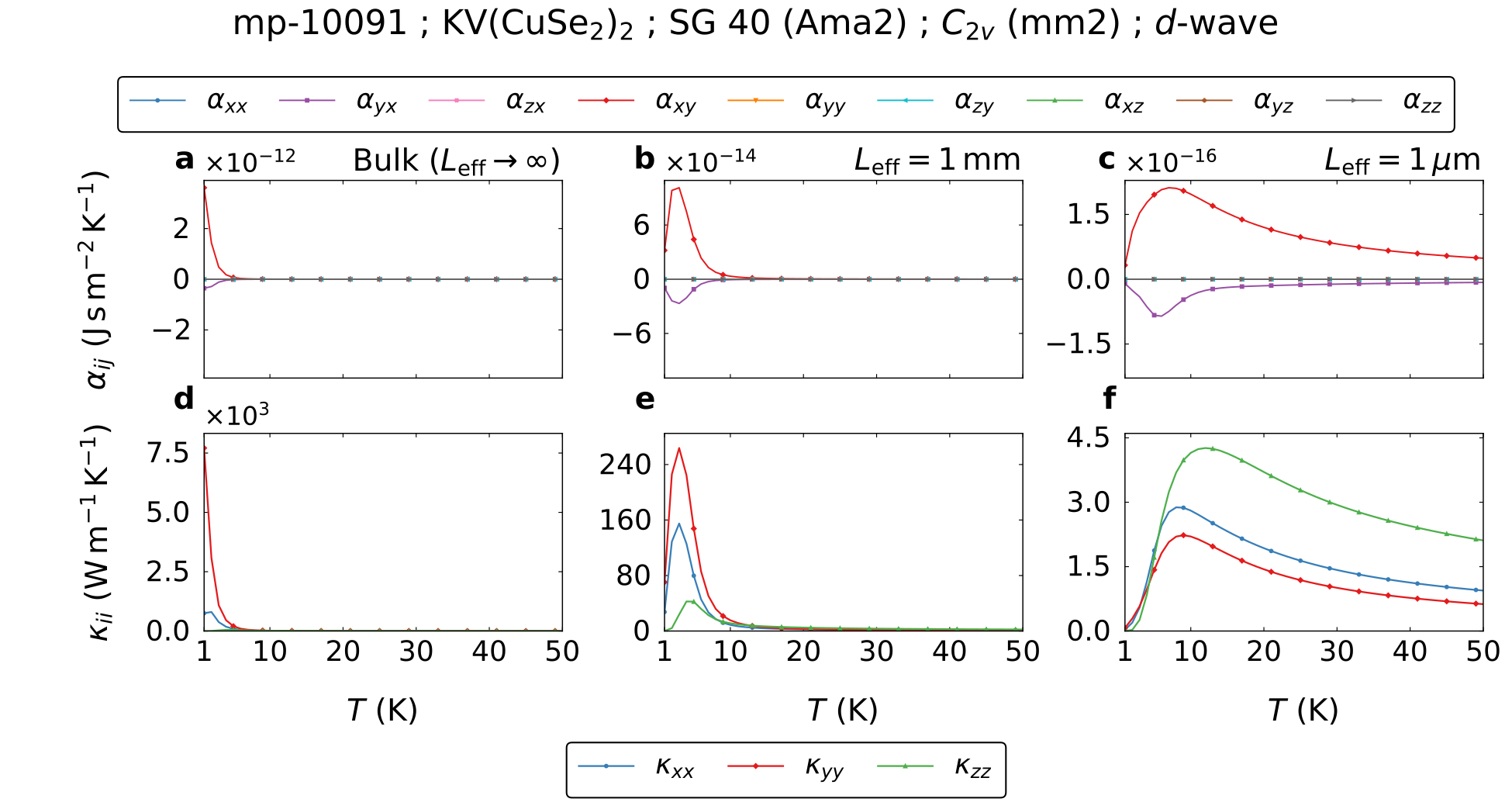}
  \caption{Temperature dependence of the phonon Edelstein susceptibility and lattice thermal conductivity of $\mathrm{KV(CuSe_{2})_{2}}$ (\texttt{mp-10091}) in SG 40 (see Table~\ref{tab:ideal-transport}). (a)--(c) Signed components of the phonon Edelstein tensor $\alpha_{ij}$ for bulk, $L_{\rm eff} = 1$\,mm, and $L_{\rm eff} = 1$\,$\mu$m, respectively. (d)--(f) Diagonal lattice thermal conductivity components $\kappa_{xx}$, $\kappa_{yy}$, and $\kappa_{zz}$ for the same sizes. Colors and markers distinguish the tensor components.}
  \label{fig:response-mp-10091}
  \end{figure}

\begin{figure}[!p]
  \centering
  \includegraphics[width=\linewidth]{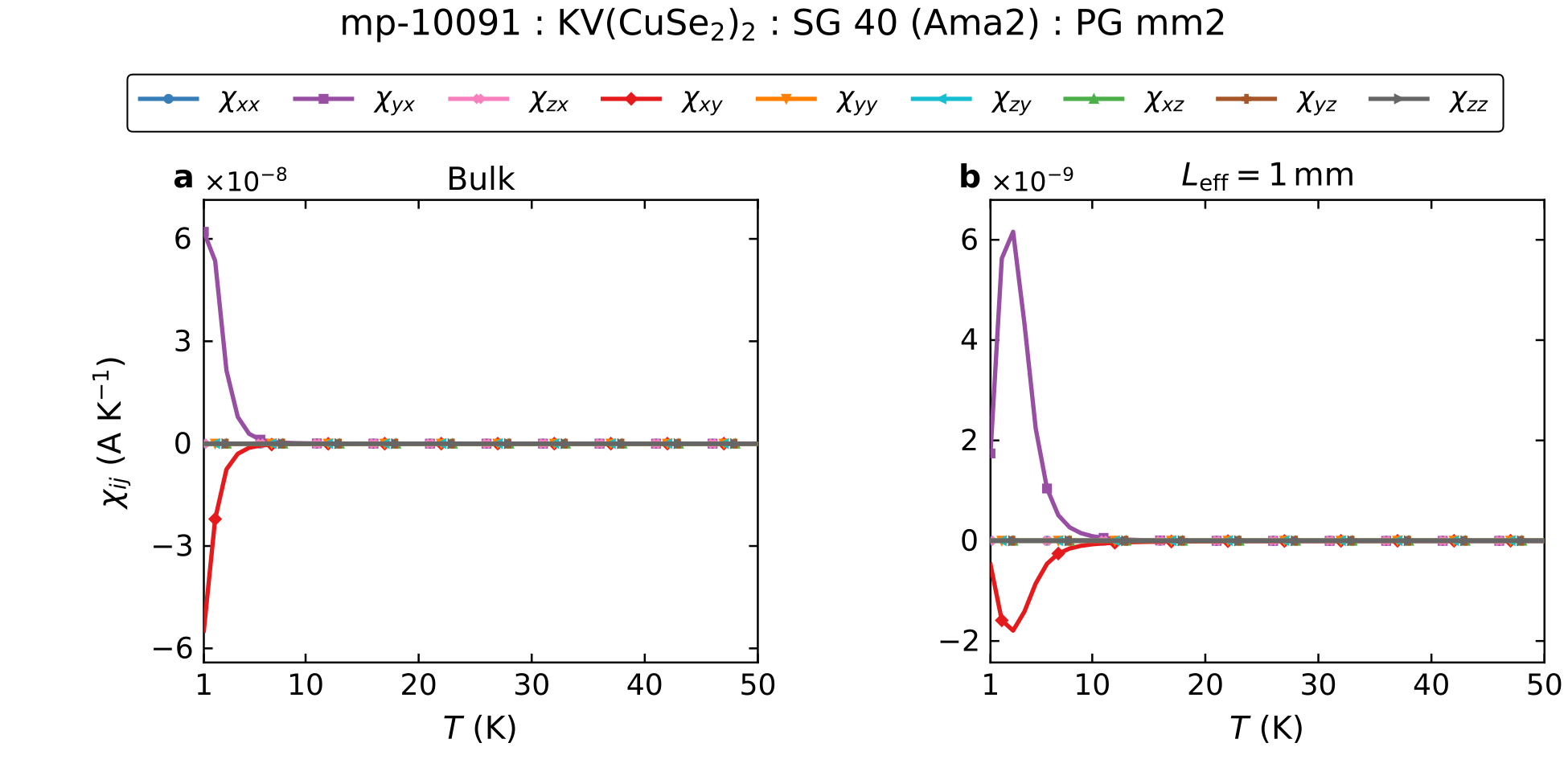}
  \caption{Temperature dependence of the phonon magnetic  susceptibility  of $\mathrm{KV(CuSe_{2})_{2}}$ (\texttt{mp-10091}) in SG 40 (see Table~\ref{tab:ideal-transport}). The left and right panels show the nine signed components of $\chi_{ij}$ for bulk and $L_{\rm eff} = 1$\,mm, respectively. Colors and markers distinguish the tensor components.}
  \label{fig:ideal-chi-mp-10091}
  \end{figure}

\begin{figure}[!p]
  \centering
  \includegraphics[width=\linewidth]{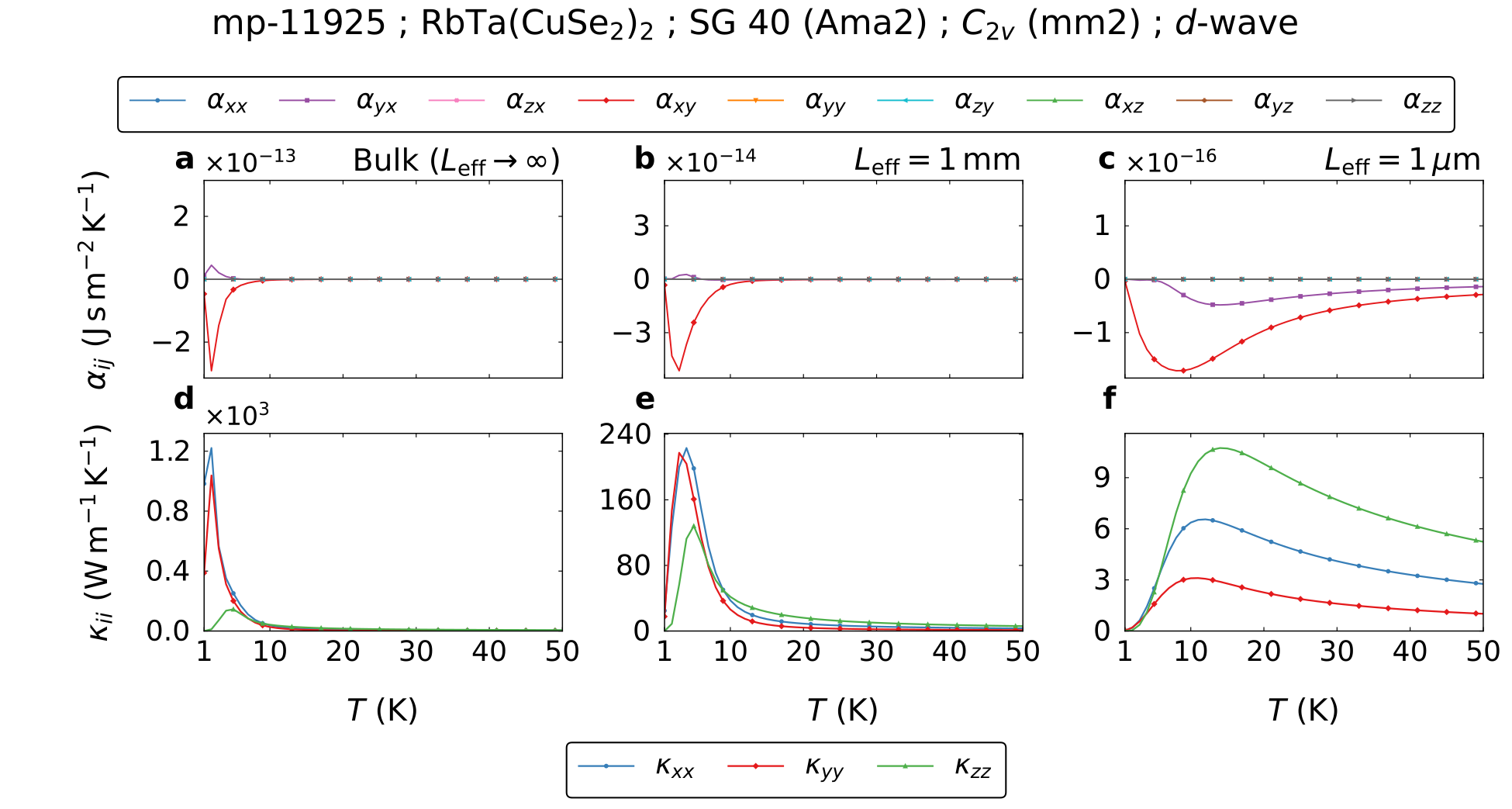}
  \caption{Temperature dependence of the phonon Edelstein susceptibility and lattice thermal conductivity of $\mathrm{RbTa(CuSe_{2})_{2}}$ (\texttt{mp-11925}) in SG 40 (see Table~\ref{tab:ideal-transport}). (a)--(c) Signed components of the phonon Edelstein tensor $\alpha_{ij}$ for bulk, $L_{\rm eff} = 1$\,mm, and $L_{\rm eff} = 1$\,$\mu$m, respectively. (d)--(f) Diagonal lattice thermal conductivity components $\kappa_{xx}$, $\kappa_{yy}$, and $\kappa_{zz}$ for the same sizes. Colors and markers distinguish the tensor components.}
  \label{fig:response-mp-11925}
  \end{figure}

\begin{figure}[!p]
  \centering
  \includegraphics[width=\linewidth]{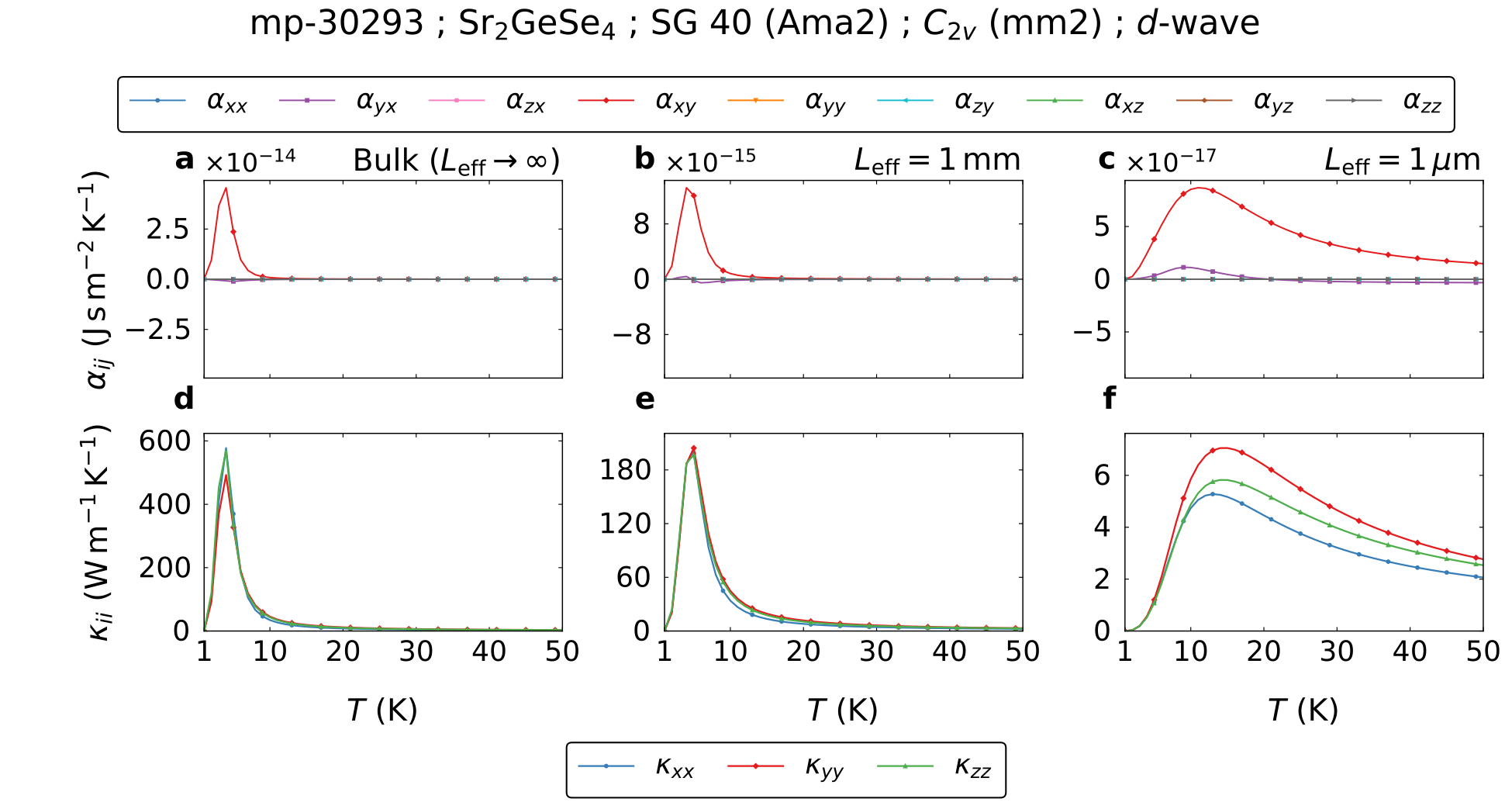}
  \caption{Temperature dependence of the phonon Edelstein susceptibility and lattice thermal conductivity of $\mathrm{Sr_{2}GeSe_{4}}$ (\texttt{mp-30293}) in SG 40 (see Table~\ref{tab:ideal-transport}). (a)--(c) Signed components of the phonon Edelstein tensor $\alpha_{ij}$ for bulk, $L_{\rm eff} = 1$\,mm, and $L_{\rm eff} = 1$\,$\mu$m, respectively. (d)--(f) Diagonal lattice thermal conductivity components $\kappa_{xx}$, $\kappa_{yy}$, and $\kappa_{zz}$ for the same sizes. Colors and markers distinguish the tensor components.}
  \label{fig:response-mp-30293}
  \end{figure}

\begin{figure}[!p]
  \centering
  \includegraphics[width=\linewidth]{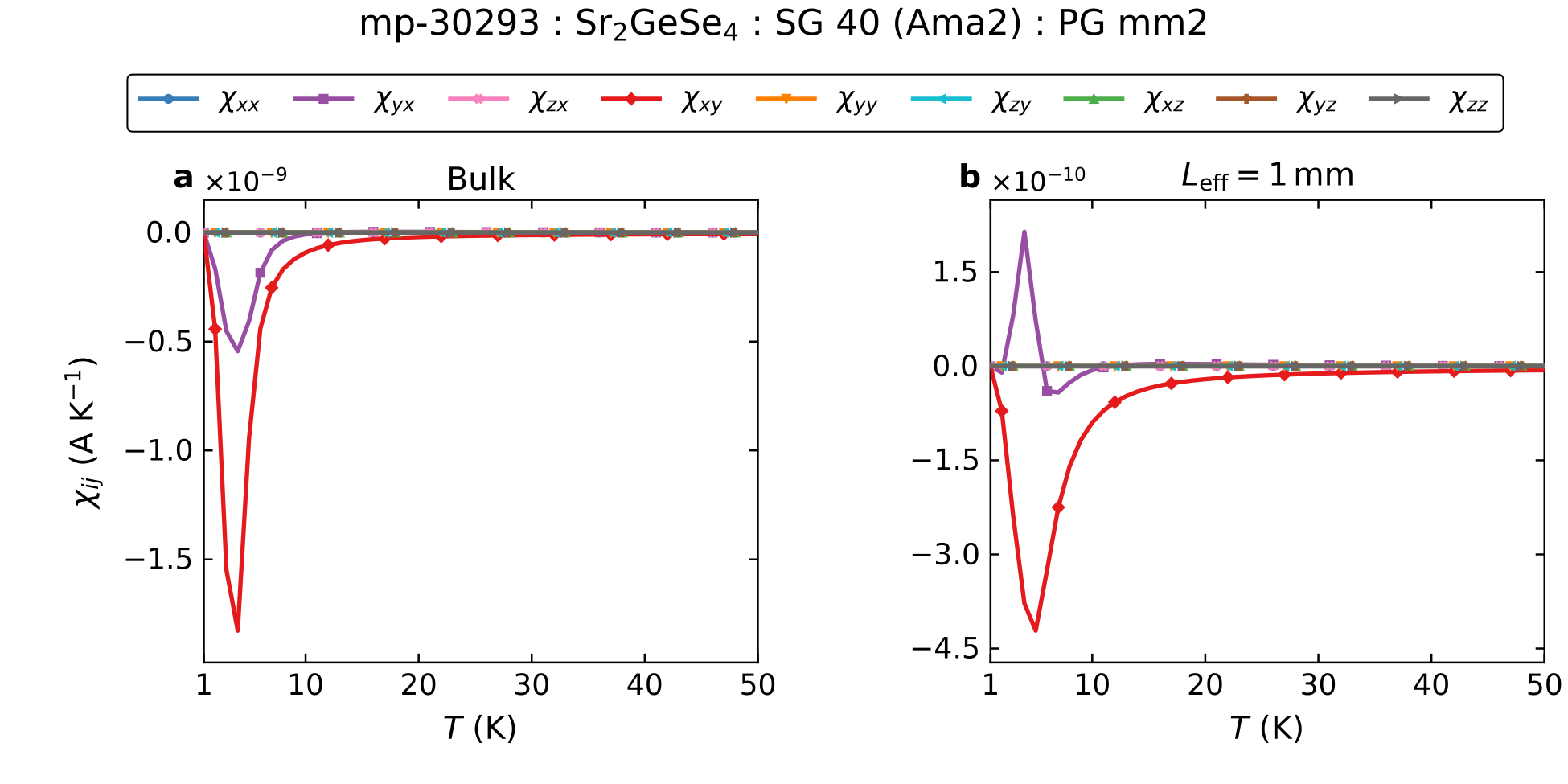}
  \caption{Temperature dependence of the phonon magnetic  susceptibility  of $\mathrm{Sr_{2}GeSe_{4}}$ (\texttt{mp-30293}) in SG 40 (see Table~\ref{tab:ideal-transport}). The left and right panels show the nine signed components of $\chi_{ij}$ for bulk and $L_{\rm eff} = 1$\,mm, respectively. Colors and markers distinguish the tensor components.}
  \label{fig:ideal-chi-mp-30293}
  \end{figure}

\begin{figure}[!p]
  \centering
  \includegraphics[width=\linewidth]{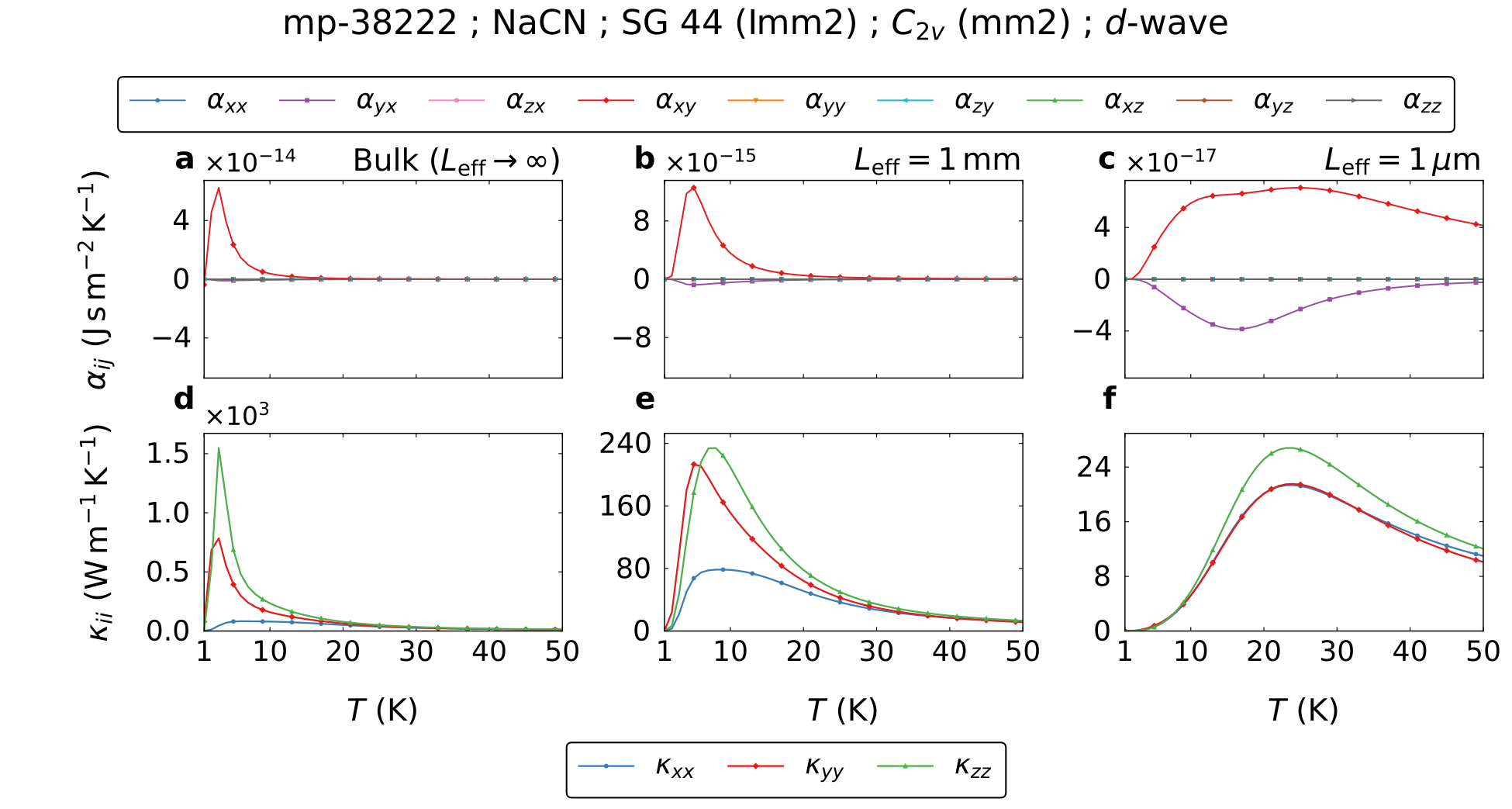}
  \caption{Temperature dependence of the phonon Edelstein susceptibility and lattice thermal conductivity of $\mathrm{NaCN}$ (\texttt{mp-38222}) in SG 44 (see Table~\ref{tab:ideal-transport}). (a)--(c) Signed components of the phonon Edelstein tensor $\alpha_{ij}$ for bulk, $L_{\rm eff} = 1$\,mm, and $L_{\rm eff} = 1$\,$\mu$m, respectively. (d)--(f) Diagonal lattice thermal conductivity components $\kappa_{xx}$, $\kappa_{yy}$, and $\kappa_{zz}$ for the same sizes. Colors and markers distinguish the tensor components.}
  \label{fig:response-mp-38222}
  \end{figure}

\begin{figure}[!p]
  \centering
  \includegraphics[width=\linewidth]{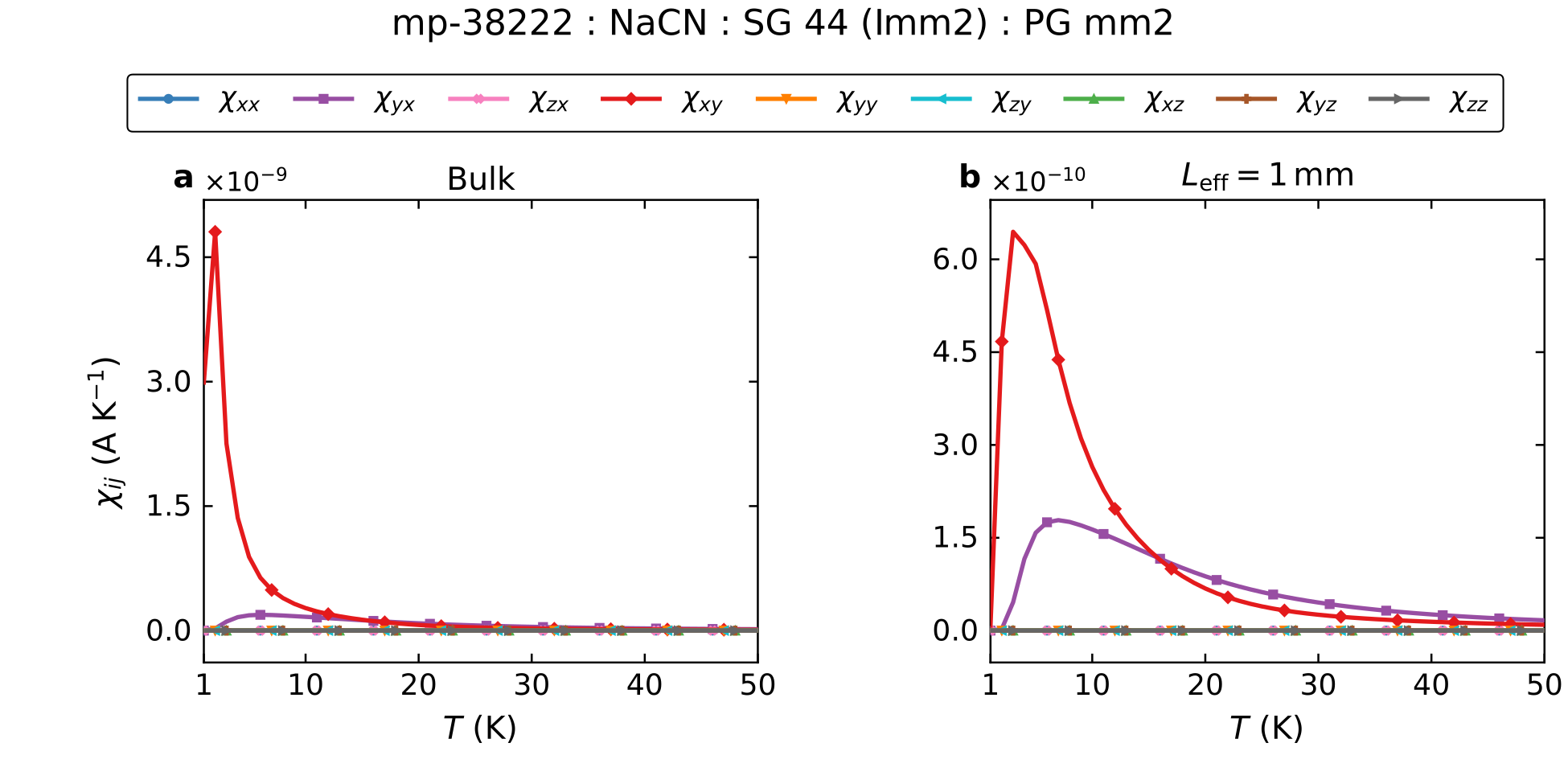}
  \caption{Temperature dependence of the phonon magnetic  susceptibility  of $\mathrm{NaCN}$ (\texttt{mp-38222}) in SG 44 (see Table~\ref{tab:ideal-transport}). The left and right panels show the nine signed components of $\chi_{ij}$ for bulk and $L_{\rm eff} = 1$\,mm, respectively. Colors and markers distinguish the tensor components.}
  \label{fig:ideal-chi-mp-38222}
  \end{figure}

\begin{figure}[!p]
  \centering
  \includegraphics[width=\linewidth]{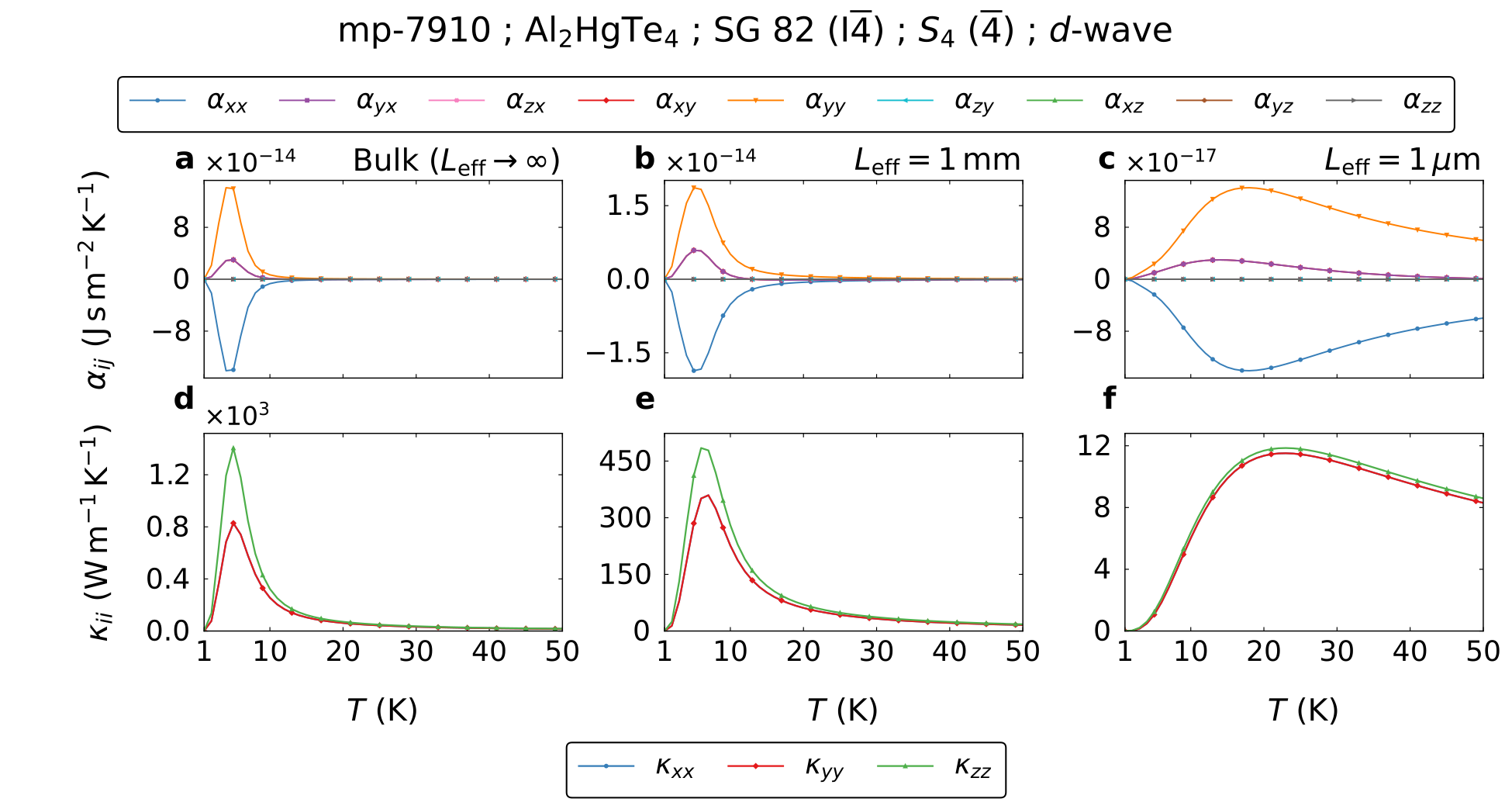}
  \caption{Temperature dependence of the phonon Edelstein susceptibility and lattice thermal conductivity of $\mathrm{Al_{2}HgTe_{4}}$ (\texttt{mp-7910}) in SG 82 (see Table~\ref{tab:ideal-transport}). (a)--(c) Signed components of the phonon Edelstein tensor $\alpha_{ij}$ for bulk, $L_{\rm eff} = 1$\,mm, and $L_{\rm eff} = 1$\,$\mu$m, respectively. (d)--(f) Diagonal lattice thermal conductivity components $\kappa_{xx}$, $\kappa_{yy}$, and $\kappa_{zz}$ for the same sizes. Colors and markers distinguish the tensor components.}
  \label{fig:response-mp-7910}
  \end{figure}

\begin{figure}[!p]
  \centering
  \includegraphics[width=\linewidth]{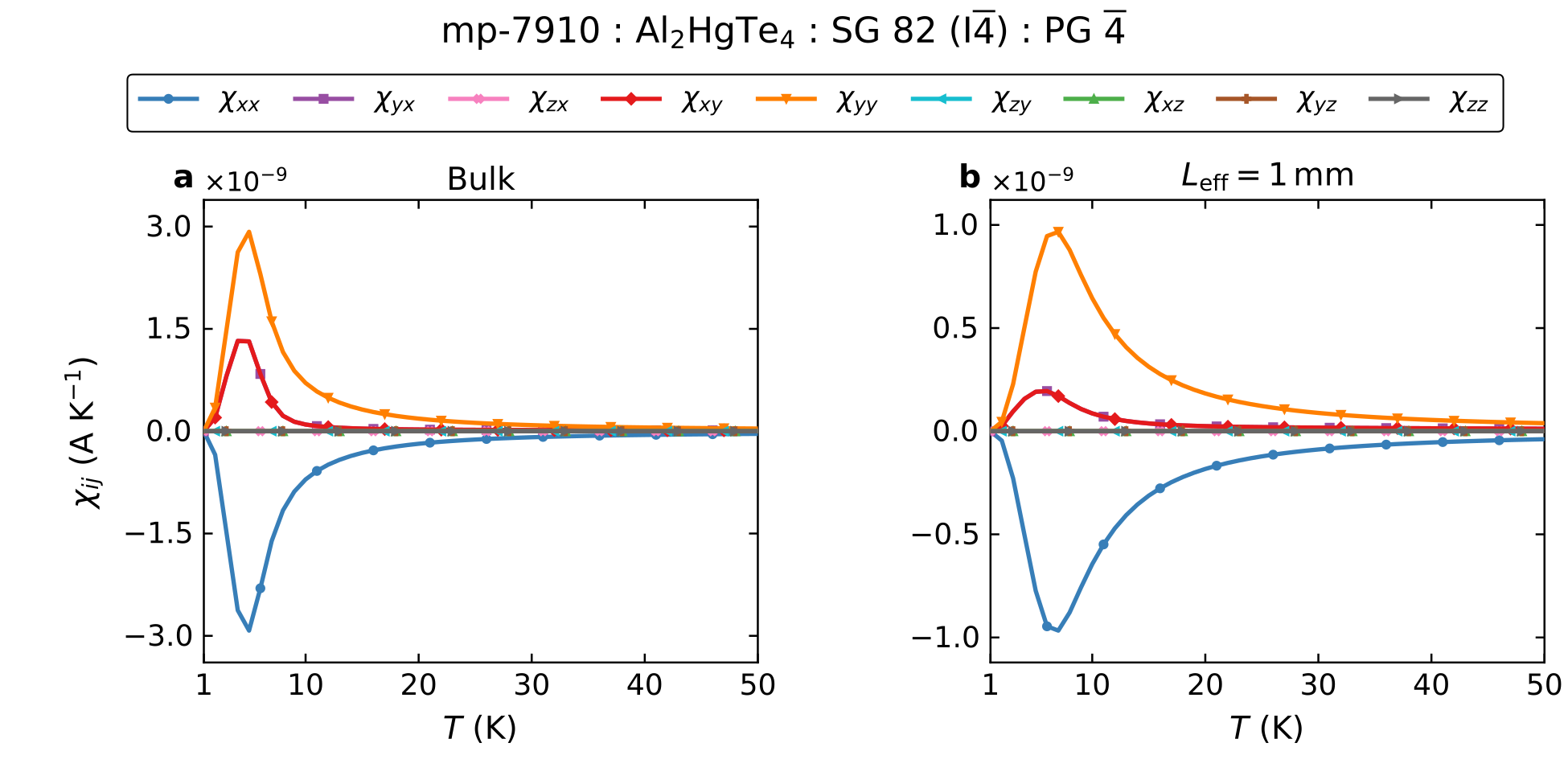}
  \caption{Temperature dependence of the phonon magnetic  susceptibility  of $\mathrm{Al_{2}HgTe_{4}}$ (\texttt{mp-7910}) in SG 82 (see Table~\ref{tab:ideal-transport}). The left and right panels show the nine signed components of $\chi_{ij}$ for bulk and $L_{\rm eff} = 1$\,mm, respectively. Colors and markers distinguish the tensor components.}
  \label{fig:ideal-chi-mp-7910}
  \end{figure}

\begin{figure}[!p]
  \centering
  \includegraphics[width=\linewidth]{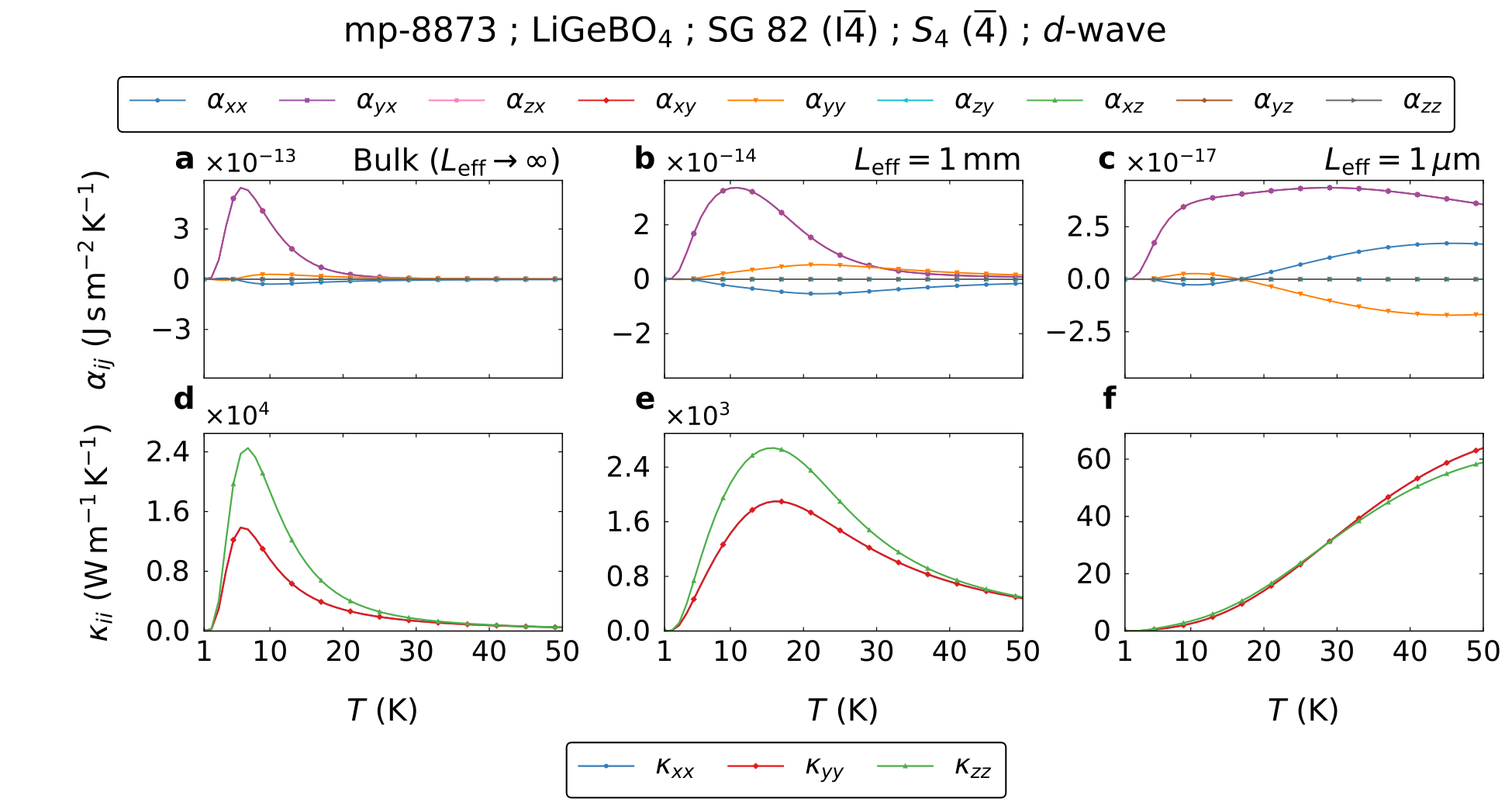}
  \caption{Temperature dependence of the phonon Edelstein susceptibility and lattice thermal conductivity of $\mathrm{LiGeBO_{4}}$ (\texttt{mp-8873}) in SG 82 (see Table~\ref{tab:ideal-transport}). (a)--(c) Signed components of the phonon Edelstein tensor $\alpha_{ij}$ for bulk, $L_{\rm eff} = 1$\,mm, and $L_{\rm eff} = 1$\,$\mu$m, respectively. (d)--(f) Diagonal lattice thermal conductivity components $\kappa_{xx}$, $\kappa_{yy}$, and $\kappa_{zz}$ for the same sizes. Colors and markers distinguish the tensor components.}
  \label{fig:response-mp-8873}
  \end{figure}

\begin{figure}[!p]
  \centering
  \includegraphics[width=\linewidth]{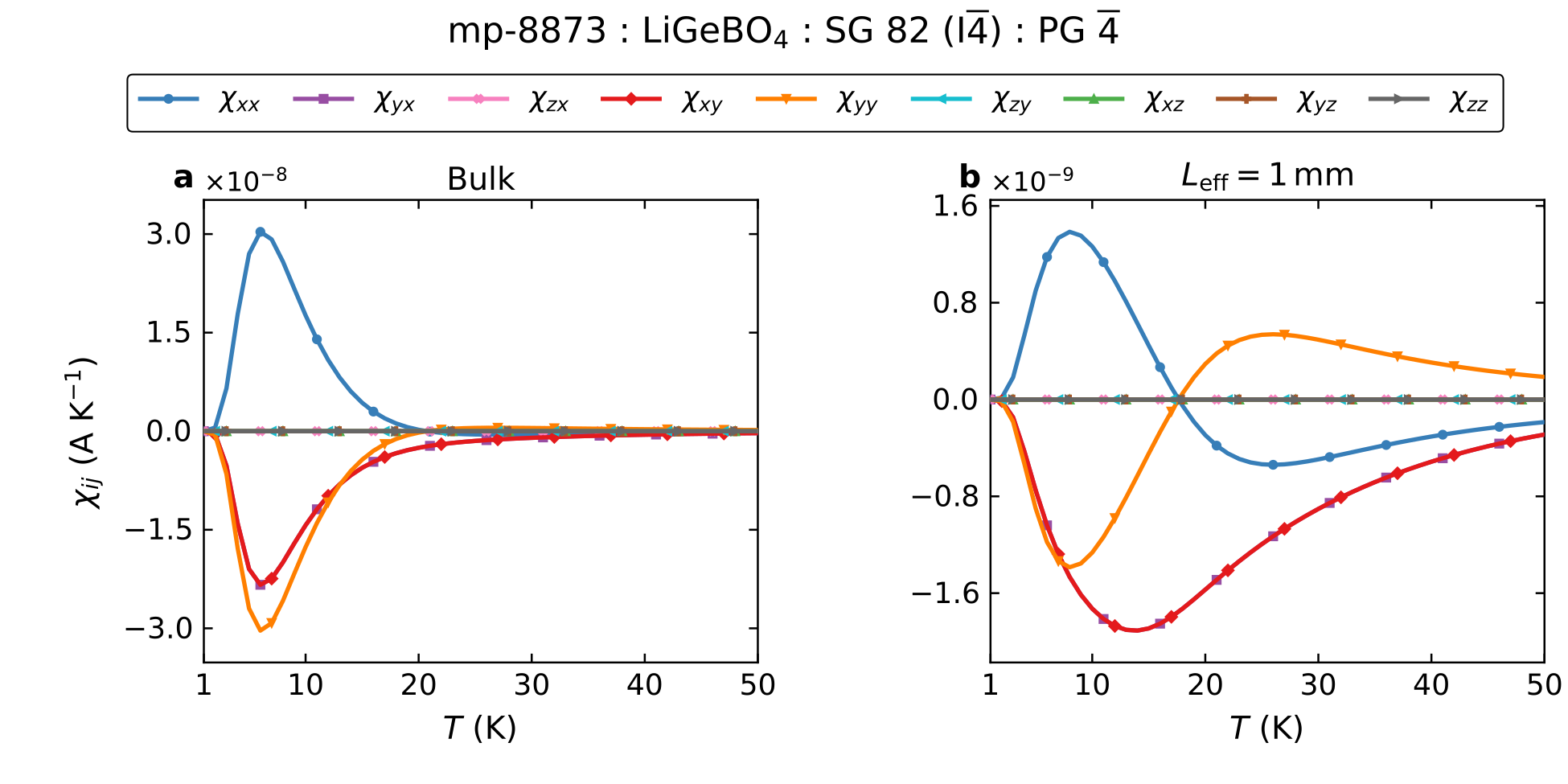}
  \caption{Temperature dependence of the phonon magnetic  susceptibility  of $\mathrm{LiGeBO_{4}}$ (\texttt{mp-8873}) in SG 82 (see Table~\ref{tab:ideal-transport}). The left and right panels show the nine signed components of $\chi_{ij}$ for bulk and $L_{\rm eff} = 1$\,mm, respectively. Colors and markers distinguish the tensor components.}
  \label{fig:ideal-chi-mp-8873}
  \end{figure}

\begin{figure}[!p]
  \centering
  \includegraphics[width=\linewidth]{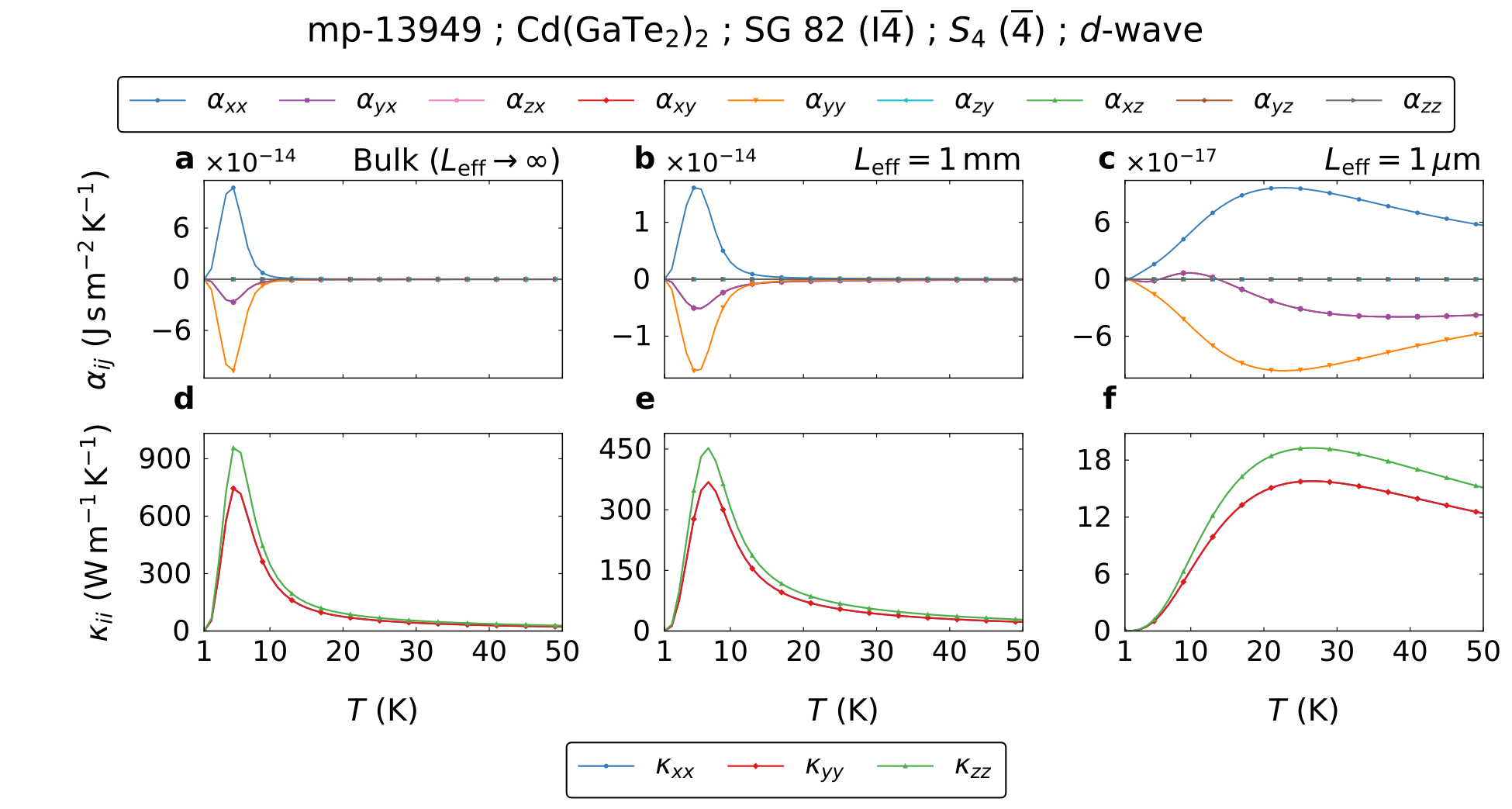}
  \caption{Temperature dependence of the phonon Edelstein susceptibility and lattice thermal conductivity of $\mathrm{Cd(GaTe_{2})_{2}}$ (\texttt{mp-13949}) in SG 82 (see Table~\ref{tab:ideal-transport}). (a)--(c) Signed components of the phonon Edelstein tensor $\alpha_{ij}$ for bulk, $L_{\rm eff} = 1$\,mm, and $L_{\rm eff} = 1$\,$\mu$m, respectively. (d)--(f) Diagonal lattice thermal conductivity components $\kappa_{xx}$, $\kappa_{yy}$, and $\kappa_{zz}$ for the same sizes. Colors and markers distinguish the tensor components.}
  \label{fig:response-mp-13949}
  \end{figure}

\begin{figure}[!p]
  \centering
  \includegraphics[width=\linewidth]{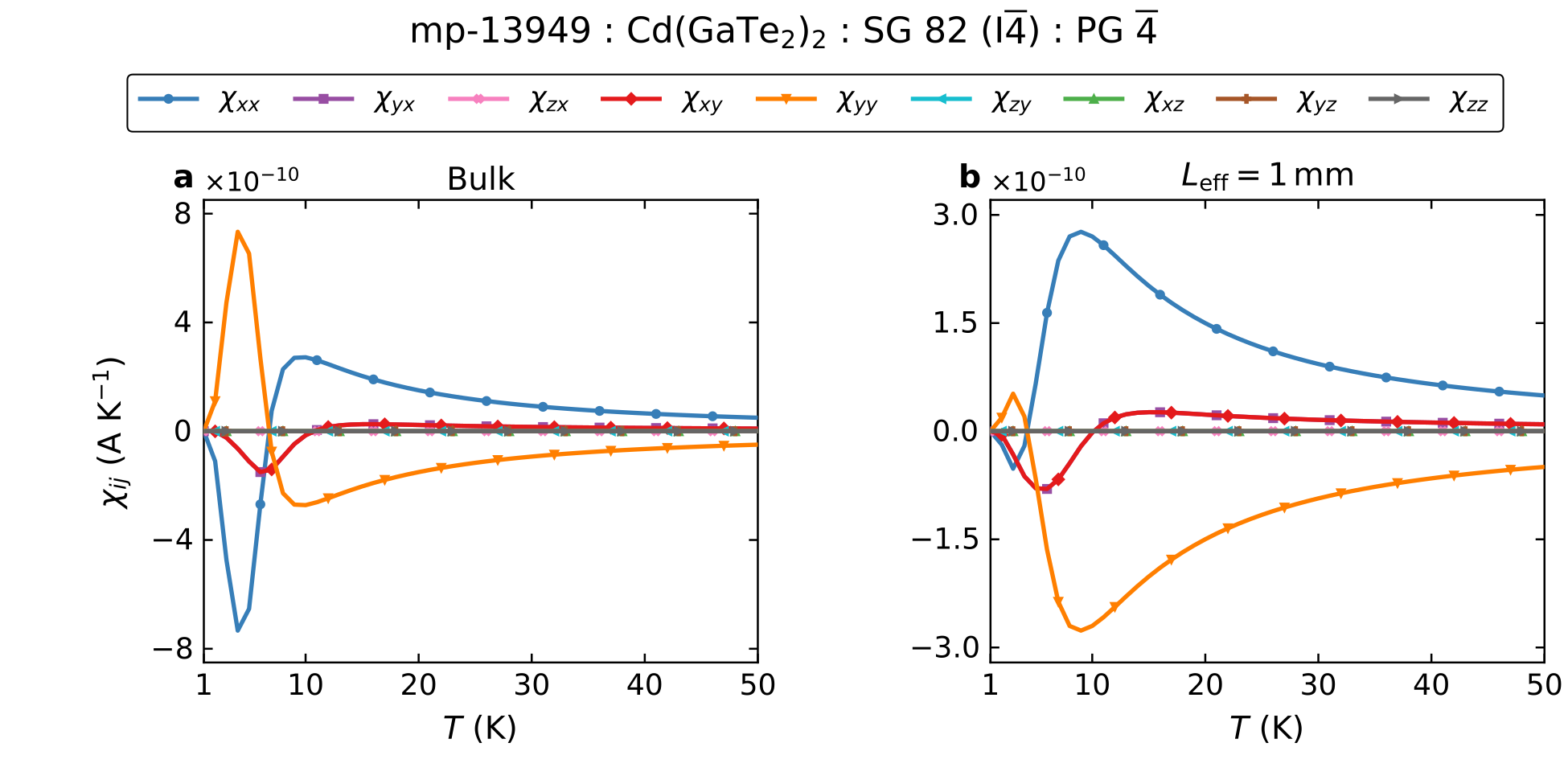}
  \caption{Temperature dependence of the phonon magnetic  susceptibility  of $\mathrm{Cd(GaTe_{2})_{2}}$ (\texttt{mp-13949}) in SG 82 (see Table~\ref{tab:ideal-transport}). The left and right panels show the nine signed components of $\chi_{ij}$ for bulk and $L_{\rm eff} = 1$\,mm, respectively. Colors and markers distinguish the tensor components.}
  \label{fig:ideal-chi-mp-13949}
  \end{figure}

\begin{figure}[!p]
  \centering
  \includegraphics[width=\linewidth]{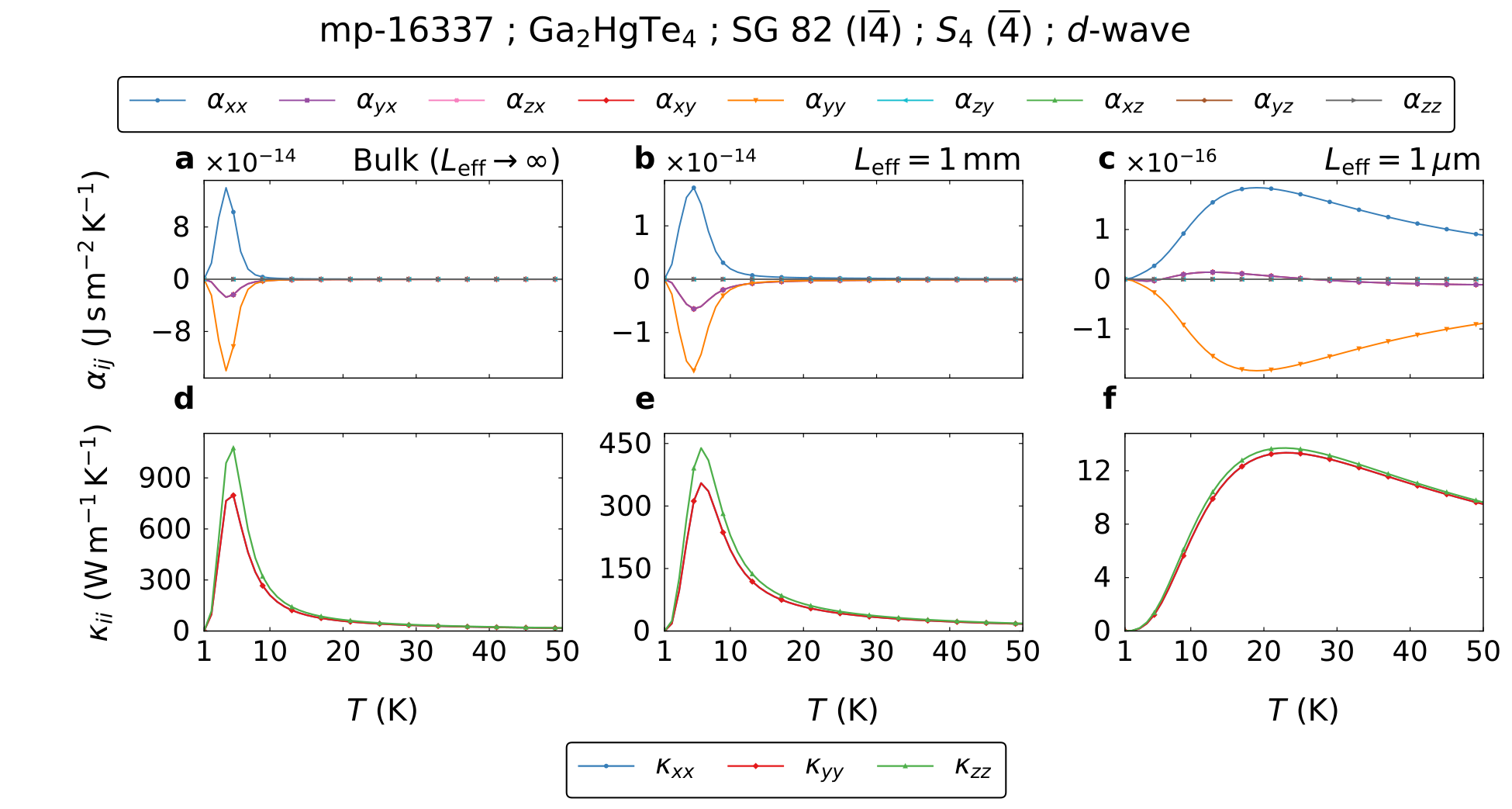}
  \caption{Temperature dependence of the phonon Edelstein susceptibility and lattice thermal conductivity of $\mathrm{Ga_{2}HgTe_{4}}$ (\texttt{mp-16337}) in SG 82 (see Table~\ref{tab:ideal-transport}). (a)--(c) Signed components of the phonon Edelstein tensor $\alpha_{ij}$ for bulk, $L_{\rm eff} = 1$\,mm, and $L_{\rm eff} = 1$\,$\mu$m, respectively. (d)--(f) Diagonal lattice thermal conductivity components $\kappa_{xx}$, $\kappa_{yy}$, and $\kappa_{zz}$ for the same sizes. Colors and markers distinguish the tensor components.}
  \label{fig:response-mp-16337}
  \end{figure}

\begin{figure}[!p]
  \centering
  \includegraphics[width=\linewidth]{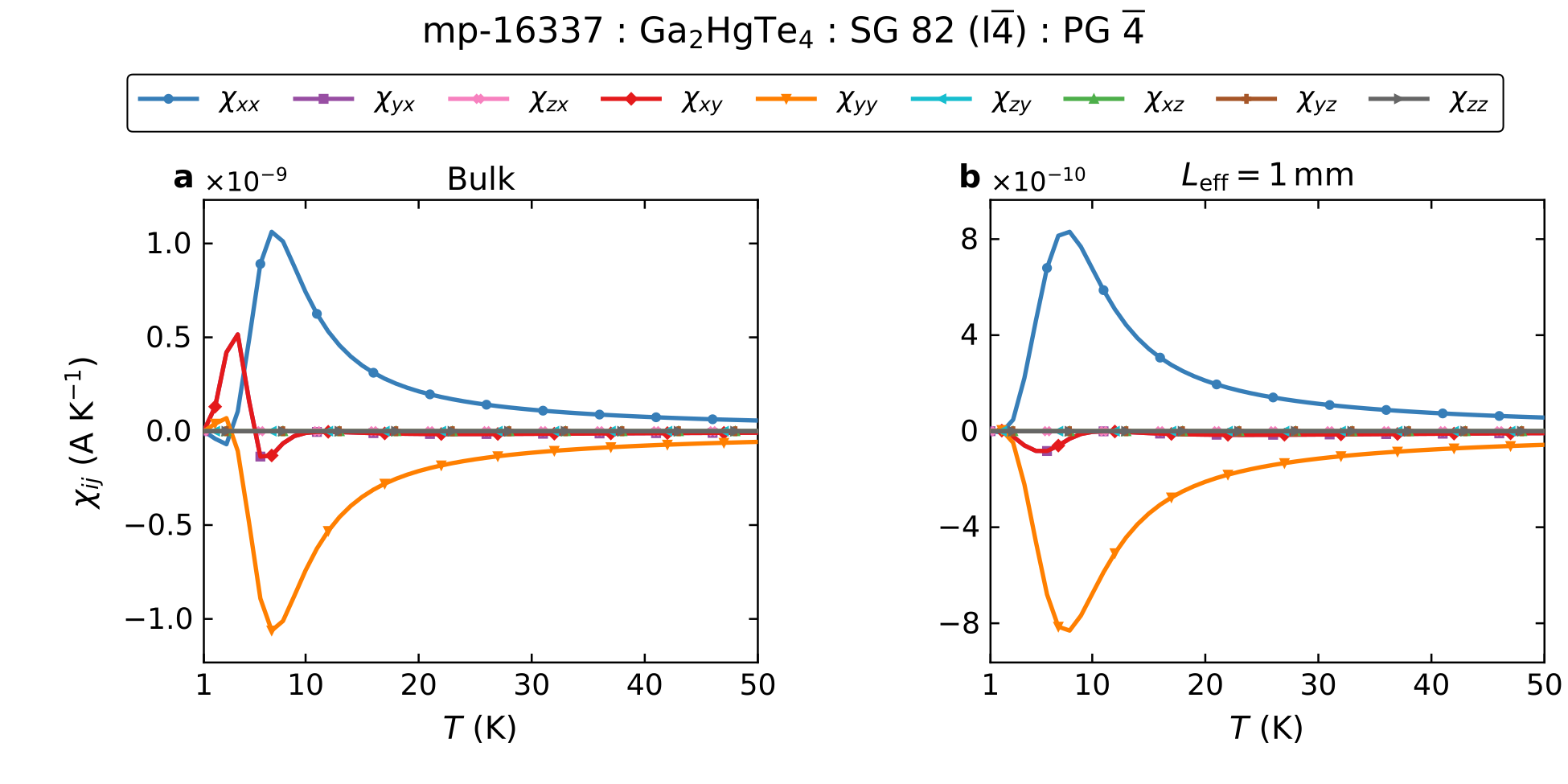}
  \caption{Temperature dependence of the phonon magnetic  susceptibility  of $\mathrm{Ga_{2}HgTe_{4}}$ (\texttt{mp-16337}) in SG 82 (see Table~\ref{tab:ideal-transport}). The left and right panels show the nine signed components of $\chi_{ij}$ for bulk and $L_{\rm eff} = 1$\,mm, respectively. Colors and markers distinguish the tensor components.}
  \label{fig:ideal-chi-mp-16337}
  \end{figure}

\begin{figure}[!p]
  \centering
  \includegraphics[width=\linewidth]{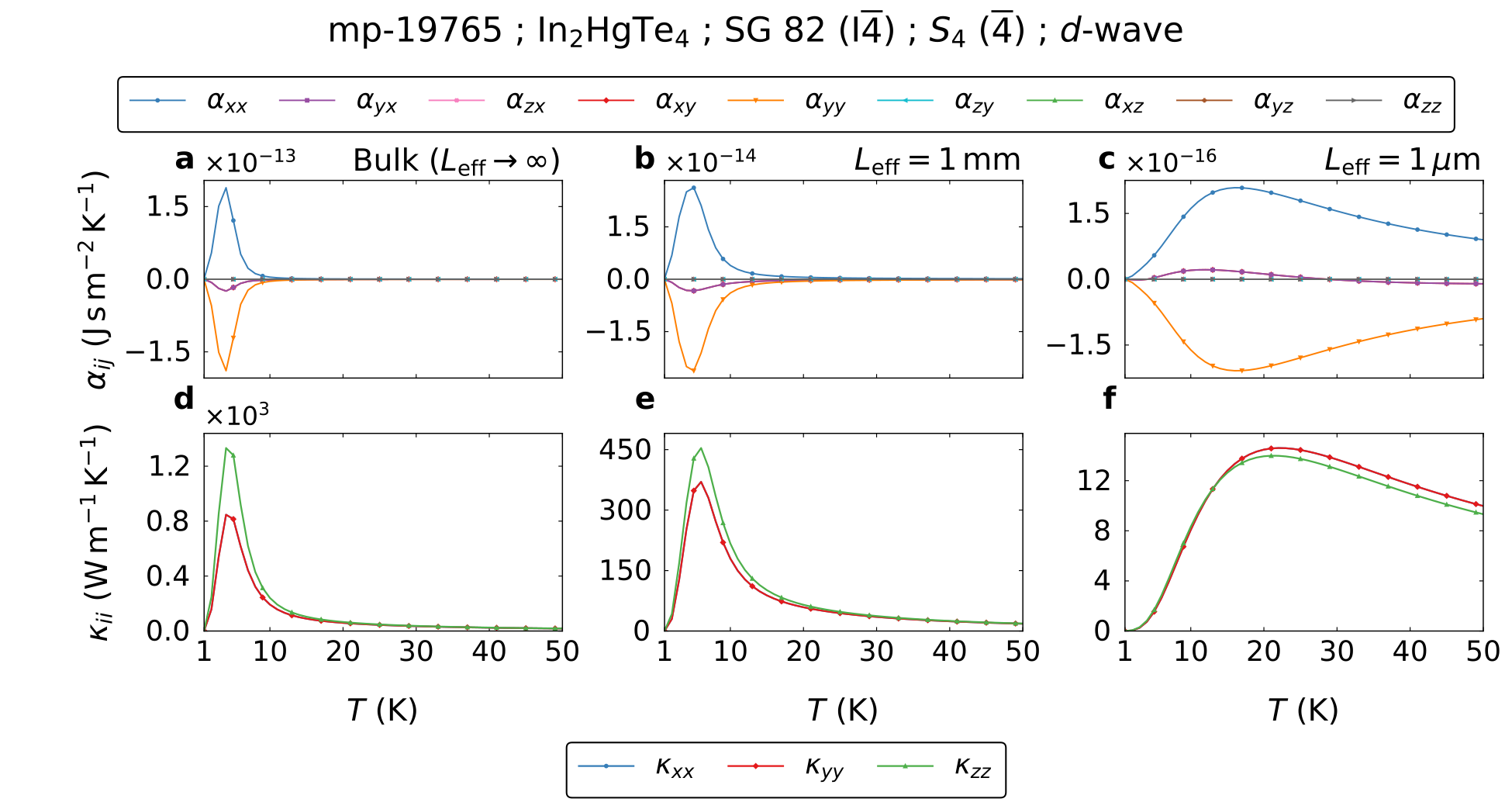}
  \caption{Temperature dependence of the phonon Edelstein susceptibility and lattice thermal conductivity of $\mathrm{In_{2}HgTe_{4}}$ (\texttt{mp-19765}) in SG 82 (see Table~\ref{tab:ideal-transport}). (a)--(c) Signed components of the phonon Edelstein tensor $\alpha_{ij}$ for bulk, $L_{\rm eff} = 1$\,mm, and $L_{\rm eff} = 1$\,$\mu$m, respectively. (d)--(f) Diagonal lattice thermal conductivity components $\kappa_{xx}$, $\kappa_{yy}$, and $\kappa_{zz}$ for the same sizes. Colors and markers distinguish the tensor components.}
  \label{fig:response-mp-19765}
  \end{figure}

\begin{figure}[!p]
  \centering
  \includegraphics[width=\linewidth]{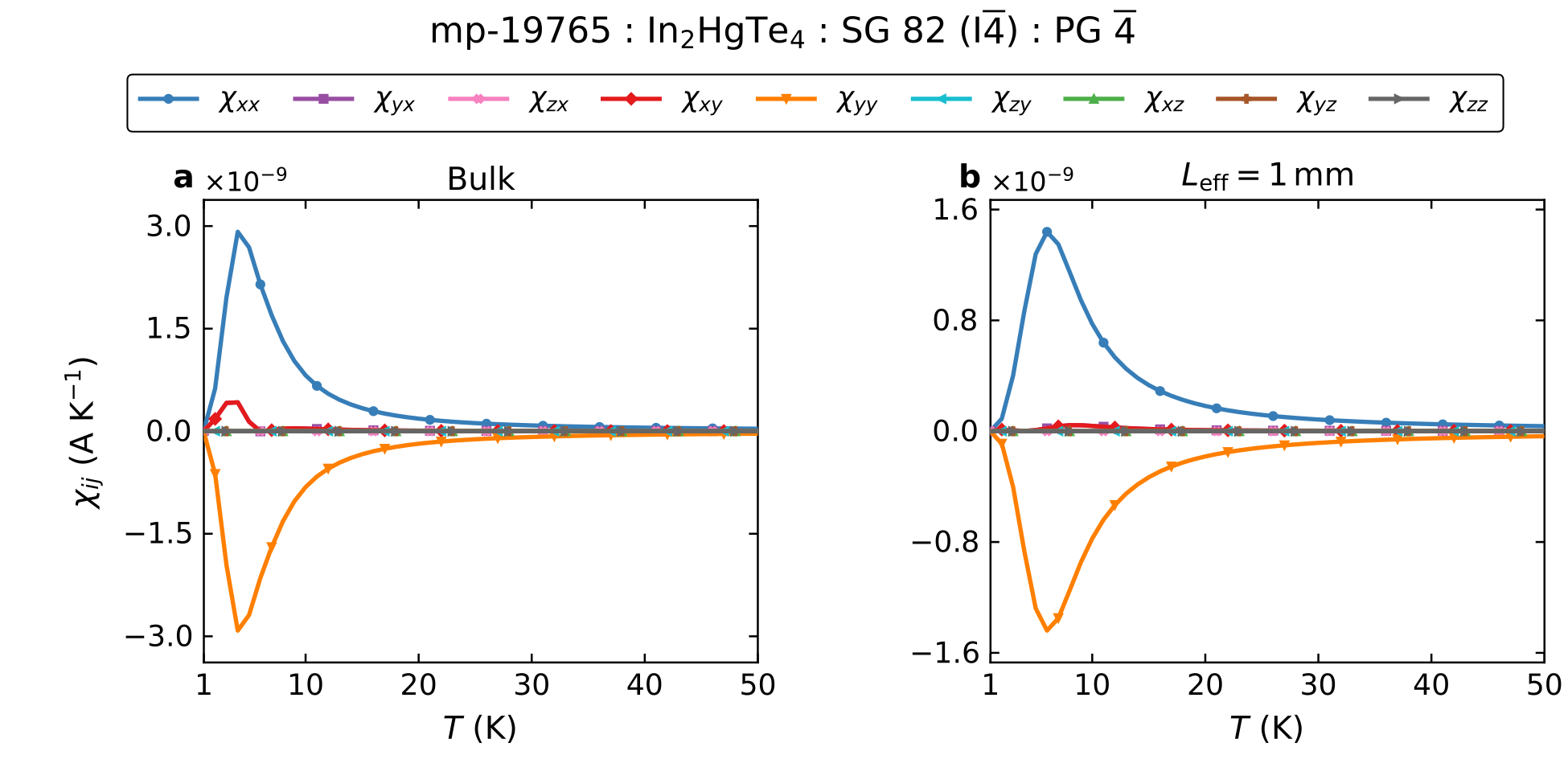}
  \caption{Temperature dependence of the phonon magnetic  susceptibility  of $\mathrm{In_{2}HgTe_{4}}$ (\texttt{mp-19765}) in SG 82 (see Table~\ref{tab:ideal-transport}). The left and right panels show the nine signed components of $\chi_{ij}$ for bulk and $L_{\rm eff} = 1$\,mm, respectively. Colors and markers distinguish the tensor components.}
  \label{fig:ideal-chi-mp-19765}
  \end{figure}

\begin{figure}[!p]
  \centering
  \includegraphics[width=\linewidth]{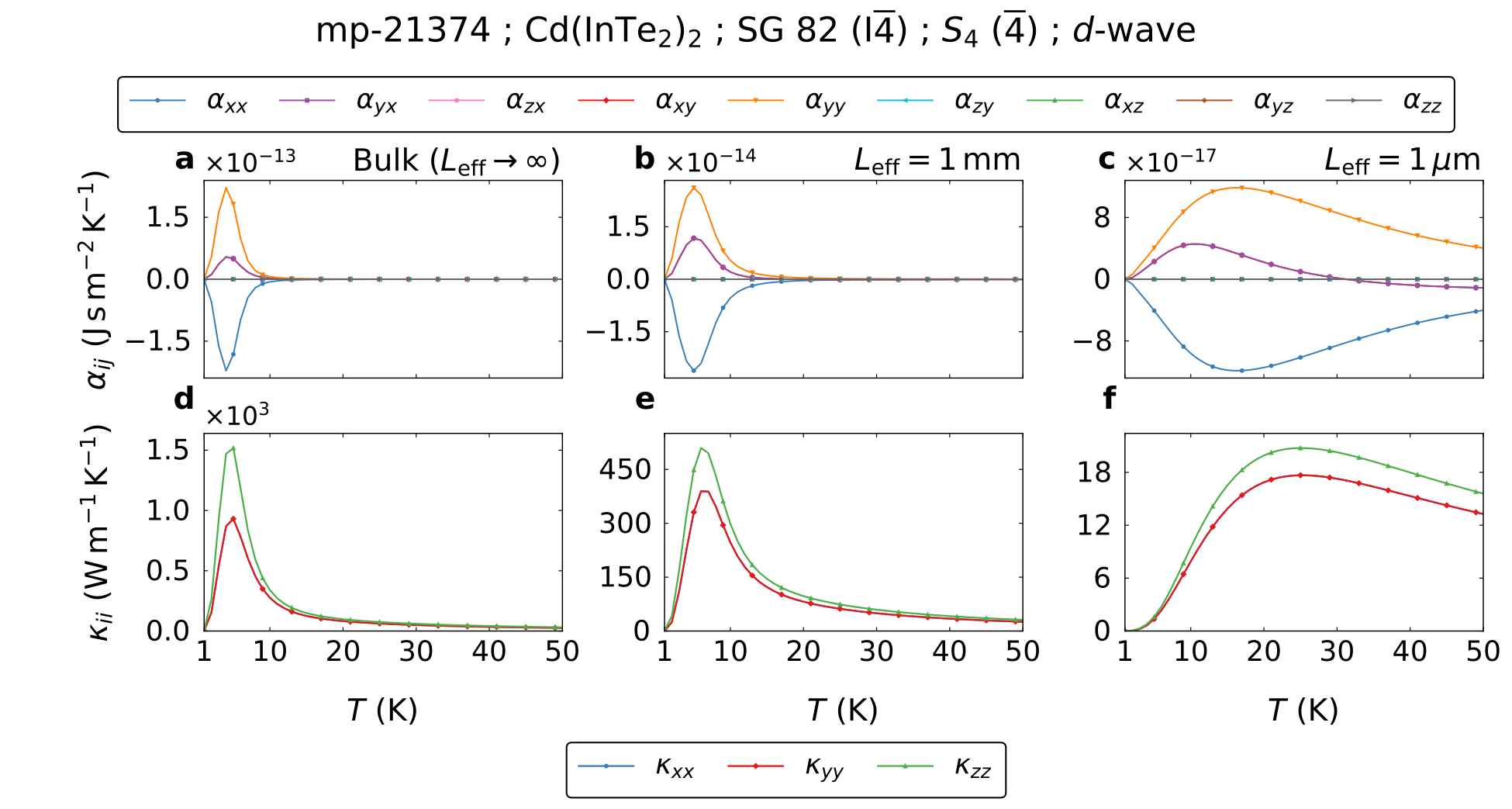}
  \caption{Temperature dependence of the phonon Edelstein susceptibility and lattice thermal conductivity of $\mathrm{Cd(InTe_{2})_{2}}$ (\texttt{mp-21374}) in SG 82 (see Table~\ref{tab:ideal-transport}). (a)--(c) Signed components of the phonon Edelstein tensor $\alpha_{ij}$ for bulk, $L_{\rm eff} = 1$\,mm, and $L_{\rm eff} = 1$\,$\mu$m, respectively. (d)--(f) Diagonal lattice thermal conductivity components $\kappa_{xx}$, $\kappa_{yy}$, and $\kappa_{zz}$ for the same sizes. Colors and markers distinguish the tensor components.}
  \label{fig:response-mp-21374}
  \end{figure}

\begin{figure}[!p]
  \centering
  \includegraphics[width=\linewidth]{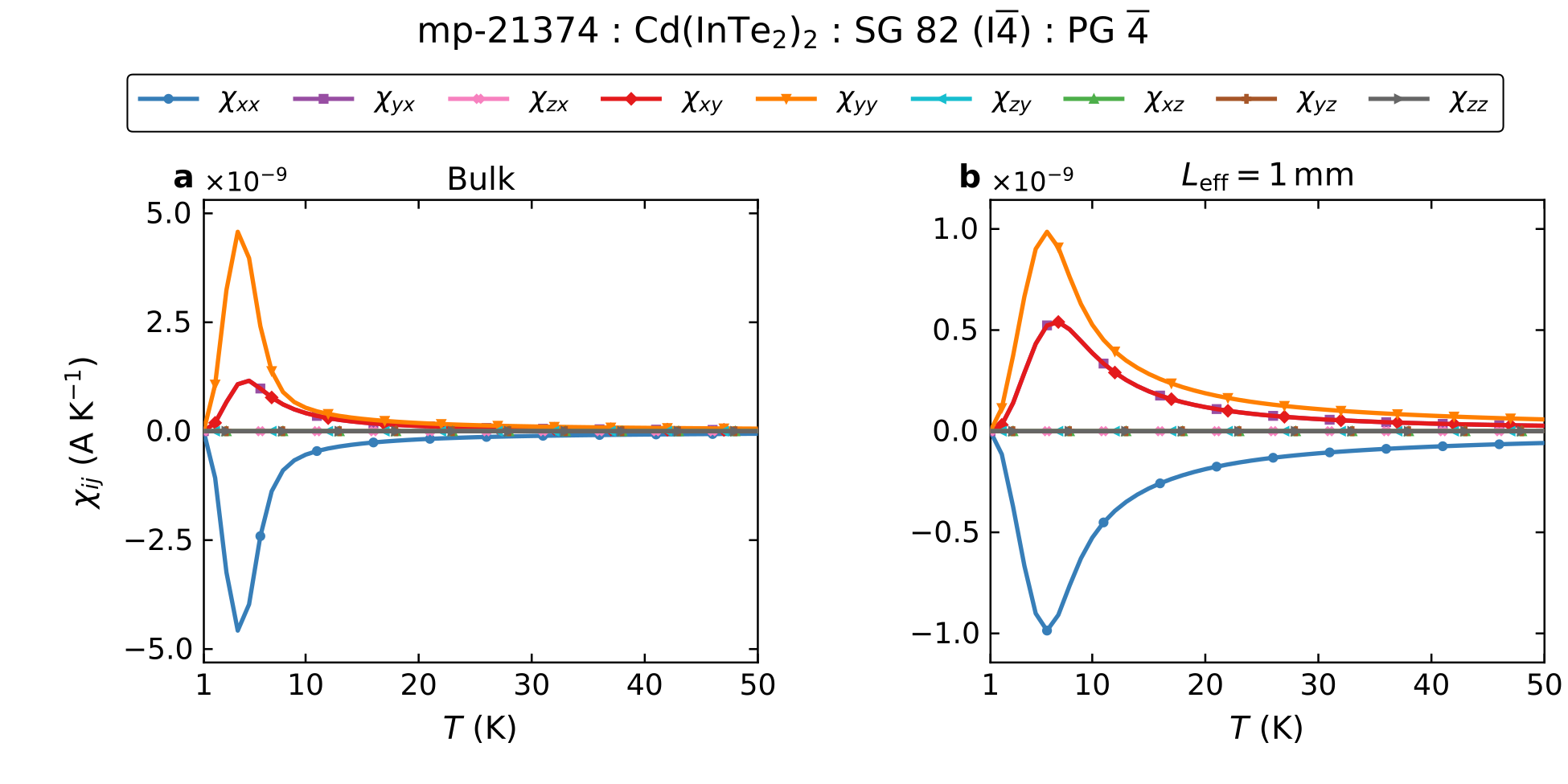}
  \caption{Temperature dependence of the phonon magnetic  susceptibility  of $\mathrm{Cd(InTe_{2})_{2}}$ (\texttt{mp-21374}) in SG 82 (see Table~\ref{tab:ideal-transport}). The left and right panels show the nine signed components of $\chi_{ij}$ for bulk and $L_{\rm eff} = 1$\,mm, respectively. Colors and markers distinguish the tensor components.}
  \label{fig:ideal-chi-mp-21374}
  \end{figure}

\begin{figure}[!p]
  \centering
  \includegraphics[width=\linewidth]{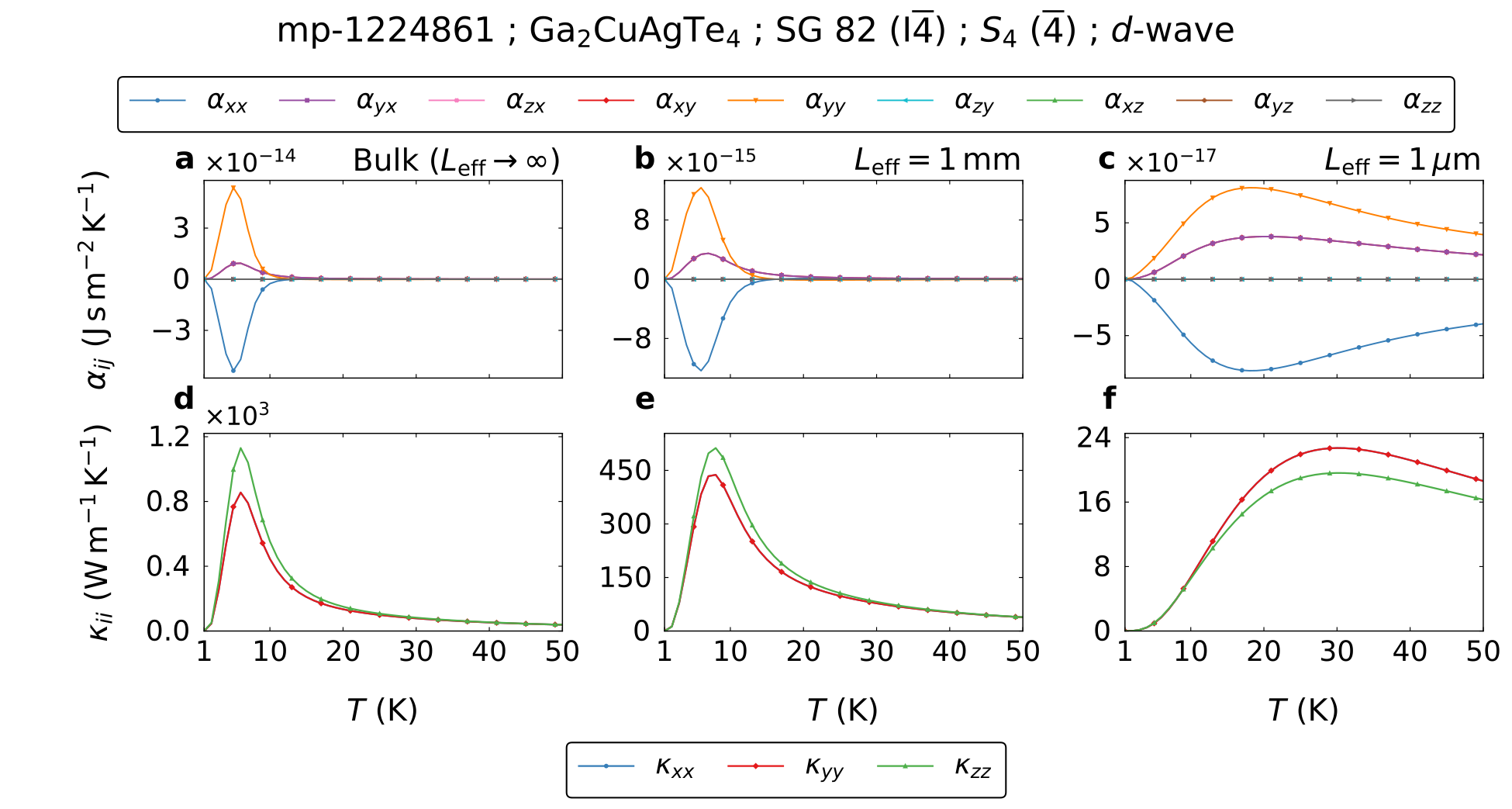}
  \caption{Temperature dependence of the phonon Edelstein susceptibility and lattice thermal conductivity of $\mathrm{Ga_{2}CuAgTe_{4}}$ (\texttt{mp-1224861}) in SG 82 (see Table~\ref{tab:ideal-transport}). (a)--(c) Signed components of the phonon Edelstein tensor $\alpha_{ij}$ for bulk, $L_{\rm eff} = 1$\,mm, and $L_{\rm eff} = 1$\,$\mu$m, respectively. (d)--(f) Diagonal lattice thermal conductivity components $\kappa_{xx}$, $\kappa_{yy}$, and $\kappa_{zz}$ for the same sizes. Colors and markers distinguish the tensor components.}
  \label{fig:response-mp-1224861}
  \end{figure}

\begin{figure}[!p]
  \centering
  \includegraphics[width=\linewidth]{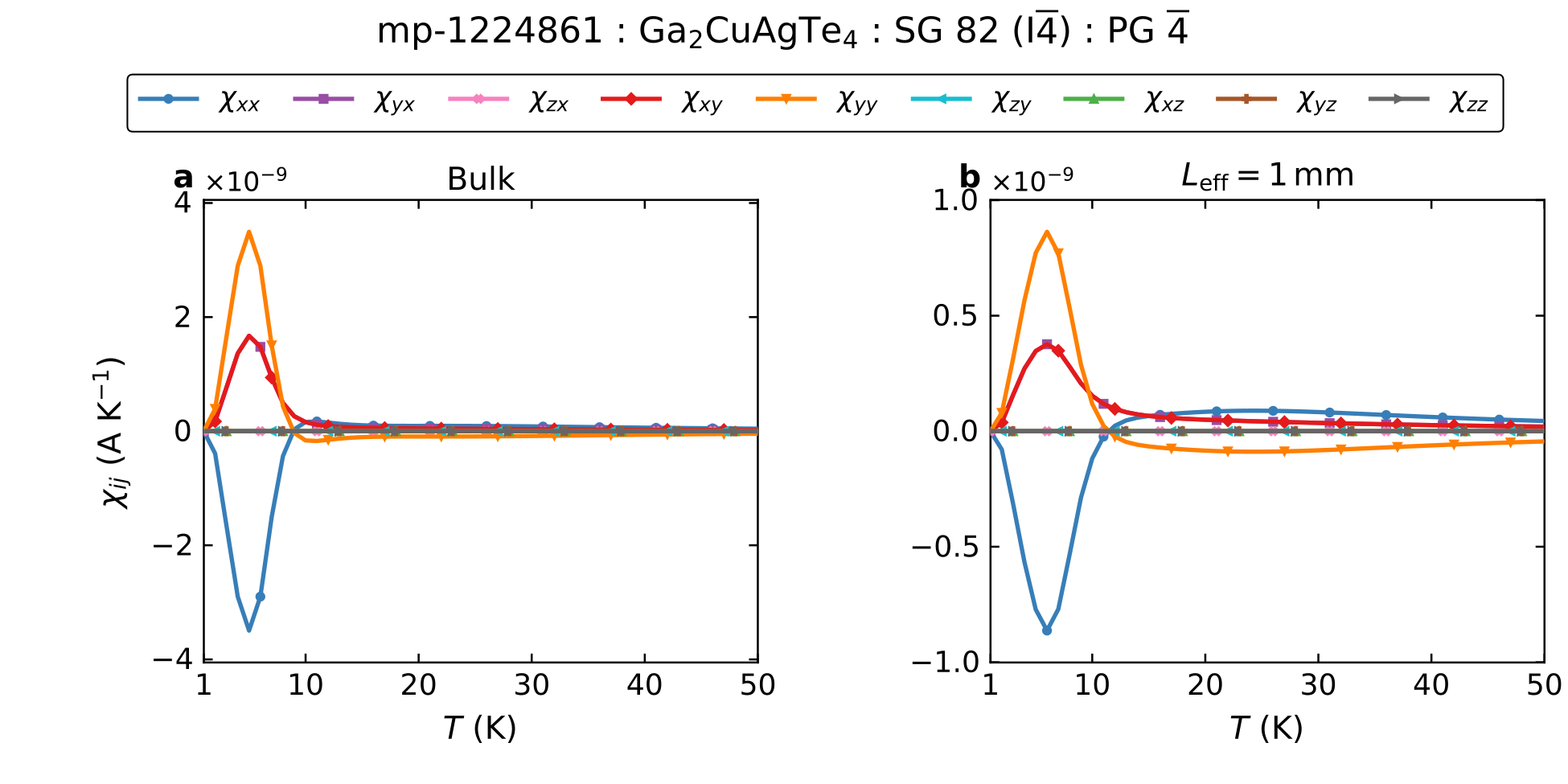}
  \caption{Temperature dependence of the phonon magnetic  susceptibility  of $\mathrm{Ga_{2}CuAgTe_{4}}$ (\texttt{mp-1224861}) in SG 82 (see Table~\ref{tab:ideal-transport}). The left and right panels show the nine signed components of $\chi_{ij}$ for bulk and $L_{\rm eff} = 1$\,mm, respectively. Colors and markers distinguish the tensor components.}
  \label{fig:ideal-chi-mp-1224861}
  \end{figure}

\begin{figure}[!p]
  \centering
  \includegraphics[width=\linewidth]{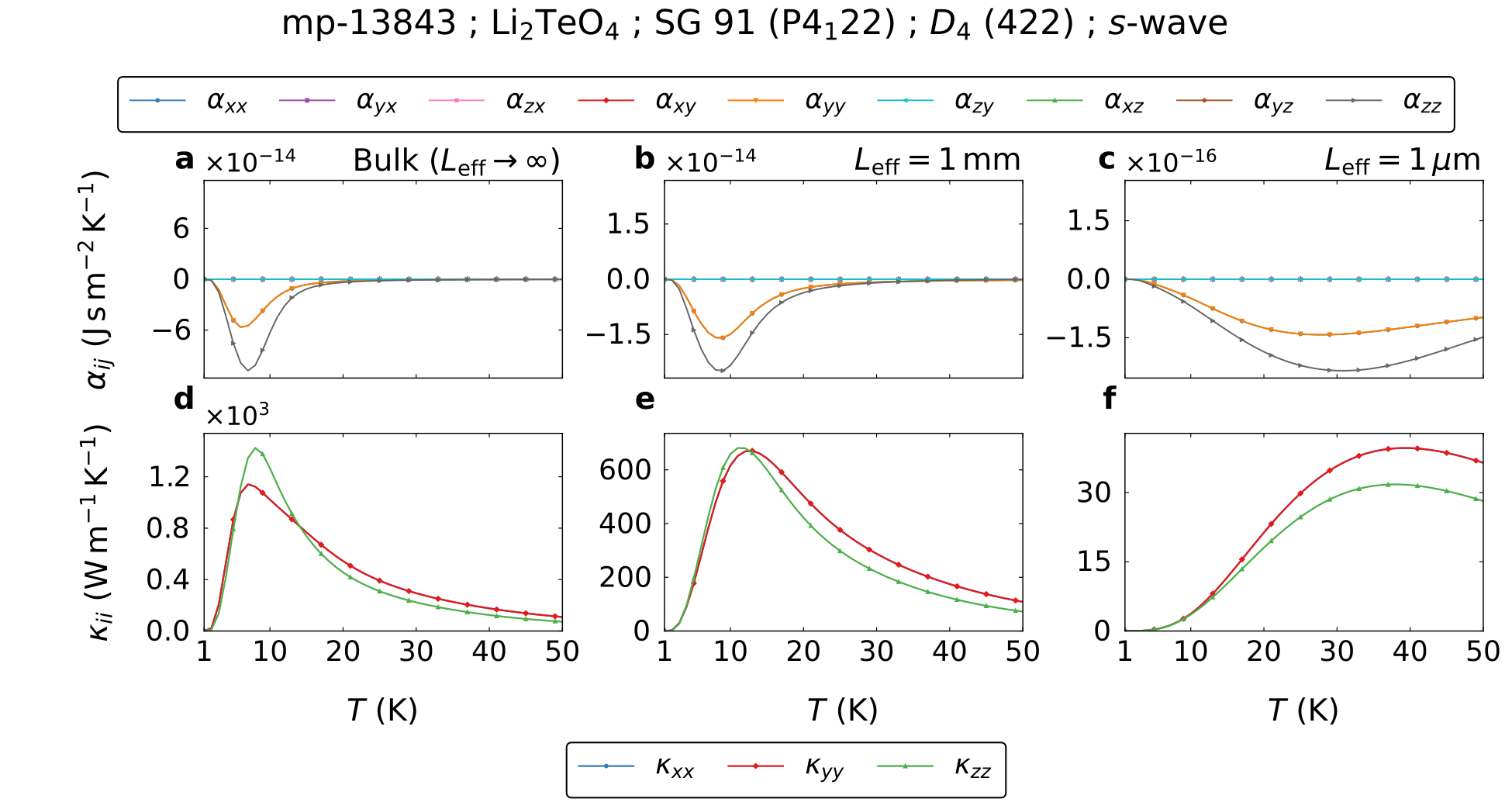}
  \caption{Temperature dependence of the phonon Edelstein susceptibility and lattice thermal conductivity of $\mathrm{Li_{2}TeO_{4}}$ (\texttt{mp-13843}) in SG 91 (see Table~\ref{tab:ideal-transport}). (a)--(c) Signed components of the phonon Edelstein tensor $\alpha_{ij}$ for bulk, $L_{\rm eff} = 1$\,mm, and $L_{\rm eff} = 1$\,$\mu$m, respectively. (d)--(f) Diagonal lattice thermal conductivity components $\kappa_{xx}$, $\kappa_{yy}$, and $\kappa_{zz}$ for the same sizes. Colors and markers distinguish the tensor components.}
  \label{fig:response-mp-13843}
  \end{figure}

\begin{figure}[!p]
  \centering
  \includegraphics[width=\linewidth]{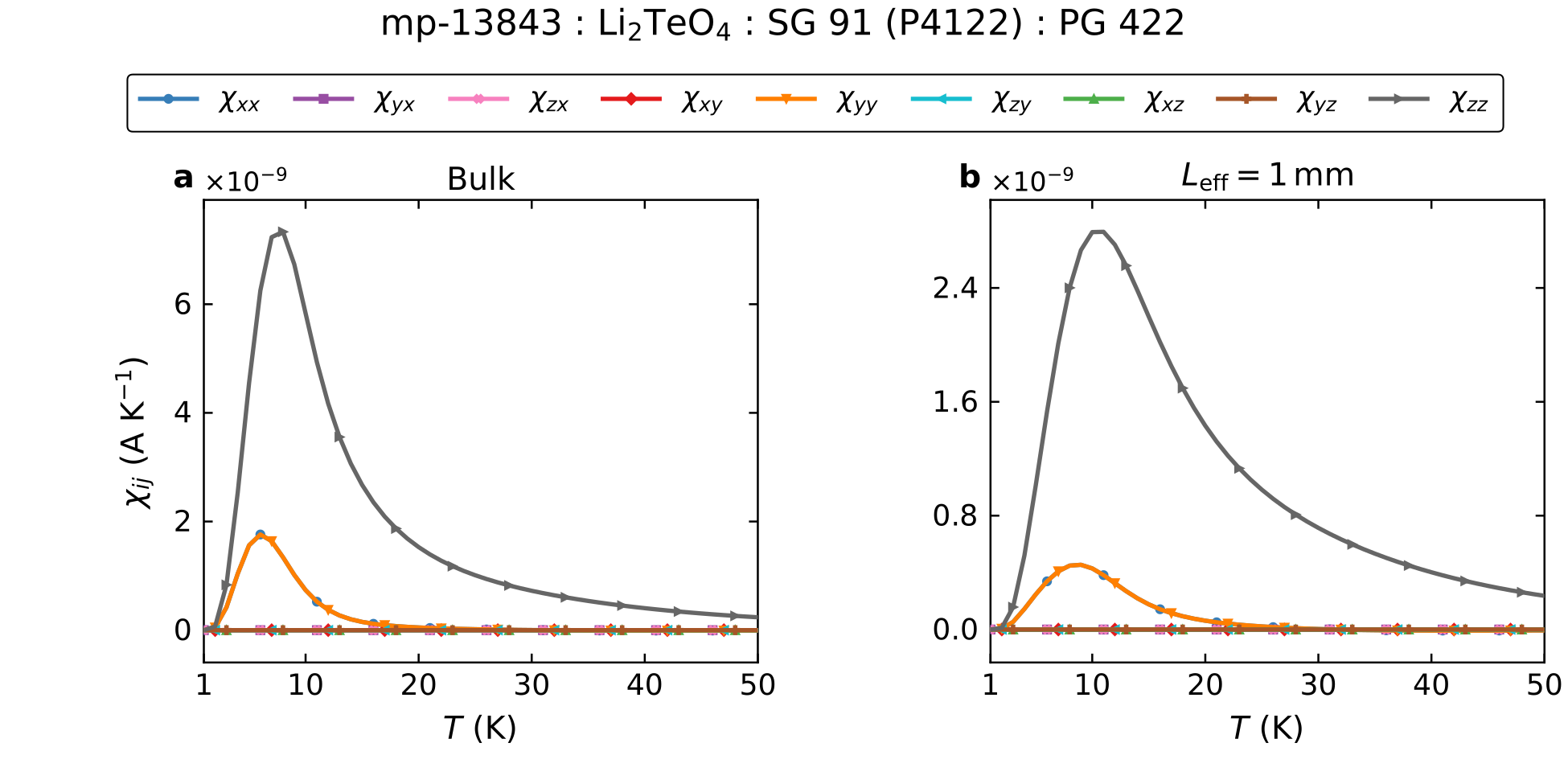}
  \caption{Temperature dependence of the phonon magnetic  susceptibility  of $\mathrm{Li_{2}TeO_{4}}$ (\texttt{mp-13843}) in SG 91 (see Table~\ref{tab:ideal-transport}). The left and right panels show the nine signed components of $\chi_{ij}$ for bulk and $L_{\rm eff} = 1$\,mm, respectively. Colors and markers distinguish the tensor components.}
  \label{fig:ideal-chi-mp-13843}
  \end{figure}

\begin{figure}[!p]
  \centering
  \includegraphics[width=\linewidth]{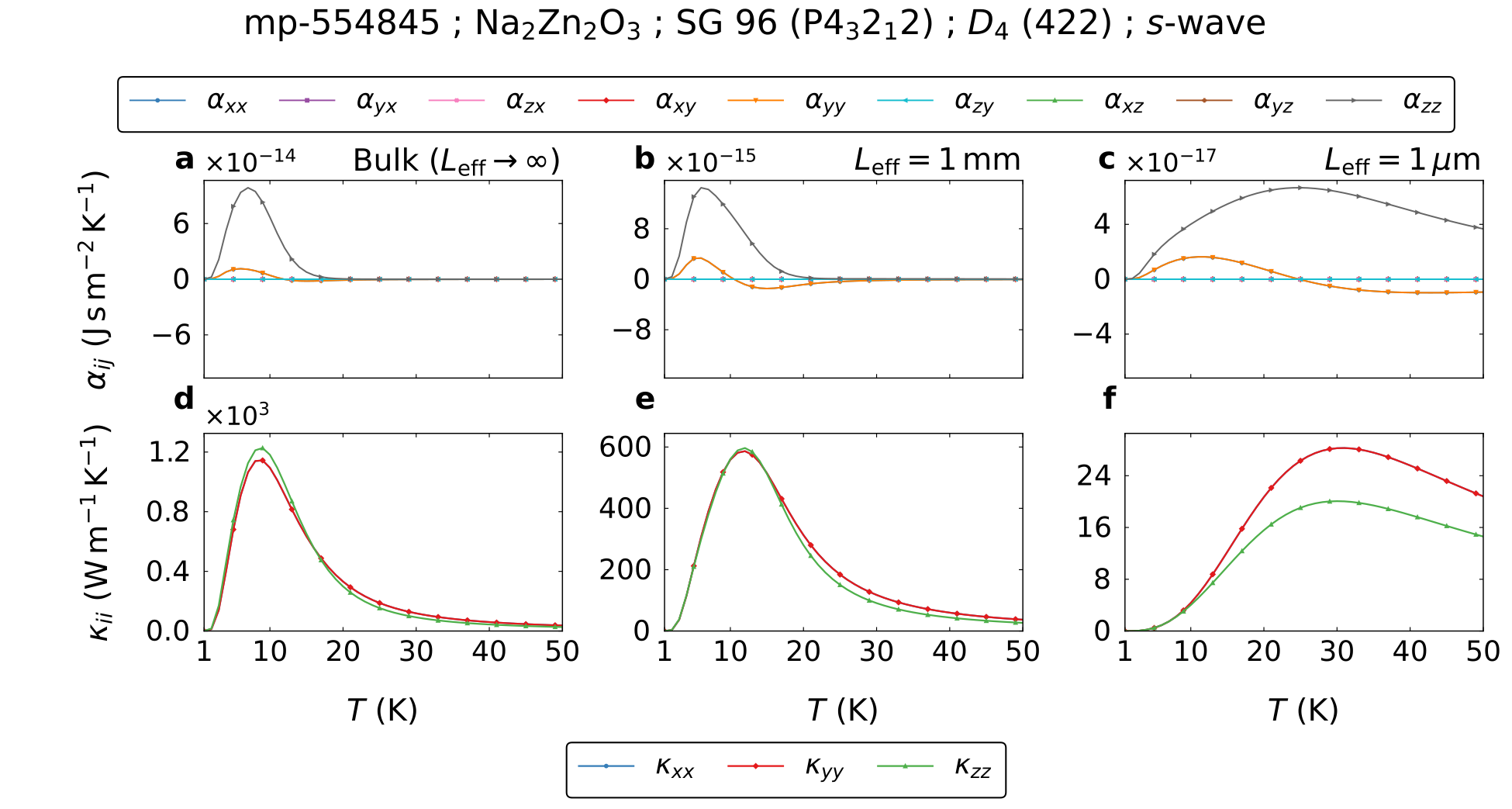}
  \caption{Temperature dependence of the phonon Edelstein susceptibility and lattice thermal conductivity of $\mathrm{Na_{2}Zn_{2}O_{3}}$ (\texttt{mp-554845}) in SG 96 (see Table~\ref{tab:ideal-transport}). (a)--(c) Signed components of the phonon Edelstein tensor $\alpha_{ij}$ for bulk, $L_{\rm eff} = 1$\,mm, and $L_{\rm eff} = 1$\,$\mu$m, respectively. (d)--(f) Diagonal lattice thermal conductivity components $\kappa_{xx}$, $\kappa_{yy}$, and $\kappa_{zz}$ for the same sizes. Colors and markers distinguish the tensor components.}
  \label{fig:response-mp-554845}
  \end{figure}

\begin{figure}[!p]
  \centering
  \includegraphics[width=\linewidth]{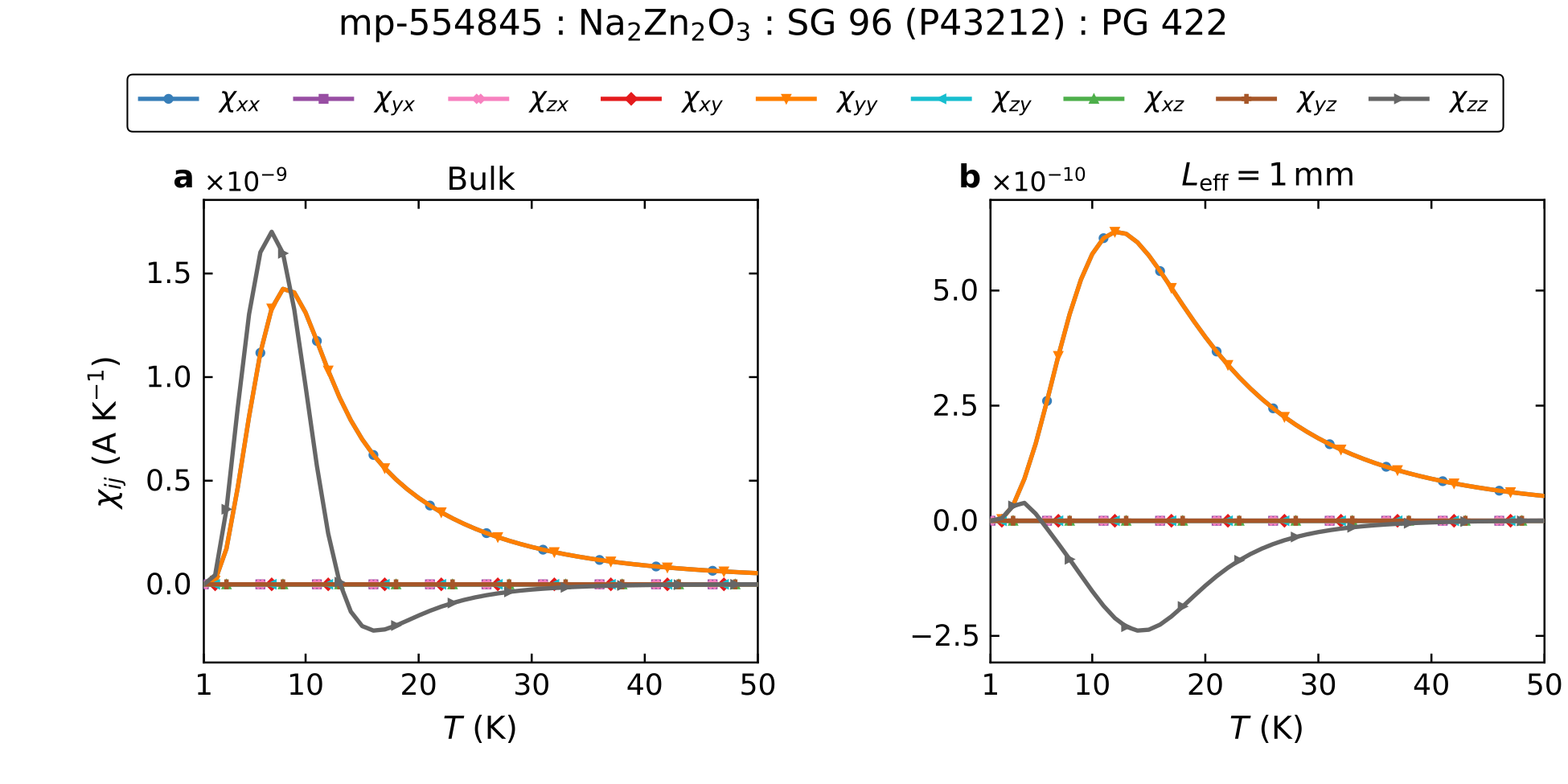}
  \caption{Temperature dependence of the phonon magnetic  susceptibility  of $\mathrm{Na_{2}Zn_{2}O_{3}}$ (\texttt{mp-554845}) in SG 96 (see Table~\ref{tab:ideal-transport}). The left and right panels show the nine signed components of $\chi_{ij}$ for bulk and $L_{\rm eff} = 1$\,mm, respectively. Colors and markers distinguish the tensor components.}
  \label{fig:ideal-chi-mp-554845}
  \end{figure}

\begin{figure}[!p]
  \centering
  \includegraphics[width=\linewidth]{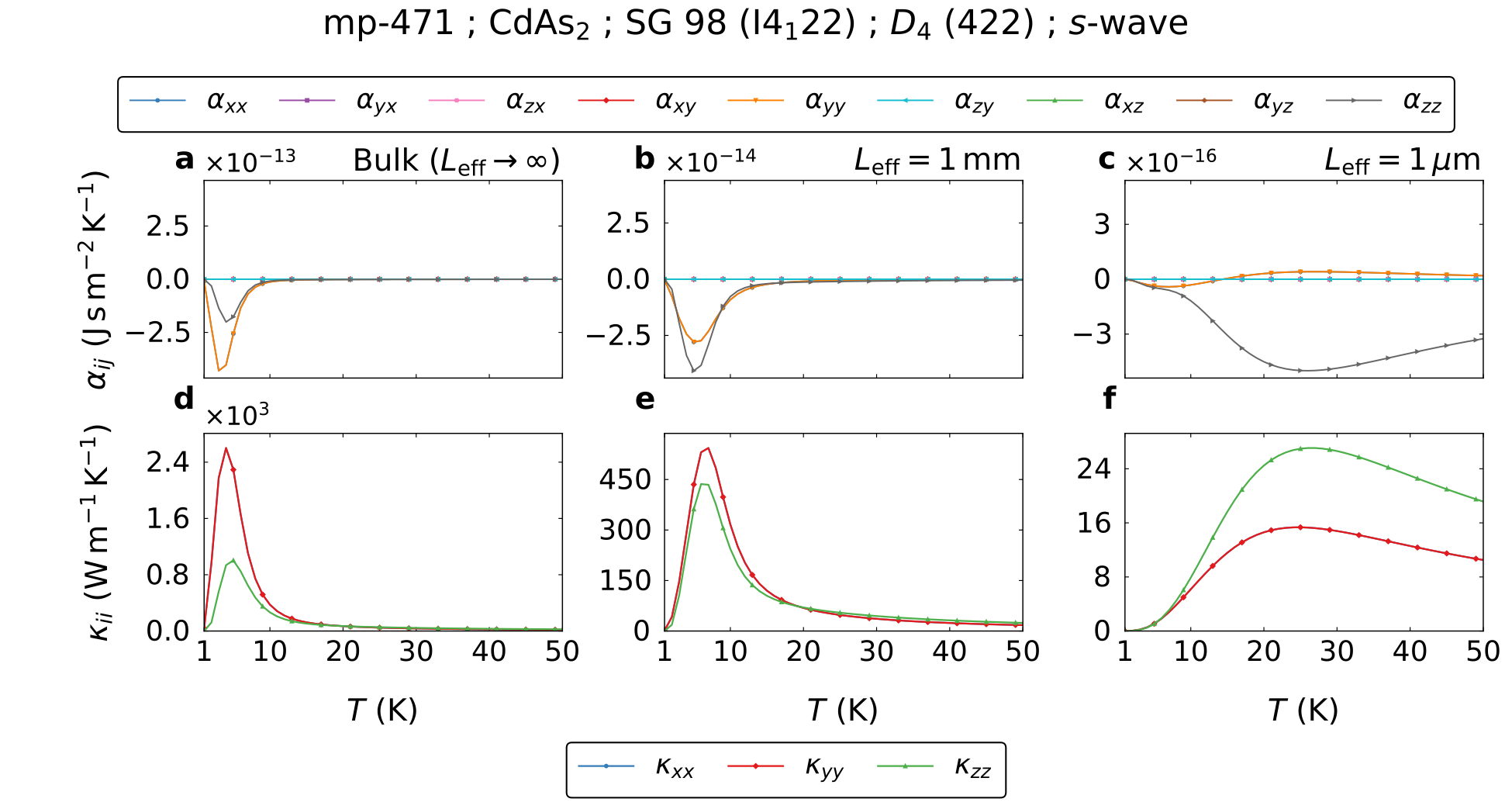}
  \caption{Temperature dependence of the phonon Edelstein susceptibility and lattice thermal conductivity of $\mathrm{CdAs_{2}}$ (\texttt{mp-471}) in SG 98 (see Table~\ref{tab:ideal-transport}). (a)--(c) Signed components of the phonon Edelstein tensor $\alpha_{ij}$ for bulk, $L_{\rm eff} = 1$\,mm, and $L_{\rm eff} = 1$\,$\mu$m, respectively. (d)--(f) Diagonal lattice thermal conductivity components $\kappa_{xx}$, $\kappa_{yy}$, and $\kappa_{zz}$ for the same sizes. Colors and markers distinguish the tensor components.}
  \label{fig:response-mp-471}
  \end{figure}

\begin{figure}[!p]
  \centering
  \includegraphics[width=\linewidth]{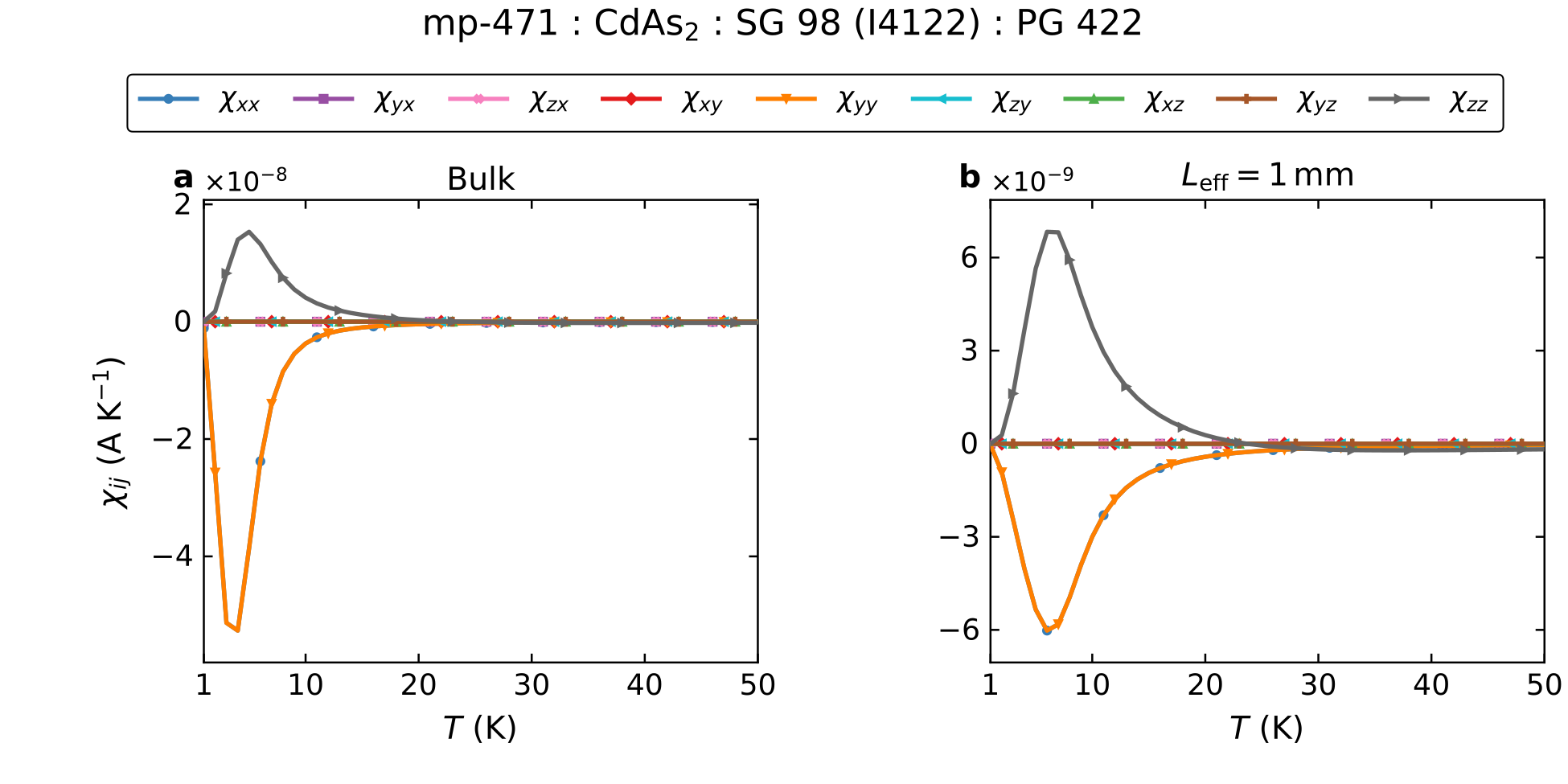}
  \caption{Temperature dependence of the phonon magnetic  susceptibility  of $\mathrm{CdAs_{2}}$ (\texttt{mp-471}) in SG 98 (see Table~\ref{tab:ideal-transport}). The left and right panels show the nine signed components of $\chi_{ij}$ for bulk and $L_{\rm eff} = 1$\,mm, respectively. Colors and markers distinguish the tensor components.}
  \label{fig:ideal-chi-mp-471}
  \end{figure}

\begin{figure}[!p]
  \centering
  \includegraphics[width=\linewidth]{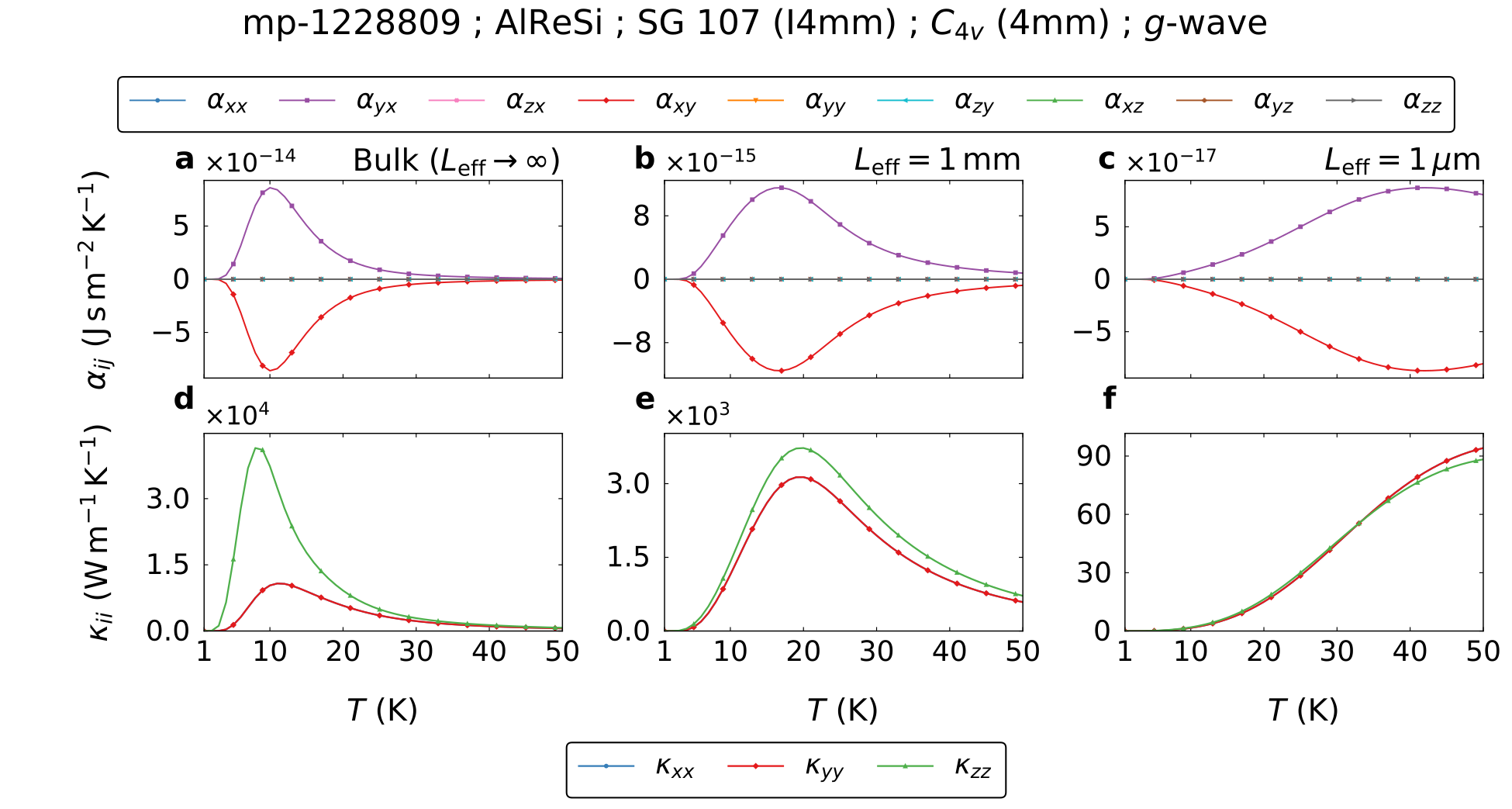}
  \caption{Temperature dependence of the phonon Edelstein susceptibility and lattice thermal conductivity of $\mathrm{AlReSi}$ (\texttt{mp-1228809}) in SG 107 (see Table~\ref{tab:ideal-transport}). (a)--(c) Signed components of the phonon Edelstein tensor $\alpha_{ij}$ for bulk, $L_{\rm eff} = 1$\,mm, and $L_{\rm eff} = 1$\,$\mu$m, respectively. (d)--(f) Diagonal lattice thermal conductivity components $\kappa_{xx}$, $\kappa_{yy}$, and $\kappa_{zz}$ for the same sizes. Colors and markers distinguish the tensor components.}
  \label{fig:response-mp-1228809}
  \end{figure}

\begin{figure}[!p]
  \centering
  \includegraphics[width=\linewidth]{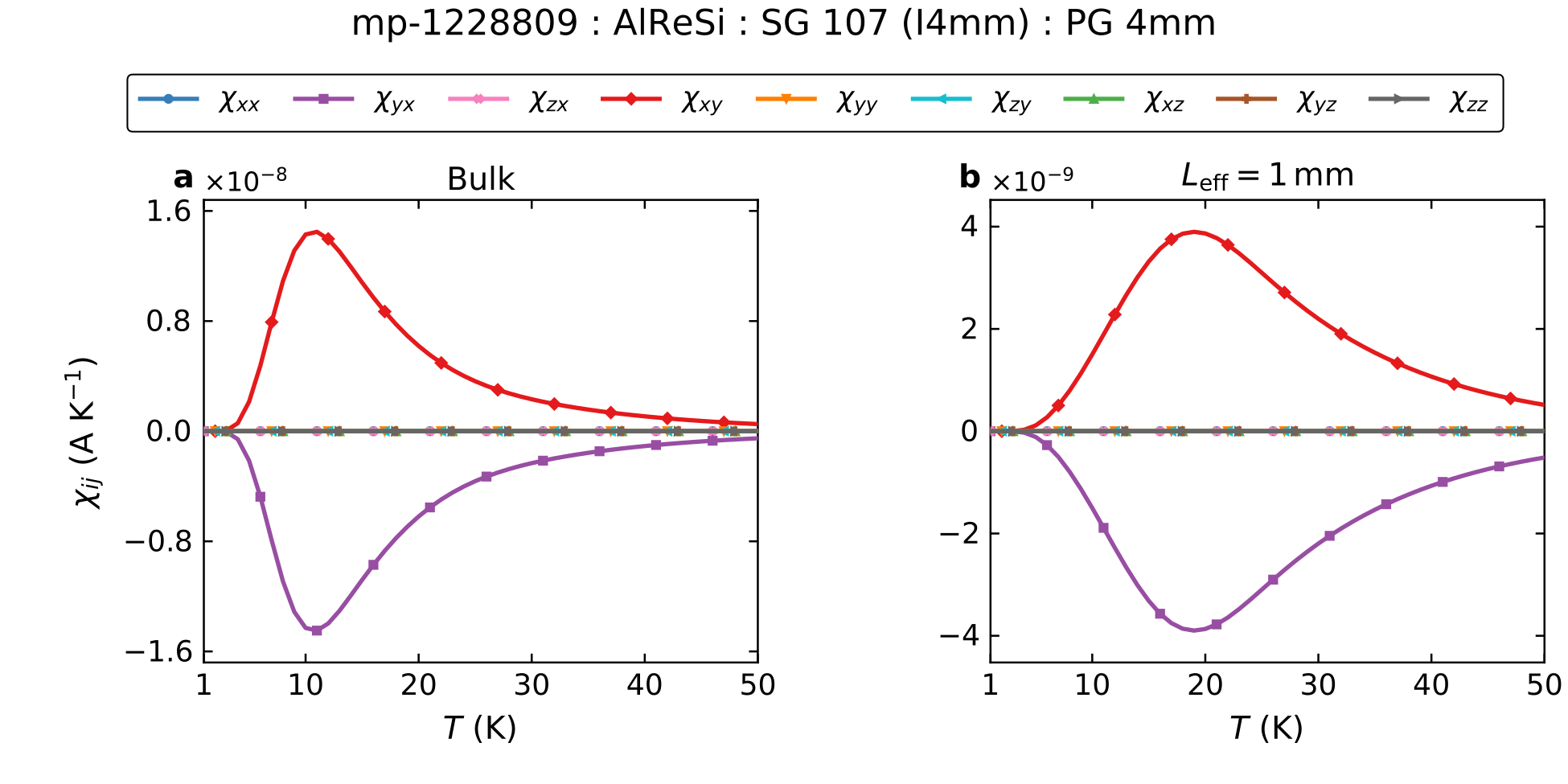}
  \caption{Temperature dependence of the phonon magnetic  susceptibility  of $\mathrm{AlReSi}$ (\texttt{mp-1228809}) in SG 107 (see Table~\ref{tab:ideal-transport}). The left and right panels show the nine signed components of $\chi_{ij}$ for bulk and $L_{\rm eff} = 1$\,mm, respectively. Colors and markers distinguish the tensor components.}
  \label{fig:ideal-chi-mp-1228809}
  \end{figure}

\begin{figure}[!p]
  \centering
  \includegraphics[width=\linewidth]{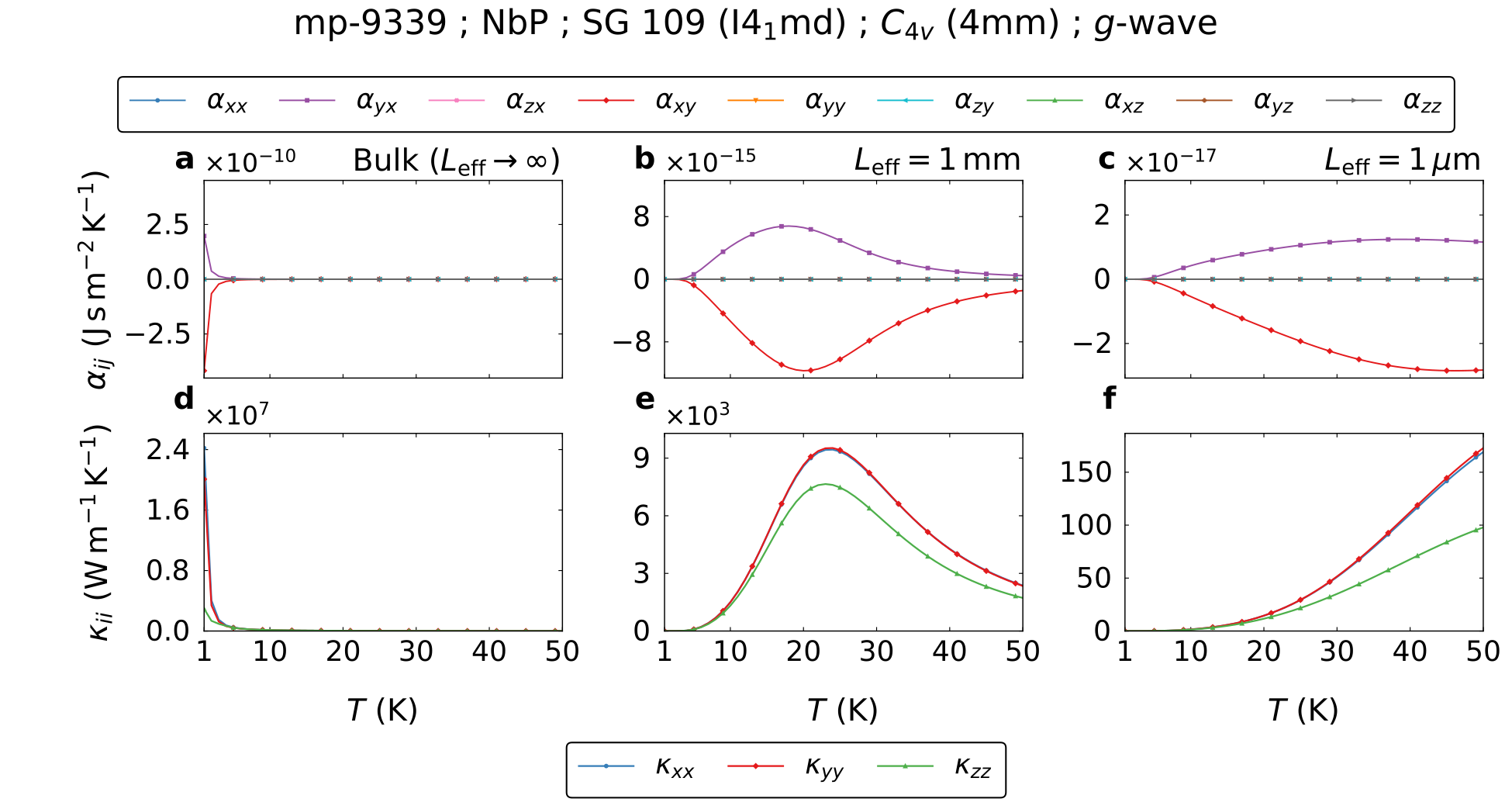}
  \caption{Temperature dependence of the phonon Edelstein susceptibility and lattice thermal conductivity of $\mathrm{NbP}$ (\texttt{mp-9339}) in SG 109 (see Table~\ref{tab:ideal-transport}). (a)--(c) Signed components of the phonon Edelstein tensor $\alpha_{ij}$ for bulk, $L_{\rm eff} = 1$\,mm, and $L_{\rm eff} = 1$\,$\mu$m, respectively. (d)--(f) Diagonal lattice thermal conductivity components $\kappa_{xx}$, $\kappa_{yy}$, and $\kappa_{zz}$ for the same sizes. Colors and markers distinguish the tensor components.}
  \label{fig:response-mp-9339}
  \end{figure}

\begin{figure}[!p]
  \centering
  \includegraphics[width=\linewidth]{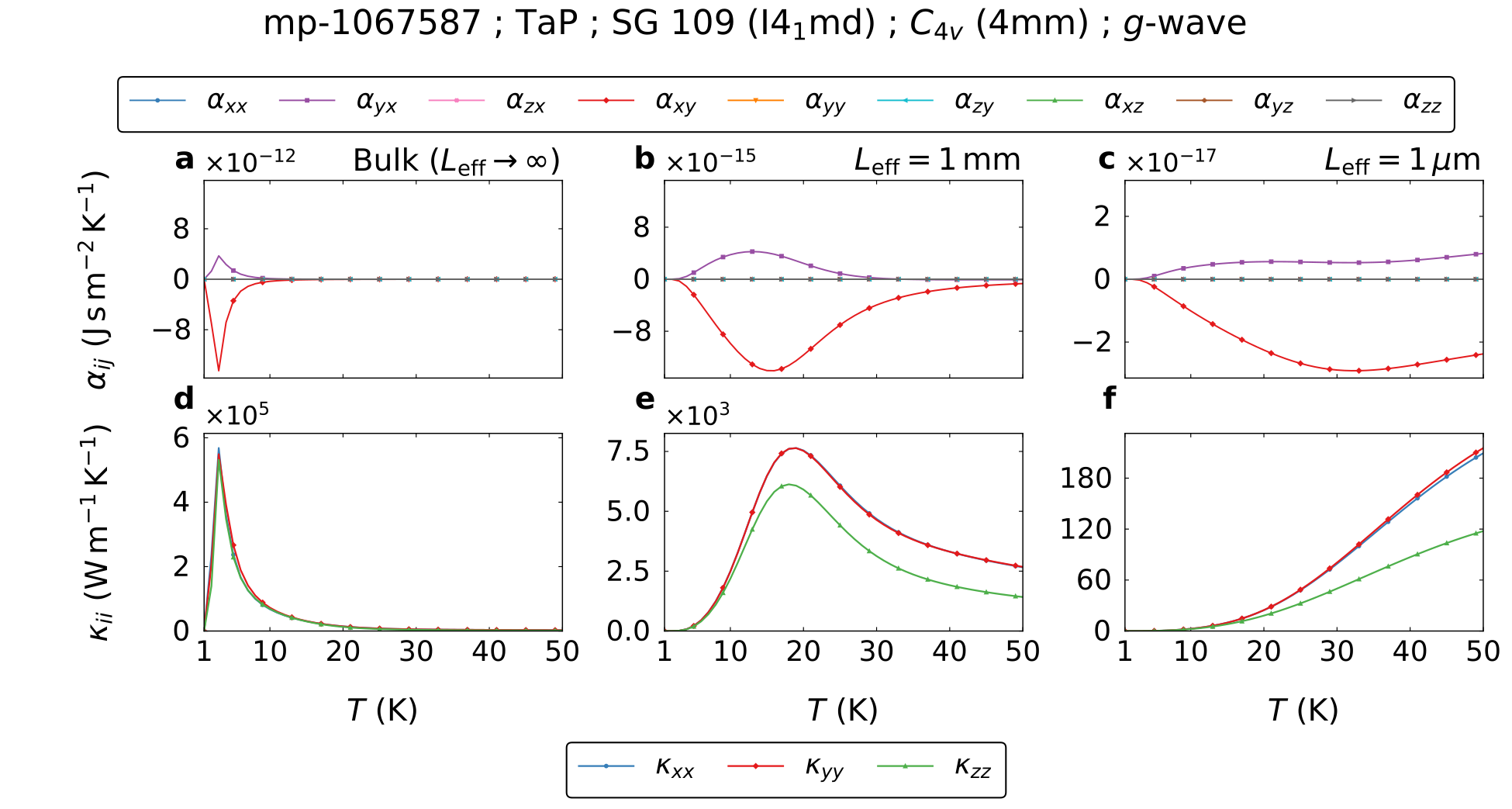}
  \caption{Temperature dependence of the phonon Edelstein susceptibility and lattice thermal conductivity of $\mathrm{TaP}$ (\texttt{mp-1067587}) in SG 109 (see Table~\ref{tab:ideal-transport}). (a)--(c) Signed components of the phonon Edelstein tensor $\alpha_{ij}$ for bulk, $L_{\rm eff} = 1$\,mm, and $L_{\rm eff} = 1$\,$\mu$m, respectively. (d)--(f) Diagonal lattice thermal conductivity components $\kappa_{xx}$, $\kappa_{yy}$, and $\kappa_{zz}$ for the same sizes. Colors and markers distinguish the tensor components.}
  \label{fig:response-mp-1067587}
  \end{figure}

\begin{figure}[!p]
  \centering
  \includegraphics[width=\linewidth]{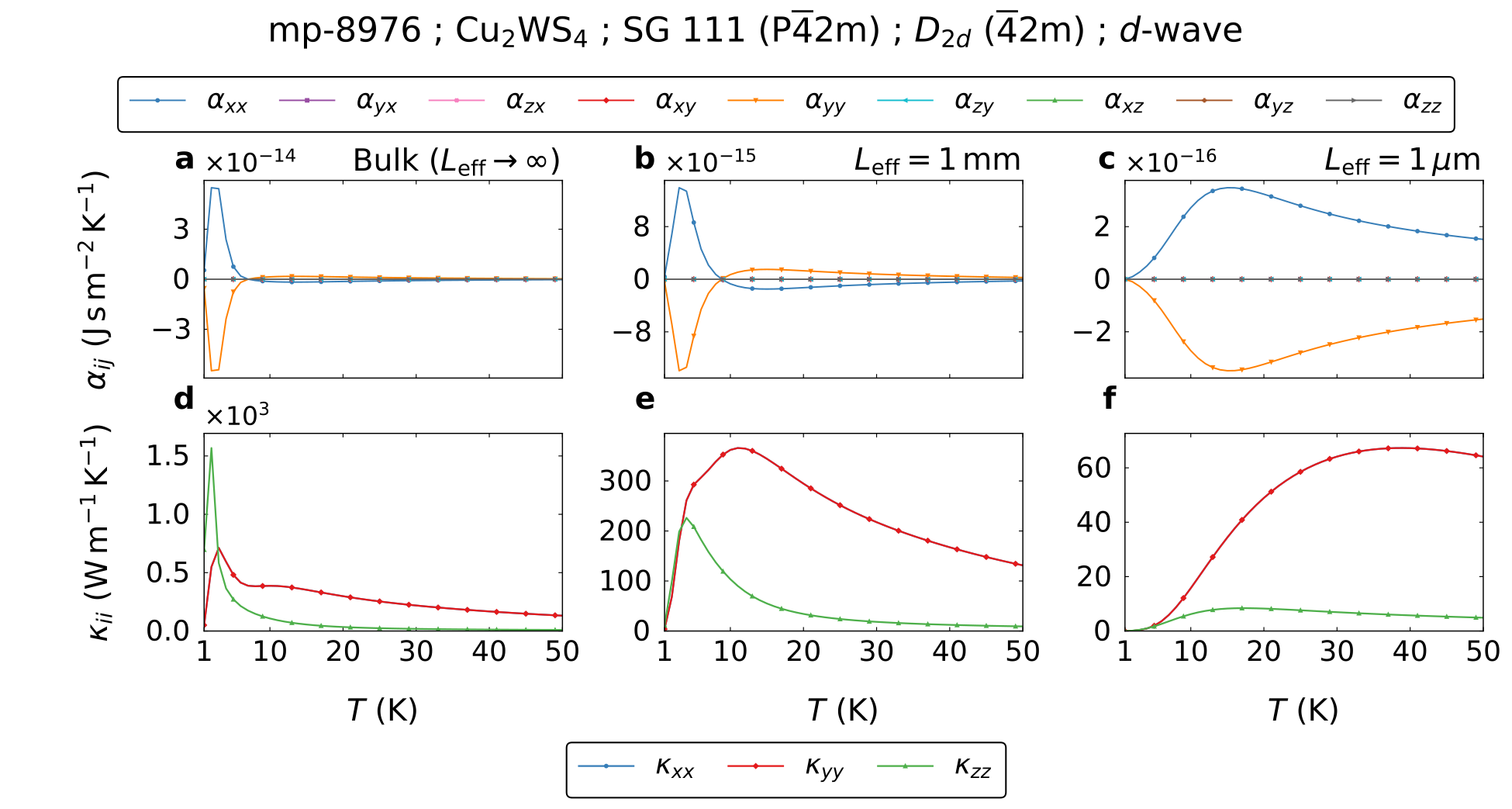}
  \caption{Temperature dependence of the phonon Edelstein susceptibility and lattice thermal conductivity of $\mathrm{Cu_{2}WS_{4}}$ (\texttt{mp-8976}) in SG 111 (see Table~\ref{tab:ideal-transport}). (a)--(c) Signed components of the phonon Edelstein tensor $\alpha_{ij}$ for bulk, $L_{\rm eff} = 1$\,mm, and $L_{\rm eff} = 1$\,$\mu$m, respectively. (d)--(f) Diagonal lattice thermal conductivity components $\kappa_{xx}$, $\kappa_{yy}$, and $\kappa_{zz}$ for the same sizes. Colors and markers distinguish the tensor components.}
  \label{fig:response-mp-8976}
  \end{figure}

\begin{figure}[!p]
  \centering
  \includegraphics[width=\linewidth]{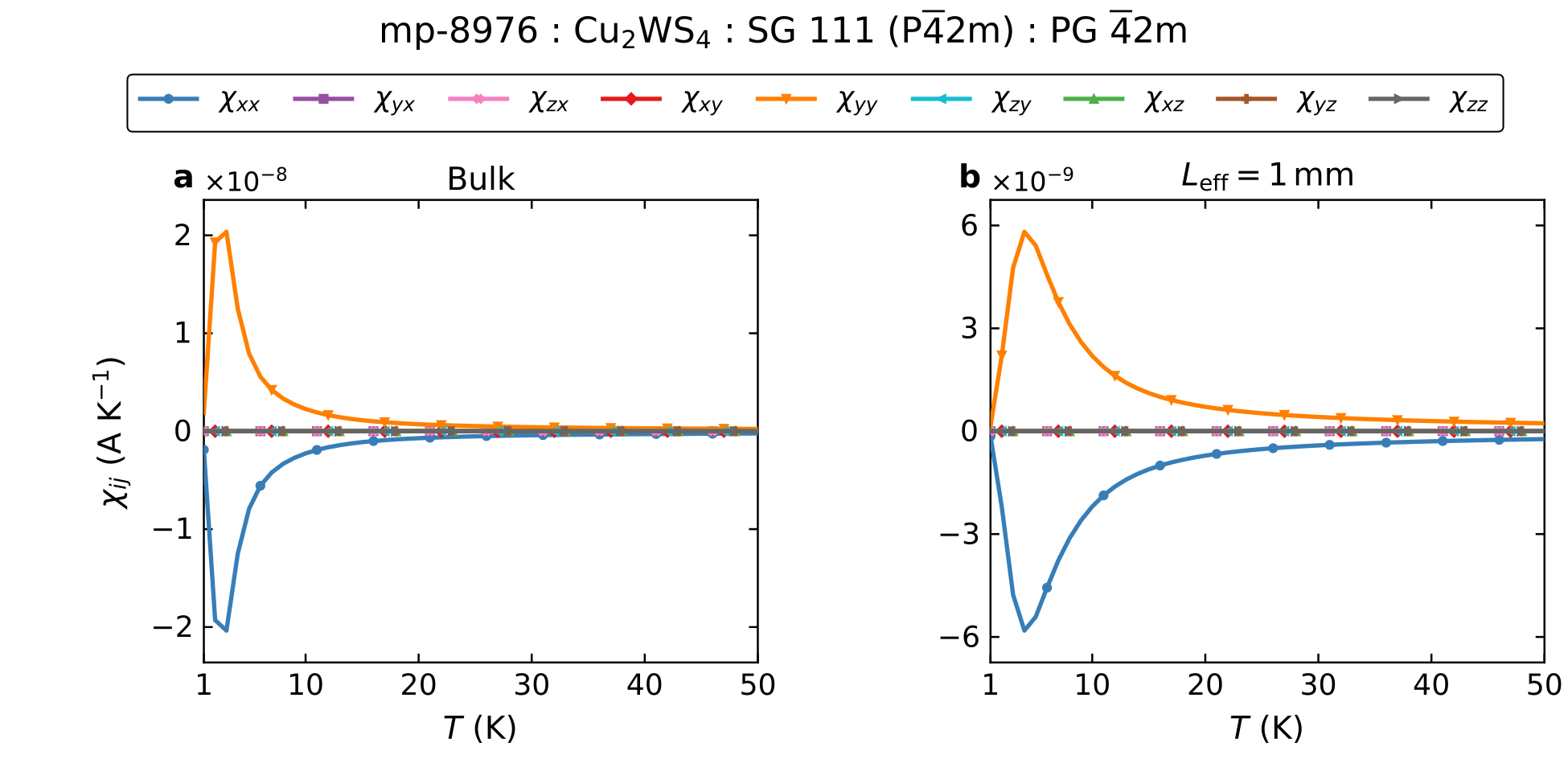}
  \caption{Temperature dependence of the phonon magnetic  susceptibility  of $\mathrm{Cu_{2}WS_{4}}$ (\texttt{mp-8976}) in SG 111 (see Table~\ref{tab:ideal-transport}). The left and right panels show the nine signed components of $\chi_{ij}$ for bulk and $L_{\rm eff} = 1$\,mm, respectively. Colors and markers distinguish the tensor components.}
  \label{fig:ideal-chi-mp-8976}
  \end{figure}

\begin{figure}[!p]
  \centering
  \includegraphics[width=\linewidth]{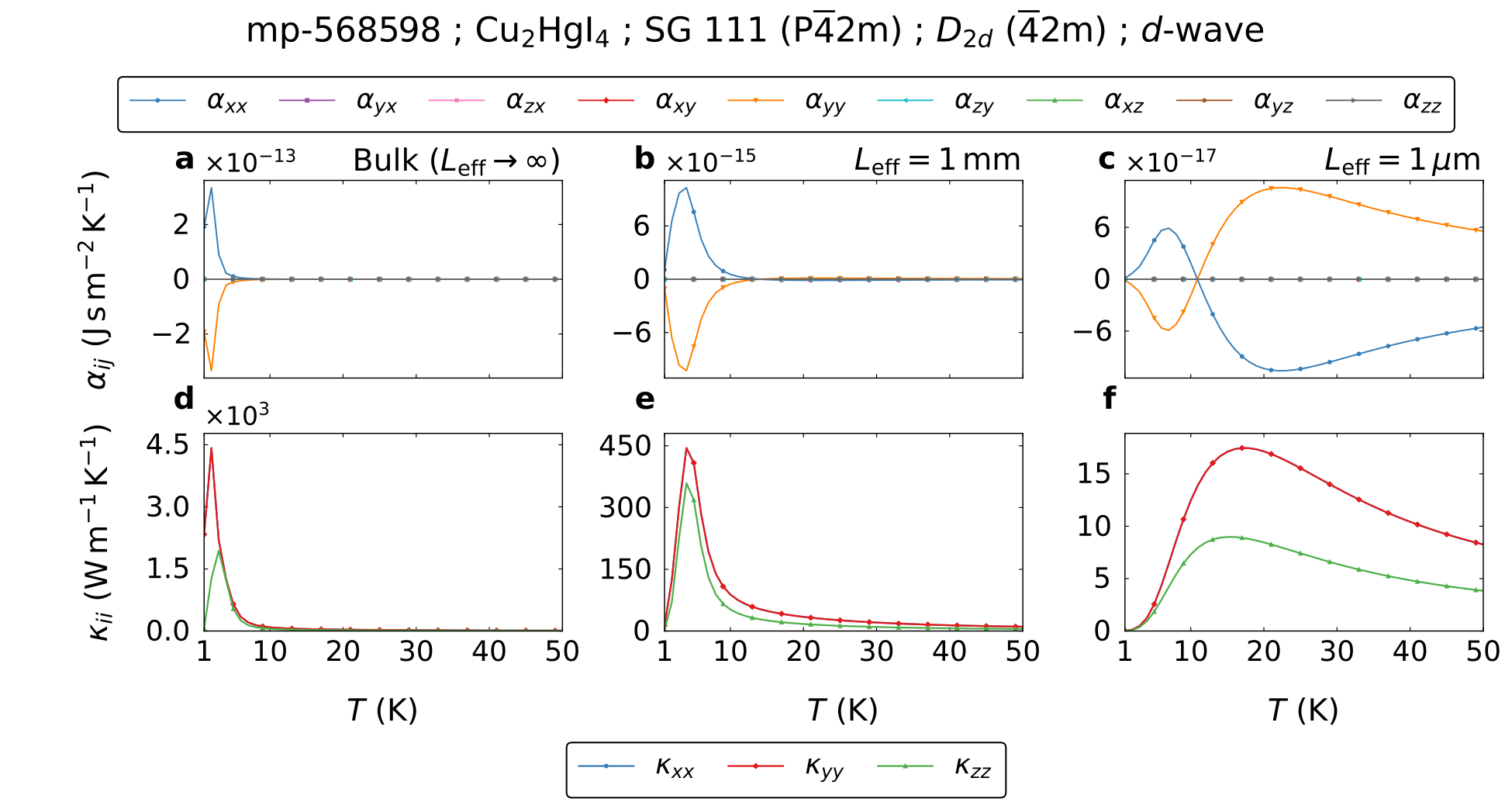}
  \caption{Temperature dependence of the phonon Edelstein susceptibility and lattice thermal conductivity of $\mathrm{Cu_{2}HgI_{4}}$ (\texttt{mp-568598}) in SG 111 (see Table~\ref{tab:ideal-transport}). (a)--(c) Signed components of the phonon Edelstein tensor $\alpha_{ij}$ for bulk, $L_{\rm eff} = 1$\,mm, and $L_{\rm eff} = 1$\,$\mu$m, respectively. (d)--(f) Diagonal lattice thermal conductivity components $\kappa_{xx}$, $\kappa_{yy}$, and $\kappa_{zz}$ for the same sizes. Colors and markers distinguish the tensor components.}
  \label{fig:response-mp-568598}
  \end{figure}

\begin{figure}[!p]
  \centering
  \includegraphics[width=\linewidth]{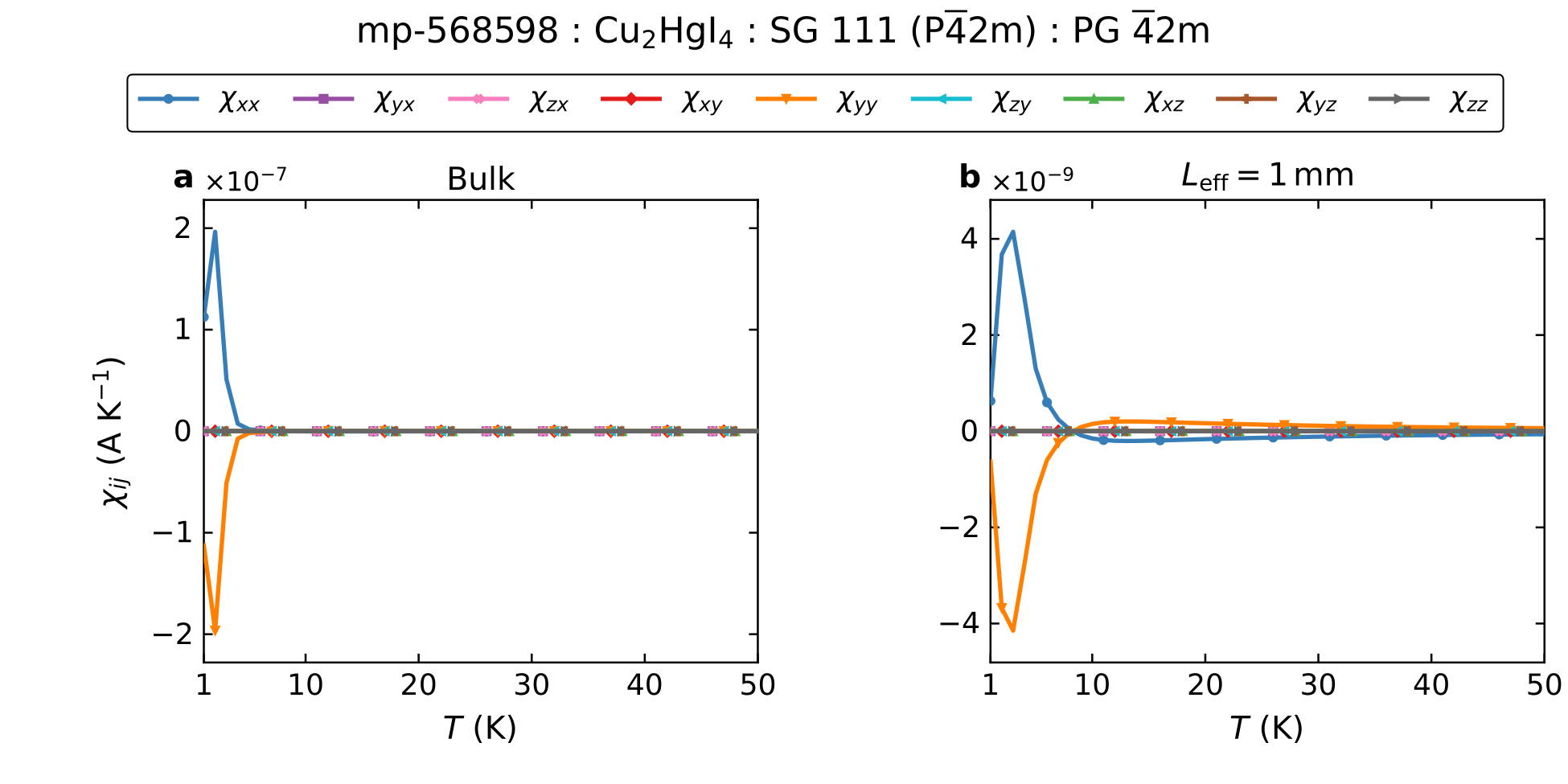}
  \caption{Temperature dependence of the phonon magnetic  susceptibility  of $\mathrm{Cu_{2}HgI_{4}}$ (\texttt{mp-568598}) in SG 111 (see Table~\ref{tab:ideal-transport}). The left and right panels show the nine signed components of $\chi_{ij}$ for bulk and $L_{\rm eff} = 1$\,mm, respectively. Colors and markers distinguish the tensor components.}
  \label{fig:ideal-chi-mp-568598}
  \end{figure}

\begin{figure}[!p]
  \centering
  \includegraphics[width=\linewidth]{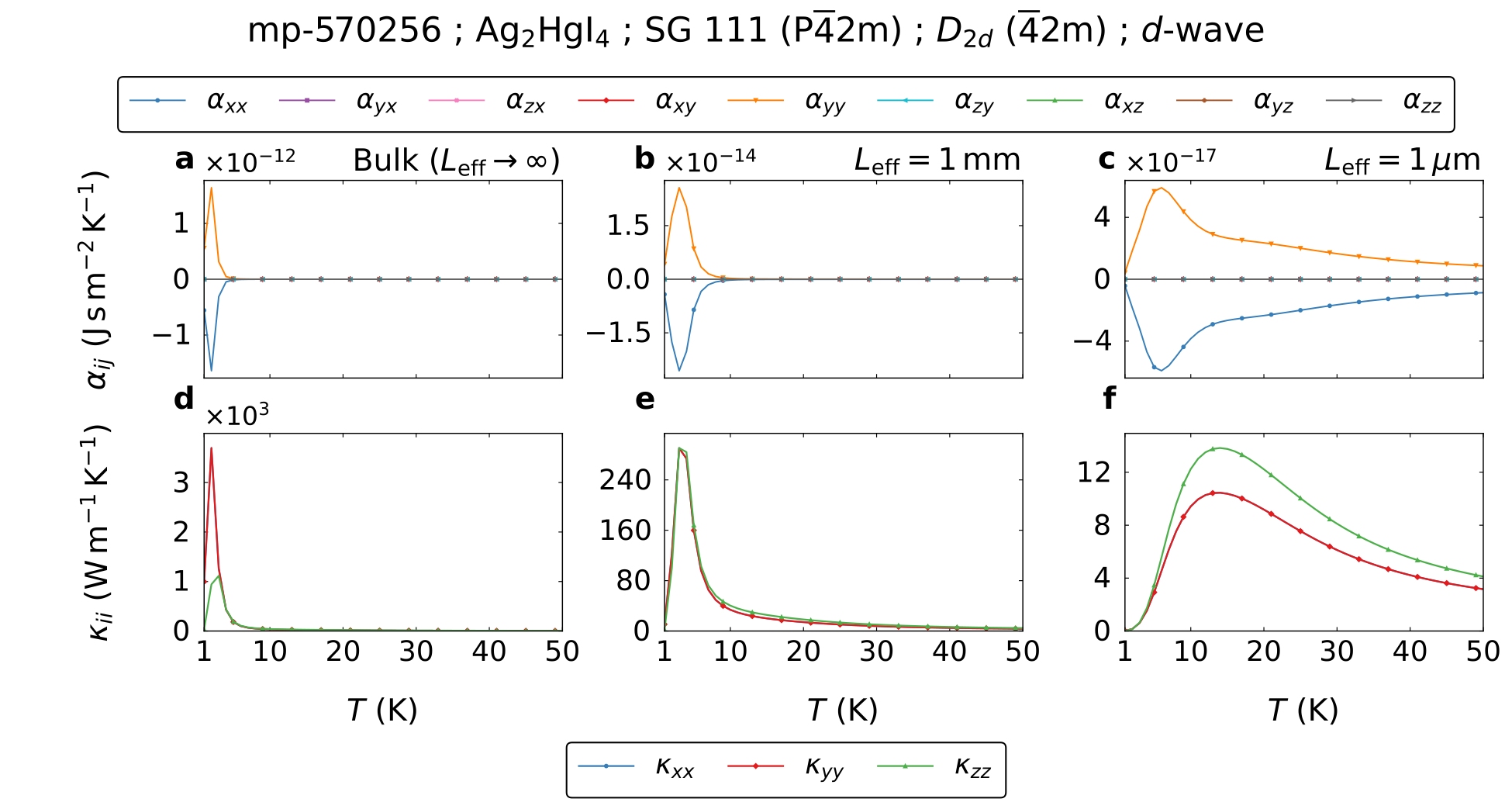}
  \caption{Temperature dependence of the phonon Edelstein susceptibility and lattice thermal conductivity of $\mathrm{Ag_{2}HgI_{4}}$ (\texttt{mp-570256}) in SG 111 (see Table~\ref{tab:ideal-transport}). (a)--(c) Signed components of the phonon Edelstein tensor $\alpha_{ij}$ for bulk, $L_{\rm eff} = 1$\,mm, and $L_{\rm eff} = 1$\,$\mu$m, respectively. (d)--(f) Diagonal lattice thermal conductivity components $\kappa_{xx}$, $\kappa_{yy}$, and $\kappa_{zz}$ for the same sizes. Colors and markers distinguish the tensor components.}
  \label{fig:response-mp-570256}
  \end{figure}

\begin{figure}[!p]
  \centering
  \includegraphics[width=\linewidth]{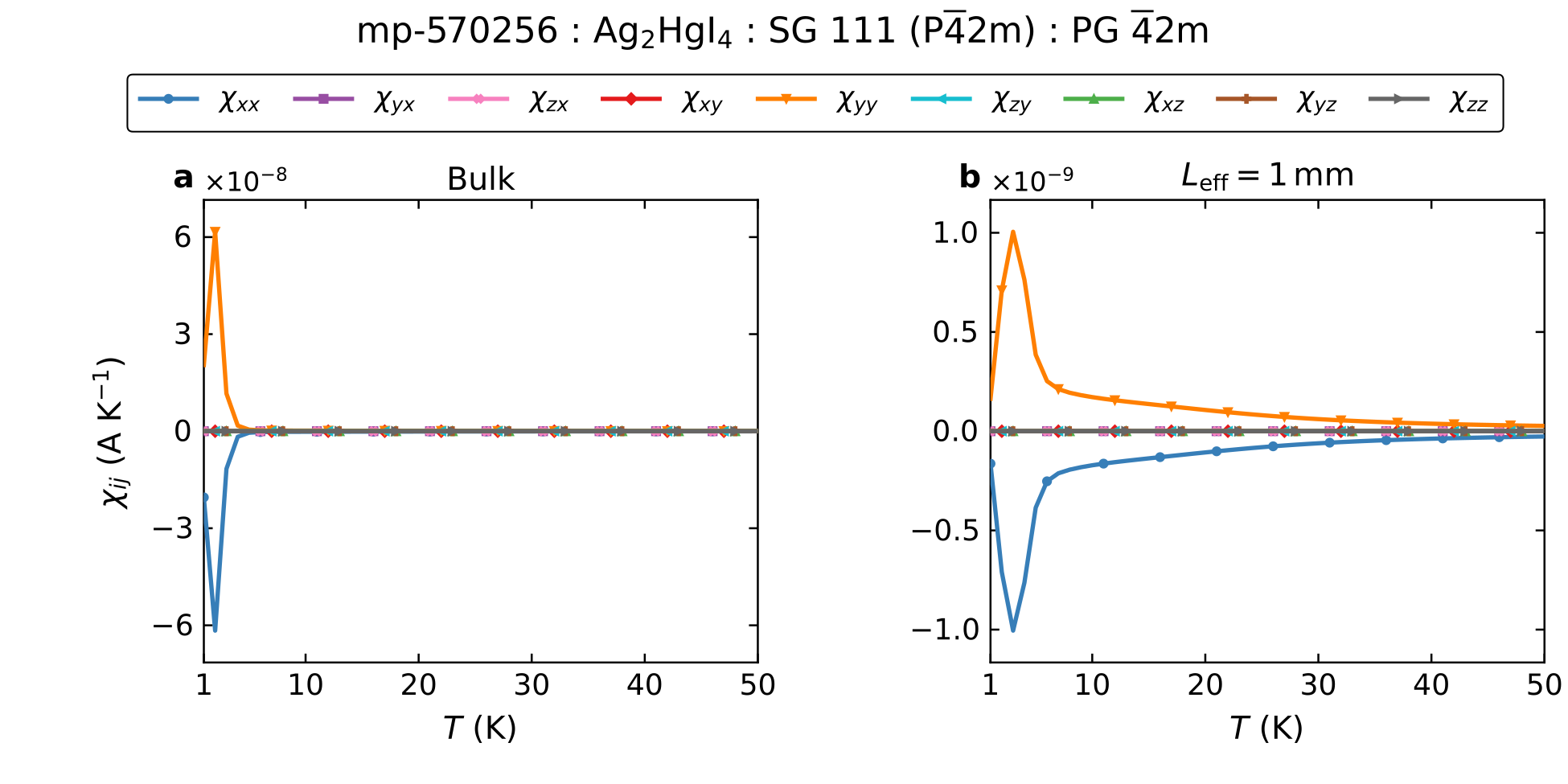}
  \caption{Temperature dependence of the phonon magnetic  susceptibility  of $\mathrm{Ag_{2}HgI_{4}}$ (\texttt{mp-570256}) in SG 111 (see Table~\ref{tab:ideal-transport}). The left and right panels show the nine signed components of $\chi_{ij}$ for bulk and $L_{\rm eff} = 1$\,mm, respectively. Colors and markers distinguish the tensor components.}
  \label{fig:ideal-chi-mp-570256}
  \end{figure}

\begin{figure}[!p]
  \centering
  \includegraphics[width=\linewidth]{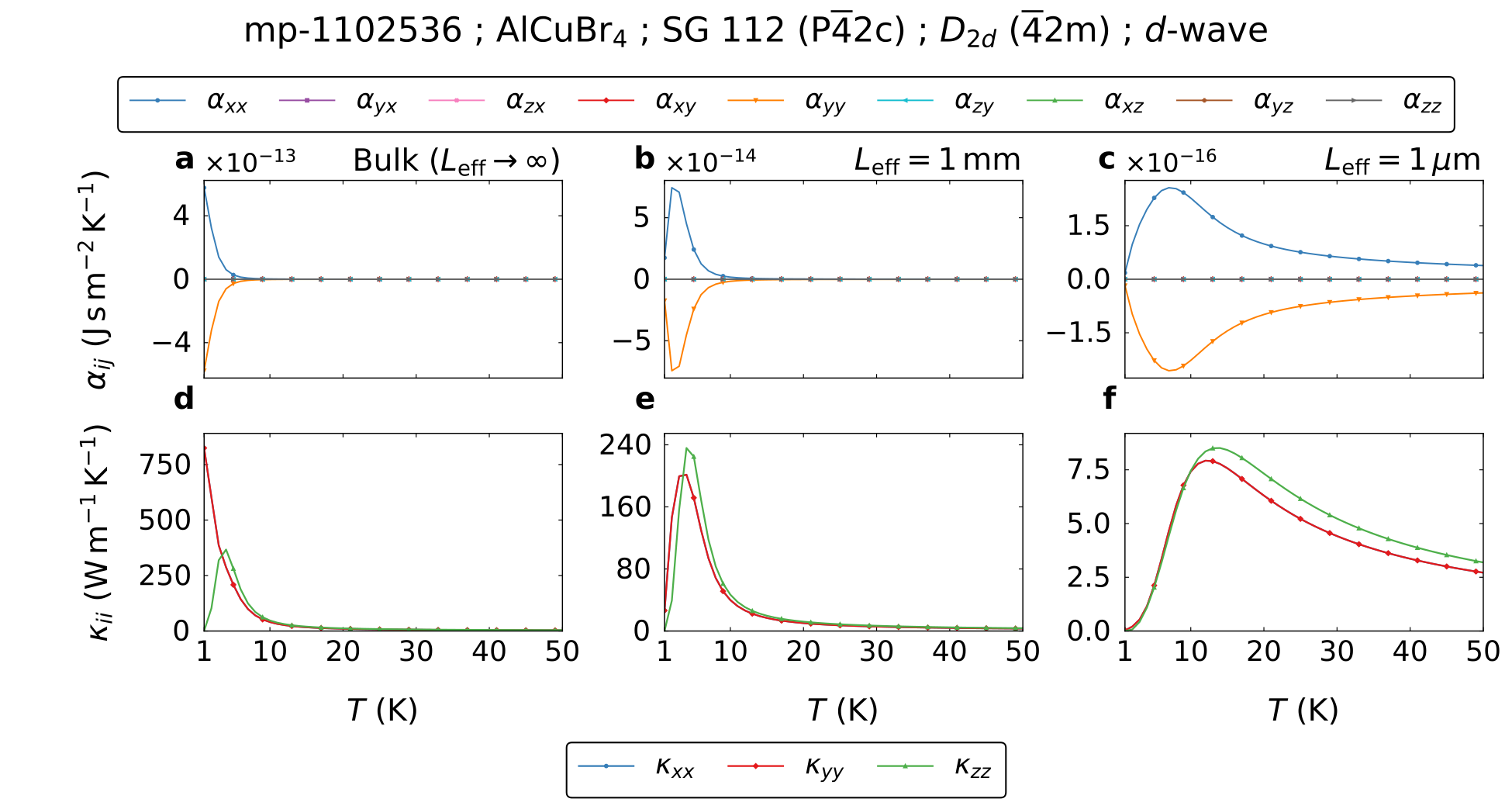}
  \caption{Temperature dependence of the phonon Edelstein susceptibility and lattice thermal conductivity of $\mathrm{AlCuBr_{4}}$ (\texttt{mp-1102536}) in SG 112 (see Table~\ref{tab:ideal-transport}). (a)--(c) Signed components of the phonon Edelstein tensor $\alpha_{ij}$ for bulk, $L_{\rm eff} = 1$\,mm, and $L_{\rm eff} = 1$\,$\mu$m, respectively. (d)--(f) Diagonal lattice thermal conductivity components $\kappa_{xx}$, $\kappa_{yy}$, and $\kappa_{zz}$ for the same sizes. Colors and markers distinguish the tensor components.}
  \label{fig:response-mp-1102536}
  \end{figure}

\begin{figure}[!p]
  \centering
  \includegraphics[width=\linewidth]{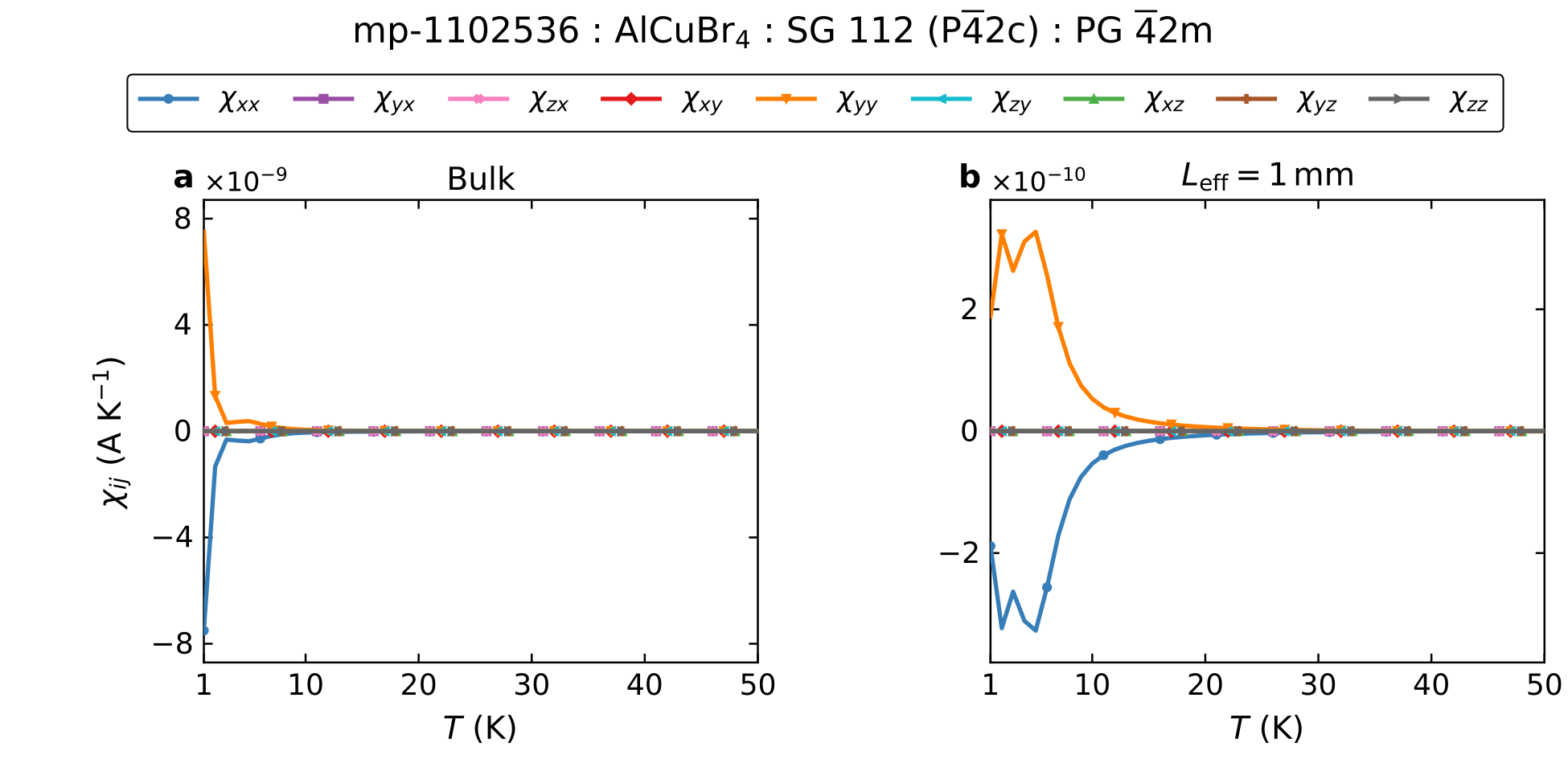}
  \caption{Temperature dependence of the phonon magnetic  susceptibility  of $\mathrm{AlCuBr_{4}}$ (\texttt{mp-1102536}) in SG 112 (see Table~\ref{tab:ideal-transport}). The left and right panels show the nine signed components of $\chi_{ij}$ for bulk and $L_{\rm eff} = 1$\,mm, respectively. Colors and markers distinguish the tensor components.}
  \label{fig:ideal-chi-mp-1102536}
  \end{figure}

\begin{figure}[!p]
  \centering
  \includegraphics[width=\linewidth]{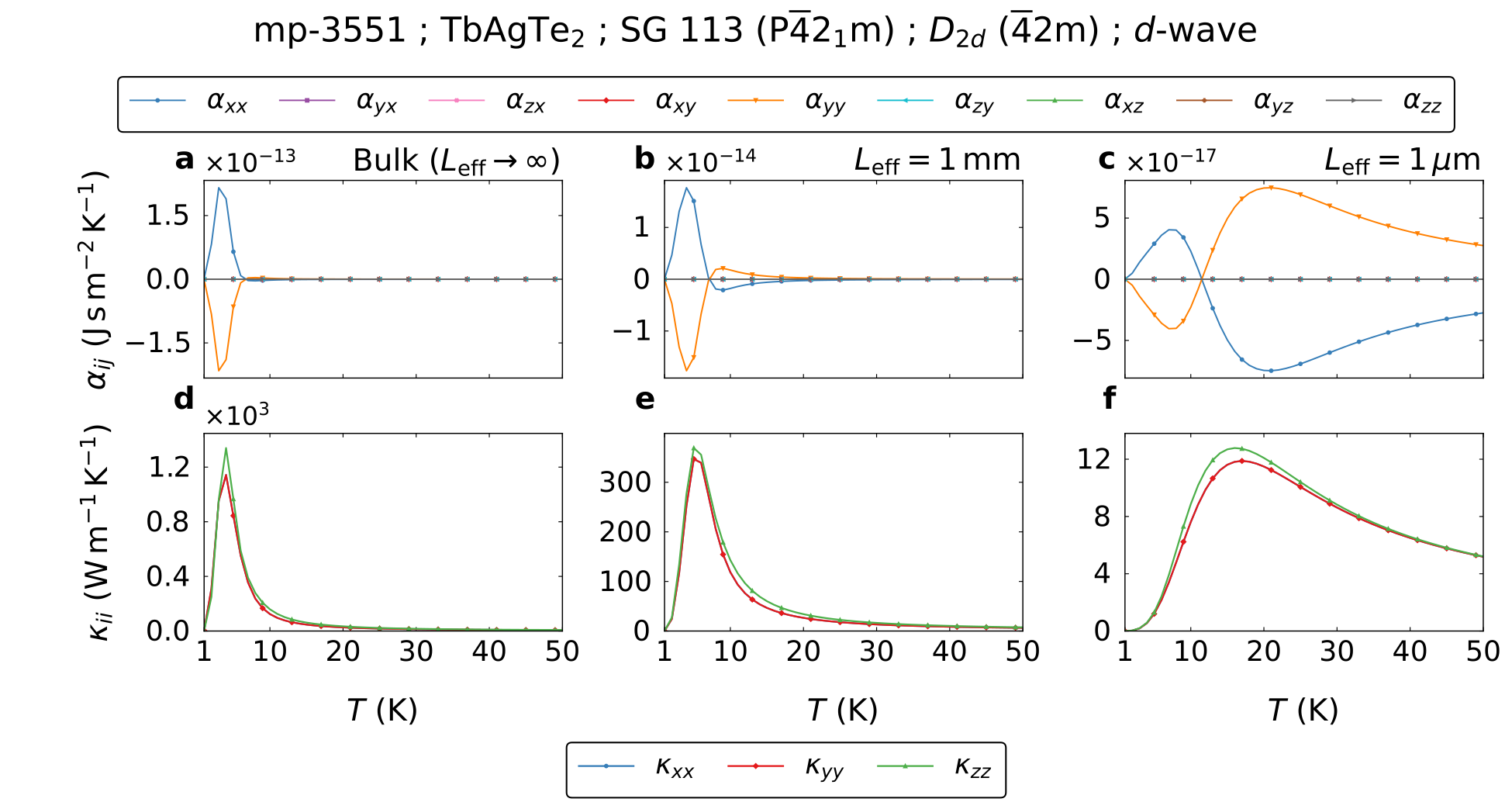}
  \caption{Temperature dependence of the phonon Edelstein susceptibility and lattice thermal conductivity of $\mathrm{TbAgTe_{2}}$ (\texttt{mp-3551}) in SG 113 (see Table~\ref{tab:ideal-transport}). (a)--(c) Signed components of the phonon Edelstein tensor $\alpha_{ij}$ for bulk, $L_{\rm eff} = 1$\,mm, and $L_{\rm eff} = 1$\,$\mu$m, respectively. (d)--(f) Diagonal lattice thermal conductivity components $\kappa_{xx}$, $\kappa_{yy}$, and $\kappa_{zz}$ for the same sizes. Colors and markers distinguish the tensor components.}
  \label{fig:response-mp-3551}
  \end{figure}

\begin{figure}[!p]
  \centering
  \includegraphics[width=\linewidth]{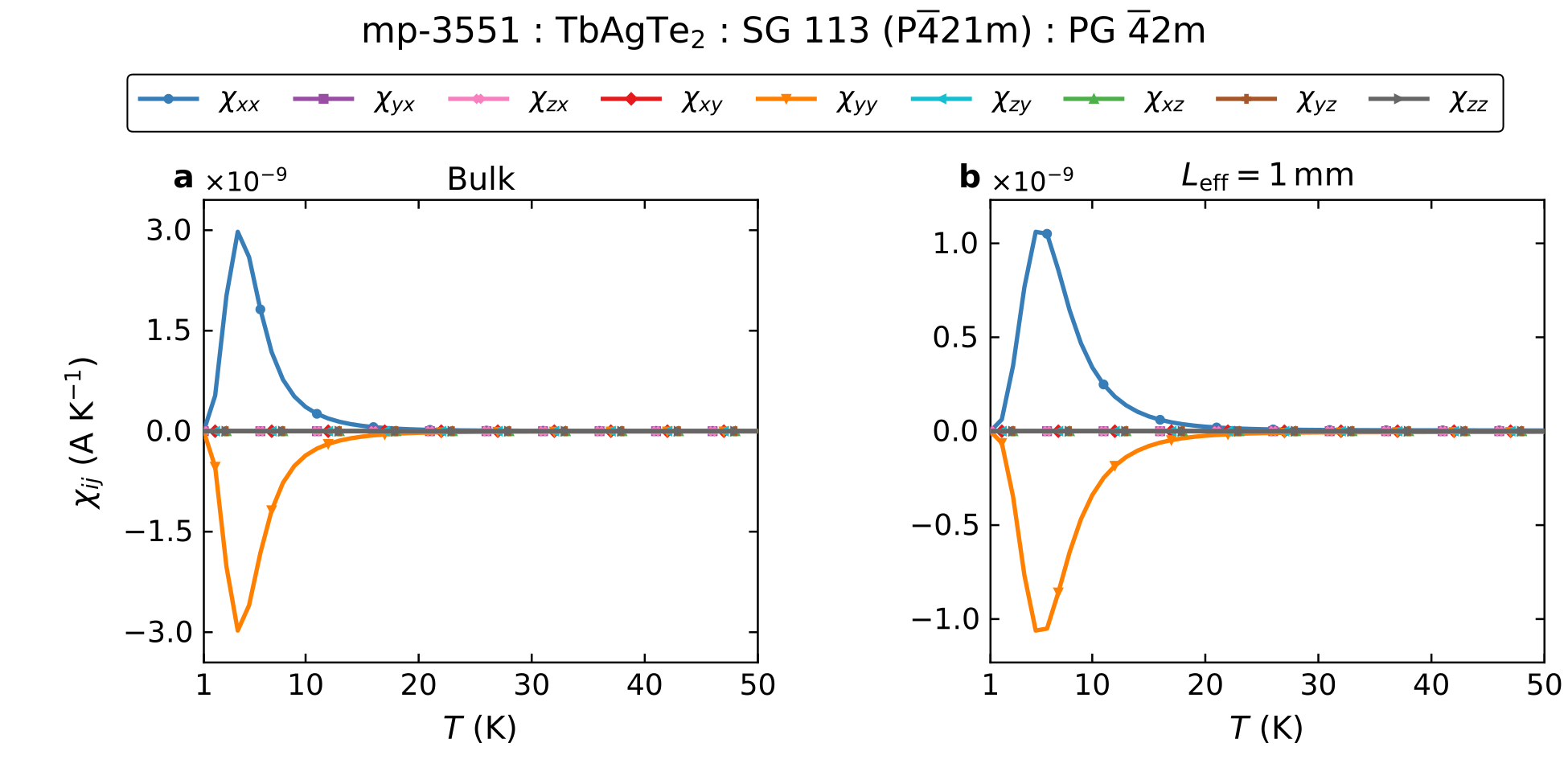}
  \caption{Temperature dependence of the phonon magnetic  susceptibility  of $\mathrm{TbAgTe_{2}}$ (\texttt{mp-3551}) in SG 113 (see Table~\ref{tab:ideal-transport}). The left and right panels show the nine signed components of $\chi_{ij}$ for bulk and $L_{\rm eff} = 1$\,mm, respectively. Colors and markers distinguish the tensor components.}
  \label{fig:ideal-chi-mp-3551}
  \end{figure}

\begin{figure}[!p]
  \centering
  \includegraphics[width=\linewidth]{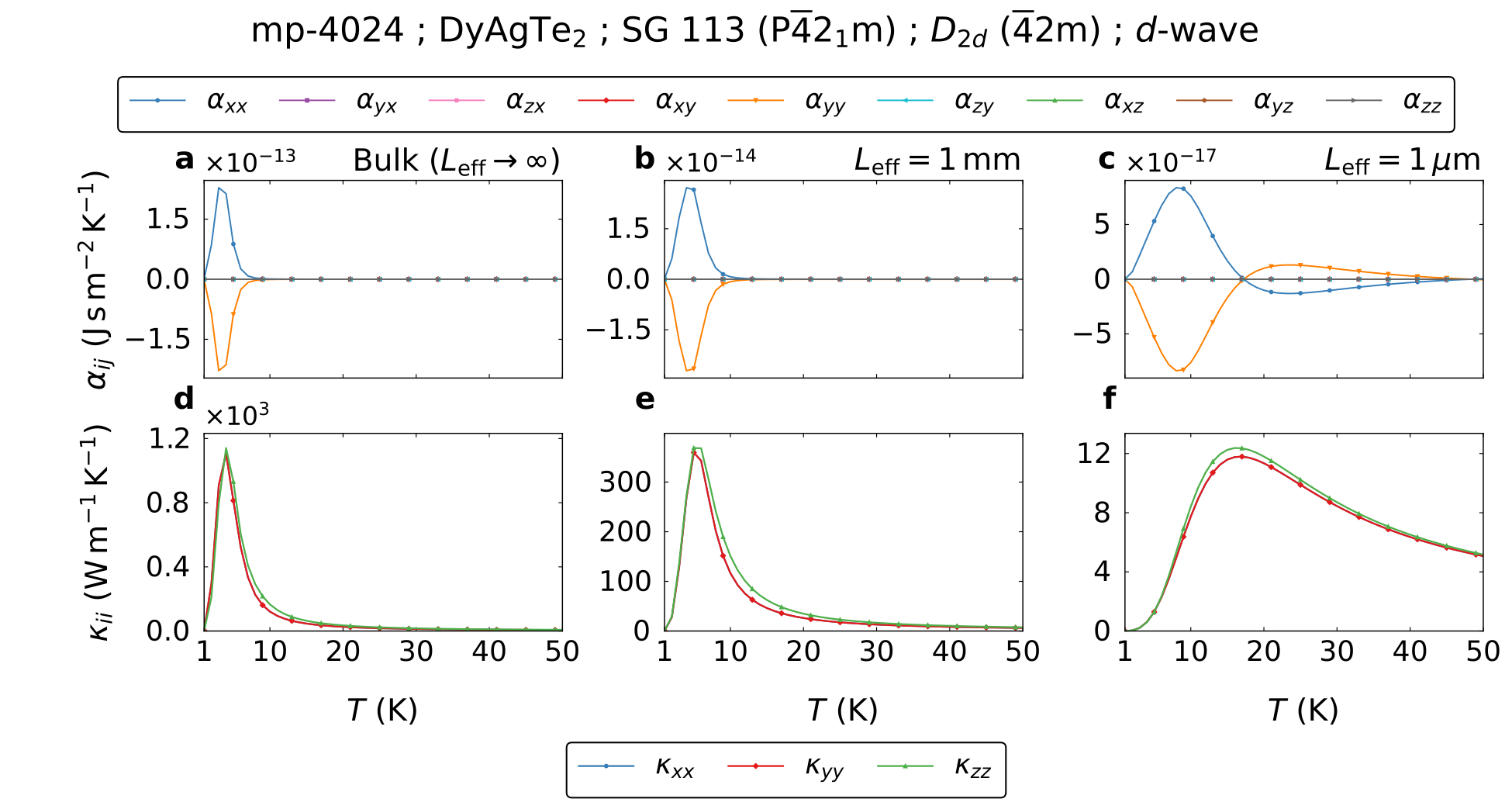}
  \caption{Temperature dependence of the phonon Edelstein susceptibility and lattice thermal conductivity of $\mathrm{DyAgTe_{2}}$ (\texttt{mp-4024}) in SG 113 (see Table~\ref{tab:ideal-transport}). (a)--(c) Signed components of the phonon Edelstein tensor $\alpha_{ij}$ for bulk, $L_{\rm eff} = 1$\,mm, and $L_{\rm eff} = 1$\,$\mu$m, respectively. (d)--(f) Diagonal lattice thermal conductivity components $\kappa_{xx}$, $\kappa_{yy}$, and $\kappa_{zz}$ for the same sizes. Colors and markers distinguish the tensor components.}
  \label{fig:response-mp-4024}
  \end{figure}

\begin{figure}[!p]
  \centering
  \includegraphics[width=\linewidth]{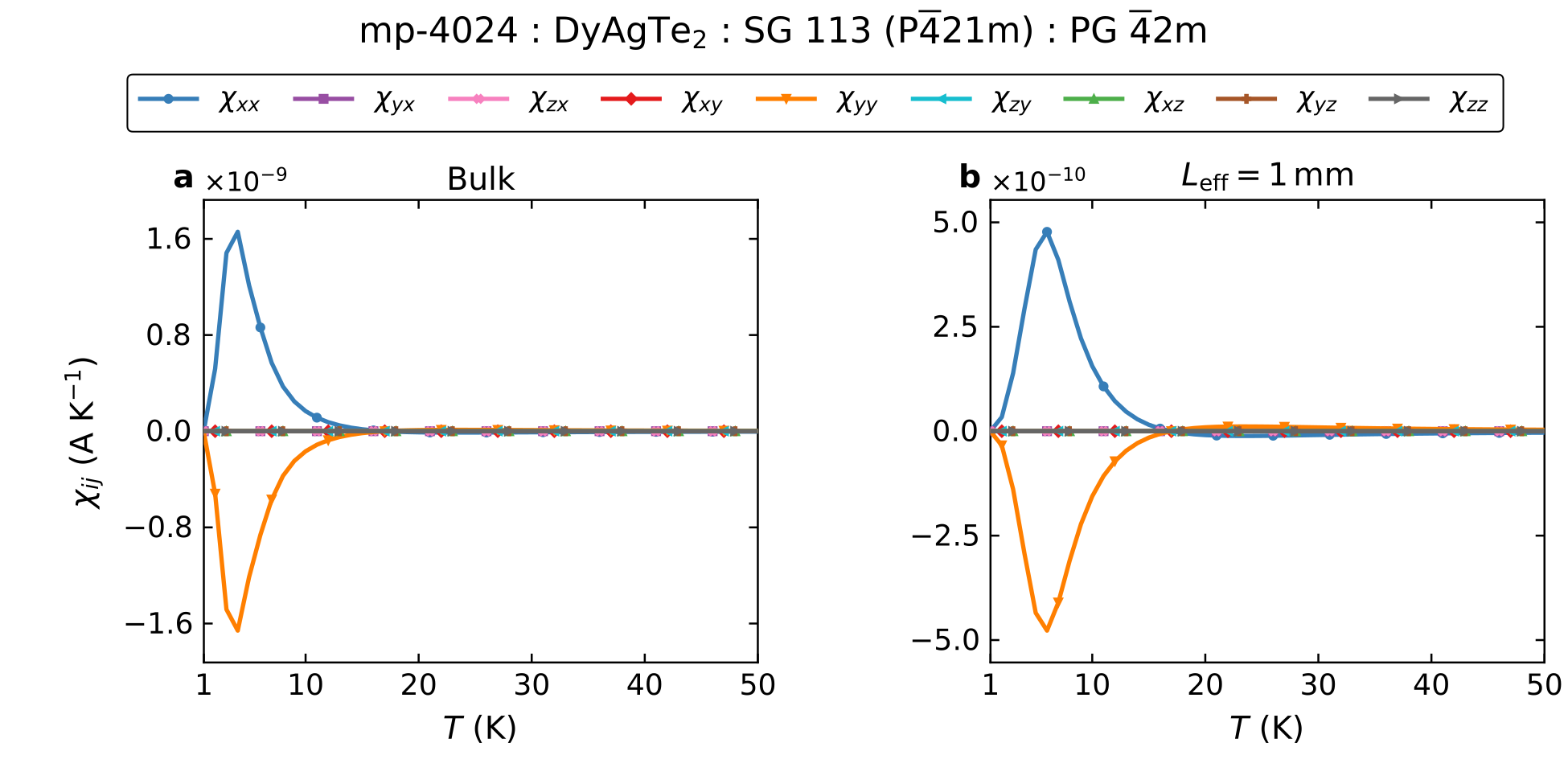}
  \caption{Temperature dependence of the phonon magnetic  susceptibility  of $\mathrm{DyAgTe_{2}}$ (\texttt{mp-4024}) in SG 113 (see Table~\ref{tab:ideal-transport}). The left and right panels show the nine signed components of $\chi_{ij}$ for bulk and $L_{\rm eff} = 1$\,mm, respectively. Colors and markers distinguish the tensor components.}
  \label{fig:ideal-chi-mp-4024}
  \end{figure}

\begin{figure}[!p]
  \centering
  \includegraphics[width=\linewidth]{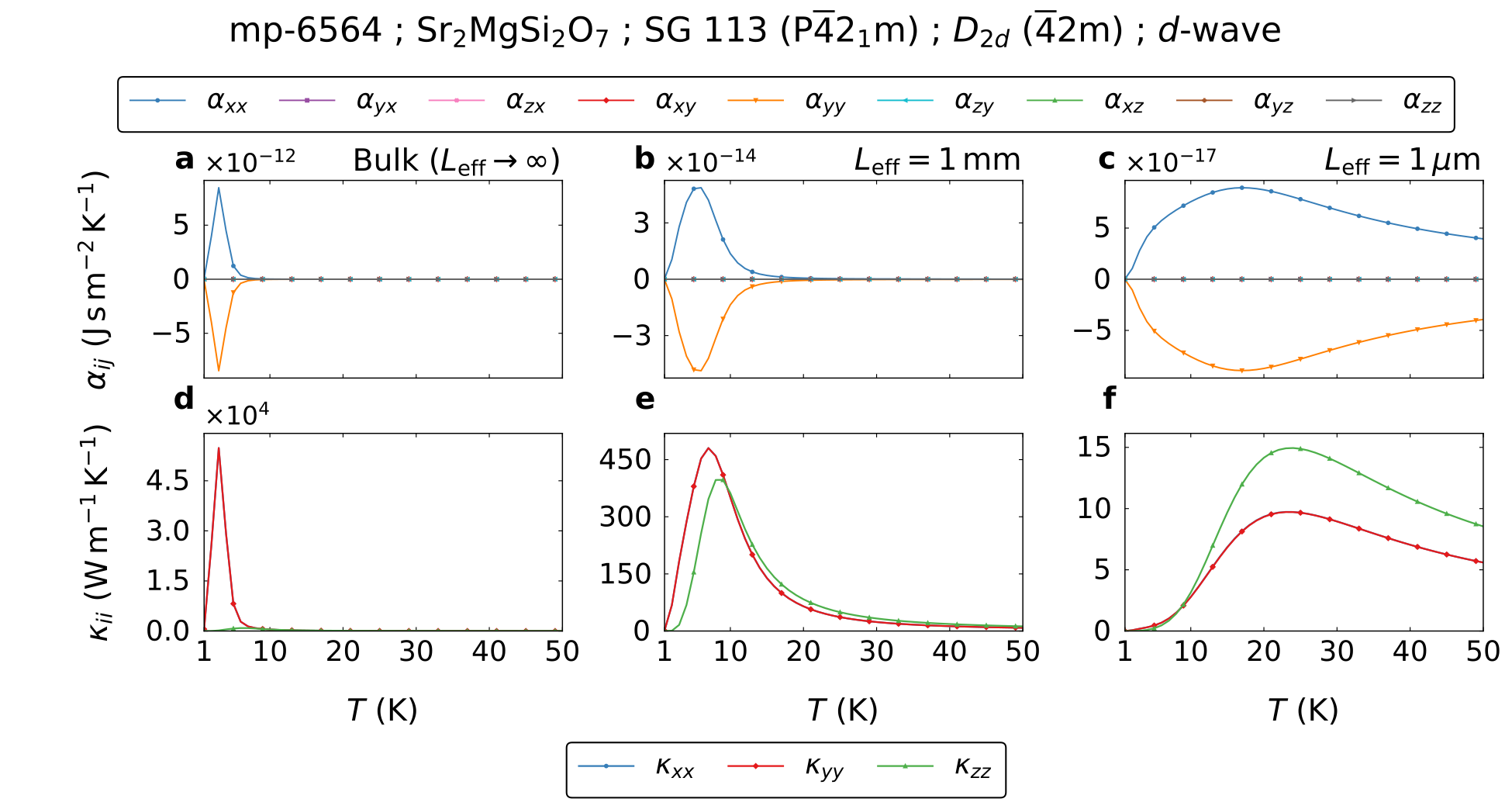}
  \caption{Temperature dependence of the phonon Edelstein susceptibility and lattice thermal conductivity of $\mathrm{Sr_{2}MgSi_{2}O_{7}}$ (\texttt{mp-6564}) in SG 113 (see Table~\ref{tab:ideal-transport}). (a)--(c) Signed components of the phonon Edelstein tensor $\alpha_{ij}$ for bulk, $L_{\rm eff} = 1$\,mm, and $L_{\rm eff} = 1$\,$\mu$m, respectively. (d)--(f) Diagonal lattice thermal conductivity components $\kappa_{xx}$, $\kappa_{yy}$, and $\kappa_{zz}$ for the same sizes. Colors and markers distinguish the tensor components.}
  \label{fig:response-mp-6564}
  \end{figure}

\begin{figure}[!p]
  \centering
  \includegraphics[width=\linewidth]{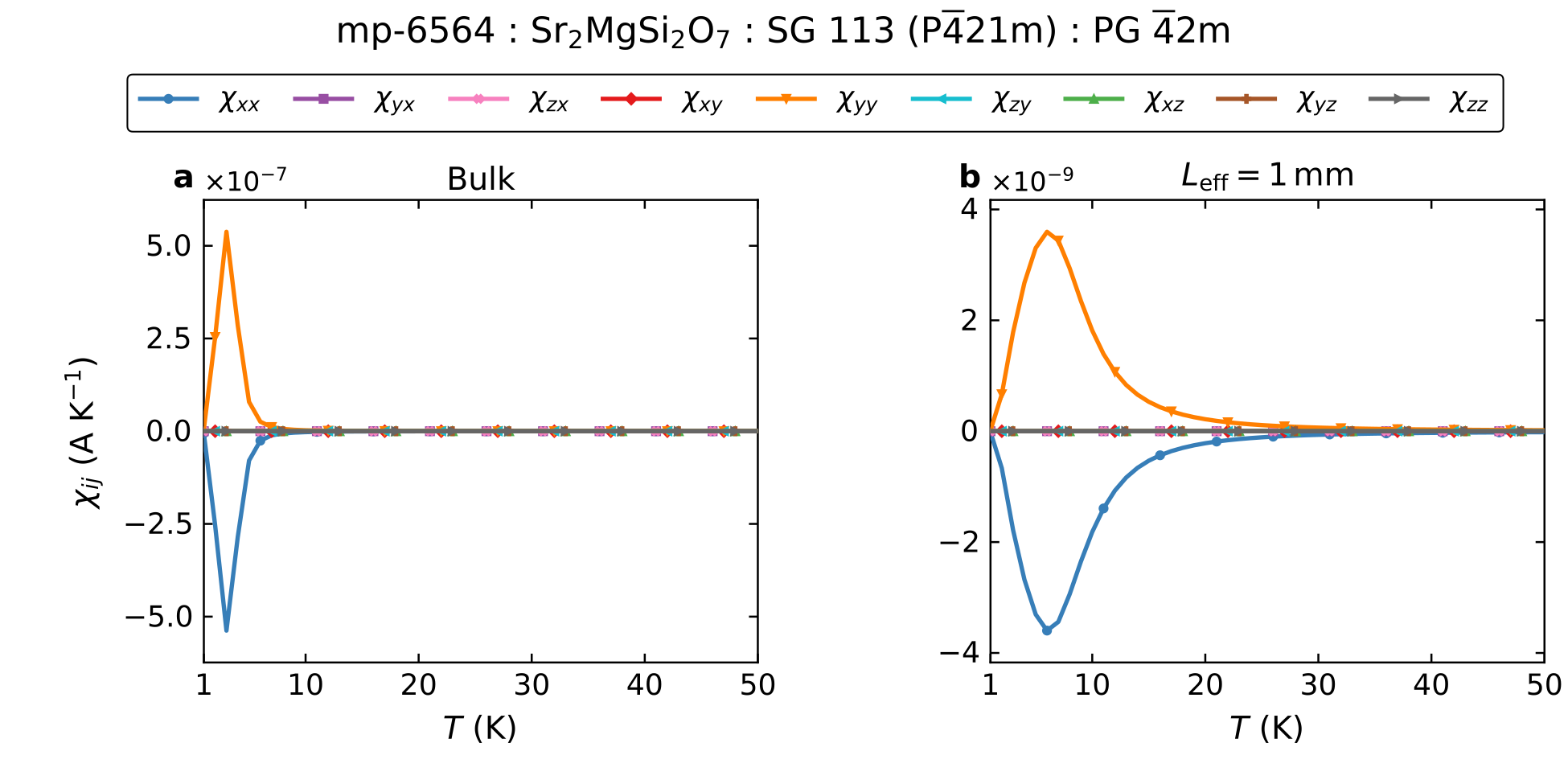}
  \caption{Temperature dependence of the phonon magnetic  susceptibility  of $\mathrm{Sr_{2}MgSi_{2}O_{7}}$ (\texttt{mp-6564}) in SG 113 (see Table~\ref{tab:ideal-transport}). The left and right panels show the nine signed components of $\chi_{ij}$ for bulk and $L_{\rm eff} = 1$\,mm, respectively. Colors and markers distinguish the tensor components.}
  \label{fig:ideal-chi-mp-6564}
  \end{figure}

\begin{figure}[!p]
  \centering
  \includegraphics[width=\linewidth]{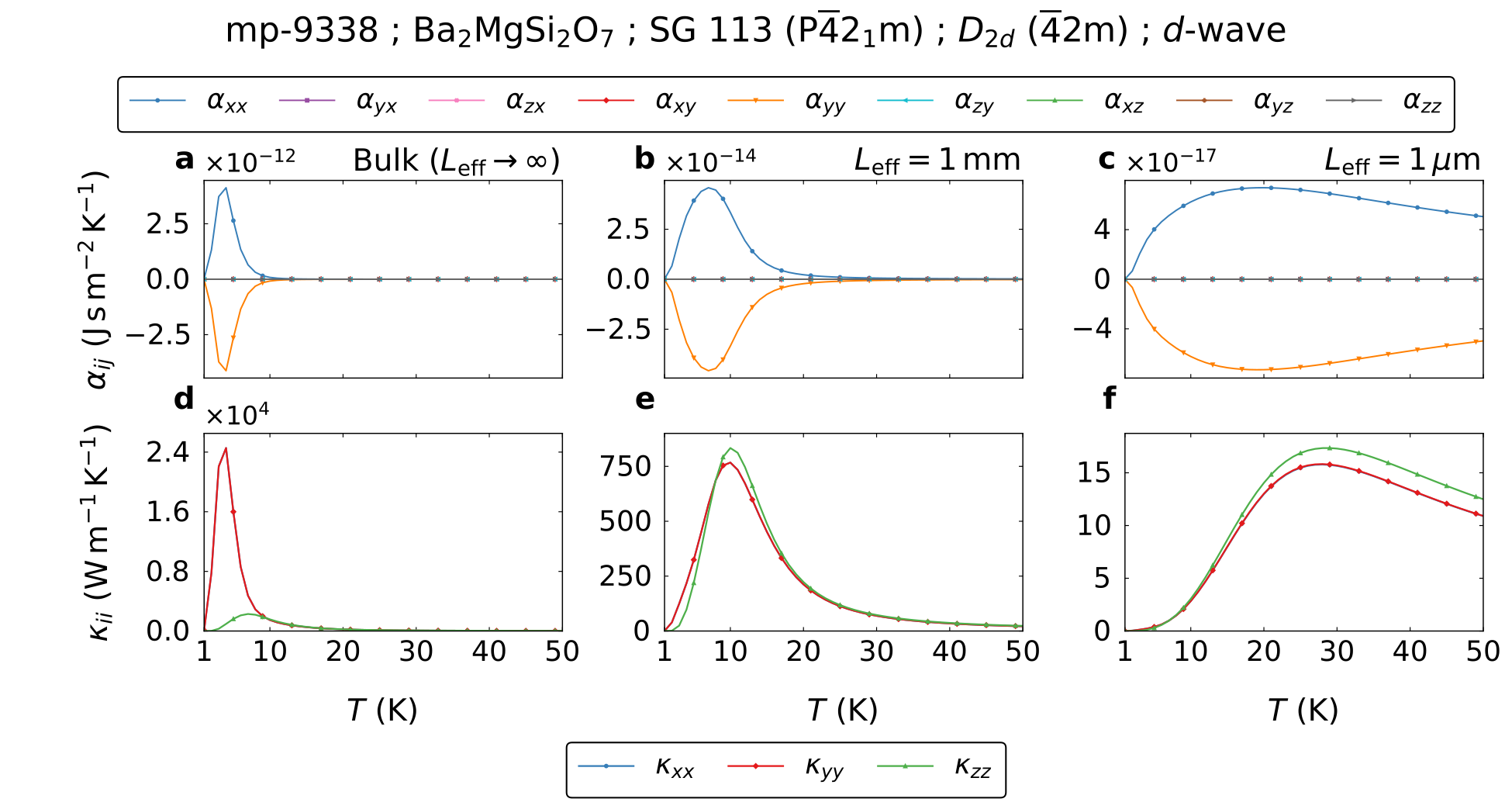}
  \caption{Temperature dependence of the phonon Edelstein susceptibility and lattice thermal conductivity of $\mathrm{Ba_{2}MgSi_{2}O_{7}}$ (\texttt{mp-9338}) in SG 113 (see Table~\ref{tab:ideal-transport}). (a)--(c) Signed components of the phonon Edelstein tensor $\alpha_{ij}$ for bulk, $L_{\rm eff} = 1$\,mm, and $L_{\rm eff} = 1$\,$\mu$m, respectively. (d)--(f) Diagonal lattice thermal conductivity components $\kappa_{xx}$, $\kappa_{yy}$, and $\kappa_{zz}$ for the same sizes. Colors and markers distinguish the tensor components.}
  \label{fig:response-mp-9338}
  \end{figure}

\begin{figure}[!p]
  \centering
  \includegraphics[width=\linewidth]{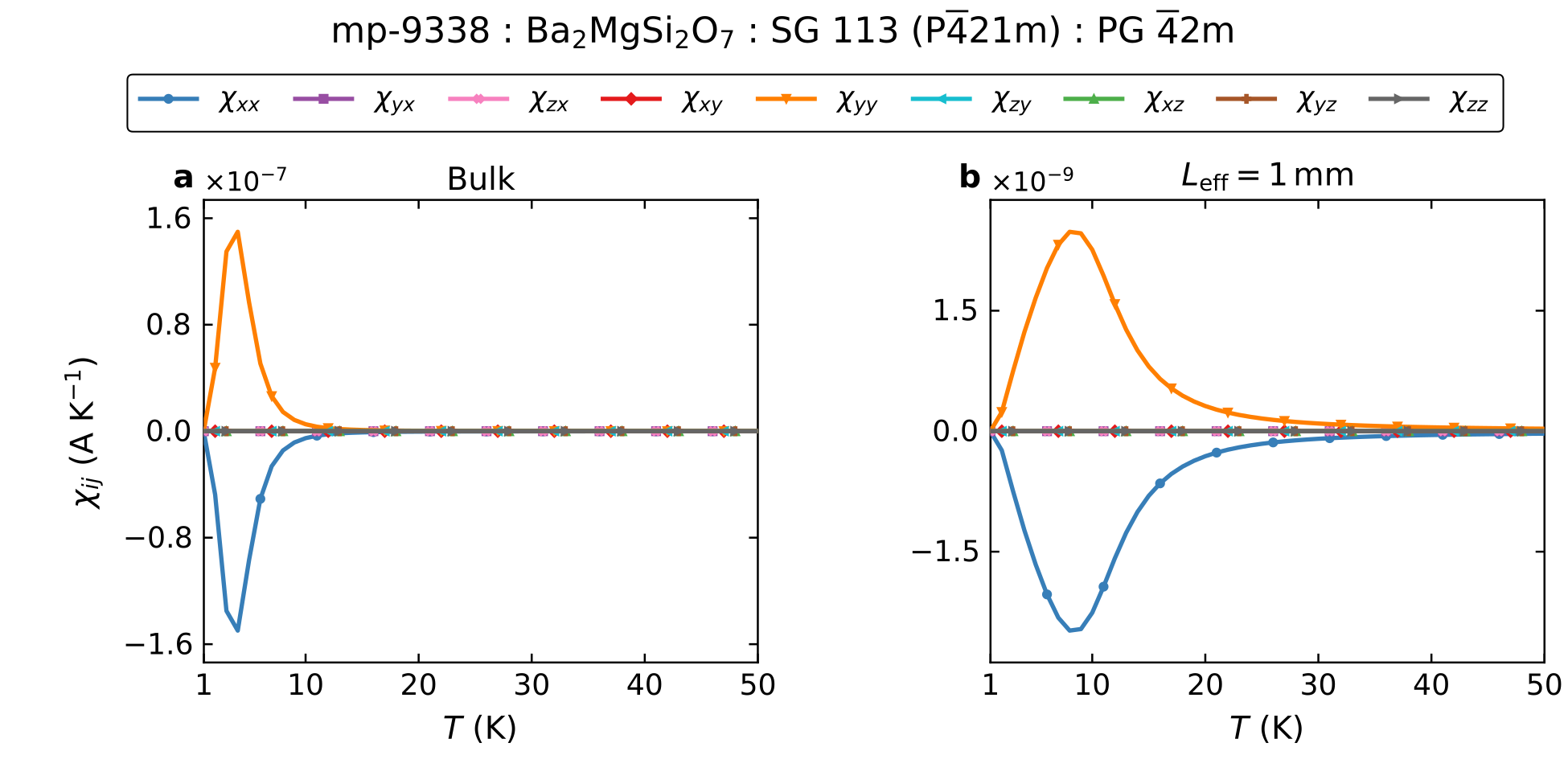}
  \caption{Temperature dependence of the phonon magnetic  susceptibility  of $\mathrm{Ba_{2}MgSi_{2}O_{7}}$ (\texttt{mp-9338}) in SG 113 (see Table~\ref{tab:ideal-transport}). The left and right panels show the nine signed components of $\chi_{ij}$ for bulk and $L_{\rm eff} = 1$\,mm, respectively. Colors and markers distinguish the tensor components.}
  \label{fig:ideal-chi-mp-9338}
  \end{figure}

\begin{figure}[!p]
  \centering
  \includegraphics[width=\linewidth]{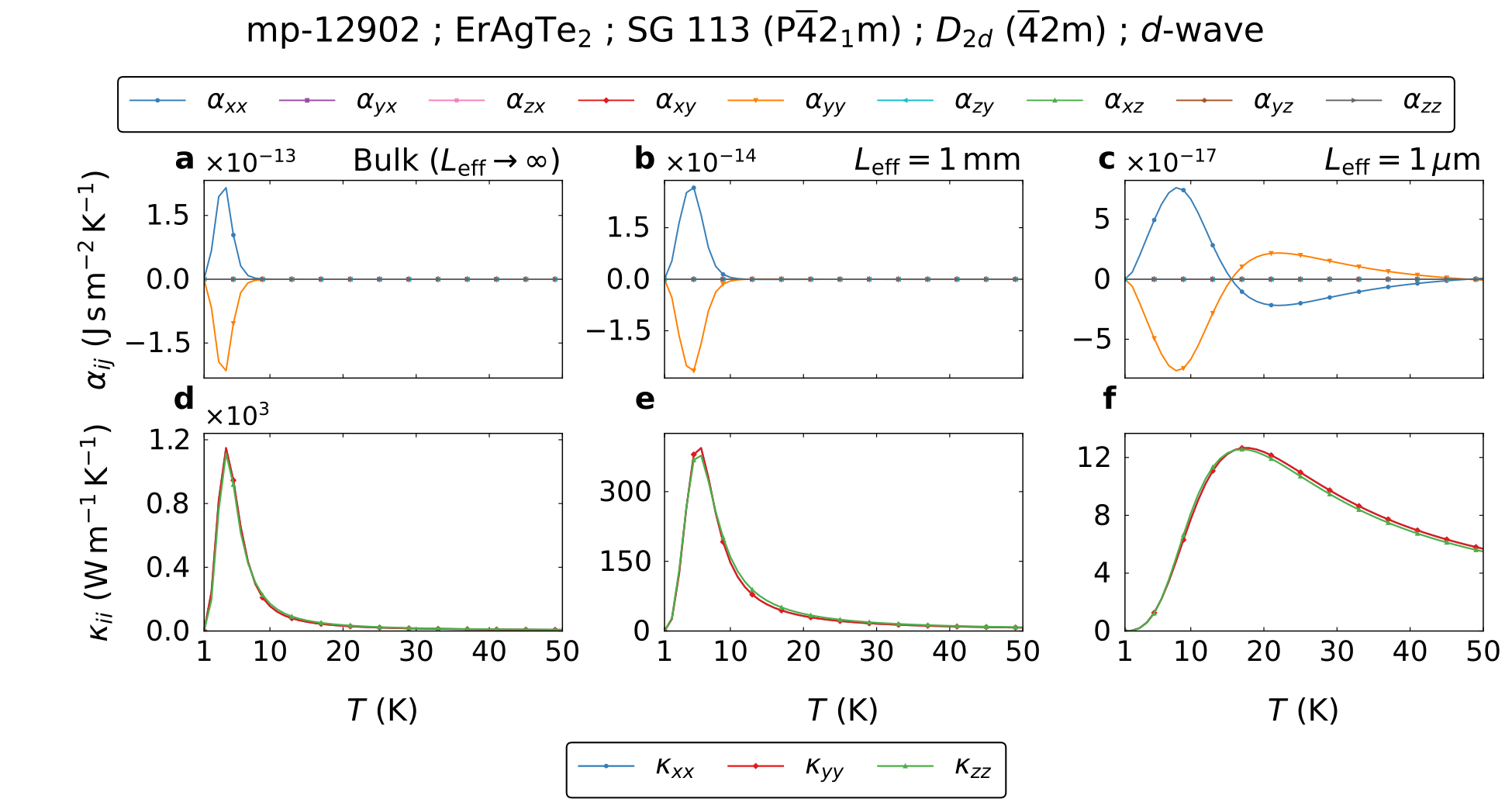}
  \caption{Temperature dependence of the phonon Edelstein susceptibility and lattice thermal conductivity of $\mathrm{ErAgTe_{2}}$ (\texttt{mp-12902}) in SG 113 (see Table~\ref{tab:ideal-transport}). (a)--(c) Signed components of the phonon Edelstein tensor $\alpha_{ij}$ for bulk, $L_{\rm eff} = 1$\,mm, and $L_{\rm eff} = 1$\,$\mu$m, respectively. (d)--(f) Diagonal lattice thermal conductivity components $\kappa_{xx}$, $\kappa_{yy}$, and $\kappa_{zz}$ for the same sizes. Colors and markers distinguish the tensor components.}
  \label{fig:response-mp-12902}
  \end{figure}

\begin{figure}[!p]
  \centering
  \includegraphics[width=\linewidth]{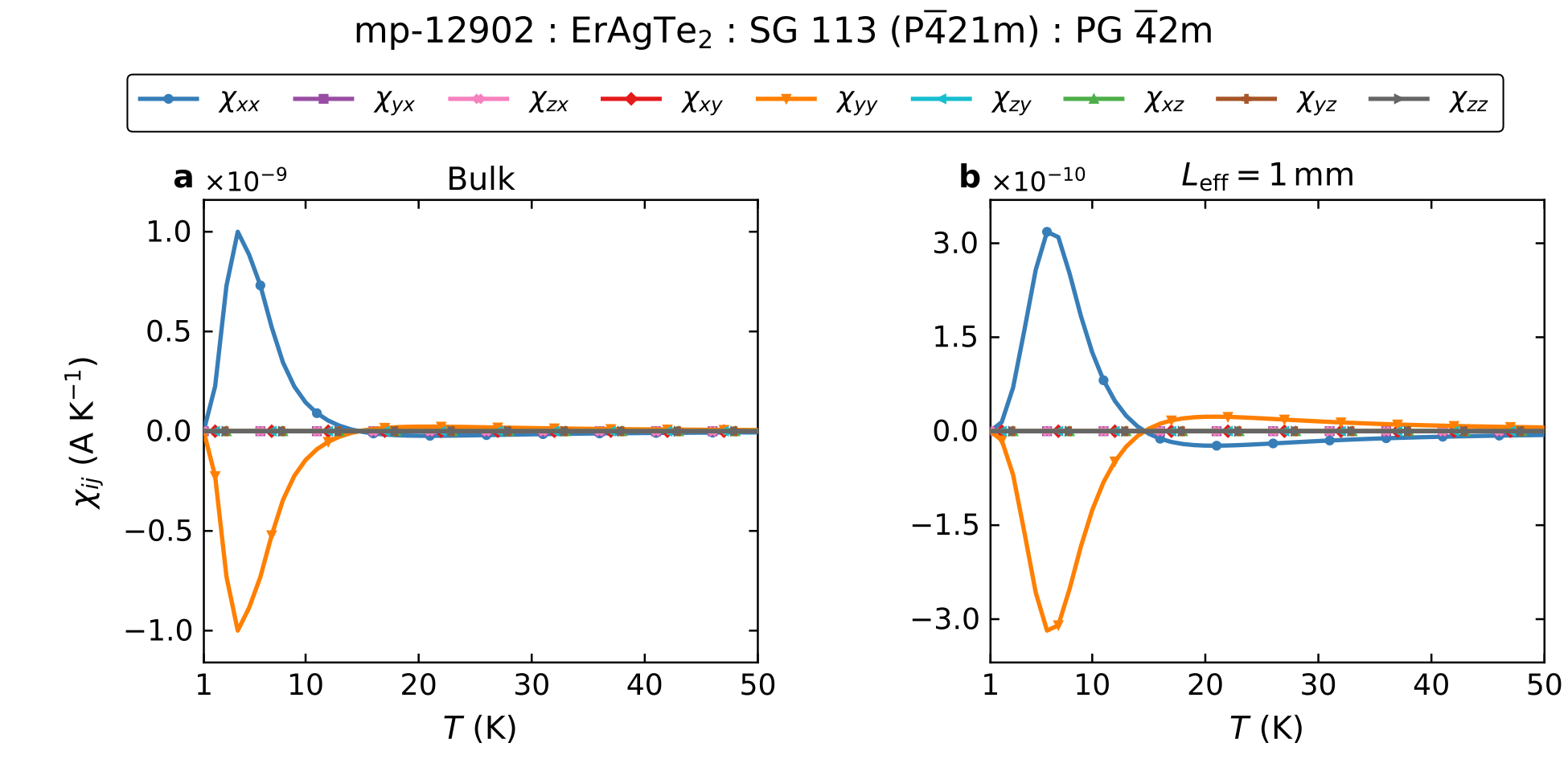}
  \caption{Temperature dependence of the phonon magnetic  susceptibility  of $\mathrm{ErAgTe_{2}}$ (\texttt{mp-12902}) in SG 113 (see Table~\ref{tab:ideal-transport}). The left and right panels show the nine signed components of $\chi_{ij}$ for bulk and $L_{\rm eff} = 1$\,mm, respectively. Colors and markers distinguish the tensor components.}
  \label{fig:ideal-chi-mp-12902}
  \end{figure}

\begin{figure}[!p]
  \centering
  \includegraphics[width=\linewidth]{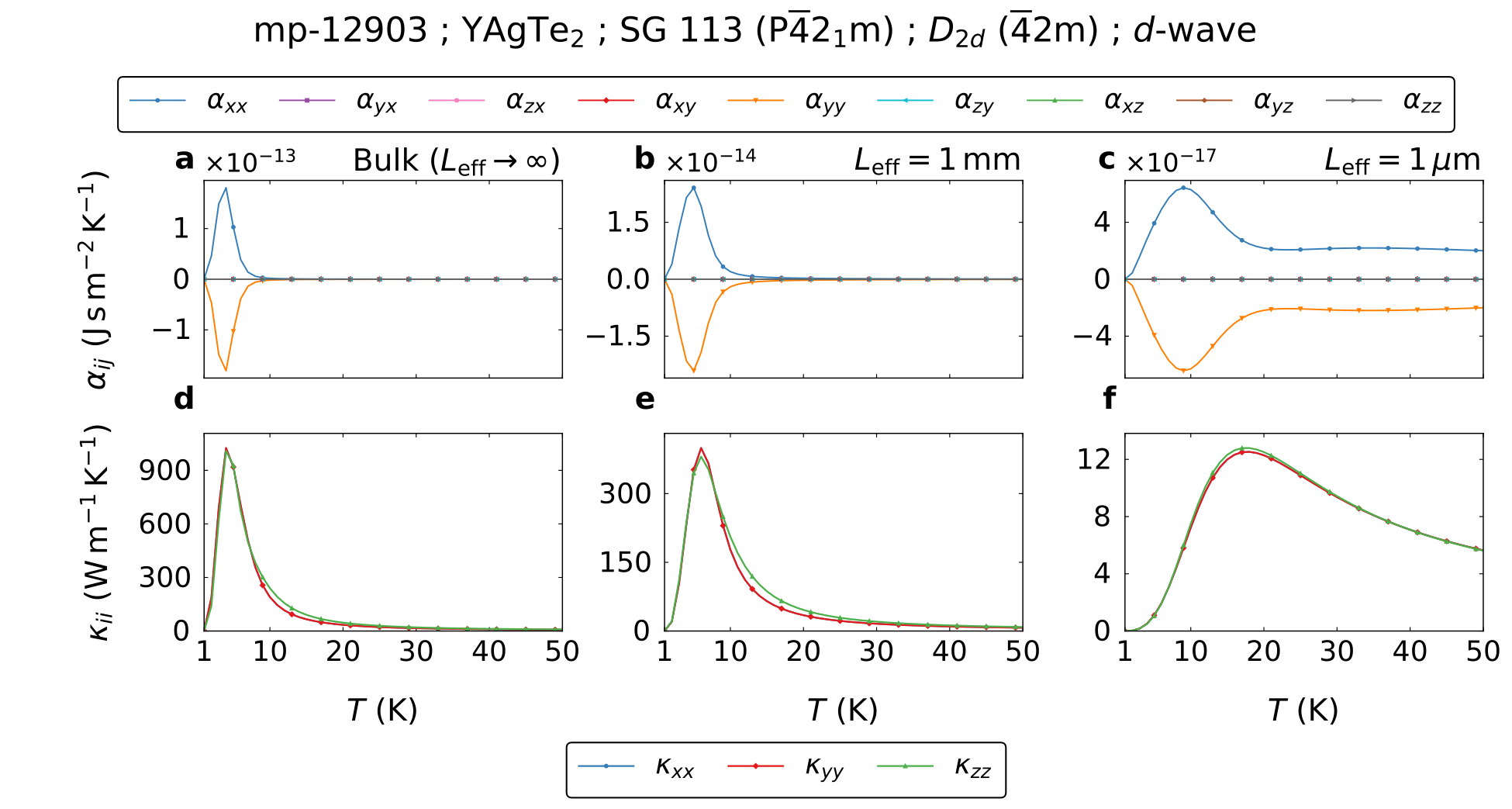}
  \caption{Temperature dependence of the phonon Edelstein susceptibility and lattice thermal conductivity of $\mathrm{YAgTe_{2}}$ (\texttt{mp-12903}) in SG 113 (see Table~\ref{tab:ideal-transport}). (a)--(c) Signed components of the phonon Edelstein tensor $\alpha_{ij}$ for bulk, $L_{\rm eff} = 1$\,mm, and $L_{\rm eff} = 1$\,$\mu$m, respectively. (d)--(f) Diagonal lattice thermal conductivity components $\kappa_{xx}$, $\kappa_{yy}$, and $\kappa_{zz}$ for the same sizes. Colors and markers distinguish the tensor components.}
  \label{fig:response-mp-12903}
  \end{figure}

\begin{figure}[!p]
  \centering
  \includegraphics[width=\linewidth]{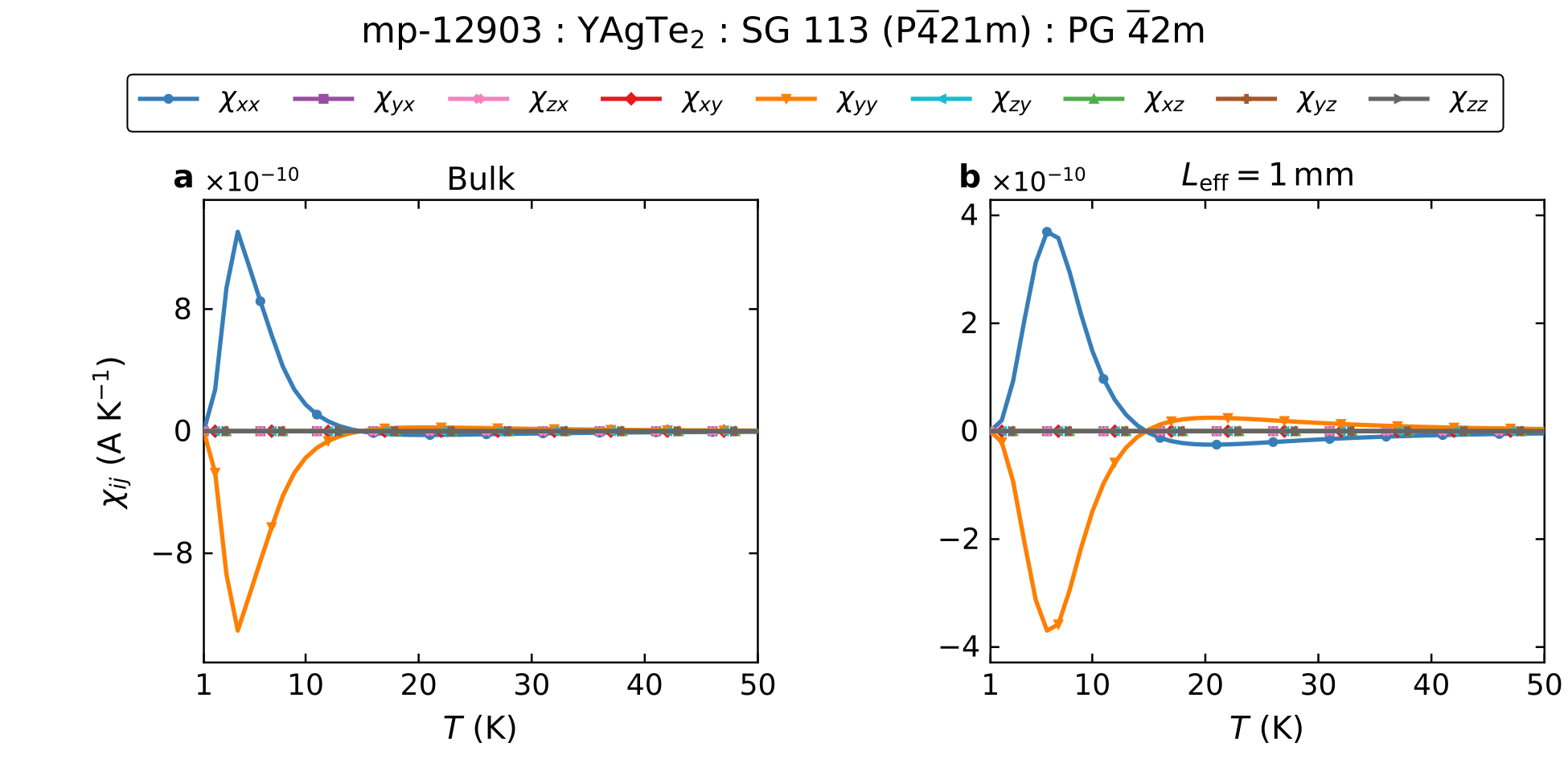}
  \caption{Temperature dependence of the phonon magnetic  susceptibility  of $\mathrm{YAgTe_{2}}$ (\texttt{mp-12903}) in SG 113 (see Table~\ref{tab:ideal-transport}). The left and right panels show the nine signed components of $\chi_{ij}$ for bulk and $L_{\rm eff} = 1$\,mm, respectively. Colors and markers distinguish the tensor components.}
  \label{fig:ideal-chi-mp-12903}
  \end{figure}

\begin{figure}[!p]
  \centering
  \includegraphics[width=\linewidth]{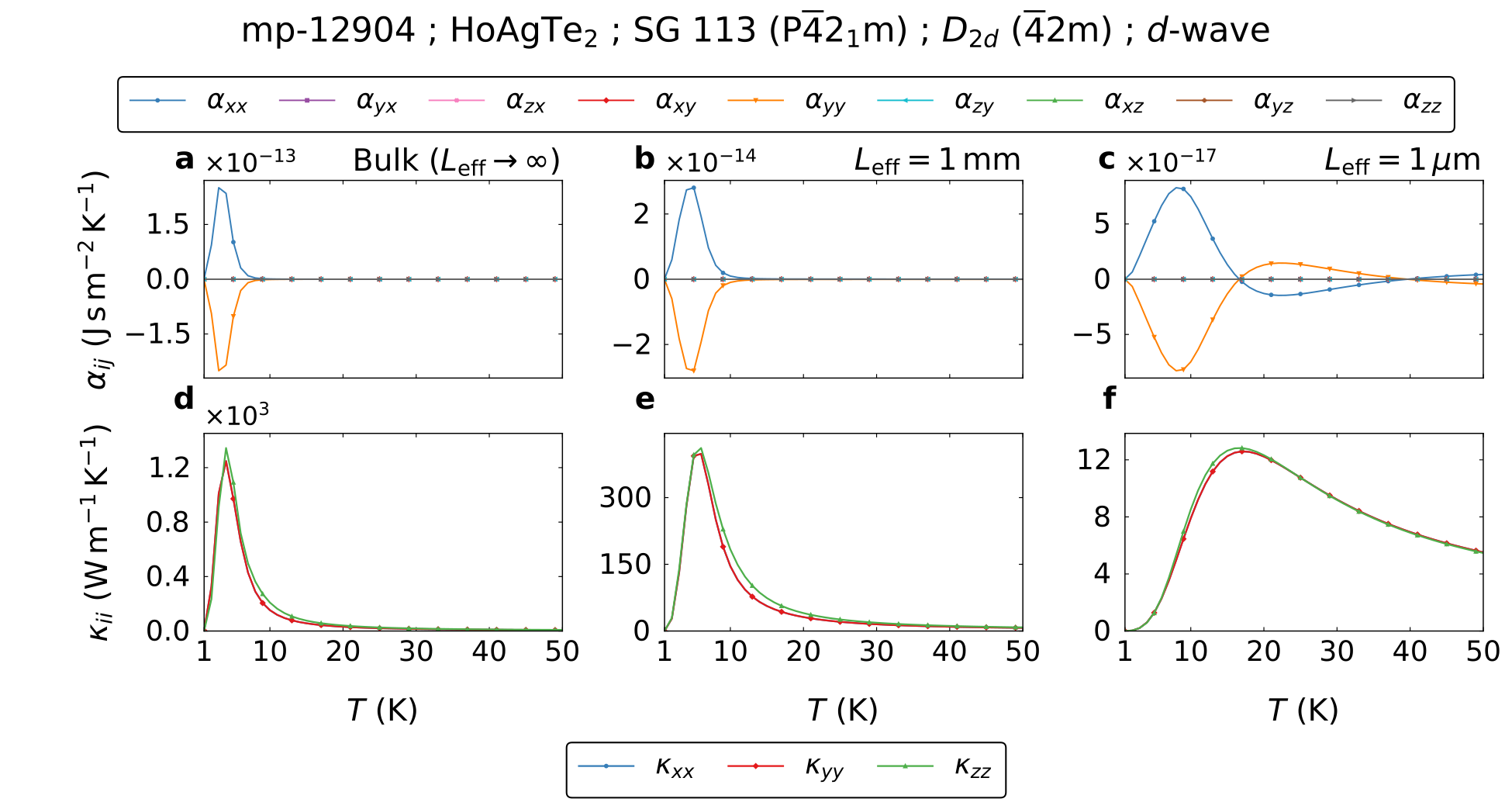}
  \caption{Temperature dependence of the phonon Edelstein susceptibility and lattice thermal conductivity of $\mathrm{HoAgTe_{2}}$ (\texttt{mp-12904}) in SG 113 (see Table~\ref{tab:ideal-transport}). (a)--(c) Signed components of the phonon Edelstein tensor $\alpha_{ij}$ for bulk, $L_{\rm eff} = 1$\,mm, and $L_{\rm eff} = 1$\,$\mu$m, respectively. (d)--(f) Diagonal lattice thermal conductivity components $\kappa_{xx}$, $\kappa_{yy}$, and $\kappa_{zz}$ for the same sizes. Colors and markers distinguish the tensor components.}
  \label{fig:response-mp-12904}
  \end{figure}

\begin{figure}[!p]
  \centering
  \includegraphics[width=\linewidth]{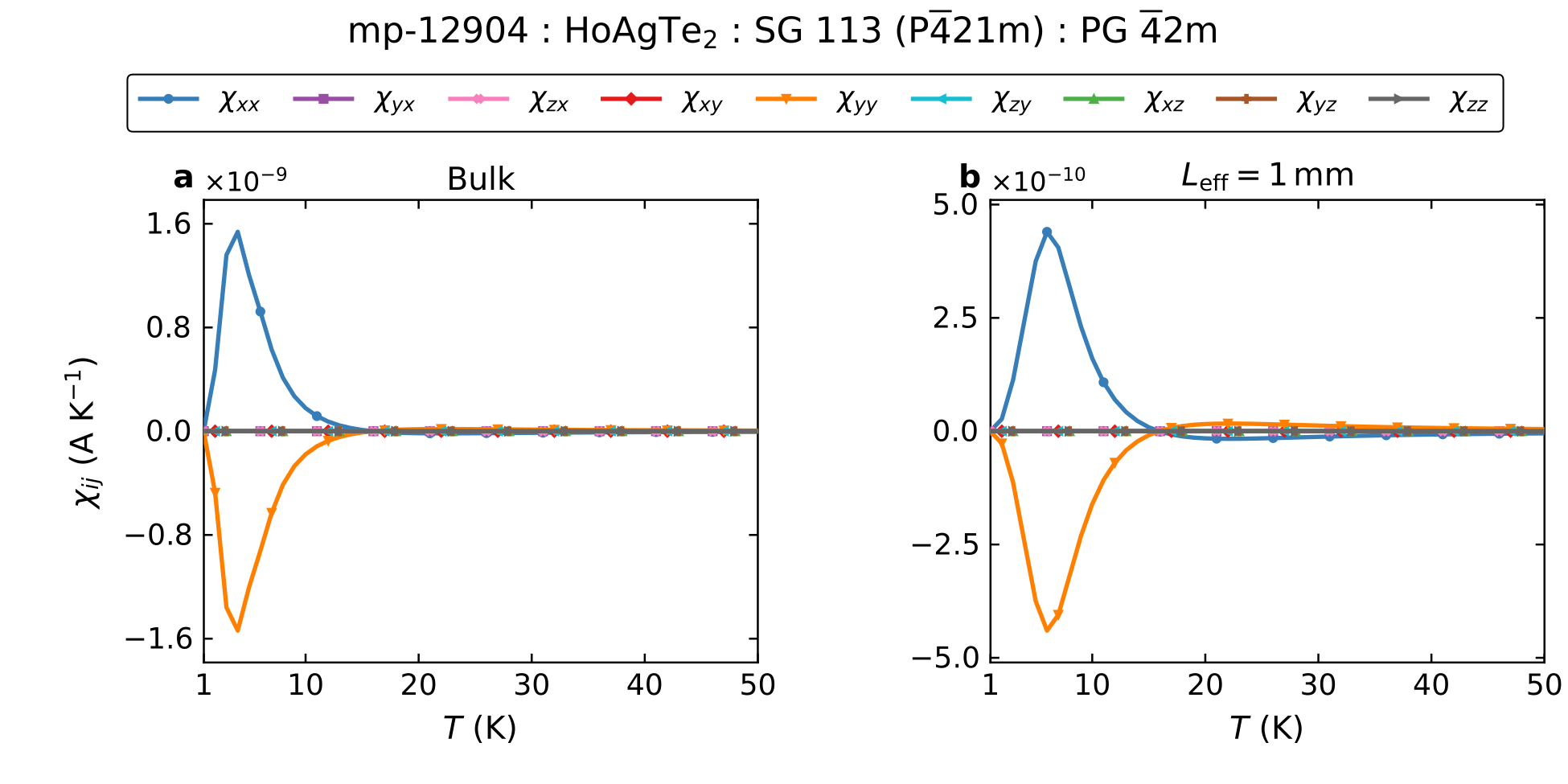}
  \caption{Temperature dependence of the phonon magnetic  susceptibility  of $\mathrm{HoAgTe_{2}}$ (\texttt{mp-12904}) in SG 113 (see Table~\ref{tab:ideal-transport}). The left and right panels show the nine signed components of $\chi_{ij}$ for bulk and $L_{\rm eff} = 1$\,mm, respectively. Colors and markers distinguish the tensor components.}
  \label{fig:ideal-chi-mp-12904}
  \end{figure}

\begin{figure}[!p]
  \centering
  \includegraphics[width=\linewidth]{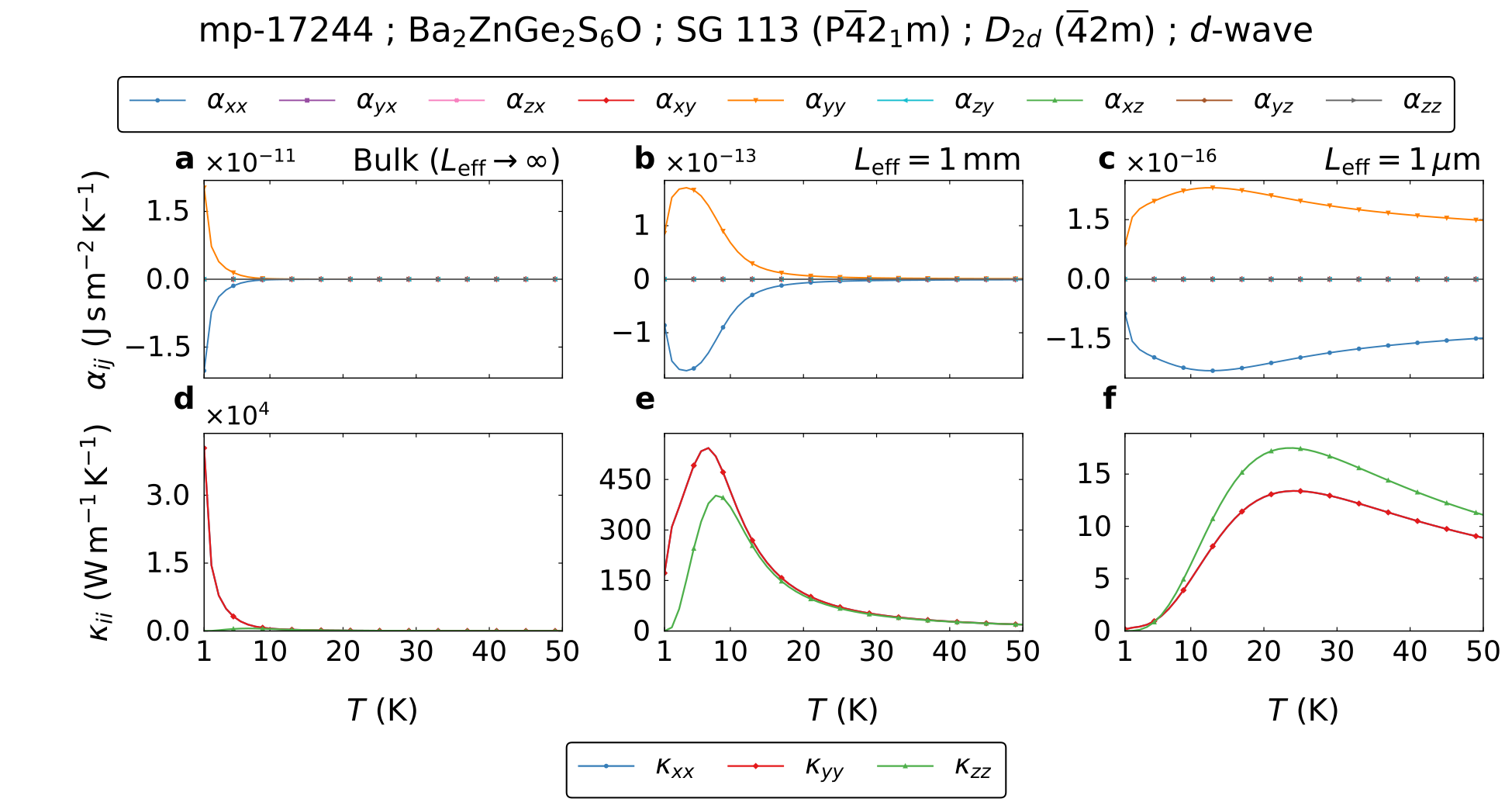}
  \caption{Temperature dependence of the phonon Edelstein susceptibility and lattice thermal conductivity of $\mathrm{Ba_{2}ZnGe_{2}S_{6}O}$ (\texttt{mp-17244}) in SG 113 (see Table~\ref{tab:ideal-transport}). (a)--(c) Signed components of the phonon Edelstein tensor $\alpha_{ij}$ for bulk, $L_{\rm eff} = 1$\,mm, and $L_{\rm eff} = 1$\,$\mu$m, respectively. (d)--(f) Diagonal lattice thermal conductivity components $\kappa_{xx}$, $\kappa_{yy}$, and $\kappa_{zz}$ for the same sizes. Colors and markers distinguish the tensor components.}
  \label{fig:response-mp-17244}
  \end{figure}

\begin{figure}[!p]
  \centering
  \includegraphics[width=\linewidth]{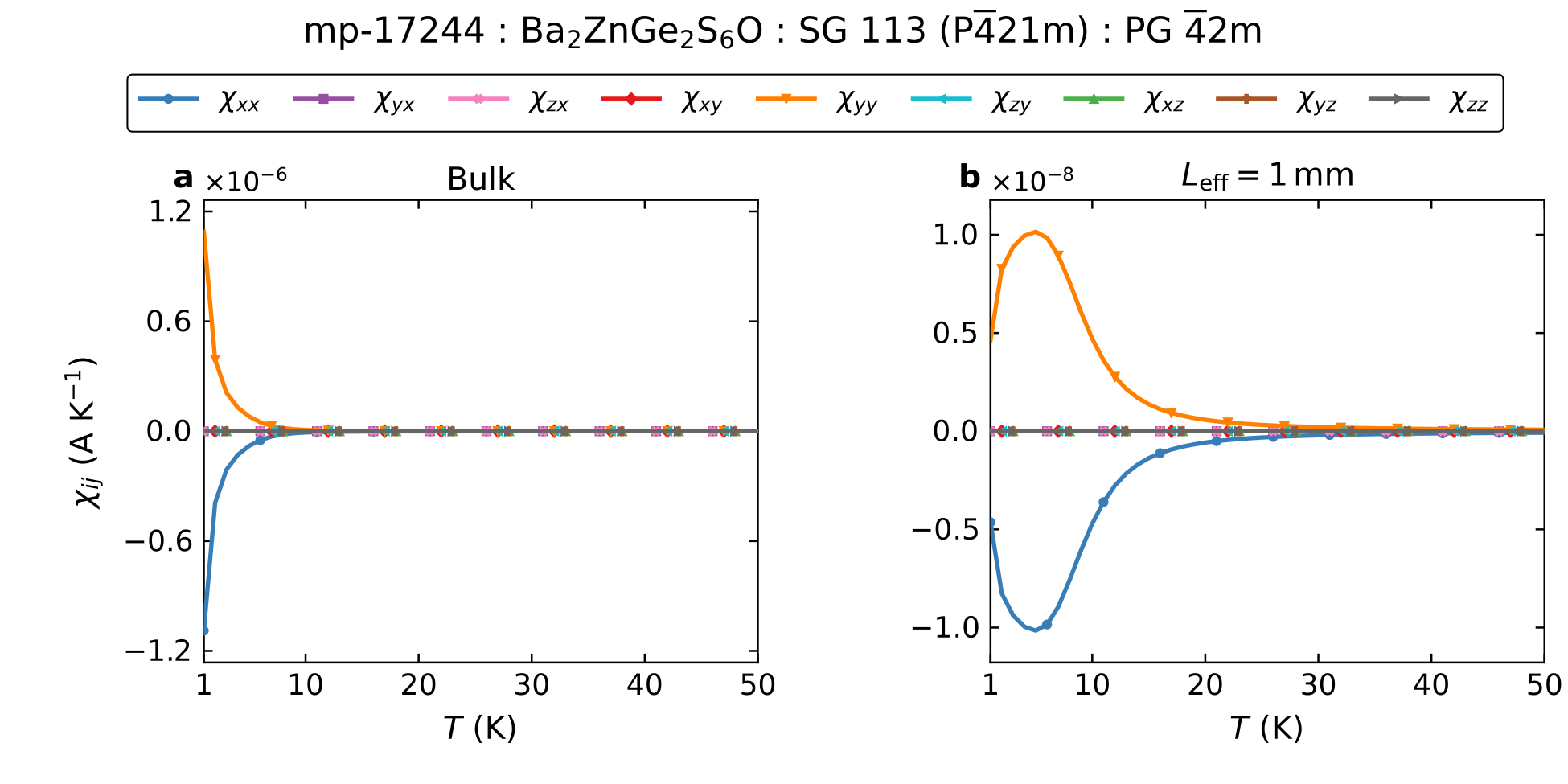}
  \caption{Temperature dependence of the phonon magnetic  susceptibility  of $\mathrm{Ba_{2}ZnGe_{2}S_{6}O}$ (\texttt{mp-17244}) in SG 113 (see Table~\ref{tab:ideal-transport}). The left and right panels show the nine signed components of $\chi_{ij}$ for bulk and $L_{\rm eff} = 1$\,mm, respectively. Colors and markers distinguish the tensor components.}
  \label{fig:ideal-chi-mp-17244}
  \end{figure}

\begin{figure}[!p]
  \centering
  \includegraphics[width=\linewidth]{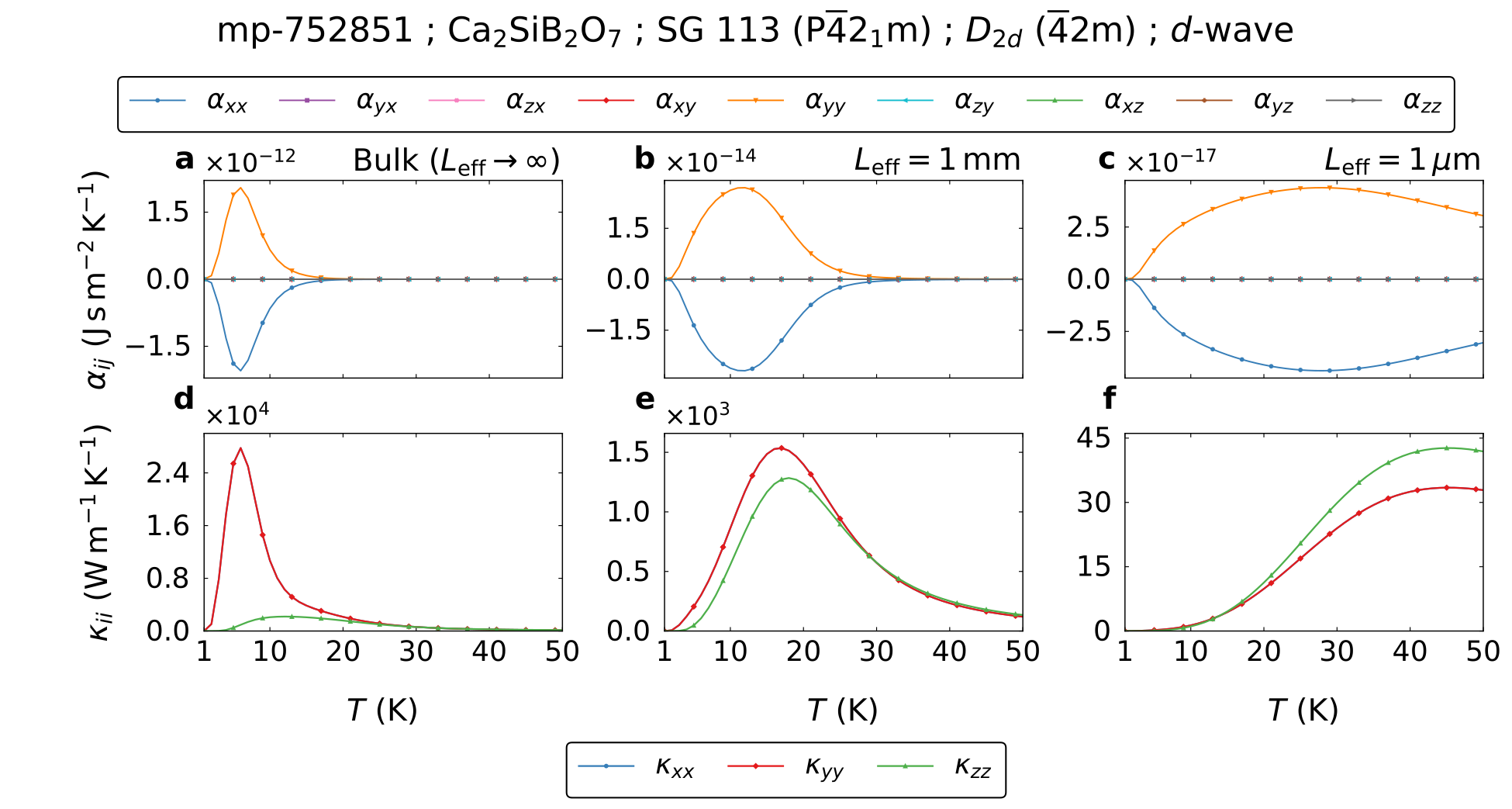}
  \caption{Temperature dependence of the phonon Edelstein susceptibility and lattice thermal conductivity of $\mathrm{Ca_{2}SiB_{2}O_{7}}$ (\texttt{mp-752851}) in SG 113 (see Table~\ref{tab:ideal-transport}). (a)--(c) Signed components of the phonon Edelstein tensor $\alpha_{ij}$ for bulk, $L_{\rm eff} = 1$\,mm, and $L_{\rm eff} = 1$\,$\mu$m, respectively. (d)--(f) Diagonal lattice thermal conductivity components $\kappa_{xx}$, $\kappa_{yy}$, and $\kappa_{zz}$ for the same sizes. Colors and markers distinguish the tensor components.}
  \label{fig:response-mp-752851}
  \end{figure}

\begin{figure}[!p]
  \centering
  \includegraphics[width=\linewidth]{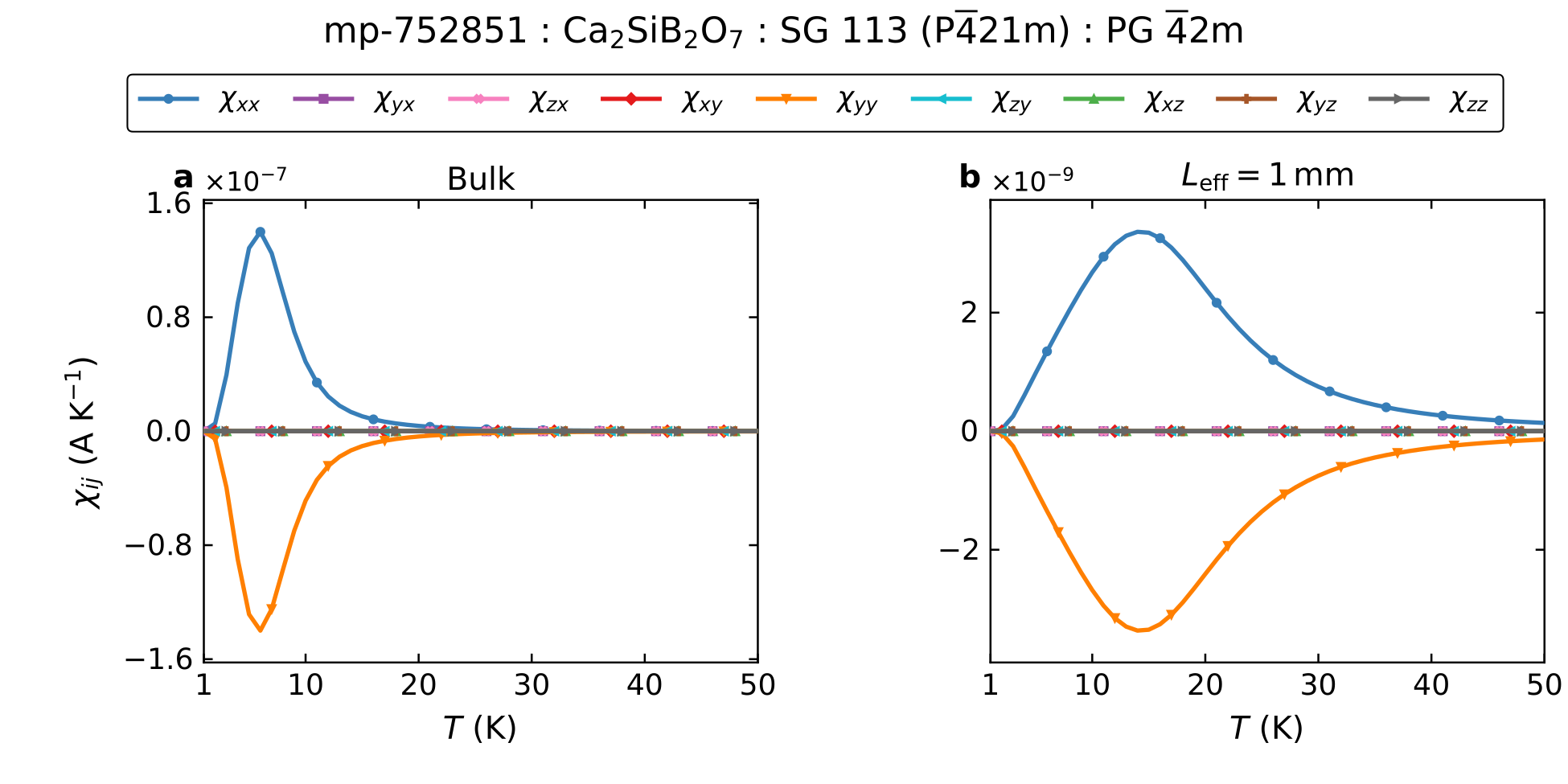}
  \caption{Temperature dependence of the phonon magnetic  susceptibility  of $\mathrm{Ca_{2}SiB_{2}O_{7}}$ (\texttt{mp-752851}) in SG 113 (see Table~\ref{tab:ideal-transport}). The left and right panels show the nine signed components of $\chi_{ij}$ for bulk and $L_{\rm eff} = 1$\,mm, respectively. Colors and markers distinguish the tensor components.}
  \label{fig:ideal-chi-mp-752851}
  \end{figure}

\begin{figure}[!p]
  \centering
  \includegraphics[width=\linewidth]{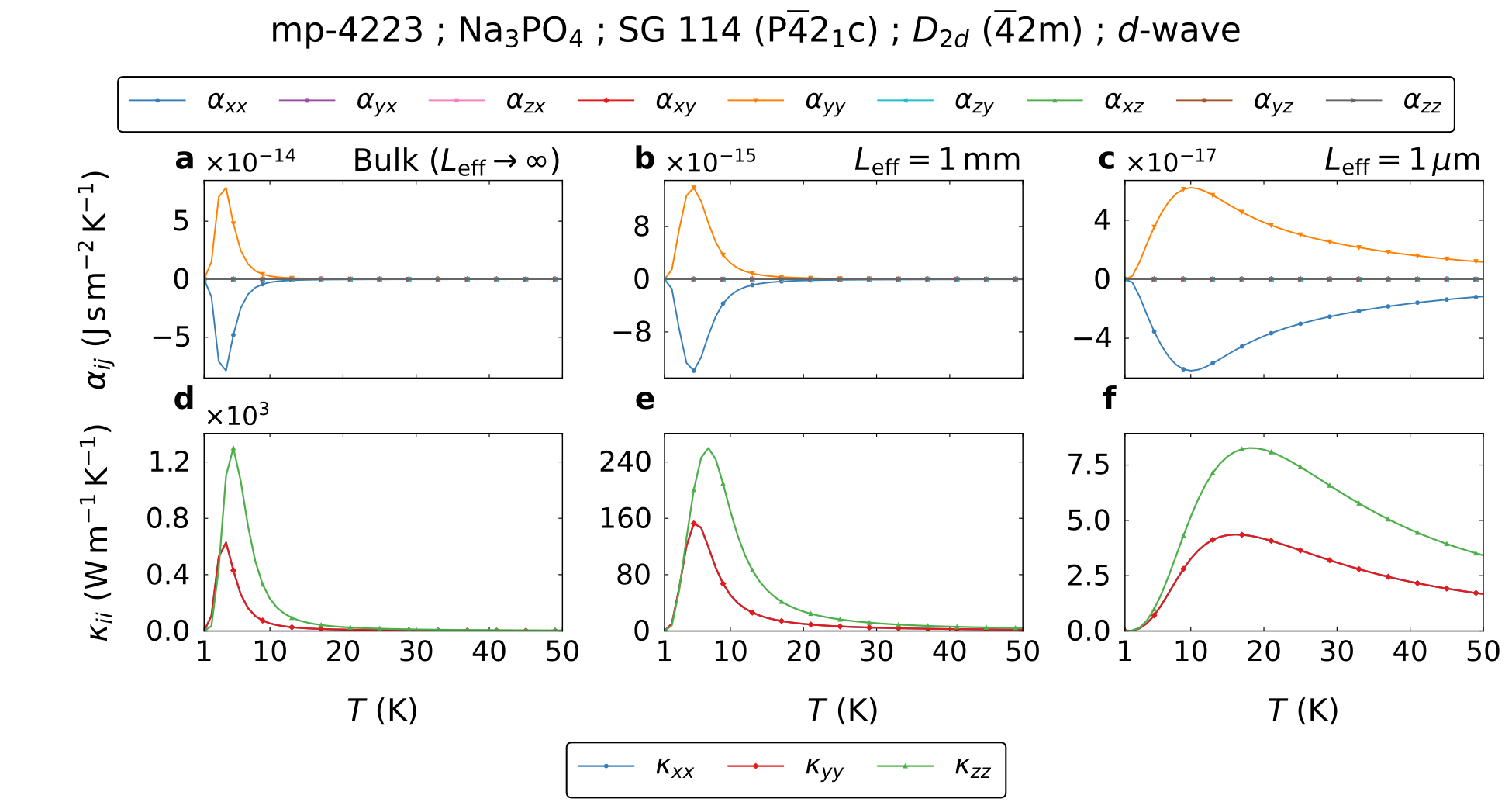}
  \caption{Temperature dependence of the phonon Edelstein susceptibility and lattice thermal conductivity of $\mathrm{Na_{3}PO_{4}}$ (\texttt{mp-4223}) in SG 114 (see Table~\ref{tab:ideal-transport}). (a)--(c) Signed components of the phonon Edelstein tensor $\alpha_{ij}$ for bulk, $L_{\rm eff} = 1$\,mm, and $L_{\rm eff} = 1$\,$\mu$m, respectively. (d)--(f) Diagonal lattice thermal conductivity components $\kappa_{xx}$, $\kappa_{yy}$, and $\kappa_{zz}$ for the same sizes. Colors and markers distinguish the tensor components.}
  \label{fig:response-mp-4223}
  \end{figure}

\begin{figure}[!p]
  \centering
  \includegraphics[width=\linewidth]{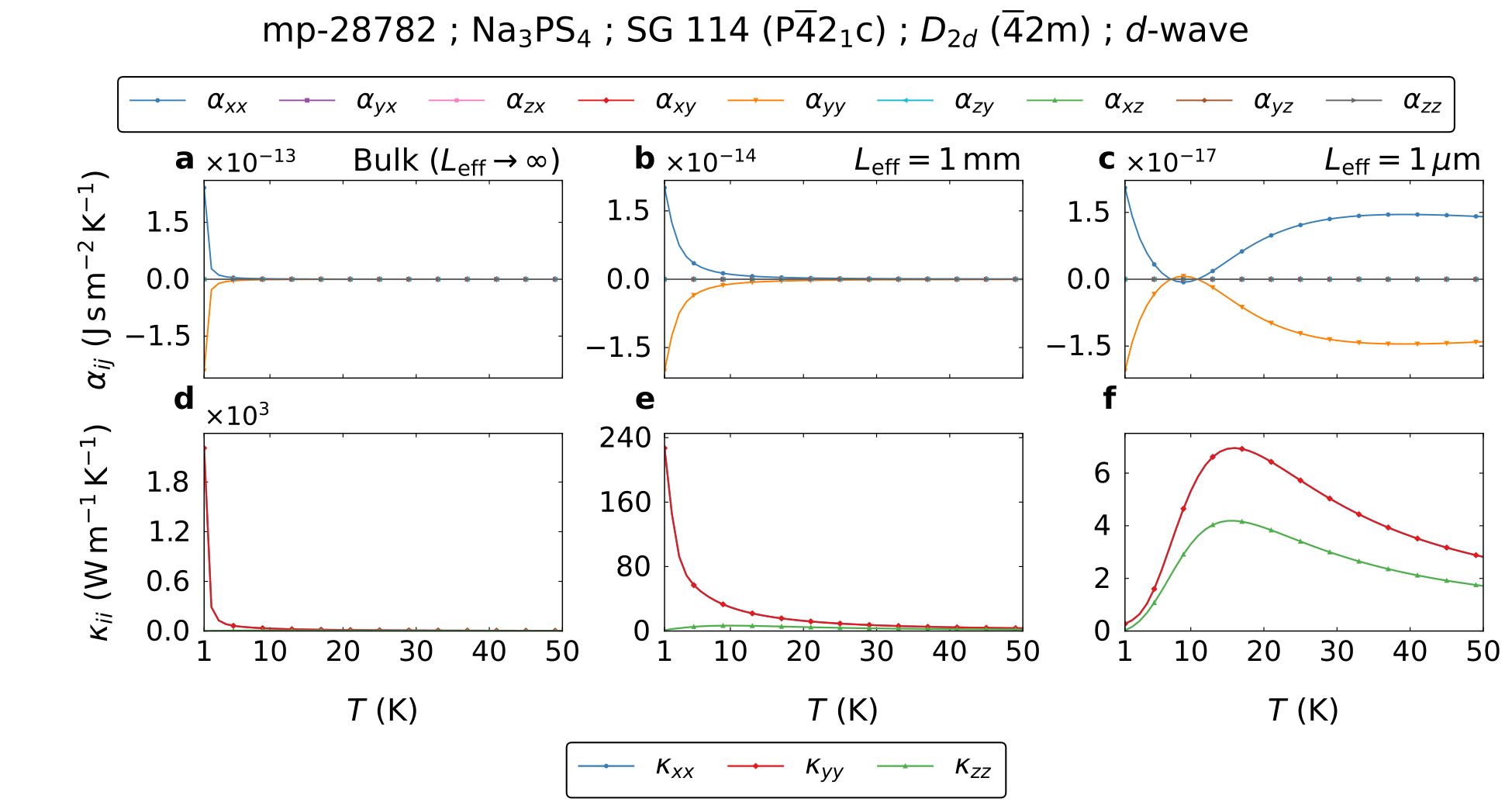}
  \caption{Temperature dependence of the phonon Edelstein susceptibility and lattice thermal conductivity of $\mathrm{Na_{3}PS_{4}}$ (\texttt{mp-28782}) in SG 114 (see Table~\ref{tab:ideal-transport}). (a)--(c) Signed components of the phonon Edelstein tensor $\alpha_{ij}$ for bulk, $L_{\rm eff} = 1$\,mm, and $L_{\rm eff} = 1$\,$\mu$m, respectively. (d)--(f) Diagonal lattice thermal conductivity components $\kappa_{xx}$, $\kappa_{yy}$, and $\kappa_{zz}$ for the same sizes. Colors and markers distinguish the tensor components.}
  \label{fig:response-mp-28782}
  \end{figure}

\begin{figure}[!p]
  \centering
  \includegraphics[width=\linewidth]{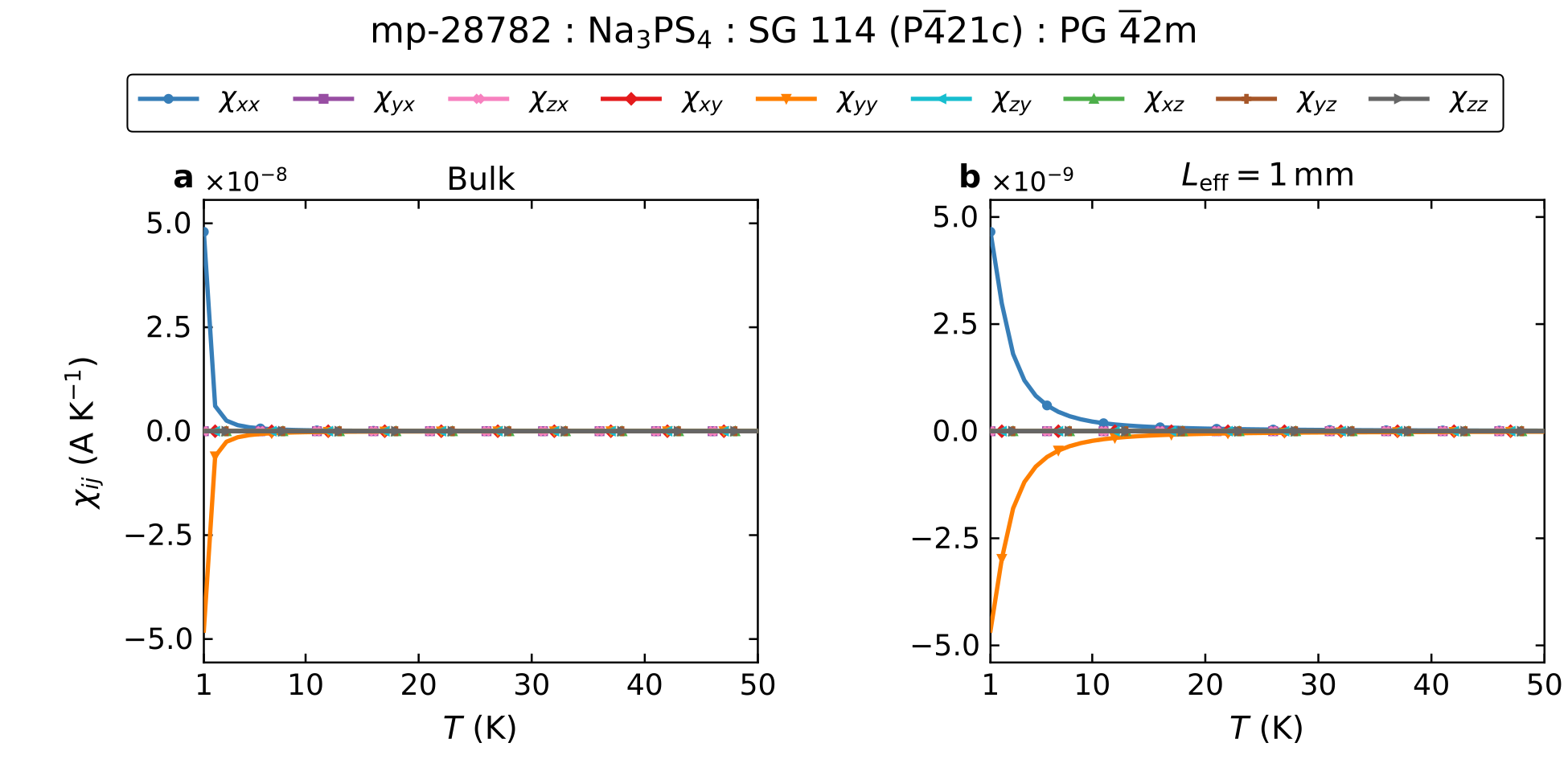}
  \caption{Temperature dependence of the phonon magnetic  susceptibility  of $\mathrm{Na_{3}PS_{4}}$ (\texttt{mp-28782}) in SG 114 (see Table~\ref{tab:ideal-transport}). The left and right panels show the nine signed components of $\chi_{ij}$ for bulk and $L_{\rm eff} = 1$\,mm, respectively. Colors and markers distinguish the tensor components.}
  \label{fig:ideal-chi-mp-28782}
  \end{figure}

\begin{figure}[!p]
  \centering
  \includegraphics[width=\linewidth]{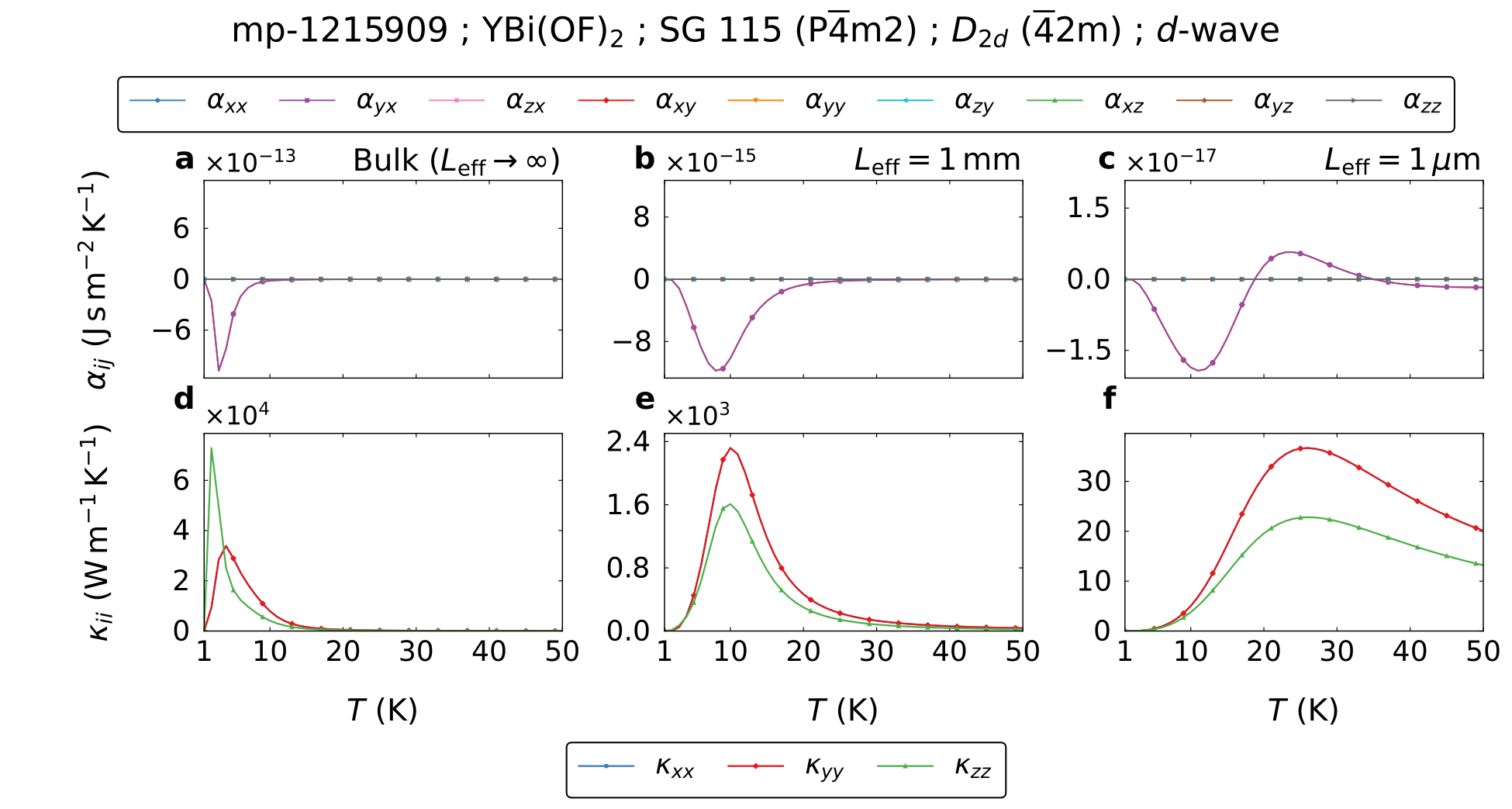}
  \caption{Temperature dependence of the phonon Edelstein susceptibility and lattice thermal conductivity of $\mathrm{YBi(OF)_{2}}$ (\texttt{mp-1215909}) in SG 115 (see Table~\ref{tab:ideal-transport}). (a)--(c) Signed components of the phonon Edelstein tensor $\alpha_{ij}$ for bulk, $L_{\rm eff} = 1$\,mm, and $L_{\rm eff} = 1$\,$\mu$m, respectively. (d)--(f) Diagonal lattice thermal conductivity components $\kappa_{xx}$, $\kappa_{yy}$, and $\kappa_{zz}$ for the same sizes. Colors and markers distinguish the tensor components.}
  \label{fig:response-mp-1215909}
  \end{figure}

\begin{figure}[!p]
  \centering
  \includegraphics[width=\linewidth]{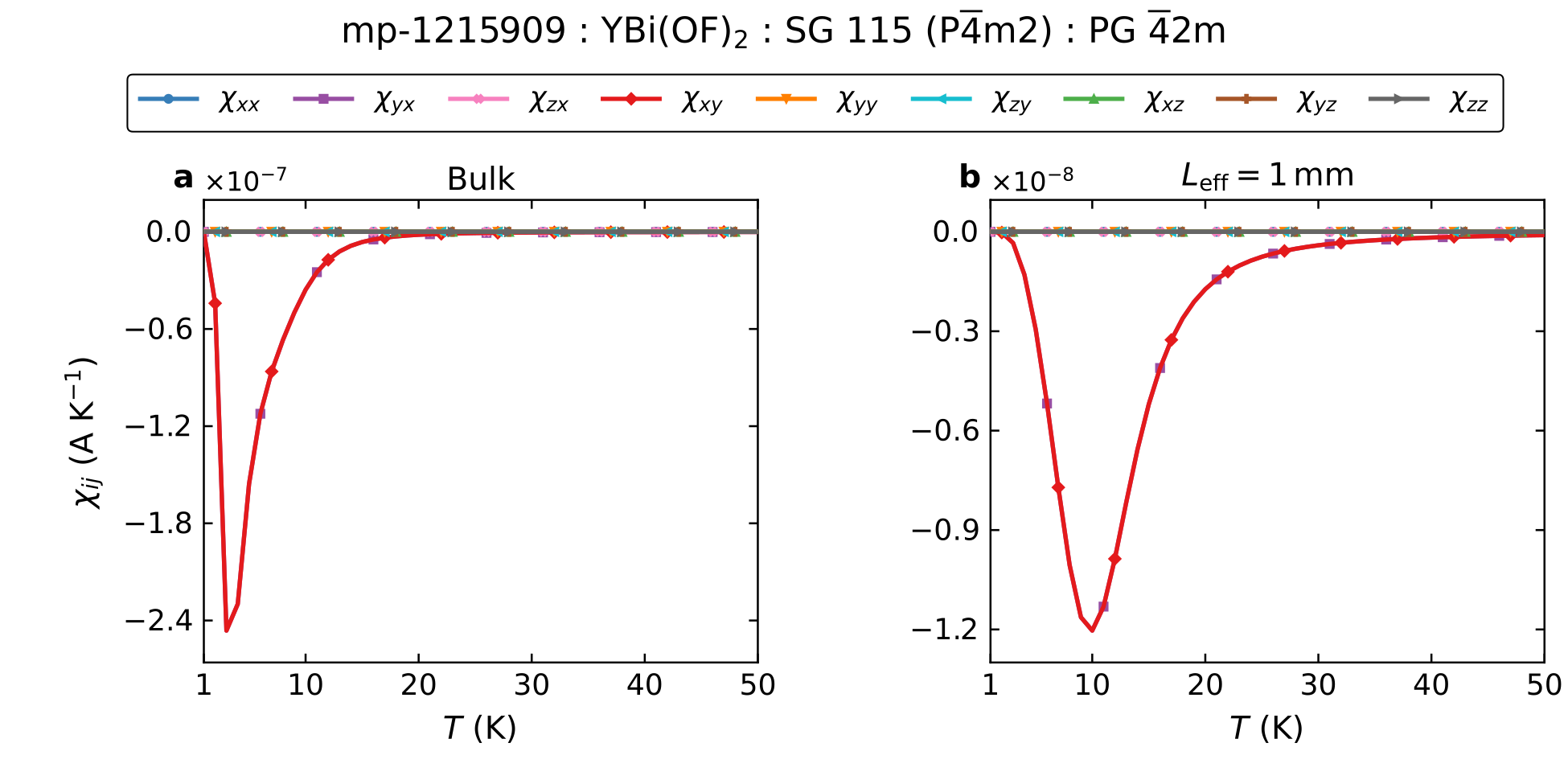}
  \caption{Temperature dependence of the phonon magnetic  susceptibility  of $\mathrm{YBi(OF)_{2}}$ (\texttt{mp-1215909}) in SG 115 (see Table~\ref{tab:ideal-transport}). The left and right panels show the nine signed components of $\chi_{ij}$ for bulk and $L_{\rm eff} = 1$\,mm, respectively. Colors and markers distinguish the tensor components.}
  \label{fig:ideal-chi-mp-1215909}
  \end{figure}

\begin{figure}[!p]
  \centering
  \includegraphics[width=\linewidth]{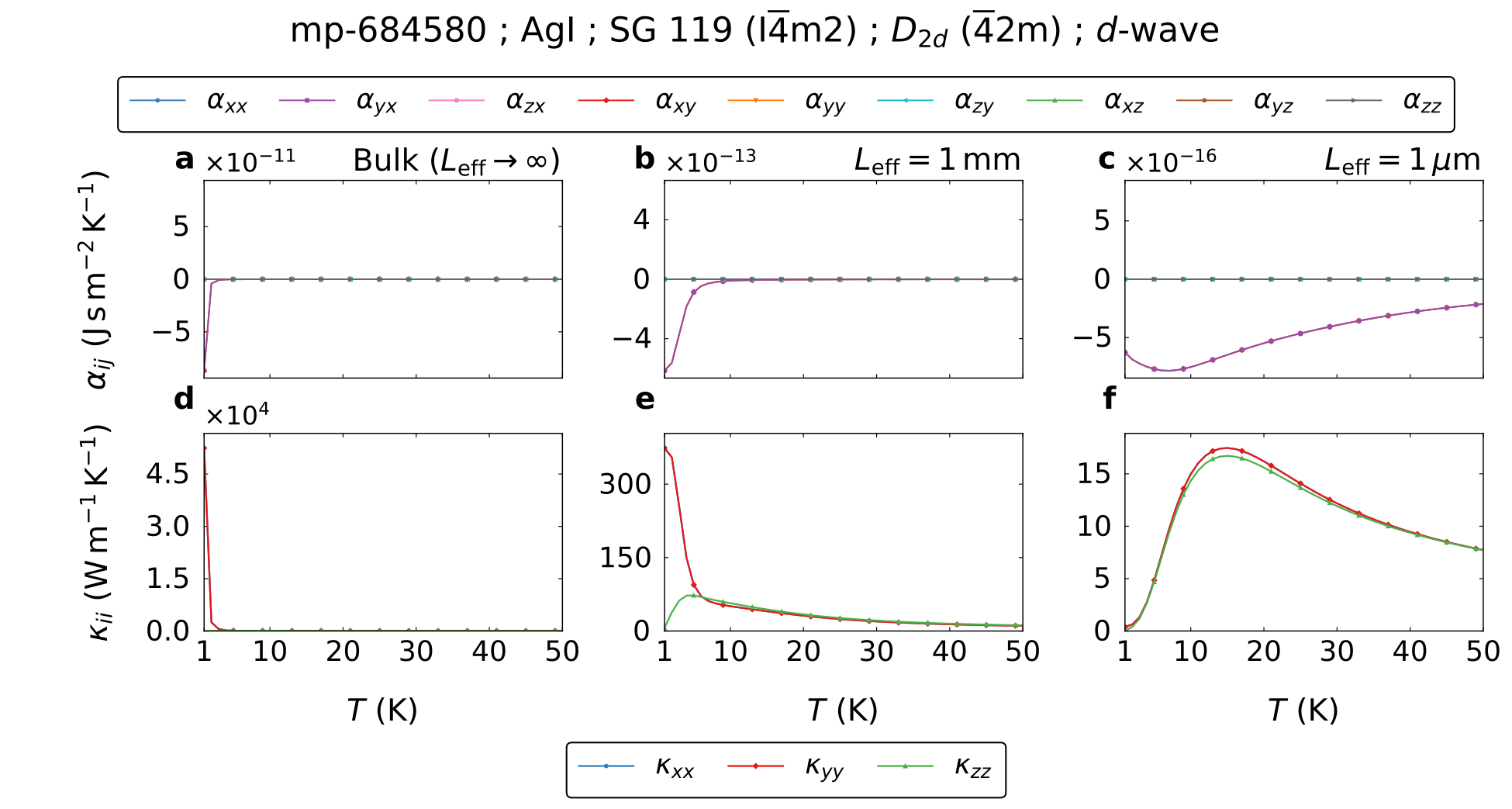}
  \caption{Temperature dependence of the phonon Edelstein susceptibility and lattice thermal conductivity of $\mathrm{AgI}$ (\texttt{mp-684580}) in SG 119 (see Table~\ref{tab:ideal-transport}). (a)--(c) Signed components of the phonon Edelstein tensor $\alpha_{ij}$ for bulk, $L_{\rm eff} = 1$\,mm, and $L_{\rm eff} = 1$\,$\mu$m, respectively. (d)--(f) Diagonal lattice thermal conductivity components $\kappa_{xx}$, $\kappa_{yy}$, and $\kappa_{zz}$ for the same sizes. Colors and markers distinguish the tensor components.}
  \label{fig:response-mp-684580}
  \end{figure}

\begin{figure}[!p]
  \centering
  \includegraphics[width=\linewidth]{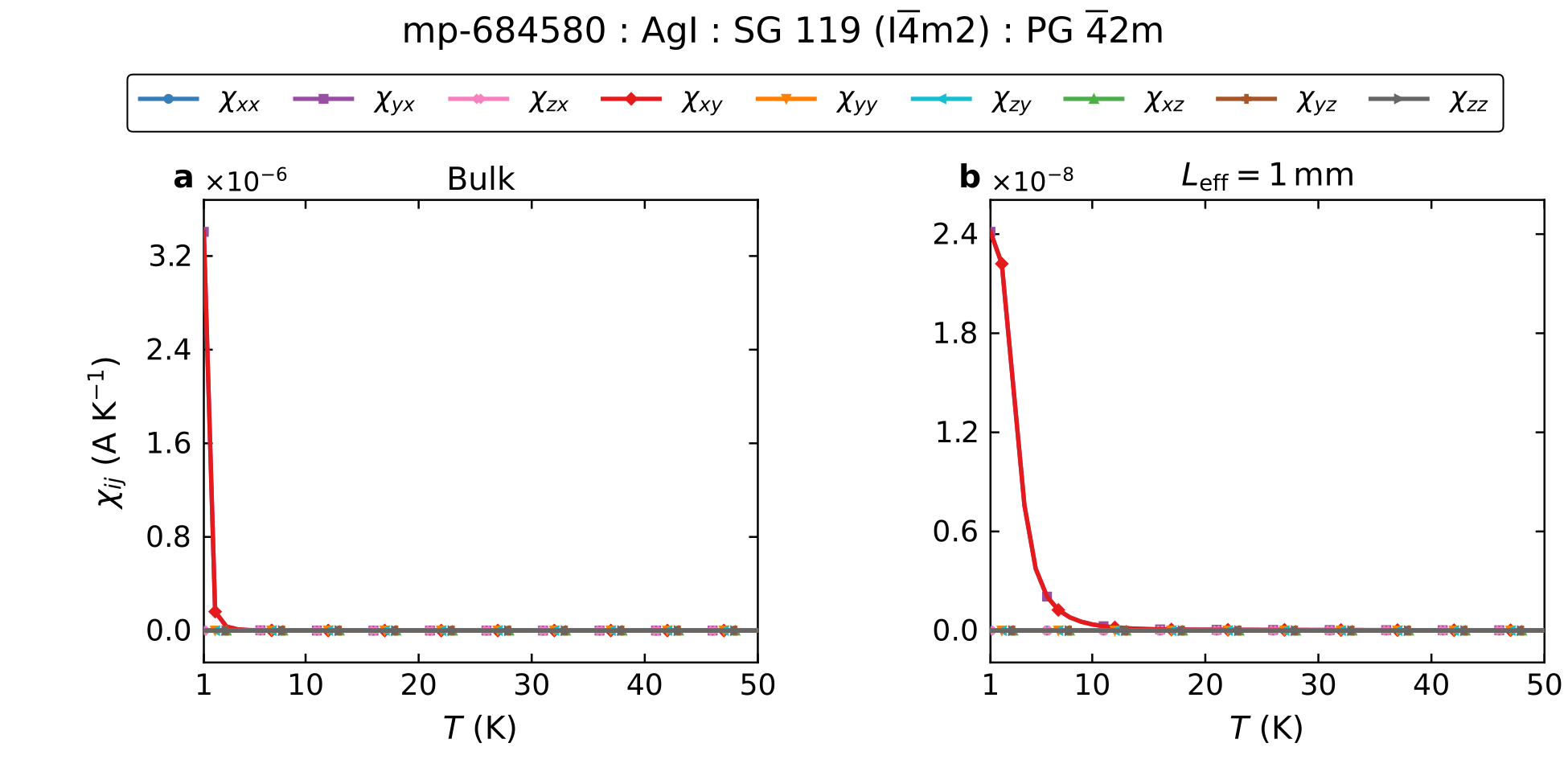}
  \caption{Temperature dependence of the phonon magnetic  susceptibility  of $\mathrm{AgI}$ (\texttt{mp-684580}) in SG 119 (see Table~\ref{tab:ideal-transport}). The left and right panels show the nine signed components of $\chi_{ij}$ for bulk and $L_{\rm eff} = 1$\,mm, respectively. Colors and markers distinguish the tensor components.}
  \label{fig:ideal-chi-mp-684580}
  \end{figure}

\begin{figure}[!p]
  \centering
  \includegraphics[width=\linewidth]{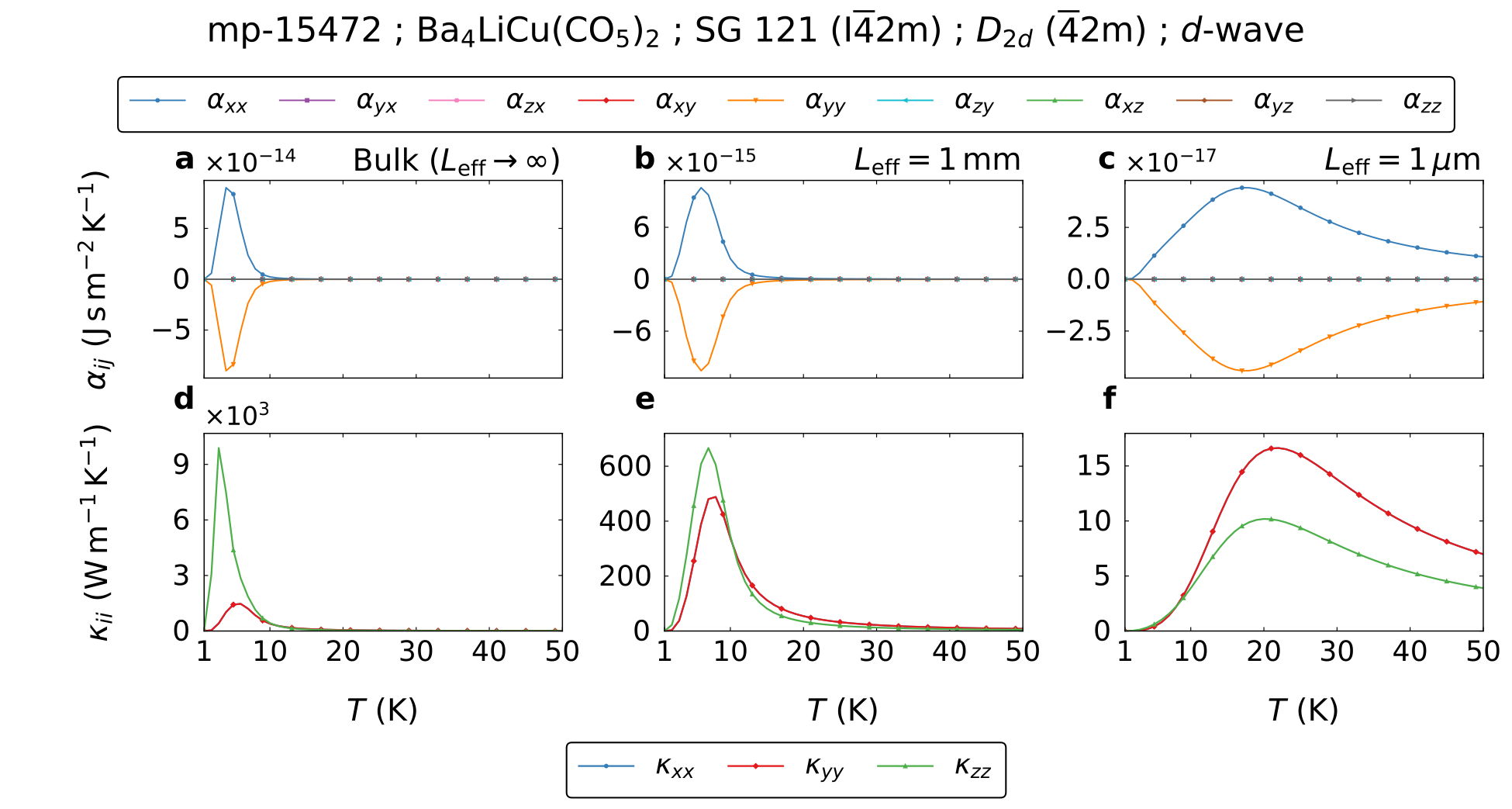}
  \caption{Temperature dependence of the phonon Edelstein susceptibility and lattice thermal conductivity of $\mathrm{Ba_{4}LiCu(CO_{5})_{2}}$ (\texttt{mp-15472}) in SG 121 (see Table~\ref{tab:ideal-transport}). (a)--(c) Signed components of the phonon Edelstein tensor $\alpha_{ij}$ for bulk, $L_{\rm eff} = 1$\,mm, and $L_{\rm eff} = 1$\,$\mu$m, respectively. (d)--(f) Diagonal lattice thermal conductivity components $\kappa_{xx}$, $\kappa_{yy}$, and $\kappa_{zz}$ for the same sizes. Colors and markers distinguish the tensor components.}
  \label{fig:response-mp-15472}
  \end{figure}

\begin{figure}[!p]
  \centering
  \includegraphics[width=\linewidth]{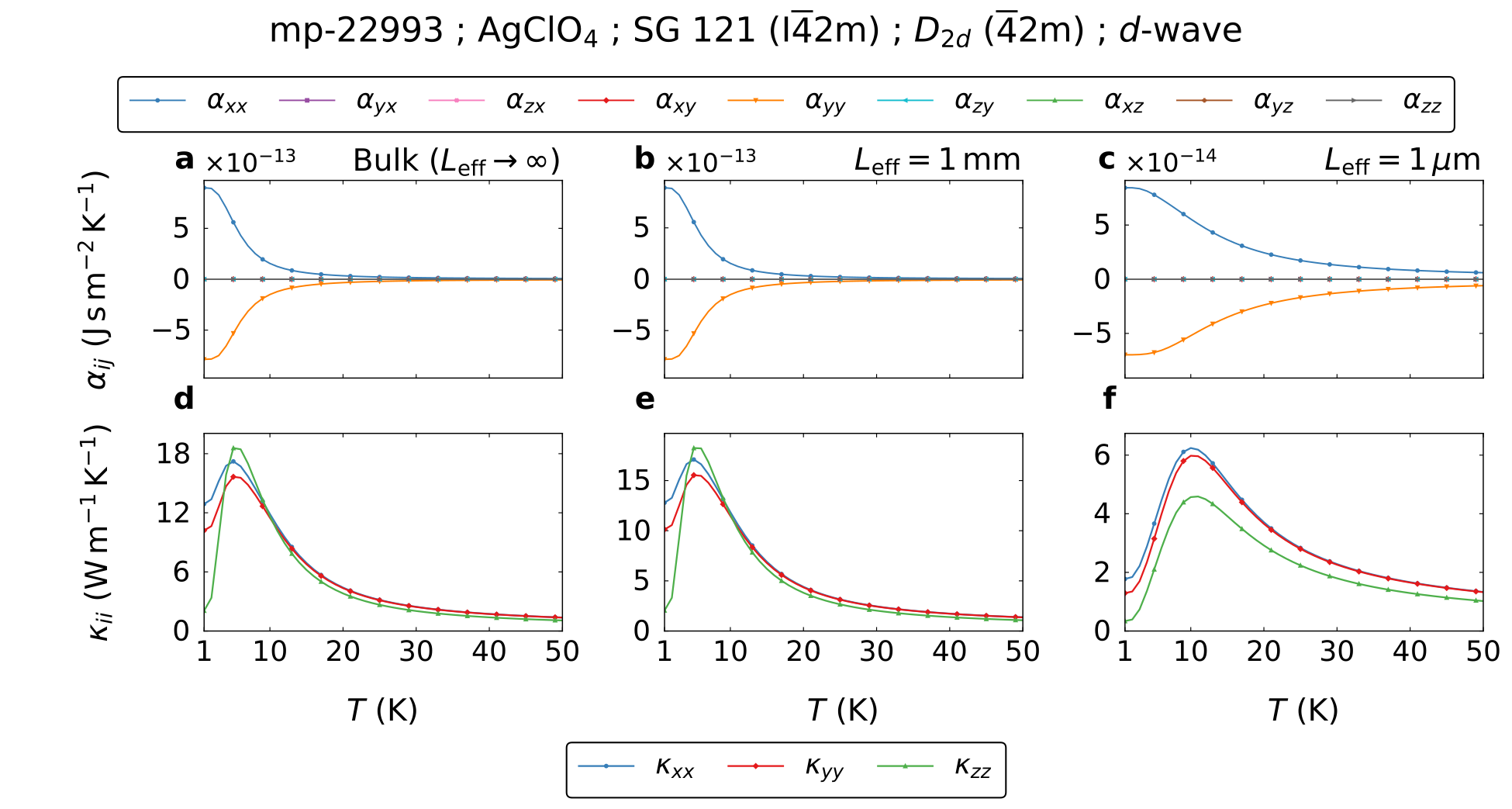}
  \caption{Temperature dependence of the phonon Edelstein susceptibility and lattice thermal conductivity of $\mathrm{AgClO_{4}}$ (\texttt{mp-22993}) in SG 121 (see Table~\ref{tab:ideal-transport}). (a)--(c) Signed components of the phonon Edelstein tensor $\alpha_{ij}$ for bulk, $L_{\rm eff} = 1$\,mm, and $L_{\rm eff} = 1$\,$\mu$m, respectively. (d)--(f) Diagonal lattice thermal conductivity components $\kappa_{xx}$, $\kappa_{yy}$, and $\kappa_{zz}$ for the same sizes. Colors and markers distinguish the tensor components.}
  \label{fig:response-mp-22993}
  \end{figure}

\begin{figure}[!p]
  \centering
  \includegraphics[width=\linewidth]{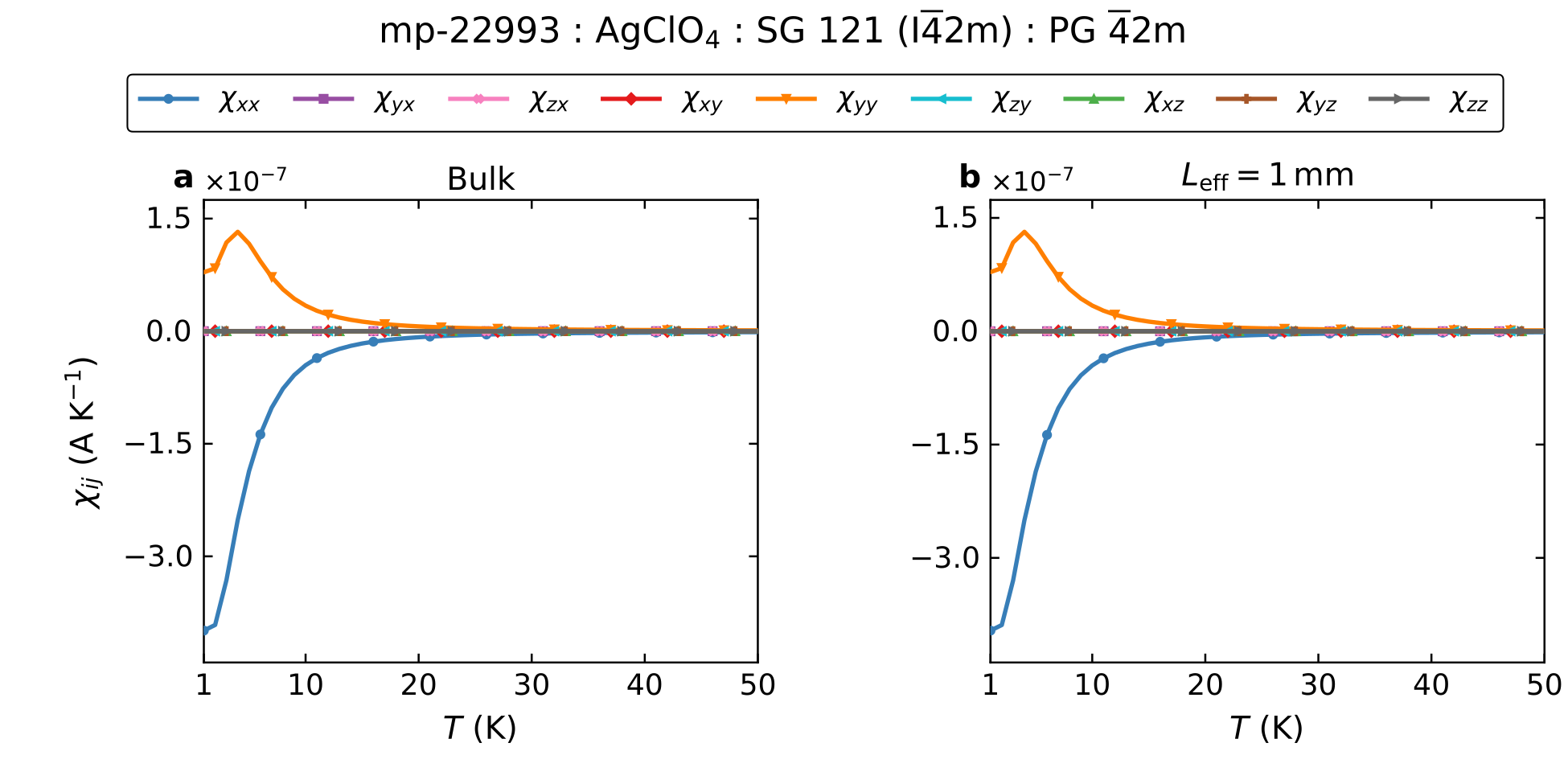}
  \caption{Temperature dependence of the phonon magnetic  susceptibility  of $\mathrm{AgClO_{4}}$ (\texttt{mp-22993}) in SG 121 (see Table~\ref{tab:ideal-transport}). The left and right panels show the nine signed components of $\chi_{ij}$ for bulk and $L_{\rm eff} = 1$\,mm, respectively. Colors and markers distinguish the tensor components.}
  \label{fig:ideal-chi-mp-22993}
  \end{figure}

\begin{figure}[!p]
  \centering
  \includegraphics[width=\linewidth]{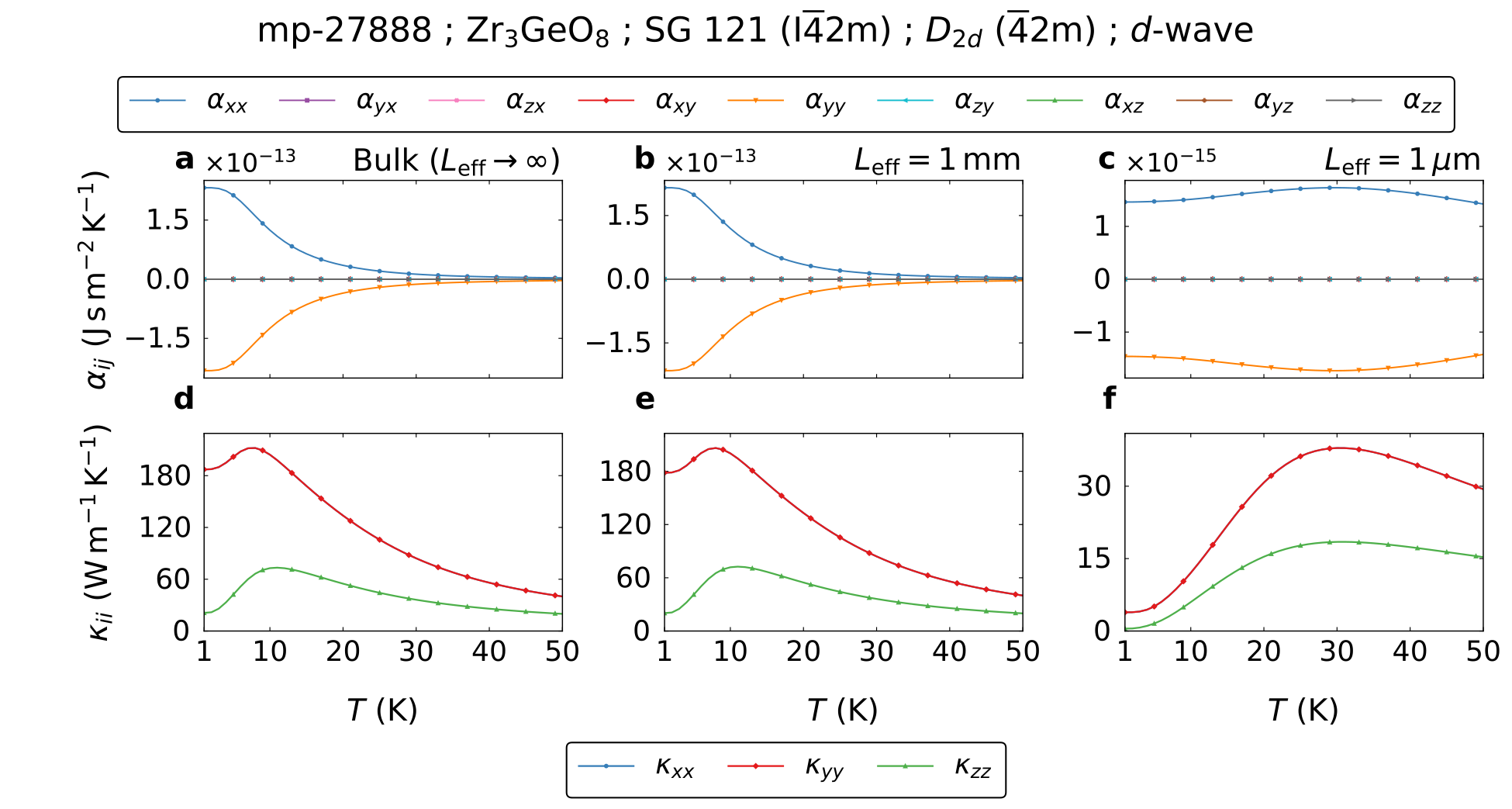}
  \caption{Temperature dependence of the phonon Edelstein susceptibility and lattice thermal conductivity of $\mathrm{Zr_{3}GeO_{8}}$ (\texttt{mp-27888}) in SG 121 (see Table~\ref{tab:ideal-transport}). (a)--(c) Signed components of the phonon Edelstein tensor $\alpha_{ij}$ for bulk, $L_{\rm eff} = 1$\,mm, and $L_{\rm eff} = 1$\,$\mu$m, respectively. (d)--(f) Diagonal lattice thermal conductivity components $\kappa_{xx}$, $\kappa_{yy}$, and $\kappa_{zz}$ for the same sizes. Colors and markers distinguish the tensor components.}
  \label{fig:response-mp-27888}
  \end{figure}

\begin{figure}[!p]
  \centering
  \includegraphics[width=\linewidth]{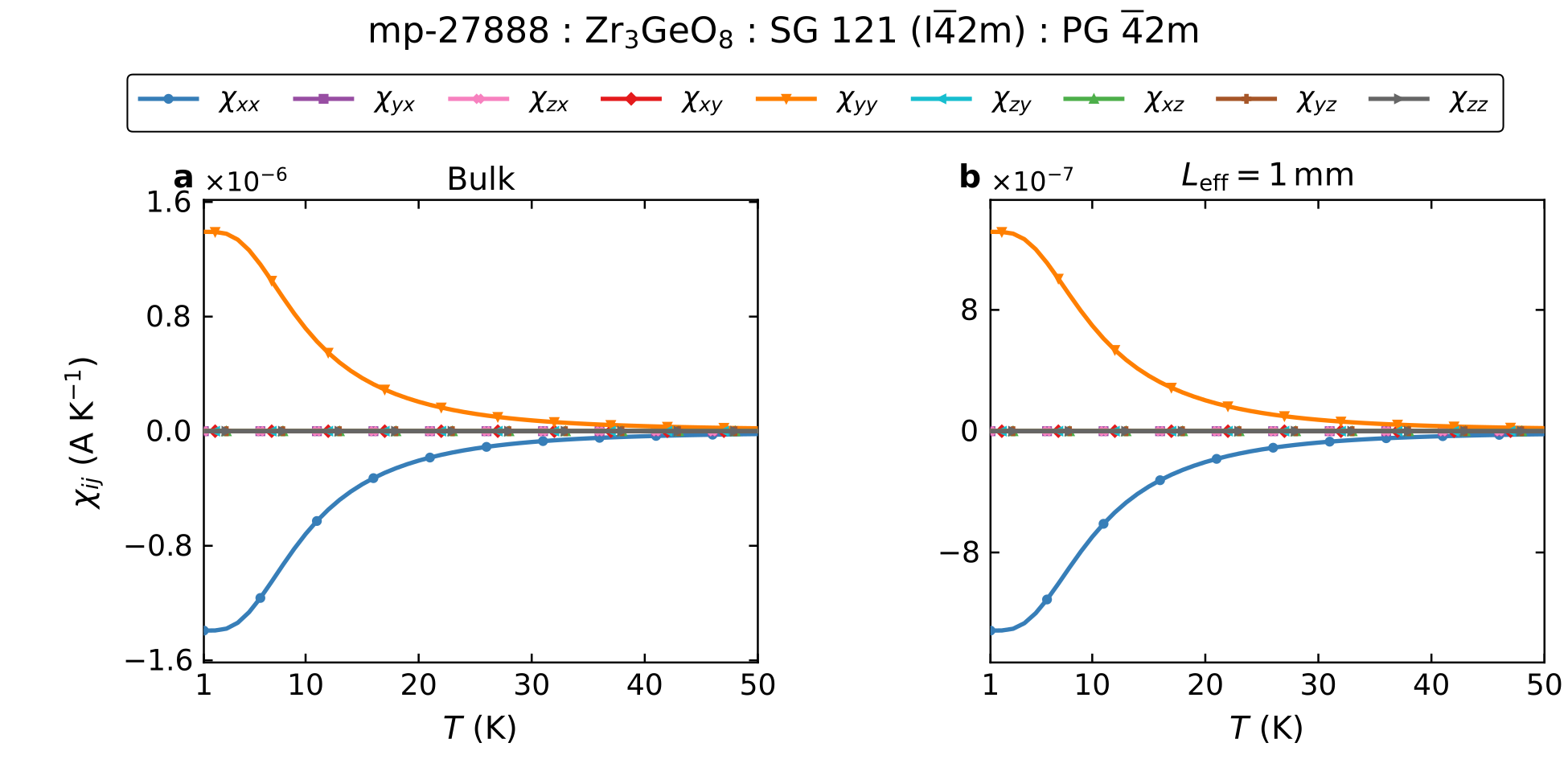}
  \caption{Temperature dependence of the phonon magnetic  susceptibility  of $\mathrm{Zr_{3}GeO_{8}}$ (\texttt{mp-27888}) in SG 121 (see Table~\ref{tab:ideal-transport}). The left and right panels show the nine signed components of $\chi_{ij}$ for bulk and $L_{\rm eff} = 1$\,mm, respectively. Colors and markers distinguish the tensor components.}
  \label{fig:ideal-chi-mp-27888}
  \end{figure}

\begin{figure}[!p]
  \centering
  \includegraphics[width=\linewidth]{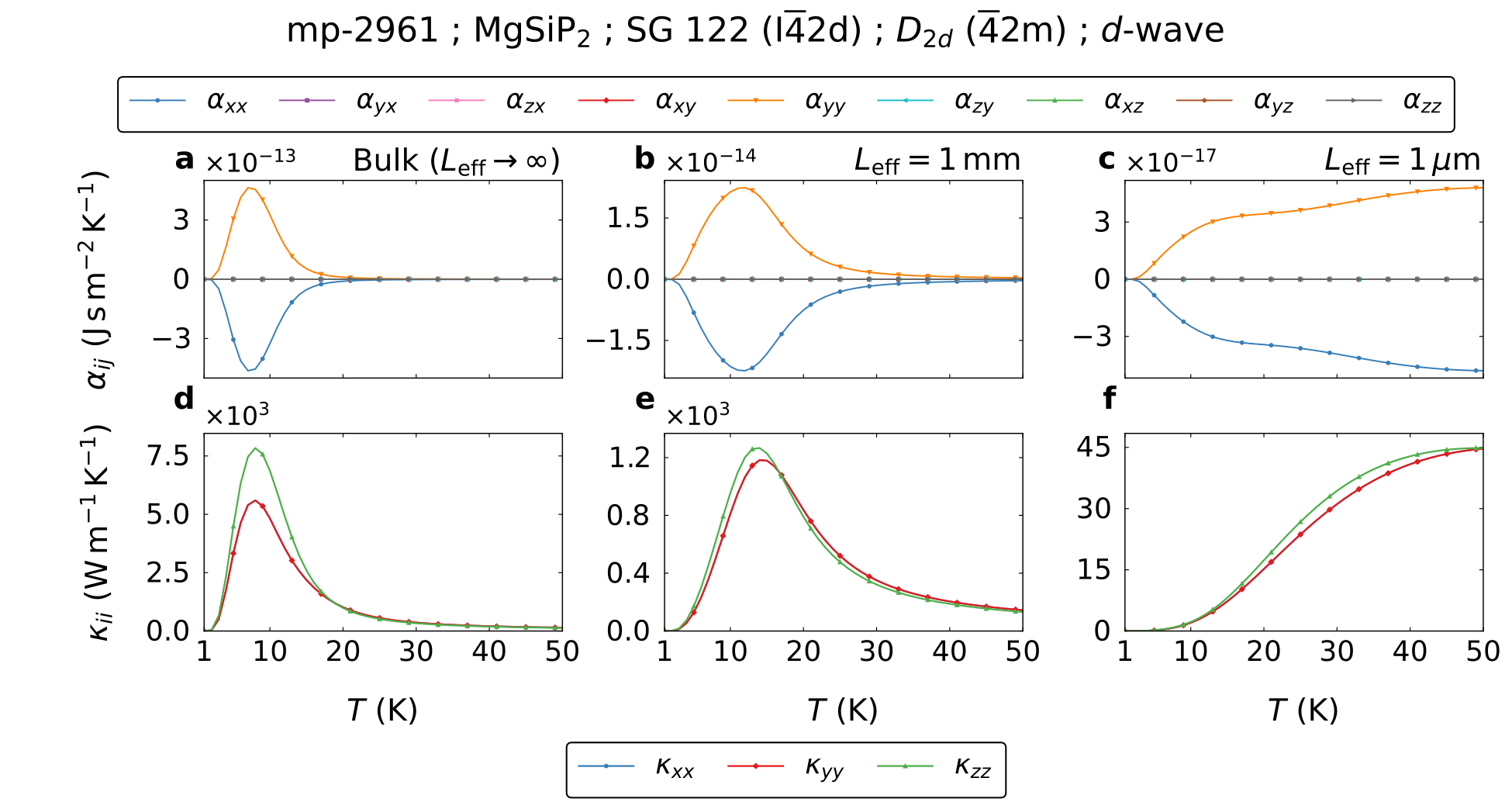}
  \caption{Temperature dependence of the phonon Edelstein susceptibility and lattice thermal conductivity of $\mathrm{MgSiP_{2}}$ (\texttt{mp-2961}) in SG 122 (see Table~\ref{tab:ideal-transport}). (a)--(c) Signed components of the phonon Edelstein tensor $\alpha_{ij}$ for bulk, $L_{\rm eff} = 1$\,mm, and $L_{\rm eff} = 1$\,$\mu$m, respectively. (d)--(f) Diagonal lattice thermal conductivity components $\kappa_{xx}$, $\kappa_{yy}$, and $\kappa_{zz}$ for the same sizes. Colors and markers distinguish the tensor components.}
  \label{fig:response-mp-2961}
  \end{figure}

\begin{figure}[!p]
  \centering
  \includegraphics[width=\linewidth]{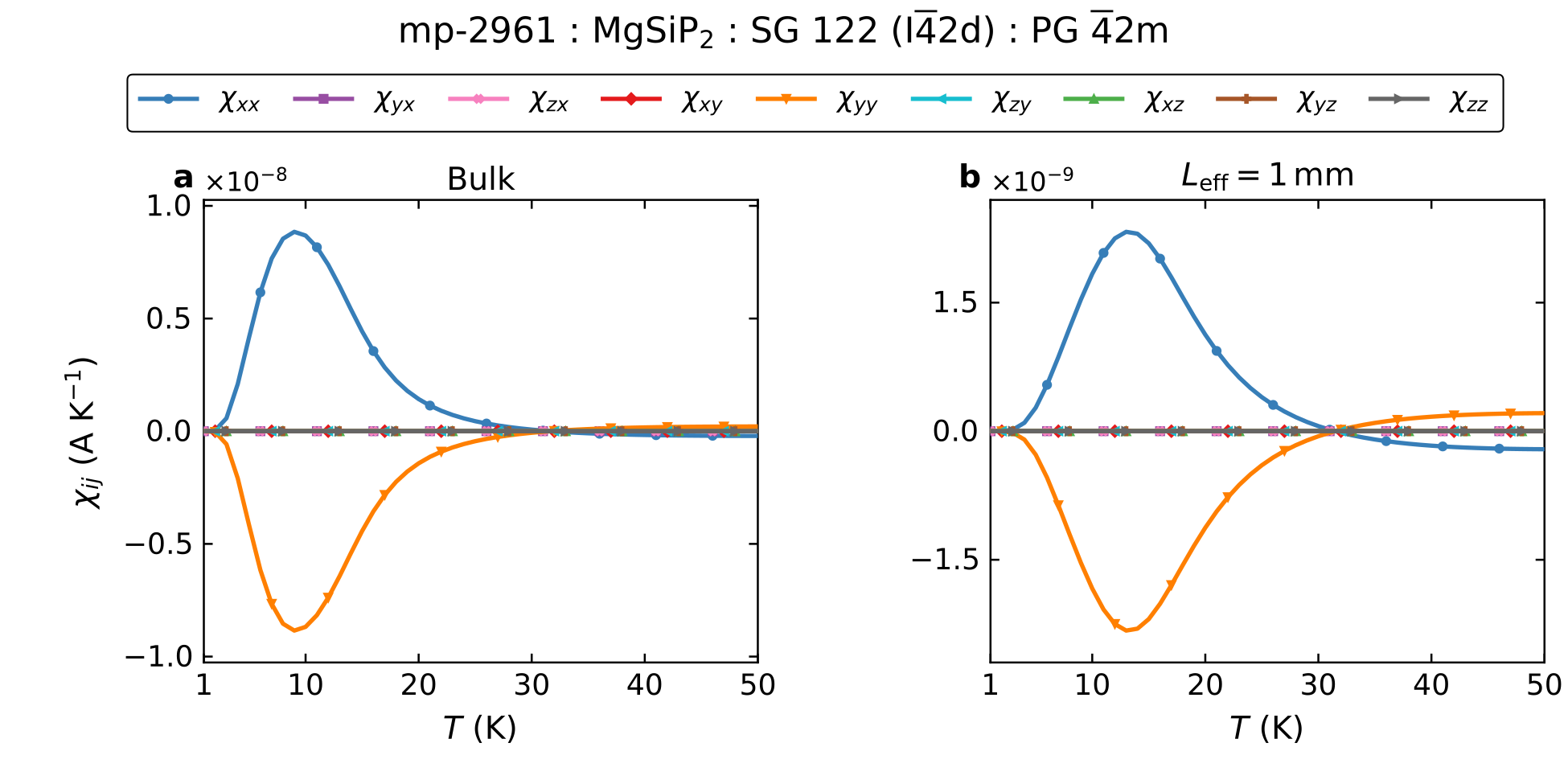}
  \caption{Temperature dependence of the phonon magnetic  susceptibility  of $\mathrm{MgSiP_{2}}$ (\texttt{mp-2961}) in SG 122 (see Table~\ref{tab:ideal-transport}). The left and right panels show the nine signed components of $\chi_{ij}$ for bulk and $L_{\rm eff} = 1$\,mm, respectively. Colors and markers distinguish the tensor components.}
  \label{fig:ideal-chi-mp-2961}
  \end{figure}

\begin{figure}[!p]
  \centering
  \includegraphics[width=\linewidth]{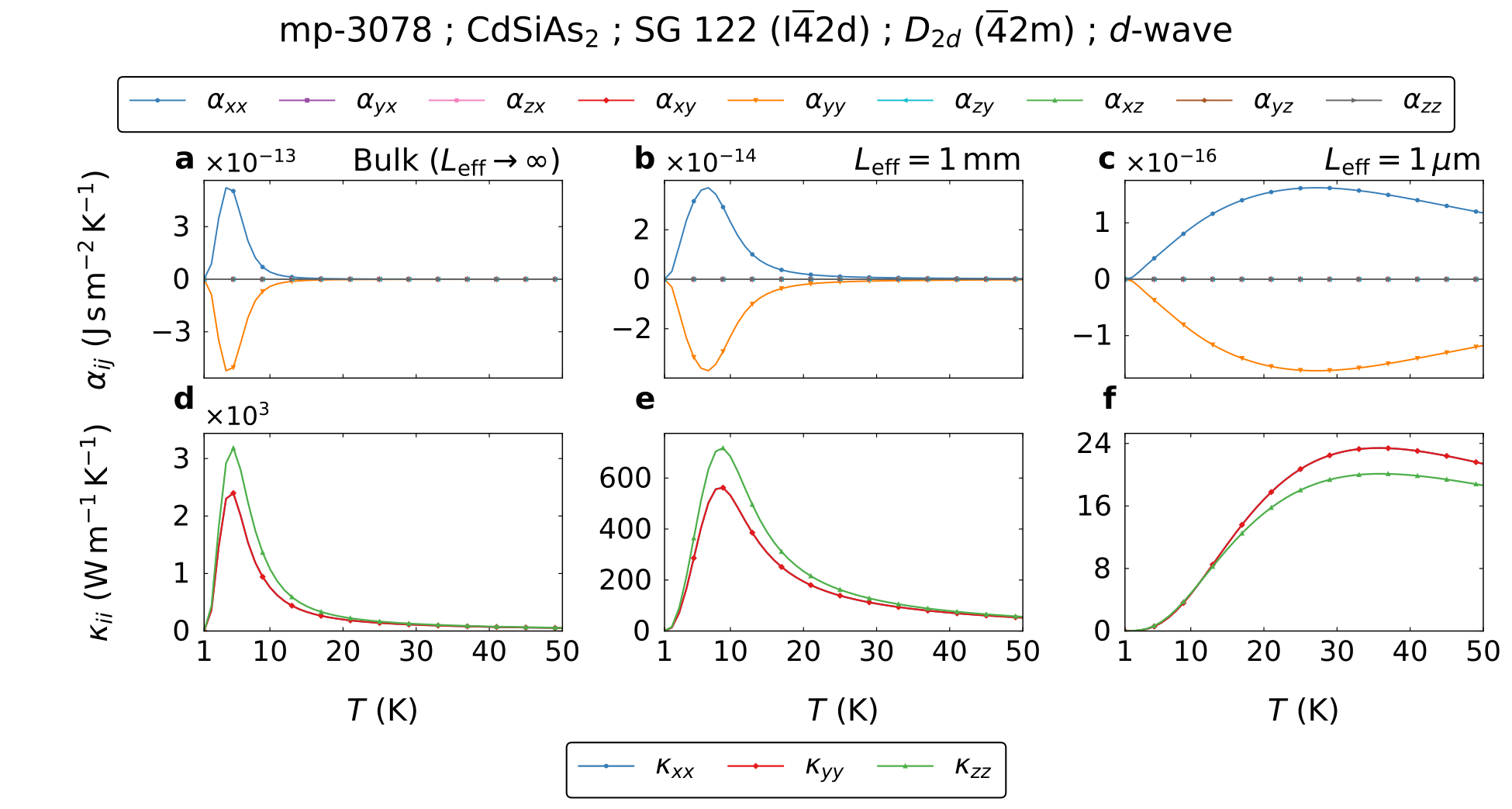}
  \caption{Temperature dependence of the phonon Edelstein susceptibility and lattice thermal conductivity of $\mathrm{CdSiAs_{2}}$ (\texttt{mp-3078}) in SG 122 (see Table~\ref{tab:ideal-transport}). (a)--(c) Signed components of the phonon Edelstein tensor $\alpha_{ij}$ for bulk, $L_{\rm eff} = 1$\,mm, and $L_{\rm eff} = 1$\,$\mu$m, respectively. (d)--(f) Diagonal lattice thermal conductivity components $\kappa_{xx}$, $\kappa_{yy}$, and $\kappa_{zz}$ for the same sizes. Colors and markers distinguish the tensor components.}
  \label{fig:response-mp-3078}
  \end{figure}

\begin{figure}[!p]
  \centering
  \includegraphics[width=\linewidth]{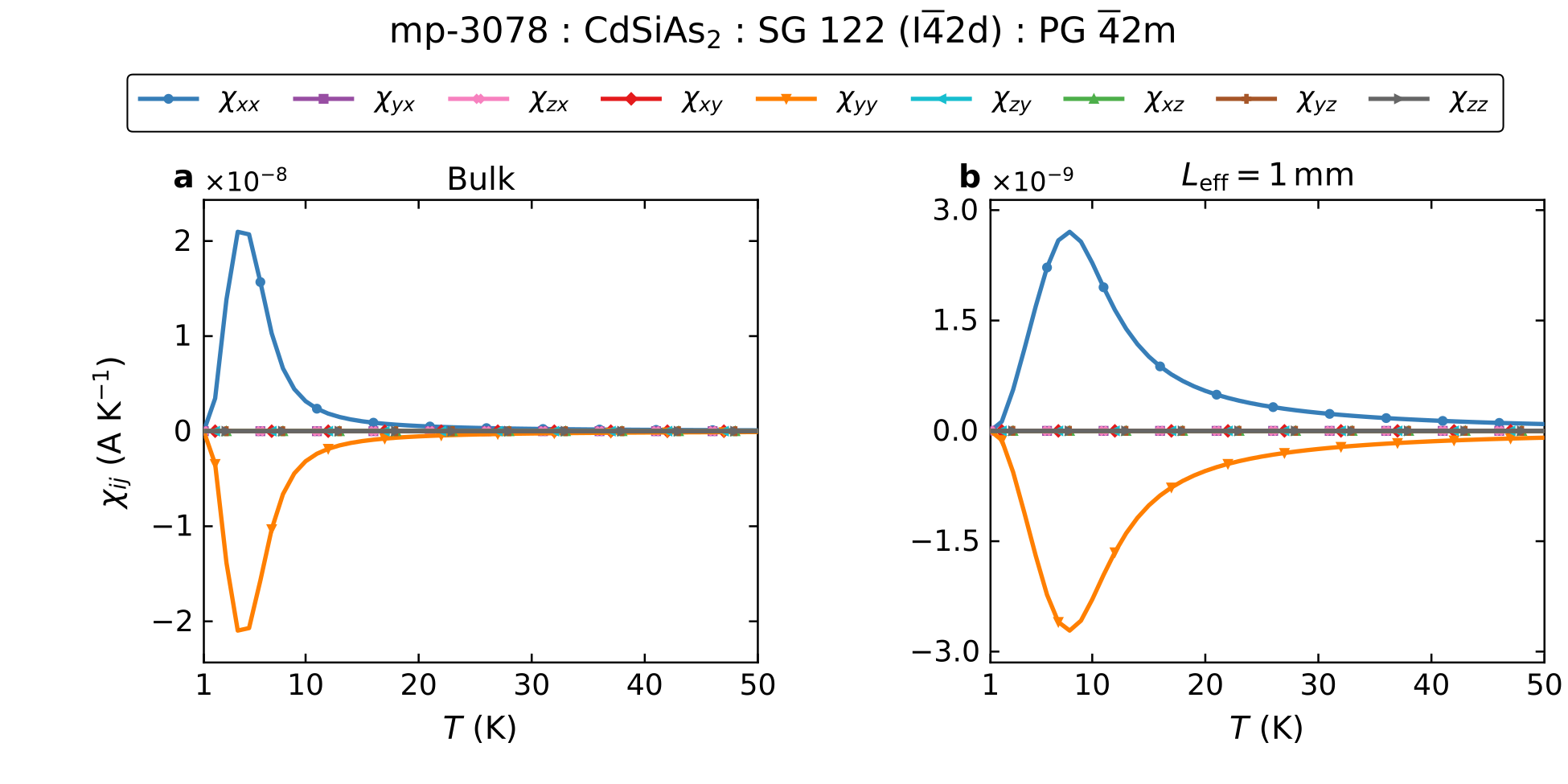}
  \caption{Temperature dependence of the phonon magnetic  susceptibility  of $\mathrm{CdSiAs_{2}}$ (\texttt{mp-3078}) in SG 122 (see Table~\ref{tab:ideal-transport}). The left and right panels show the nine signed components of $\chi_{ij}$ for bulk and $L_{\rm eff} = 1$\,mm, respectively. Colors and markers distinguish the tensor components.}
  \label{fig:ideal-chi-mp-3078}
  \end{figure}

\begin{figure}[!p]
  \centering
  \includegraphics[width=\linewidth]{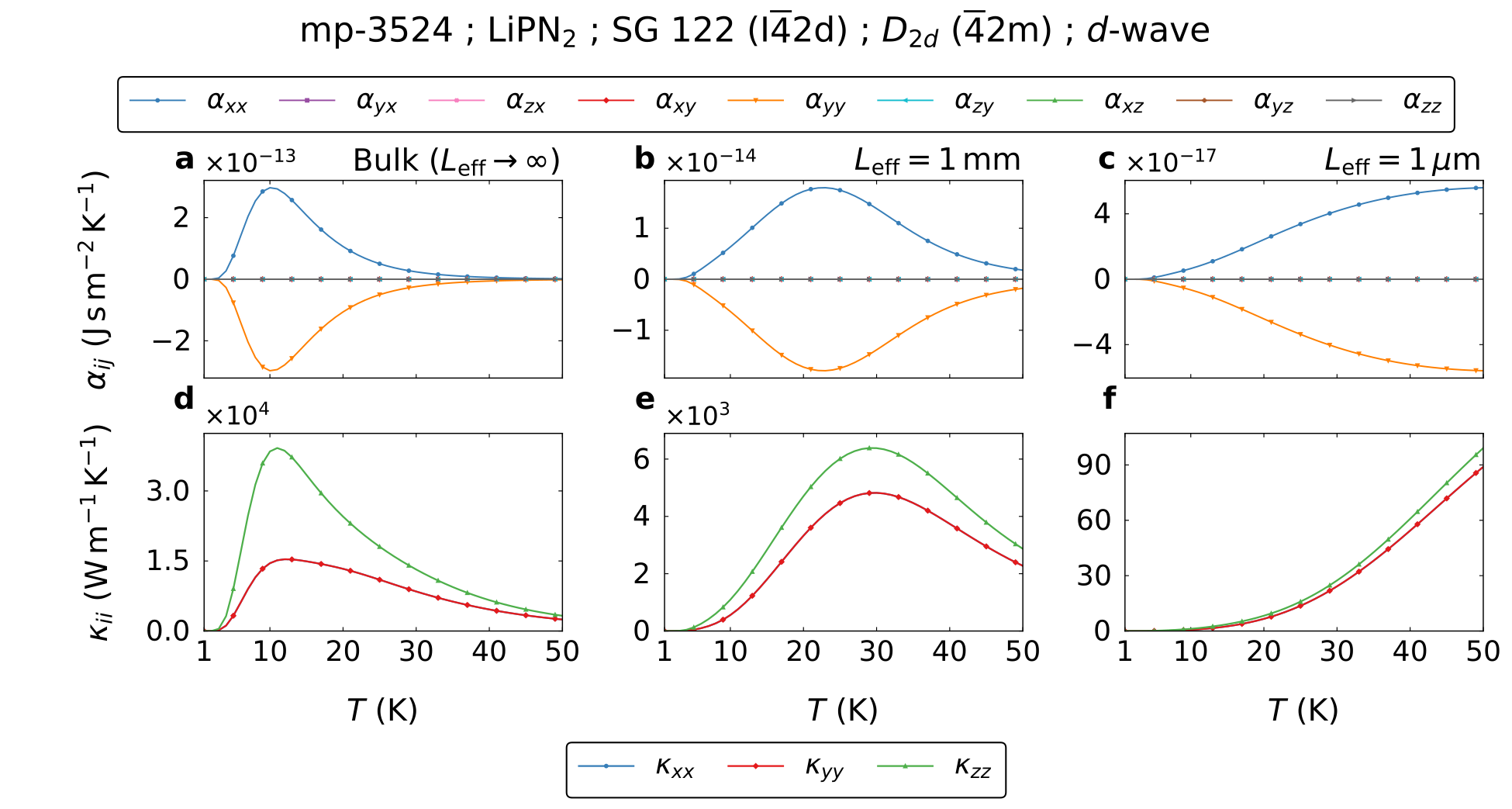}
  \caption{Temperature dependence of the phonon Edelstein susceptibility and lattice thermal conductivity of $\mathrm{LiPN_{2}}$ (\texttt{mp-3524}) in SG 122 (see Table~\ref{tab:ideal-transport}). (a)--(c) Signed components of the phonon Edelstein tensor $\alpha_{ij}$ for bulk, $L_{\rm eff} = 1$\,mm, and $L_{\rm eff} = 1$\,$\mu$m, respectively. (d)--(f) Diagonal lattice thermal conductivity components $\kappa_{xx}$, $\kappa_{yy}$, and $\kappa_{zz}$ for the same sizes. Colors and markers distinguish the tensor components.}
  \label{fig:response-mp-3524}
  \end{figure}

\begin{figure}[!p]
  \centering
  \includegraphics[width=\linewidth]{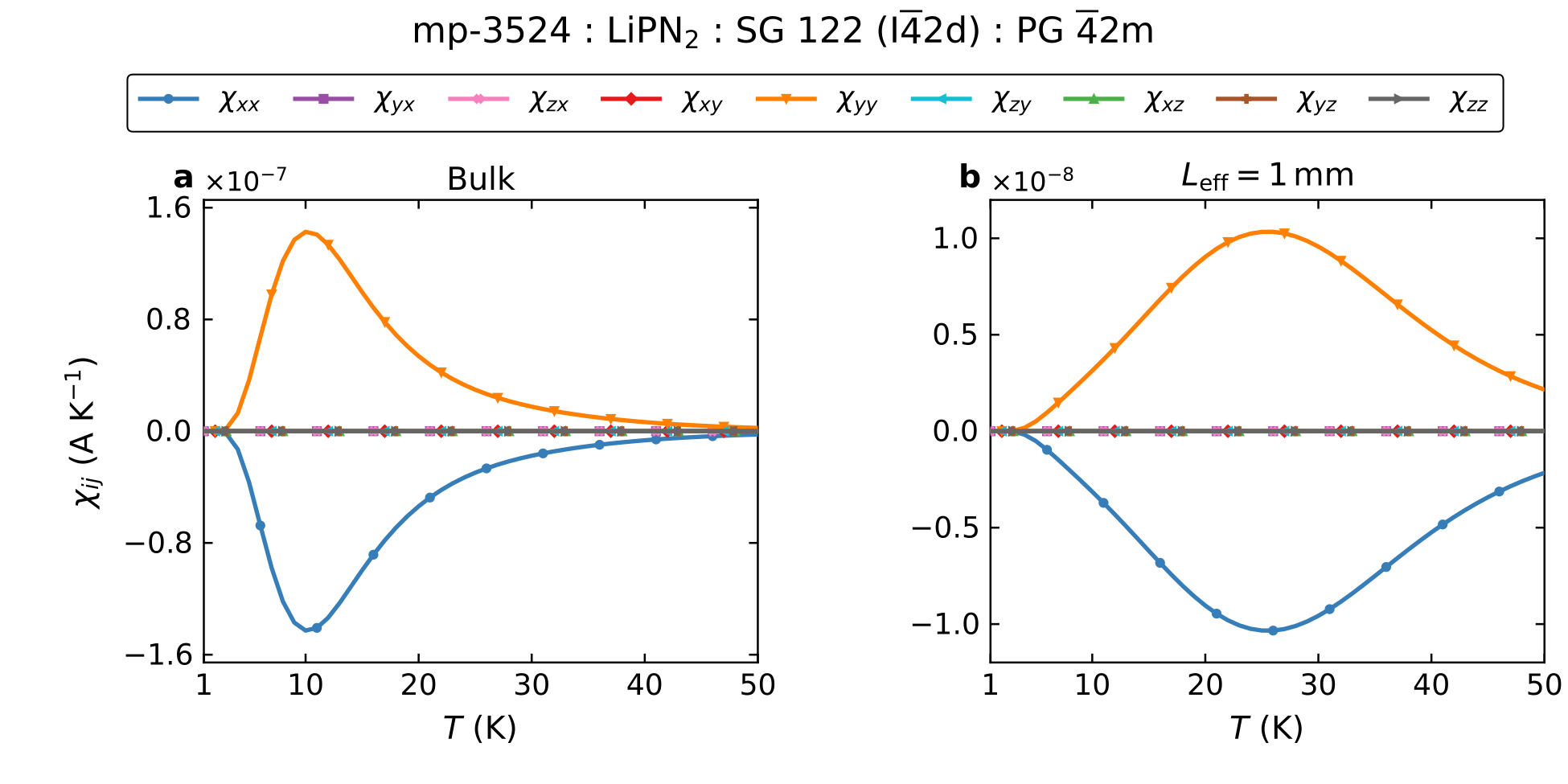}
  \caption{Temperature dependence of the phonon magnetic  susceptibility  of $\mathrm{LiPN_{2}}$ (\texttt{mp-3524}) in SG 122 (see Table~\ref{tab:ideal-transport}). The left and right panels show the nine signed components of $\chi_{ij}$ for bulk and $L_{\rm eff} = 1$\,mm, respectively. Colors and markers distinguish the tensor components.}
  \label{fig:ideal-chi-mp-3524}
  \end{figure}

\begin{figure}[!p]
  \centering
  \includegraphics[width=\linewidth]{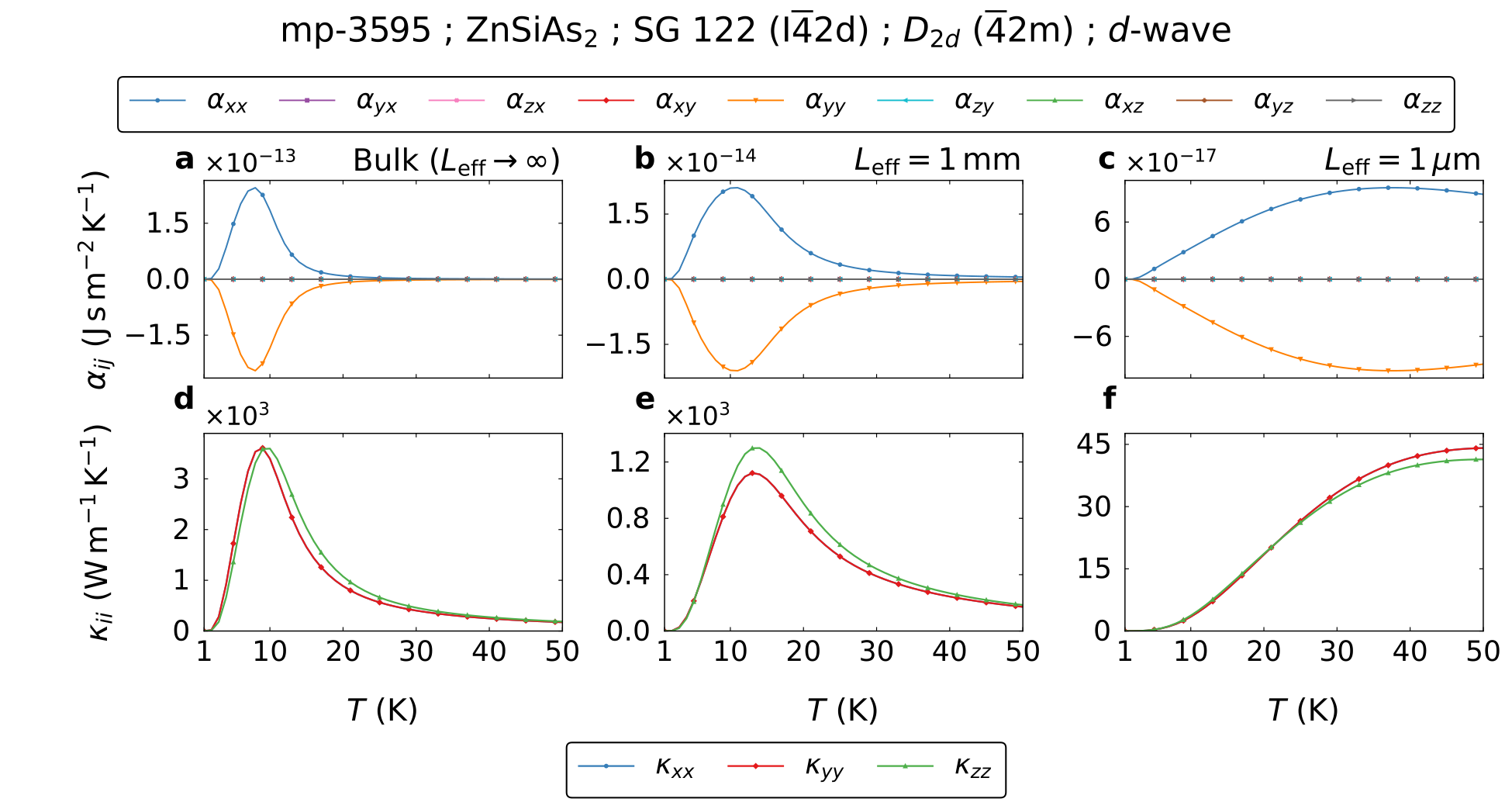}
  \caption{Temperature dependence of the phonon Edelstein susceptibility and lattice thermal conductivity of $\mathrm{ZnSiAs_{2}}$ (\texttt{mp-3595}) in SG 122 (see Table~\ref{tab:ideal-transport}). (a)--(c) Signed components of the phonon Edelstein tensor $\alpha_{ij}$ for bulk, $L_{\rm eff} = 1$\,mm, and $L_{\rm eff} = 1$\,$\mu$m, respectively. (d)--(f) Diagonal lattice thermal conductivity components $\kappa_{xx}$, $\kappa_{yy}$, and $\kappa_{zz}$ for the same sizes. Colors and markers distinguish the tensor components.}
  \label{fig:response-mp-3595}
  \end{figure}

\begin{figure}[!p]
  \centering
  \includegraphics[width=\linewidth]{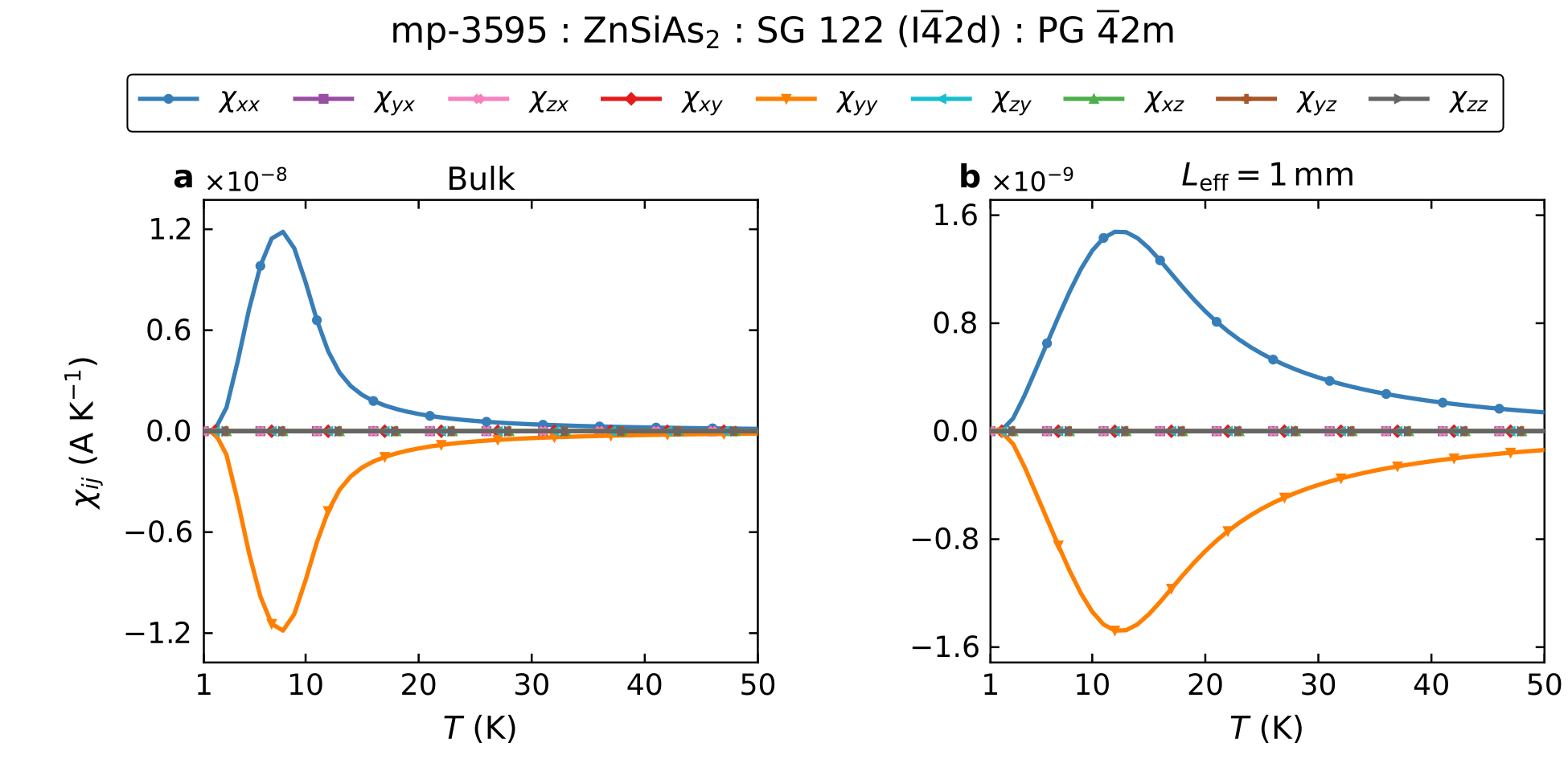}
  \caption{Temperature dependence of the phonon magnetic  susceptibility  of $\mathrm{ZnSiAs_{2}}$ (\texttt{mp-3595}) in SG 122 (see Table~\ref{tab:ideal-transport}). The left and right panels show the nine signed components of $\chi_{ij}$ for bulk and $L_{\rm eff} = 1$\,mm, respectively. Colors and markers distinguish the tensor components.}
  \label{fig:ideal-chi-mp-3595}
  \end{figure}

\begin{figure}[!p]
  \centering
  \includegraphics[width=\linewidth]{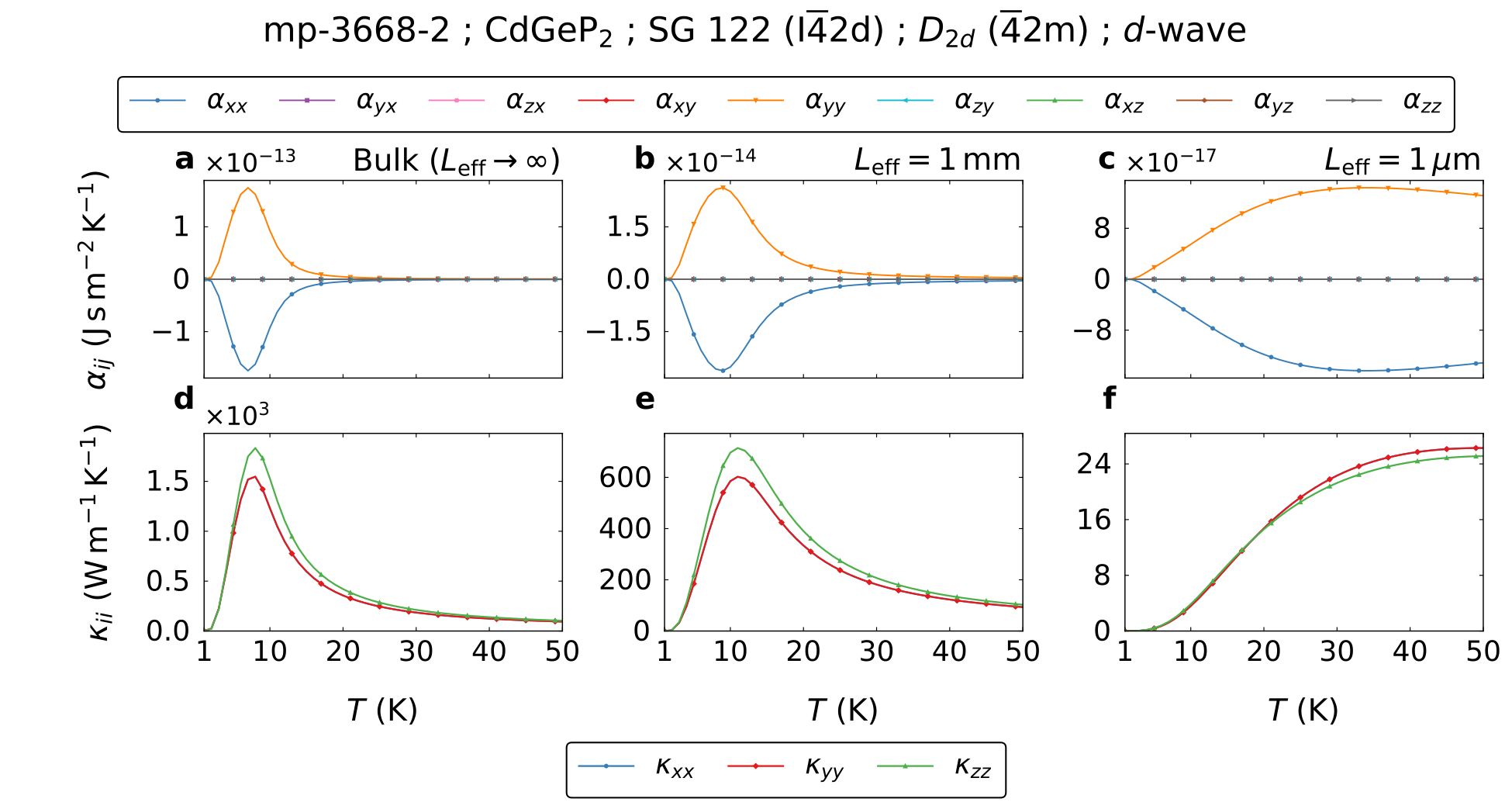}
  \caption{Temperature dependence of the phonon Edelstein susceptibility and lattice thermal conductivity of $\mathrm{CdGeP_{2}}$ (\texttt{mp-3668-2}) in SG 122 (see Table~\ref{tab:ideal-transport}). (a)--(c) Signed components of the phonon Edelstein tensor $\alpha_{ij}$ for bulk, $L_{\rm eff} = 1$\,mm, and $L_{\rm eff} = 1$\,$\mu$m, respectively. (d)--(f) Diagonal lattice thermal conductivity components $\kappa_{xx}$, $\kappa_{yy}$, and $\kappa_{zz}$ for the same sizes. Colors and markers distinguish the tensor components.}
  \label{fig:response-mp-3668-2}
  \end{figure}

\begin{figure}[!p]
  \centering
  \includegraphics[width=\linewidth]{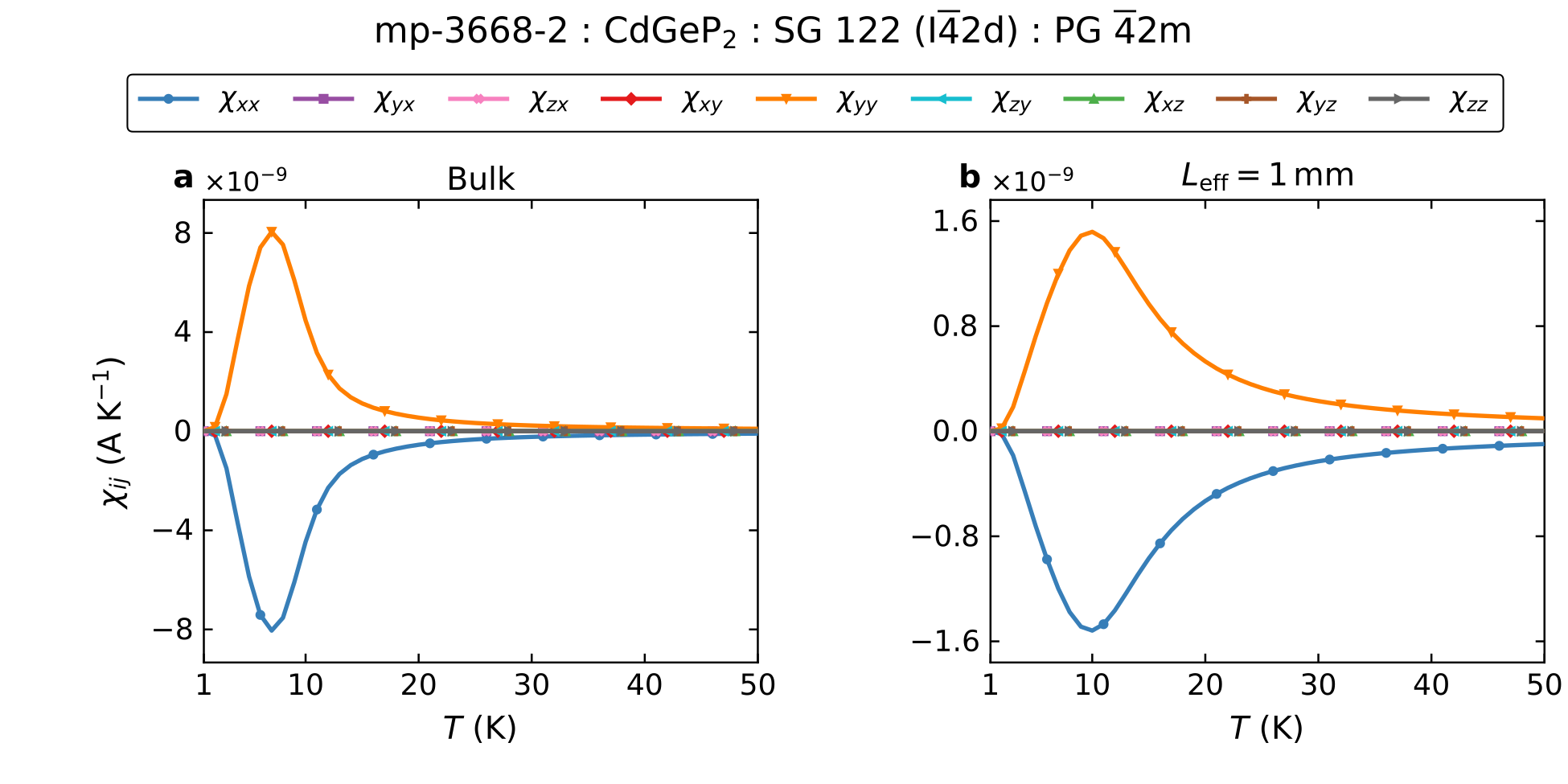}
  \caption{Temperature dependence of the phonon magnetic  susceptibility  of $\mathrm{CdGeP_{2}}$ (\texttt{mp-3668-2}) in SG 122 (see Table~\ref{tab:ideal-transport}). The left and right panels show the nine signed components of $\chi_{ij}$ for bulk and $L_{\rm eff} = 1$\,mm, respectively. Colors and markers distinguish the tensor components.}
  \label{fig:ideal-chi-mp-3668-2}
  \end{figure}

\begin{figure}[!p]
  \centering
  \includegraphics[width=\linewidth]{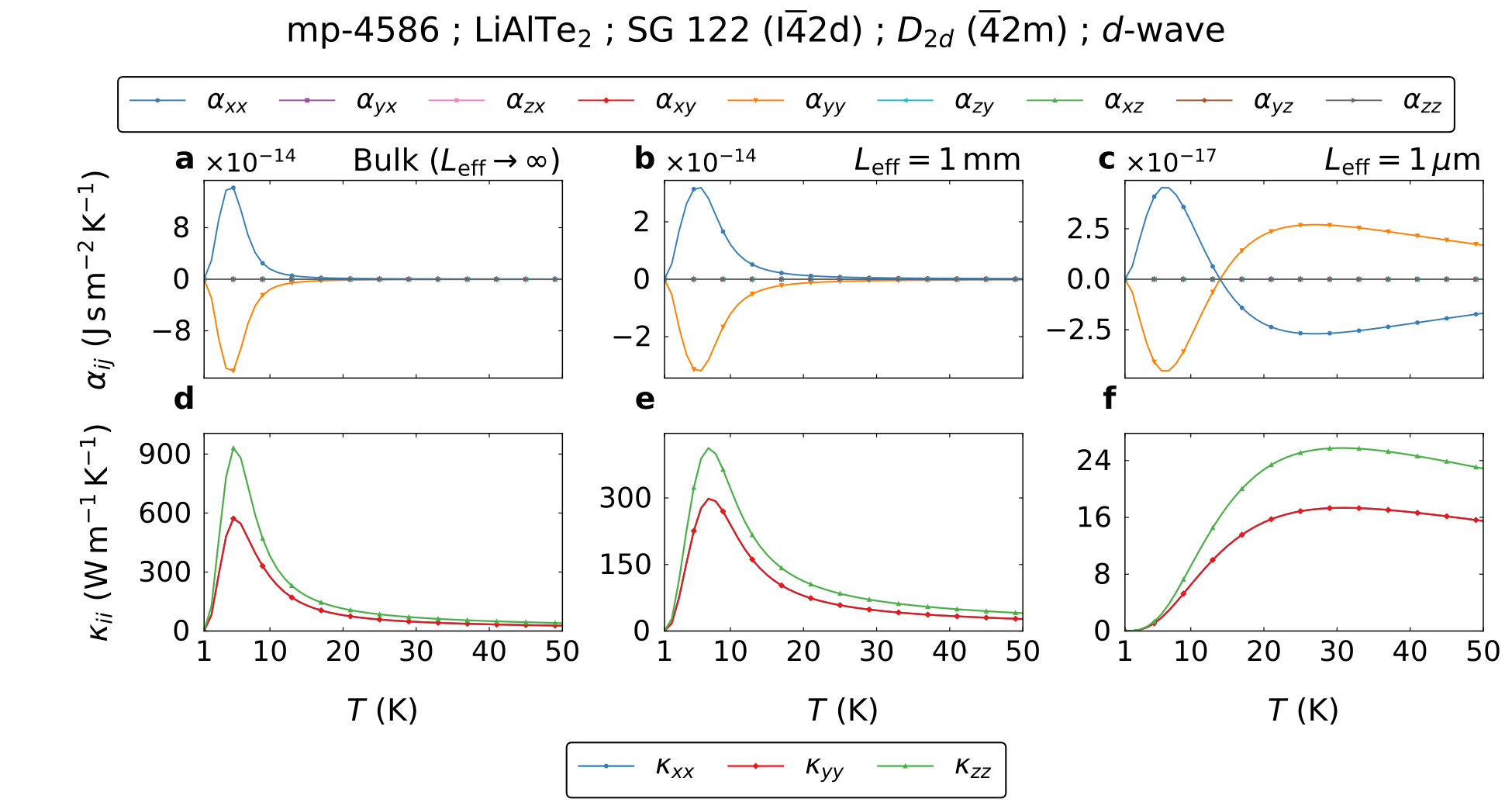}
  \caption{Temperature dependence of the phonon Edelstein susceptibility and lattice thermal conductivity of $\mathrm{LiAlTe_{2}}$ (\texttt{mp-4586}) in SG 122 (see Table~\ref{tab:ideal-transport}). (a)--(c) Signed components of the phonon Edelstein tensor $\alpha_{ij}$ for bulk, $L_{\rm eff} = 1$\,mm, and $L_{\rm eff} = 1$\,$\mu$m, respectively. (d)--(f) Diagonal lattice thermal conductivity components $\kappa_{xx}$, $\kappa_{yy}$, and $\kappa_{zz}$ for the same sizes. Colors and markers distinguish the tensor components.}
  \label{fig:response-mp-4586}
  \end{figure}

\begin{figure}[!p]
  \centering
  \includegraphics[width=\linewidth]{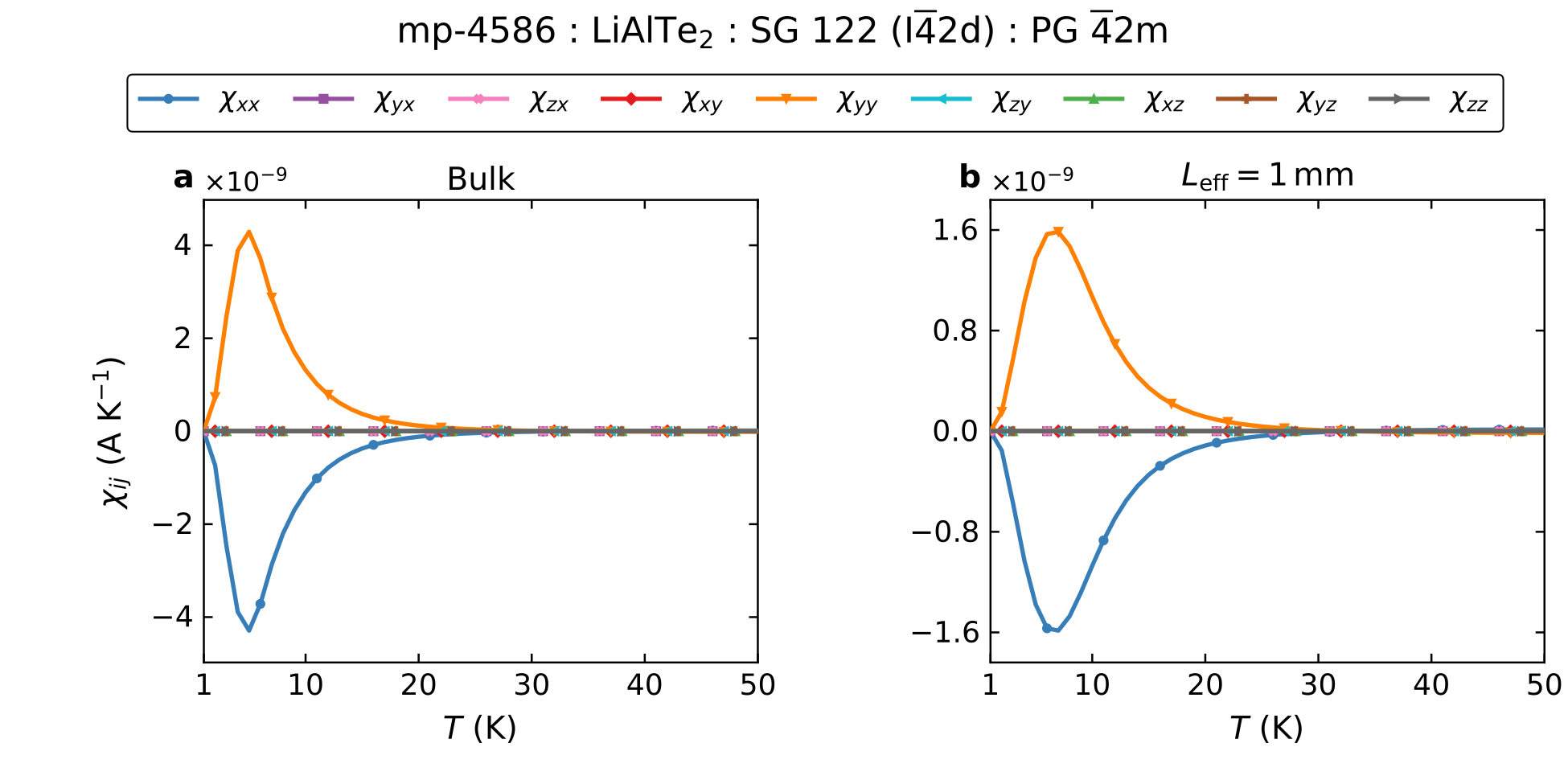}
  \caption{Temperature dependence of the phonon magnetic  susceptibility  of $\mathrm{LiAlTe_{2}}$ (\texttt{mp-4586}) in SG 122 (see Table~\ref{tab:ideal-transport}). The left and right panels show the nine signed components of $\chi_{ij}$ for bulk and $L_{\rm eff} = 1$\,mm, respectively. Colors and markers distinguish the tensor components.}
  \label{fig:ideal-chi-mp-4586}
  \end{figure}

\begin{figure}[!p]
  \centering
  \includegraphics[width=\linewidth]{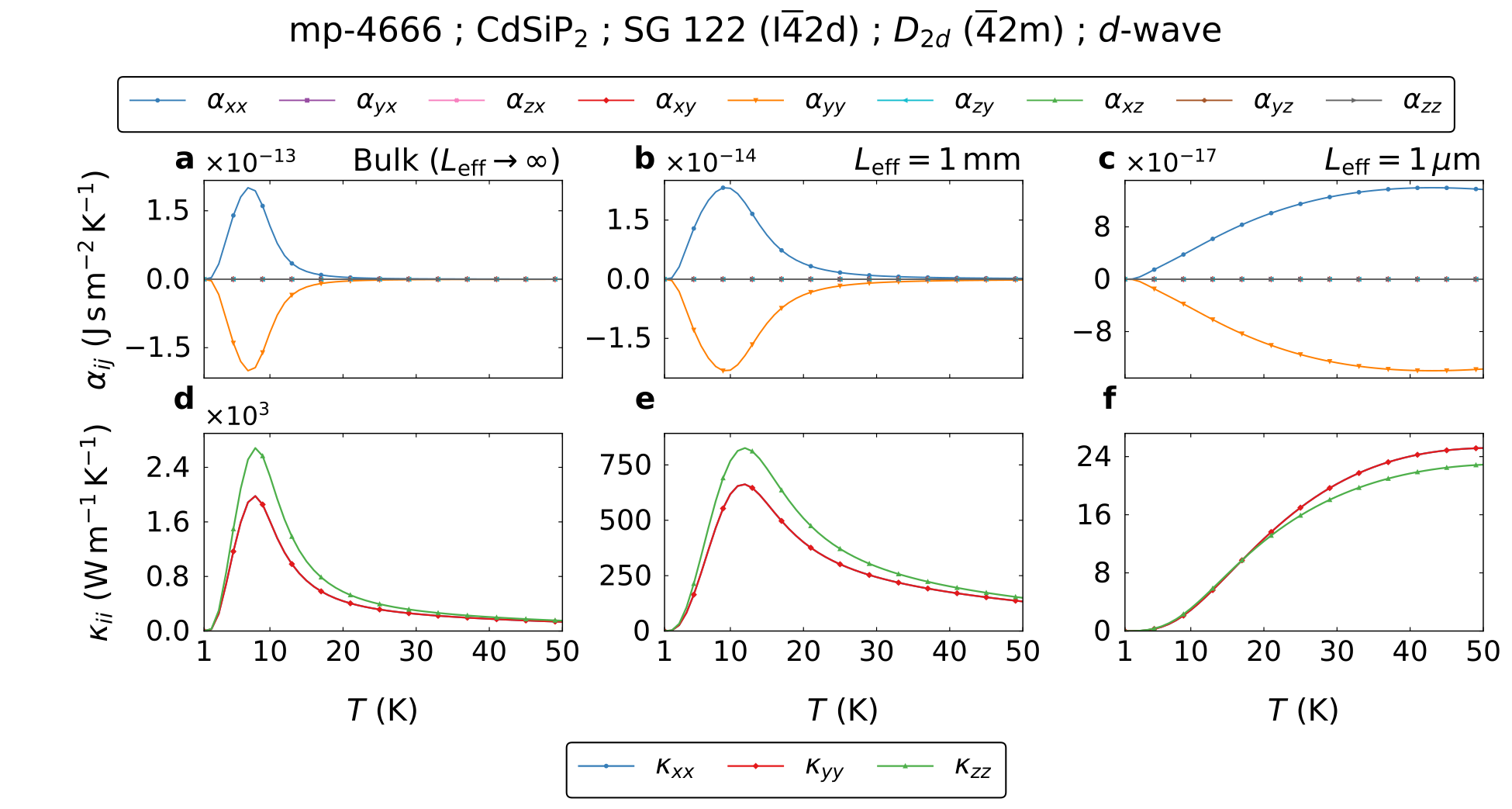}
  \caption{Temperature dependence of the phonon Edelstein susceptibility and lattice thermal conductivity of $\mathrm{CdSiP_{2}}$ (\texttt{mp-4666}) in SG 122 (see Table~\ref{tab:ideal-transport}). (a)--(c) Signed components of the phonon Edelstein tensor $\alpha_{ij}$ for bulk, $L_{\rm eff} = 1$\,mm, and $L_{\rm eff} = 1$\,$\mu$m, respectively. (d)--(f) Diagonal lattice thermal conductivity components $\kappa_{xx}$, $\kappa_{yy}$, and $\kappa_{zz}$ for the same sizes. Colors and markers distinguish the tensor components.}
  \label{fig:response-mp-4666}
  \end{figure}

\begin{figure}[!p]
  \centering
  \includegraphics[width=\linewidth]{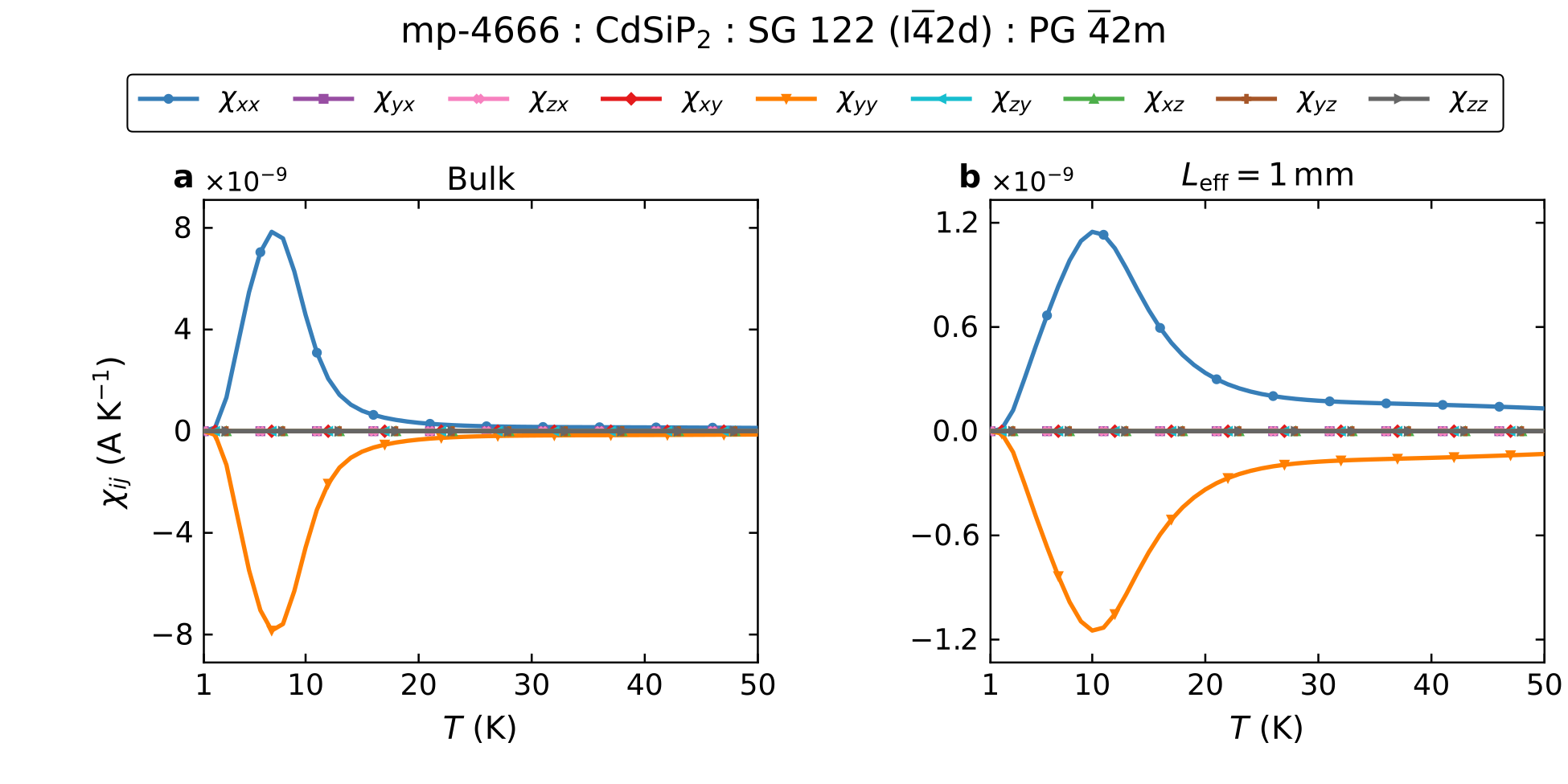}
  \caption{Temperature dependence of the phonon magnetic  susceptibility  of $\mathrm{CdSiP_{2}}$ (\texttt{mp-4666}) in SG 122 (see Table~\ref{tab:ideal-transport}). The left and right panels show the nine signed components of $\chi_{ij}$ for bulk and $L_{\rm eff} = 1$\,mm, respectively. Colors and markers distinguish the tensor components.}
  \label{fig:ideal-chi-mp-4666}
  \end{figure}

\begin{figure}[!p]
  \centering
  \includegraphics[width=\linewidth]{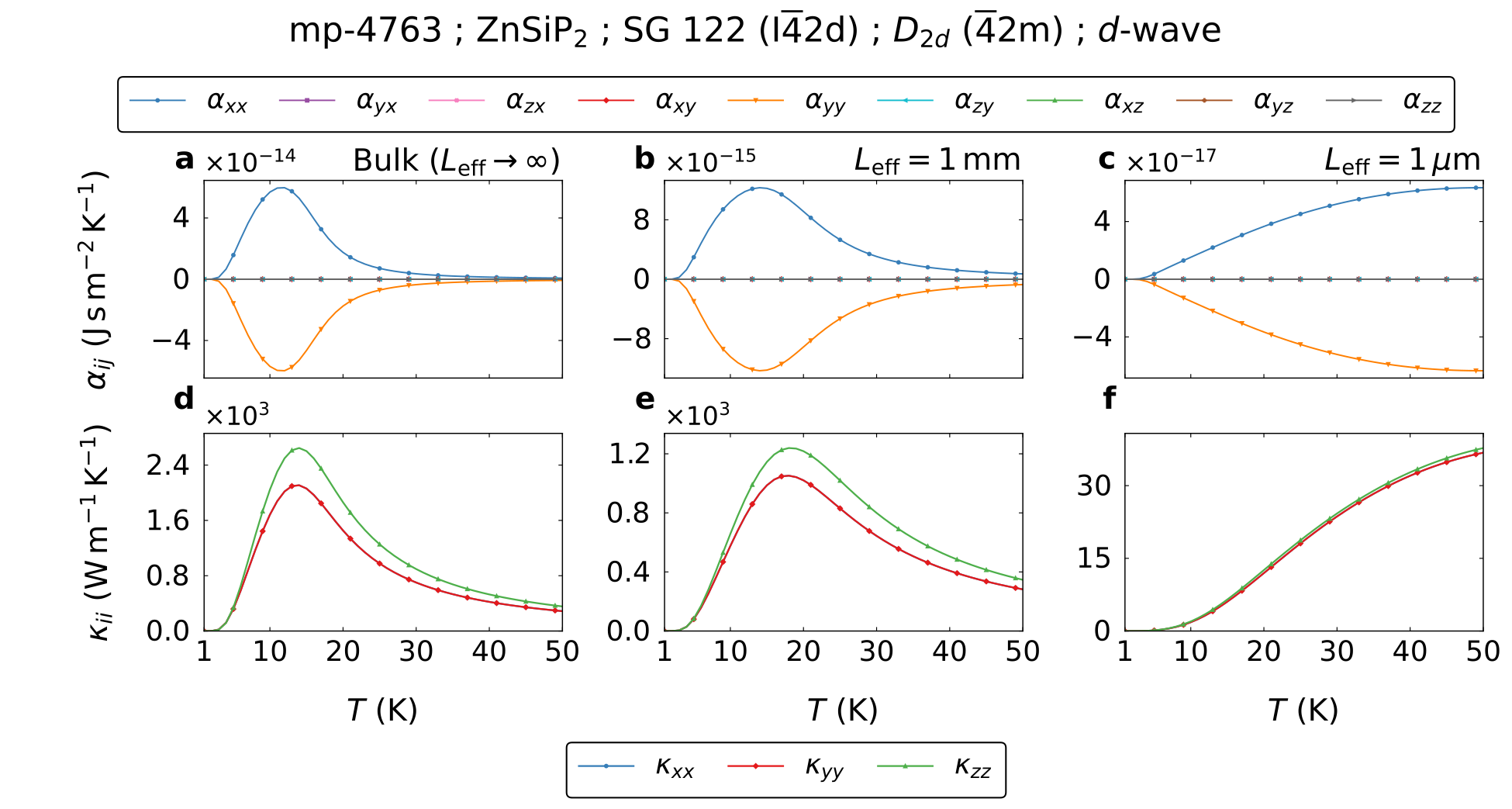}
  \caption{Temperature dependence of the phonon Edelstein susceptibility and lattice thermal conductivity of $\mathrm{ZnSiP_{2}}$ (\texttt{mp-4763}) in SG 122 (see Table~\ref{tab:ideal-transport}). (a)--(c) Signed components of the phonon Edelstein tensor $\alpha_{ij}$ for bulk, $L_{\rm eff} = 1$\,mm, and $L_{\rm eff} = 1$\,$\mu$m, respectively. (d)--(f) Diagonal lattice thermal conductivity components $\kappa_{xx}$, $\kappa_{yy}$, and $\kappa_{zz}$ for the same sizes. Colors and markers distinguish the tensor components.}
  \label{fig:response-mp-4763}
  \end{figure}

\begin{figure}[!p]
  \centering
  \includegraphics[width=\linewidth]{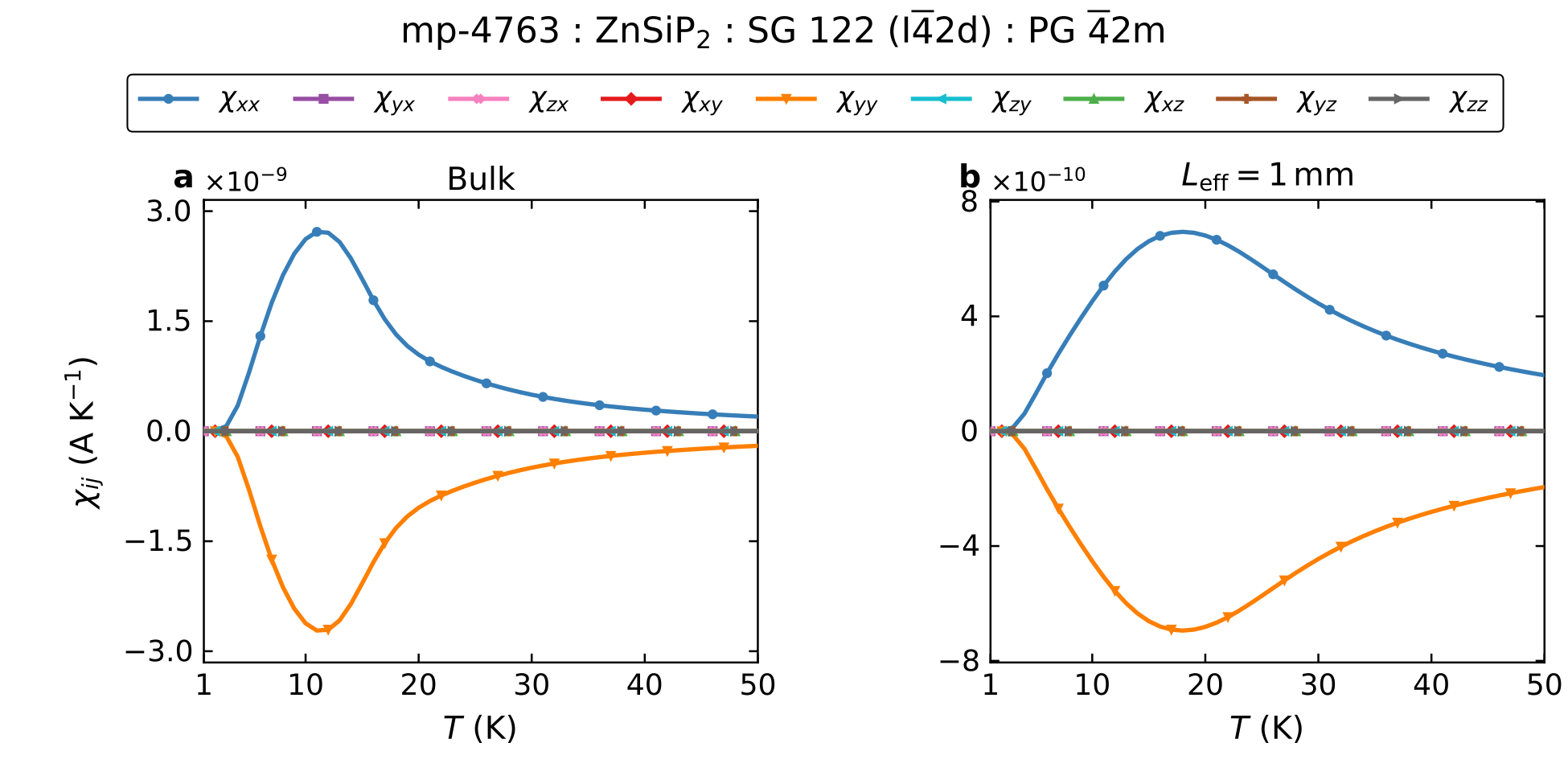}
  \caption{Temperature dependence of the phonon magnetic  susceptibility  of $\mathrm{ZnSiP_{2}}$ (\texttt{mp-4763}) in SG 122 (see Table~\ref{tab:ideal-transport}). The left and right panels show the nine signed components of $\chi_{ij}$ for bulk and $L_{\rm eff} = 1$\,mm, respectively. Colors and markers distinguish the tensor components.}
  \label{fig:ideal-chi-mp-4763}
  \end{figure}

\begin{figure}[!p]
  \centering
  \includegraphics[width=\linewidth]{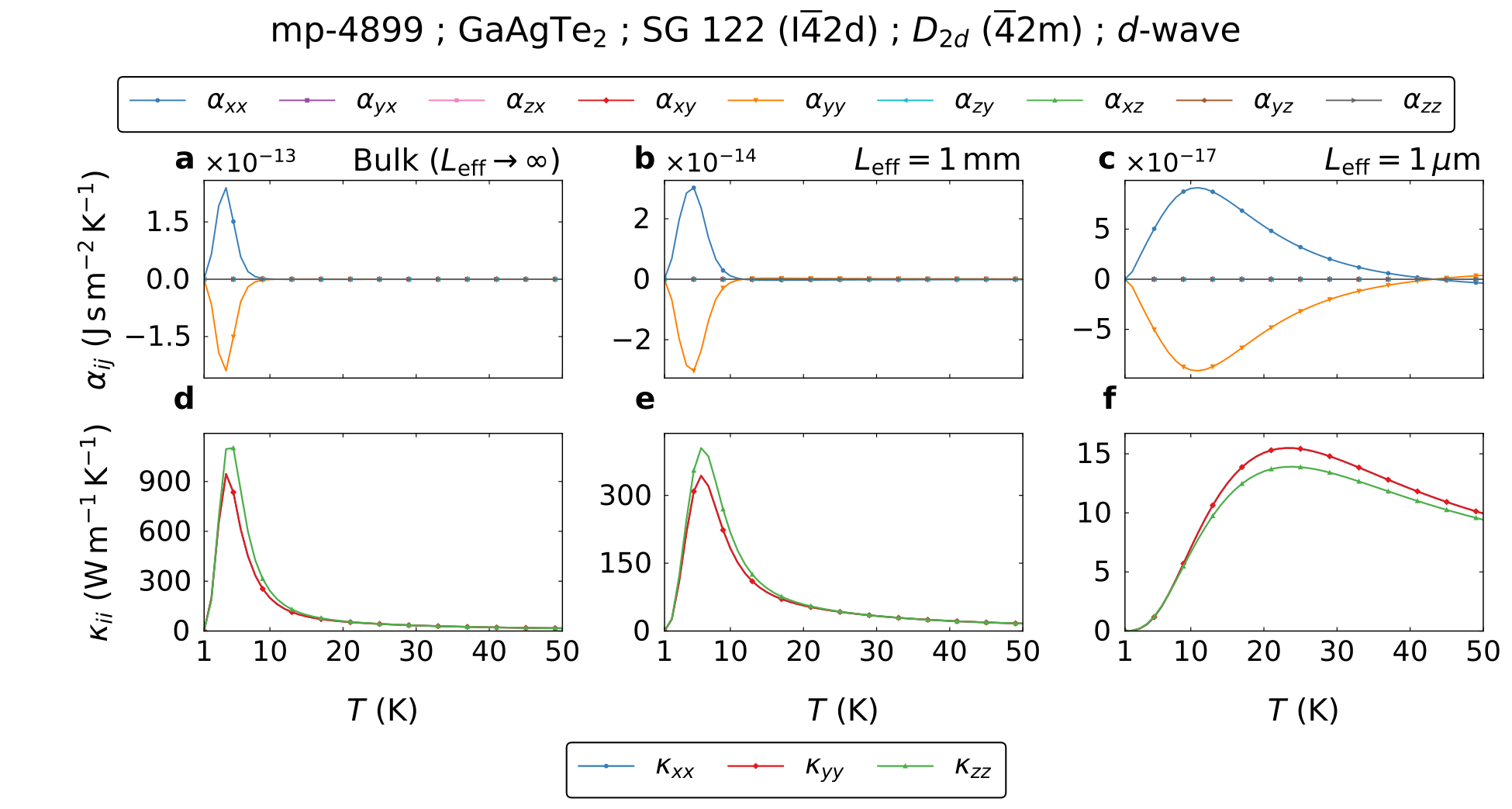}
  \caption{Temperature dependence of the phonon Edelstein susceptibility and lattice thermal conductivity of $\mathrm{GaAgTe_{2}}$ (\texttt{mp-4899}) in SG 122 (see Table~\ref{tab:ideal-transport}). (a)--(c) Signed components of the phonon Edelstein tensor $\alpha_{ij}$ for bulk, $L_{\rm eff} = 1$\,mm, and $L_{\rm eff} = 1$\,$\mu$m, respectively. (d)--(f) Diagonal lattice thermal conductivity components $\kappa_{xx}$, $\kappa_{yy}$, and $\kappa_{zz}$ for the same sizes. Colors and markers distinguish the tensor components.}
  \label{fig:response-mp-4899}
  \end{figure}

\begin{figure}[!p]
  \centering
  \includegraphics[width=\linewidth]{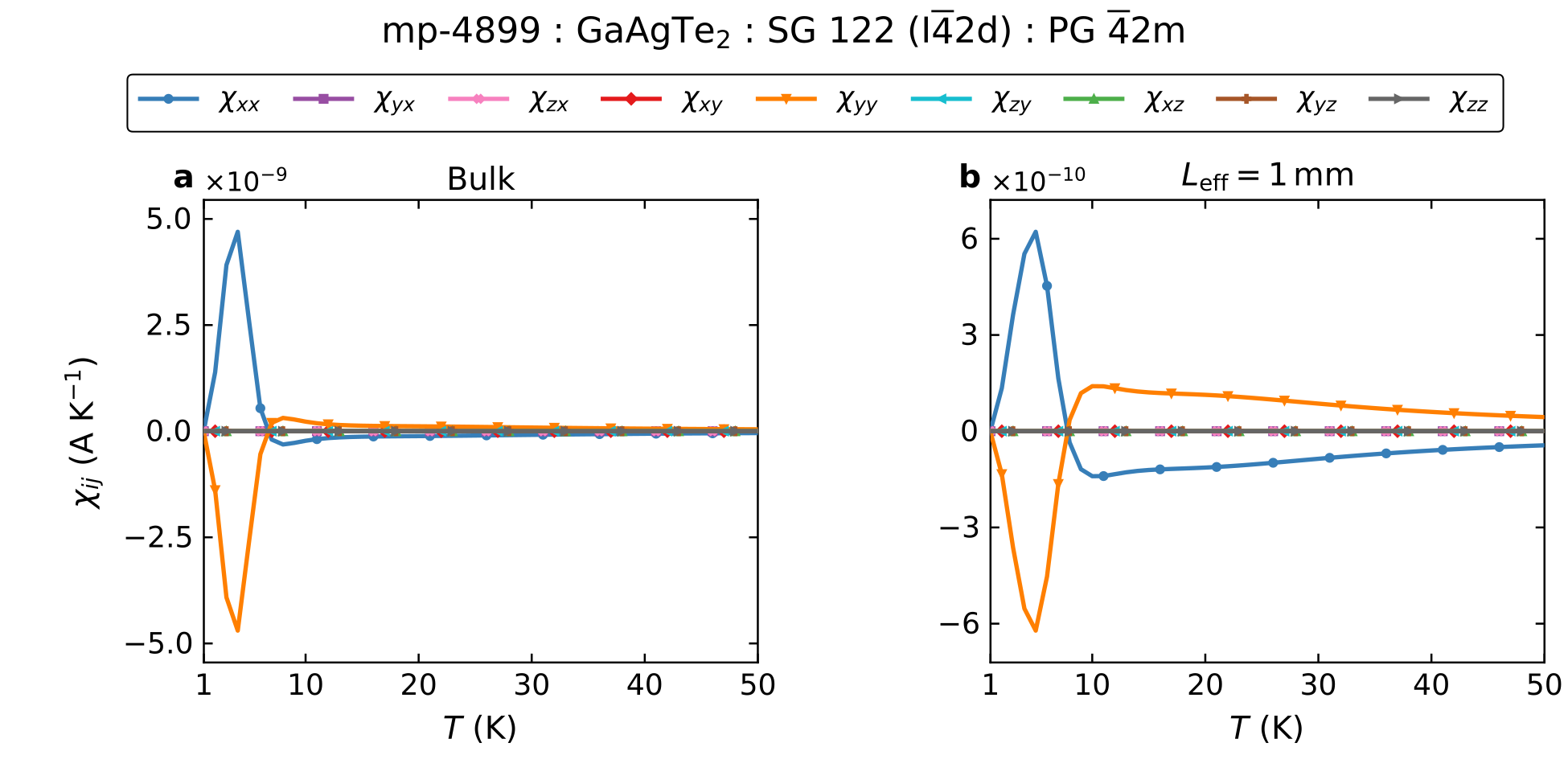}
  \caption{Temperature dependence of the phonon magnetic  susceptibility  of $\mathrm{GaAgTe_{2}}$ (\texttt{mp-4899}) in SG 122 (see Table~\ref{tab:ideal-transport}). The left and right panels show the nine signed components of $\chi_{ij}$ for bulk and $L_{\rm eff} = 1$\,mm, respectively. Colors and markers distinguish the tensor components.}
  \label{fig:ideal-chi-mp-4899}
  \end{figure}

\begin{figure}[!p]
  \centering
  \includegraphics[width=\linewidth]{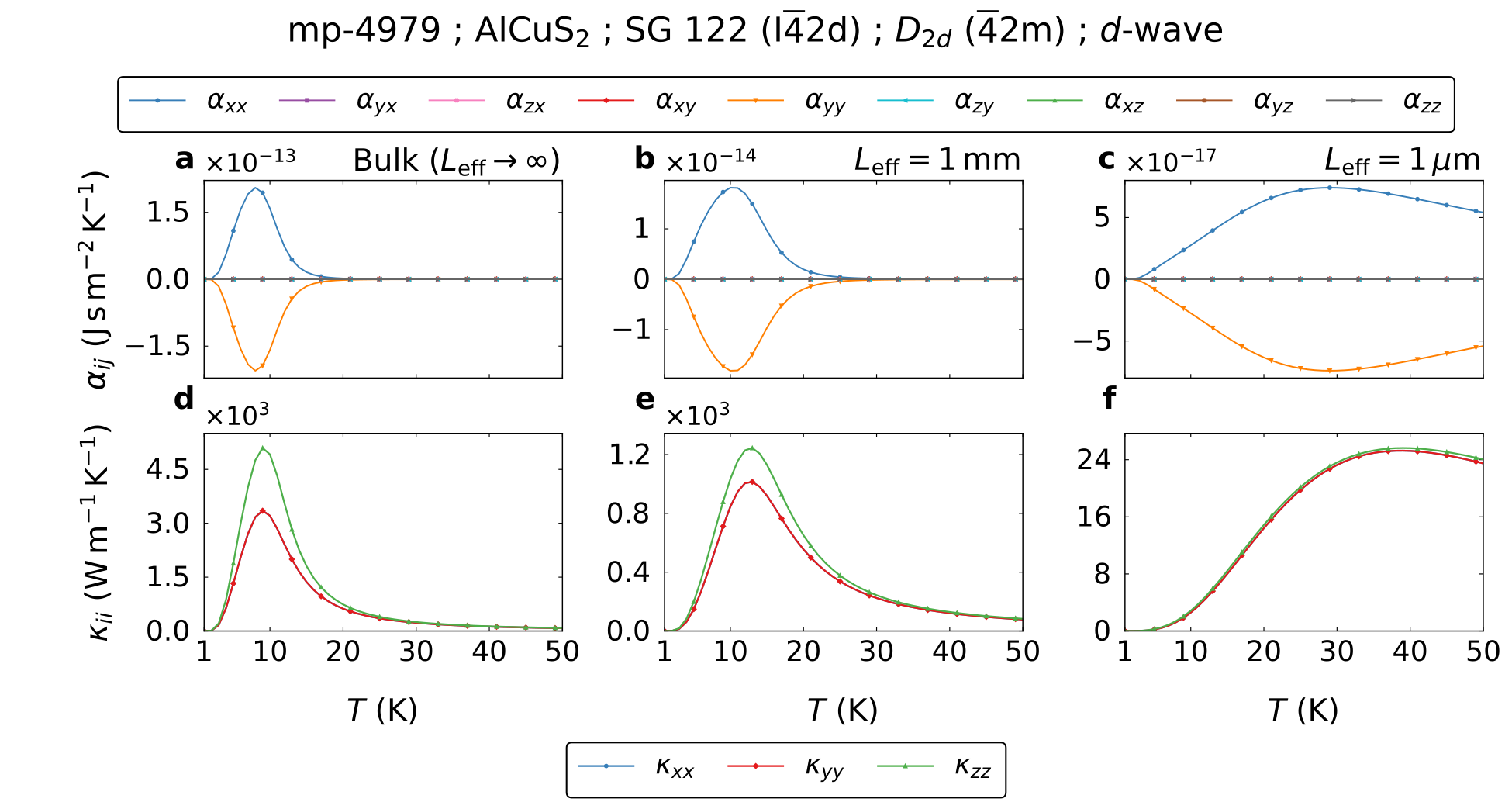}
  \caption{Temperature dependence of the phonon Edelstein susceptibility and lattice thermal conductivity of $\mathrm{AlCuS_{2}}$ (\texttt{mp-4979}) in SG 122 (see Table~\ref{tab:ideal-transport}). (a)--(c) Signed components of the phonon Edelstein tensor $\alpha_{ij}$ for bulk, $L_{\rm eff} = 1$\,mm, and $L_{\rm eff} = 1$\,$\mu$m, respectively. (d)--(f) Diagonal lattice thermal conductivity components $\kappa_{xx}$, $\kappa_{yy}$, and $\kappa_{zz}$ for the same sizes. Colors and markers distinguish the tensor components.}
  \label{fig:response-mp-4979}
  \end{figure}

\begin{figure}[!p]
  \centering
  \includegraphics[width=\linewidth]{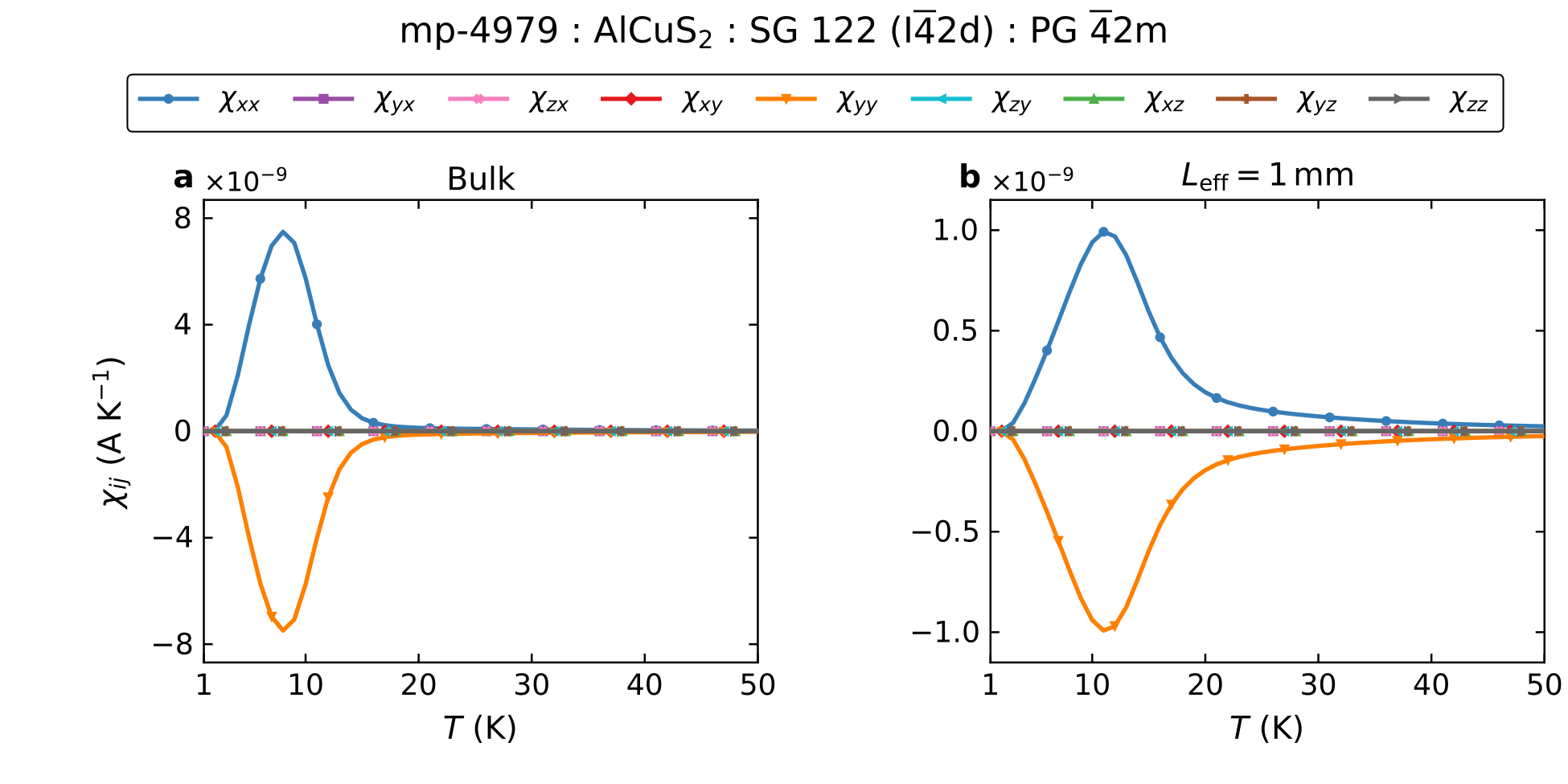}
  \caption{Temperature dependence of the phonon magnetic  susceptibility  of $\mathrm{AlCuS_{2}}$ (\texttt{mp-4979}) in SG 122 (see Table~\ref{tab:ideal-transport}). The left and right panels show the nine signed components of $\chi_{ij}$ for bulk and $L_{\rm eff} = 1$\,mm, respectively. Colors and markers distinguish the tensor components.}
  \label{fig:ideal-chi-mp-4979}
  \end{figure}

\begin{figure}[!p]
  \centering
  \includegraphics[width=\linewidth]{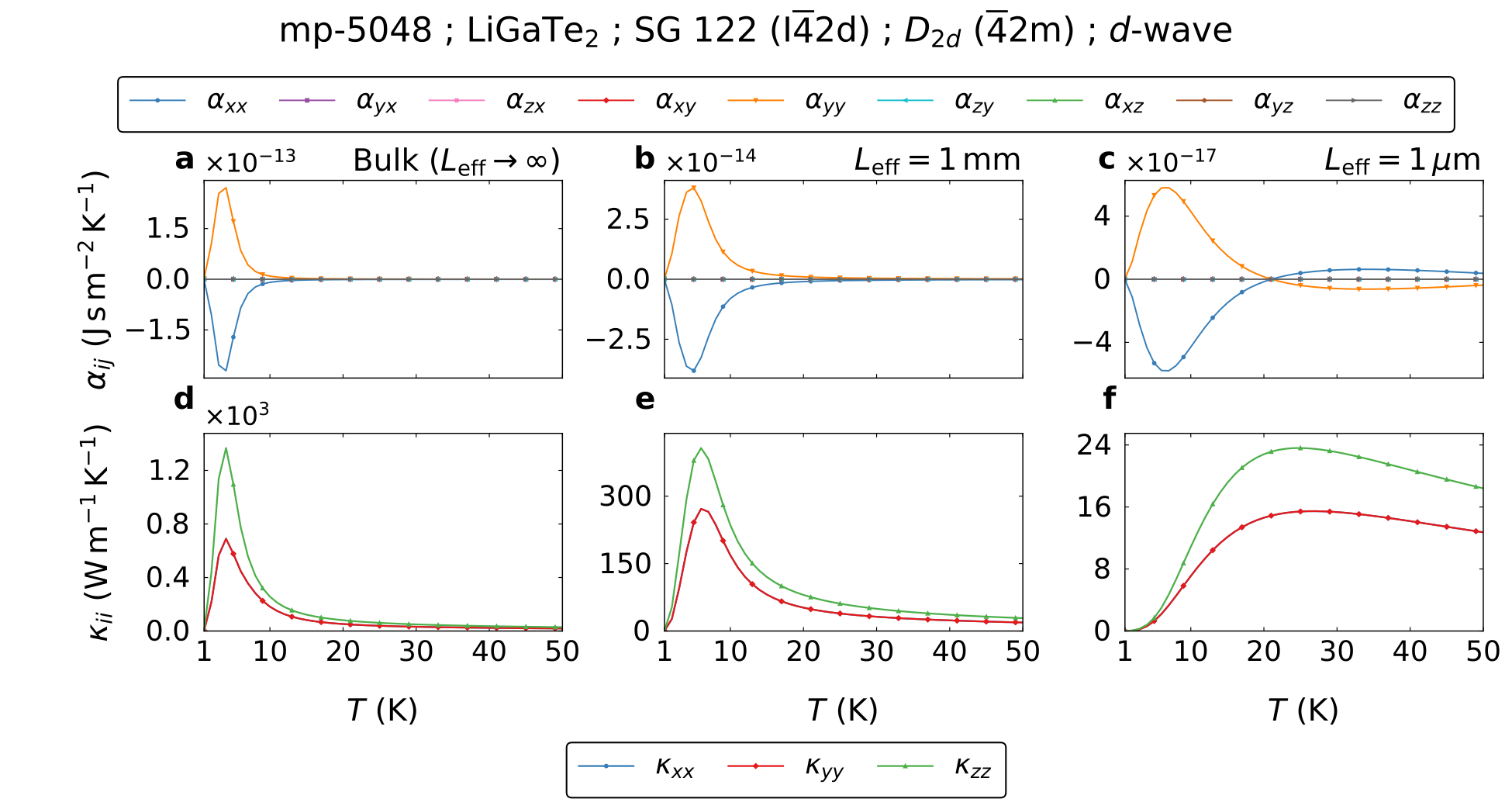}
  \caption{Temperature dependence of the phonon Edelstein susceptibility and lattice thermal conductivity of $\mathrm{LiGaTe_{2}}$ (\texttt{mp-5048}) in SG 122 (see Table~\ref{tab:ideal-transport}). (a)--(c) Signed components of the phonon Edelstein tensor $\alpha_{ij}$ for bulk, $L_{\rm eff} = 1$\,mm, and $L_{\rm eff} = 1$\,$\mu$m, respectively. (d)--(f) Diagonal lattice thermal conductivity components $\kappa_{xx}$, $\kappa_{yy}$, and $\kappa_{zz}$ for the same sizes. Colors and markers distinguish the tensor components.}
  \label{fig:response-mp-5048}
  \end{figure}

\begin{figure}[!p]
  \centering
  \includegraphics[width=\linewidth]{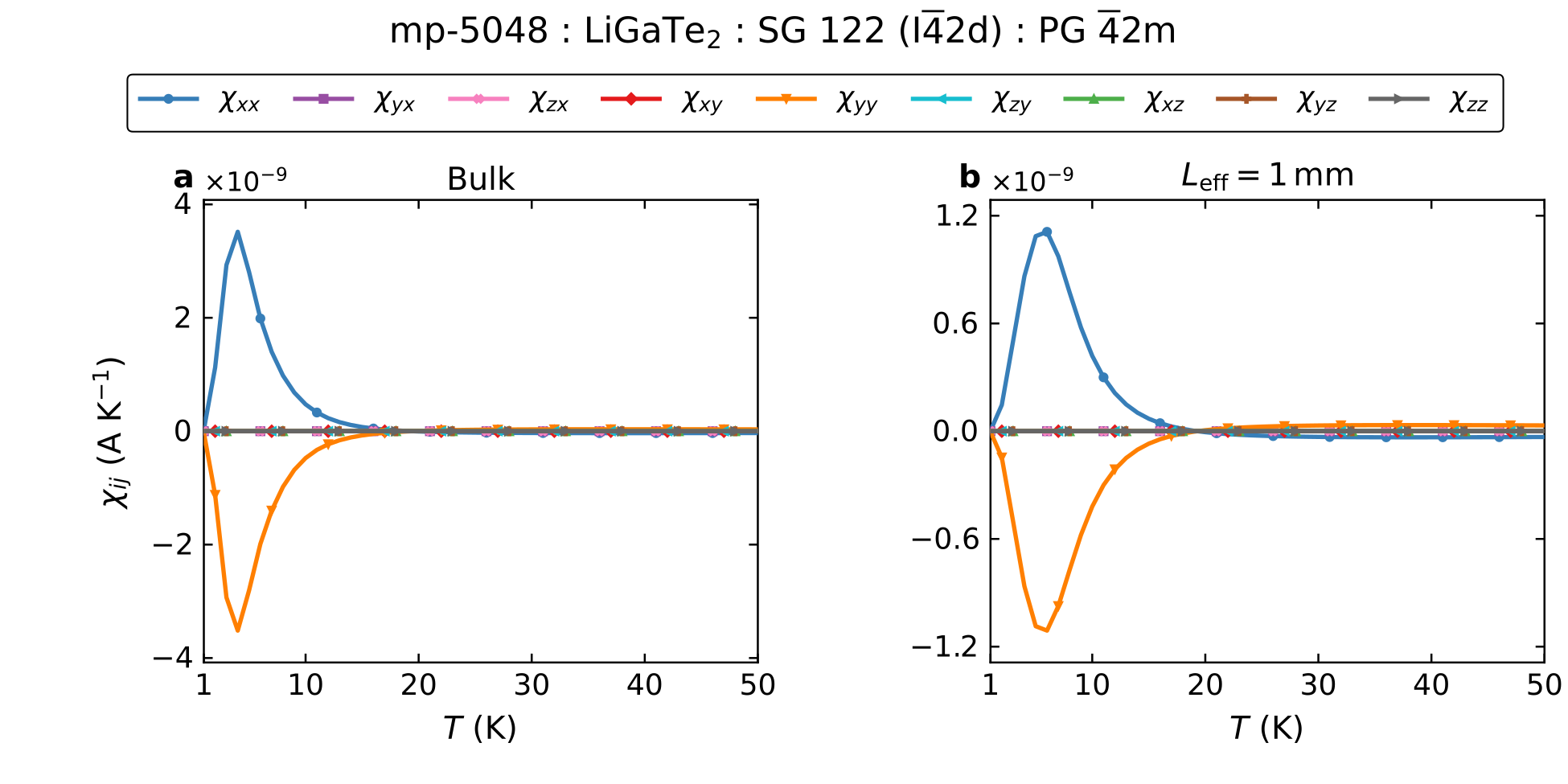}
  \caption{Temperature dependence of the phonon magnetic  susceptibility  of $\mathrm{LiGaTe_{2}}$ (\texttt{mp-5048}) in SG 122 (see Table~\ref{tab:ideal-transport}). The left and right panels show the nine signed components of $\chi_{ij}$ for bulk and $L_{\rm eff} = 1$\,mm, respectively. Colors and markers distinguish the tensor components.}
  \label{fig:ideal-chi-mp-5048}
  \end{figure}

\begin{figure}[!p]
  \centering
  \includegraphics[width=\linewidth]{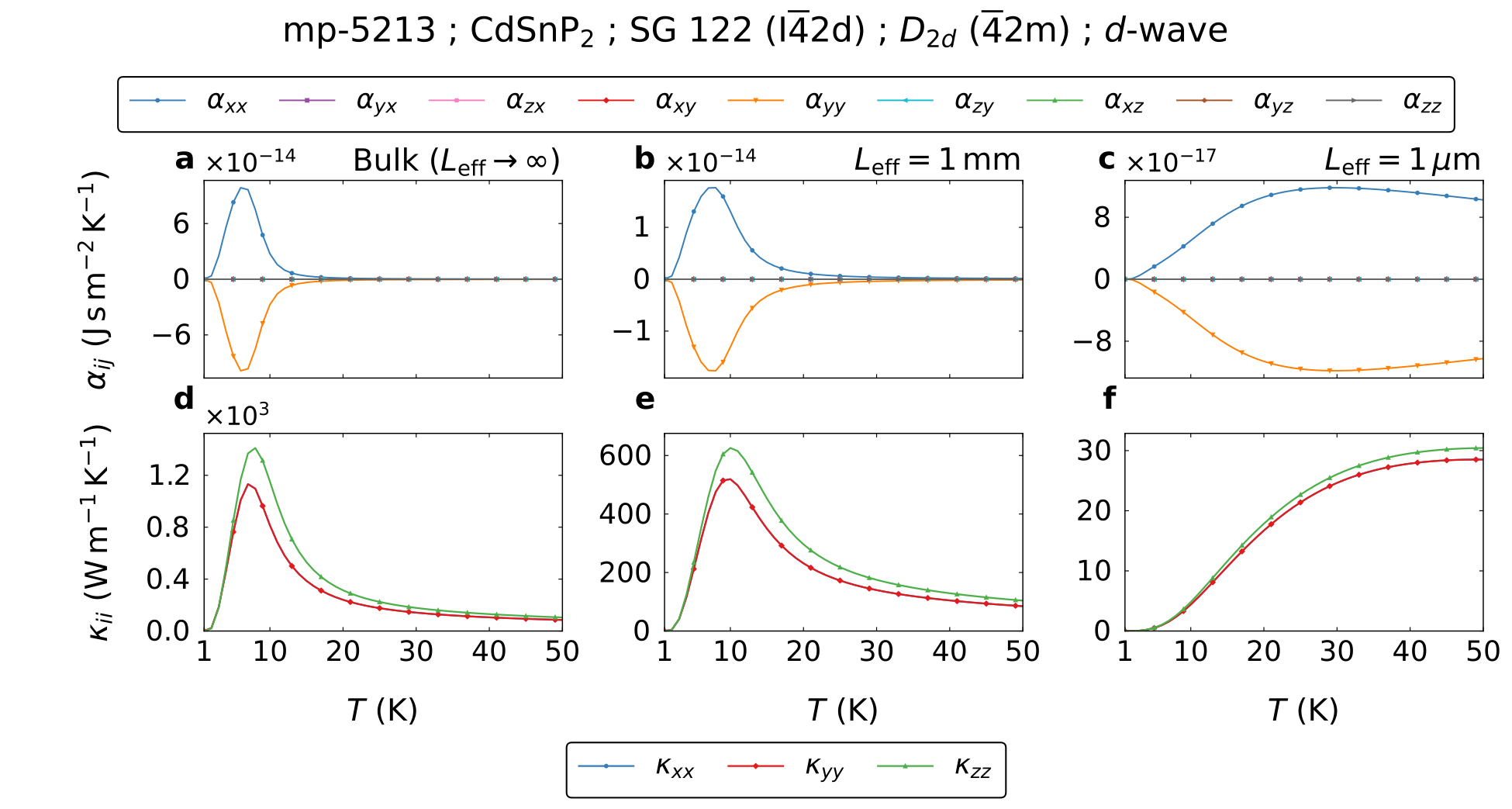}
  \caption{Temperature dependence of the phonon Edelstein susceptibility and lattice thermal conductivity of $\mathrm{CdSnP_{2}}$ (\texttt{mp-5213}) in SG 122 (see Table~\ref{tab:ideal-transport}). (a)--(c) Signed components of the phonon Edelstein tensor $\alpha_{ij}$ for bulk, $L_{\rm eff} = 1$\,mm, and $L_{\rm eff} = 1$\,$\mu$m, respectively. (d)--(f) Diagonal lattice thermal conductivity components $\kappa_{xx}$, $\kappa_{yy}$, and $\kappa_{zz}$ for the same sizes. Colors and markers distinguish the tensor components.}
  \label{fig:response-mp-5213}
  \end{figure}

\begin{figure}[!p]
  \centering
  \includegraphics[width=\linewidth]{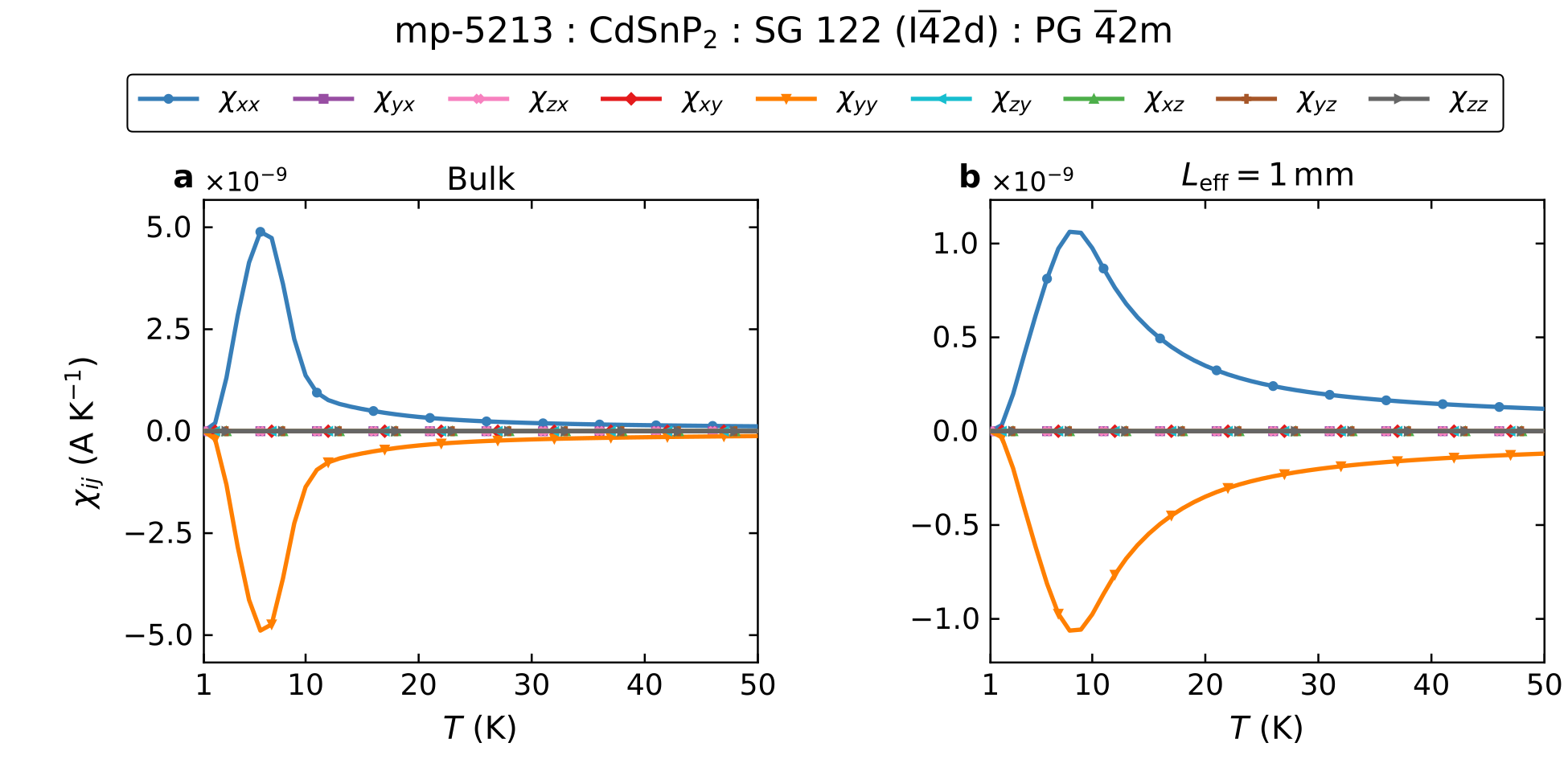}
  \caption{Temperature dependence of the phonon magnetic  susceptibility  of $\mathrm{CdSnP_{2}}$ (\texttt{mp-5213}) in SG 122 (see Table~\ref{tab:ideal-transport}). The left and right panels show the nine signed components of $\chi_{ij}$ for bulk and $L_{\rm eff} = 1$\,mm, respectively. Colors and markers distinguish the tensor components.}
  \label{fig:ideal-chi-mp-5213}
  \end{figure}

\begin{figure}[!p]
  \centering
  \includegraphics[width=\linewidth]{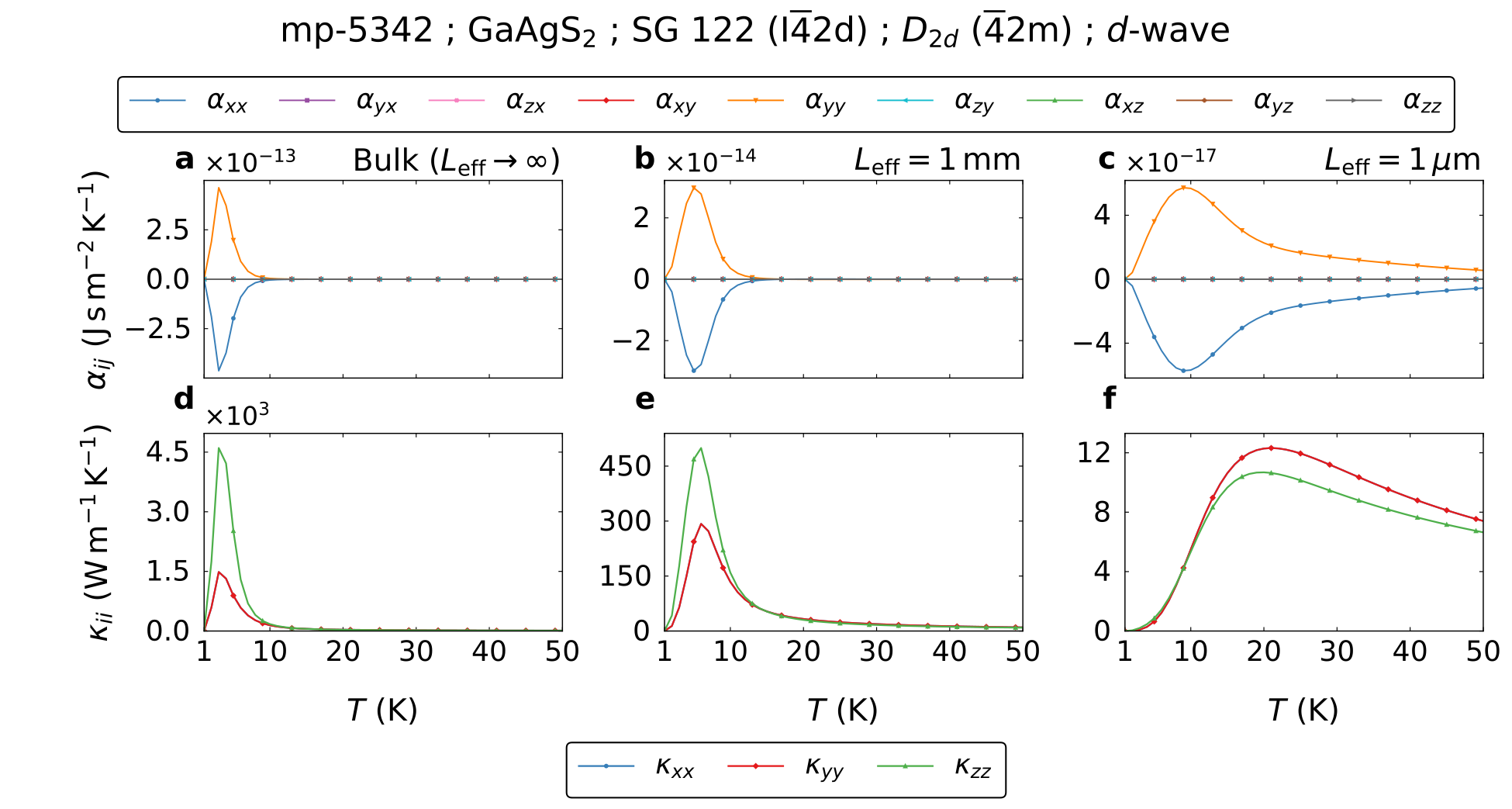}
  \caption{Temperature dependence of the phonon Edelstein susceptibility and lattice thermal conductivity of $\mathrm{GaAgS_{2}}$ (\texttt{mp-5342}) in SG 122 (see Table~\ref{tab:ideal-transport}). (a)--(c) Signed components of the phonon Edelstein tensor $\alpha_{ij}$ for bulk, $L_{\rm eff} = 1$\,mm, and $L_{\rm eff} = 1$\,$\mu$m, respectively. (d)--(f) Diagonal lattice thermal conductivity components $\kappa_{xx}$, $\kappa_{yy}$, and $\kappa_{zz}$ for the same sizes. Colors and markers distinguish the tensor components.}
  \label{fig:response-mp-5342}
  \end{figure}

\begin{figure}[!p]
  \centering
  \includegraphics[width=\linewidth]{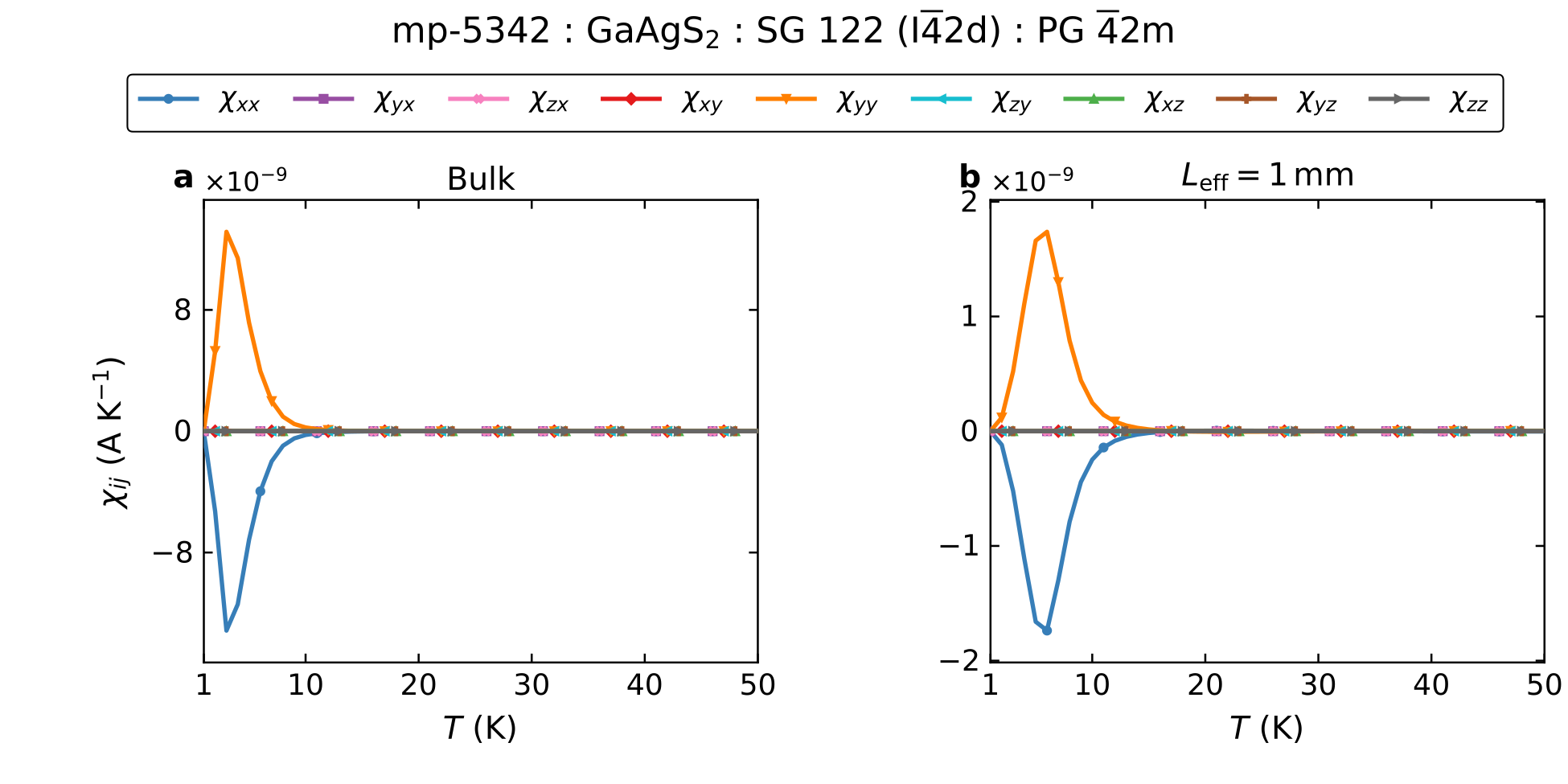}
  \caption{Temperature dependence of the phonon magnetic  susceptibility  of $\mathrm{GaAgS_{2}}$ (\texttt{mp-5342}) in SG 122 (see Table~\ref{tab:ideal-transport}). The left and right panels show the nine signed components of $\chi_{ij}$ for bulk and $L_{\rm eff} = 1$\,mm, respectively. Colors and markers distinguish the tensor components.}
  \label{fig:ideal-chi-mp-5342}
  \end{figure}

\begin{figure}[!p]
  \centering
  \includegraphics[width=\linewidth]{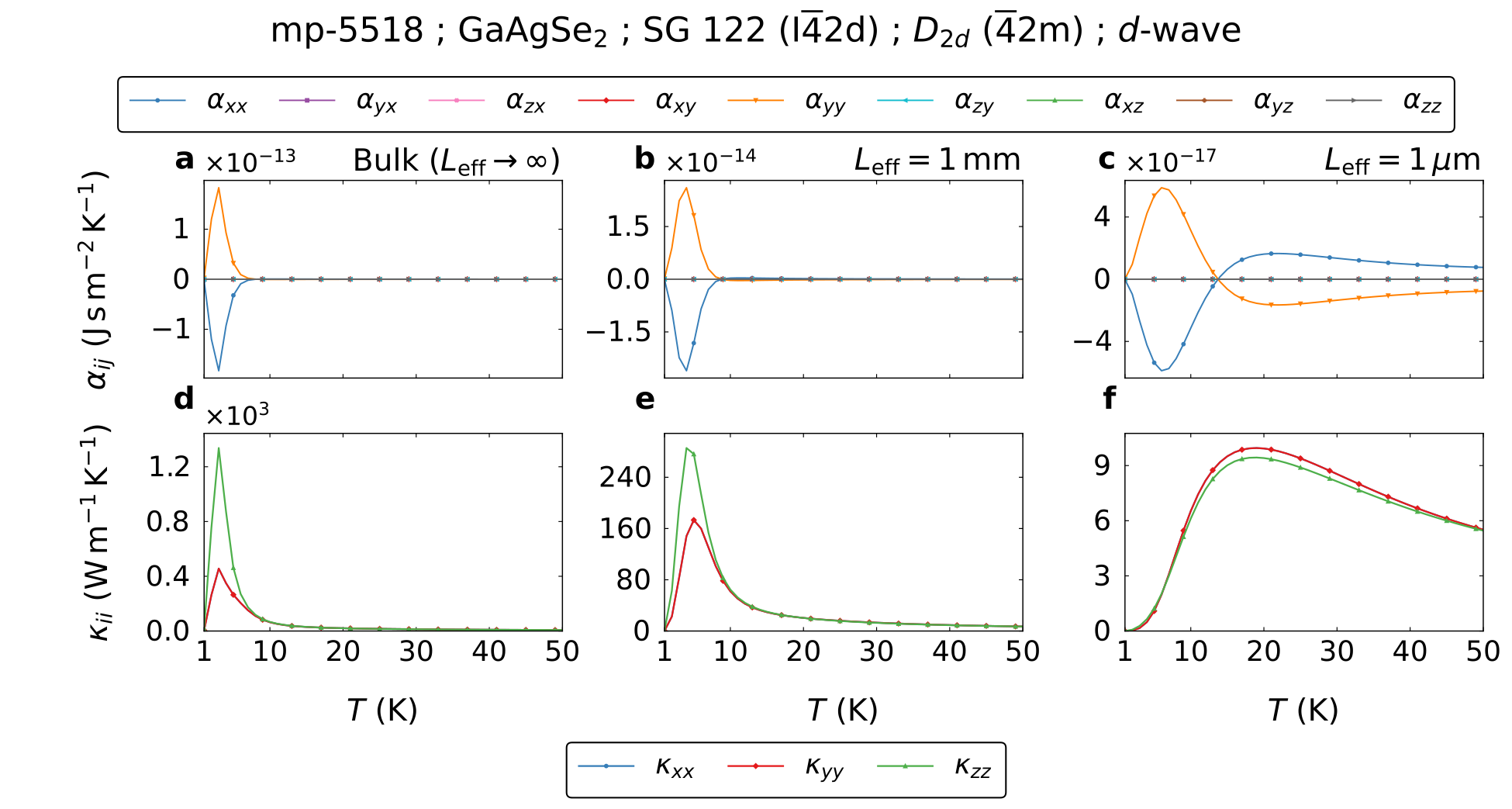}
  \caption{Temperature dependence of the phonon Edelstein susceptibility and lattice thermal conductivity of $\mathrm{GaAgSe_{2}}$ (\texttt{mp-5518}) in SG 122 (see Table~\ref{tab:ideal-transport}). (a)--(c) Signed components of the phonon Edelstein tensor $\alpha_{ij}$ for bulk, $L_{\rm eff} = 1$\,mm, and $L_{\rm eff} = 1$\,$\mu$m, respectively. (d)--(f) Diagonal lattice thermal conductivity components $\kappa_{xx}$, $\kappa_{yy}$, and $\kappa_{zz}$ for the same sizes. Colors and markers distinguish the tensor components.}
  \label{fig:response-mp-5518}
  \end{figure}

\begin{figure}[!p]
  \centering
  \includegraphics[width=\linewidth]{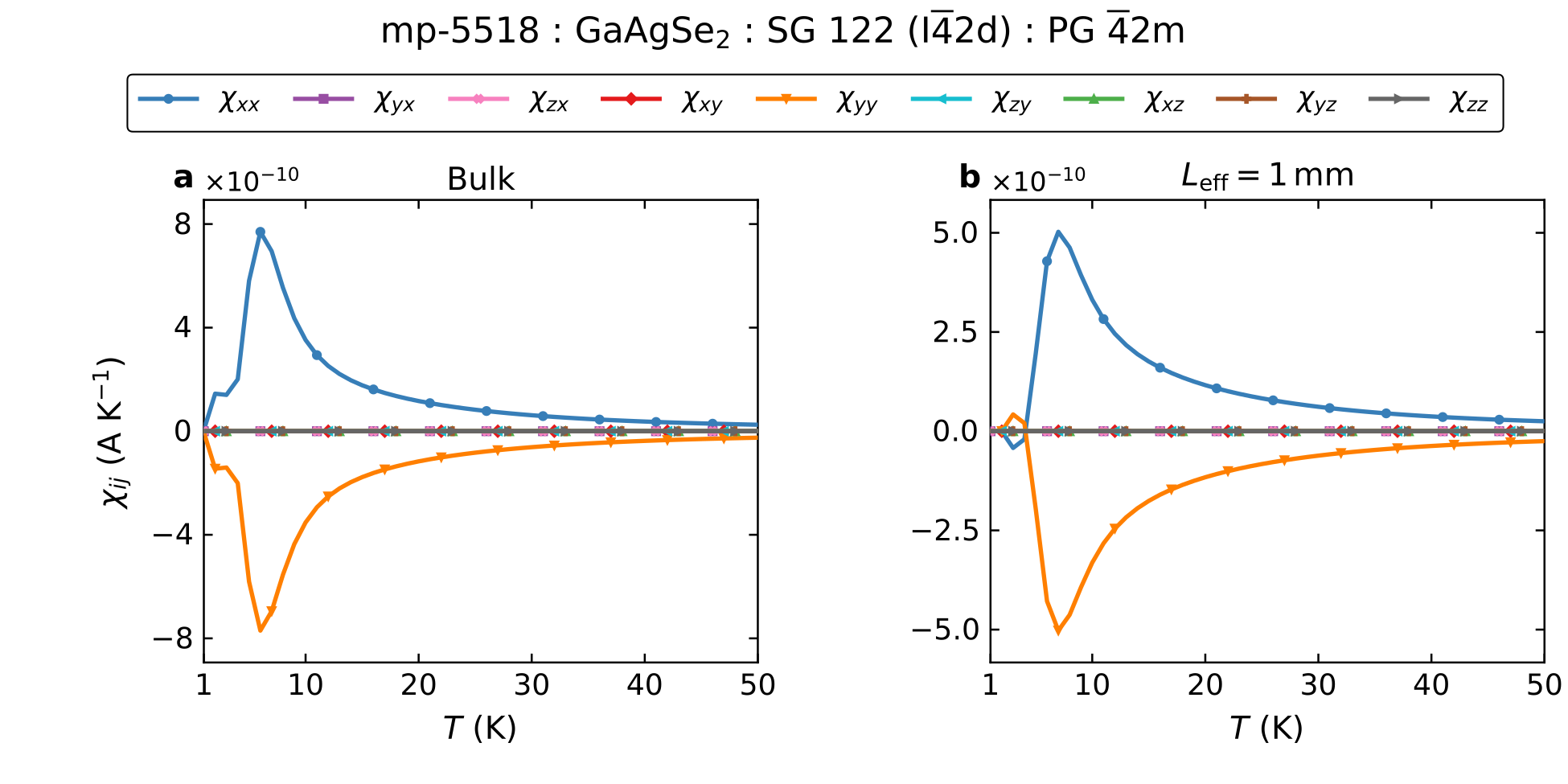}
  \caption{Temperature dependence of the phonon magnetic  susceptibility  of $\mathrm{GaAgSe_{2}}$ (\texttt{mp-5518}) in SG 122 (see Table~\ref{tab:ideal-transport}). The left and right panels show the nine signed components of $\chi_{ij}$ for bulk and $L_{\rm eff} = 1$\,mm, respectively. Colors and markers distinguish the tensor components.}
  \label{fig:ideal-chi-mp-5518}
  \end{figure}

\begin{figure}[!p]
  \centering
  \includegraphics[width=\linewidth]{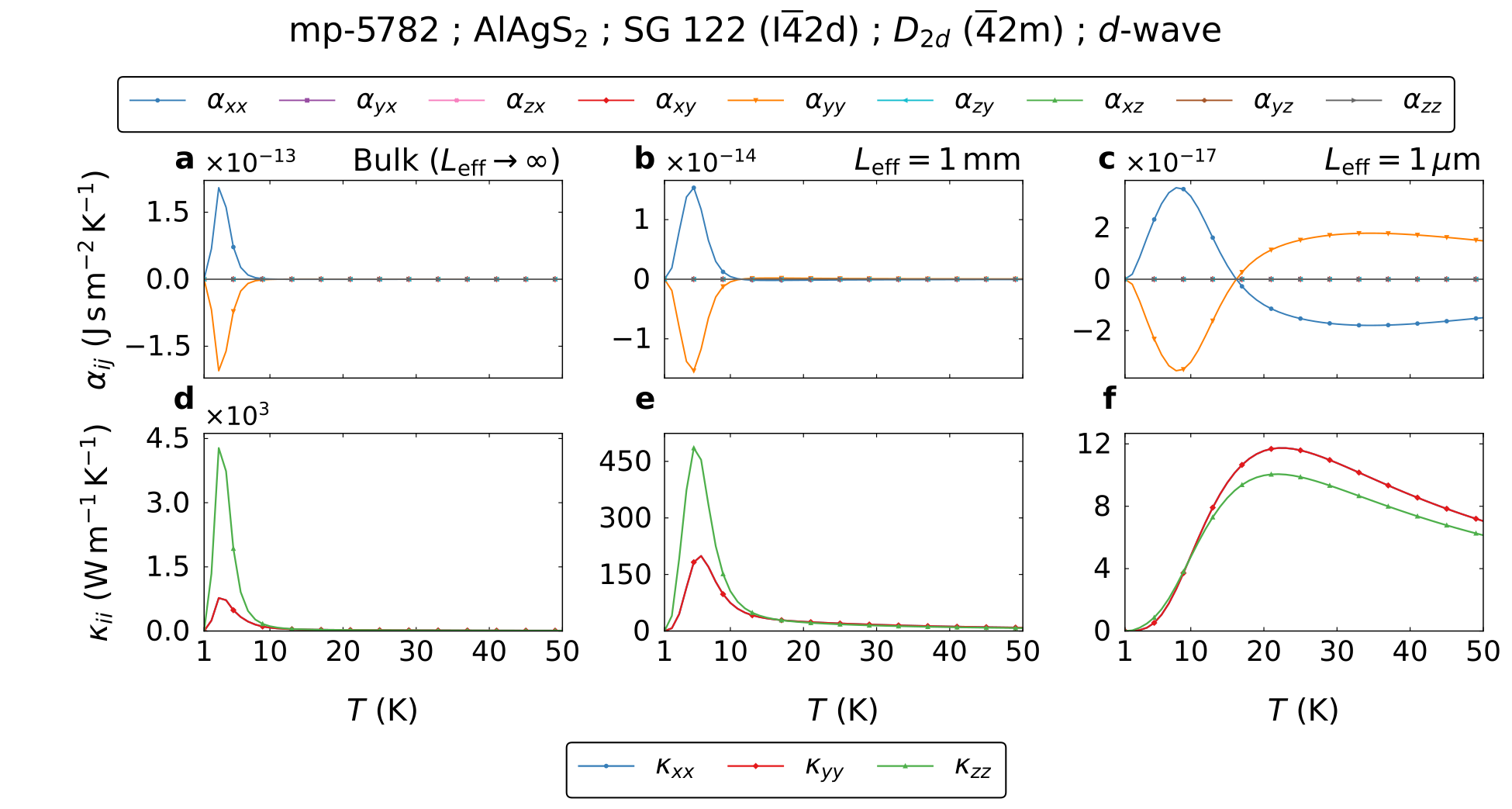}
  \caption{Temperature dependence of the phonon Edelstein susceptibility and lattice thermal conductivity of $\mathrm{AlAgS_{2}}$ (\texttt{mp-5782}) in SG 122 (see Table~\ref{tab:ideal-transport}). (a)--(c) Signed components of the phonon Edelstein tensor $\alpha_{ij}$ for bulk, $L_{\rm eff} = 1$\,mm, and $L_{\rm eff} = 1$\,$\mu$m, respectively. (d)--(f) Diagonal lattice thermal conductivity components $\kappa_{xx}$, $\kappa_{yy}$, and $\kappa_{zz}$ for the same sizes. Colors and markers distinguish the tensor components.}
  \label{fig:response-mp-5782}
  \end{figure}

\begin{figure}[!p]
  \centering
  \includegraphics[width=\linewidth]{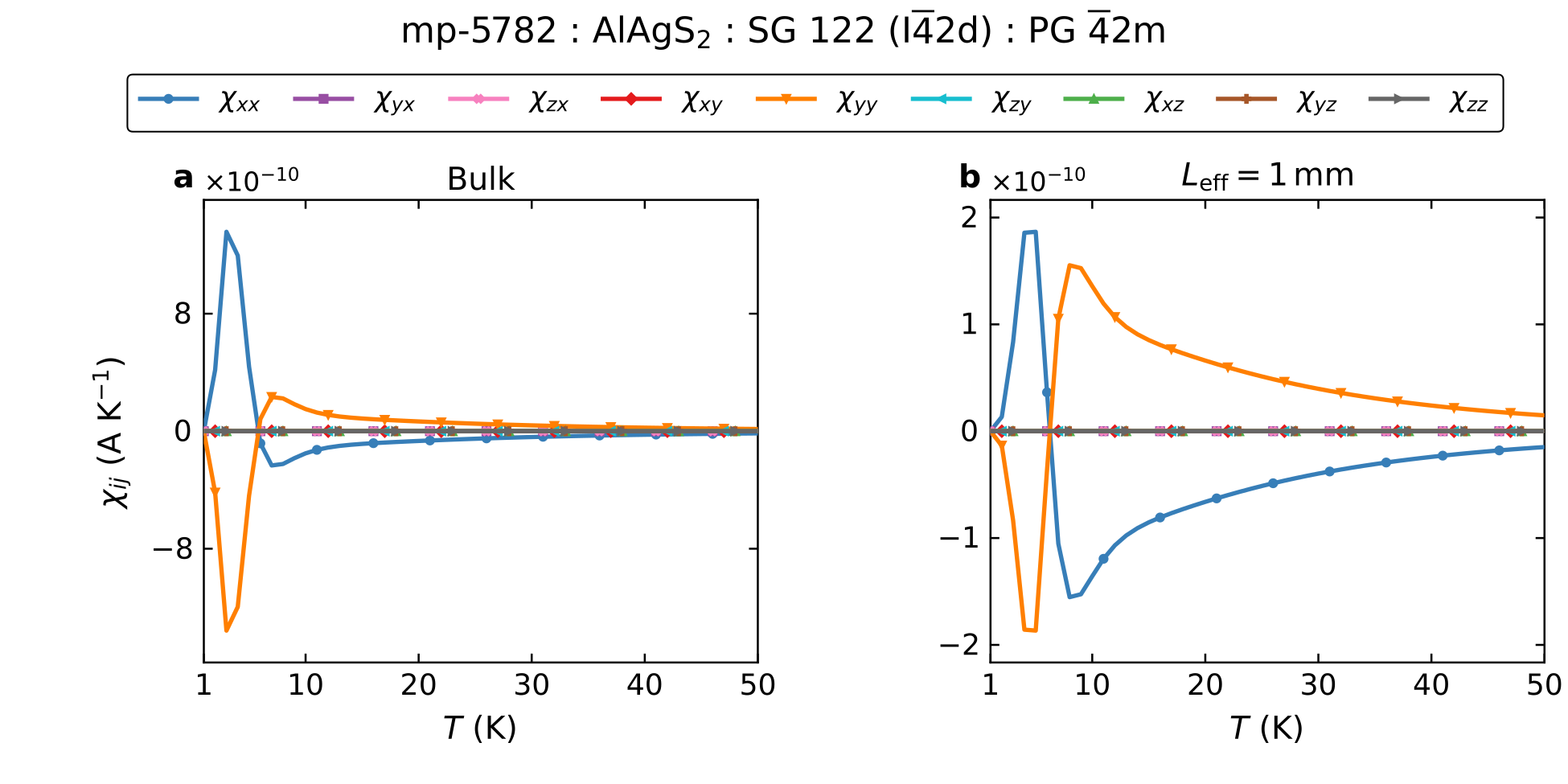}
  \caption{Temperature dependence of the phonon magnetic  susceptibility  of $\mathrm{AlAgS_{2}}$ (\texttt{mp-5782}) in SG 122 (see Table~\ref{tab:ideal-transport}). The left and right panels show the nine signed components of $\chi_{ij}$ for bulk and $L_{\rm eff} = 1$\,mm, respectively. Colors and markers distinguish the tensor components.}
  \label{fig:ideal-chi-mp-5782}
  \end{figure}

\begin{figure}[!p]
  \centering
  \includegraphics[width=\linewidth]{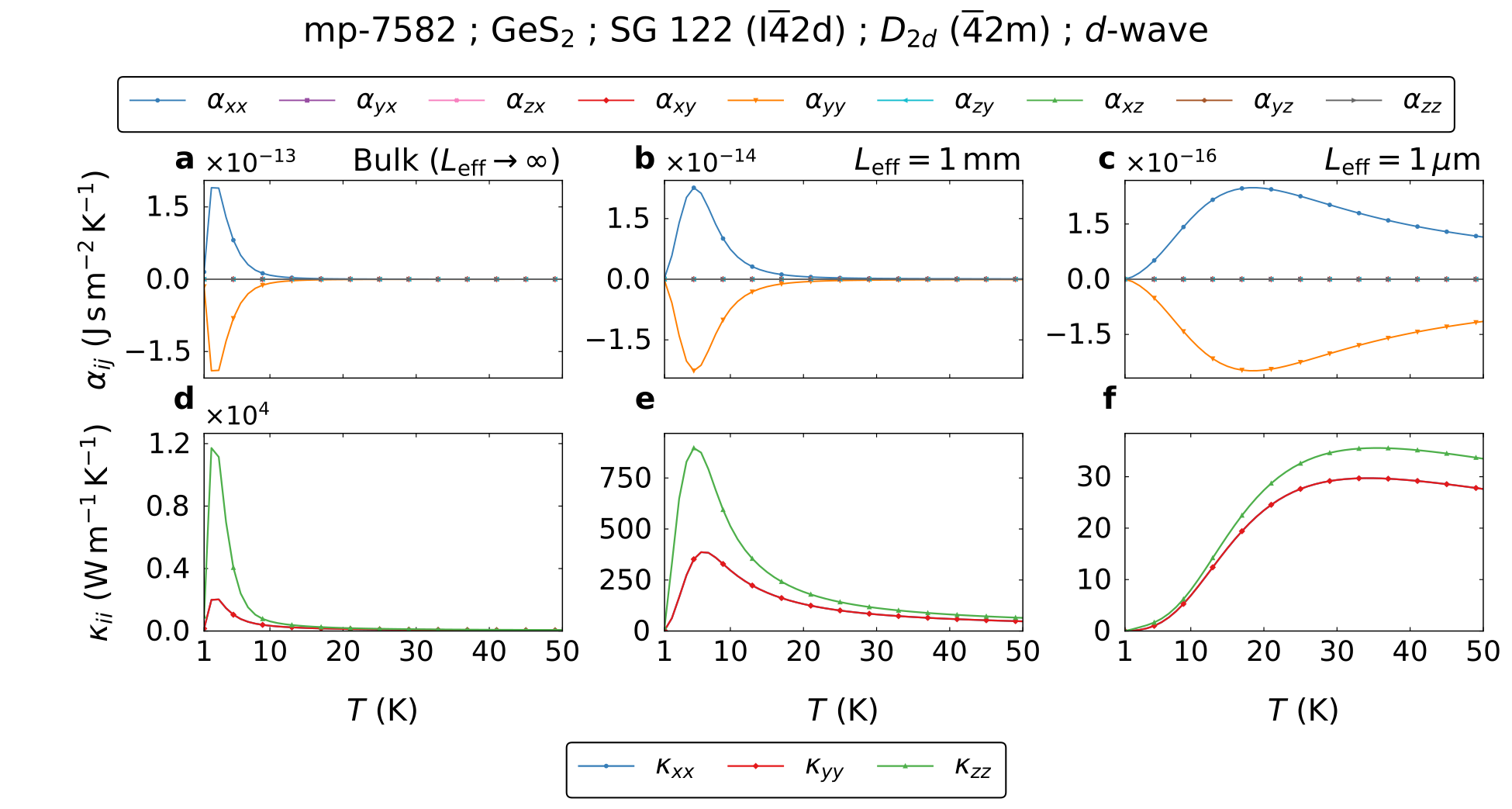}
  \caption{Temperature dependence of the phonon Edelstein susceptibility and lattice thermal conductivity of $\mathrm{GeS_{2}}$ (\texttt{mp-7582}) in SG 122 (see Table~\ref{tab:ideal-transport}). (a)--(c) Signed components of the phonon Edelstein tensor $\alpha_{ij}$ for bulk, $L_{\rm eff} = 1$\,mm, and $L_{\rm eff} = 1$\,$\mu$m, respectively. (d)--(f) Diagonal lattice thermal conductivity components $\kappa_{xx}$, $\kappa_{yy}$, and $\kappa_{zz}$ for the same sizes. Colors and markers distinguish the tensor components.}
  \label{fig:response-mp-7582}
  \end{figure}

\begin{figure}[!p]
  \centering
  \includegraphics[width=\linewidth]{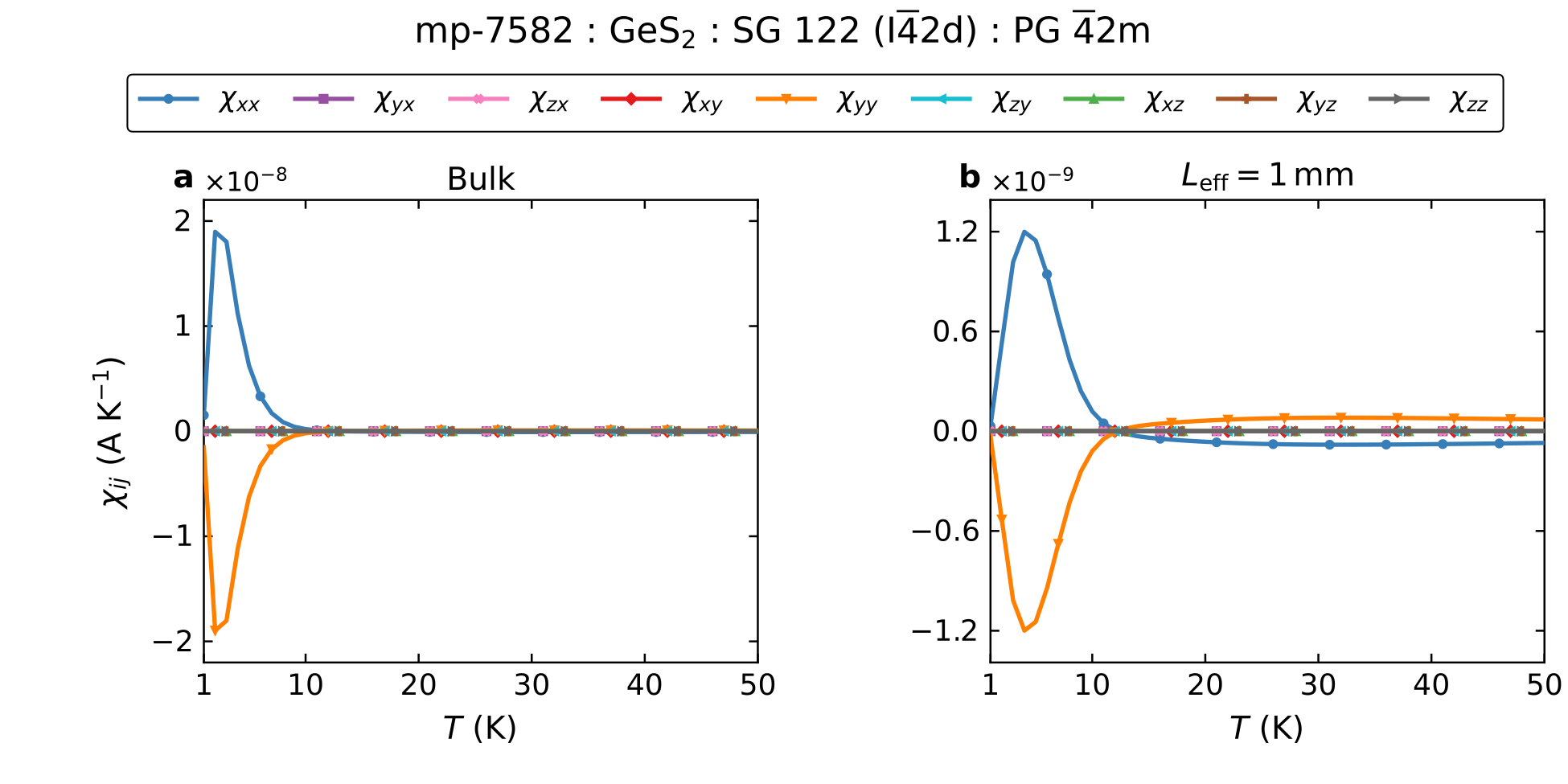}
  \caption{Temperature dependence of the phonon magnetic  susceptibility  of $\mathrm{GeS_{2}}$ (\texttt{mp-7582}) in SG 122 (see Table~\ref{tab:ideal-transport}). The left and right panels show the nine signed components of $\chi_{ij}$ for bulk and $L_{\rm eff} = 1$\,mm, respectively. Colors and markers distinguish the tensor components.}
  \label{fig:ideal-chi-mp-7582}
  \end{figure}

\begin{figure}[!p]
  \centering
  \includegraphics[width=\linewidth]{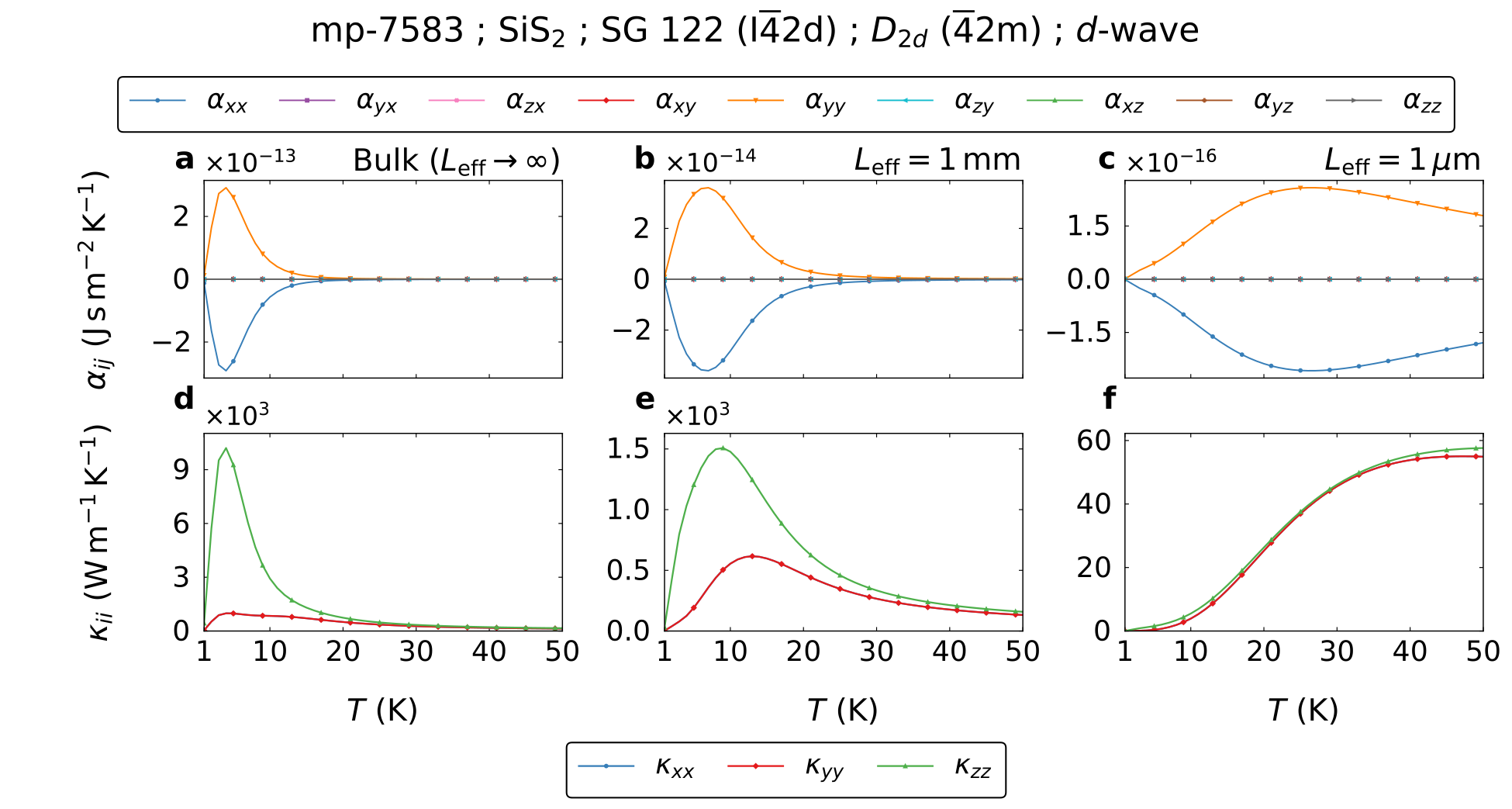}
  \caption{Temperature dependence of the phonon Edelstein susceptibility and lattice thermal conductivity of $\mathrm{SiS_{2}}$ (\texttt{mp-7583}) in SG 122 (see Table~\ref{tab:ideal-transport}). (a)--(c) Signed components of the phonon Edelstein tensor $\alpha_{ij}$ for bulk, $L_{\rm eff} = 1$\,mm, and $L_{\rm eff} = 1$\,$\mu$m, respectively. (d)--(f) Diagonal lattice thermal conductivity components $\kappa_{xx}$, $\kappa_{yy}$, and $\kappa_{zz}$ for the same sizes. Colors and markers distinguish the tensor components.}
  \label{fig:response-mp-7583}
  \end{figure}

\begin{figure}[!p]
  \centering
  \includegraphics[width=\linewidth]{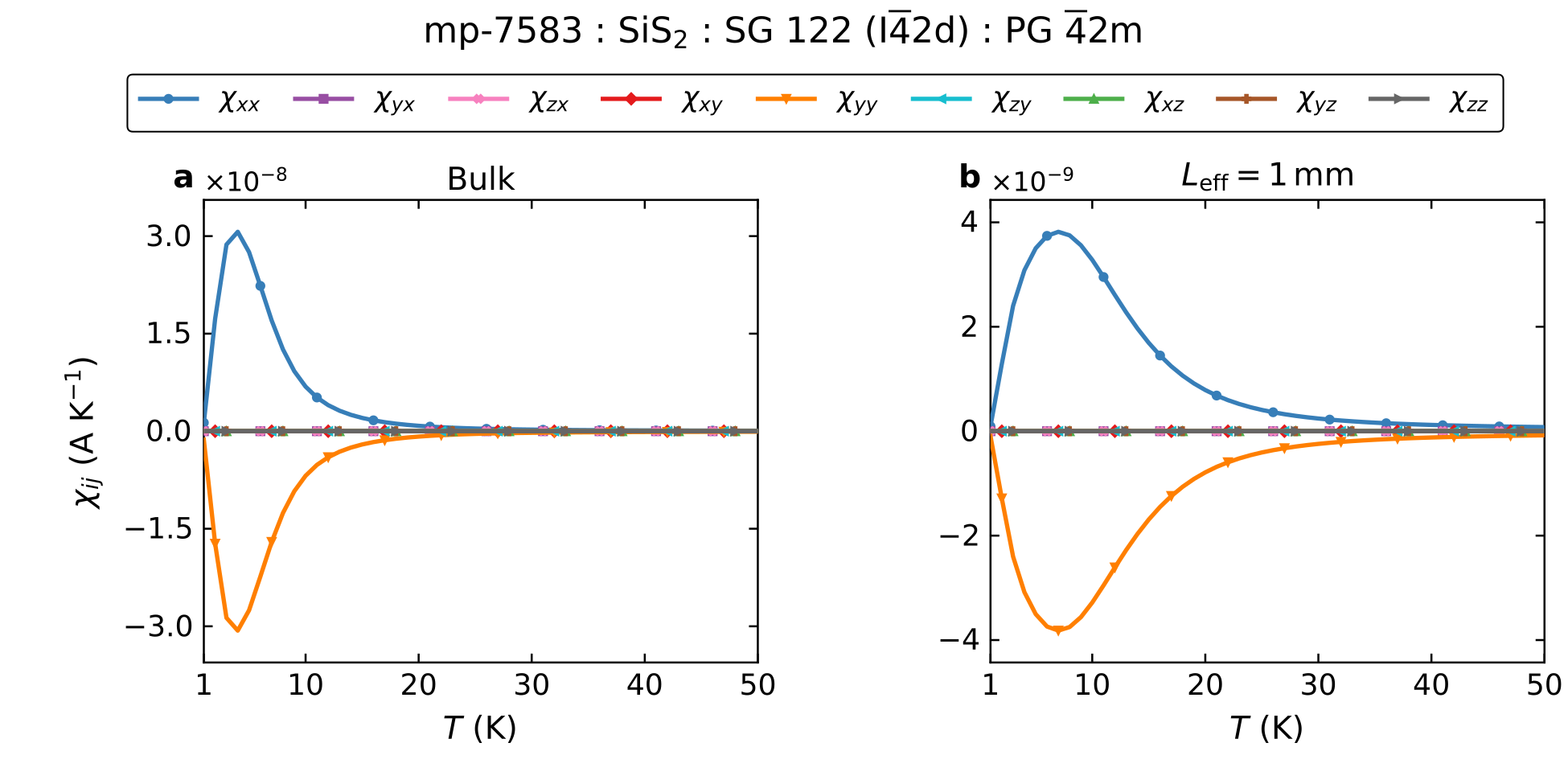}
  \caption{Temperature dependence of the phonon magnetic  susceptibility  of $\mathrm{SiS_{2}}$ (\texttt{mp-7583}) in SG 122 (see Table~\ref{tab:ideal-transport}). The left and right panels show the nine signed components of $\chi_{ij}$ for bulk and $L_{\rm eff} = 1$\,mm, respectively. Colors and markers distinguish the tensor components.}
  \label{fig:ideal-chi-mp-7583}
  \end{figure}

\begin{figure}[!p]
  \centering
  \includegraphics[width=\linewidth]{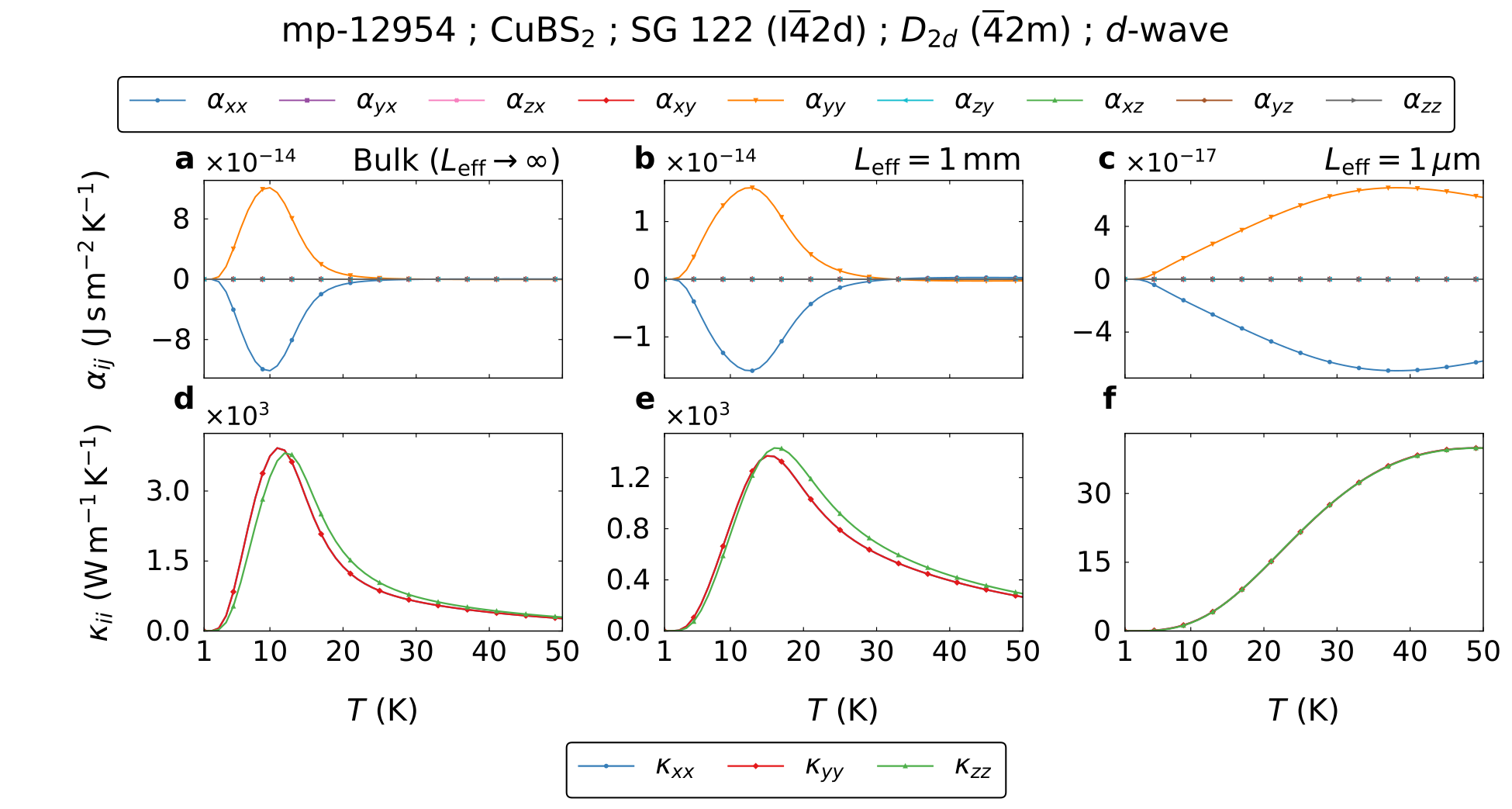}
  \caption{Temperature dependence of the phonon Edelstein susceptibility and lattice thermal conductivity of $\mathrm{CuBS_{2}}$ (\texttt{mp-12954}) in SG 122 (see Table~\ref{tab:ideal-transport}). (a)--(c) Signed components of the phonon Edelstein tensor $\alpha_{ij}$ for bulk, $L_{\rm eff} = 1$\,mm, and $L_{\rm eff} = 1$\,$\mu$m, respectively. (d)--(f) Diagonal lattice thermal conductivity components $\kappa_{xx}$, $\kappa_{yy}$, and $\kappa_{zz}$ for the same sizes. Colors and markers distinguish the tensor components.}
  \label{fig:response-mp-12954}
  \end{figure}

\begin{figure}[!p]
  \centering
  \includegraphics[width=\linewidth]{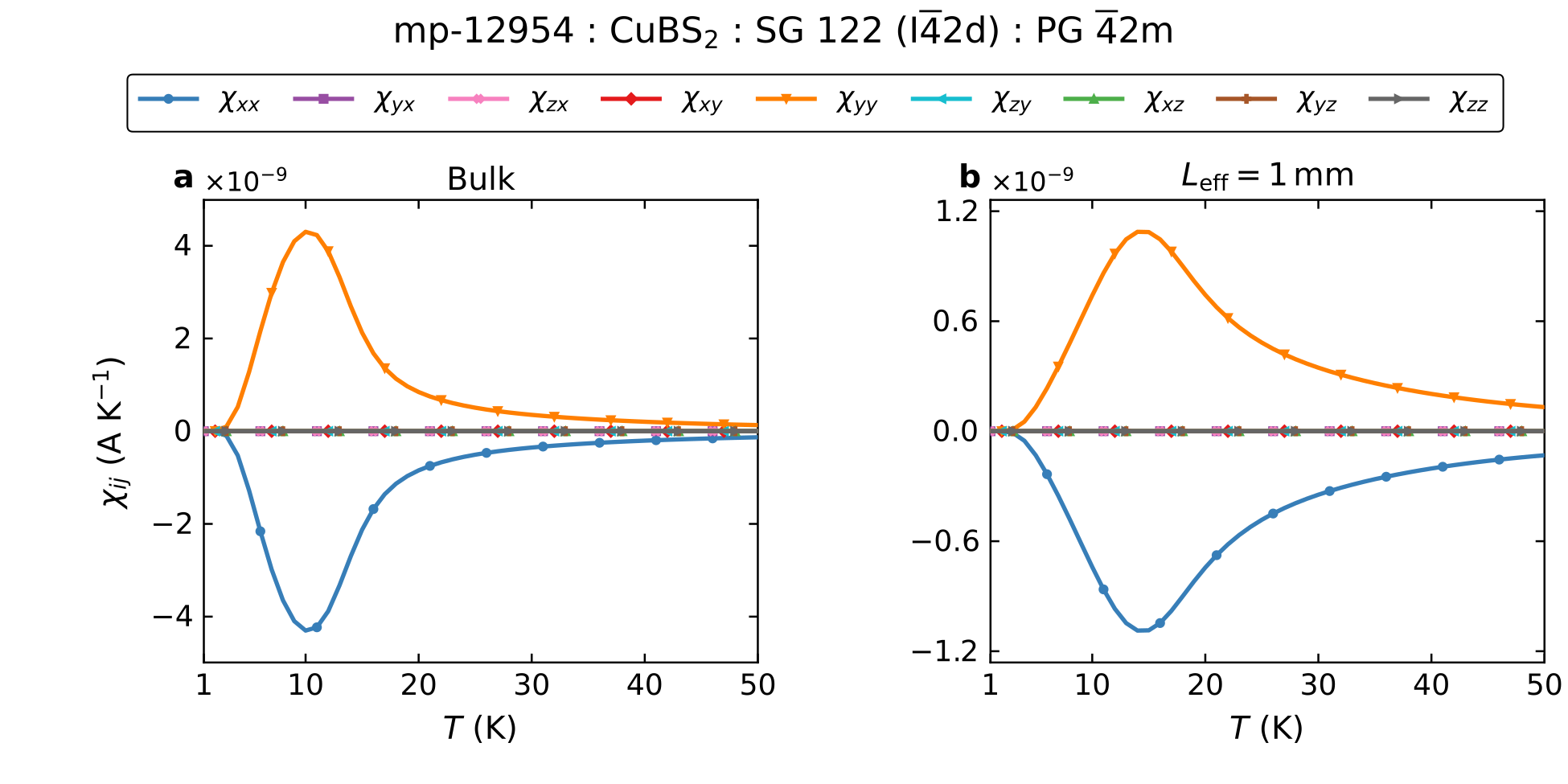}
  \caption{Temperature dependence of the phonon magnetic  susceptibility  of $\mathrm{CuBS_{2}}$ (\texttt{mp-12954}) in SG 122 (see Table~\ref{tab:ideal-transport}). The left and right panels show the nine signed components of $\chi_{ij}$ for bulk and $L_{\rm eff} = 1$\,mm, respectively. Colors and markers distinguish the tensor components.}
  \label{fig:ideal-chi-mp-12954}
  \end{figure}

\begin{figure}[!p]
  \centering
  \includegraphics[width=\linewidth]{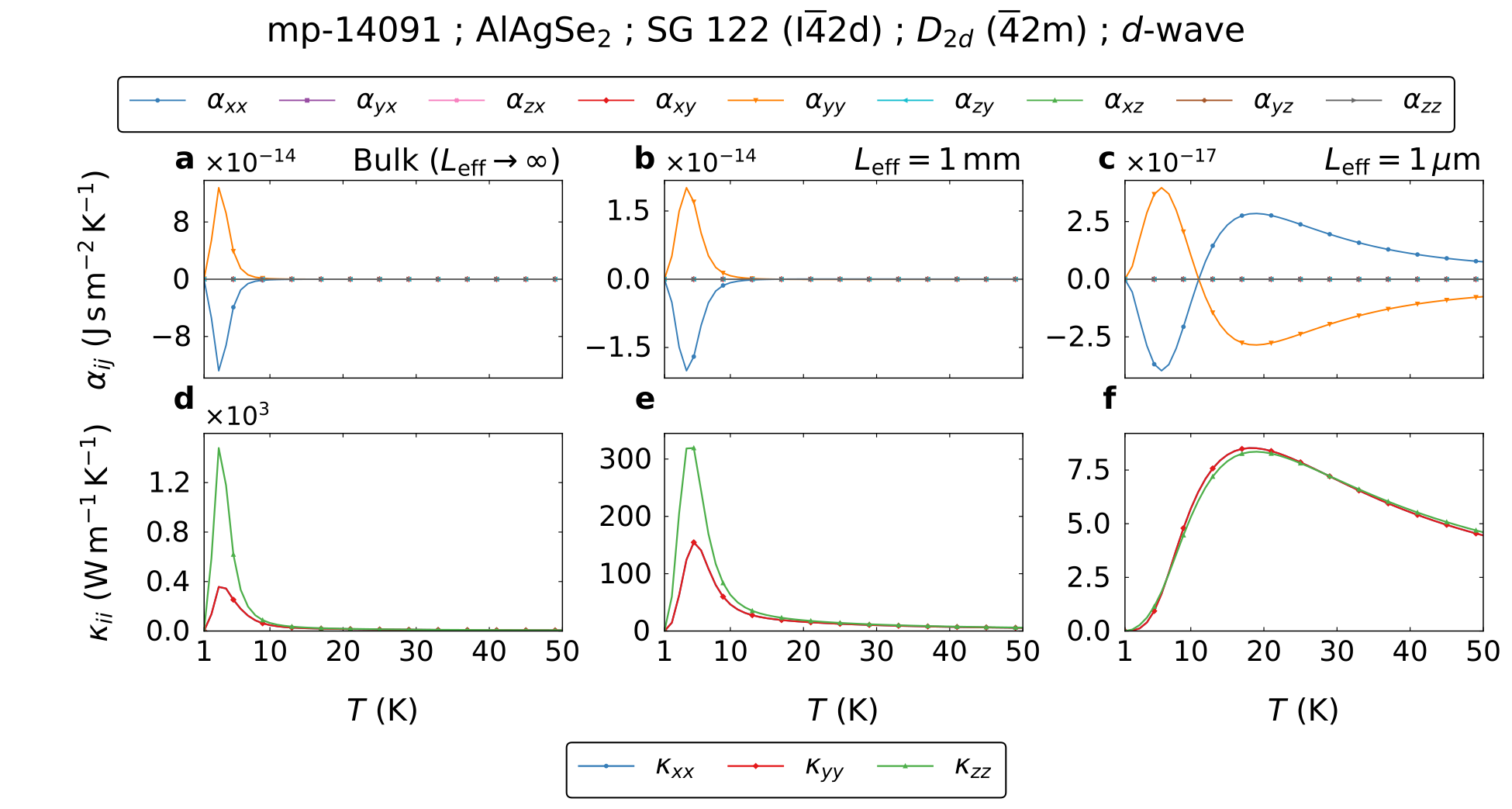}
  \caption{Temperature dependence of the phonon Edelstein susceptibility and lattice thermal conductivity of $\mathrm{AlAgSe_{2}}$ (\texttt{mp-14091}) in SG 122 (see Table~\ref{tab:ideal-transport}). (a)--(c) Signed components of the phonon Edelstein tensor $\alpha_{ij}$ for bulk, $L_{\rm eff} = 1$\,mm, and $L_{\rm eff} = 1$\,$\mu$m, respectively. (d)--(f) Diagonal lattice thermal conductivity components $\kappa_{xx}$, $\kappa_{yy}$, and $\kappa_{zz}$ for the same sizes. Colors and markers distinguish the tensor components.}
  \label{fig:response-mp-14091}
  \end{figure}

\begin{figure}[!p]
  \centering
  \includegraphics[width=\linewidth]{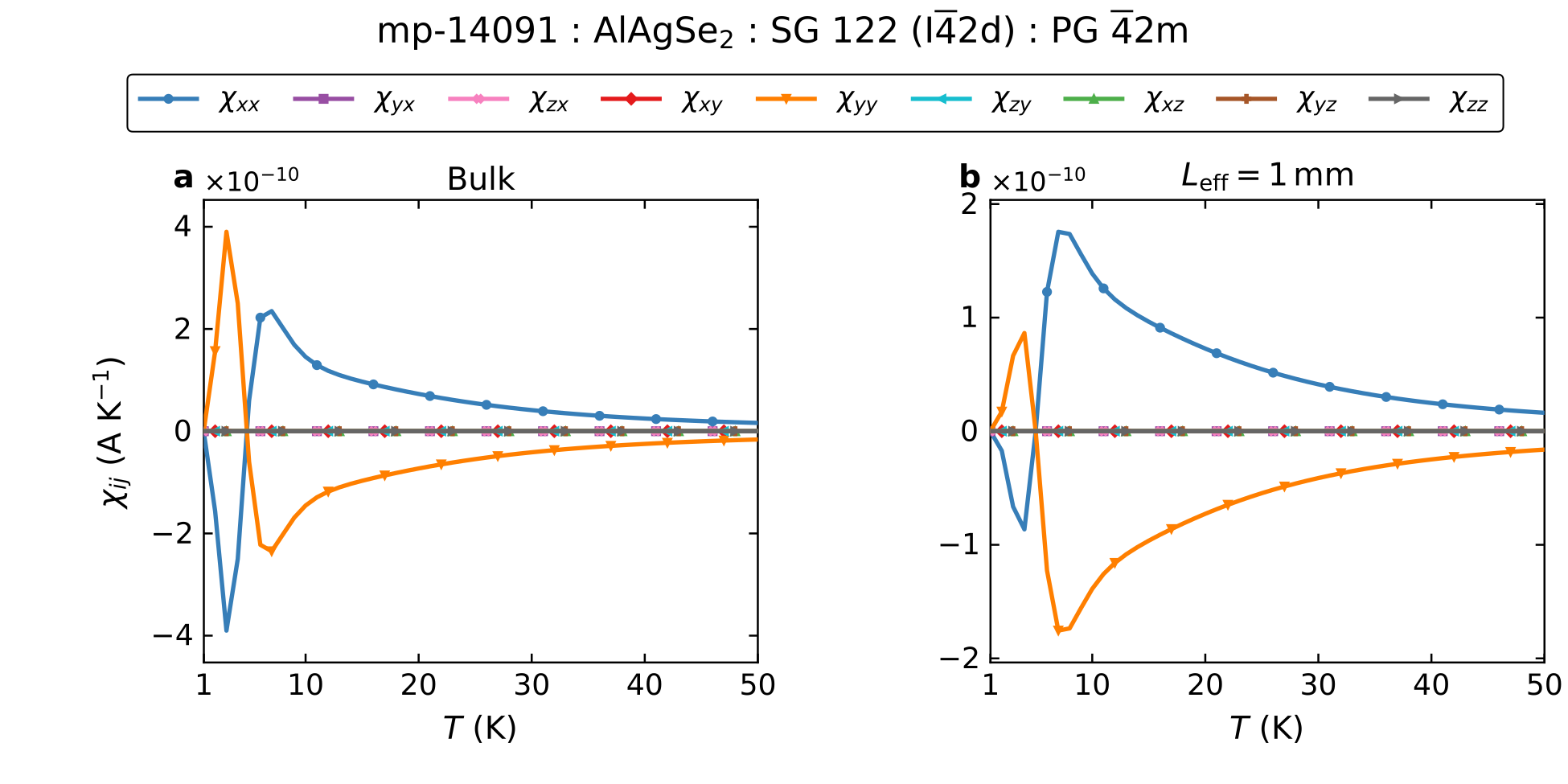}
  \caption{Temperature dependence of the phonon magnetic  susceptibility  of $\mathrm{AlAgSe_{2}}$ (\texttt{mp-14091}) in SG 122 (see Table~\ref{tab:ideal-transport}). The left and right panels show the nine signed components of $\chi_{ij}$ for bulk and $L_{\rm eff} = 1$\,mm, respectively. Colors and markers distinguish the tensor components.}
  \label{fig:ideal-chi-mp-14091}
  \end{figure}

\begin{figure}[!p]
  \centering
  \includegraphics[width=\linewidth]{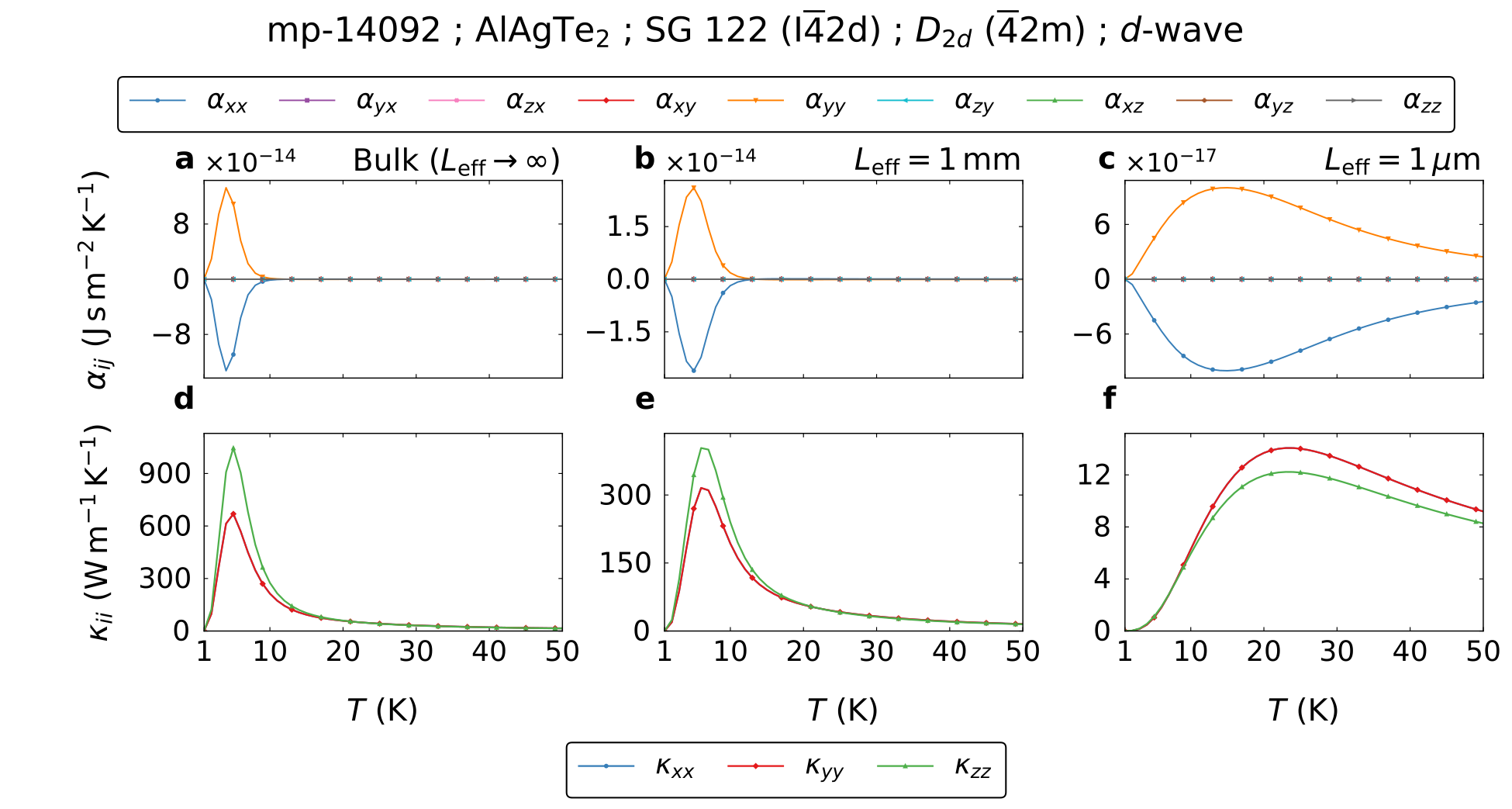}
  \caption{Temperature dependence of the phonon Edelstein susceptibility and lattice thermal conductivity of $\mathrm{AlAgTe_{2}}$ (\texttt{mp-14092}) in SG 122 (see Table~\ref{tab:ideal-transport}). (a)--(c) Signed components of the phonon Edelstein tensor $\alpha_{ij}$ for bulk, $L_{\rm eff} = 1$\,mm, and $L_{\rm eff} = 1$\,$\mu$m, respectively. (d)--(f) Diagonal lattice thermal conductivity components $\kappa_{xx}$, $\kappa_{yy}$, and $\kappa_{zz}$ for the same sizes. Colors and markers distinguish the tensor components.}
  \label{fig:response-mp-14092}
  \end{figure}

\begin{figure}[!p]
  \centering
  \includegraphics[width=\linewidth]{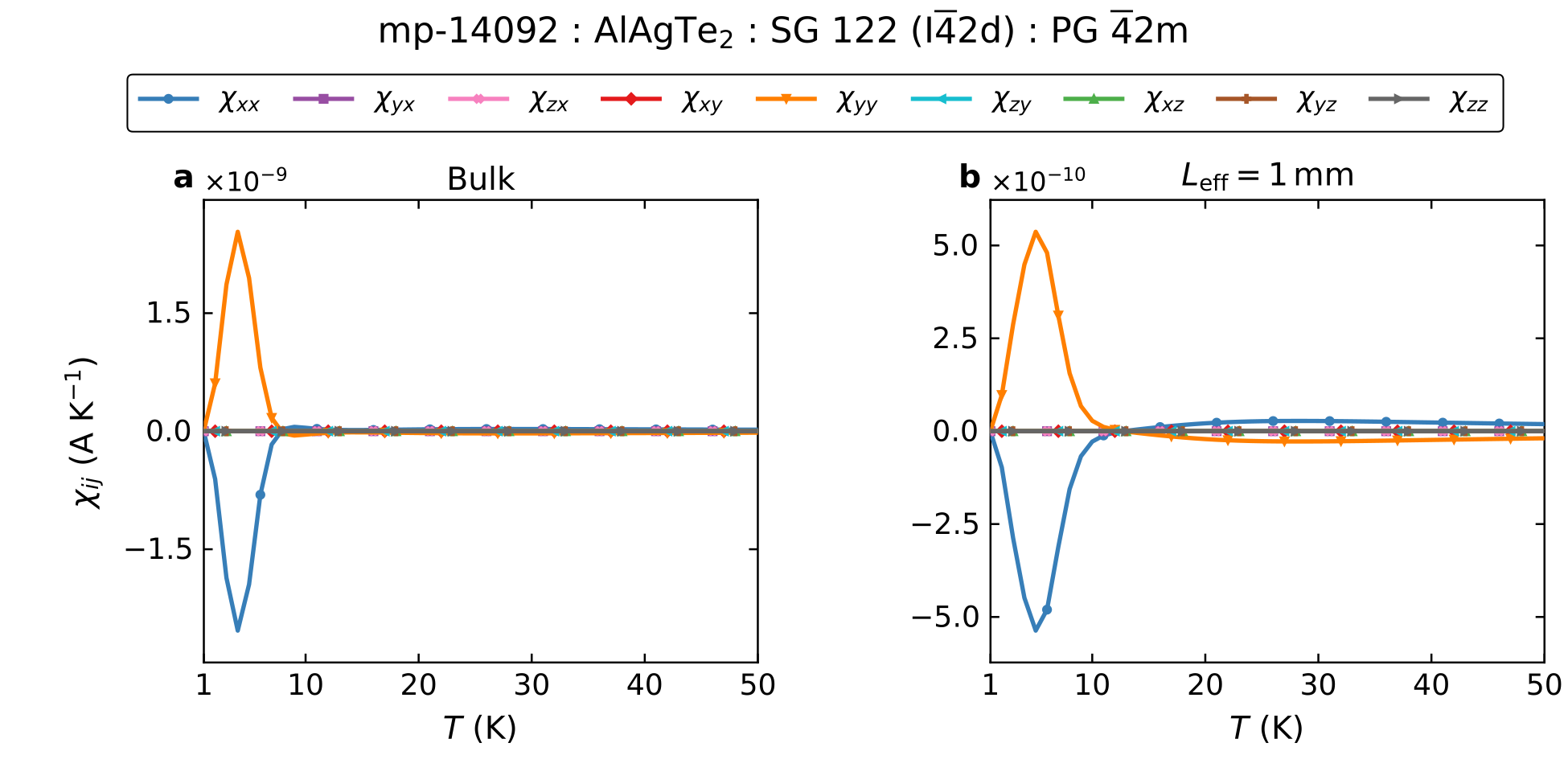}
  \caption{Temperature dependence of the phonon magnetic  susceptibility  of $\mathrm{AlAgTe_{2}}$ (\texttt{mp-14092}) in SG 122 (see Table~\ref{tab:ideal-transport}). The left and right panels show the nine signed components of $\chi_{ij}$ for bulk and $L_{\rm eff} = 1$\,mm, respectively. Colors and markers distinguish the tensor components.}
  \label{fig:ideal-chi-mp-14092}
  \end{figure}

\begin{figure}[!p]
  \centering
  \includegraphics[width=\linewidth]{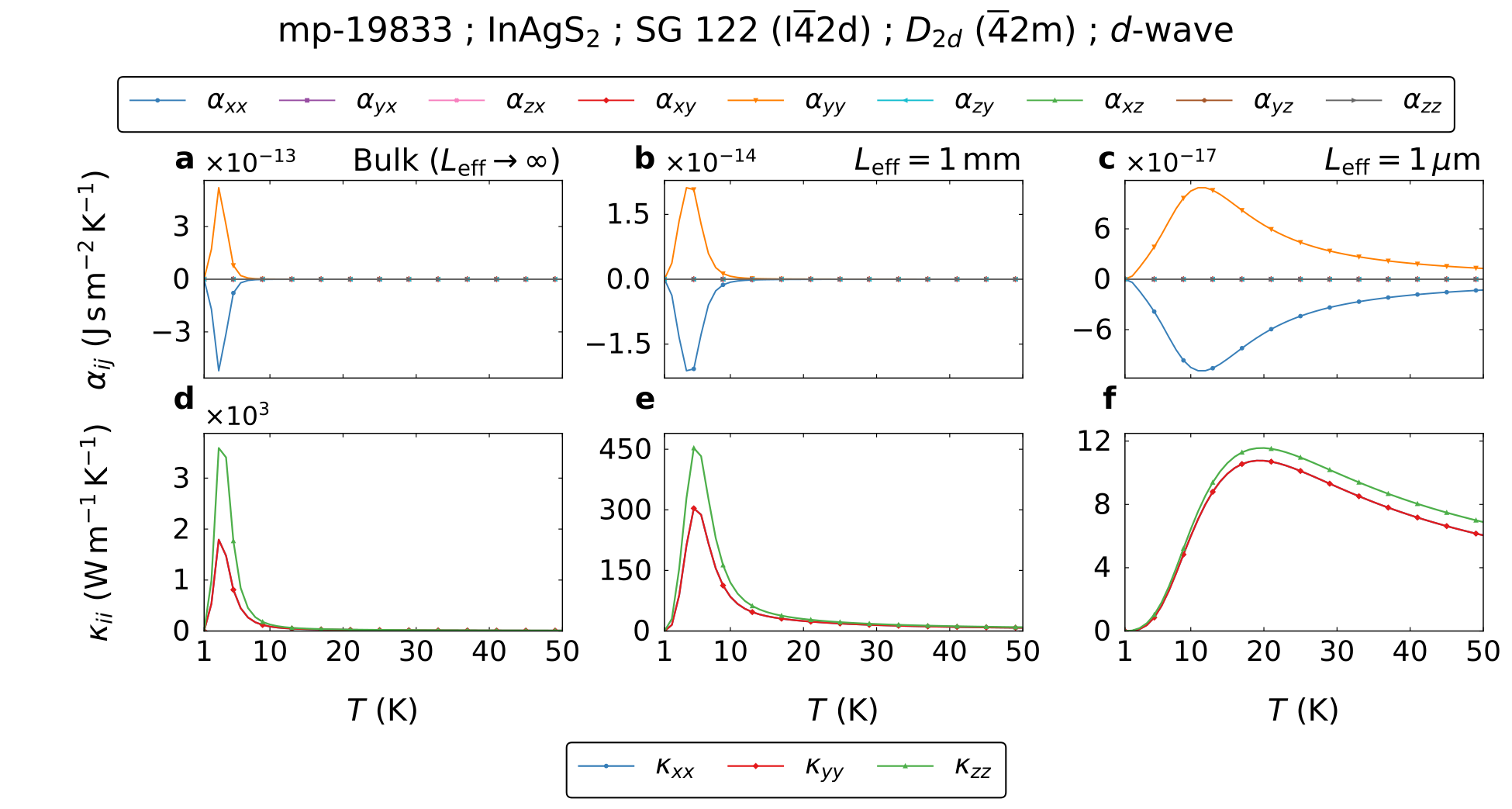}
  \caption{Temperature dependence of the phonon Edelstein susceptibility and lattice thermal conductivity of $\mathrm{InAgS_{2}}$ (\texttt{mp-19833}) in SG 122 (see Table~\ref{tab:ideal-transport}). (a)--(c) Signed components of the phonon Edelstein tensor $\alpha_{ij}$ for bulk, $L_{\rm eff} = 1$\,mm, and $L_{\rm eff} = 1$\,$\mu$m, respectively. (d)--(f) Diagonal lattice thermal conductivity components $\kappa_{xx}$, $\kappa_{yy}$, and $\kappa_{zz}$ for the same sizes. Colors and markers distinguish the tensor components.}
  \label{fig:response-mp-19833}
  \end{figure}

\begin{figure}[!p]
  \centering
  \includegraphics[width=\linewidth]{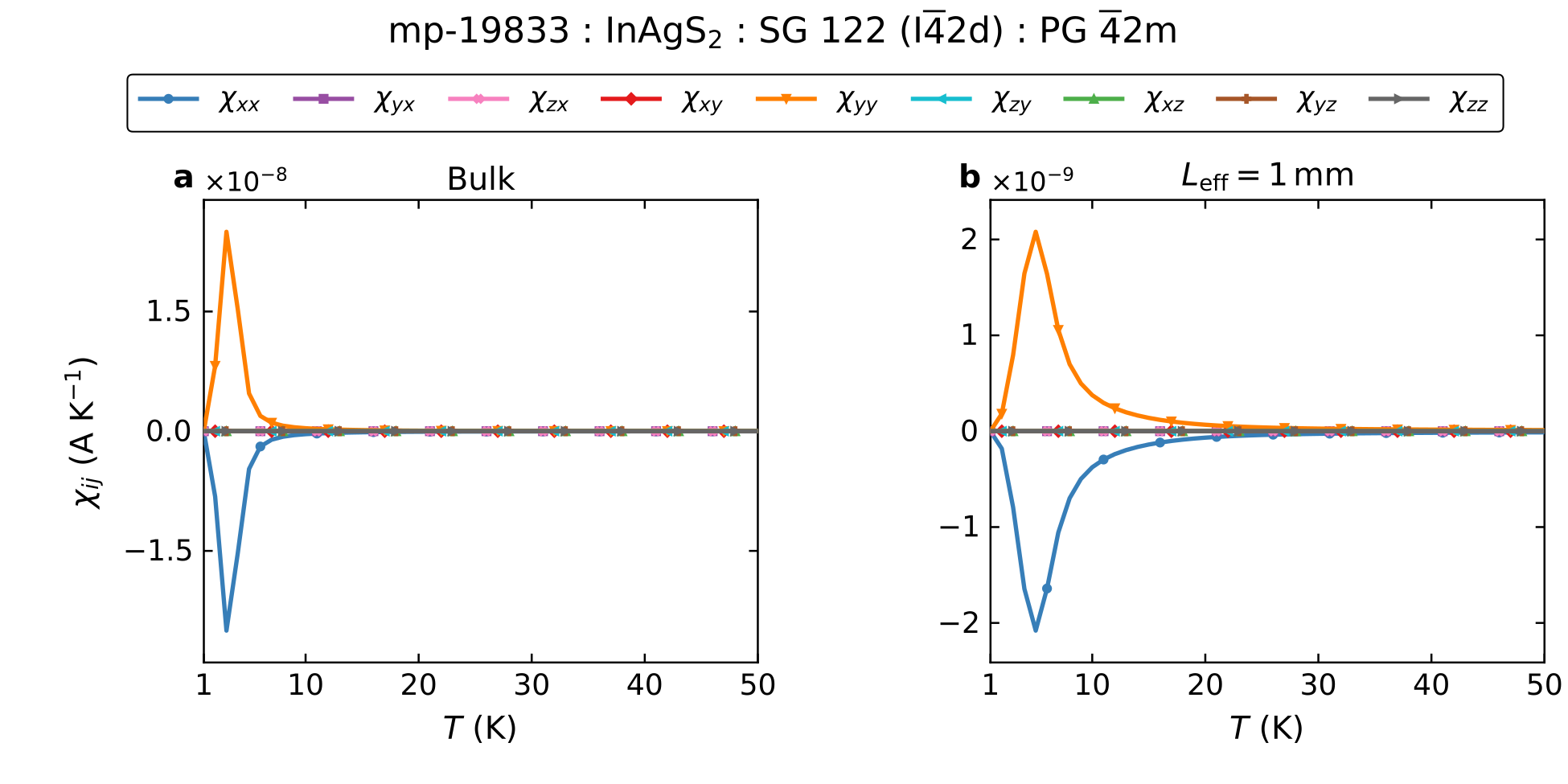}
  \caption{Temperature dependence of the phonon magnetic  susceptibility  of $\mathrm{InAgS_{2}}$ (\texttt{mp-19833}) in SG 122 (see Table~\ref{tab:ideal-transport}). The left and right panels show the nine signed components of $\chi_{ij}$ for bulk and $L_{\rm eff} = 1$\,mm, respectively. Colors and markers distinguish the tensor components.}
  \label{fig:ideal-chi-mp-19833}
  \end{figure}

\begin{figure}[!p]
  \centering
  \includegraphics[width=\linewidth]{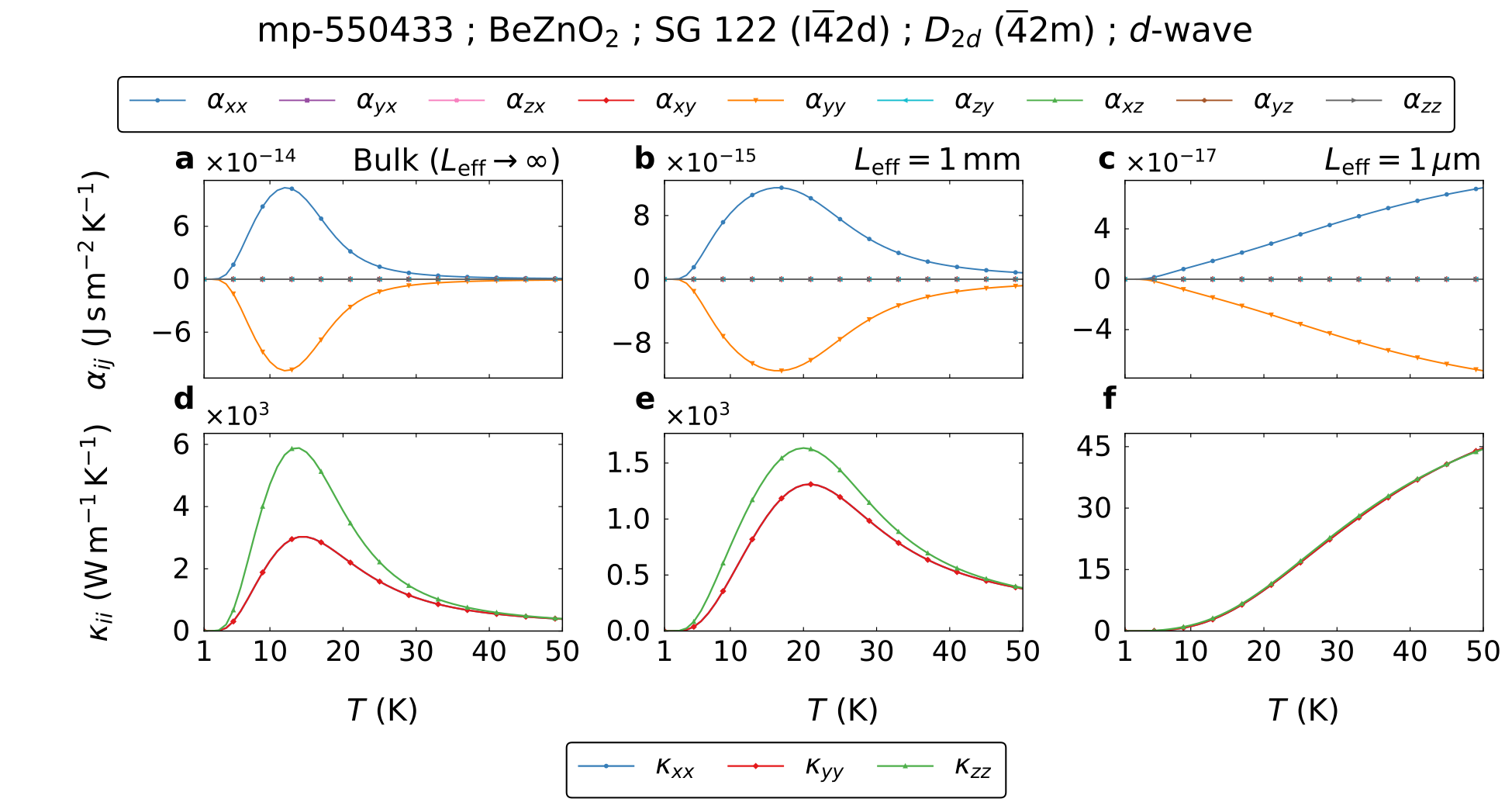}
  \caption{Temperature dependence of the phonon Edelstein susceptibility and lattice thermal conductivity of $\mathrm{BeZnO_{2}}$ (\texttt{mp-550433}) in SG 122 (see Table~\ref{tab:ideal-transport}). (a)--(c) Signed components of the phonon Edelstein tensor $\alpha_{ij}$ for bulk, $L_{\rm eff} = 1$\,mm, and $L_{\rm eff} = 1$\,$\mu$m, respectively. (d)--(f) Diagonal lattice thermal conductivity components $\kappa_{xx}$, $\kappa_{yy}$, and $\kappa_{zz}$ for the same sizes. Colors and markers distinguish the tensor components.}
  \label{fig:response-mp-550433}
  \end{figure}

\begin{figure}[!p]
  \centering
  \includegraphics[width=\linewidth]{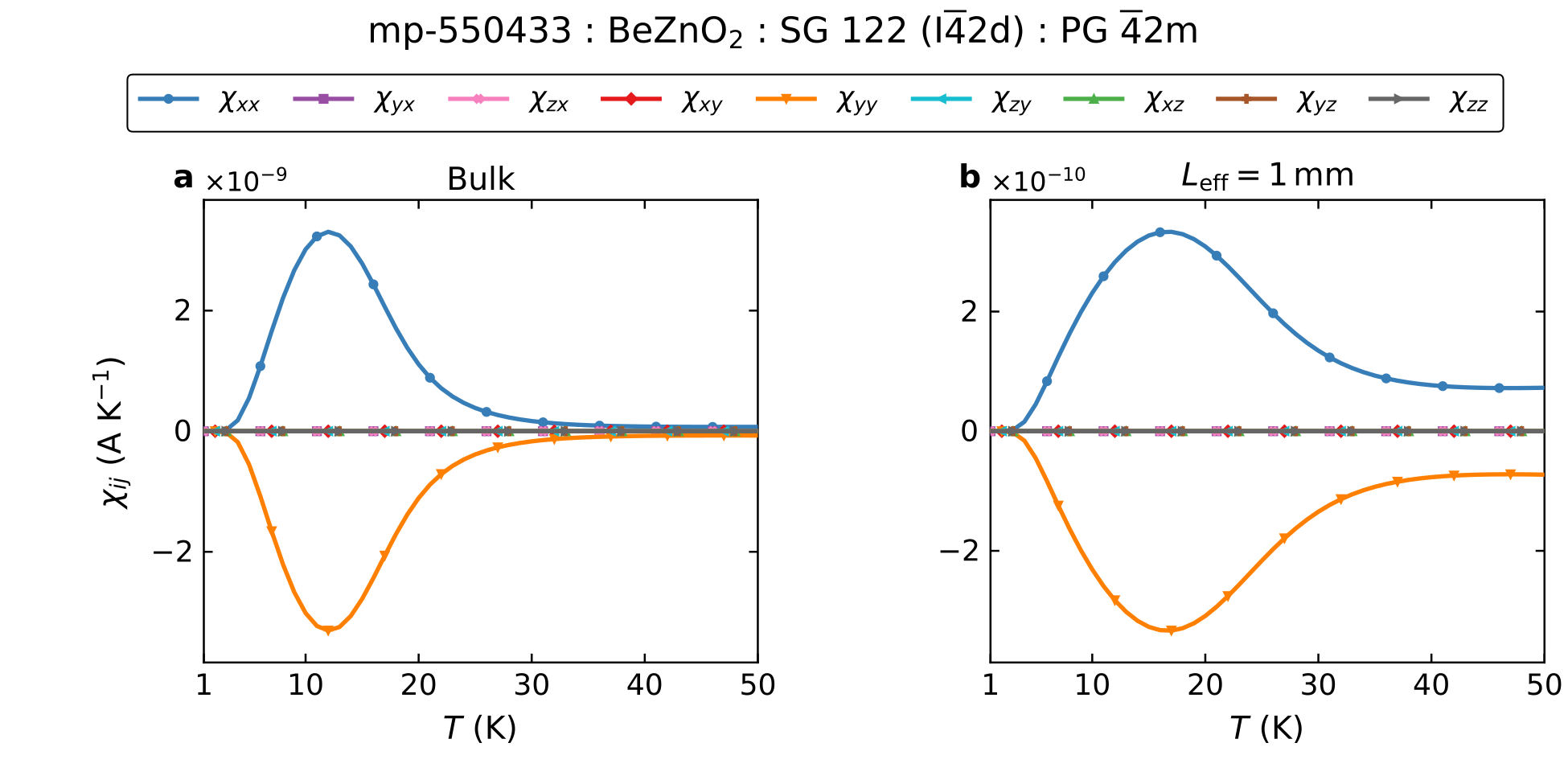}
  \caption{Temperature dependence of the phonon magnetic  susceptibility  of $\mathrm{BeZnO_{2}}$ (\texttt{mp-550433}) in SG 122 (see Table~\ref{tab:ideal-transport}). The left and right panels show the nine signed components of $\chi_{ij}$ for bulk and $L_{\rm eff} = 1$\,mm, respectively. Colors and markers distinguish the tensor components.}
  \label{fig:ideal-chi-mp-550433}
  \end{figure}

\begin{figure}[!p]
  \centering
  \includegraphics[width=\linewidth]{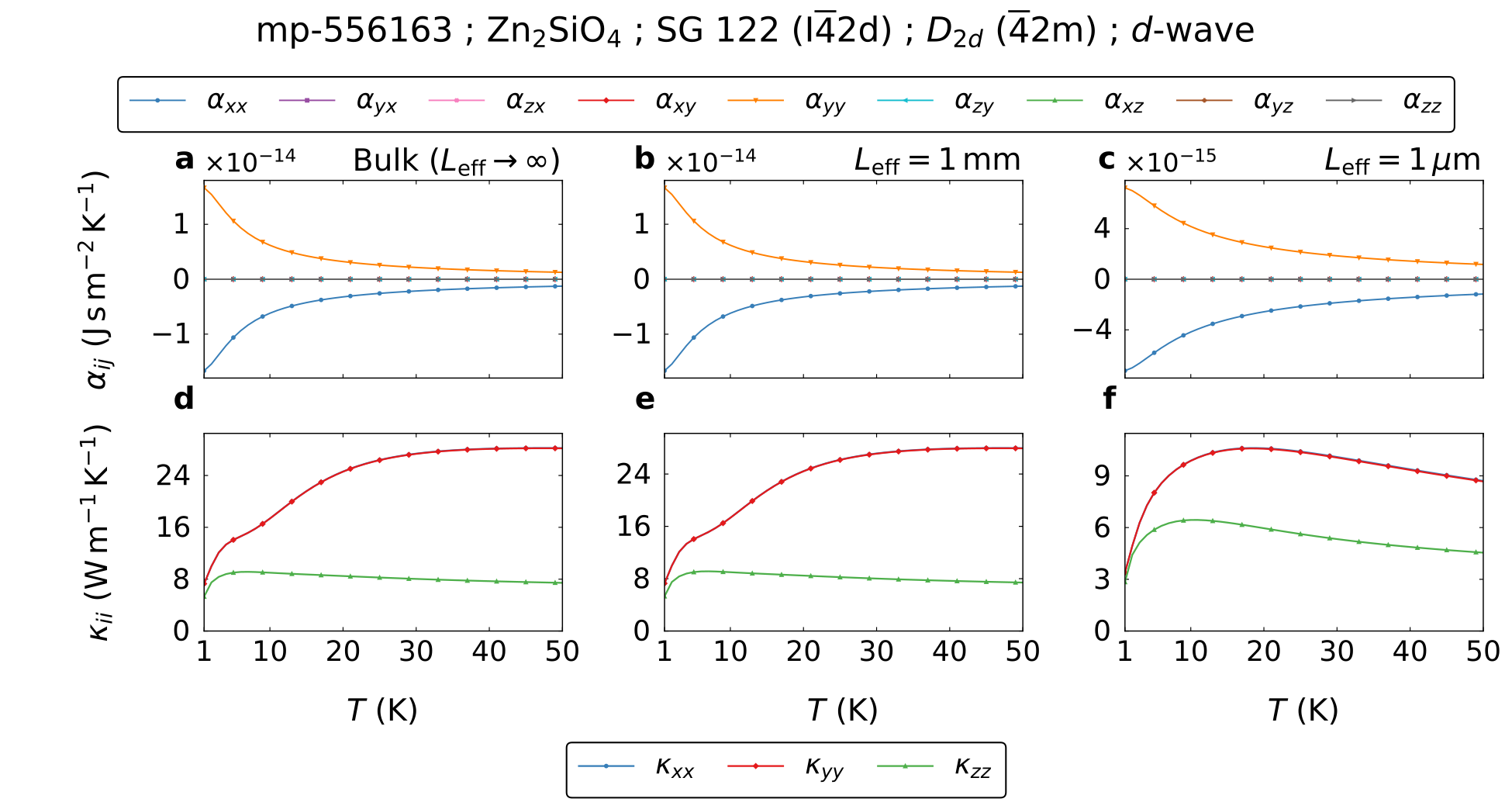}
  \caption{Temperature dependence of the phonon Edelstein susceptibility and lattice thermal conductivity of $\mathrm{Zn_{2}SiO_{4}}$ (\texttt{mp-556163}) in SG 122 (see Table~\ref{tab:ideal-transport}). (a)--(c) Signed components of the phonon Edelstein tensor $\alpha_{ij}$ for bulk, $L_{\rm eff} = 1$\,mm, and $L_{\rm eff} = 1$\,$\mu$m, respectively. (d)--(f) Diagonal lattice thermal conductivity components $\kappa_{xx}$, $\kappa_{yy}$, and $\kappa_{zz}$ for the same sizes. Colors and markers distinguish the tensor components.}
  \label{fig:response-mp-556163}
  \end{figure}

\begin{figure}[!p]
  \centering
  \includegraphics[width=\linewidth]{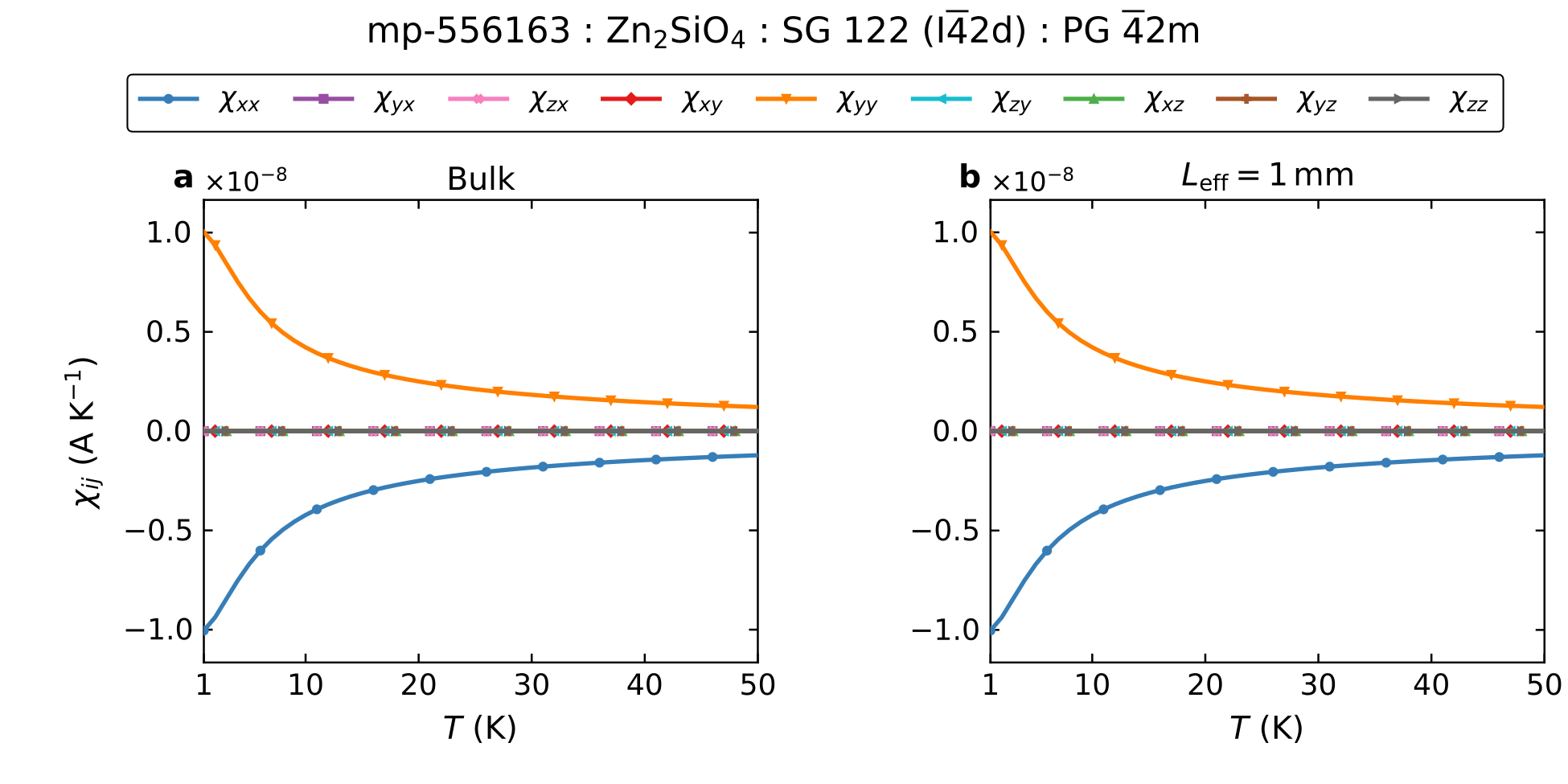}
  \caption{Temperature dependence of the phonon magnetic  susceptibility  of $\mathrm{Zn_{2}SiO_{4}}$ (\texttt{mp-556163}) in SG 122 (see Table~\ref{tab:ideal-transport}). The left and right panels show the nine signed components of $\chi_{ij}$ for bulk and $L_{\rm eff} = 1$\,mm, respectively. Colors and markers distinguish the tensor components.}
  \label{fig:ideal-chi-mp-556163}
  \end{figure}

\begin{figure}[!p]
  \centering
  \includegraphics[width=\linewidth]{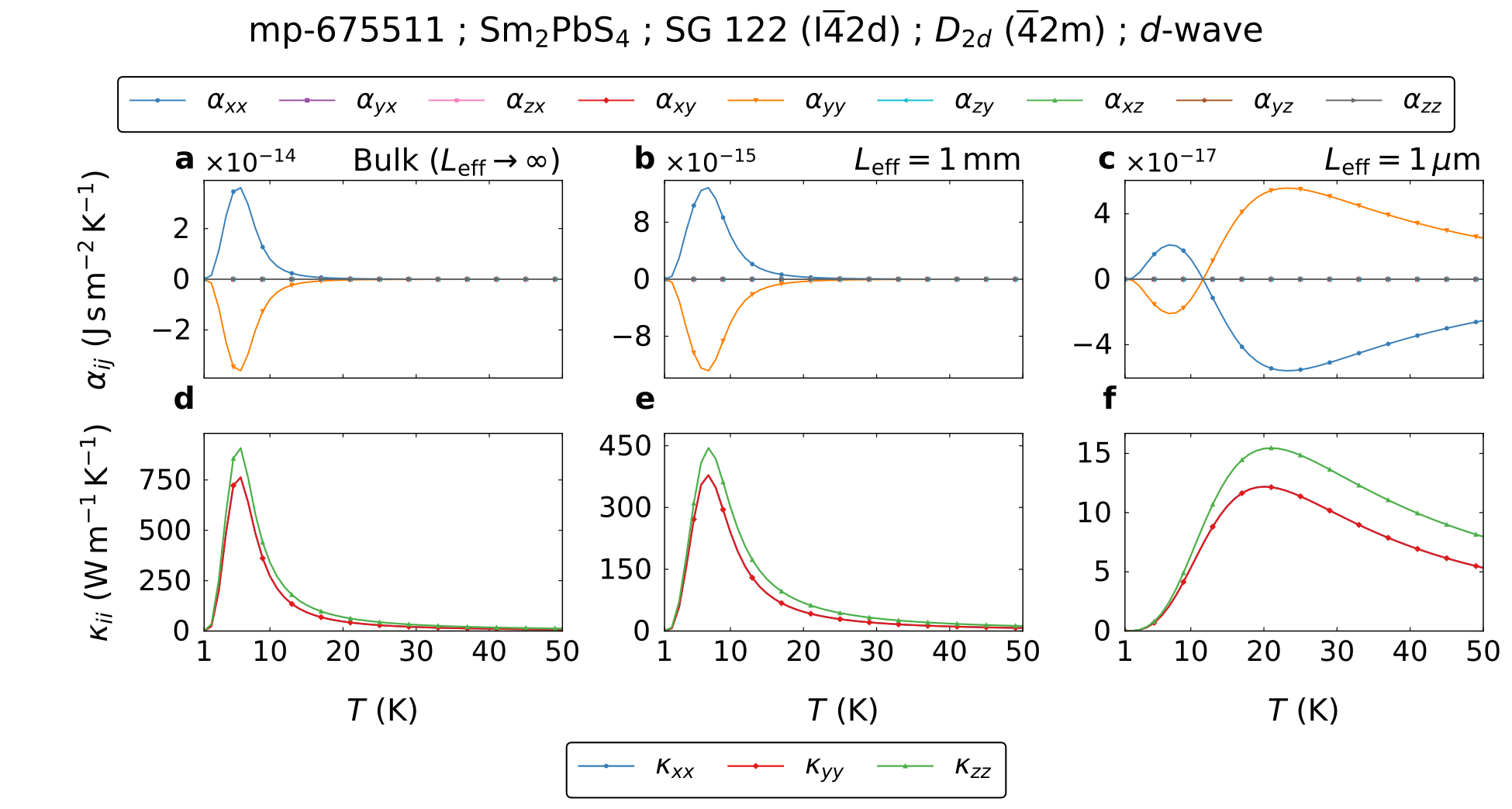}
  \caption{Temperature dependence of the phonon Edelstein susceptibility and lattice thermal conductivity of $\mathrm{Sm_{2}PbS_{4}}$ (\texttt{mp-675511}) in SG 122 (see Table~\ref{tab:ideal-transport}). (a)--(c) Signed components of the phonon Edelstein tensor $\alpha_{ij}$ for bulk, $L_{\rm eff} = 1$\,mm, and $L_{\rm eff} = 1$\,$\mu$m, respectively. (d)--(f) Diagonal lattice thermal conductivity components $\kappa_{xx}$, $\kappa_{yy}$, and $\kappa_{zz}$ for the same sizes. Colors and markers distinguish the tensor components.}
  \label{fig:response-mp-675511}
  \end{figure}

\begin{figure}[!p]
  \centering
  \includegraphics[width=\linewidth]{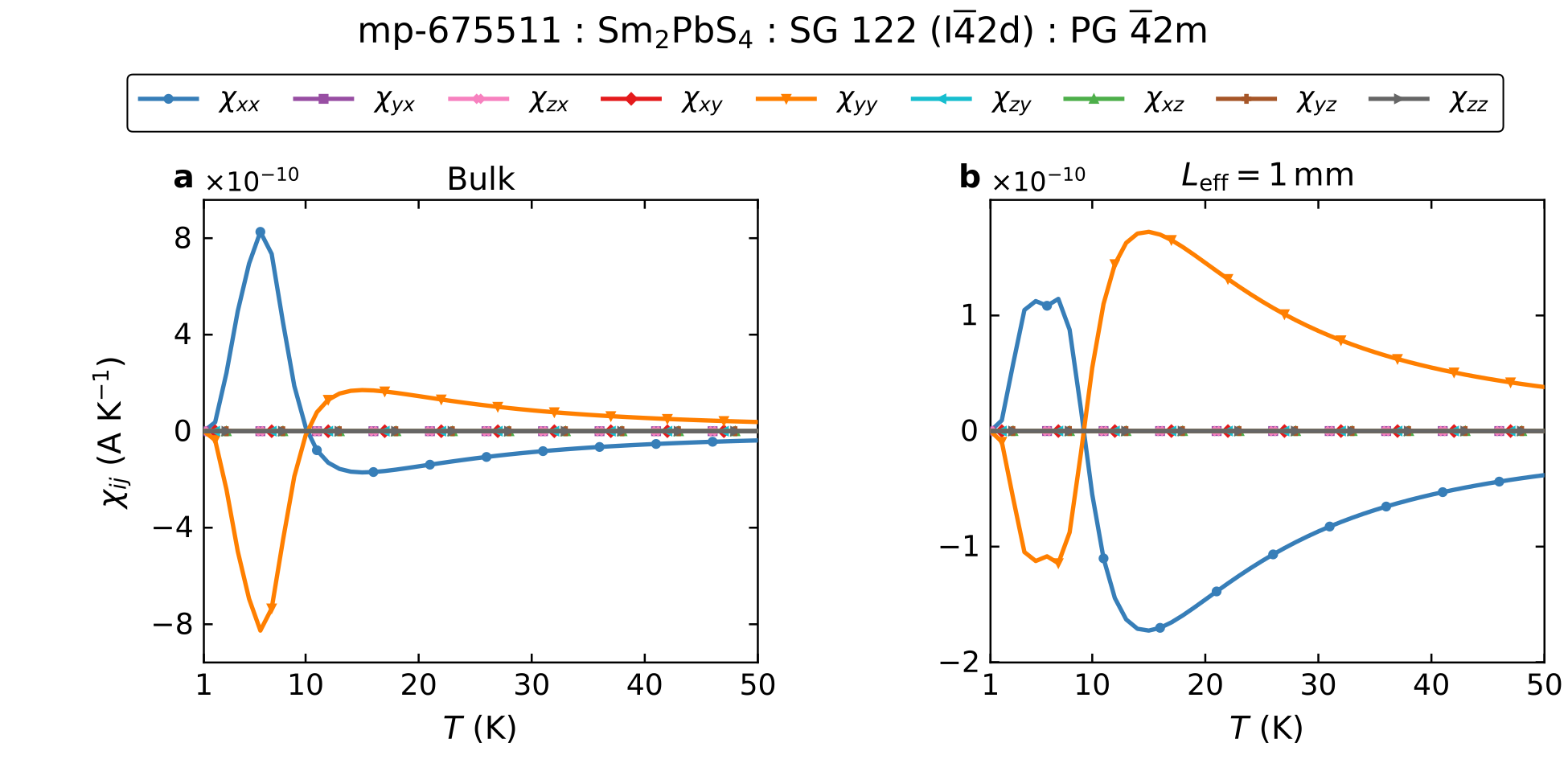}
  \caption{Temperature dependence of the phonon magnetic  susceptibility  of $\mathrm{Sm_{2}PbS_{4}}$ (\texttt{mp-675511}) in SG 122 (see Table~\ref{tab:ideal-transport}). The left and right panels show the nine signed components of $\chi_{ij}$ for bulk and $L_{\rm eff} = 1$\,mm, respectively. Colors and markers distinguish the tensor components.}
  \label{fig:ideal-chi-mp-675511}
  \end{figure}

\begin{figure}[!p]
  \centering
  \includegraphics[width=\linewidth]{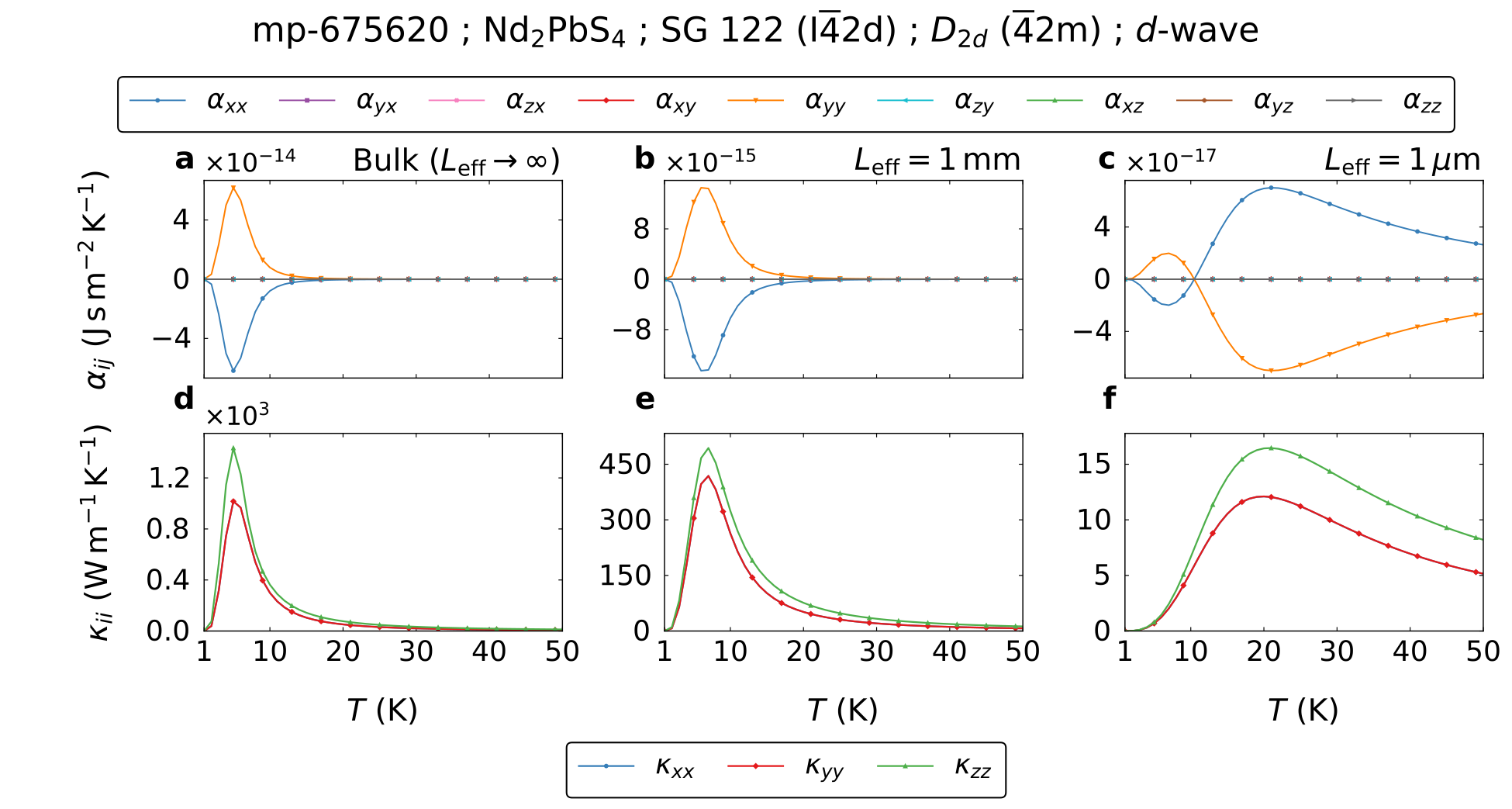}
  \caption{Temperature dependence of the phonon Edelstein susceptibility and lattice thermal conductivity of $\mathrm{Nd_{2}PbS_{4}}$ (\texttt{mp-675620}) in SG 122 (see Table~\ref{tab:ideal-transport}). (a)--(c) Signed components of the phonon Edelstein tensor $\alpha_{ij}$ for bulk, $L_{\rm eff} = 1$\,mm, and $L_{\rm eff} = 1$\,$\mu$m, respectively. (d)--(f) Diagonal lattice thermal conductivity components $\kappa_{xx}$, $\kappa_{yy}$, and $\kappa_{zz}$ for the same sizes. Colors and markers distinguish the tensor components.}
  \label{fig:response-mp-675620}
  \end{figure}

\begin{figure}[!p]
  \centering
  \includegraphics[width=\linewidth]{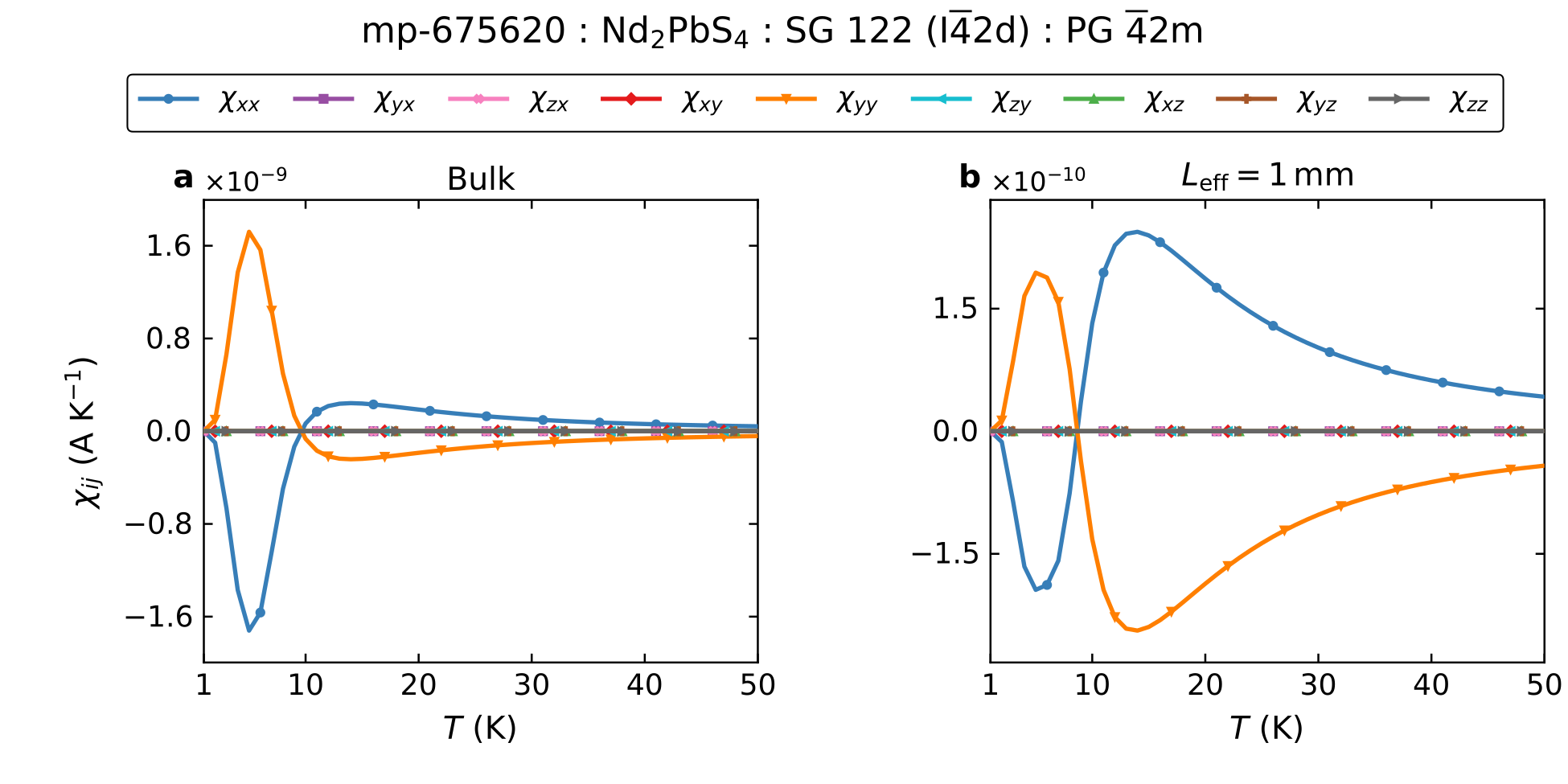}
  \caption{Temperature dependence of the phonon magnetic  susceptibility  of $\mathrm{Nd_{2}PbS_{4}}$ (\texttt{mp-675620}) in SG 122 (see Table~\ref{tab:ideal-transport}). The left and right panels show the nine signed components of $\chi_{ij}$ for bulk and $L_{\rm eff} = 1$\,mm, respectively. Colors and markers distinguish the tensor components.}
  \label{fig:ideal-chi-mp-675620}
  \end{figure}

\begin{figure}[!p]
  \centering
  \includegraphics[width=\linewidth]{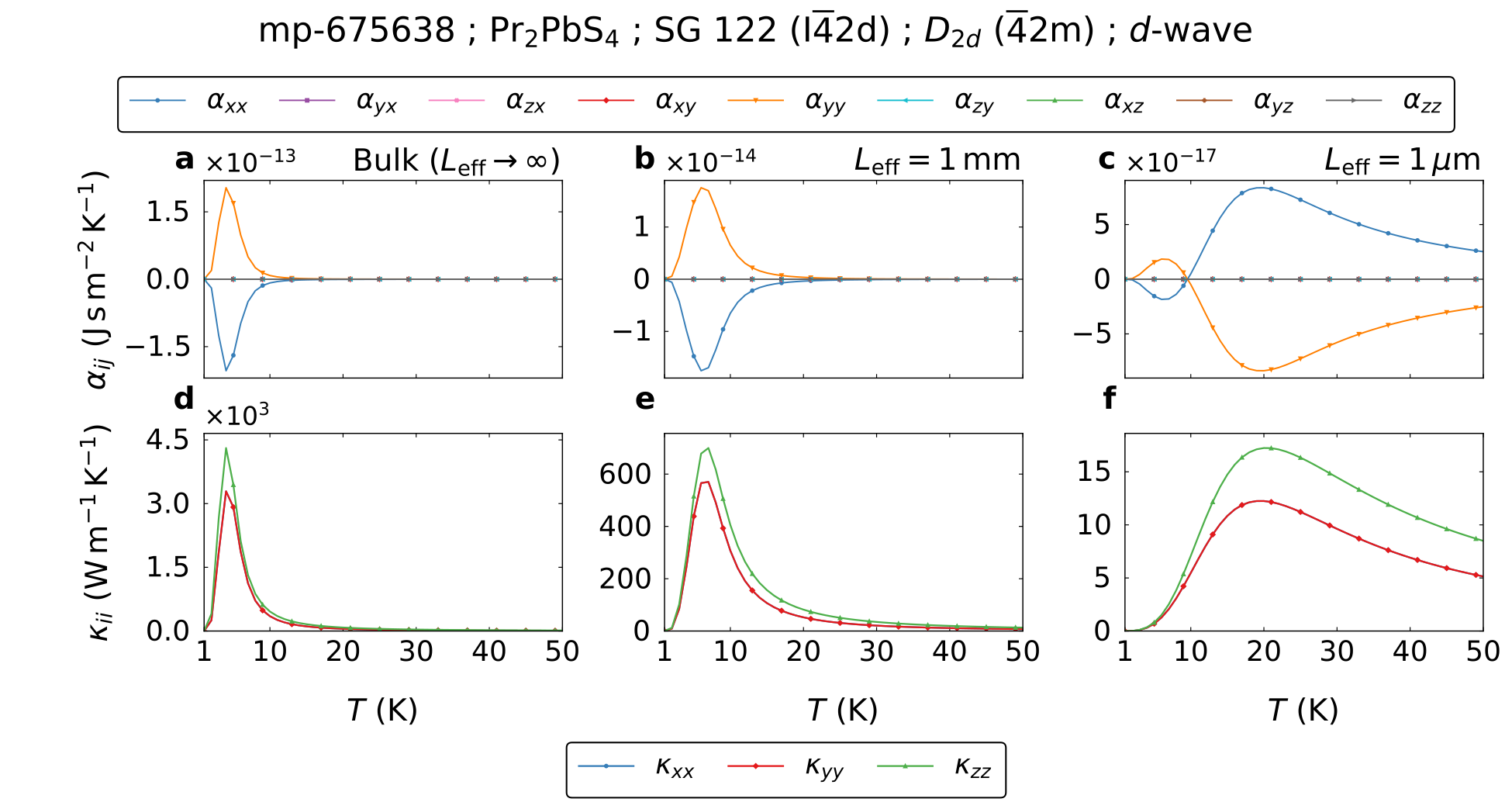}
  \caption{Temperature dependence of the phonon Edelstein susceptibility and lattice thermal conductivity of $\mathrm{Pr_{2}PbS_{4}}$ (\texttt{mp-675638}) in SG 122 (see Table~\ref{tab:ideal-transport}). (a)--(c) Signed components of the phonon Edelstein tensor $\alpha_{ij}$ for bulk, $L_{\rm eff} = 1$\,mm, and $L_{\rm eff} = 1$\,$\mu$m, respectively. (d)--(f) Diagonal lattice thermal conductivity components $\kappa_{xx}$, $\kappa_{yy}$, and $\kappa_{zz}$ for the same sizes. Colors and markers distinguish the tensor components.}
  \label{fig:response-mp-675638}
  \end{figure}

\begin{figure}[!p]
  \centering
  \includegraphics[width=\linewidth]{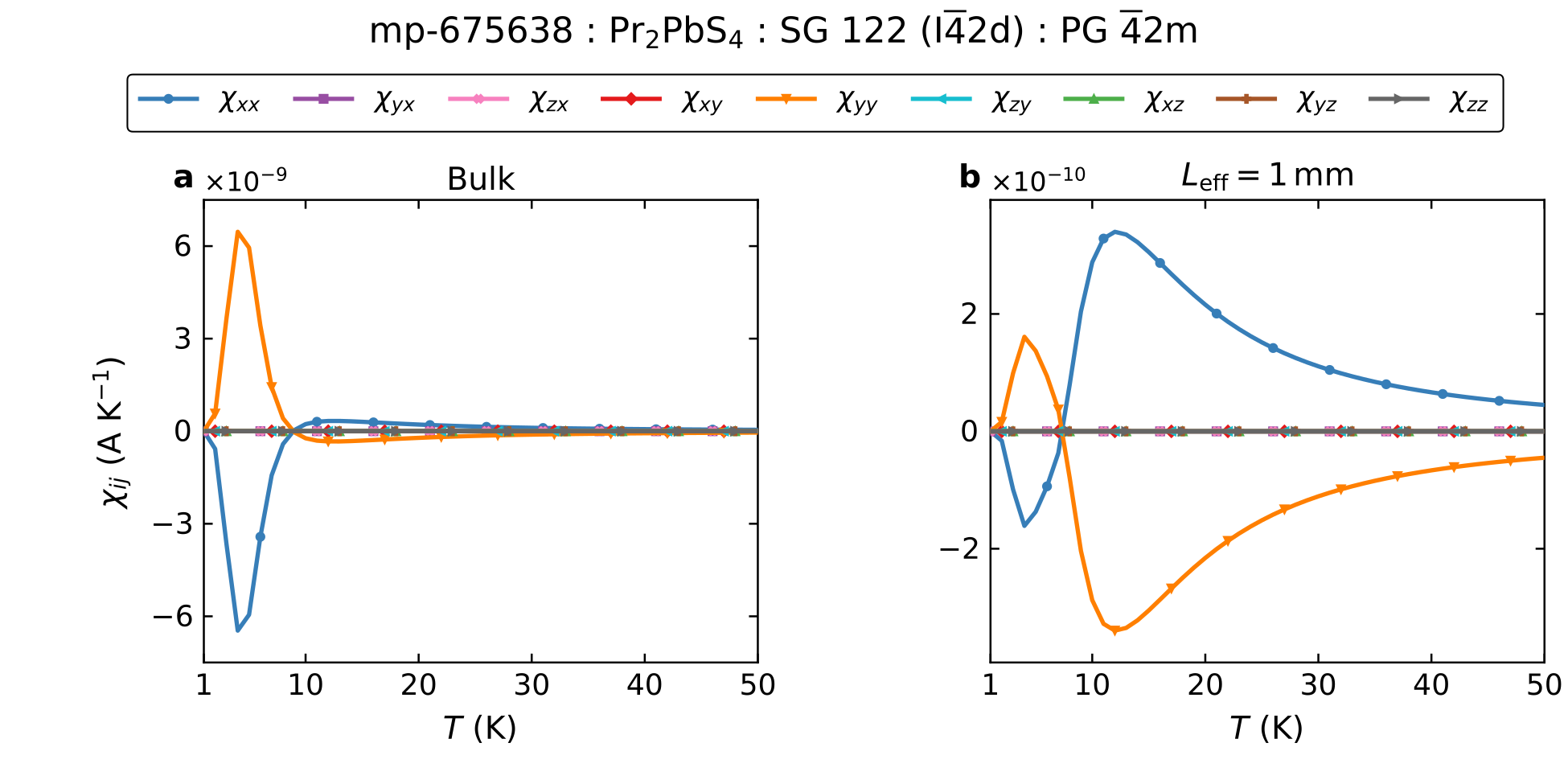}
  \caption{Temperature dependence of the phonon magnetic  susceptibility  of $\mathrm{Pr_{2}PbS_{4}}$ (\texttt{mp-675638}) in SG 122 (see Table~\ref{tab:ideal-transport}). The left and right panels show the nine signed components of $\chi_{ij}$ for bulk and $L_{\rm eff} = 1$\,mm, respectively. Colors and markers distinguish the tensor components.}
  \label{fig:ideal-chi-mp-675638}
  \end{figure}

\begin{figure}[!p]
  \centering
  \includegraphics[width=\linewidth]{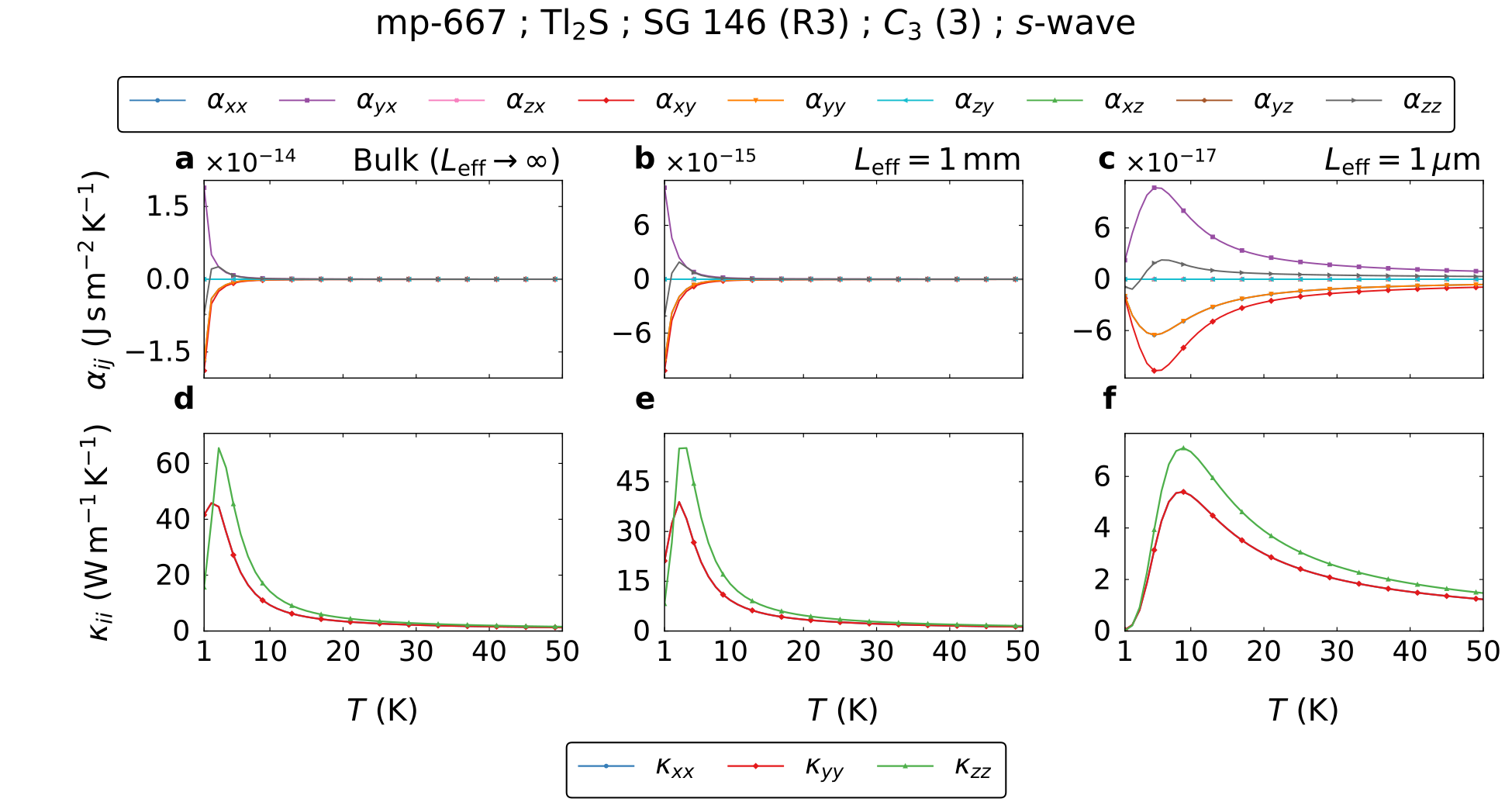}
  \caption{Temperature dependence of the phonon Edelstein susceptibility and lattice thermal conductivity of $\mathrm{Tl_{2}S}$ (\texttt{mp-667}) in SG 146 (see Table~\ref{tab:ideal-transport}). (a)--(c) Signed components of the phonon Edelstein tensor $\alpha_{ij}$ for bulk, $L_{\rm eff} = 1$\,mm, and $L_{\rm eff} = 1$\,$\mu$m, respectively. (d)--(f) Diagonal lattice thermal conductivity components $\kappa_{xx}$, $\kappa_{yy}$, and $\kappa_{zz}$ for the same sizes. Colors and markers distinguish the tensor components.}
  \label{fig:response-mp-667}
  \end{figure}

\begin{figure}[!p]
  \centering
  \includegraphics[width=\linewidth]{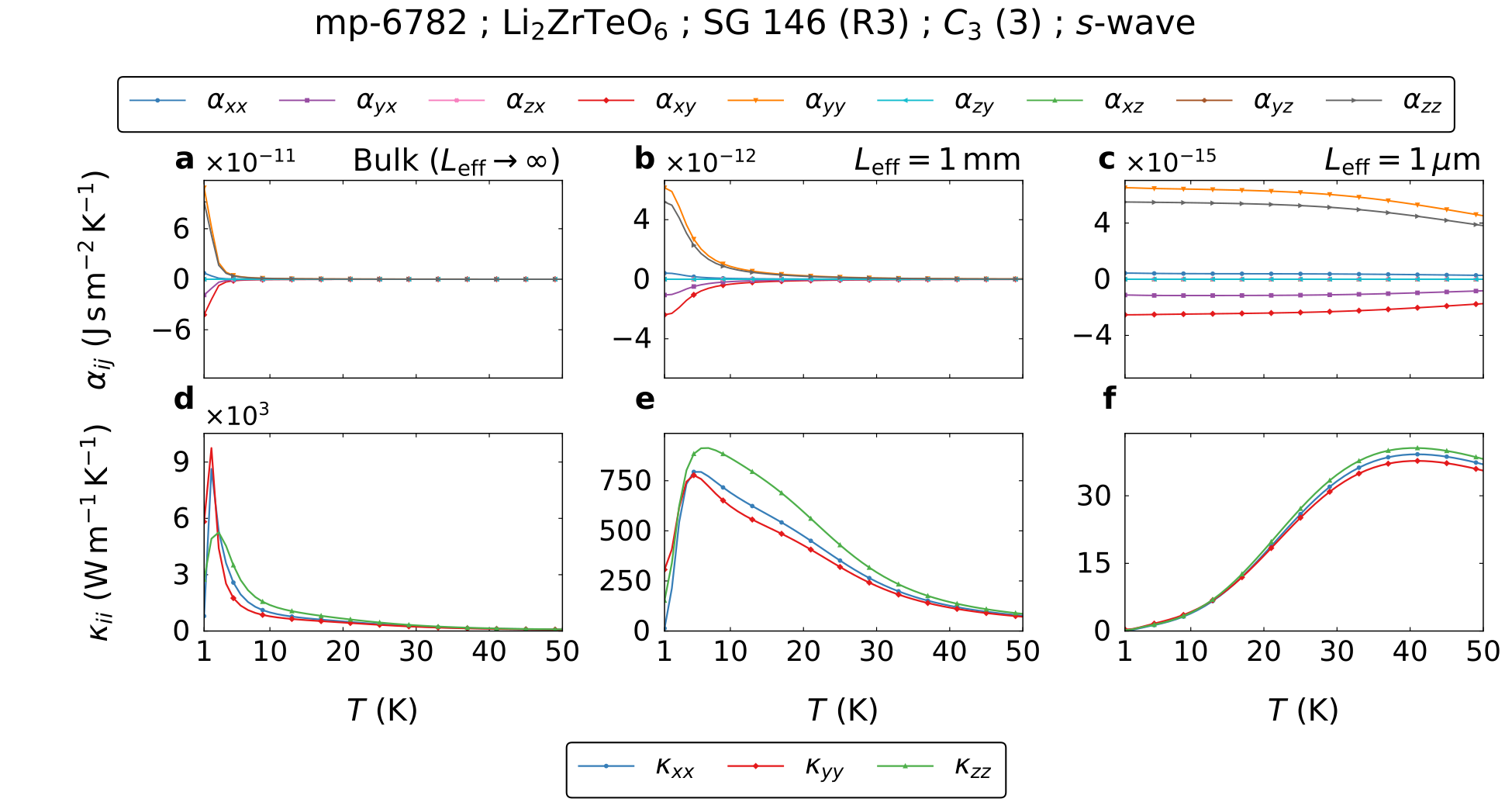}
  \caption{Temperature dependence of the phonon Edelstein susceptibility and lattice thermal conductivity of $\mathrm{Li_{2}ZrTeO_{6}}$ (\texttt{mp-6782}) in SG 146 (see Table~\ref{tab:ideal-transport}). (a)--(c) Signed components of the phonon Edelstein tensor $\alpha_{ij}$ for bulk, $L_{\rm eff} = 1$\,mm, and $L_{\rm eff} = 1$\,$\mu$m, respectively. (d)--(f) Diagonal lattice thermal conductivity components $\kappa_{xx}$, $\kappa_{yy}$, and $\kappa_{zz}$ for the same sizes. Colors and markers distinguish the tensor components.}
  \label{fig:response-mp-6782}
  \end{figure}

\begin{figure}[!p]
  \centering
  \includegraphics[width=\linewidth]{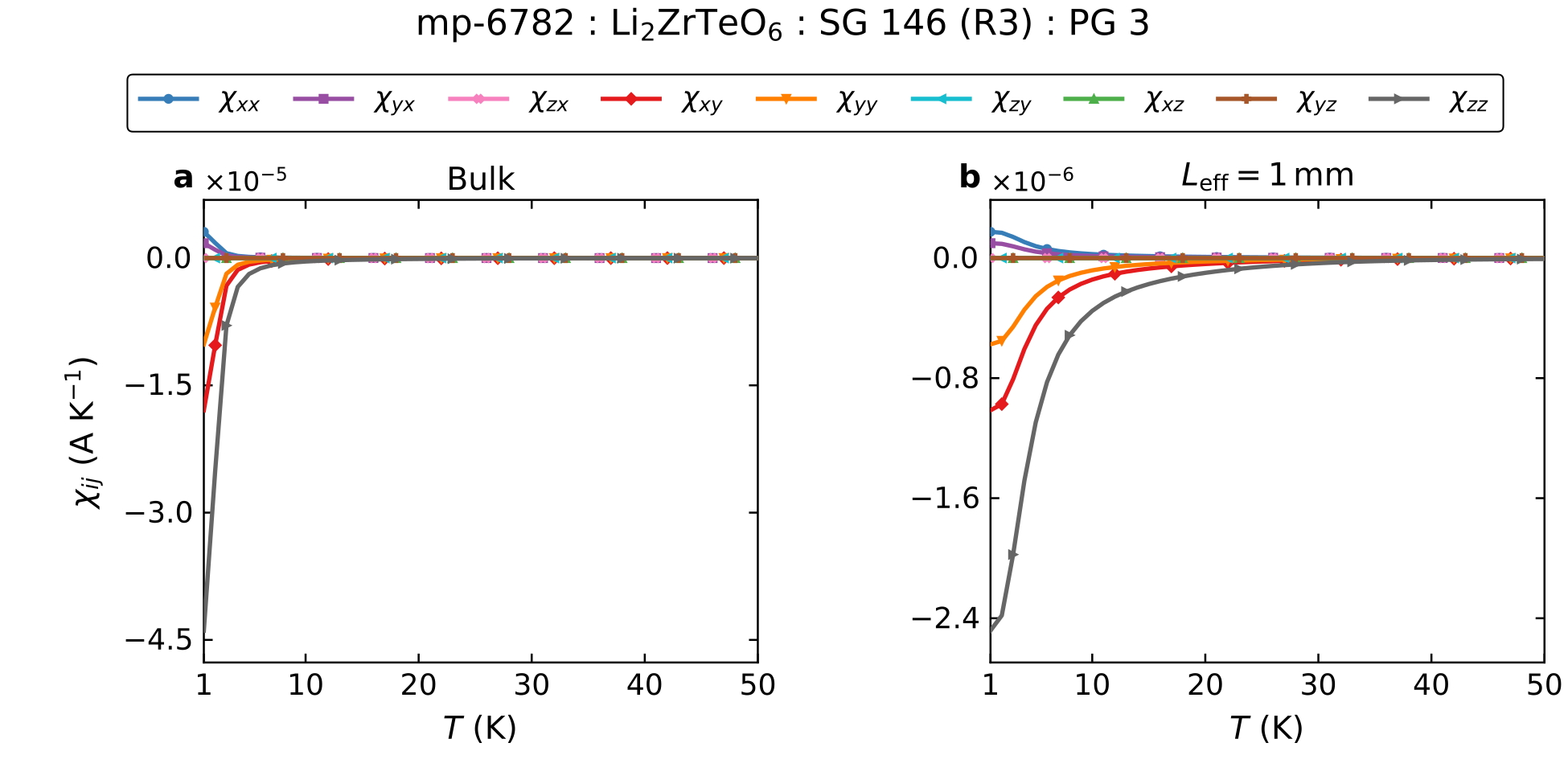}
  \caption{Temperature dependence of the phonon magnetic  susceptibility  of $\mathrm{Li_{2}ZrTeO_{6}}$ (\texttt{mp-6782}) in SG 146 (see Table~\ref{tab:ideal-transport}). The left and right panels show the nine signed components of $\chi_{ij}$ for bulk and $L_{\rm eff} = 1$\,mm, respectively. Colors and markers distinguish the tensor components.}
  \label{fig:ideal-chi-mp-6782}
  \end{figure}

\begin{figure}[!p]
  \centering
  \includegraphics[width=\linewidth]{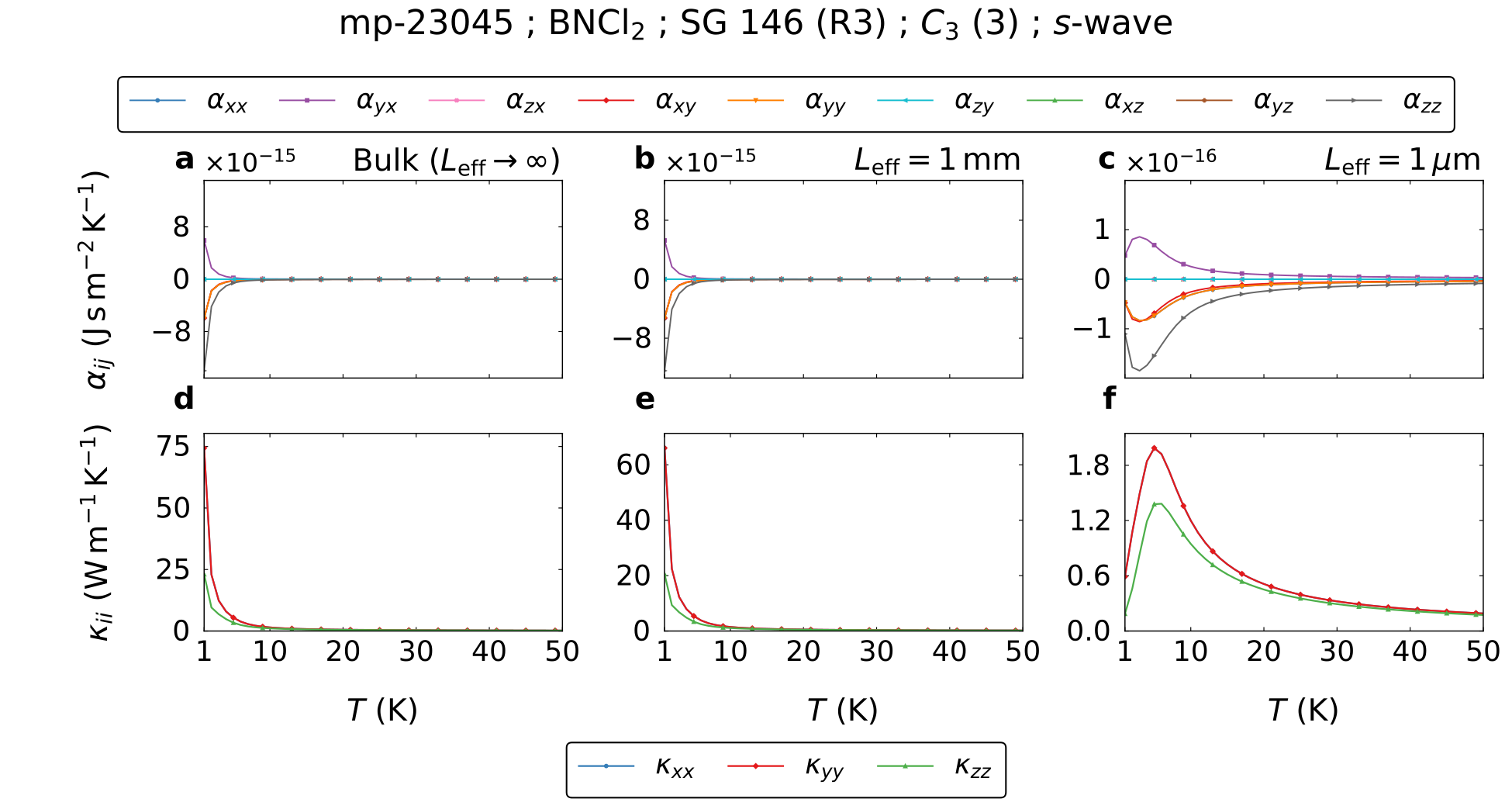}
  \caption{Temperature dependence of the phonon Edelstein susceptibility and lattice thermal conductivity of $\mathrm{BNCl_{2}}$ (\texttt{mp-23045}) in SG 146 (see Table~\ref{tab:ideal-transport}). (a)--(c) Signed components of the phonon Edelstein tensor $\alpha_{ij}$ for bulk, $L_{\rm eff} = 1$\,mm, and $L_{\rm eff} = 1$\,$\mu$m, respectively. (d)--(f) Diagonal lattice thermal conductivity components $\kappa_{xx}$, $\kappa_{yy}$, and $\kappa_{zz}$ for the same sizes. Colors and markers distinguish the tensor components.}
  \label{fig:response-mp-23045}
  \end{figure}

\begin{figure}[!p]
  \centering
  \includegraphics[width=\linewidth]{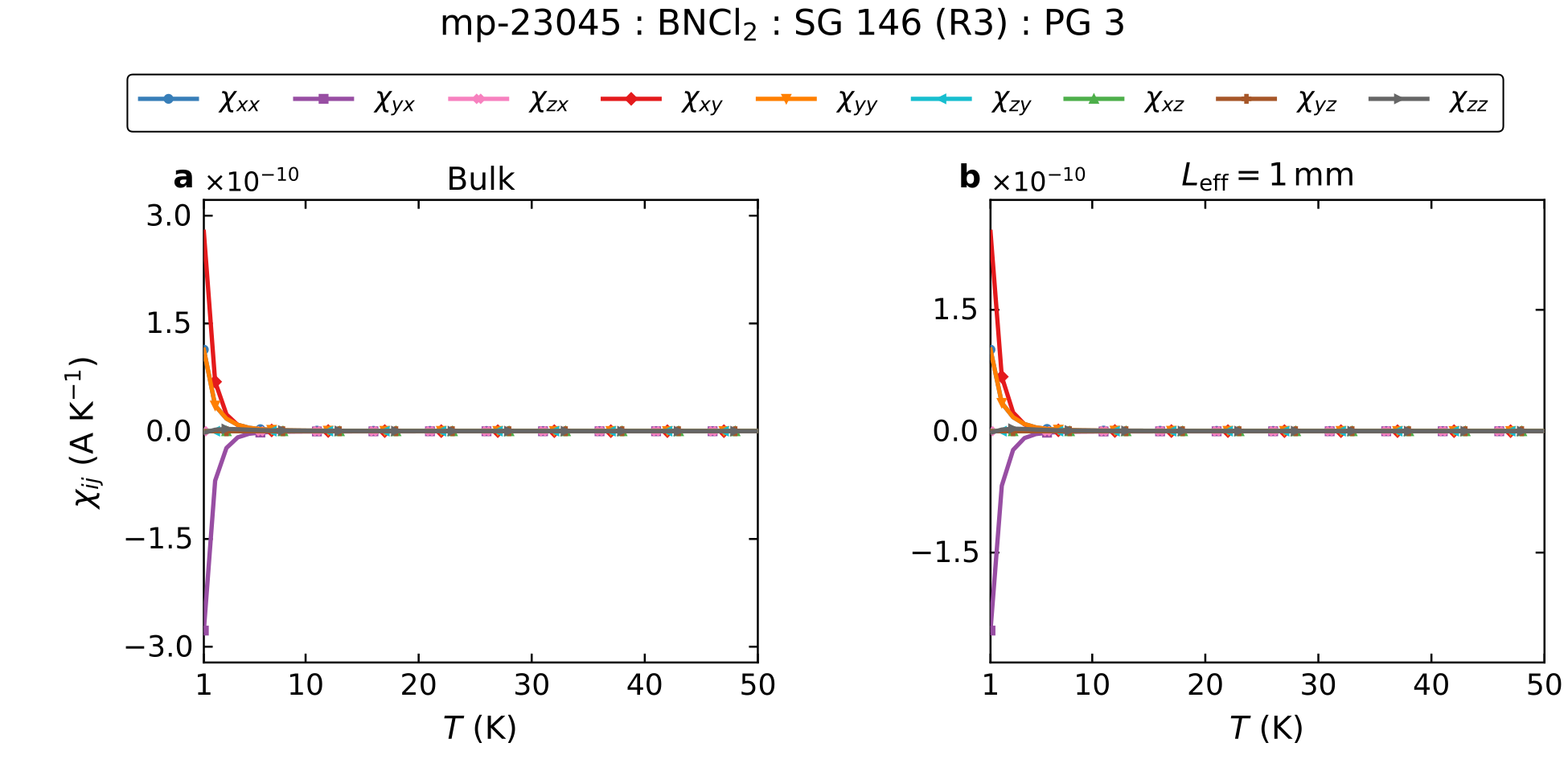}
  \caption{Temperature dependence of the phonon magnetic  susceptibility  of $\mathrm{BNCl_{2}}$ (\texttt{mp-23045}) in SG 146 (see Table~\ref{tab:ideal-transport}). The left and right panels show the nine signed components of $\chi_{ij}$ for bulk and $L_{\rm eff} = 1$\,mm, respectively. Colors and markers distinguish the tensor components.}
  \label{fig:ideal-chi-mp-23045}
  \end{figure}

\begin{figure}[!p]
  \centering
  \includegraphics[width=\linewidth]{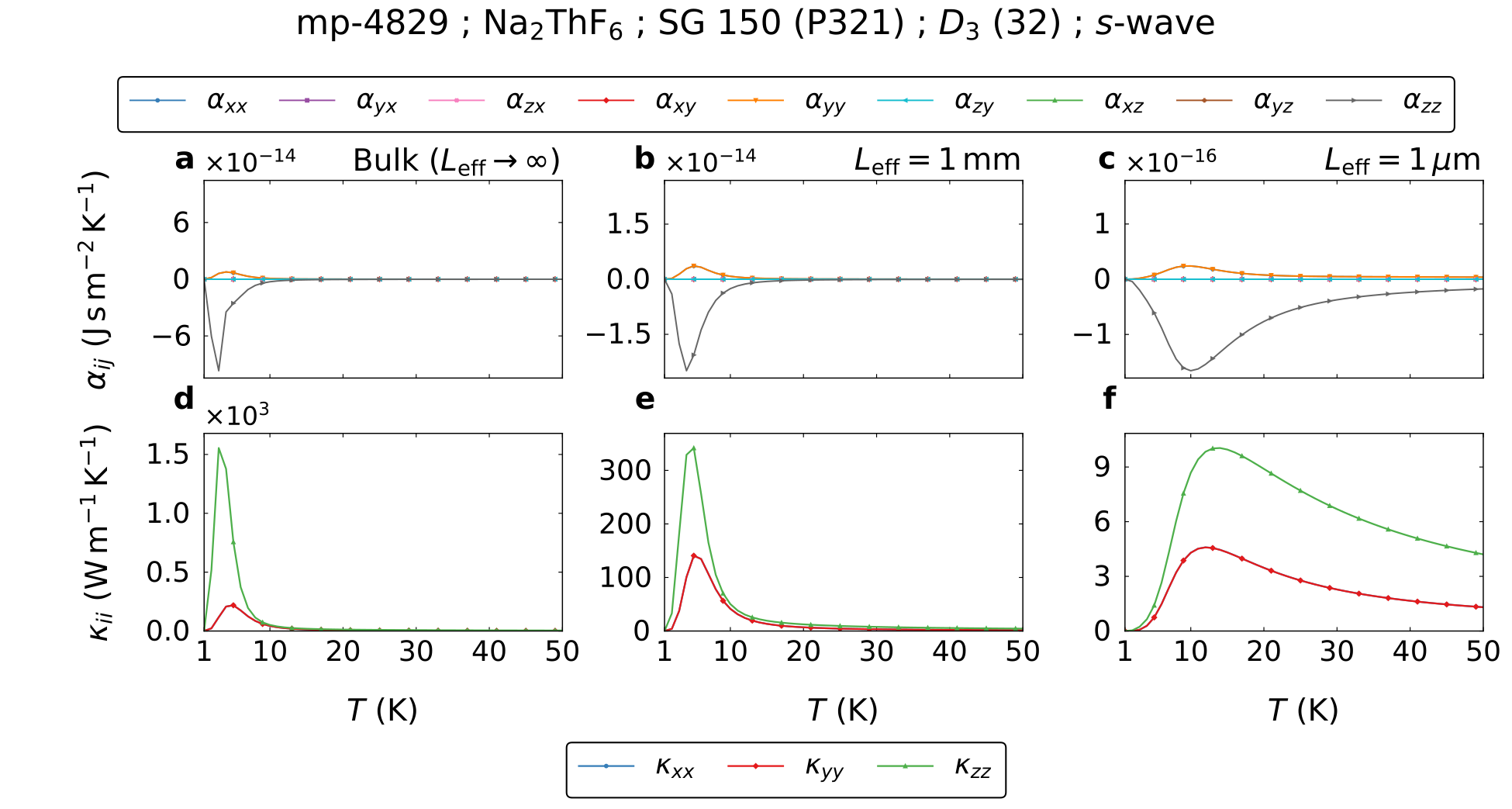}
  \caption{Temperature dependence of the phonon Edelstein susceptibility and lattice thermal conductivity of $\mathrm{Na_{2}ThF_{6}}$ (\texttt{mp-4829}) in SG 150 (see Table~\ref{tab:ideal-transport}). (a)--(c) Signed components of the phonon Edelstein tensor $\alpha_{ij}$ for bulk, $L_{\rm eff} = 1$\,mm, and $L_{\rm eff} = 1$\,$\mu$m, respectively. (d)--(f) Diagonal lattice thermal conductivity components $\kappa_{xx}$, $\kappa_{yy}$, and $\kappa_{zz}$ for the same sizes. Colors and markers distinguish the tensor components.}
  \label{fig:response-mp-4829}
  \end{figure}

\begin{figure}[!p]
  \centering
  \includegraphics[width=\linewidth]{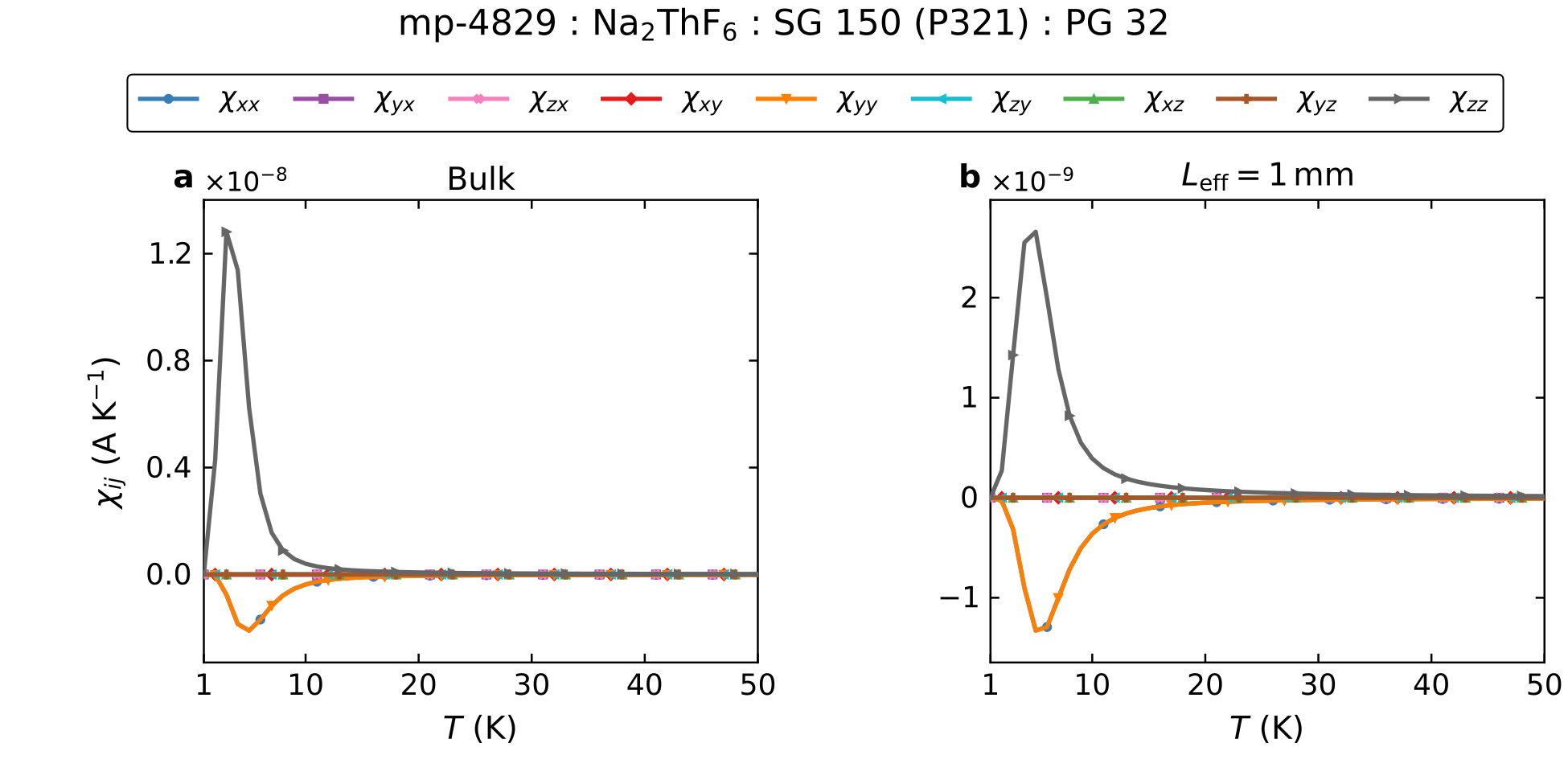}
  \caption{Temperature dependence of the phonon magnetic  susceptibility  of $\mathrm{Na_{2}ThF_{6}}$ (\texttt{mp-4829}) in SG 150 (see Table~\ref{tab:ideal-transport}). The left and right panels show the nine signed components of $\chi_{ij}$ for bulk and $L_{\rm eff} = 1$\,mm, respectively. Colors and markers distinguish the tensor components.}
  \label{fig:ideal-chi-mp-4829}
  \end{figure}

\begin{figure}[!p]
  \centering
  \includegraphics[width=\linewidth]{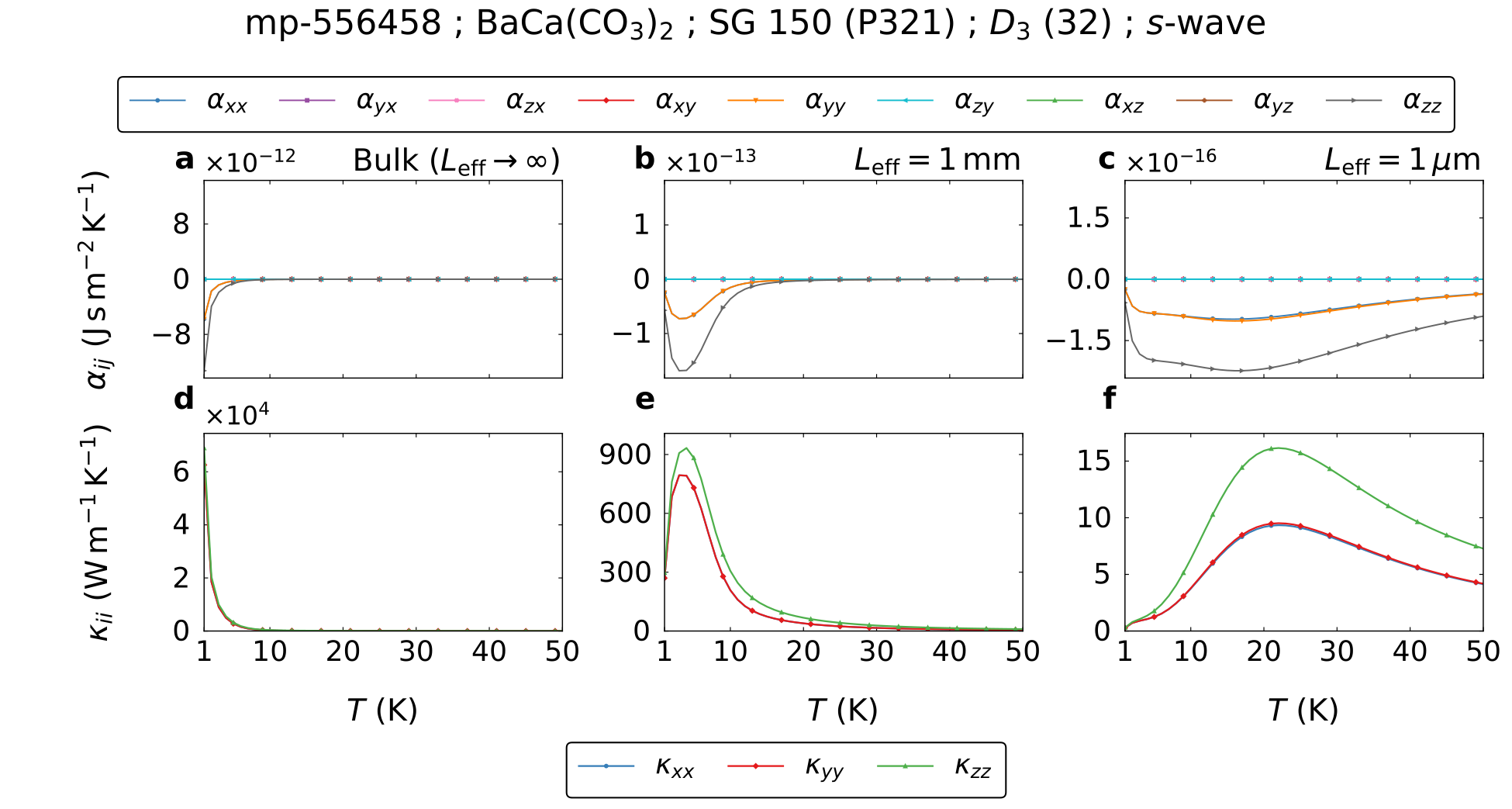}
  \caption{Temperature dependence of the phonon Edelstein susceptibility and lattice thermal conductivity of $\mathrm{BaCa(CO_{3})_{2}}$ (\texttt{mp-556458}) in SG 150 (see Table~\ref{tab:ideal-transport}). (a)--(c) Signed components of the phonon Edelstein tensor $\alpha_{ij}$ for bulk, $L_{\rm eff} = 1$\,mm, and $L_{\rm eff} = 1$\,$\mu$m, respectively. (d)--(f) Diagonal lattice thermal conductivity components $\kappa_{xx}$, $\kappa_{yy}$, and $\kappa_{zz}$ for the same sizes. Colors and markers distinguish the tensor components.}
  \label{fig:response-mp-556458}
  \end{figure}

\begin{figure}[!p]
  \centering
  \includegraphics[width=\linewidth]{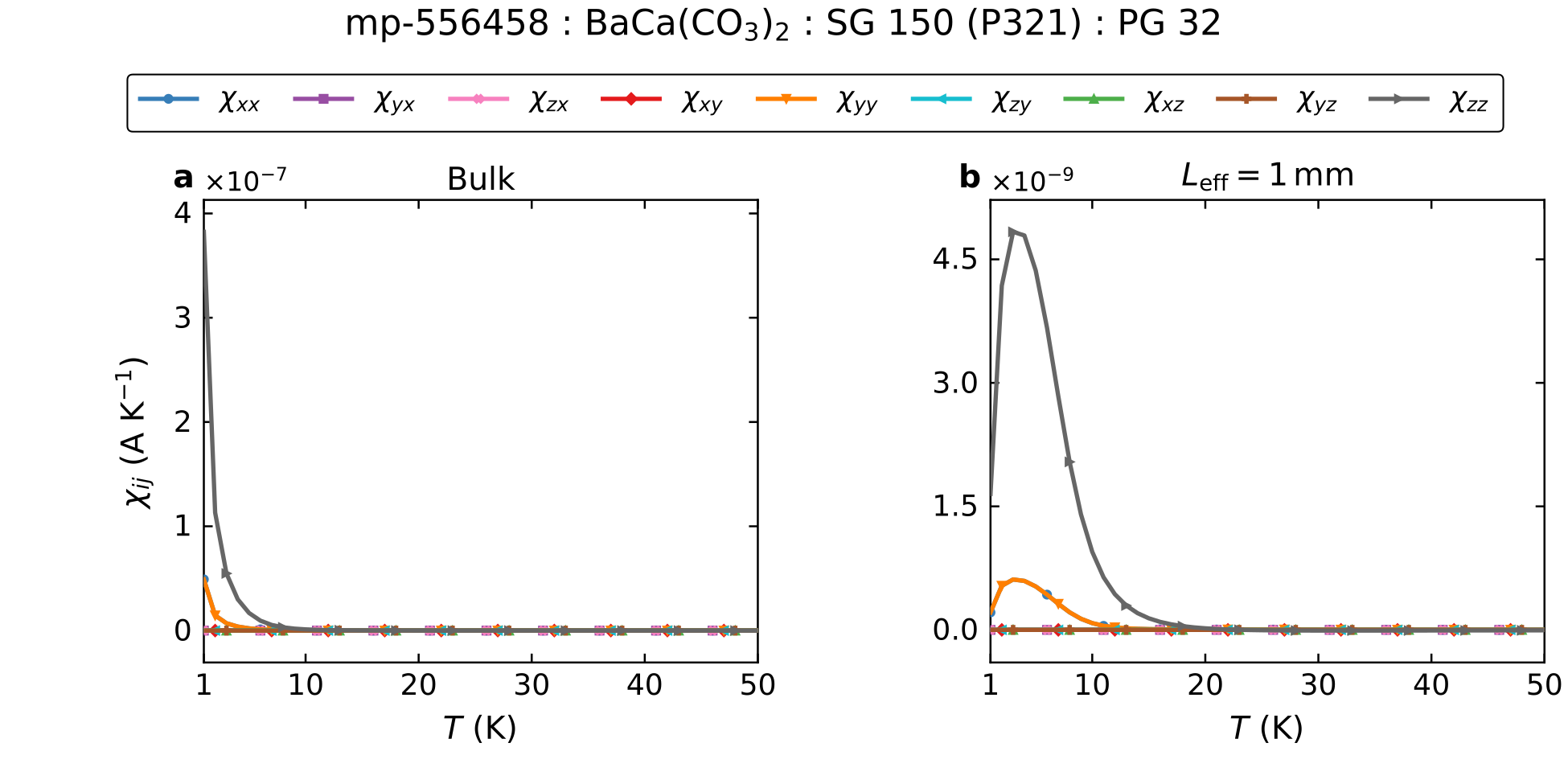}
  \caption{Temperature dependence of the phonon magnetic  susceptibility  of $\mathrm{BaCa(CO_{3})_{2}}$ (\texttt{mp-556458}) in SG 150 (see Table~\ref{tab:ideal-transport}). The left and right panels show the nine signed components of $\chi_{ij}$ for bulk and $L_{\rm eff} = 1$\,mm, respectively. Colors and markers distinguish the tensor components.}
  \label{fig:ideal-chi-mp-556458}
  \end{figure}

\begin{figure}[!p]
  \centering
  \includegraphics[width=\linewidth]{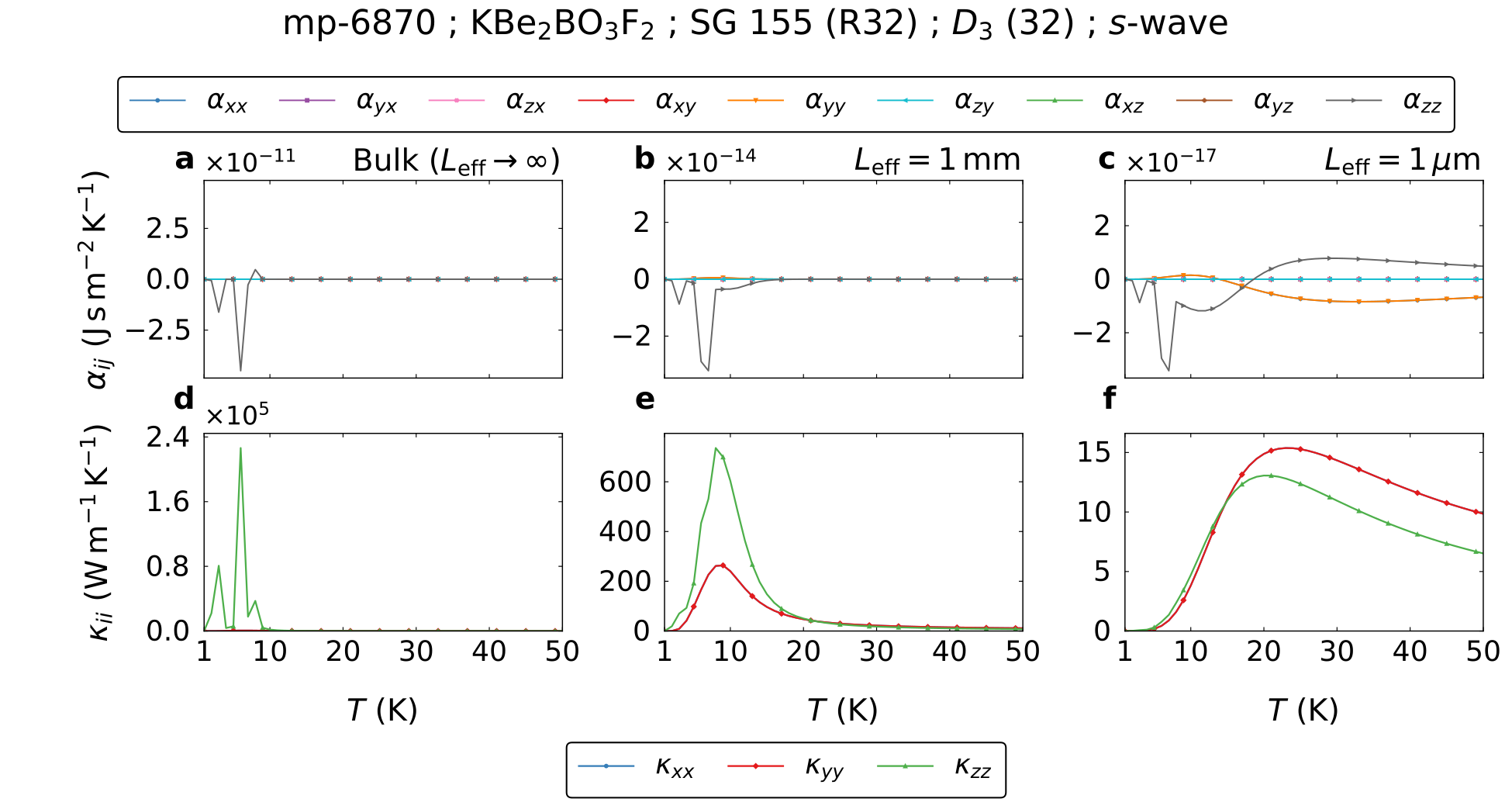}
  \caption{Temperature dependence of the phonon Edelstein susceptibility and lattice thermal conductivity of $\mathrm{KBe_{2}BO_{3}F_{2}}$ (\texttt{mp-6870}) in SG 155 (see Table~\ref{tab:ideal-transport}). (a)--(c) Signed components of the phonon Edelstein tensor $\alpha_{ij}$ for bulk, $L_{\rm eff} = 1$\,mm, and $L_{\rm eff} = 1$\,$\mu$m, respectively. (d)--(f) Diagonal lattice thermal conductivity components $\kappa_{xx}$, $\kappa_{yy}$, and $\kappa_{zz}$ for the same sizes. Colors and markers distinguish the tensor components.}
  \label{fig:response-mp-6870}
  \end{figure}

\begin{figure}[!p]
  \centering
  \includegraphics[width=\linewidth]{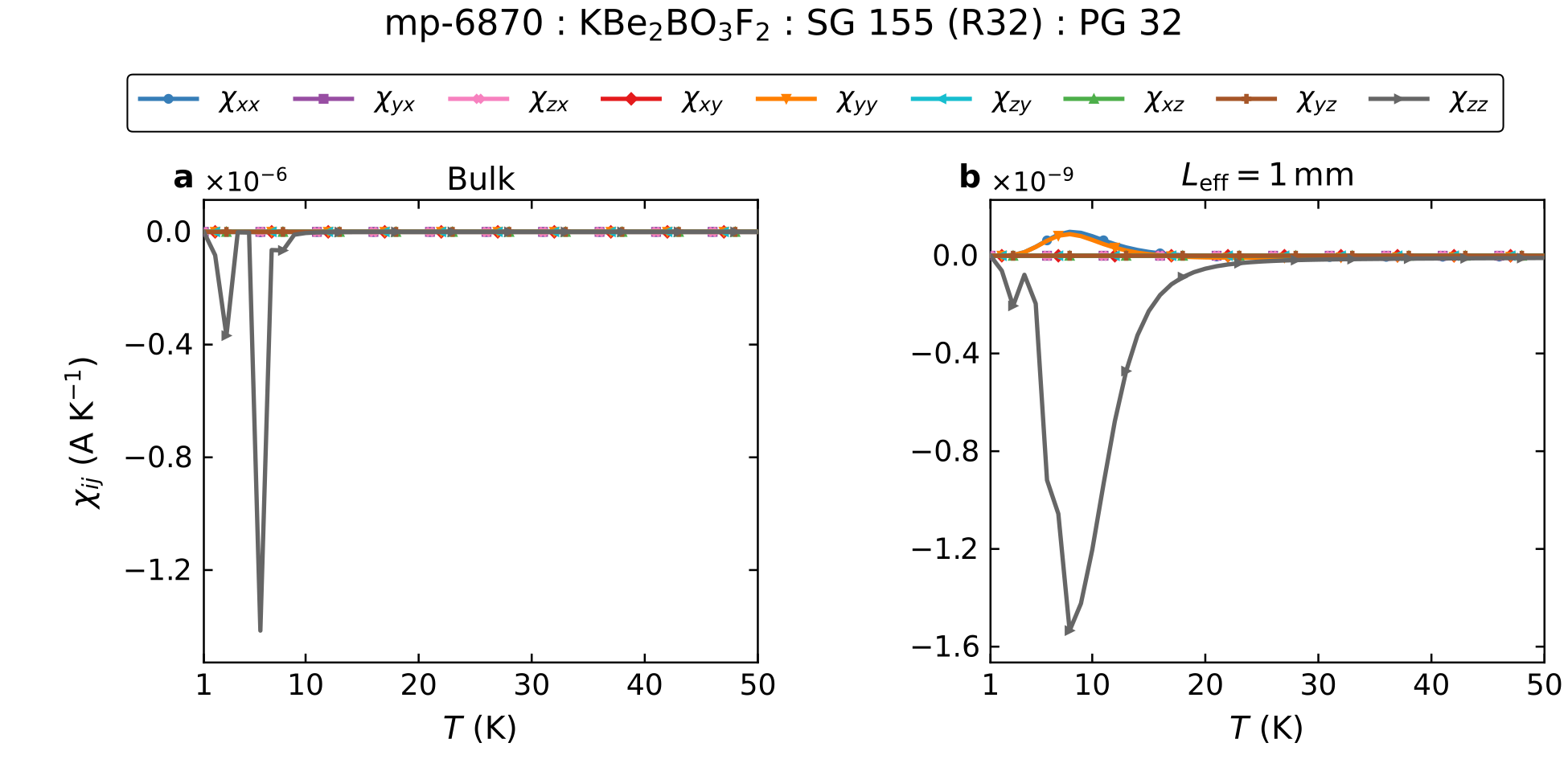}
  \caption{Temperature dependence of the phonon magnetic  susceptibility  of $\mathrm{KBe_{2}BO_{3}F_{2}}$ (\texttt{mp-6870}) in SG 155 (see Table~\ref{tab:ideal-transport}). The left and right panels show the nine signed components of $\chi_{ij}$ for bulk and $L_{\rm eff} = 1$\,mm, respectively. Colors and markers distinguish the tensor components.}
  \label{fig:ideal-chi-mp-6870}
  \end{figure}

\begin{figure}[!p]
  \centering
  \includegraphics[width=\linewidth]{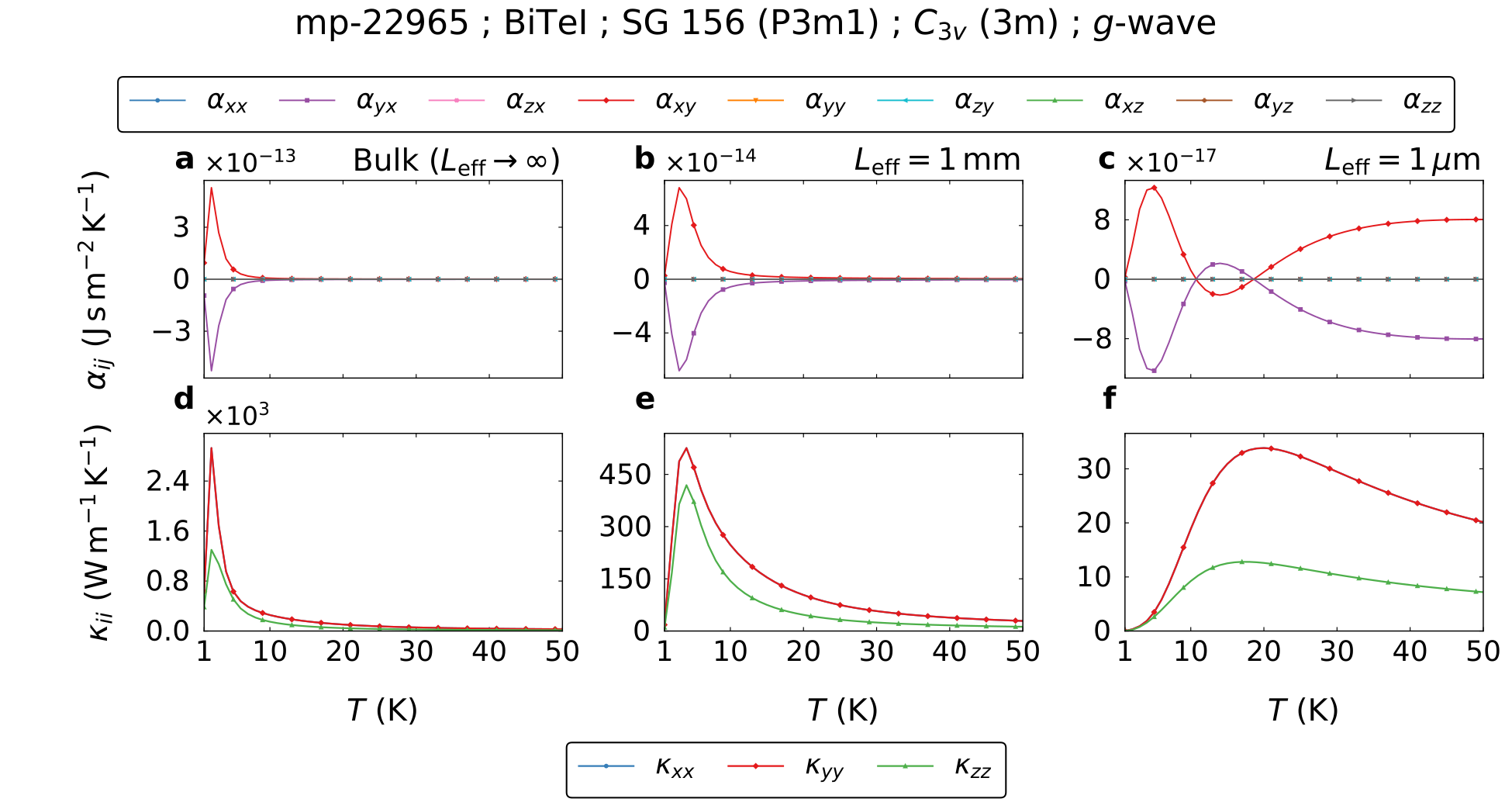}
  \caption{Temperature dependence of the phonon Edelstein susceptibility and lattice thermal conductivity of $\mathrm{BiTeI}$ (\texttt{mp-22965}) in SG 156 (see Table~\ref{tab:ideal-transport}). (a)--(c) Signed components of the phonon Edelstein tensor $\alpha_{ij}$ for bulk, $L_{\rm eff} = 1$\,mm, and $L_{\rm eff} = 1$\,$\mu$m, respectively. (d)--(f) Diagonal lattice thermal conductivity components $\kappa_{xx}$, $\kappa_{yy}$, and $\kappa_{zz}$ for the same sizes. Colors and markers distinguish the tensor components.}
  \label{fig:response-mp-22965}
  \end{figure}

\begin{figure}[!p]
  \centering
  \includegraphics[width=\linewidth]{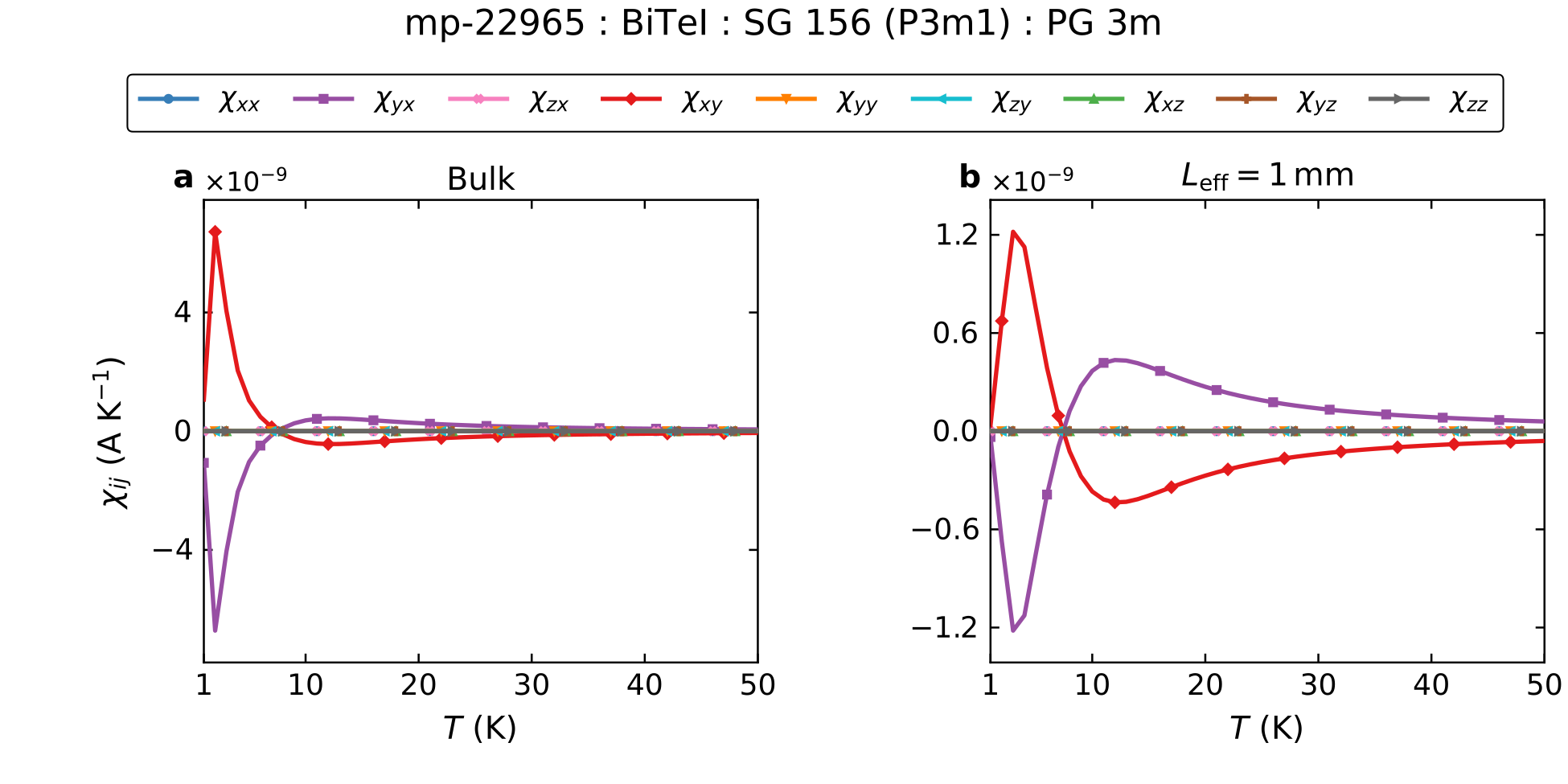}
  \caption{Temperature dependence of the phonon magnetic  susceptibility  of $\mathrm{BiTeI}$ (\texttt{mp-22965}) in SG 156 (see Table~\ref{tab:ideal-transport}). The left and right panels show the nine signed components of $\chi_{ij}$ for bulk and $L_{\rm eff} = 1$\,mm, respectively. Colors and markers distinguish the tensor components.}
  \label{fig:ideal-chi-mp-22965}
  \end{figure}

\begin{figure}[!p]
  \centering
  \includegraphics[width=\linewidth]{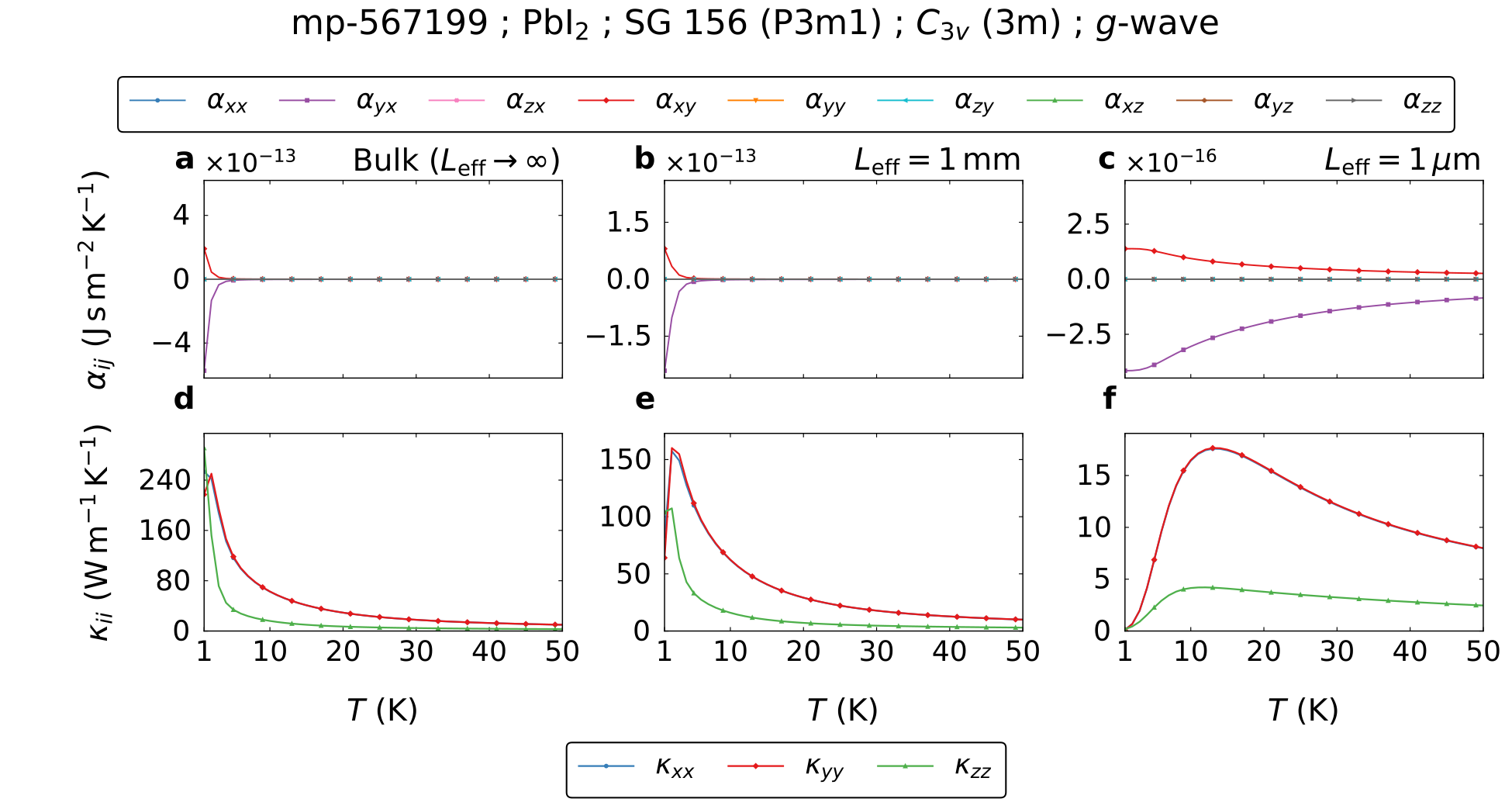}
  \caption{Temperature dependence of the phonon Edelstein susceptibility and lattice thermal conductivity of $\mathrm{PbI_{2}}$ (\texttt{mp-567199}) in SG 156 (see Table~\ref{tab:ideal-transport}). (a)--(c) Signed components of the phonon Edelstein tensor $\alpha_{ij}$ for bulk, $L_{\rm eff} = 1$\,mm, and $L_{\rm eff} = 1$\,$\mu$m, respectively. (d)--(f) Diagonal lattice thermal conductivity components $\kappa_{xx}$, $\kappa_{yy}$, and $\kappa_{zz}$ for the same sizes. Colors and markers distinguish the tensor components.}
  \label{fig:response-mp-567199}
  \end{figure}

\begin{figure}[!p]
  \centering
  \includegraphics[width=\linewidth]{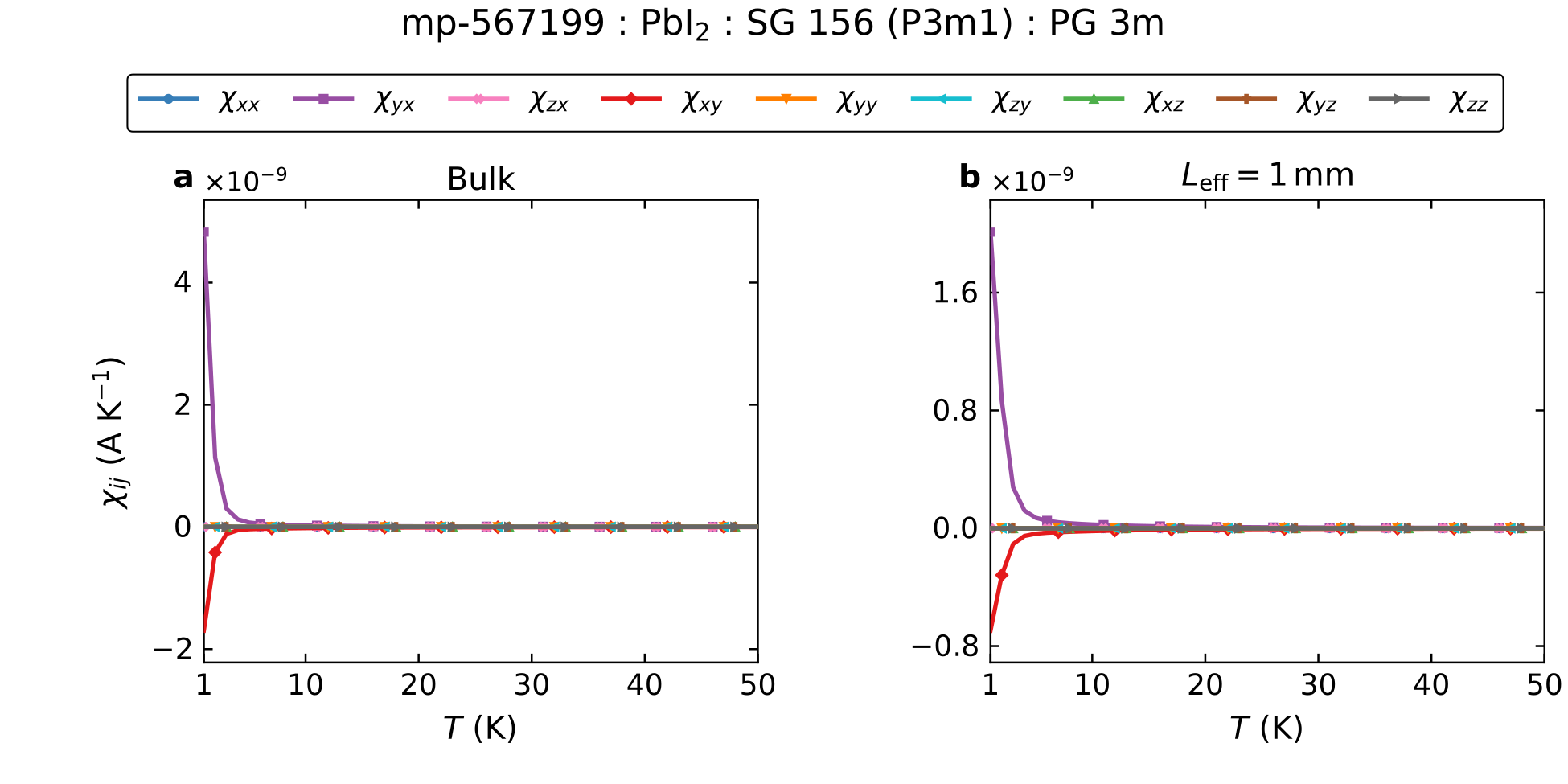}
  \caption{Temperature dependence of the phonon magnetic  susceptibility  of $\mathrm{PbI_{2}}$ (\texttt{mp-567199}) in SG 156 (see Table~\ref{tab:ideal-transport}). The left and right panels show the nine signed components of $\chi_{ij}$ for bulk and $L_{\rm eff} = 1$\,mm, respectively. Colors and markers distinguish the tensor components.}
  \label{fig:ideal-chi-mp-567199}
  \end{figure}

\begin{figure}[!p]
  \centering
  \includegraphics[width=\linewidth]{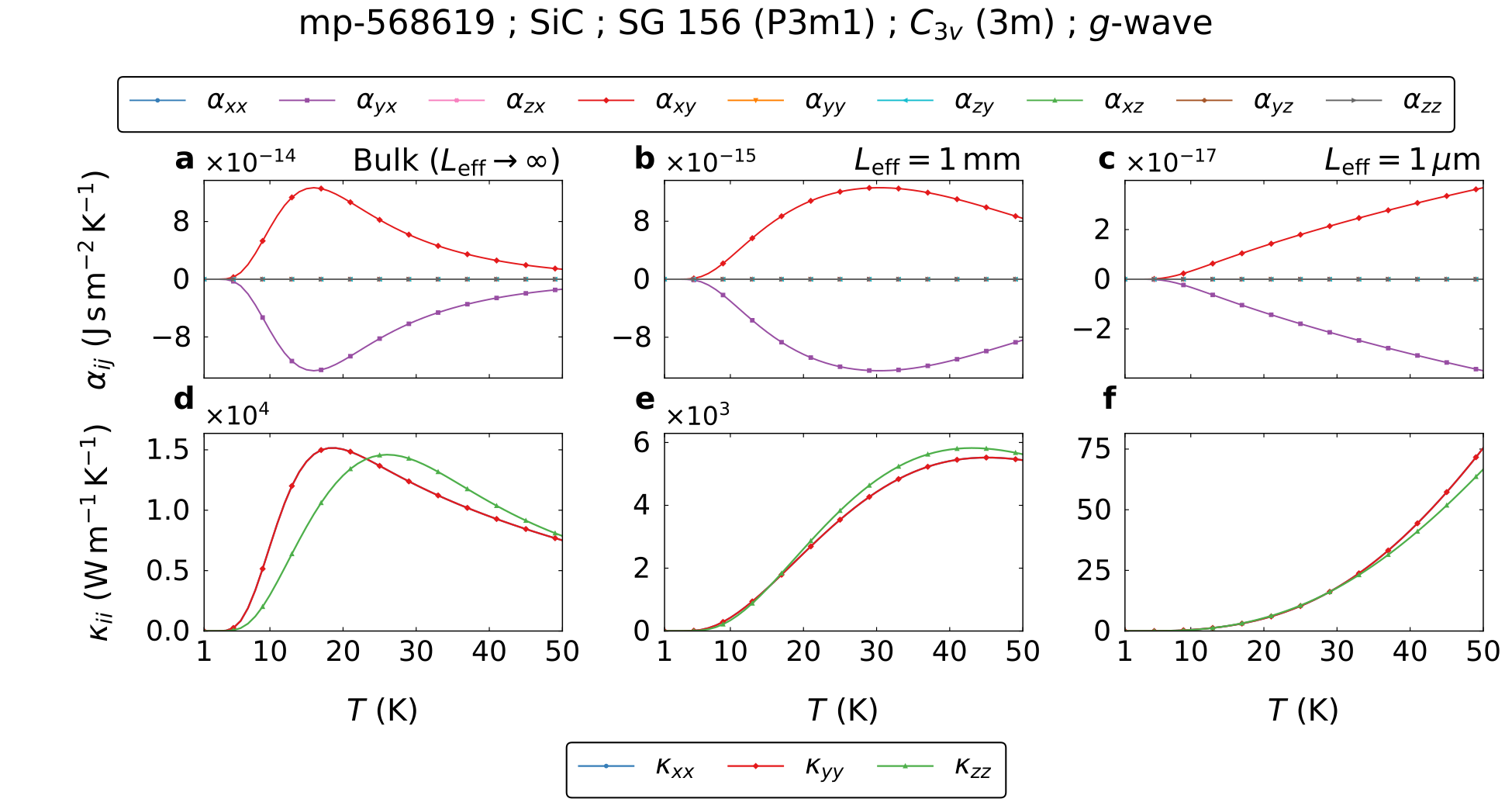}
  \caption{Temperature dependence of the phonon Edelstein susceptibility and lattice thermal conductivity of $\mathrm{SiC}$ (\texttt{mp-568619}) in SG 156 (see Table~\ref{tab:ideal-transport}). (a)--(c) Signed components of the phonon Edelstein tensor $\alpha_{ij}$ for bulk, $L_{\rm eff} = 1$\,mm, and $L_{\rm eff} = 1$\,$\mu$m, respectively. (d)--(f) Diagonal lattice thermal conductivity components $\kappa_{xx}$, $\kappa_{yy}$, and $\kappa_{zz}$ for the same sizes. Colors and markers distinguish the tensor components.}
  \label{fig:response-mp-568619}
  \end{figure}

\begin{figure}[!p]
  \centering
  \includegraphics[width=\linewidth]{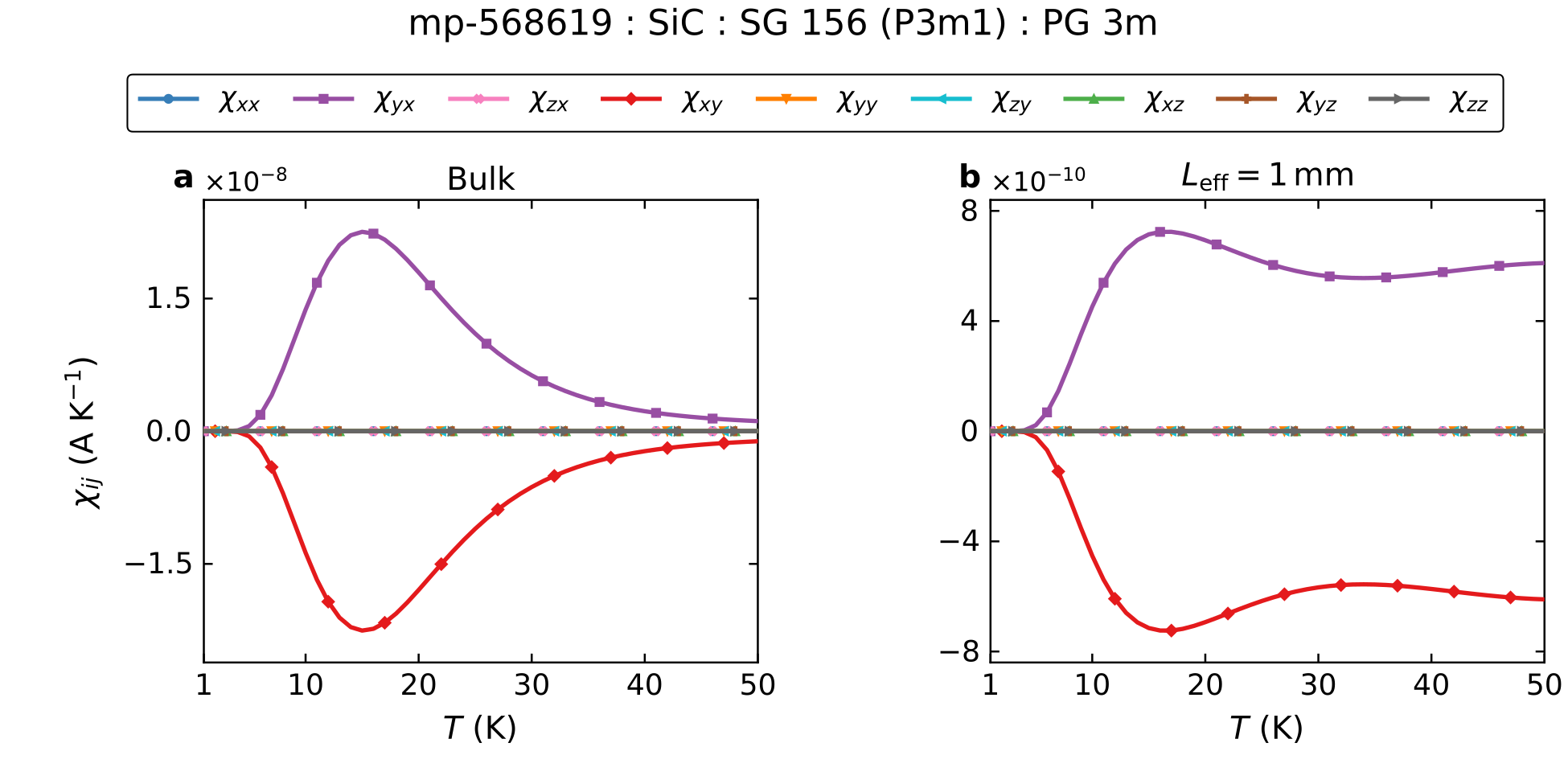}
  \caption{Temperature dependence of the phonon magnetic  susceptibility  of $\mathrm{SiC}$ (\texttt{mp-568619}) in SG 156 (see Table~\ref{tab:ideal-transport}). The left and right panels show the nine signed components of $\chi_{ij}$ for bulk and $L_{\rm eff} = 1$\,mm, respectively. Colors and markers distinguish the tensor components.}
  \label{fig:ideal-chi-mp-568619}
  \end{figure}

\begin{figure}[!p]
  \centering
  \includegraphics[width=\linewidth]{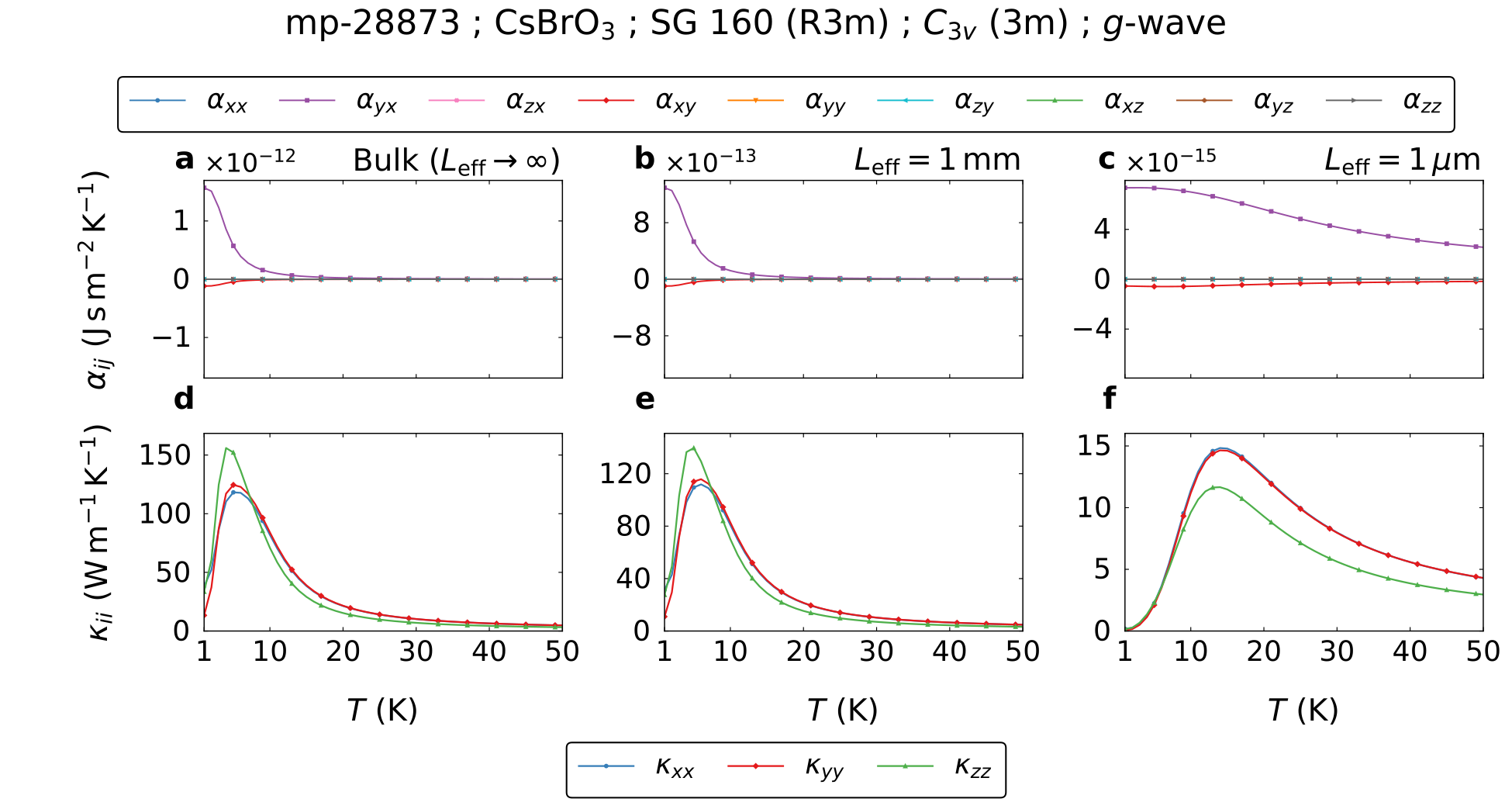}
  \caption{Temperature dependence of the phonon Edelstein susceptibility and lattice thermal conductivity of $\mathrm{CsBrO_{3}}$ (\texttt{mp-28873}) in SG 160 (see Table~\ref{tab:ideal-transport}). (a)--(c) Signed components of the phonon Edelstein tensor $\alpha_{ij}$ for bulk, $L_{\rm eff} = 1$\,mm, and $L_{\rm eff} = 1$\,$\mu$m, respectively. (d)--(f) Diagonal lattice thermal conductivity components $\kappa_{xx}$, $\kappa_{yy}$, and $\kappa_{zz}$ for the same sizes. Colors and markers distinguish the tensor components.}
  \label{fig:response-mp-28873}
  \end{figure}

\begin{figure}[!p]
  \centering
  \includegraphics[width=\linewidth]{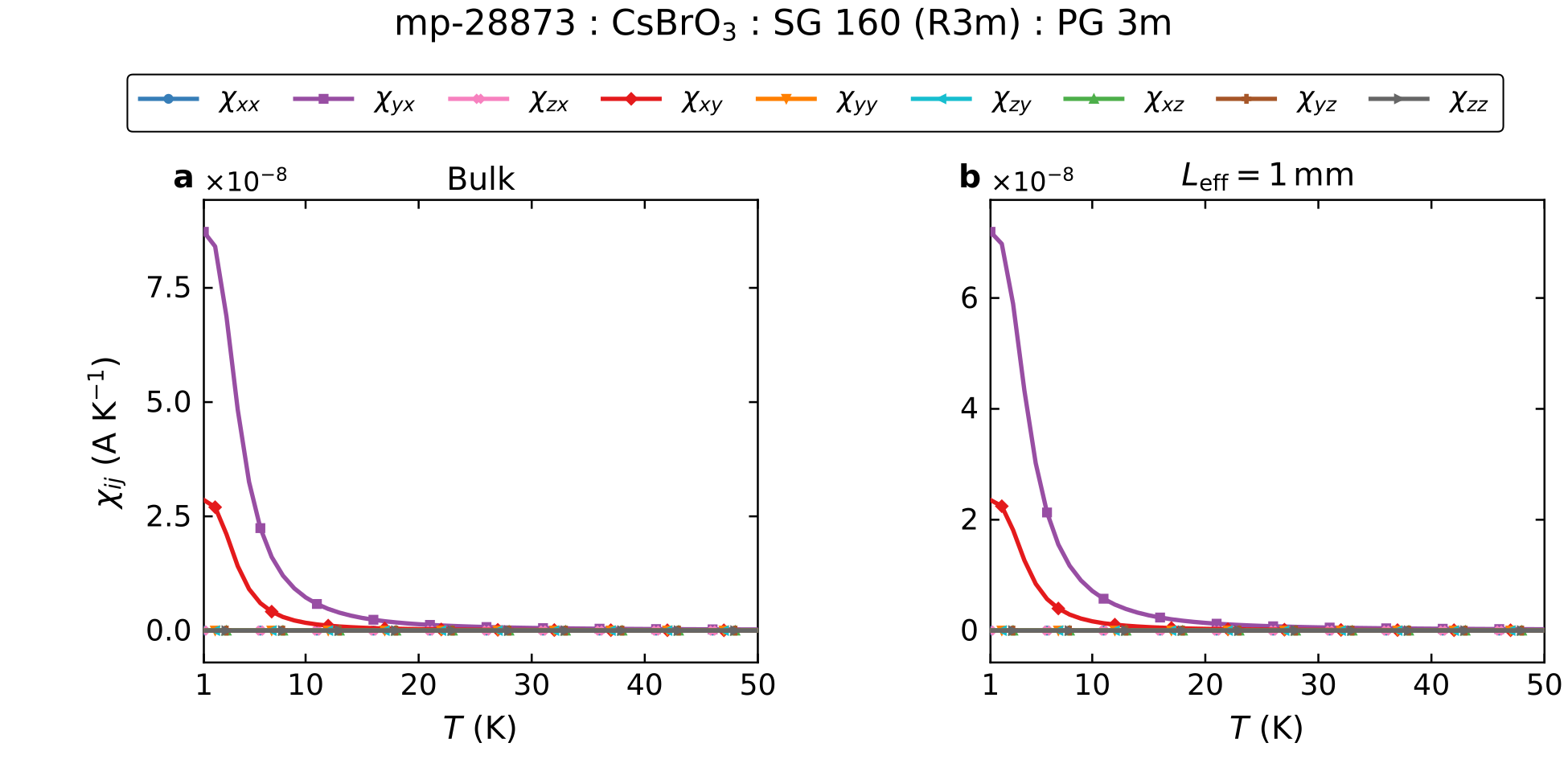}
  \caption{Temperature dependence of the phonon magnetic  susceptibility  of $\mathrm{CsBrO_{3}}$ (\texttt{mp-28873}) in SG 160 (see Table~\ref{tab:ideal-transport}). The left and right panels show the nine signed components of $\chi_{ij}$ for bulk and $L_{\rm eff} = 1$\,mm, respectively. Colors and markers distinguish the tensor components.}
  \label{fig:ideal-chi-mp-28873}
  \end{figure}

\begin{figure}[!p]
  \centering
  \includegraphics[width=\linewidth]{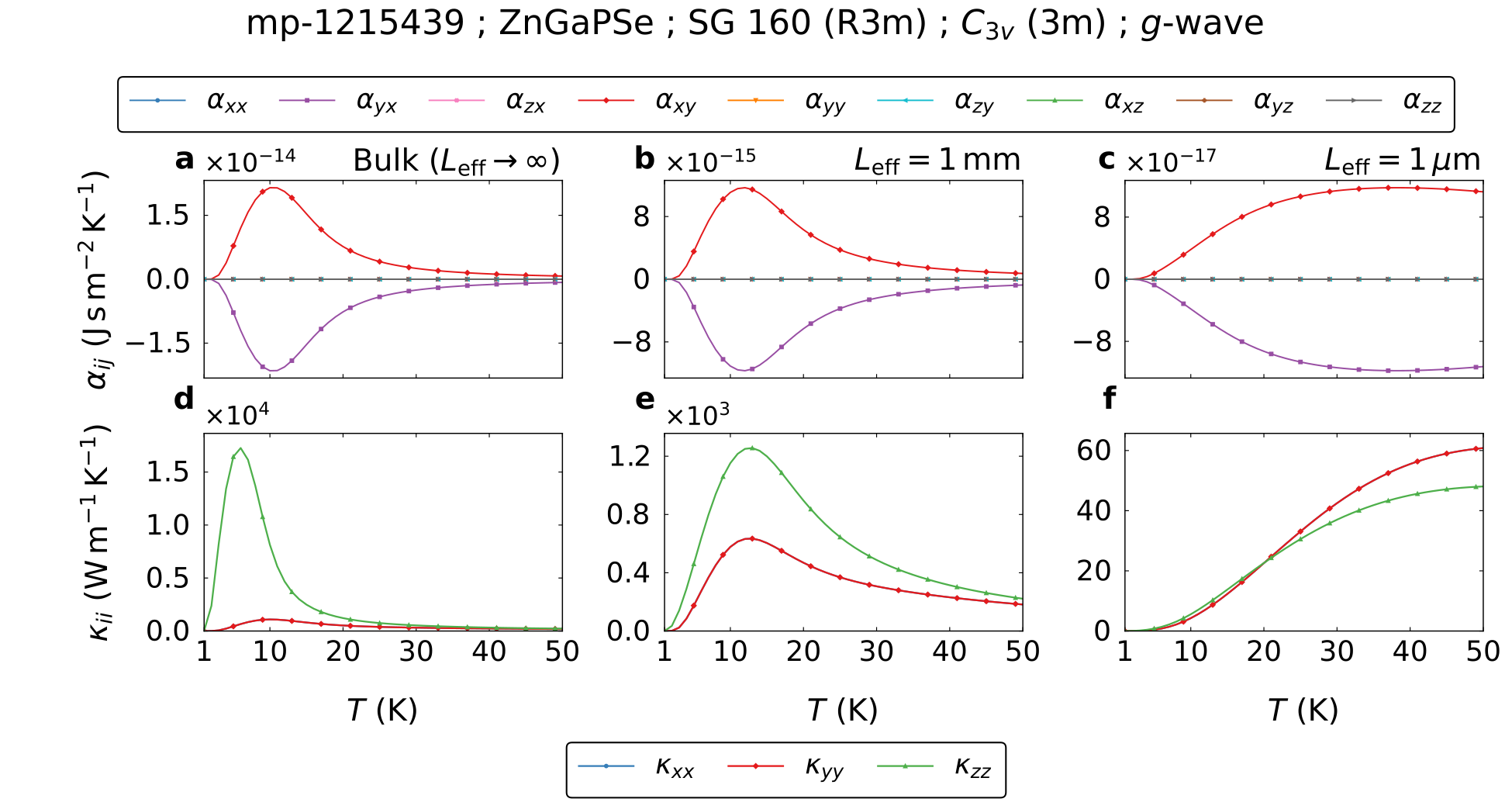}
  \caption{Temperature dependence of the phonon Edelstein susceptibility and lattice thermal conductivity of $\mathrm{ZnGaPSe}$ (\texttt{mp-1215439}) in SG 160 (see Table~\ref{tab:ideal-transport}). (a)--(c) Signed components of the phonon Edelstein tensor $\alpha_{ij}$ for bulk, $L_{\rm eff} = 1$\,mm, and $L_{\rm eff} = 1$\,$\mu$m, respectively. (d)--(f) Diagonal lattice thermal conductivity components $\kappa_{xx}$, $\kappa_{yy}$, and $\kappa_{zz}$ for the same sizes. Colors and markers distinguish the tensor components.}
  \label{fig:response-mp-1215439}
  \end{figure}

\begin{figure}[!p]
  \centering
  \includegraphics[width=\linewidth]{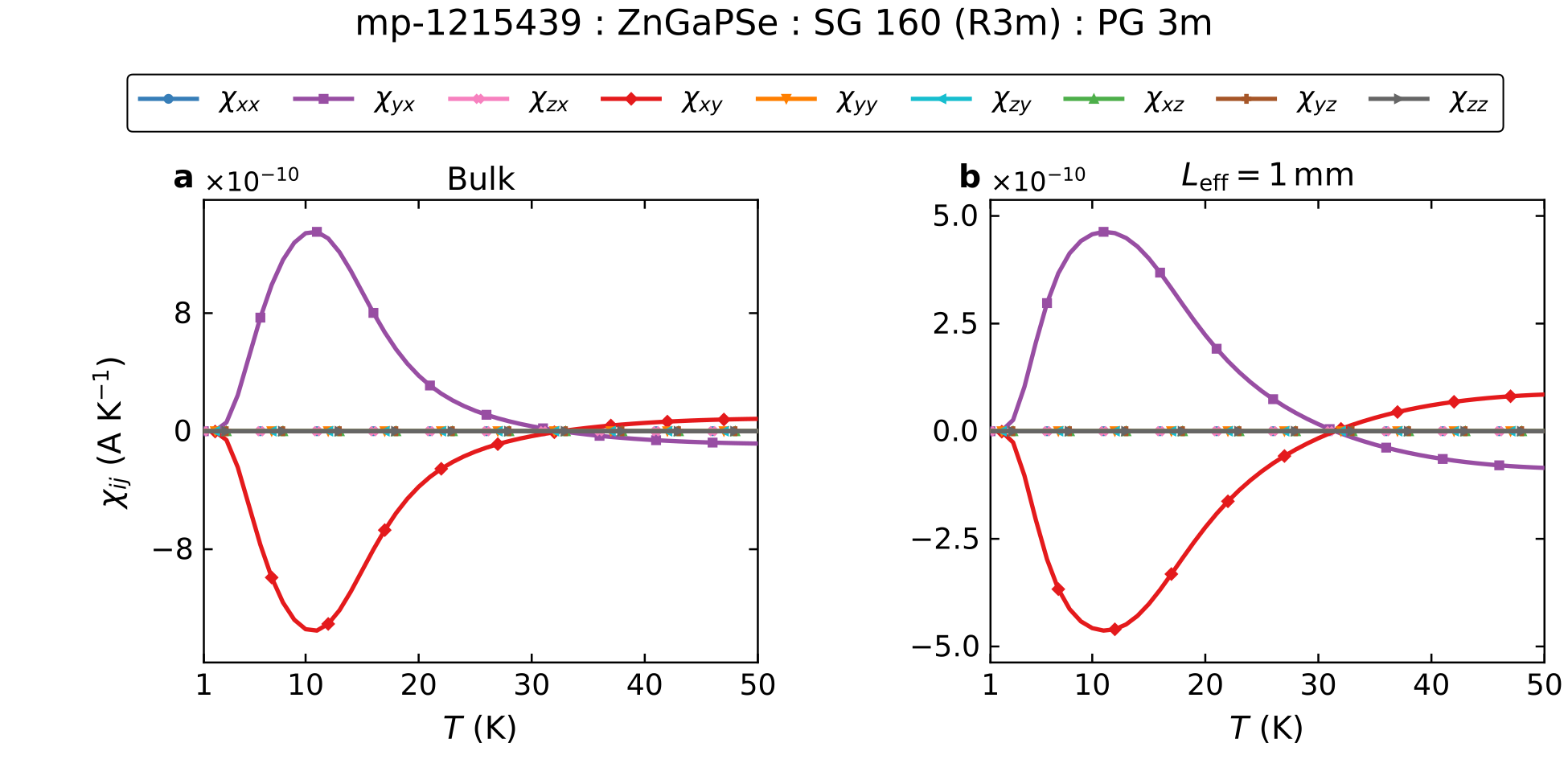}
  \caption{Temperature dependence of the phonon magnetic  susceptibility  of $\mathrm{ZnGaPSe}$ (\texttt{mp-1215439}) in SG 160 (see Table~\ref{tab:ideal-transport}). The left and right panels show the nine signed components of $\chi_{ij}$ for bulk and $L_{\rm eff} = 1$\,mm, respectively. Colors and markers distinguish the tensor components.}
  \label{fig:ideal-chi-mp-1215439}
  \end{figure}

\begin{figure}[!p]
  \centering
  \includegraphics[width=\linewidth]{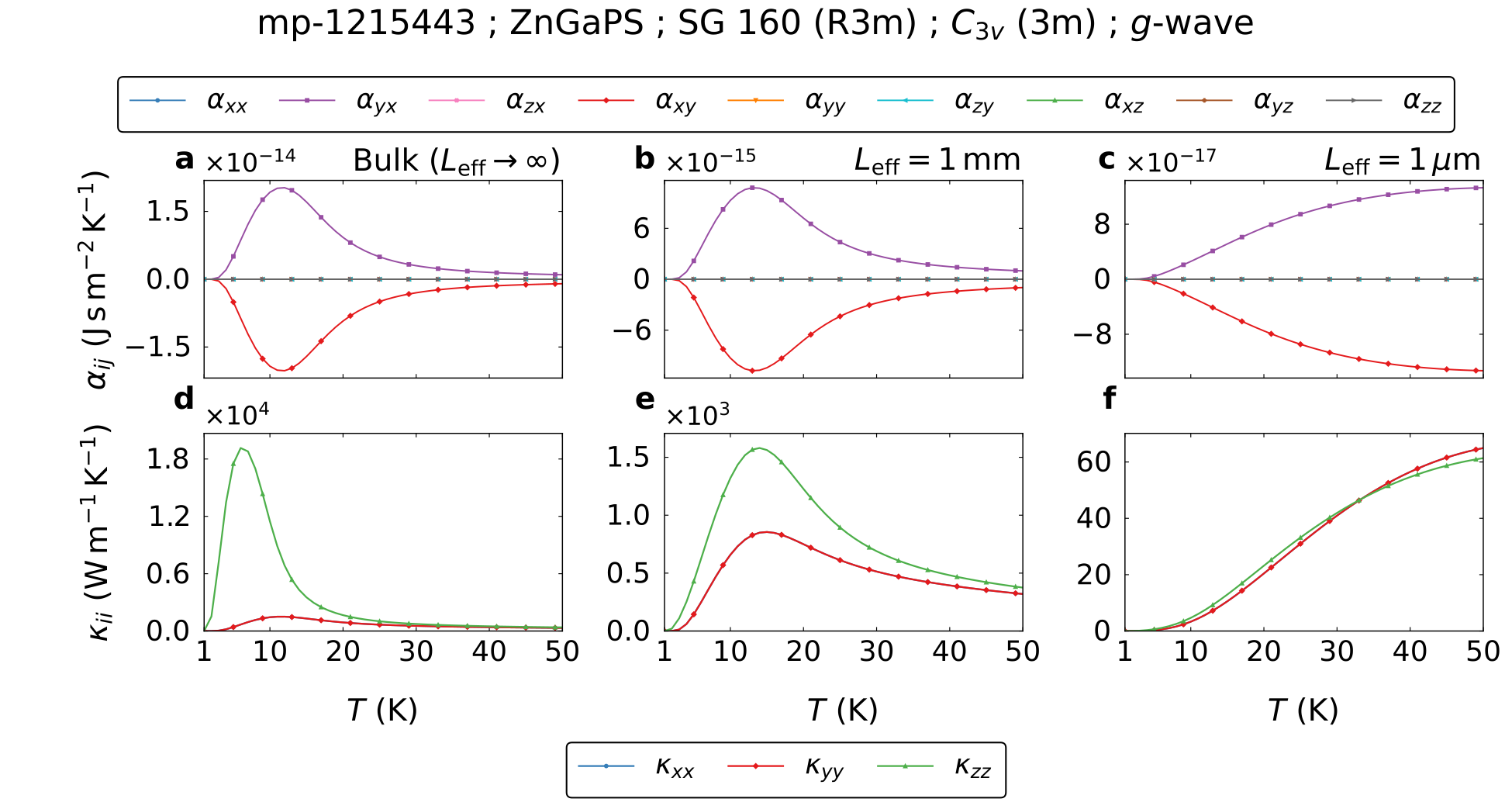}
  \caption{Temperature dependence of the phonon Edelstein susceptibility and lattice thermal conductivity of $\mathrm{ZnGaPS}$ (\texttt{mp-1215443}) in SG 160 (see Table~\ref{tab:ideal-transport}). (a)--(c) Signed components of the phonon Edelstein tensor $\alpha_{ij}$ for bulk, $L_{\rm eff} = 1$\,mm, and $L_{\rm eff} = 1$\,$\mu$m, respectively. (d)--(f) Diagonal lattice thermal conductivity components $\kappa_{xx}$, $\kappa_{yy}$, and $\kappa_{zz}$ for the same sizes. Colors and markers distinguish the tensor components.}
  \label{fig:response-mp-1215443}
  \end{figure}

\begin{figure}[!p]
  \centering
  \includegraphics[width=\linewidth]{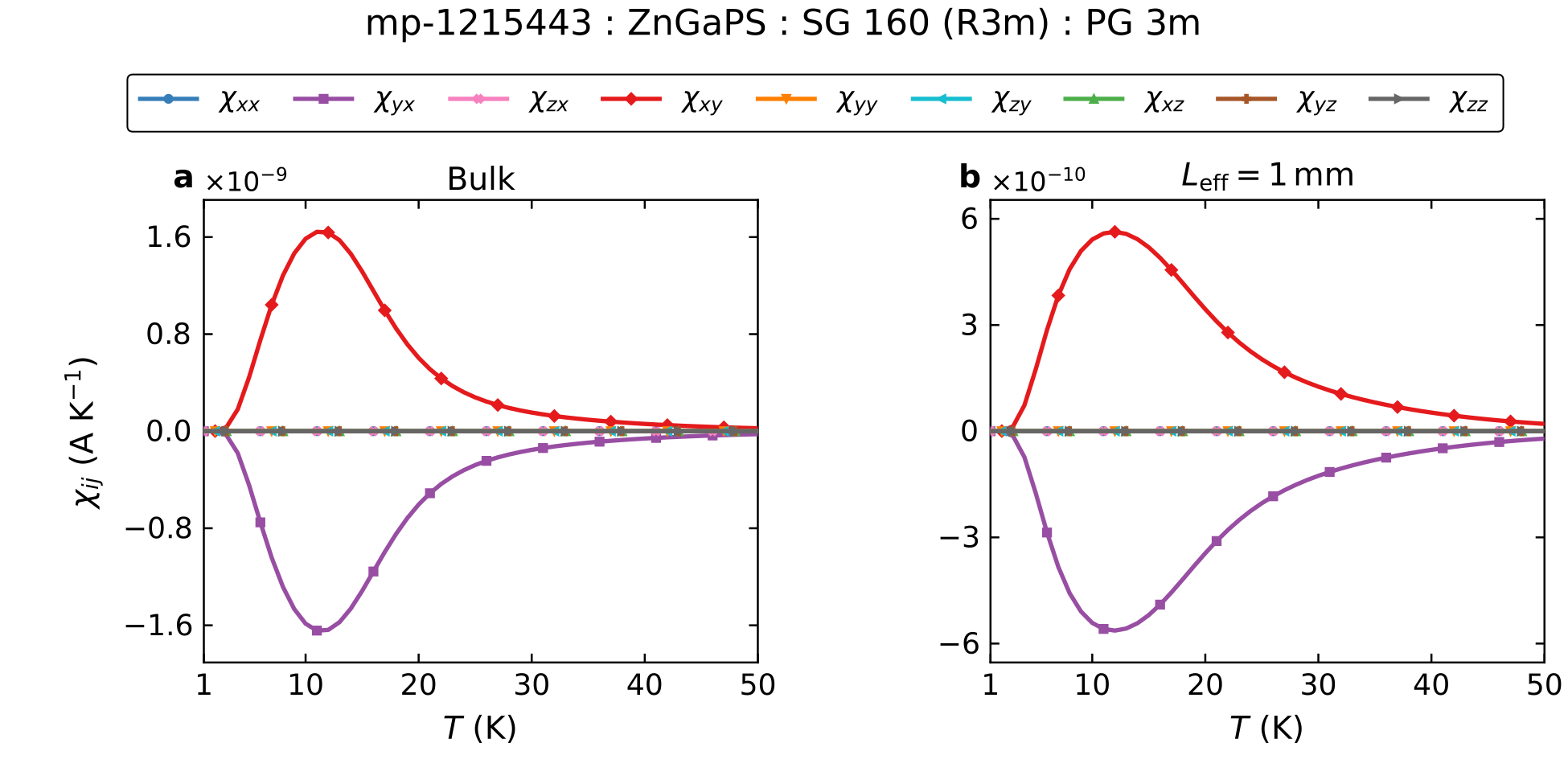}
  \caption{Temperature dependence of the phonon magnetic  susceptibility  of $\mathrm{ZnGaPS}$ (\texttt{mp-1215443}) in SG 160 (see Table~\ref{tab:ideal-transport}). The left and right panels show the nine signed components of $\chi_{ij}$ for bulk and $L_{\rm eff} = 1$\,mm, respectively. Colors and markers distinguish the tensor components.}
  \label{fig:ideal-chi-mp-1215443}
  \end{figure}

\begin{figure}[!p]
  \centering
  \includegraphics[width=\linewidth]{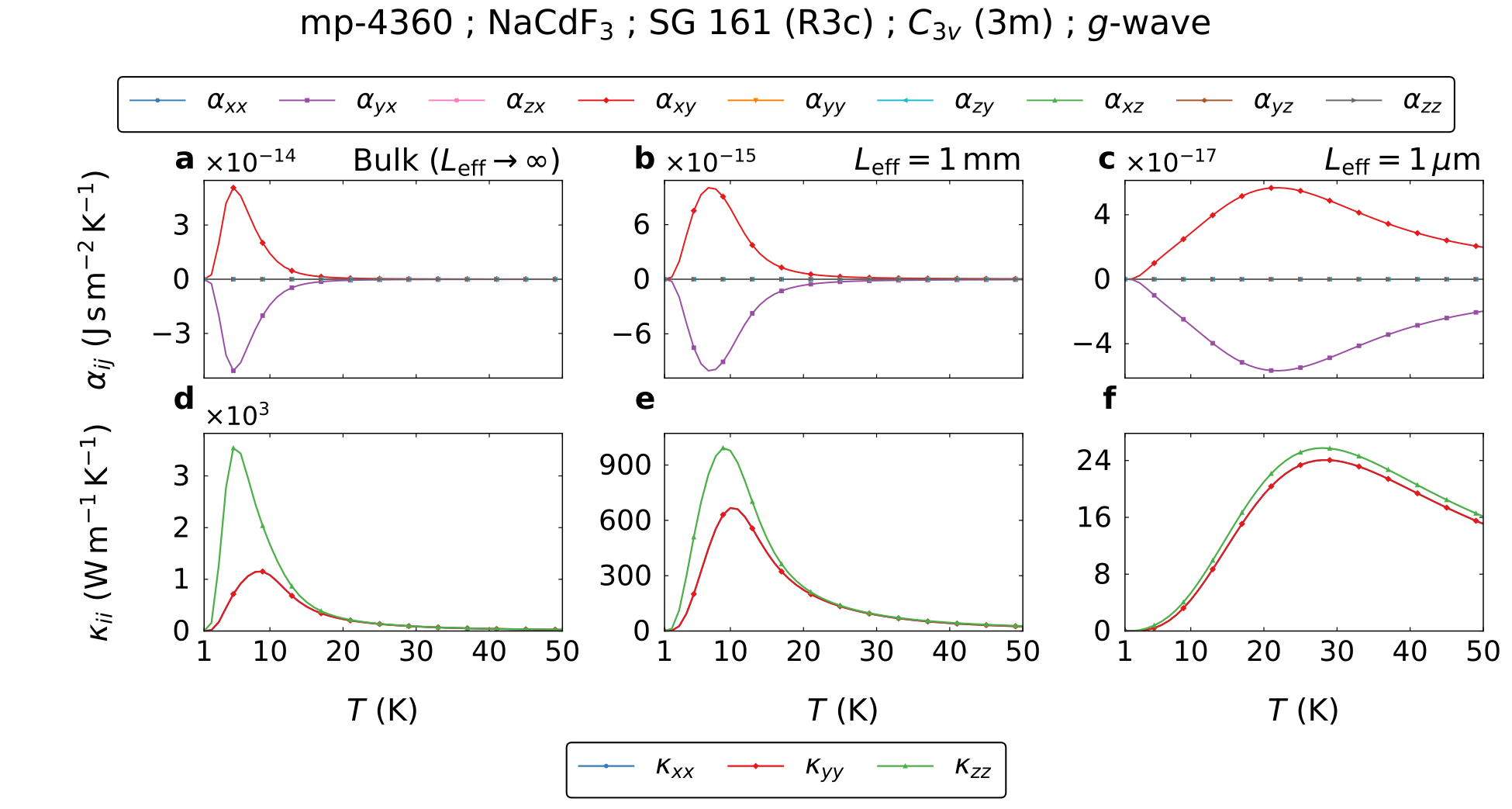}
  \caption{Temperature dependence of the phonon Edelstein susceptibility and lattice thermal conductivity of $\mathrm{NaCdF_{3}}$ (\texttt{mp-4360}) in SG 161 (see Table~\ref{tab:ideal-transport}). (a)--(c) Signed components of the phonon Edelstein tensor $\alpha_{ij}$ for bulk, $L_{\rm eff} = 1$\,mm, and $L_{\rm eff} = 1$\,$\mu$m, respectively. (d)--(f) Diagonal lattice thermal conductivity components $\kappa_{xx}$, $\kappa_{yy}$, and $\kappa_{zz}$ for the same sizes. Colors and markers distinguish the tensor components.}
  \label{fig:response-mp-4360}
  \end{figure}

\begin{figure}[!p]
  \centering
  \includegraphics[width=\linewidth]{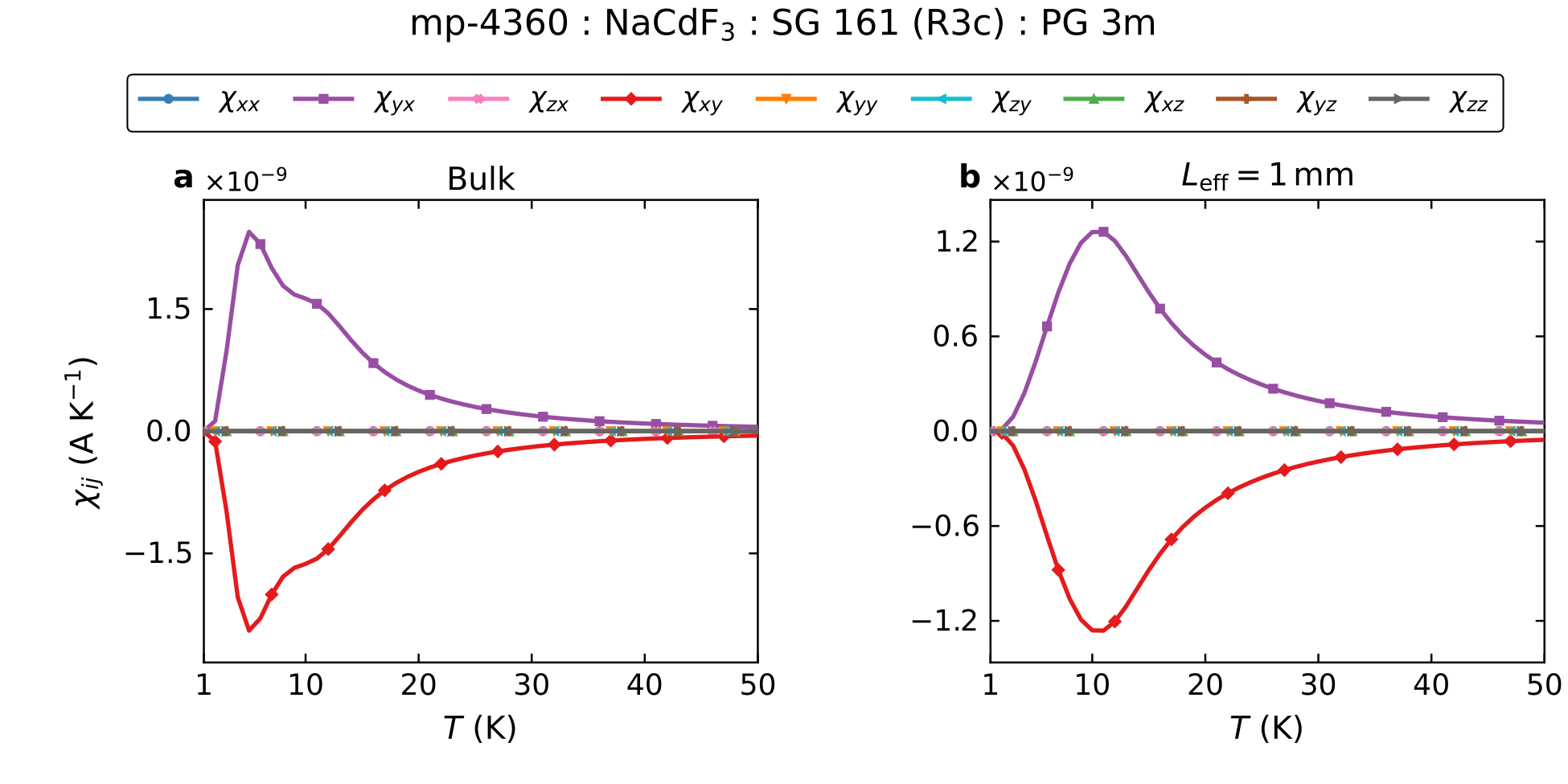}
  \caption{Temperature dependence of the phonon magnetic  susceptibility  of $\mathrm{NaCdF_{3}}$ (\texttt{mp-4360}) in SG 161 (see Table~\ref{tab:ideal-transport}). The left and right panels show the nine signed components of $\chi_{ij}$ for bulk and $L_{\rm eff} = 1$\,mm, respectively. Colors and markers distinguish the tensor components.}
  \label{fig:ideal-chi-mp-4360}
  \end{figure}

\begin{figure}[!p]
  \centering
  \includegraphics[width=\linewidth]{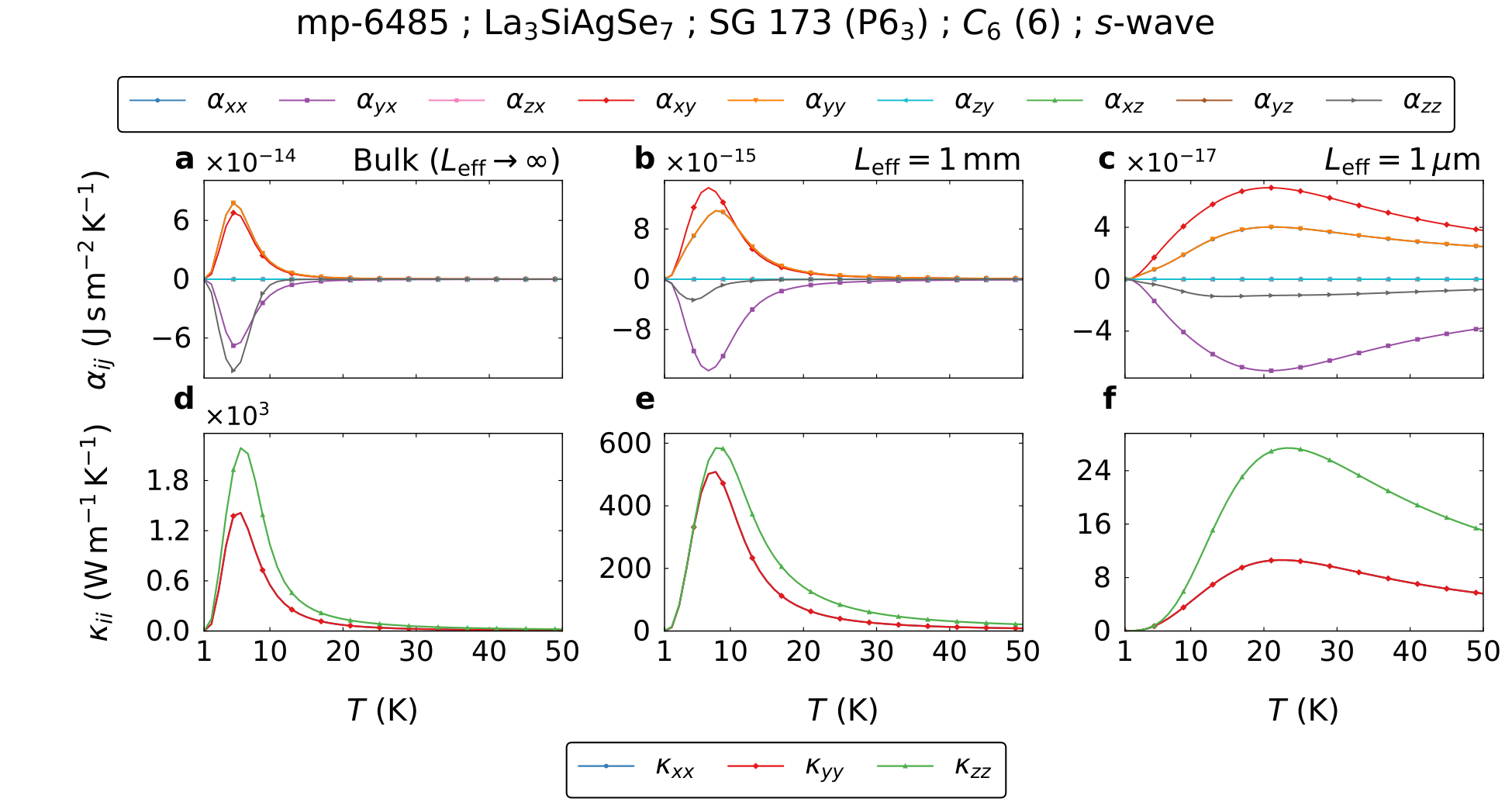}
  \caption{Temperature dependence of the phonon Edelstein susceptibility and lattice thermal conductivity of $\mathrm{La_{3}SiAgSe_{7}}$ (\texttt{mp-6485}) in SG 173 (see Table~\ref{tab:ideal-transport}). (a)--(c) Signed components of the phonon Edelstein tensor $\alpha_{ij}$ for bulk, $L_{\rm eff} = 1$\,mm, and $L_{\rm eff} = 1$\,$\mu$m, respectively. (d)--(f) Diagonal lattice thermal conductivity components $\kappa_{xx}$, $\kappa_{yy}$, and $\kappa_{zz}$ for the same sizes. Colors and markers distinguish the tensor components.}
  \label{fig:response-mp-6485}
  \end{figure}

\begin{figure}[!p]
  \centering
  \includegraphics[width=\linewidth]{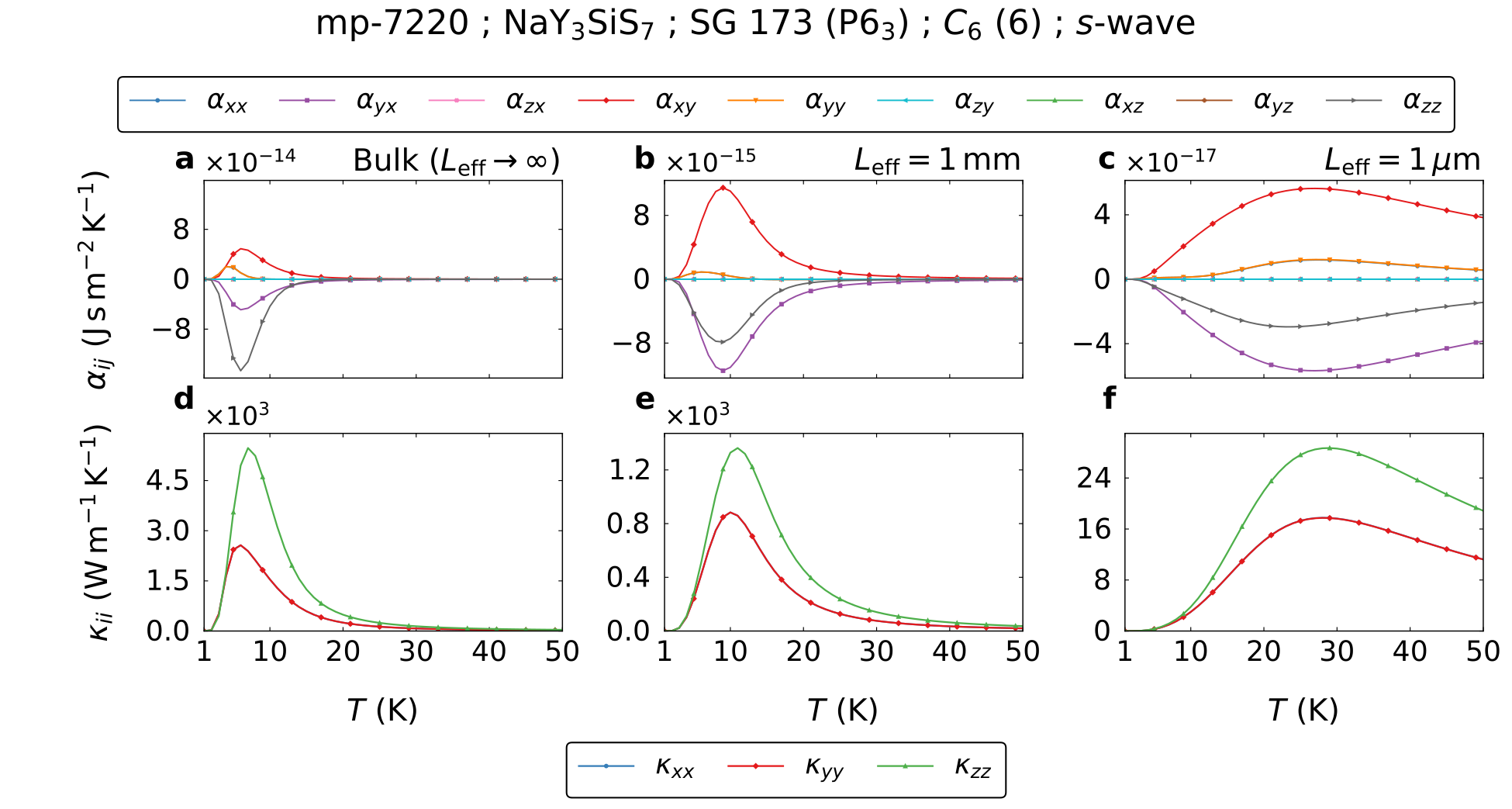}
  \caption{Temperature dependence of the phonon Edelstein susceptibility and lattice thermal conductivity of $\mathrm{NaY_{3}SiS_{7}}$ (\texttt{mp-7220}) in SG 173 (see Table~\ref{tab:ideal-transport}). (a)--(c) Signed components of the phonon Edelstein tensor $\alpha_{ij}$ for bulk, $L_{\rm eff} = 1$\,mm, and $L_{\rm eff} = 1$\,$\mu$m, respectively. (d)--(f) Diagonal lattice thermal conductivity components $\kappa_{xx}$, $\kappa_{yy}$, and $\kappa_{zz}$ for the same sizes. Colors and markers distinguish the tensor components.}
  \label{fig:response-mp-7220}
  \end{figure}

\begin{figure}[!p]
  \centering
  \includegraphics[width=\linewidth]{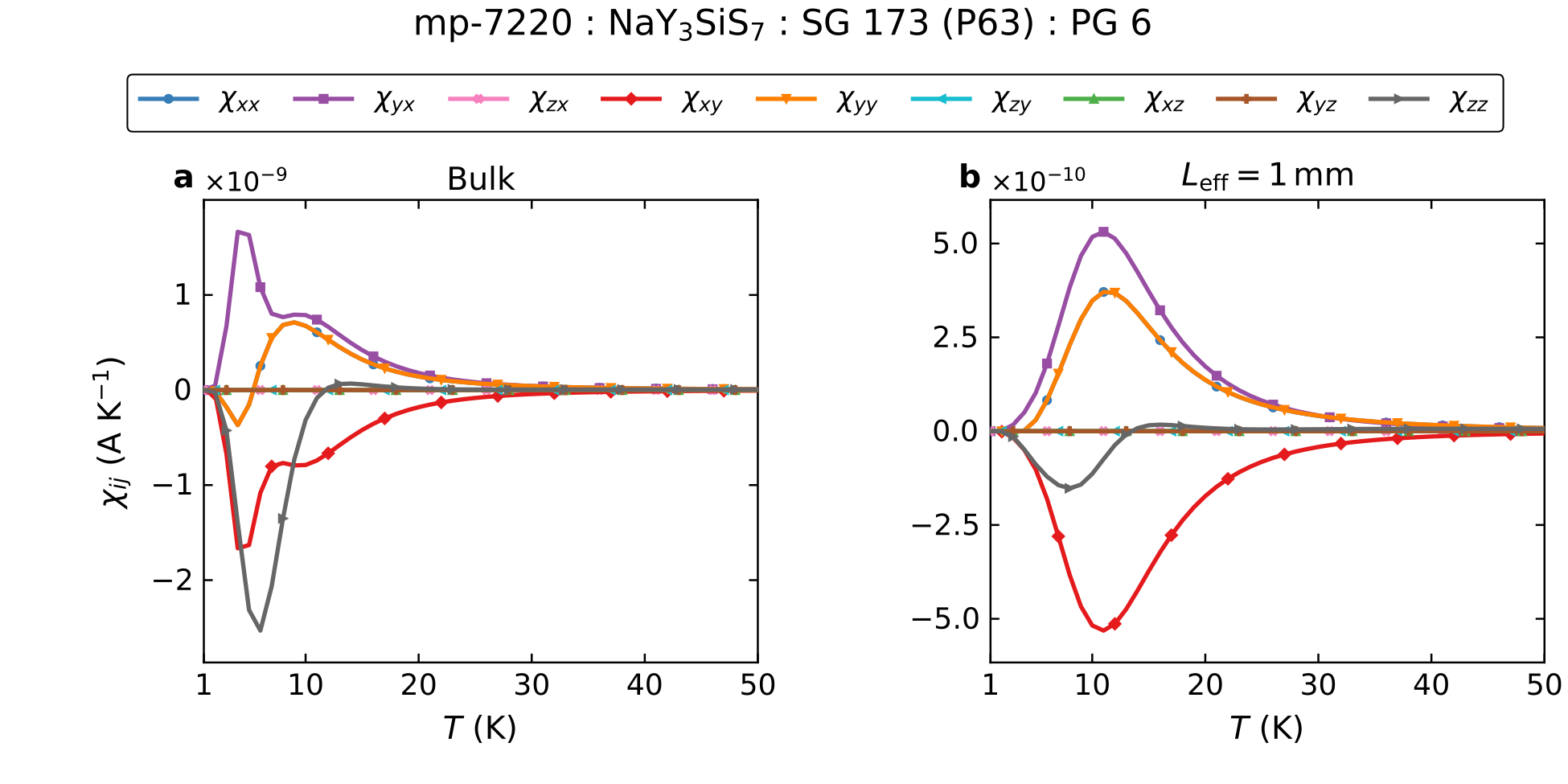}
  \caption{Temperature dependence of the phonon magnetic  susceptibility  of $\mathrm{NaY_{3}SiS_{7}}$ (\texttt{mp-7220}) in SG 173 (see Table~\ref{tab:ideal-transport}). The left and right panels show the nine signed components of $\chi_{ij}$ for bulk and $L_{\rm eff} = 1$\,mm, respectively. Colors and markers distinguish the tensor components.}
  \label{fig:ideal-chi-mp-7220}
  \end{figure}

\begin{figure}[!p]
  \centering
  \includegraphics[width=\linewidth]{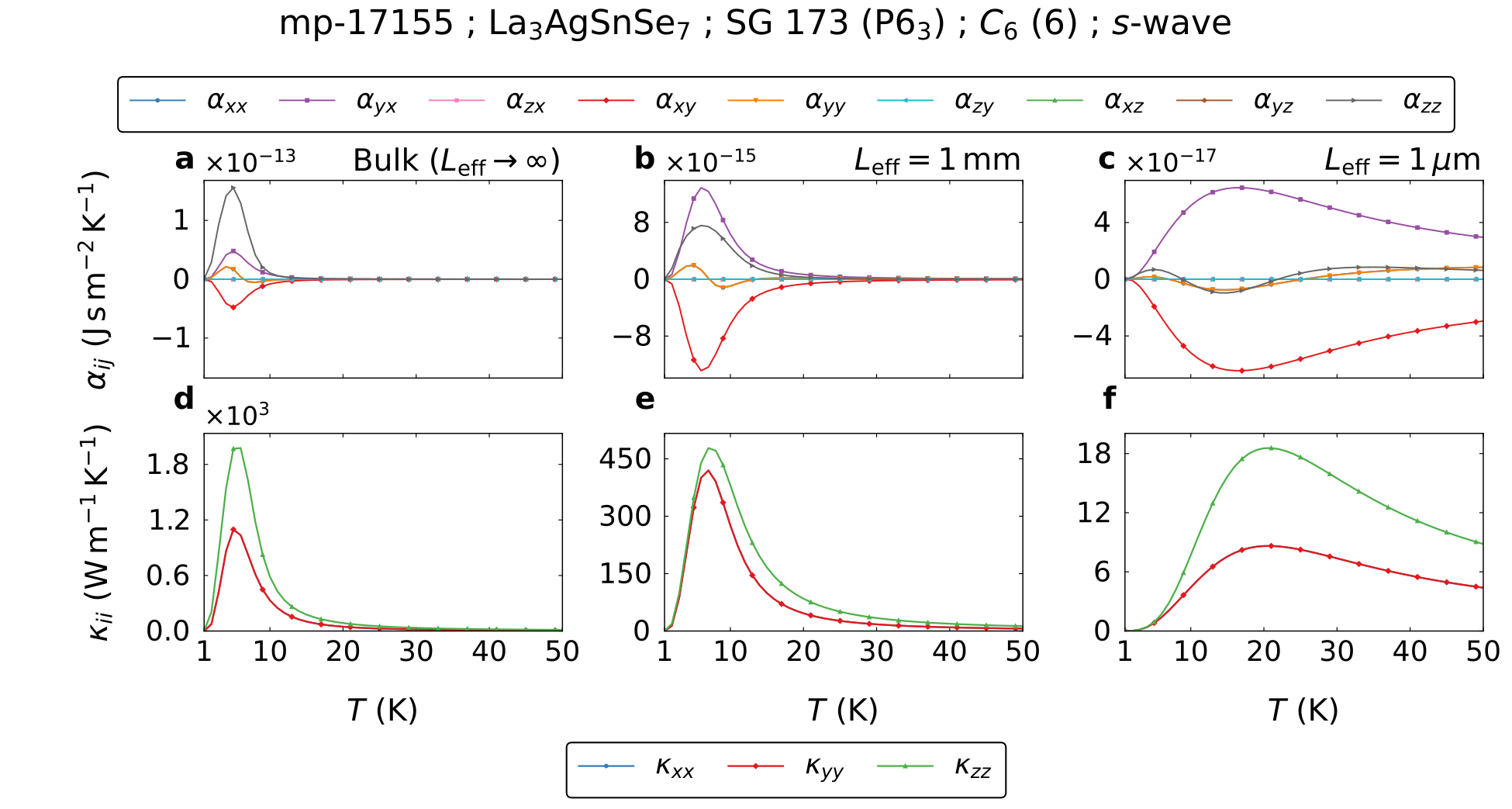}
  \caption{Temperature dependence of the phonon Edelstein susceptibility and lattice thermal conductivity of $\mathrm{La_{3}AgSnSe_{7}}$ (\texttt{mp-17155}) in SG 173 (see Table~\ref{tab:ideal-transport}). (a)--(c) Signed components of the phonon Edelstein tensor $\alpha_{ij}$ for bulk, $L_{\rm eff} = 1$\,mm, and $L_{\rm eff} = 1$\,$\mu$m, respectively. (d)--(f) Diagonal lattice thermal conductivity components $\kappa_{xx}$, $\kappa_{yy}$, and $\kappa_{zz}$ for the same sizes. Colors and markers distinguish the tensor components.}
  \label{fig:response-mp-17155}
  \end{figure}

\begin{figure}[!p]
  \centering
  \includegraphics[width=\linewidth]{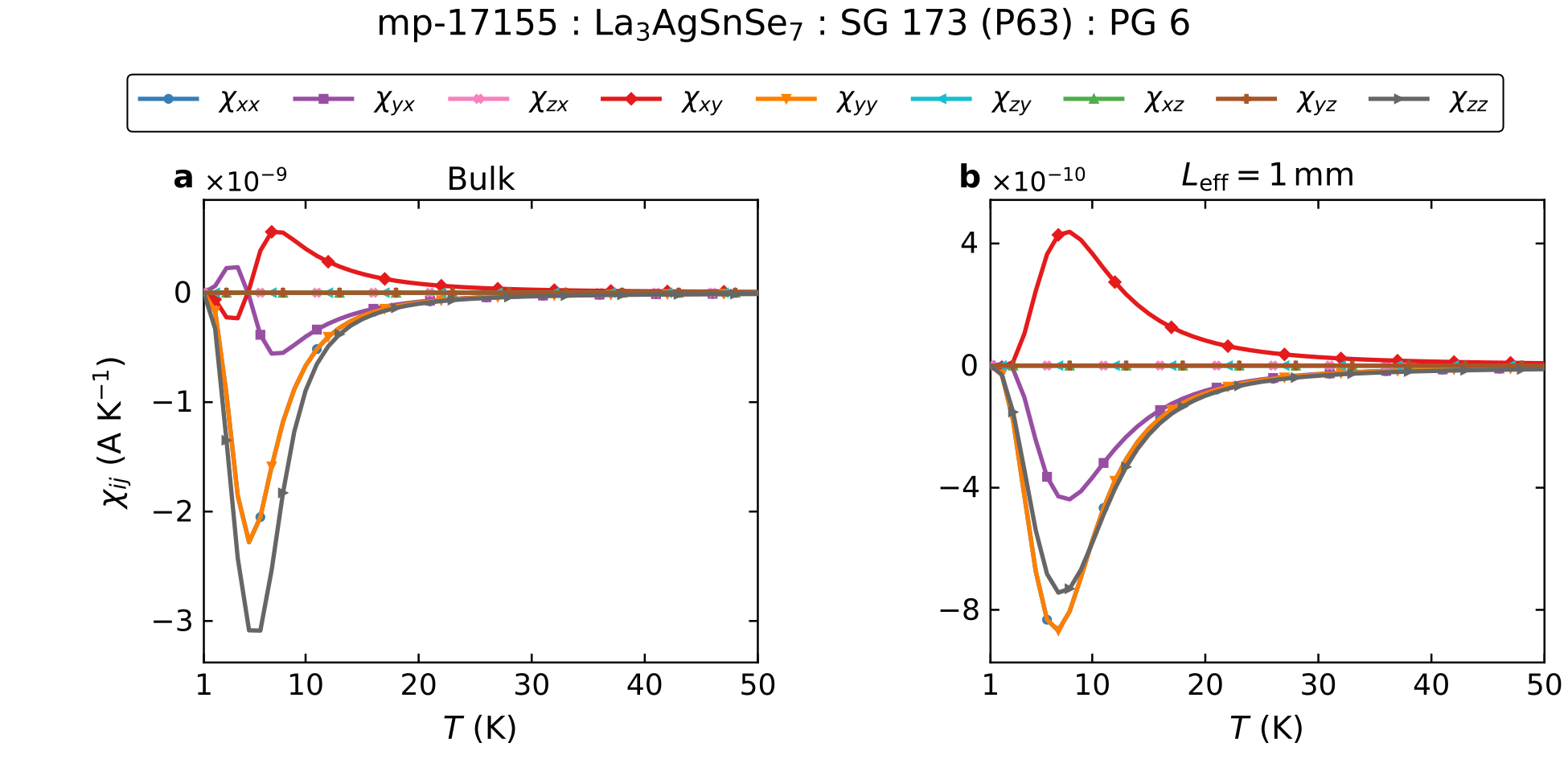}
  \caption{Temperature dependence of the phonon magnetic  susceptibility  of $\mathrm{La_{3}AgSnSe_{7}}$ (\texttt{mp-17155}) in SG 173 (see Table~\ref{tab:ideal-transport}). The left and right panels show the nine signed components of $\chi_{ij}$ for bulk and $L_{\rm eff} = 1$\,mm, respectively. Colors and markers distinguish the tensor components.}
  \label{fig:ideal-chi-mp-17155}
  \end{figure}

\begin{figure}[!p]
  \centering
  \includegraphics[width=\linewidth]{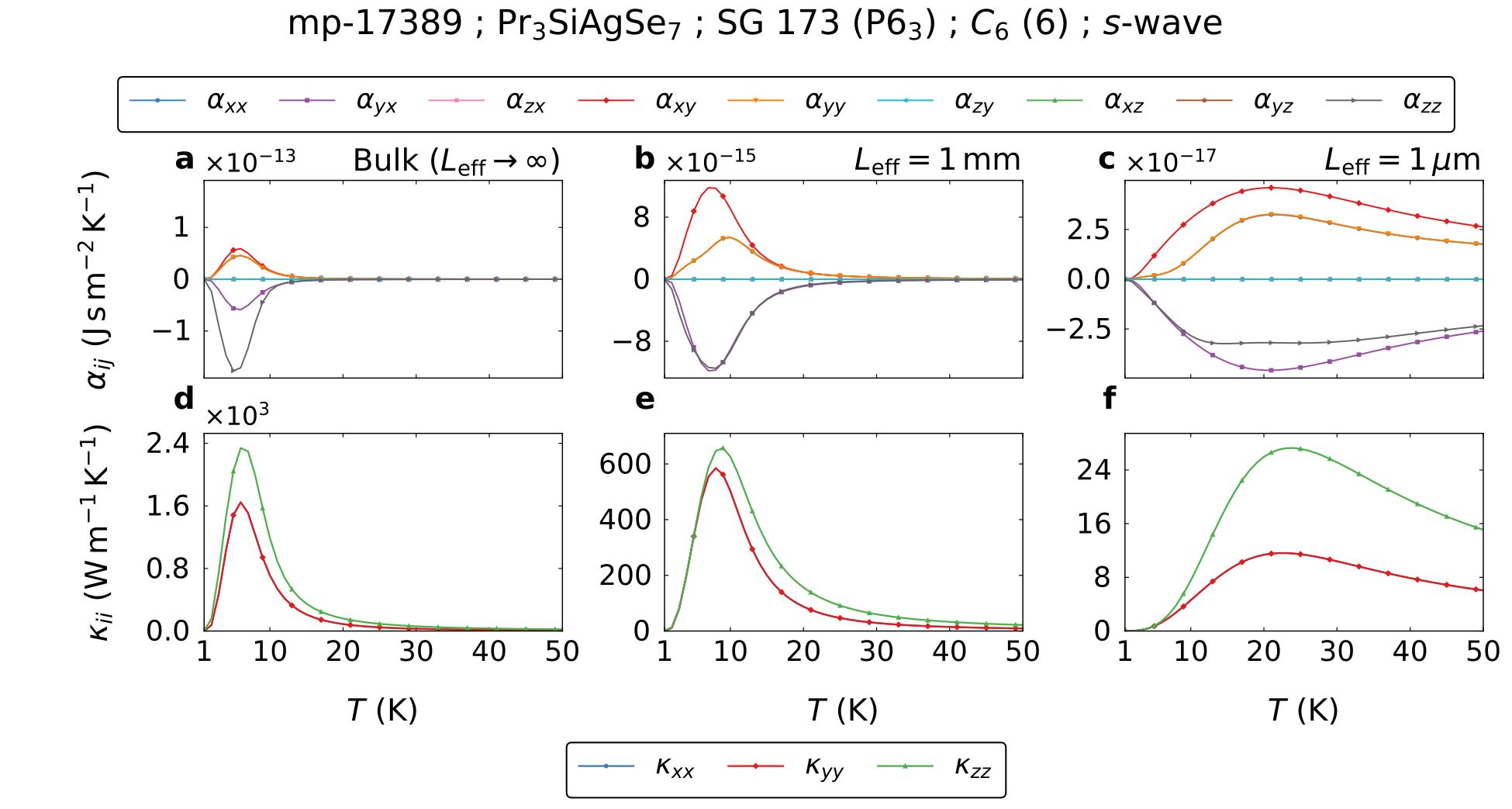}
  \caption{Temperature dependence of the phonon Edelstein susceptibility and lattice thermal conductivity of $\mathrm{Pr_{3}SiAgSe_{7}}$ (\texttt{mp-17389}) in SG 173 (see Table~\ref{tab:ideal-transport}). (a)--(c) Signed components of the phonon Edelstein tensor $\alpha_{ij}$ for bulk, $L_{\rm eff} = 1$\,mm, and $L_{\rm eff} = 1$\,$\mu$m, respectively. (d)--(f) Diagonal lattice thermal conductivity components $\kappa_{xx}$, $\kappa_{yy}$, and $\kappa_{zz}$ for the same sizes. Colors and markers distinguish the tensor components.}
  \label{fig:response-mp-17389}
  \end{figure}

\begin{figure}[!p]
  \centering
  \includegraphics[width=\linewidth]{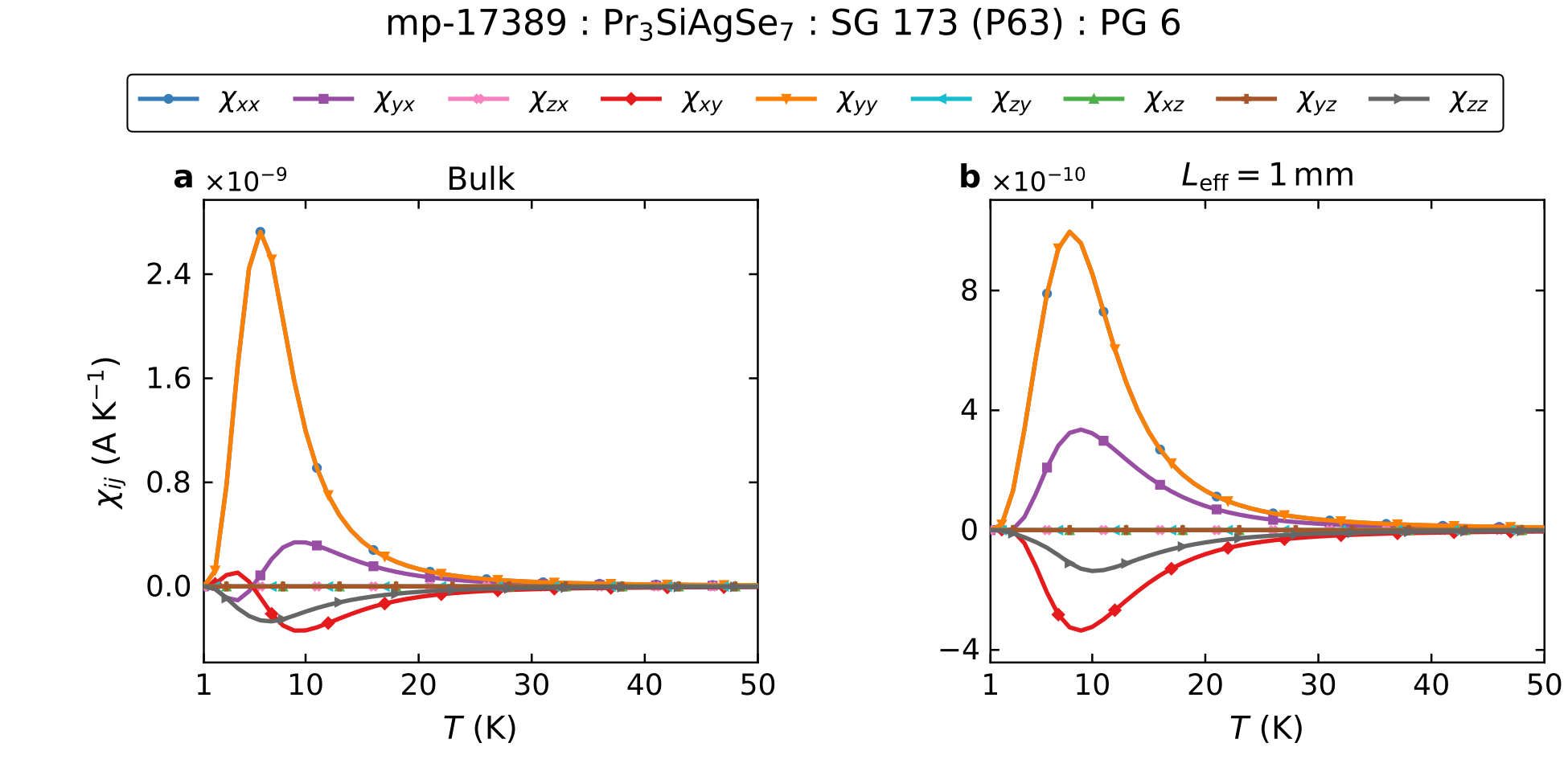}
  \caption{Temperature dependence of the phonon magnetic  susceptibility  of $\mathrm{Pr_{3}SiAgSe_{7}}$ (\texttt{mp-17389}) in SG 173 (see Table~\ref{tab:ideal-transport}). The left and right panels show the nine signed components of $\chi_{ij}$ for bulk and $L_{\rm eff} = 1$\,mm, respectively. Colors and markers distinguish the tensor components.}
  \label{fig:ideal-chi-mp-17389}
  \end{figure}

\begin{figure}[!p]
  \centering
  \includegraphics[width=\linewidth]{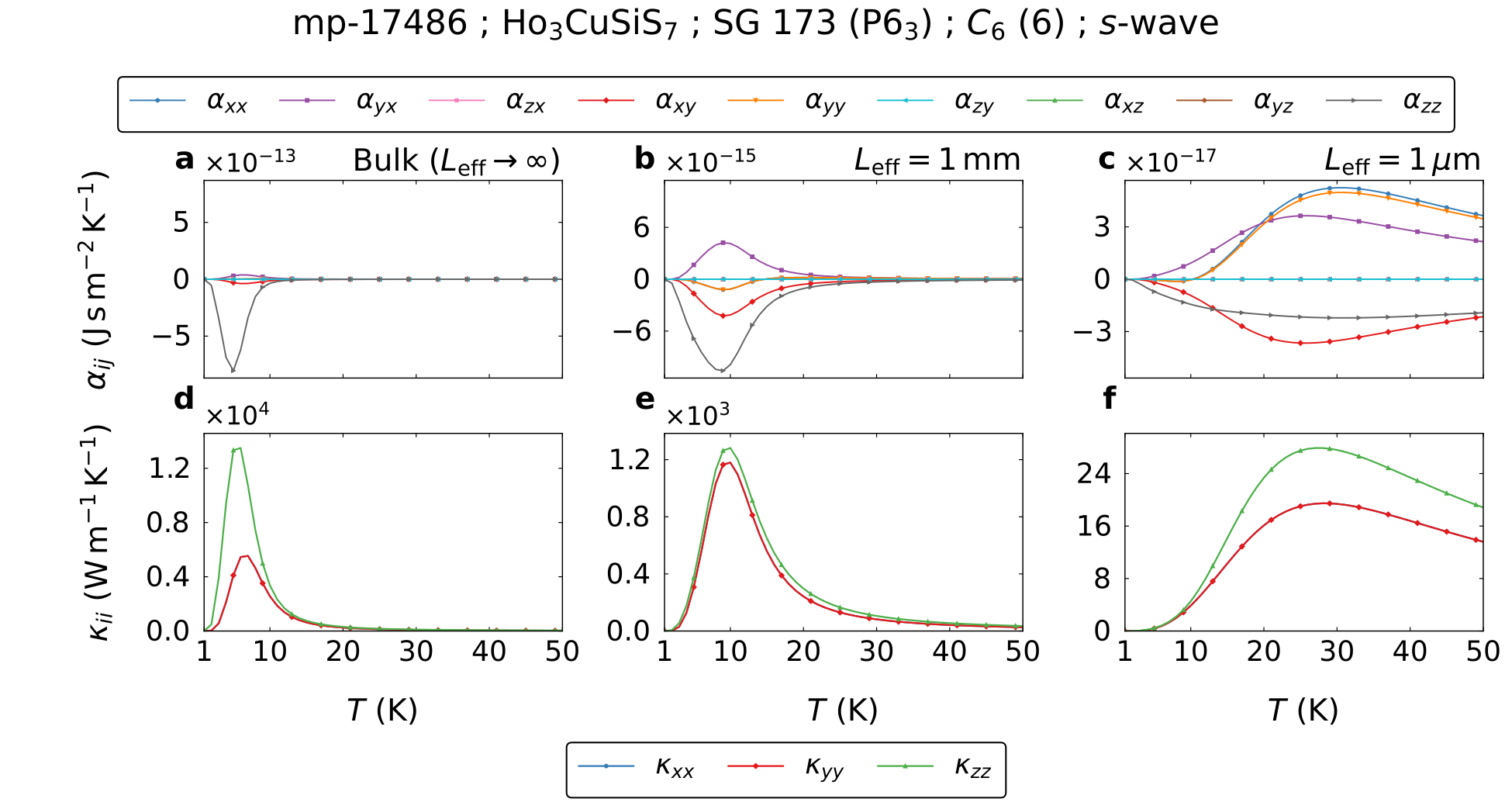}
  \caption{Temperature dependence of the phonon Edelstein susceptibility and lattice thermal conductivity of $\mathrm{Ho_{3}CuSiS_{7}}$ (\texttt{mp-17486}) in SG 173 (see Table~\ref{tab:ideal-transport}). (a)--(c) Signed components of the phonon Edelstein tensor $\alpha_{ij}$ for bulk, $L_{\rm eff} = 1$\,mm, and $L_{\rm eff} = 1$\,$\mu$m, respectively. (d)--(f) Diagonal lattice thermal conductivity components $\kappa_{xx}$, $\kappa_{yy}$, and $\kappa_{zz}$ for the same sizes. Colors and markers distinguish the tensor components.}
  \label{fig:response-mp-17486}
  \end{figure}

\begin{figure}[!p]
  \centering
  \includegraphics[width=\linewidth]{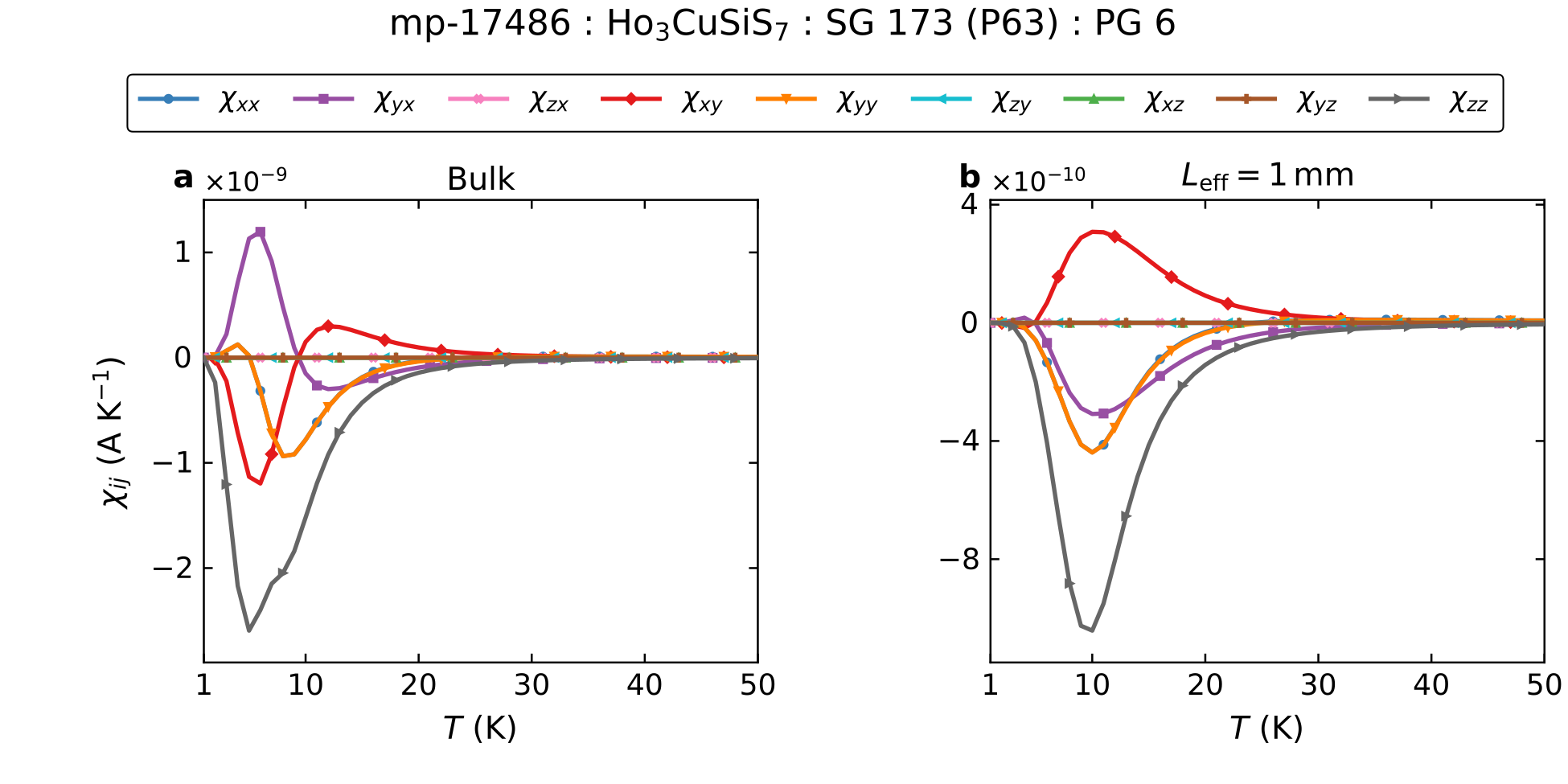}
  \caption{Temperature dependence of the phonon magnetic  susceptibility  of $\mathrm{Ho_{3}CuSiS_{7}}$ (\texttt{mp-17486}) in SG 173 (see Table~\ref{tab:ideal-transport}). The left and right panels show the nine signed components of $\chi_{ij}$ for bulk and $L_{\rm eff} = 1$\,mm, respectively. Colors and markers distinguish the tensor components.}
  \label{fig:ideal-chi-mp-17486}
  \end{figure}

\begin{figure}[!p]
  \centering
  \includegraphics[width=\linewidth]{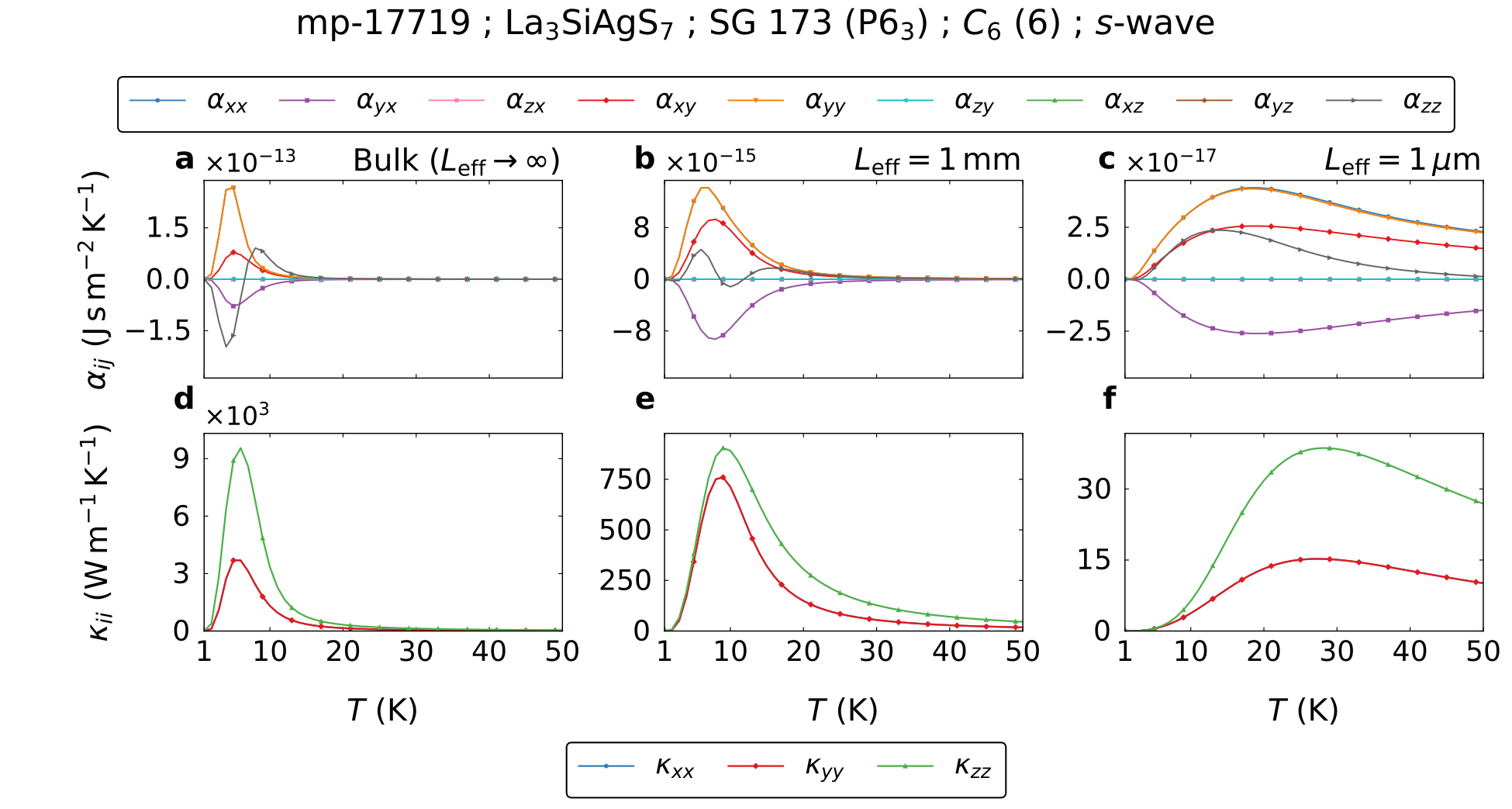}
  \caption{Temperature dependence of the phonon Edelstein susceptibility and lattice thermal conductivity of $\mathrm{La_{3}SiAgS_{7}}$ (\texttt{mp-17719}) in SG 173 (see Table~\ref{tab:ideal-transport}). (a)--(c) Signed components of the phonon Edelstein tensor $\alpha_{ij}$ for bulk, $L_{\rm eff} = 1$\,mm, and $L_{\rm eff} = 1$\,$\mu$m, respectively. (d)--(f) Diagonal lattice thermal conductivity components $\kappa_{xx}$, $\kappa_{yy}$, and $\kappa_{zz}$ for the same sizes. Colors and markers distinguish the tensor components.}
  \label{fig:response-mp-17719}
  \end{figure}

\begin{figure}[!p]
  \centering
  \includegraphics[width=\linewidth]{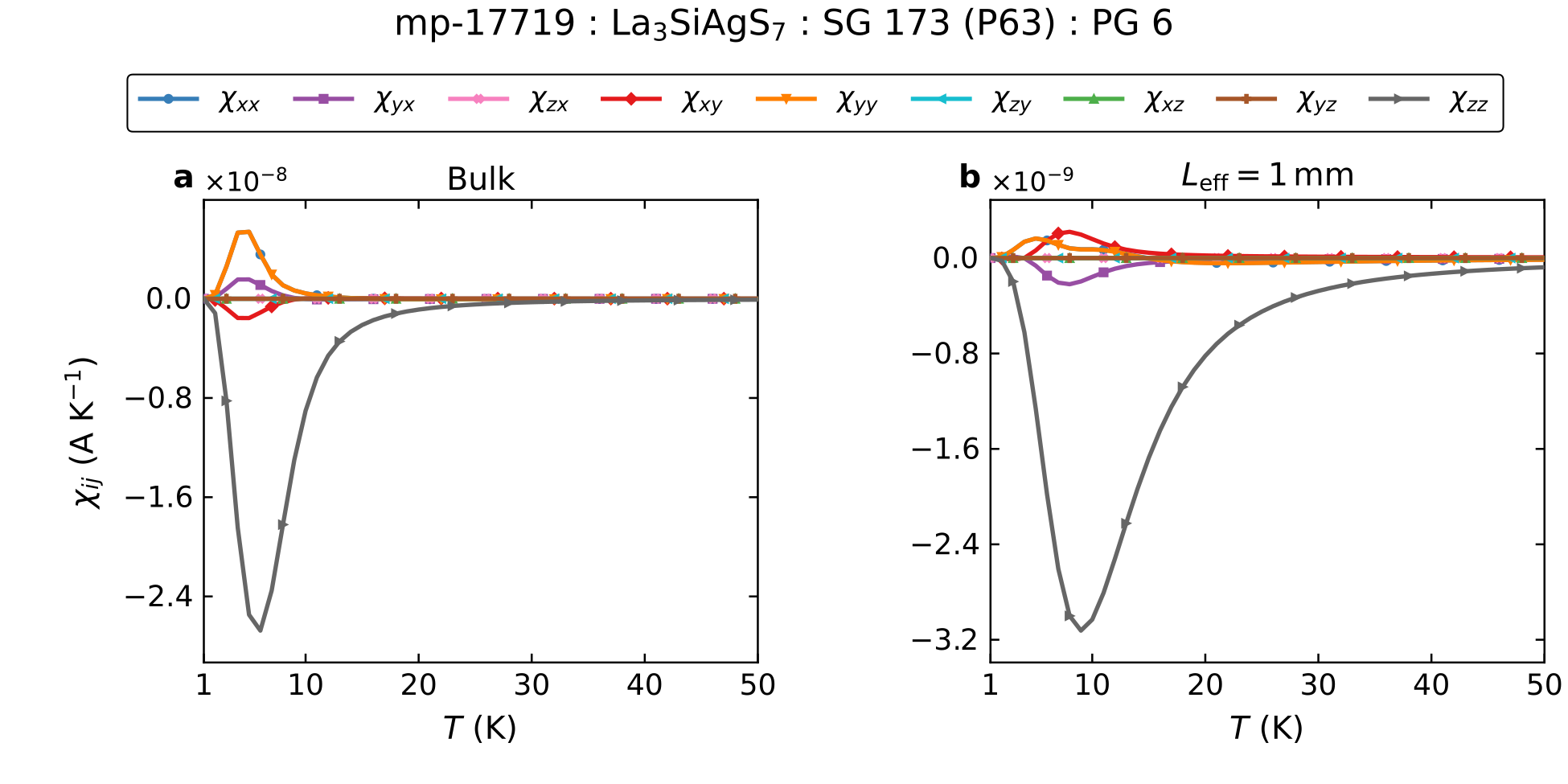}
  \caption{Temperature dependence of the phonon magnetic  susceptibility  of $\mathrm{La_{3}SiAgS_{7}}$ (\texttt{mp-17719}) in SG 173 (see Table~\ref{tab:ideal-transport}). The left and right panels show the nine signed components of $\chi_{ij}$ for bulk and $L_{\rm eff} = 1$\,mm, respectively. Colors and markers distinguish the tensor components.}
  \label{fig:ideal-chi-mp-17719}
  \end{figure}

\begin{figure}[!p]
  \centering
  \includegraphics[width=\linewidth]{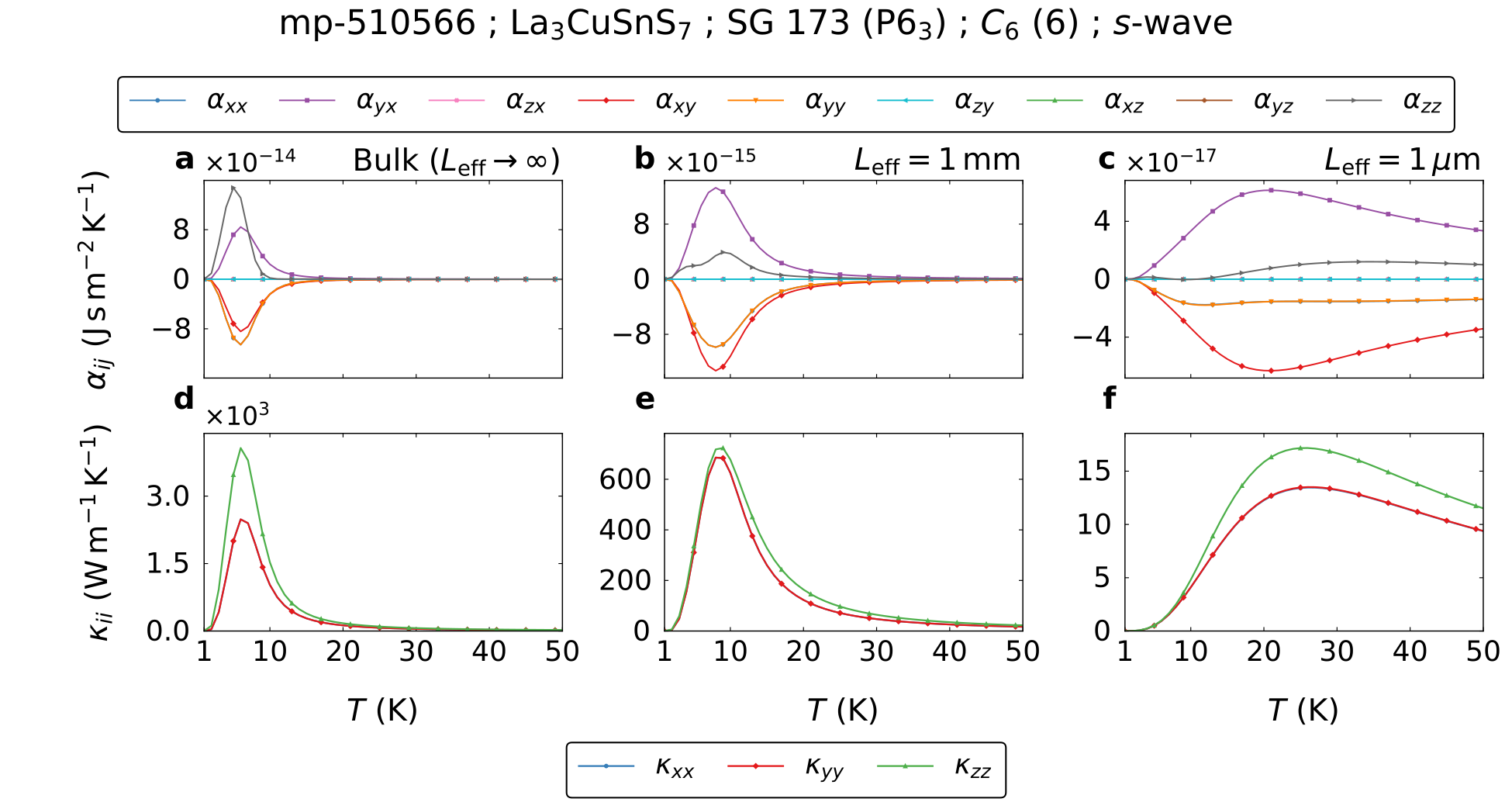}
  \caption{Temperature dependence of the phonon Edelstein susceptibility and lattice thermal conductivity of $\mathrm{La_{3}CuSnS_{7}}$ (\texttt{mp-510566}) in SG 173 (see Table~\ref{tab:ideal-transport}). (a)--(c) Signed components of the phonon Edelstein tensor $\alpha_{ij}$ for bulk, $L_{\rm eff} = 1$\,mm, and $L_{\rm eff} = 1$\,$\mu$m, respectively. (d)--(f) Diagonal lattice thermal conductivity components $\kappa_{xx}$, $\kappa_{yy}$, and $\kappa_{zz}$ for the same sizes. Colors and markers distinguish the tensor components.}
  \label{fig:response-mp-510566}
  \end{figure}

\begin{figure}[!p]
  \centering
  \includegraphics[width=\linewidth]{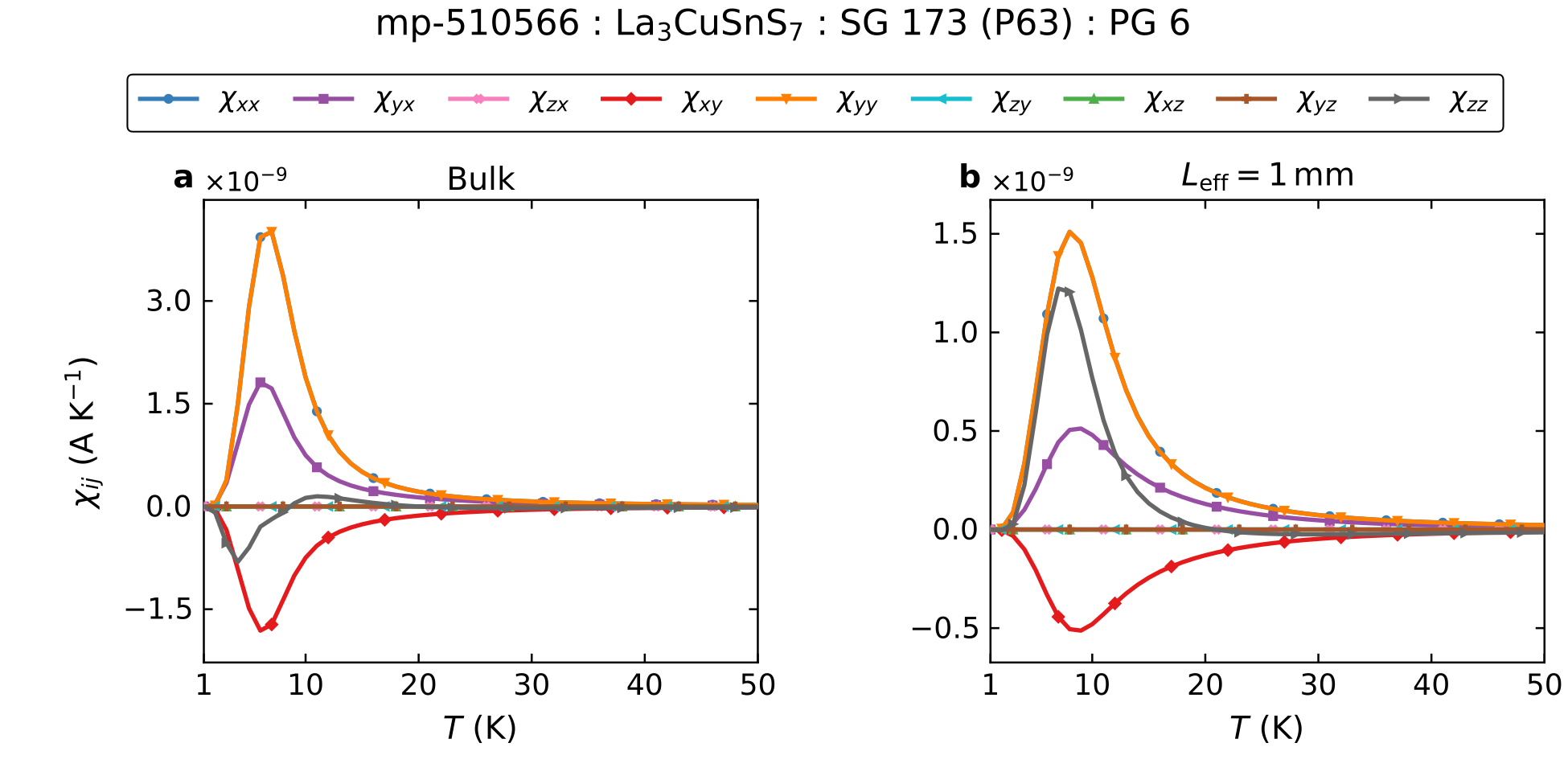}
  \caption{Temperature dependence of the phonon magnetic  susceptibility  of $\mathrm{La_{3}CuSnS_{7}}$ (\texttt{mp-510566}) in SG 173 (see Table~\ref{tab:ideal-transport}). The left and right panels show the nine signed components of $\chi_{ij}$ for bulk and $L_{\rm eff} = 1$\,mm, respectively. Colors and markers distinguish the tensor components.}
  \label{fig:ideal-chi-mp-510566}
  \end{figure}

\begin{figure}[!p]
  \centering
  \includegraphics[width=\linewidth]{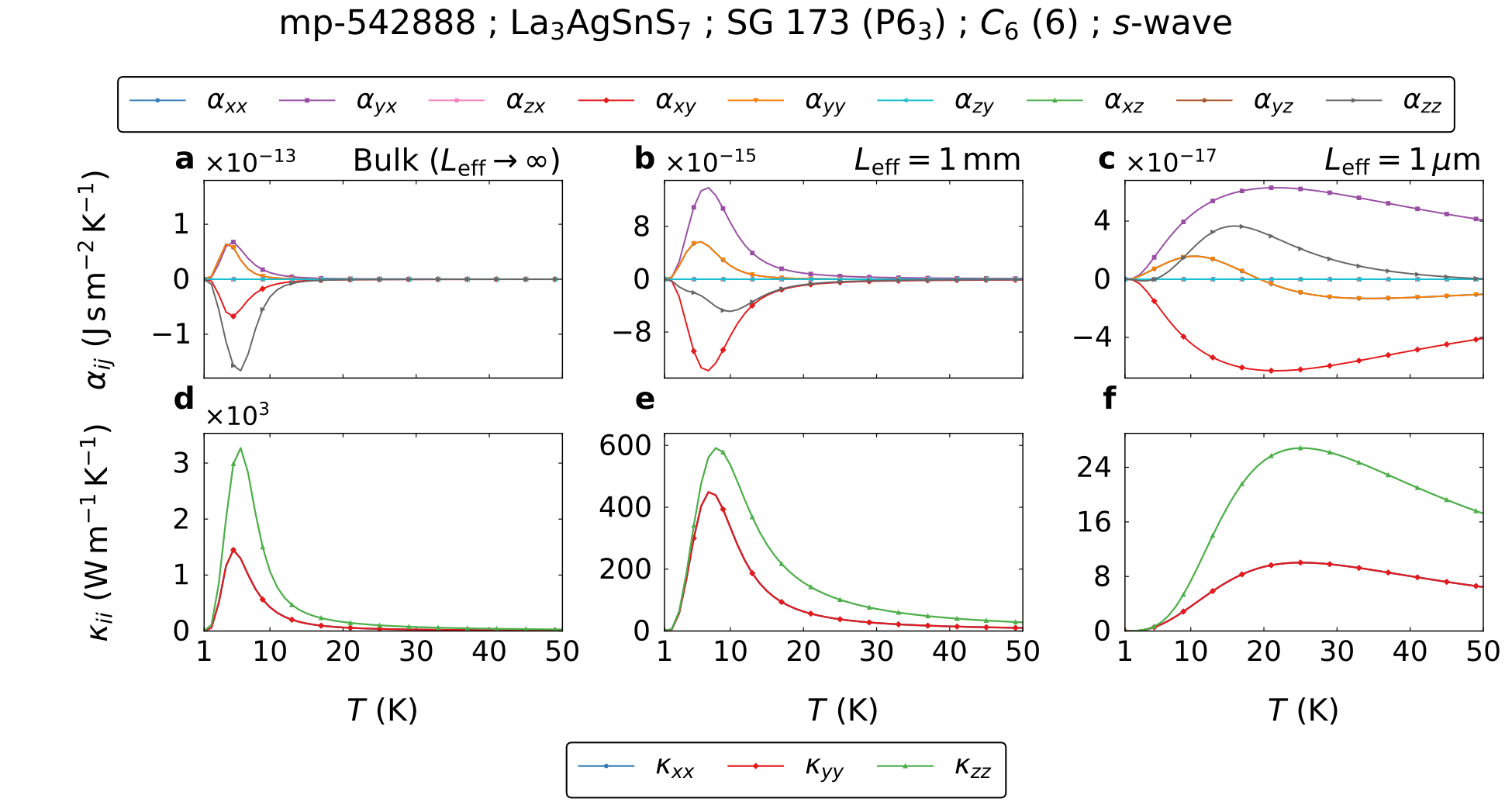}
  \caption{Temperature dependence of the phonon Edelstein susceptibility and lattice thermal conductivity of $\mathrm{La_{3}AgSnS_{7}}$ (\texttt{mp-542888}) in SG 173 (see Table~\ref{tab:ideal-transport}). (a)--(c) Signed components of the phonon Edelstein tensor $\alpha_{ij}$ for bulk, $L_{\rm eff} = 1$\,mm, and $L_{\rm eff} = 1$\,$\mu$m, respectively. (d)--(f) Diagonal lattice thermal conductivity components $\kappa_{xx}$, $\kappa_{yy}$, and $\kappa_{zz}$ for the same sizes. Colors and markers distinguish the tensor components.}
  \label{fig:response-mp-542888}
  \end{figure}

\begin{figure}[!p]
  \centering
  \includegraphics[width=\linewidth]{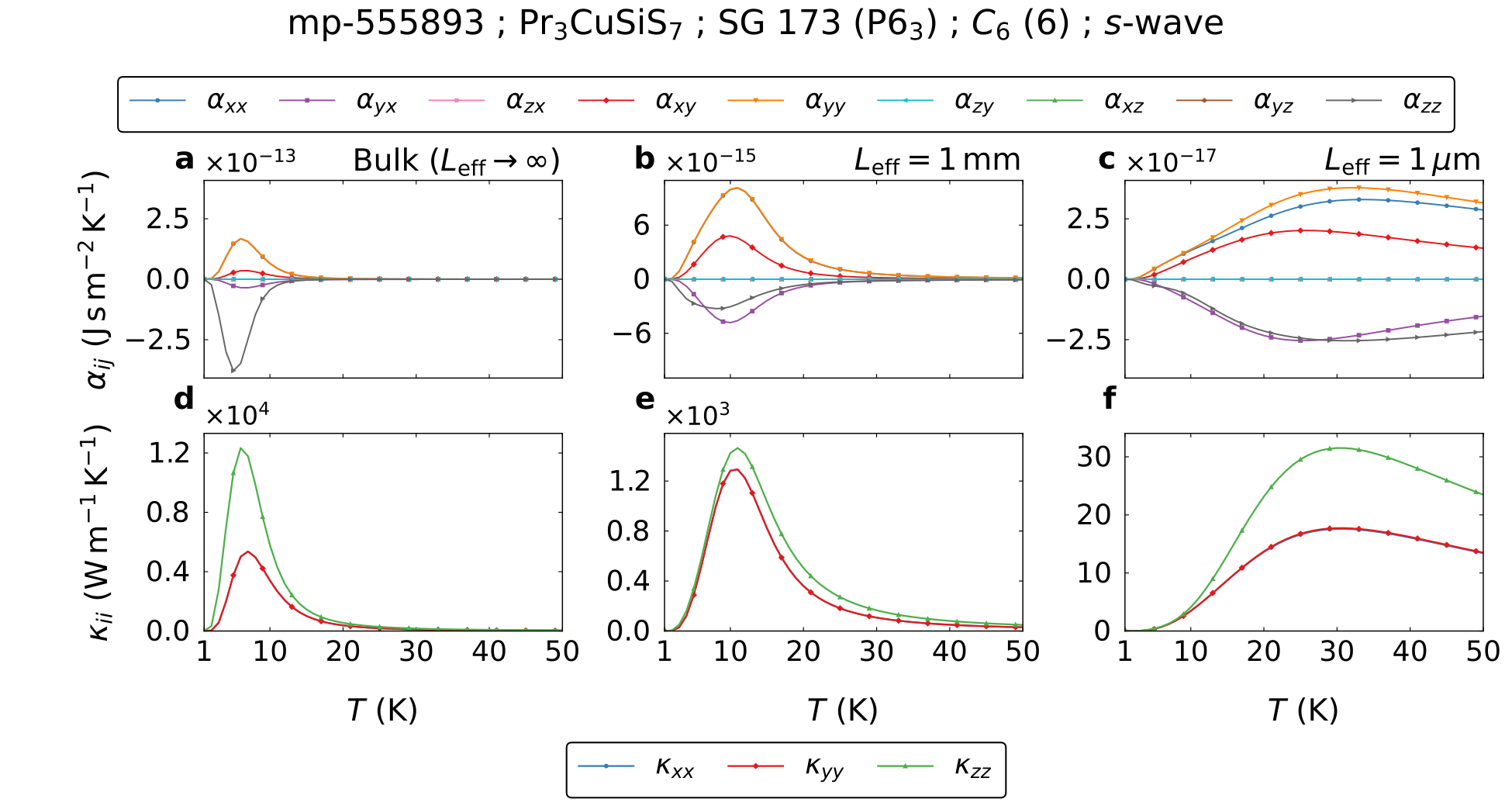}
  \caption{Temperature dependence of the phonon Edelstein susceptibility and lattice thermal conductivity of $\mathrm{Pr_{3}CuSiS_{7}}$ (\texttt{mp-555893}) in SG 173 (see Table~\ref{tab:ideal-transport}). (a)--(c) Signed components of the phonon Edelstein tensor $\alpha_{ij}$ for bulk, $L_{\rm eff} = 1$\,mm, and $L_{\rm eff} = 1$\,$\mu$m, respectively. (d)--(f) Diagonal lattice thermal conductivity components $\kappa_{xx}$, $\kappa_{yy}$, and $\kappa_{zz}$ for the same sizes. Colors and markers distinguish the tensor components.}
  \label{fig:response-mp-555893}
  \end{figure}

\begin{figure}[!p]
  \centering
  \includegraphics[width=\linewidth]{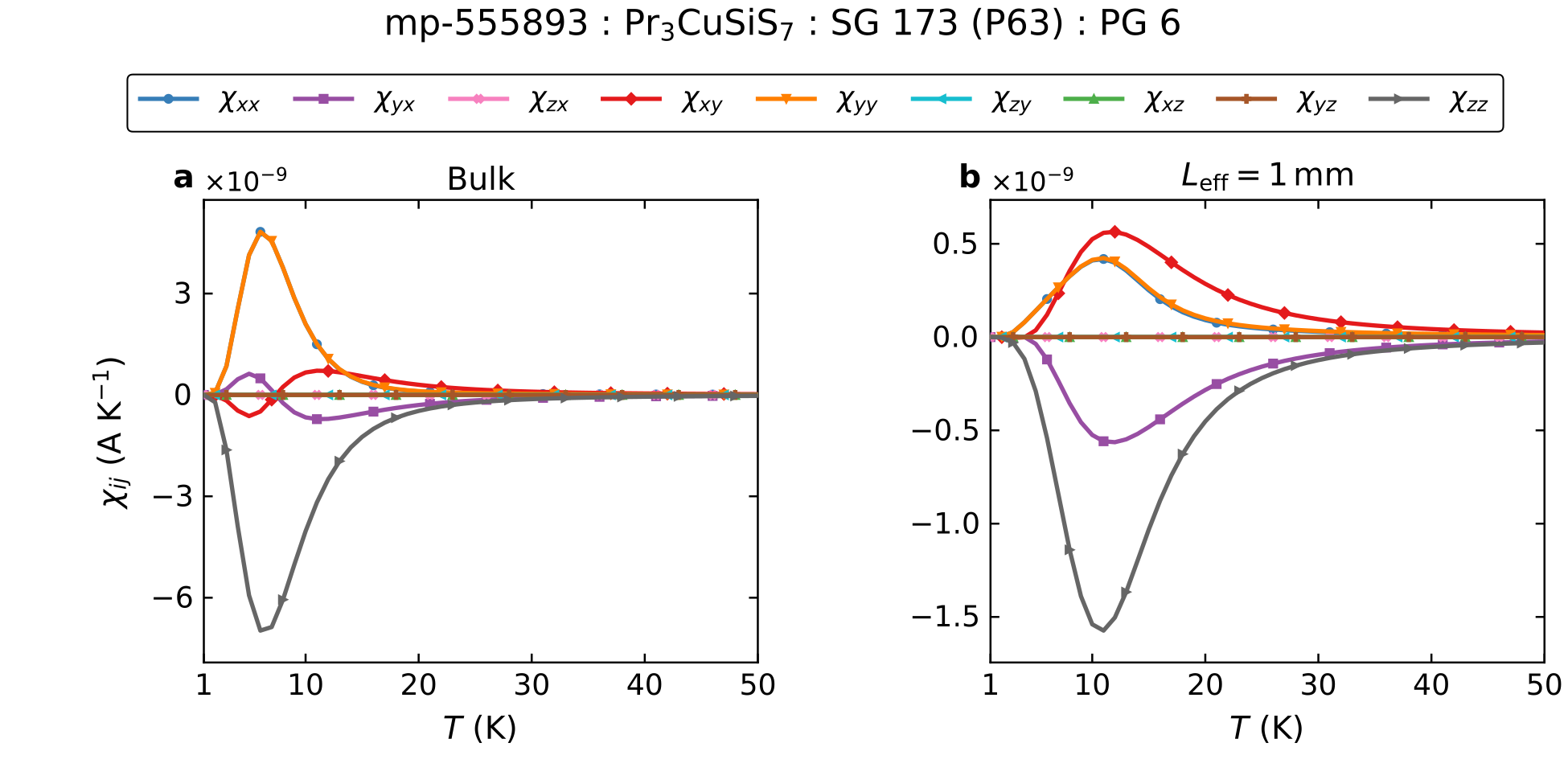}
  \caption{Temperature dependence of the phonon magnetic  susceptibility  of $\mathrm{Pr_{3}CuSiS_{7}}$ (\texttt{mp-555893}) in SG 173 (see Table~\ref{tab:ideal-transport}). The left and right panels show the nine signed components of $\chi_{ij}$ for bulk and $L_{\rm eff} = 1$\,mm, respectively. Colors and markers distinguish the tensor components.}
  \label{fig:ideal-chi-mp-555893}
  \end{figure}

\begin{figure}[!p]
  \centering
  \includegraphics[width=\linewidth]{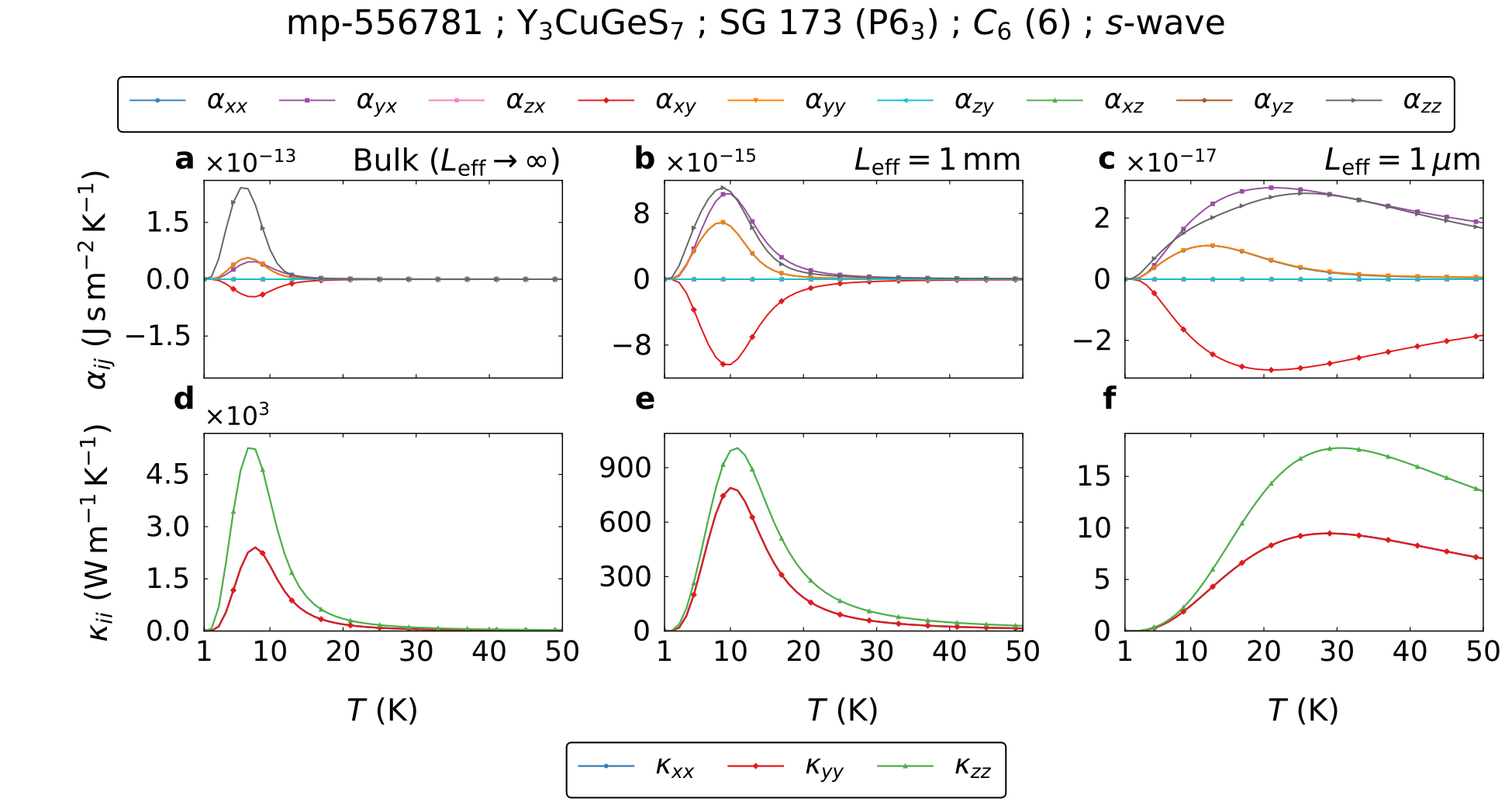}
  \caption{Temperature dependence of the phonon Edelstein susceptibility and lattice thermal conductivity of $\mathrm{Y_{3}CuGeS_{7}}$ (\texttt{mp-556781}) in SG 173 (see Table~\ref{tab:ideal-transport}). (a)--(c) Signed components of the phonon Edelstein tensor $\alpha_{ij}$ for bulk, $L_{\rm eff} = 1$\,mm, and $L_{\rm eff} = 1$\,$\mu$m, respectively. (d)--(f) Diagonal lattice thermal conductivity components $\kappa_{xx}$, $\kappa_{yy}$, and $\kappa_{zz}$ for the same sizes. Colors and markers distinguish the tensor components.}
  \label{fig:response-mp-556781}
  \end{figure}

\begin{figure}[!p]
  \centering
  \includegraphics[width=\linewidth]{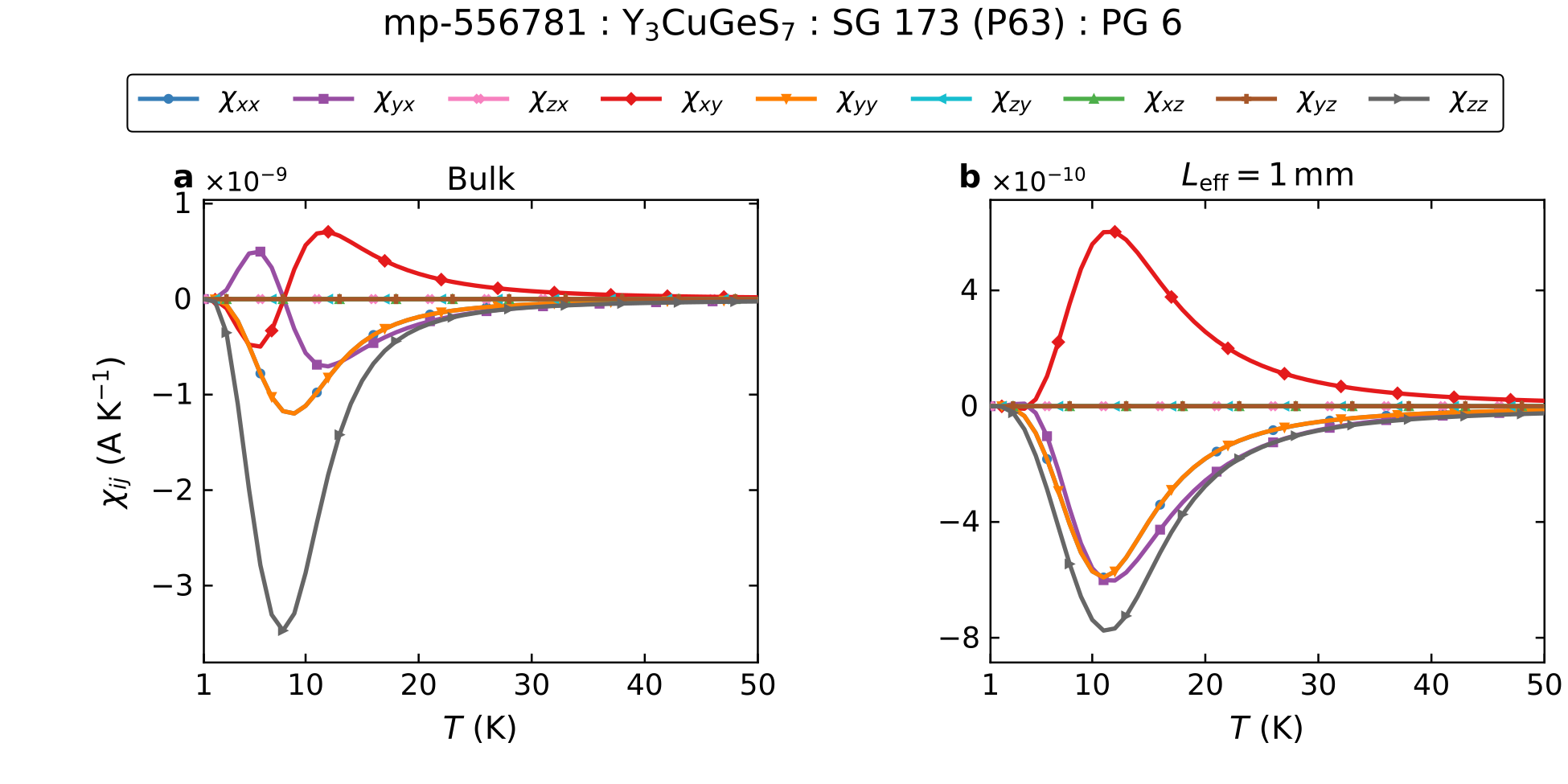}
  \caption{Temperature dependence of the phonon magnetic  susceptibility  of $\mathrm{Y_{3}CuGeS_{7}}$ (\texttt{mp-556781}) in SG 173 (see Table~\ref{tab:ideal-transport}). The left and right panels show the nine signed components of $\chi_{ij}$ for bulk and $L_{\rm eff} = 1$\,mm, respectively. Colors and markers distinguish the tensor components.}
  \label{fig:ideal-chi-mp-556781}
  \end{figure}

\begin{figure}[!p]
  \centering
  \includegraphics[width=\linewidth]{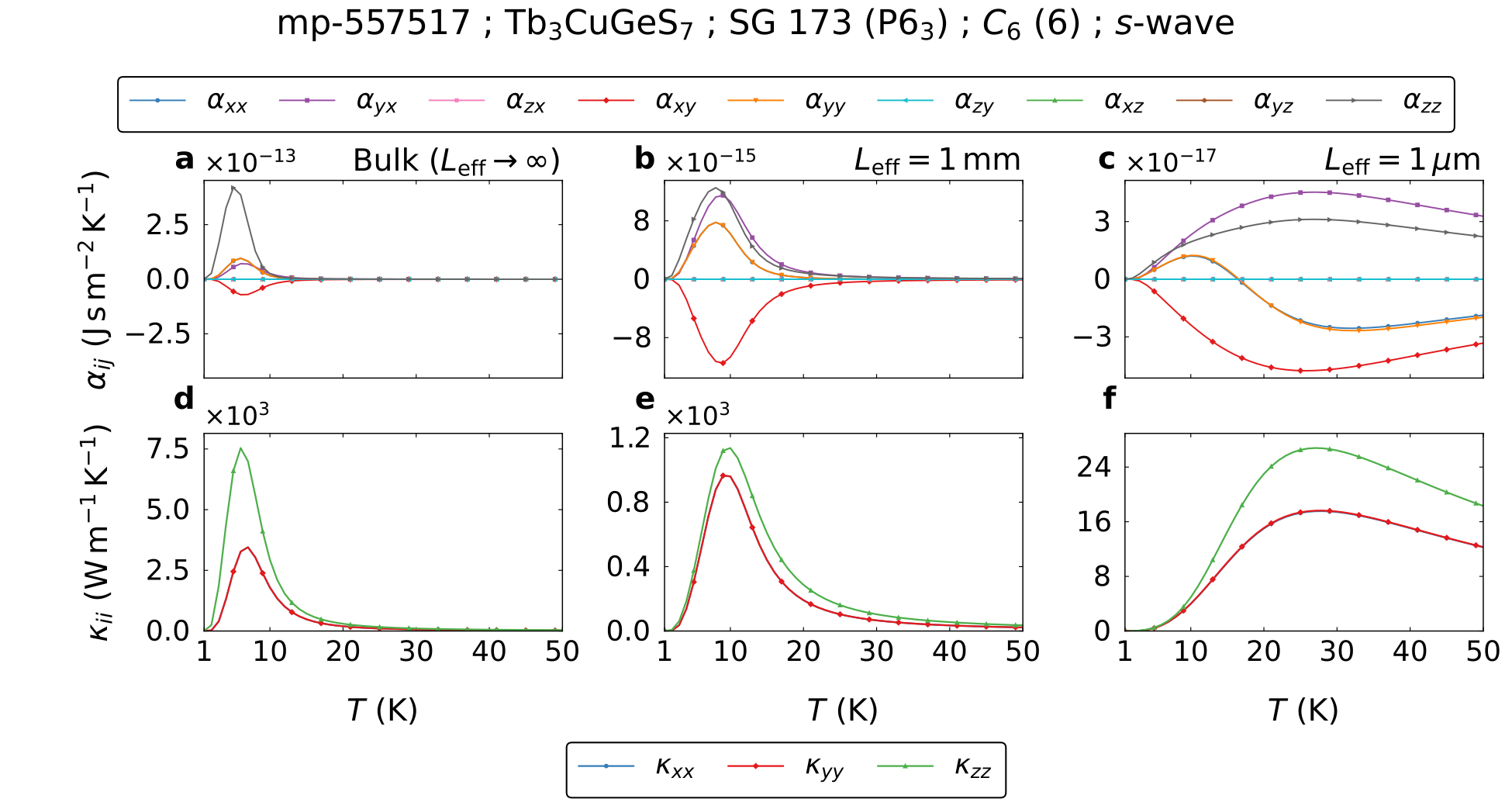}
  \caption{Temperature dependence of the phonon Edelstein susceptibility and lattice thermal conductivity of $\mathrm{Tb_{3}CuGeS_{7}}$ (\texttt{mp-557517}) in SG 173 (see Table~\ref{tab:ideal-transport}). (a)--(c) Signed components of the phonon Edelstein tensor $\alpha_{ij}$ for bulk, $L_{\rm eff} = 1$\,mm, and $L_{\rm eff} = 1$\,$\mu$m, respectively. (d)--(f) Diagonal lattice thermal conductivity components $\kappa_{xx}$, $\kappa_{yy}$, and $\kappa_{zz}$ for the same sizes. Colors and markers distinguish the tensor components.}
  \label{fig:response-mp-557517}
  \end{figure}

\begin{figure}[!p]
  \centering
  \includegraphics[width=\linewidth]{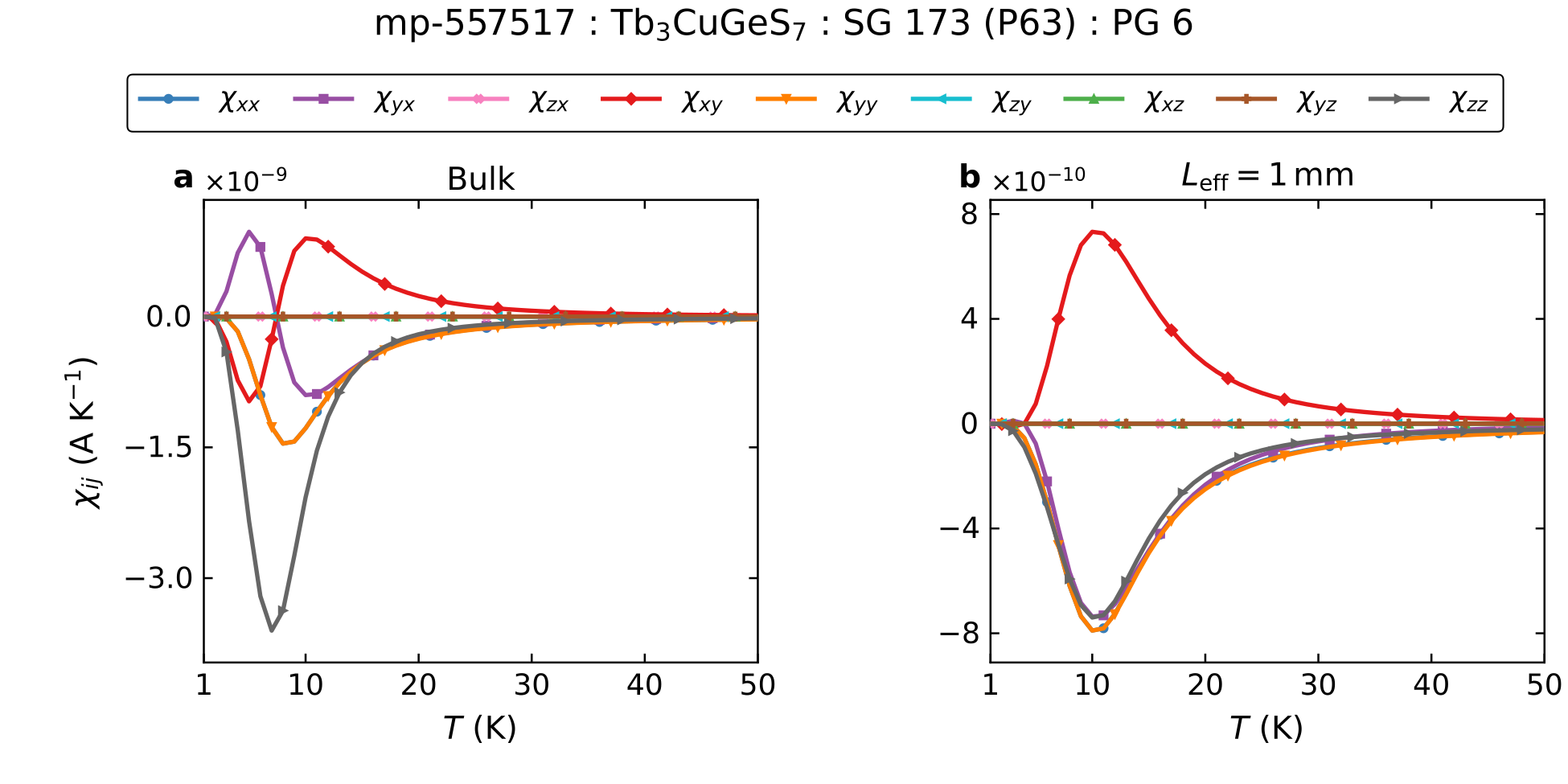}
  \caption{Temperature dependence of the phonon magnetic  susceptibility  of $\mathrm{Tb_{3}CuGeS_{7}}$ (\texttt{mp-557517}) in SG 173 (see Table~\ref{tab:ideal-transport}). The left and right panels show the nine signed components of $\chi_{ij}$ for bulk and $L_{\rm eff} = 1$\,mm, respectively. Colors and markers distinguish the tensor components.}
  \label{fig:ideal-chi-mp-557517}
  \end{figure}

\begin{figure}[!p]
  \centering
  \includegraphics[width=\linewidth]{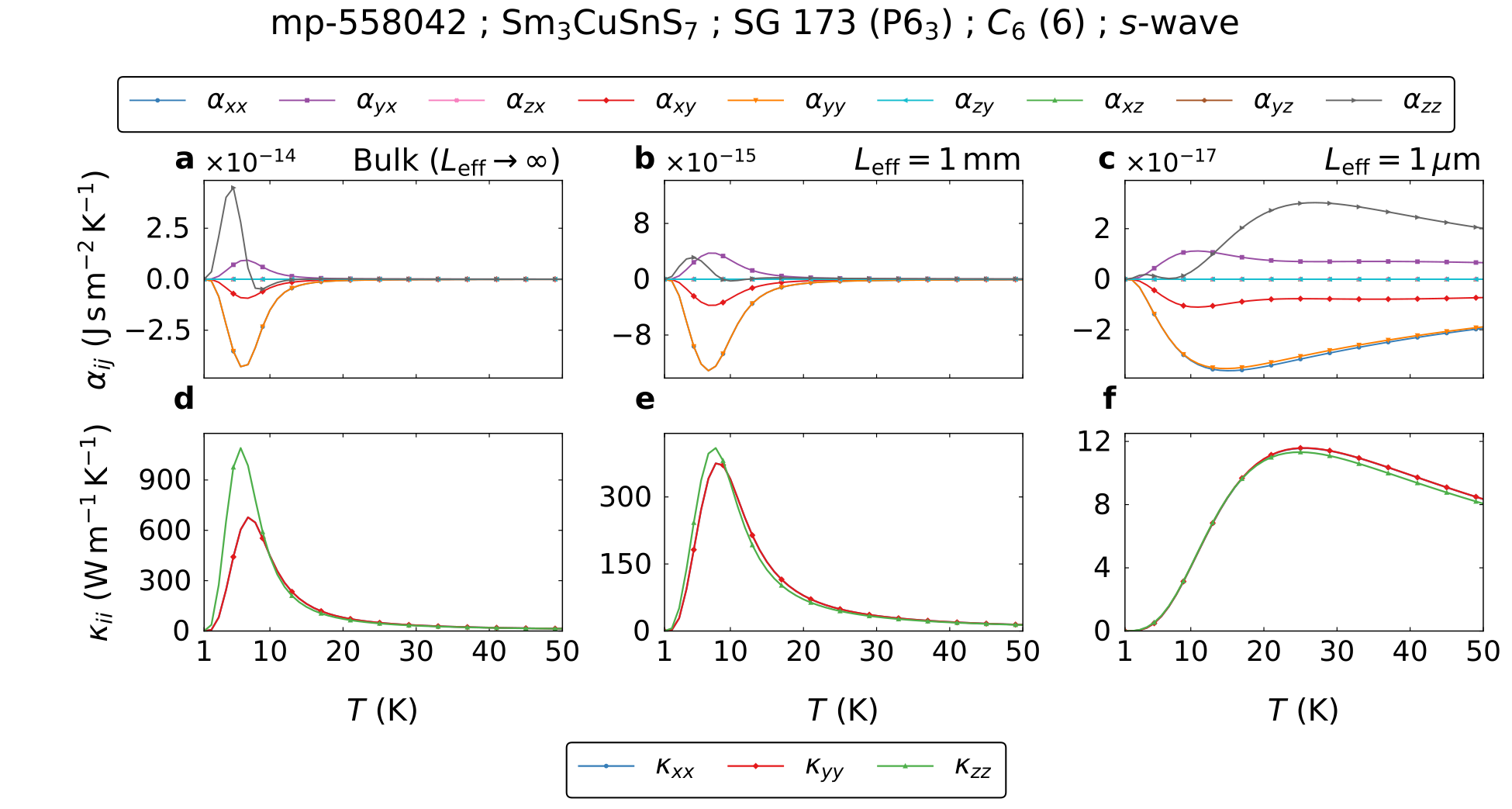}
  \caption{Temperature dependence of the phonon Edelstein susceptibility and lattice thermal conductivity of $\mathrm{Sm_{3}CuSnS_{7}}$ (\texttt{mp-558042}) in SG 173 (see Table~\ref{tab:ideal-transport}). (a)--(c) Signed components of the phonon Edelstein tensor $\alpha_{ij}$ for bulk, $L_{\rm eff} = 1$\,mm, and $L_{\rm eff} = 1$\,$\mu$m, respectively. (d)--(f) Diagonal lattice thermal conductivity components $\kappa_{xx}$, $\kappa_{yy}$, and $\kappa_{zz}$ for the same sizes. Colors and markers distinguish the tensor components.}
  \label{fig:response-mp-558042}
  \end{figure}

\begin{figure}[!p]
  \centering
  \includegraphics[width=\linewidth]{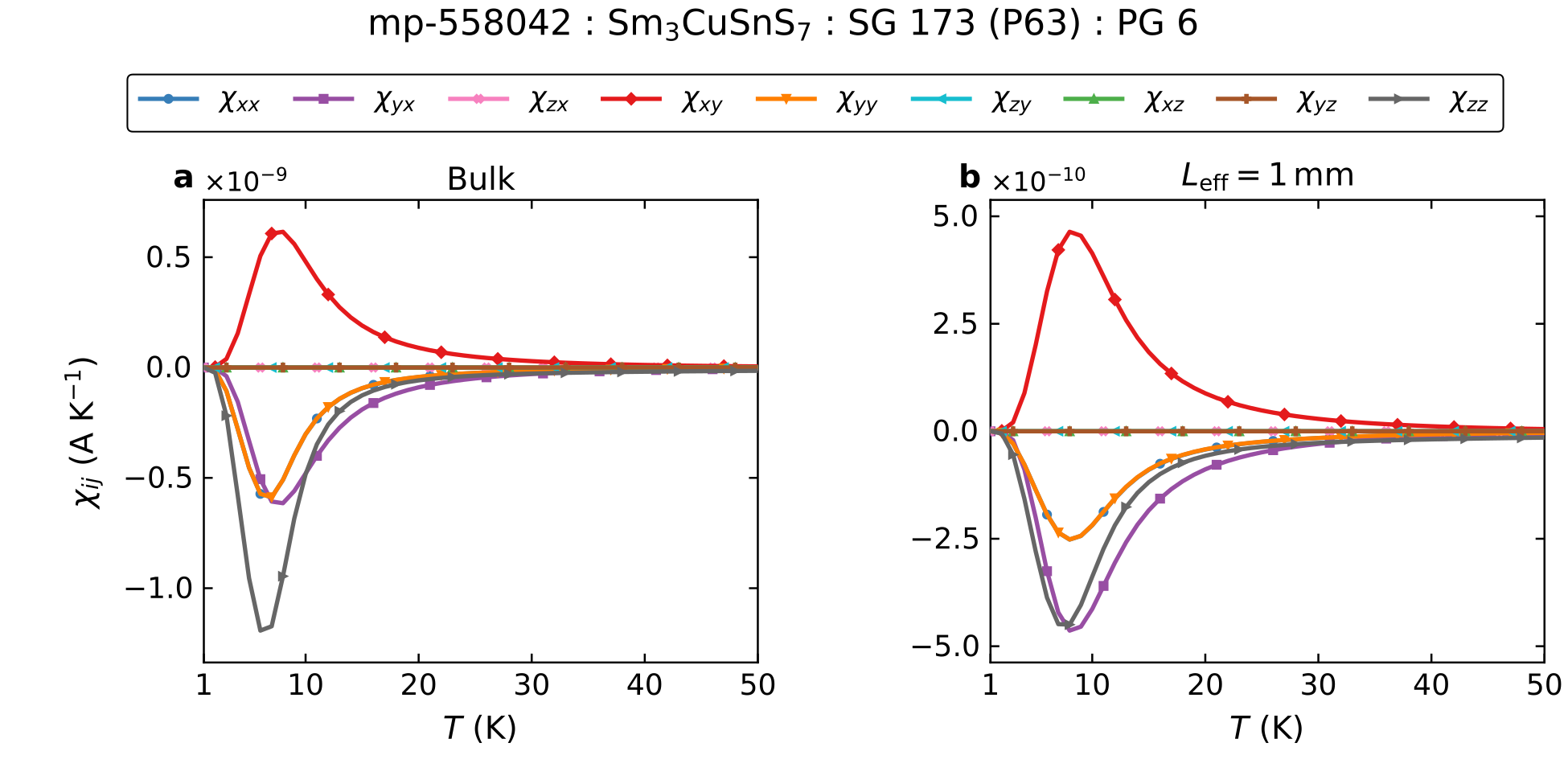}
  \caption{Temperature dependence of the phonon magnetic  susceptibility  of $\mathrm{Sm_{3}CuSnS_{7}}$ (\texttt{mp-558042}) in SG 173 (see Table~\ref{tab:ideal-transport}). The left and right panels show the nine signed components of $\chi_{ij}$ for bulk and $L_{\rm eff} = 1$\,mm, respectively. Colors and markers distinguish the tensor components.}
  \label{fig:ideal-chi-mp-558042}
  \end{figure}

\begin{figure}[!p]
  \centering
  \includegraphics[width=\linewidth]{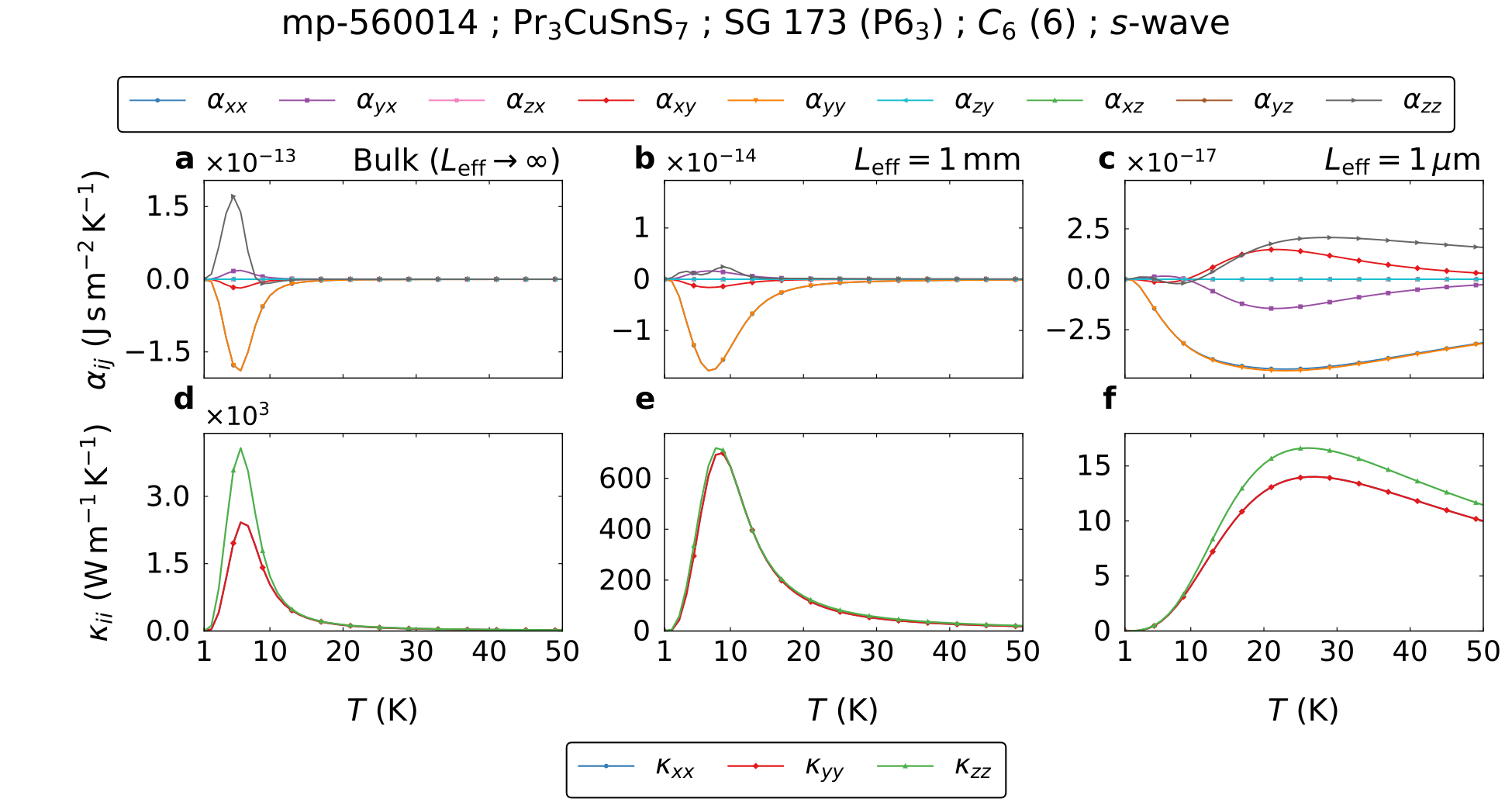}
  \caption{Temperature dependence of the phonon Edelstein susceptibility and lattice thermal conductivity of $\mathrm{Pr_{3}CuSnS_{7}}$ (\texttt{mp-560014}) in SG 173 (see Table~\ref{tab:ideal-transport}). (a)--(c) Signed components of the phonon Edelstein tensor $\alpha_{ij}$ for bulk, $L_{\rm eff} = 1$\,mm, and $L_{\rm eff} = 1$\,$\mu$m, respectively. (d)--(f) Diagonal lattice thermal conductivity components $\kappa_{xx}$, $\kappa_{yy}$, and $\kappa_{zz}$ for the same sizes. Colors and markers distinguish the tensor components.}
  \label{fig:response-mp-560014}
  \end{figure}

\begin{figure}[!p]
  \centering
  \includegraphics[width=\linewidth]{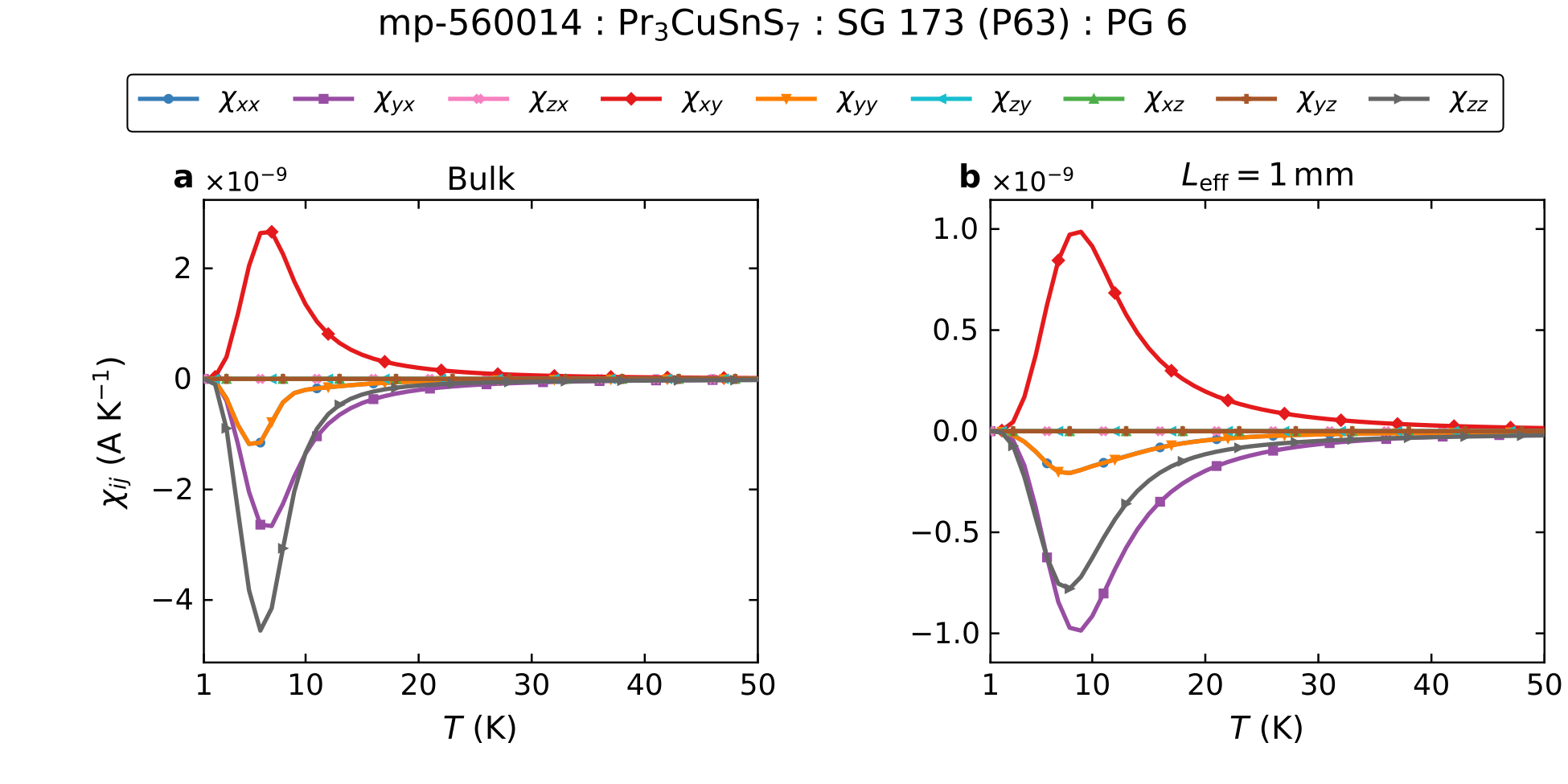}
  \caption{Temperature dependence of the phonon magnetic  susceptibility  of $\mathrm{Pr_{3}CuSnS_{7}}$ (\texttt{mp-560014}) in SG 173 (see Table~\ref{tab:ideal-transport}). The left and right panels show the nine signed components of $\chi_{ij}$ for bulk and $L_{\rm eff} = 1$\,mm, respectively. Colors and markers distinguish the tensor components.}
  \label{fig:ideal-chi-mp-560014}
  \end{figure}

\begin{figure}[!p]
  \centering
  \includegraphics[width=\linewidth]{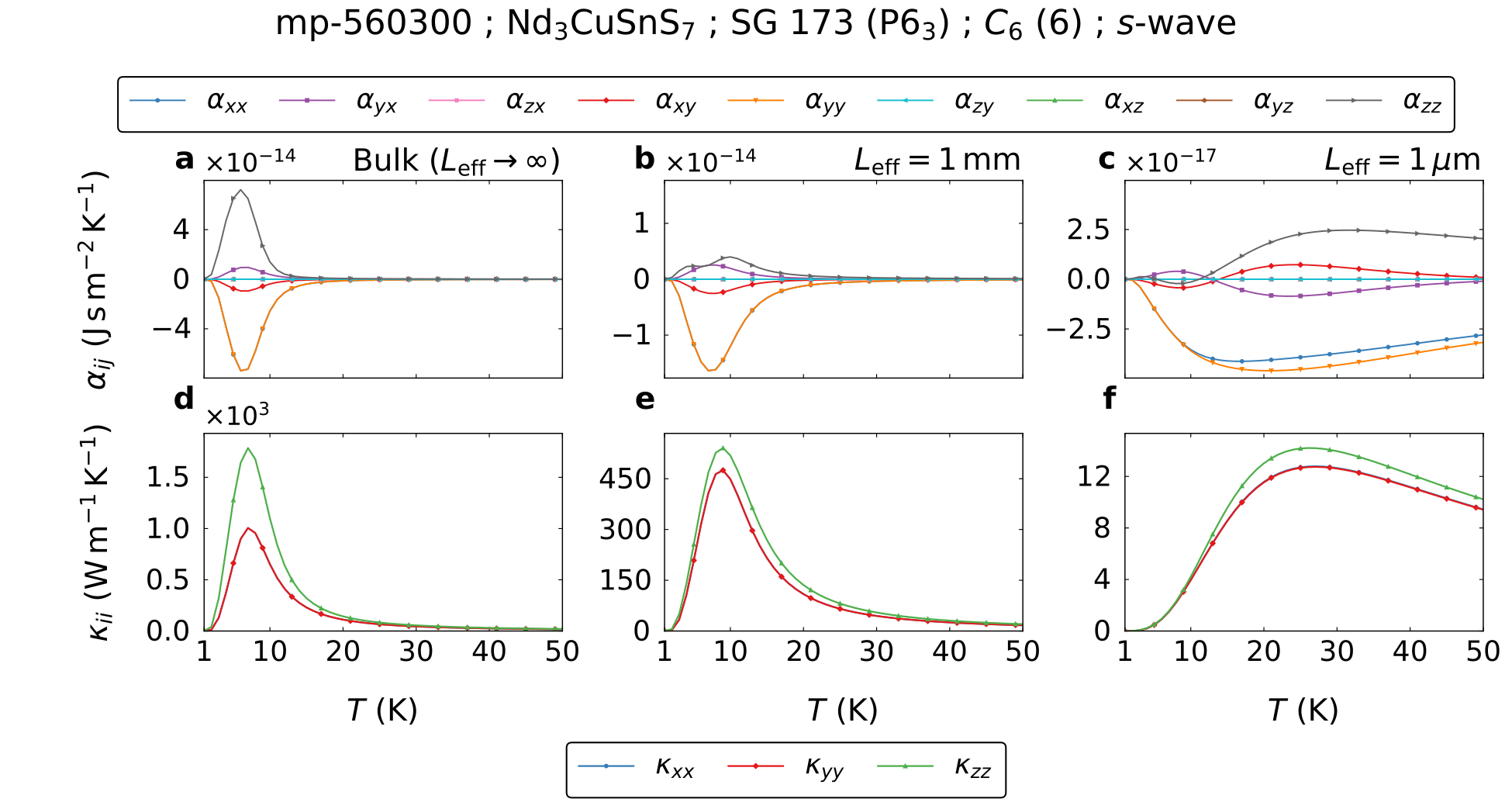}
  \caption{Temperature dependence of the phonon Edelstein susceptibility and lattice thermal conductivity of $\mathrm{Nd_{3}CuSnS_{7}}$ (\texttt{mp-560300}) in SG 173 (see Table~\ref{tab:ideal-transport}). (a)--(c) Signed components of the phonon Edelstein tensor $\alpha_{ij}$ for bulk, $L_{\rm eff} = 1$\,mm, and $L_{\rm eff} = 1$\,$\mu$m, respectively. (d)--(f) Diagonal lattice thermal conductivity components $\kappa_{xx}$, $\kappa_{yy}$, and $\kappa_{zz}$ for the same sizes. Colors and markers distinguish the tensor components.}
  \label{fig:response-mp-560300}
  \end{figure}

\begin{figure}[!p]
  \centering
  \includegraphics[width=\linewidth]{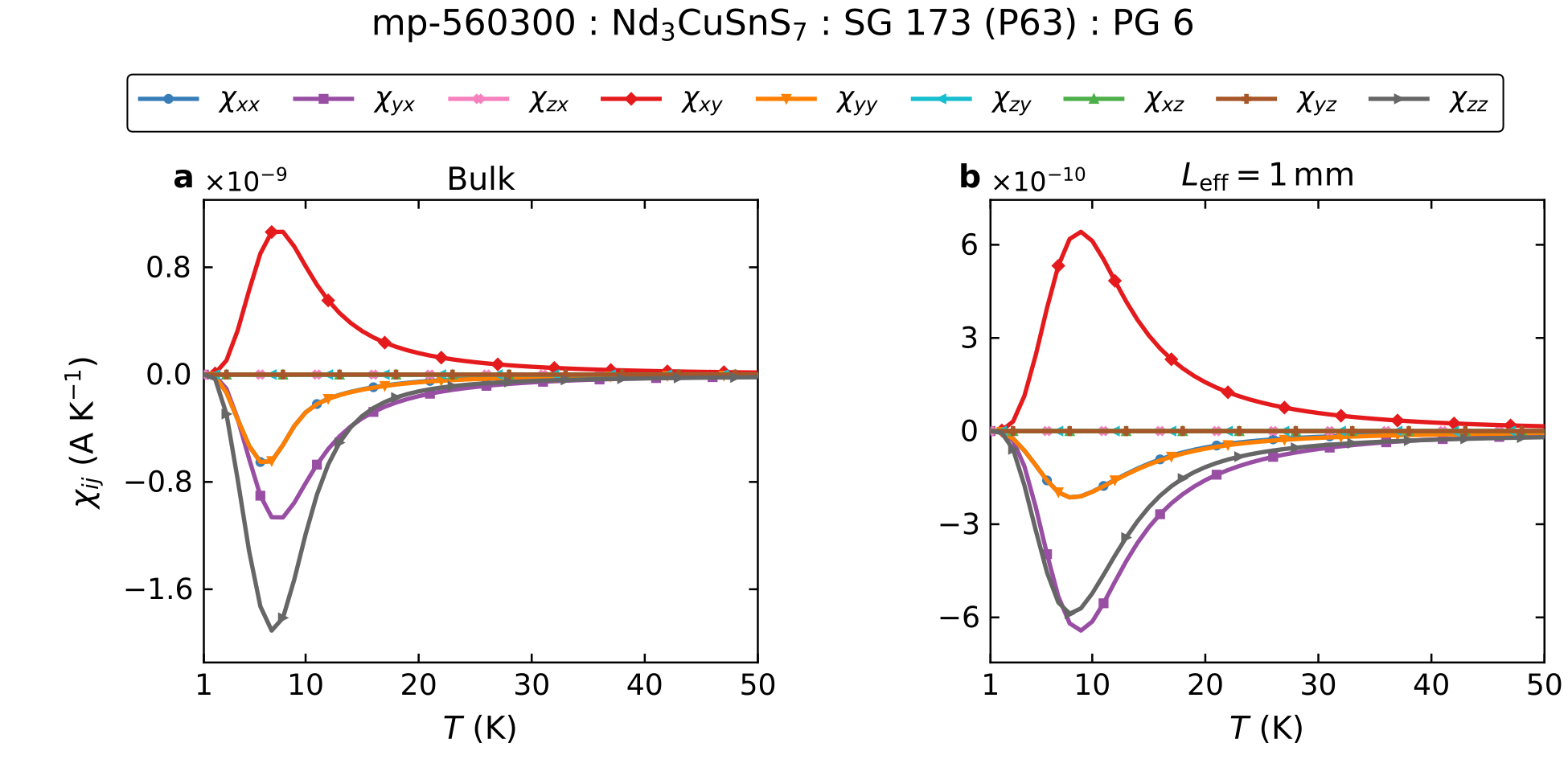}
  \caption{Temperature dependence of the phonon magnetic  susceptibility  of $\mathrm{Nd_{3}CuSnS_{7}}$ (\texttt{mp-560300}) in SG 173 (see Table~\ref{tab:ideal-transport}). The left and right panels show the nine signed components of $\chi_{ij}$ for bulk and $L_{\rm eff} = 1$\,mm, respectively. Colors and markers distinguish the tensor components.}
  \label{fig:ideal-chi-mp-560300}
  \end{figure}

\begin{figure}[!p]
  \centering
  \includegraphics[width=\linewidth]{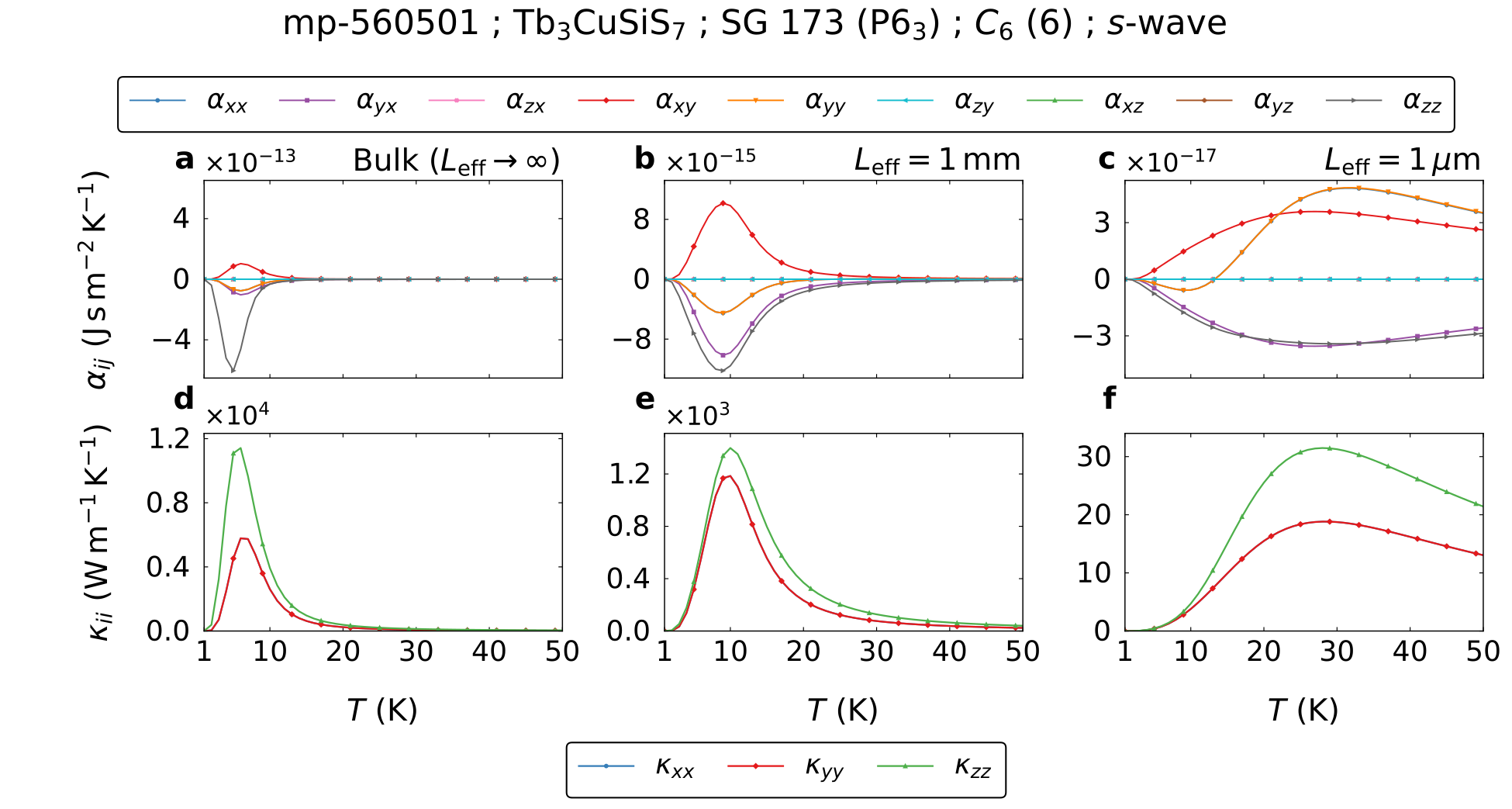}
  \caption{Temperature dependence of the phonon Edelstein susceptibility and lattice thermal conductivity of $\mathrm{Tb_{3}CuSiS_{7}}$ (\texttt{mp-560501}) in SG 173 (see Table~\ref{tab:ideal-transport}). (a)--(c) Signed components of the phonon Edelstein tensor $\alpha_{ij}$ for bulk, $L_{\rm eff} = 1$\,mm, and $L_{\rm eff} = 1$\,$\mu$m, respectively. (d)--(f) Diagonal lattice thermal conductivity components $\kappa_{xx}$, $\kappa_{yy}$, and $\kappa_{zz}$ for the same sizes. Colors and markers distinguish the tensor components.}
  \label{fig:response-mp-560501}
  \end{figure}

\begin{figure}[!p]
  \centering
  \includegraphics[width=\linewidth]{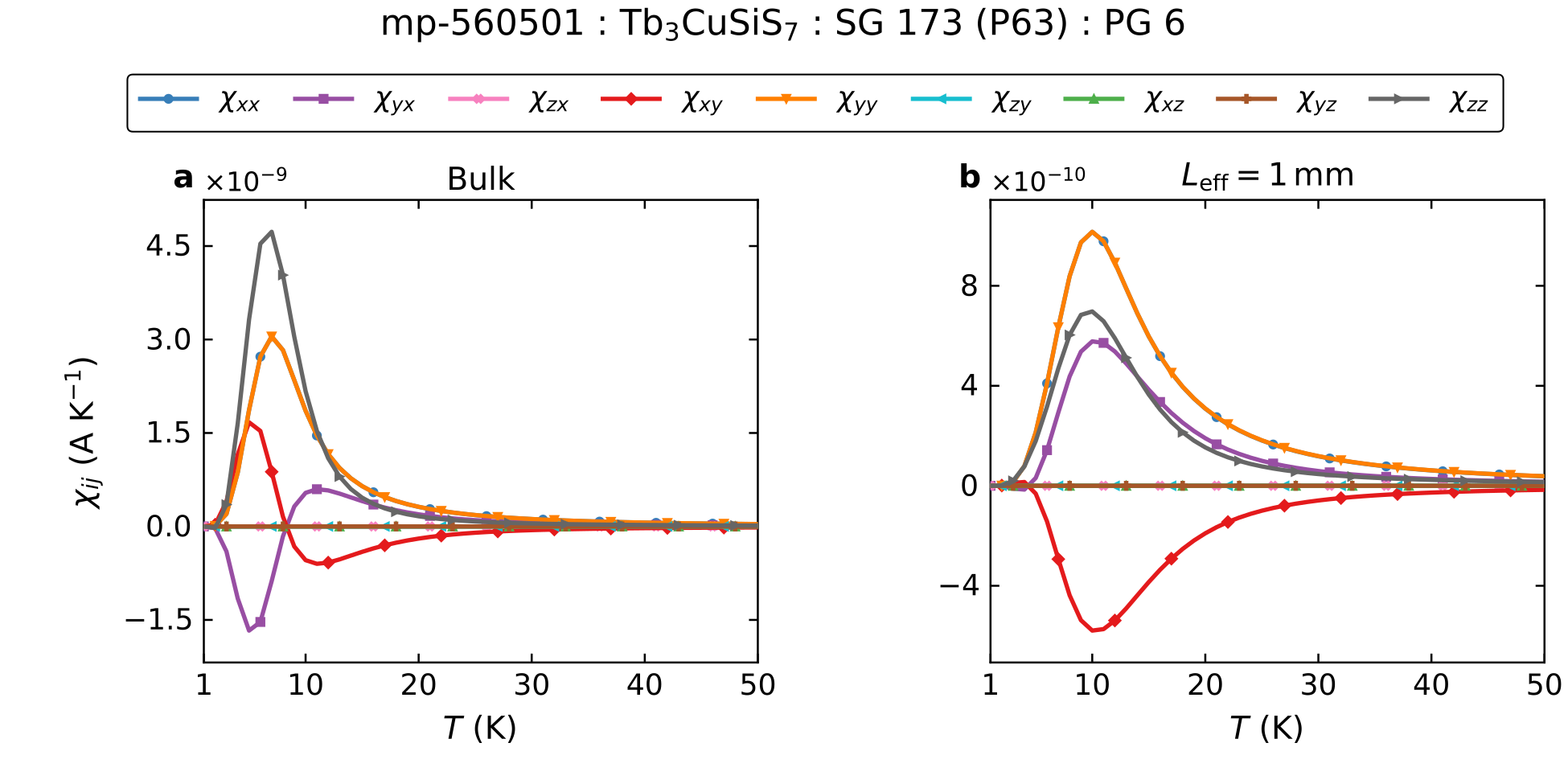}
  \caption{Temperature dependence of the phonon magnetic  susceptibility  of $\mathrm{Tb_{3}CuSiS_{7}}$ (\texttt{mp-560501}) in SG 173 (see Table~\ref{tab:ideal-transport}). The left and right panels show the nine signed components of $\chi_{ij}$ for bulk and $L_{\rm eff} = 1$\,mm, respectively. Colors and markers distinguish the tensor components.}
  \label{fig:ideal-chi-mp-560501}
  \end{figure}

\begin{figure}[!p]
  \centering
  \includegraphics[width=\linewidth]{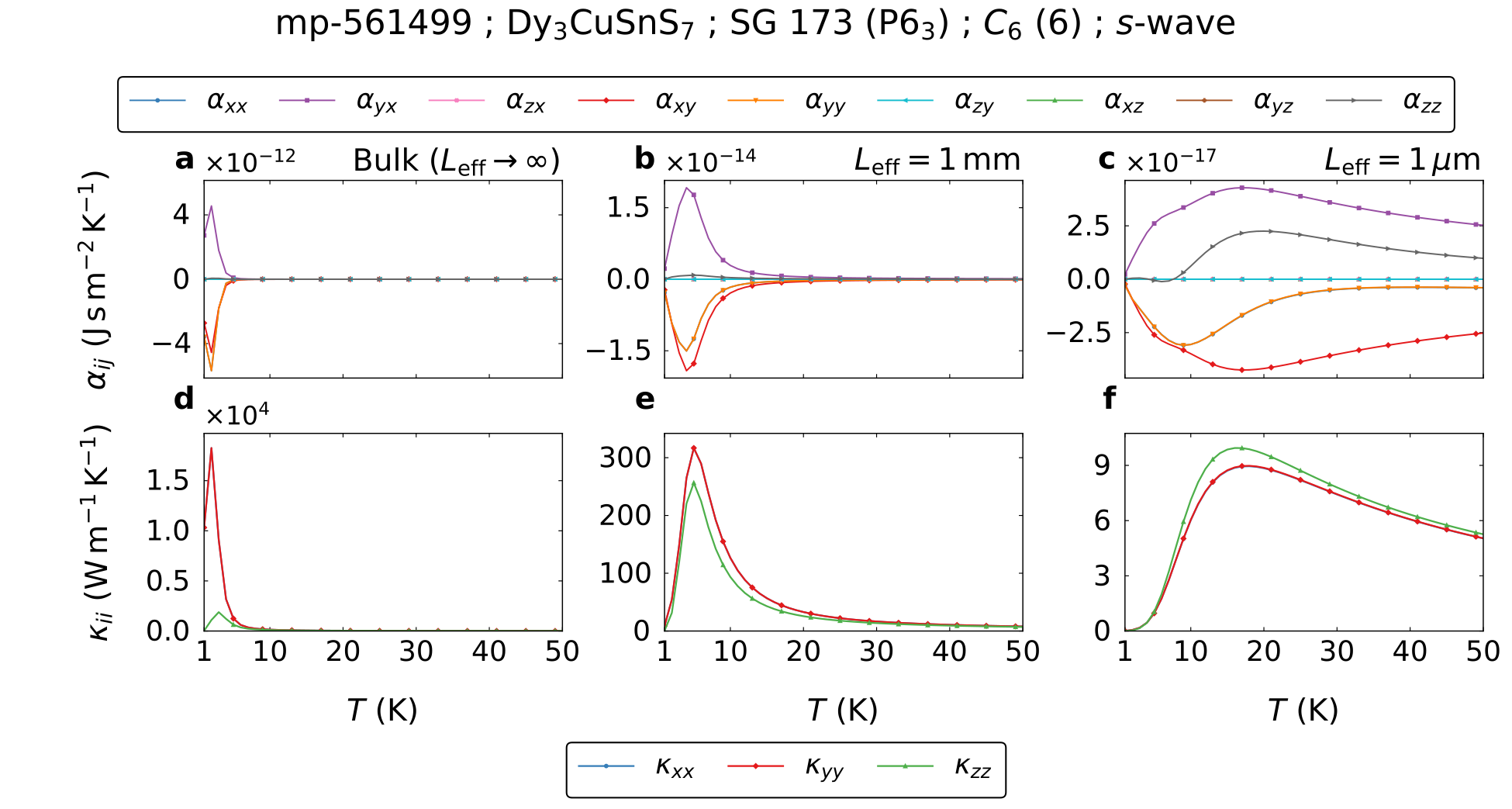}
  \caption{Temperature dependence of the phonon Edelstein susceptibility and lattice thermal conductivity of $\mathrm{Dy_{3}CuSnS_{7}}$ (\texttt{mp-561499}) in SG 173 (see Table~\ref{tab:ideal-transport}). (a)--(c) Signed components of the phonon Edelstein tensor $\alpha_{ij}$ for bulk, $L_{\rm eff} = 1$\,mm, and $L_{\rm eff} = 1$\,$\mu$m, respectively. (d)--(f) Diagonal lattice thermal conductivity components $\kappa_{xx}$, $\kappa_{yy}$, and $\kappa_{zz}$ for the same sizes. Colors and markers distinguish the tensor components.}
  \label{fig:response-mp-561499}
  \end{figure}

\begin{figure}[!p]
  \centering
  \includegraphics[width=\linewidth]{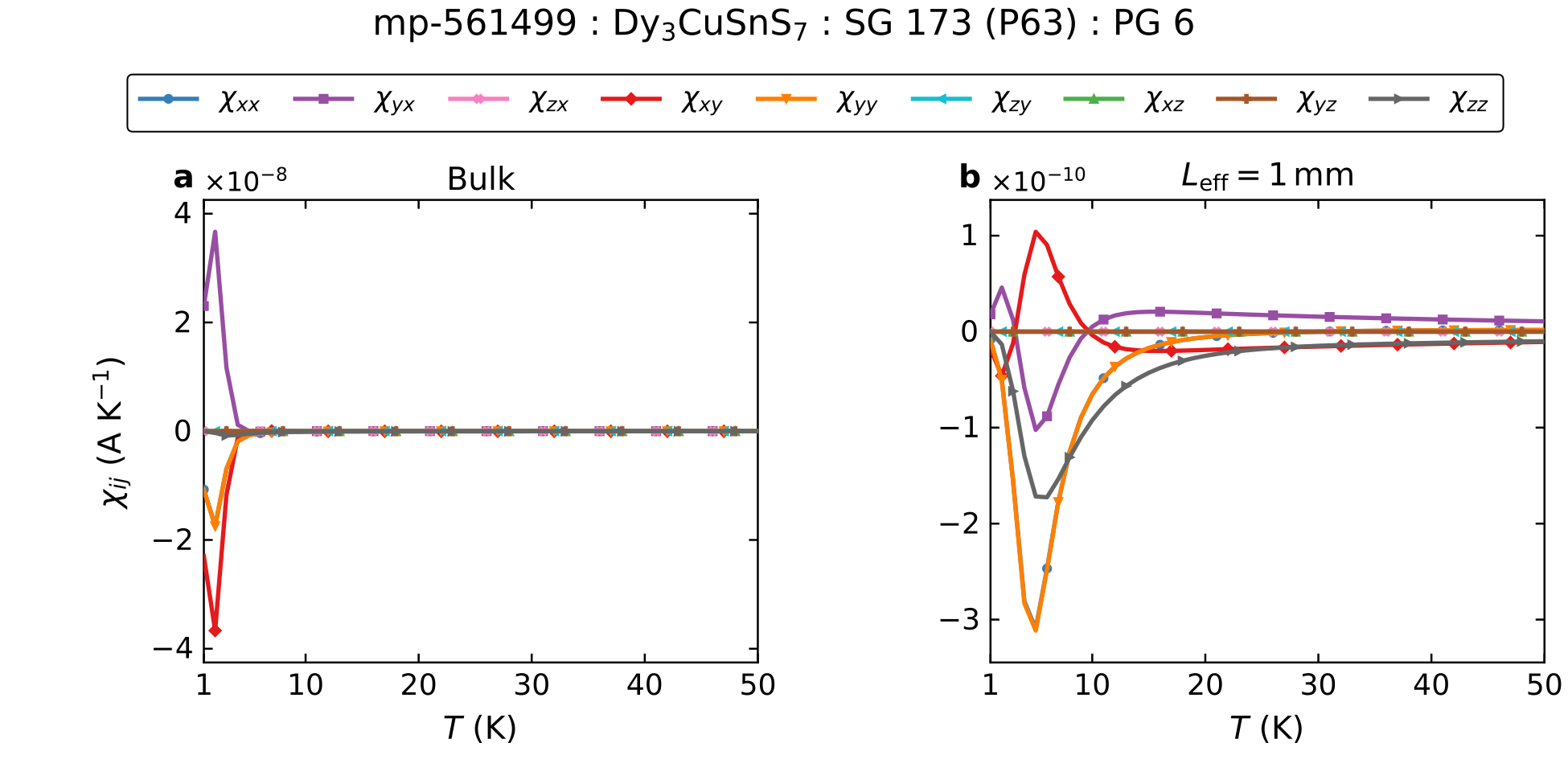}
  \caption{Temperature dependence of the phonon magnetic  susceptibility  of $\mathrm{Dy_{3}CuSnS_{7}}$ (\texttt{mp-561499}) in SG 173 (see Table~\ref{tab:ideal-transport}). The left and right panels show the nine signed components of $\chi_{ij}$ for bulk and $L_{\rm eff} = 1$\,mm, respectively. Colors and markers distinguish the tensor components.}
  \label{fig:ideal-chi-mp-561499}
  \end{figure}

\begin{figure}[!p]
  \centering
  \includegraphics[width=\linewidth]{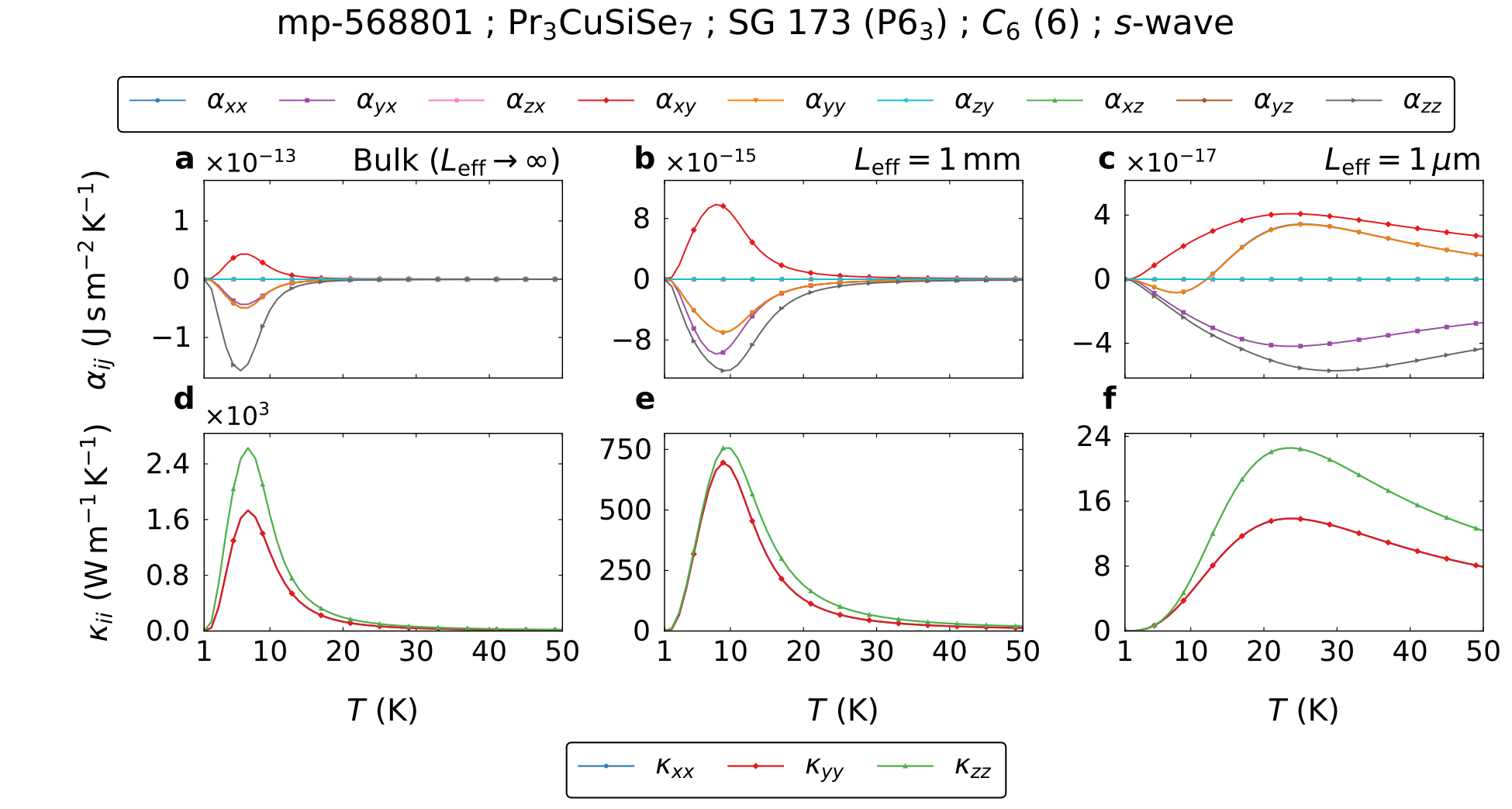}
  \caption{Temperature dependence of the phonon Edelstein susceptibility and lattice thermal conductivity of $\mathrm{Pr_{3}CuSiSe_{7}}$ (\texttt{mp-568801}) in SG 173 (see Table~\ref{tab:ideal-transport}). (a)--(c) Signed components of the phonon Edelstein tensor $\alpha_{ij}$ for bulk, $L_{\rm eff} = 1$\,mm, and $L_{\rm eff} = 1$\,$\mu$m, respectively. (d)--(f) Diagonal lattice thermal conductivity components $\kappa_{xx}$, $\kappa_{yy}$, and $\kappa_{zz}$ for the same sizes. Colors and markers distinguish the tensor components.}
  \label{fig:response-mp-568801}
  \end{figure}

\begin{figure}[!p]
  \centering
  \includegraphics[width=\linewidth]{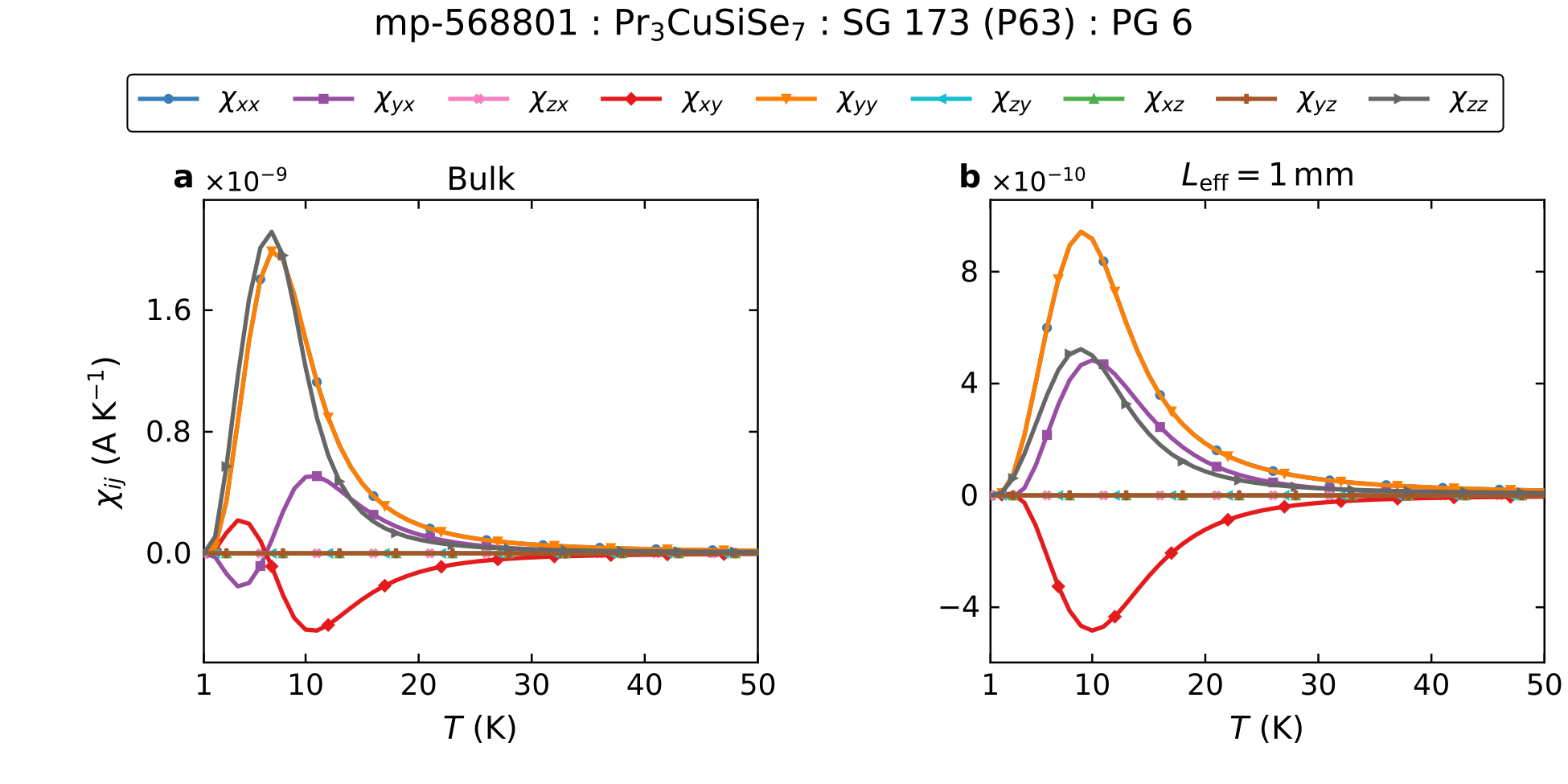}
  \caption{Temperature dependence of the phonon magnetic  susceptibility  of $\mathrm{Pr_{3}CuSiSe_{7}}$ (\texttt{mp-568801}) in SG 173 (see Table~\ref{tab:ideal-transport}). The left and right panels show the nine signed components of $\chi_{ij}$ for bulk and $L_{\rm eff} = 1$\,mm, respectively. Colors and markers distinguish the tensor components.}
  \label{fig:ideal-chi-mp-568801}
  \end{figure}

\begin{figure}[!p]
  \centering
  \includegraphics[width=\linewidth]{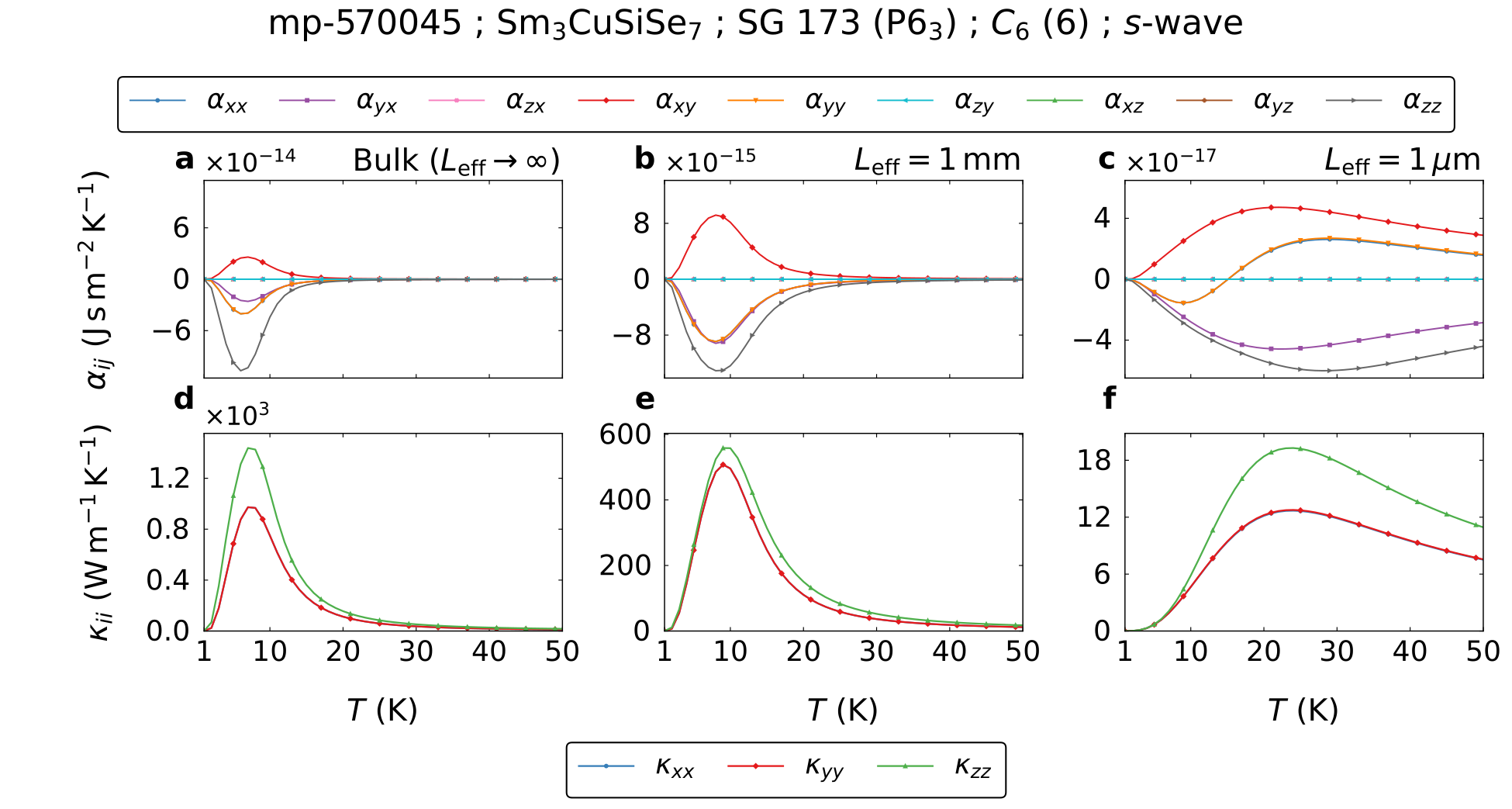}
  \caption{Temperature dependence of the phonon Edelstein susceptibility and lattice thermal conductivity of $\mathrm{Sm_{3}CuSiSe_{7}}$ (\texttt{mp-570045}) in SG 173 (see Table~\ref{tab:ideal-transport}). (a)--(c) Signed components of the phonon Edelstein tensor $\alpha_{ij}$ for bulk, $L_{\rm eff} = 1$\,mm, and $L_{\rm eff} = 1$\,$\mu$m, respectively. (d)--(f) Diagonal lattice thermal conductivity components $\kappa_{xx}$, $\kappa_{yy}$, and $\kappa_{zz}$ for the same sizes. Colors and markers distinguish the tensor components.}
  \label{fig:response-mp-570045}
  \end{figure}

\begin{figure}[!p]
  \centering
  \includegraphics[width=\linewidth]{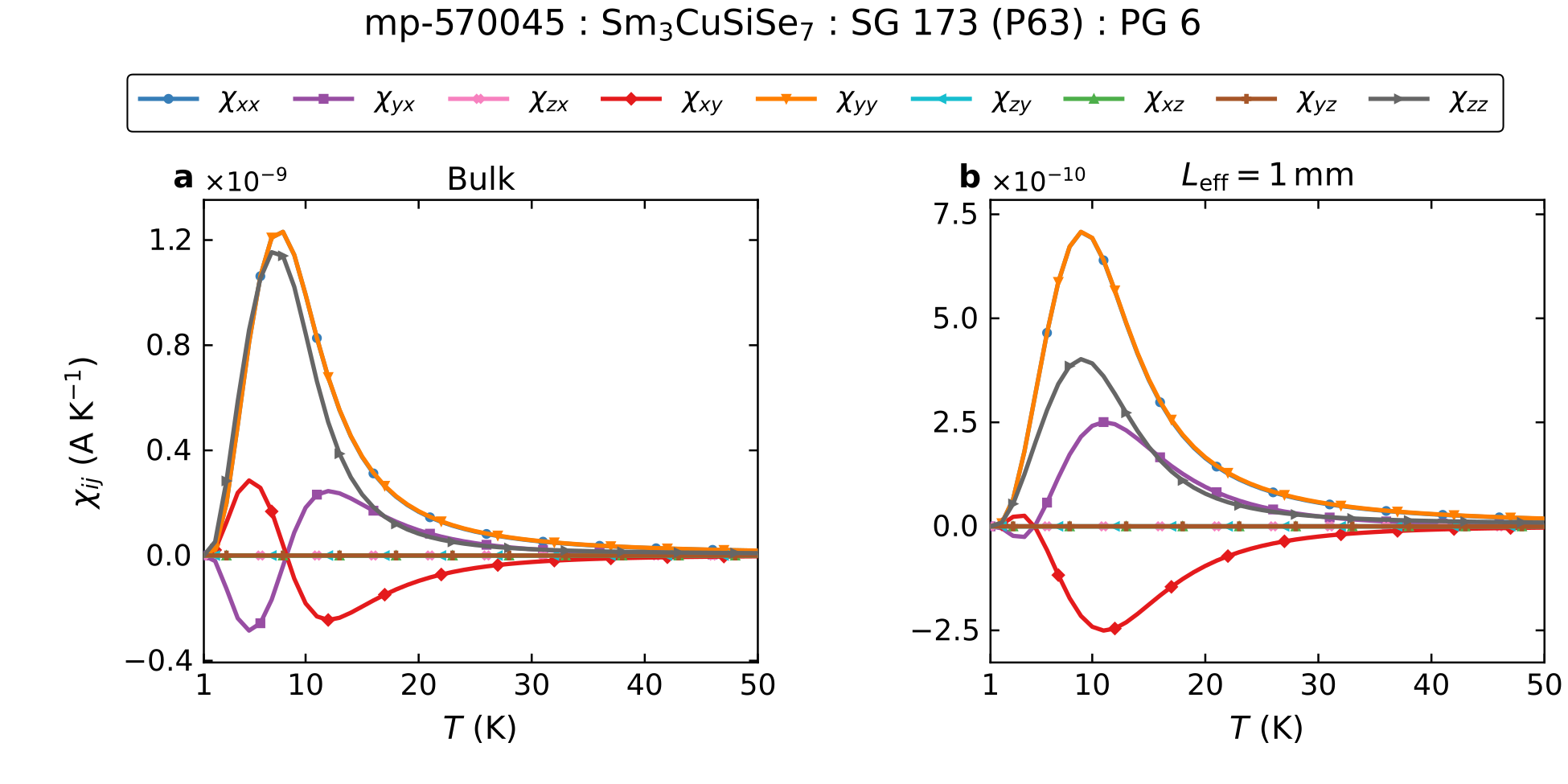}
  \caption{Temperature dependence of the phonon magnetic  susceptibility  of $\mathrm{Sm_{3}CuSiSe_{7}}$ (\texttt{mp-570045}) in SG 173 (see Table~\ref{tab:ideal-transport}). The left and right panels show the nine signed components of $\chi_{ij}$ for bulk and $L_{\rm eff} = 1$\,mm, respectively. Colors and markers distinguish the tensor components.}
  \label{fig:ideal-chi-mp-570045}
  \end{figure}

\begin{figure}[!p]
  \centering
  \includegraphics[width=\linewidth]{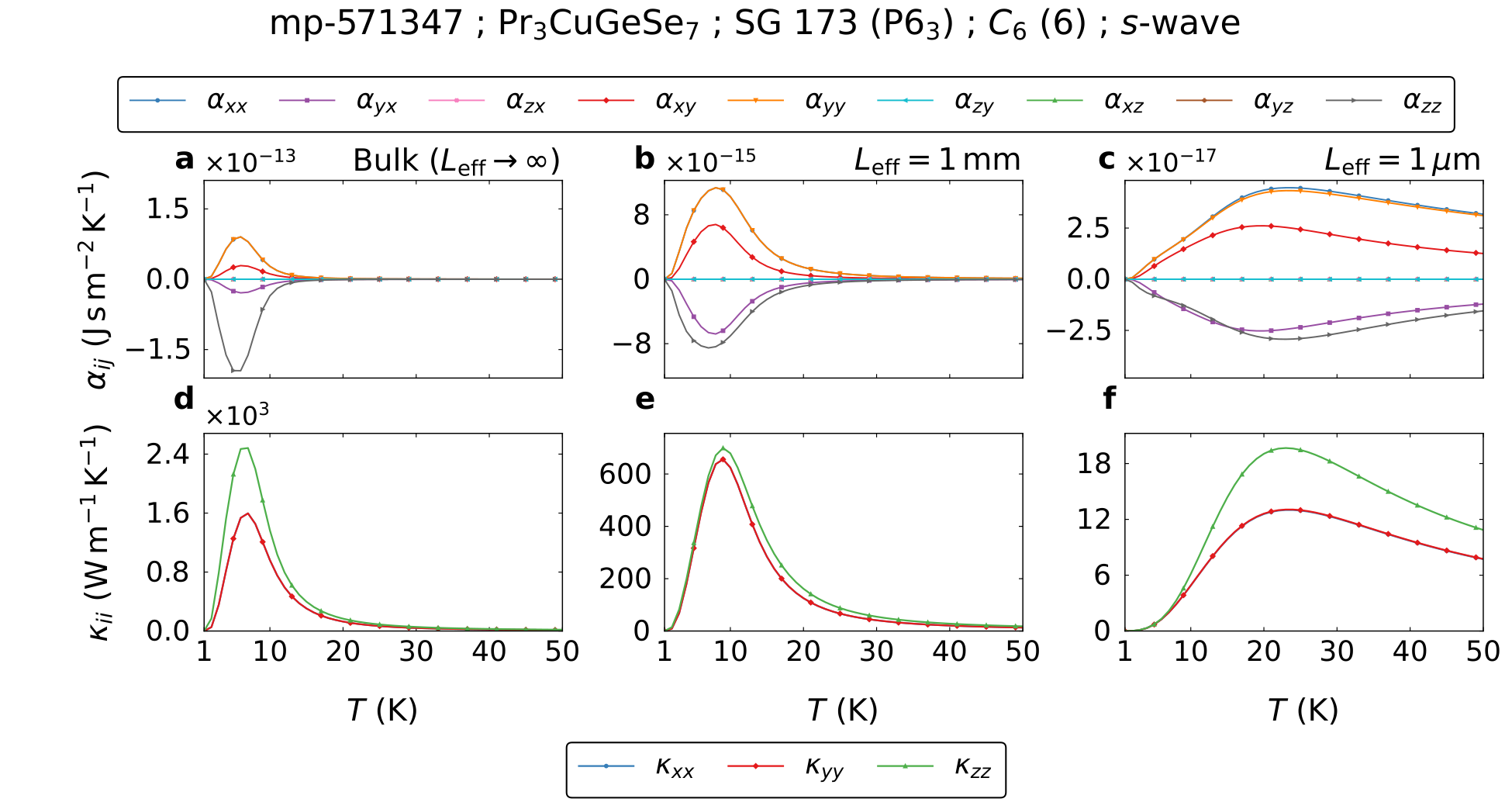}
  \caption{Temperature dependence of the phonon Edelstein susceptibility and lattice thermal conductivity of $\mathrm{Pr_{3}CuGeSe_{7}}$ (\texttt{mp-571347}) in SG 173 (see Table~\ref{tab:ideal-transport}). (a)--(c) Signed components of the phonon Edelstein tensor $\alpha_{ij}$ for bulk, $L_{\rm eff} = 1$\,mm, and $L_{\rm eff} = 1$\,$\mu$m, respectively. (d)--(f) Diagonal lattice thermal conductivity components $\kappa_{xx}$, $\kappa_{yy}$, and $\kappa_{zz}$ for the same sizes. Colors and markers distinguish the tensor components.}
  \label{fig:response-mp-571347}
  \end{figure}

\begin{figure}[!p]
  \centering
  \includegraphics[width=\linewidth]{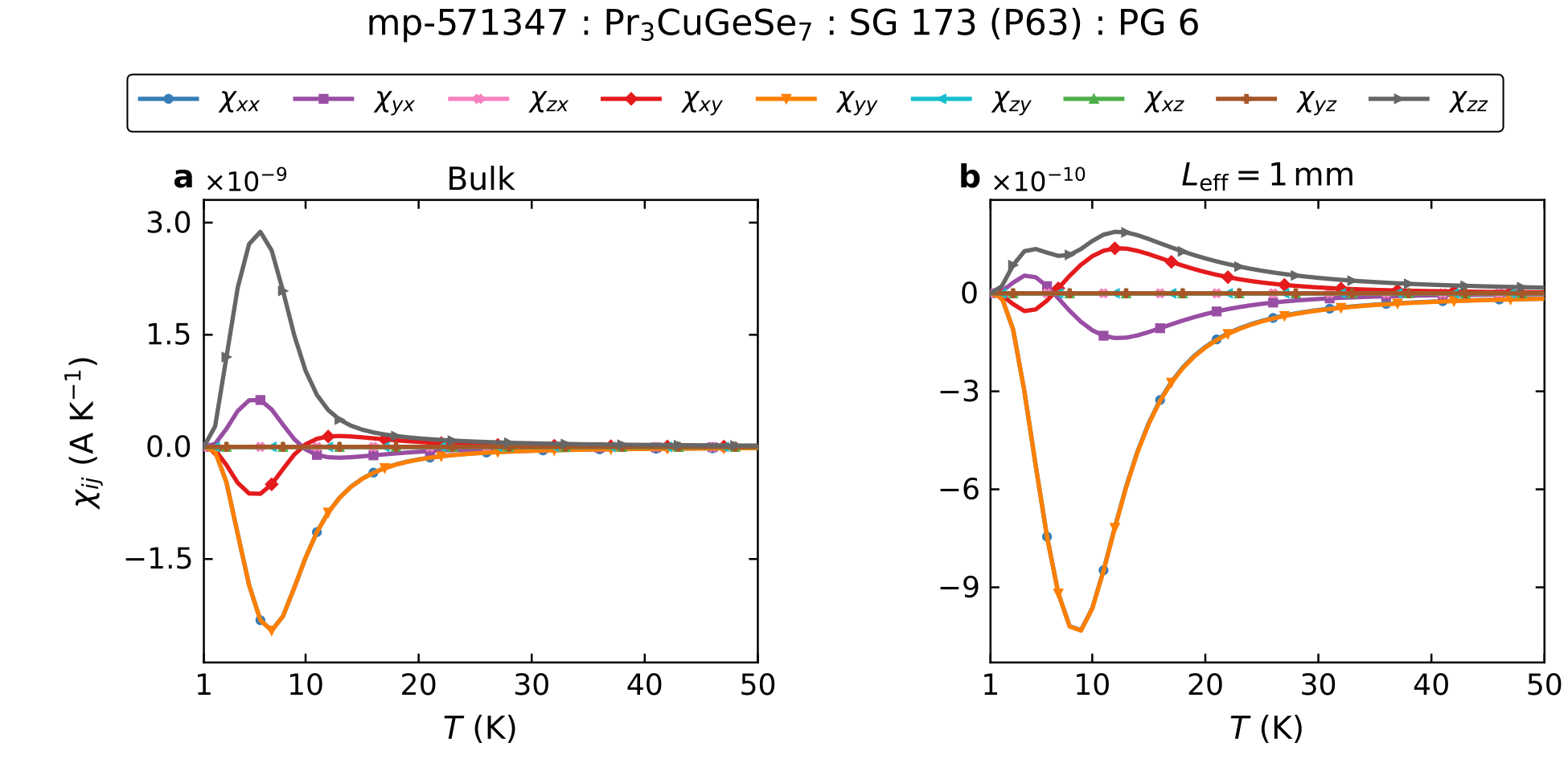}
  \caption{Temperature dependence of the phonon magnetic  susceptibility  of $\mathrm{Pr_{3}CuGeSe_{7}}$ (\texttt{mp-571347}) in SG 173 (see Table~\ref{tab:ideal-transport}). The left and right panels show the nine signed components of $\chi_{ij}$ for bulk and $L_{\rm eff} = 1$\,mm, respectively. Colors and markers distinguish the tensor components.}
  \label{fig:ideal-chi-mp-571347}
  \end{figure}

\begin{figure}[!p]
  \centering
  \includegraphics[width=\linewidth]{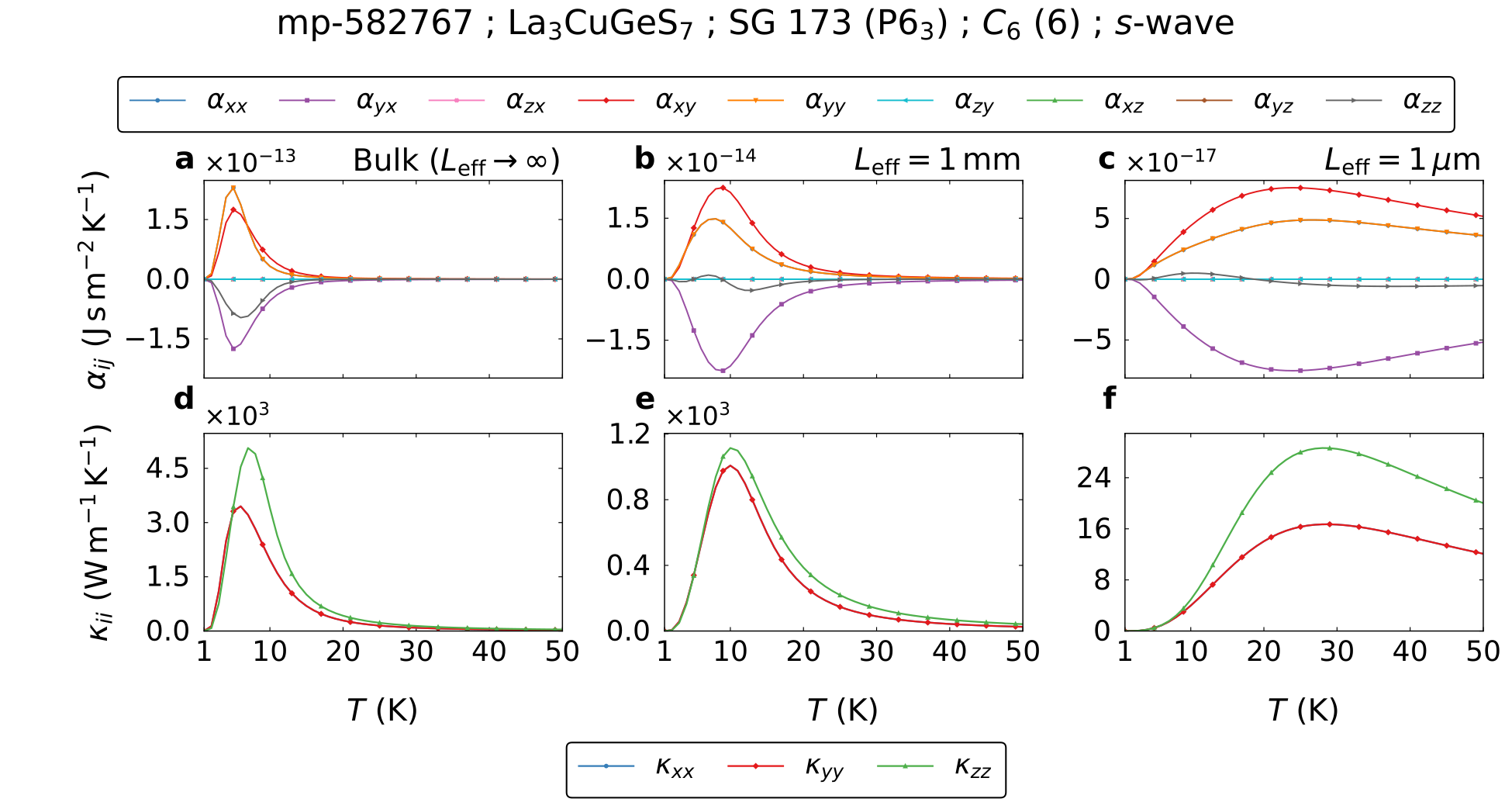}
  \caption{Temperature dependence of the phonon Edelstein susceptibility and lattice thermal conductivity of $\mathrm{La_{3}CuGeS_{7}}$ (\texttt{mp-582767}) in SG 173 (see Table~\ref{tab:ideal-transport}). (a)--(c) Signed components of the phonon Edelstein tensor $\alpha_{ij}$ for bulk, $L_{\rm eff} = 1$\,mm, and $L_{\rm eff} = 1$\,$\mu$m, respectively. (d)--(f) Diagonal lattice thermal conductivity components $\kappa_{xx}$, $\kappa_{yy}$, and $\kappa_{zz}$ for the same sizes. Colors and markers distinguish the tensor components.}
  \label{fig:response-mp-582767}
  \end{figure}

\begin{figure}[!p]
  \centering
  \includegraphics[width=\linewidth]{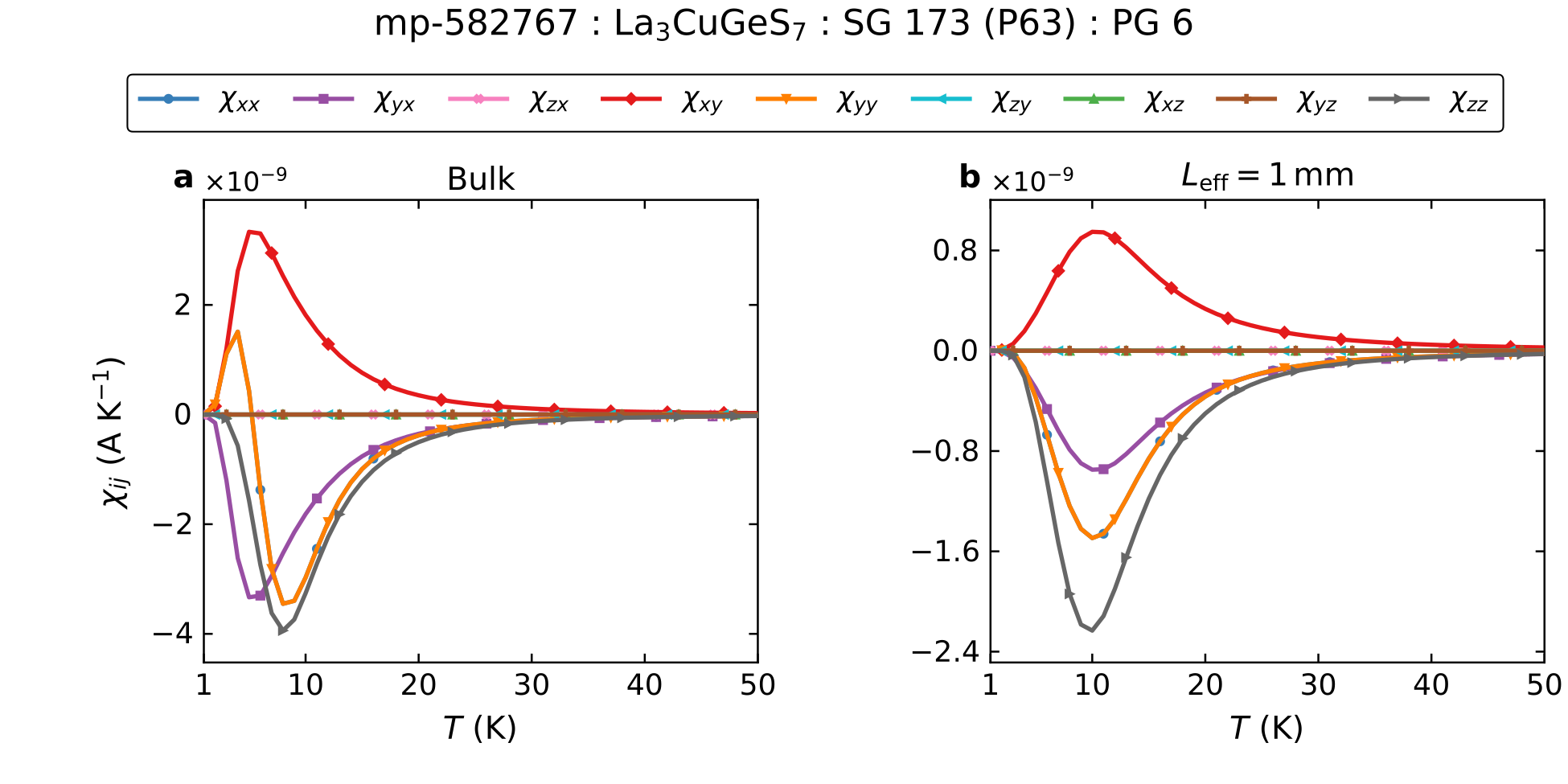}
  \caption{Temperature dependence of the phonon magnetic  susceptibility  of $\mathrm{La_{3}CuGeS_{7}}$ (\texttt{mp-582767}) in SG 173 (see Table~\ref{tab:ideal-transport}). The left and right panels show the nine signed components of $\chi_{ij}$ for bulk and $L_{\rm eff} = 1$\,mm, respectively. Colors and markers distinguish the tensor components.}
  \label{fig:ideal-chi-mp-582767}
  \end{figure}

\begin{figure}[!p]
  \centering
  \includegraphics[width=\linewidth]{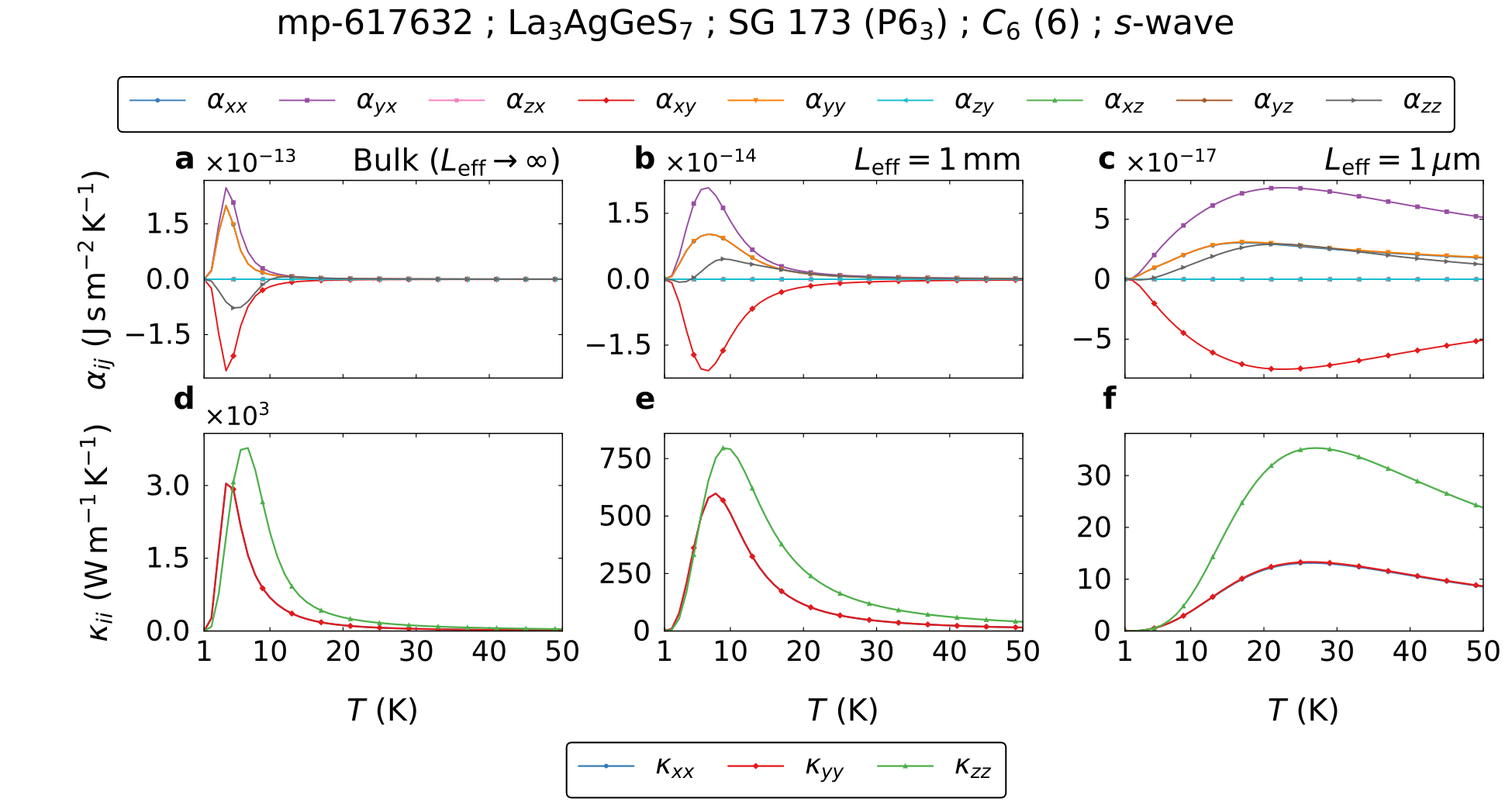}
  \caption{Temperature dependence of the phonon Edelstein susceptibility and lattice thermal conductivity of $\mathrm{La_{3}AgGeS_{7}}$ (\texttt{mp-617632}) in SG 173 (see Table~\ref{tab:ideal-transport}). (a)--(c) Signed components of the phonon Edelstein tensor $\alpha_{ij}$ for bulk, $L_{\rm eff} = 1$\,mm, and $L_{\rm eff} = 1$\,$\mu$m, respectively. (d)--(f) Diagonal lattice thermal conductivity components $\kappa_{xx}$, $\kappa_{yy}$, and $\kappa_{zz}$ for the same sizes. Colors and markers distinguish the tensor components.}
  \label{fig:response-mp-617632}
  \end{figure}

\begin{figure}[!p]
  \centering
  \includegraphics[width=\linewidth]{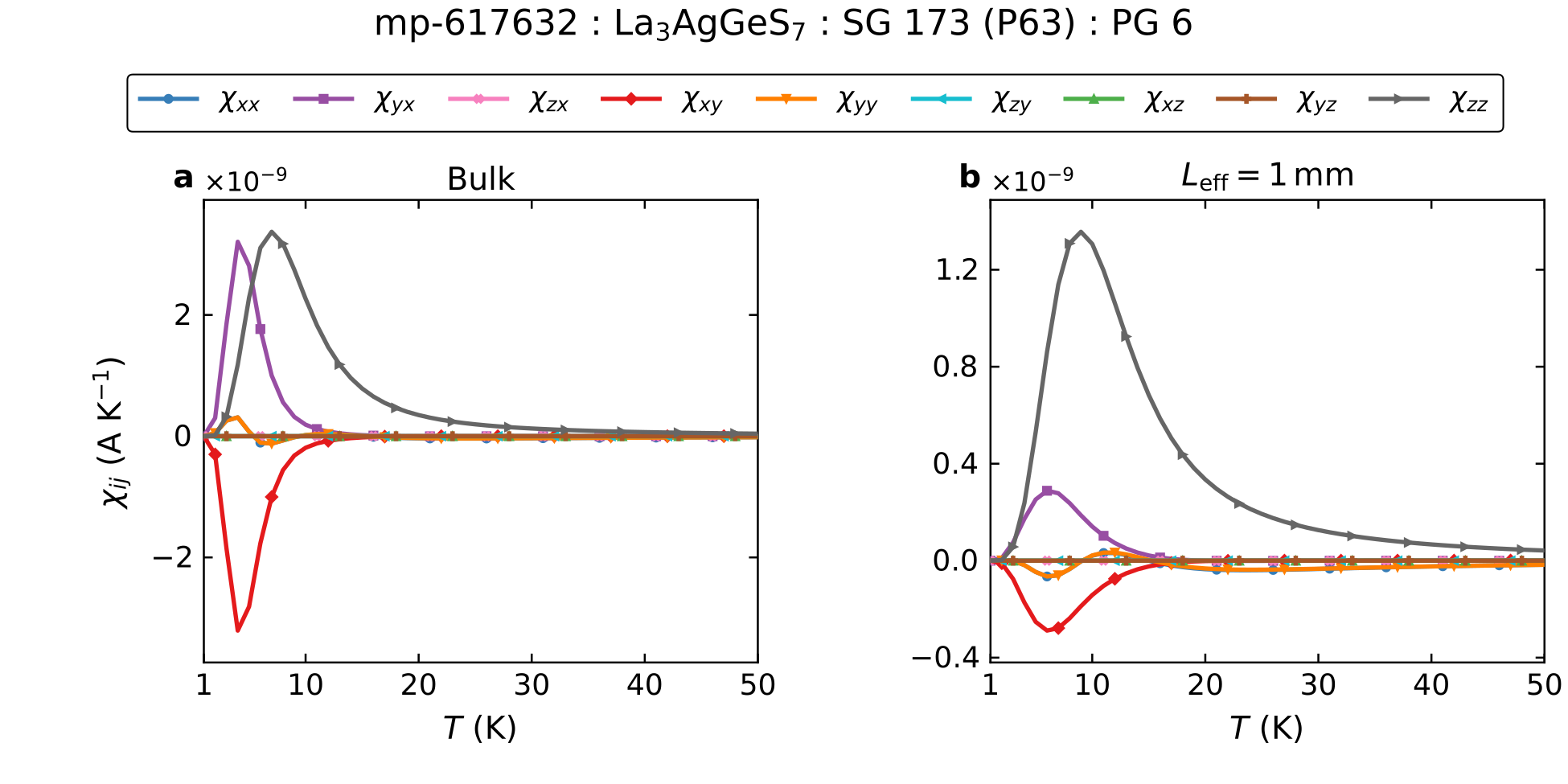}
  \caption{Temperature dependence of the phonon magnetic  susceptibility  of $\mathrm{La_{3}AgGeS_{7}}$ (\texttt{mp-617632}) in SG 173 (see Table~\ref{tab:ideal-transport}). The left and right panels show the nine signed components of $\chi_{ij}$ for bulk and $L_{\rm eff} = 1$\,mm, respectively. Colors and markers distinguish the tensor components.}
  \label{fig:ideal-chi-mp-617632}
  \end{figure}

\begin{figure}[!p]
  \centering
  \includegraphics[width=\linewidth]{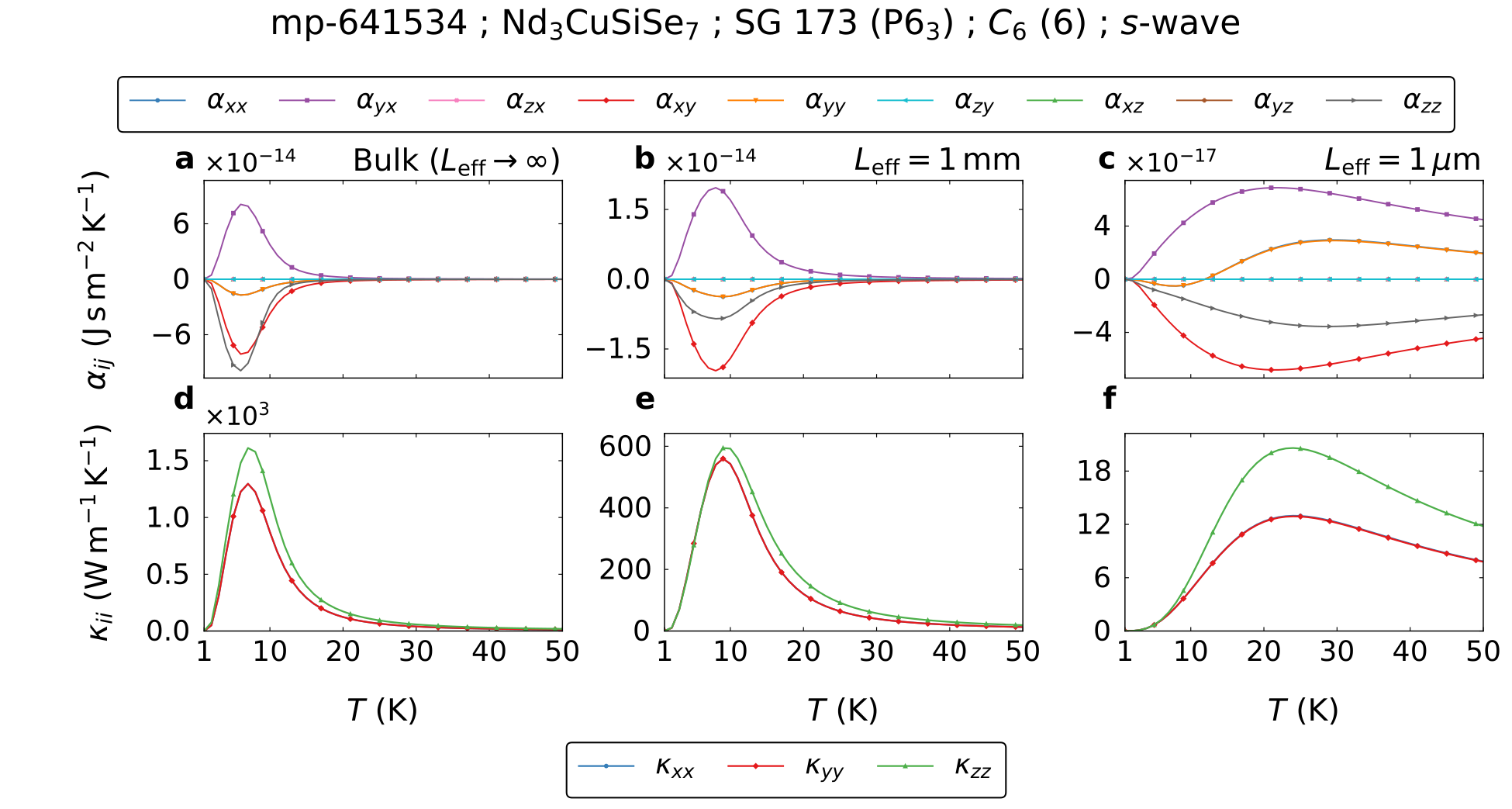}
  \caption{Temperature dependence of the phonon Edelstein susceptibility and lattice thermal conductivity of $\mathrm{Nd_{3}CuSiSe_{7}}$ (\texttt{mp-641534}) in SG 173 (see Table~\ref{tab:ideal-transport}). (a)--(c) Signed components of the phonon Edelstein tensor $\alpha_{ij}$ for bulk, $L_{\rm eff} = 1$\,mm, and $L_{\rm eff} = 1$\,$\mu$m, respectively. (d)--(f) Diagonal lattice thermal conductivity components $\kappa_{xx}$, $\kappa_{yy}$, and $\kappa_{zz}$ for the same sizes. Colors and markers distinguish the tensor components.}
  \label{fig:response-mp-641534}
  \end{figure}

\begin{figure}[!p]
  \centering
  \includegraphics[width=\linewidth]{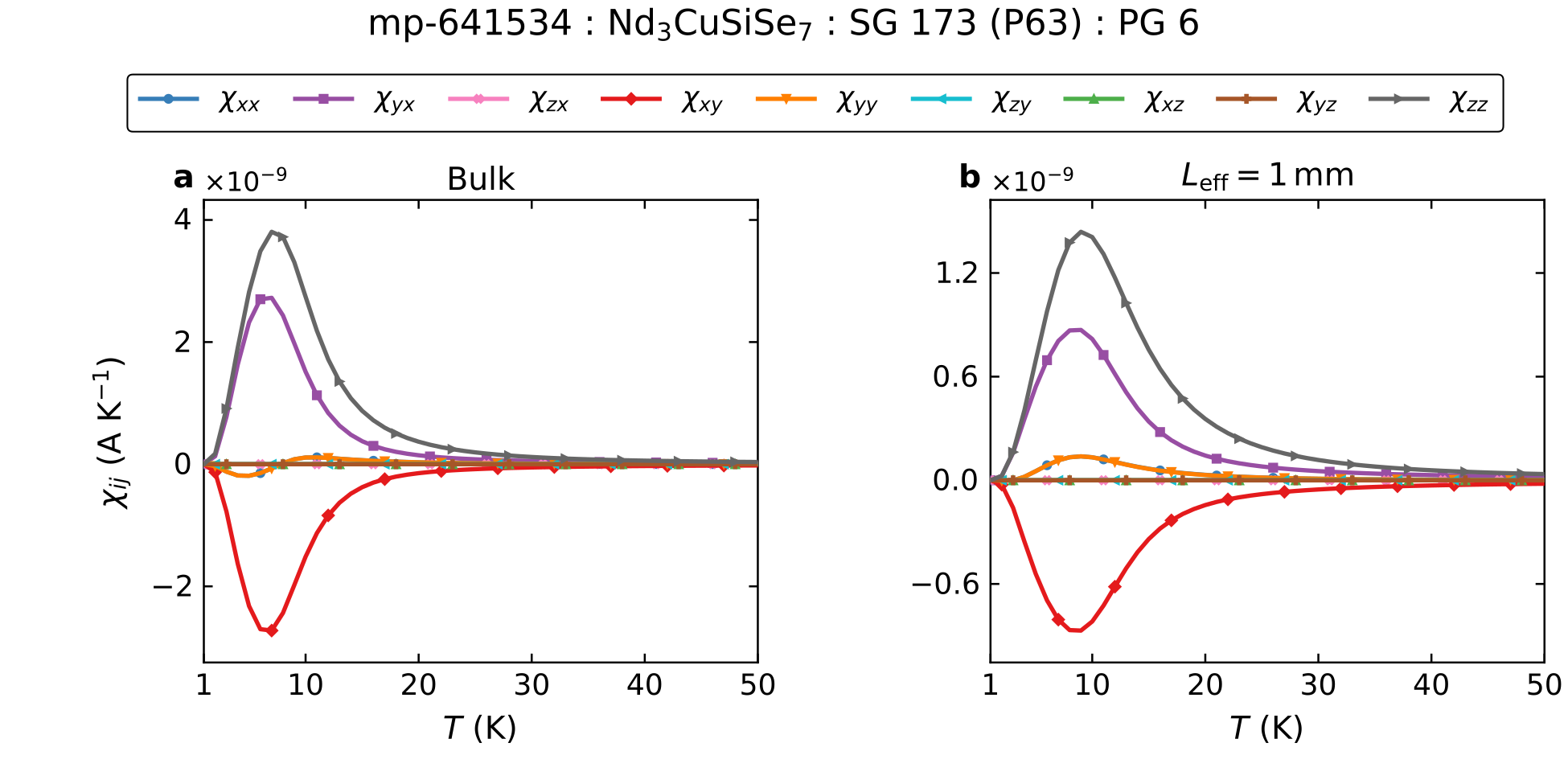}
  \caption{Temperature dependence of the phonon magnetic  susceptibility  of $\mathrm{Nd_{3}CuSiSe_{7}}$ (\texttt{mp-641534}) in SG 173 (see Table~\ref{tab:ideal-transport}). The left and right panels show the nine signed components of $\chi_{ij}$ for bulk and $L_{\rm eff} = 1$\,mm, respectively. Colors and markers distinguish the tensor components.}
  \label{fig:ideal-chi-mp-641534}
  \end{figure}

\begin{figure}[!p]
  \centering
  \includegraphics[width=\linewidth]{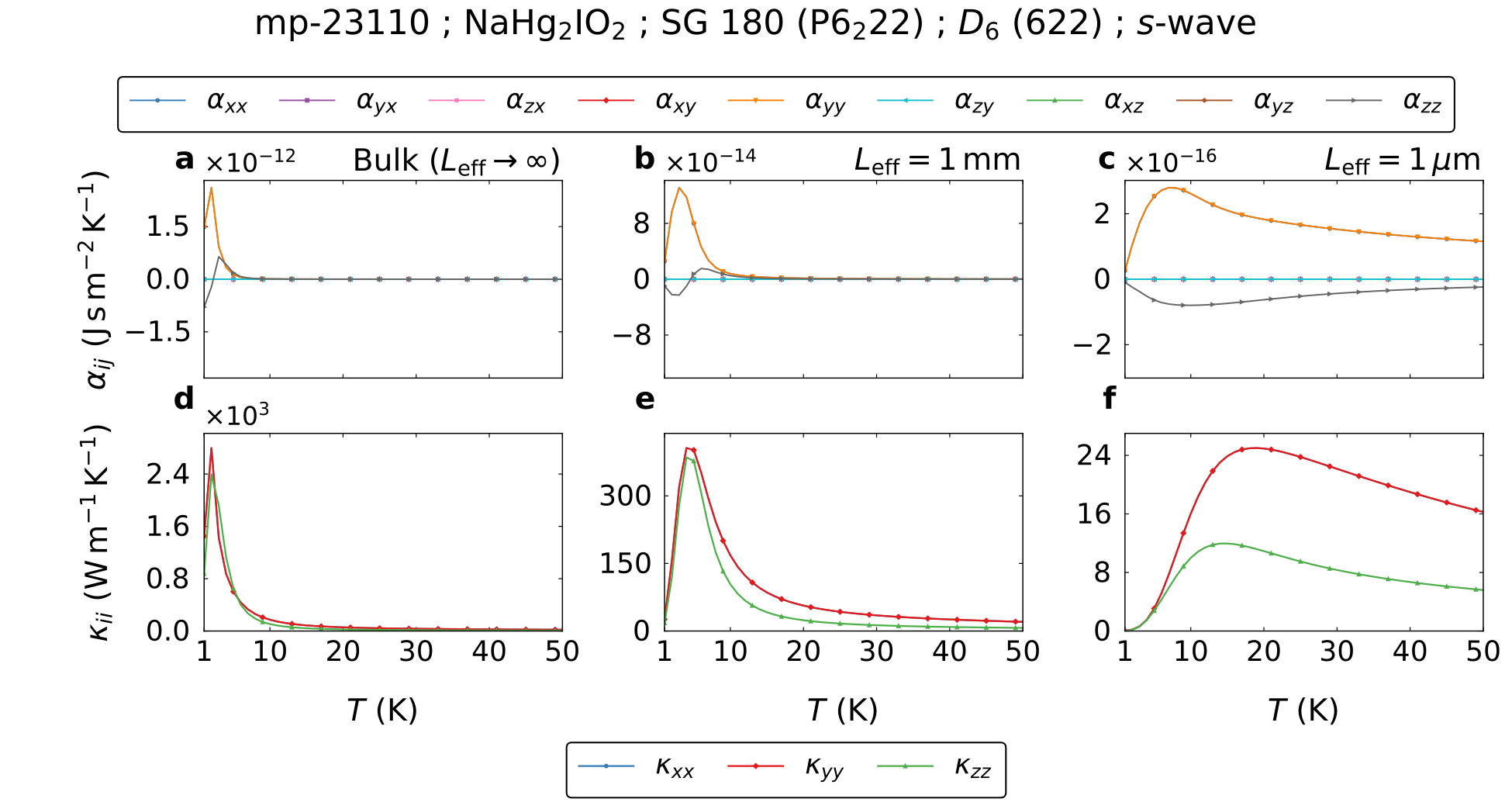}
  \caption{Temperature dependence of the phonon Edelstein susceptibility and lattice thermal conductivity of $\mathrm{NaHg_{2}IO_{2}}$ (\texttt{mp-23110}) in SG 180 (see Table~\ref{tab:ideal-transport}). (a)--(c) Signed components of the phonon Edelstein tensor $\alpha_{ij}$ for bulk, $L_{\rm eff} = 1$\,mm, and $L_{\rm eff} = 1$\,$\mu$m, respectively. (d)--(f) Diagonal lattice thermal conductivity components $\kappa_{xx}$, $\kappa_{yy}$, and $\kappa_{zz}$ for the same sizes. Colors and markers distinguish the tensor components.}
  \label{fig:response-mp-23110}
  \end{figure}

\begin{figure}[!p]
  \centering
  \includegraphics[width=\linewidth]{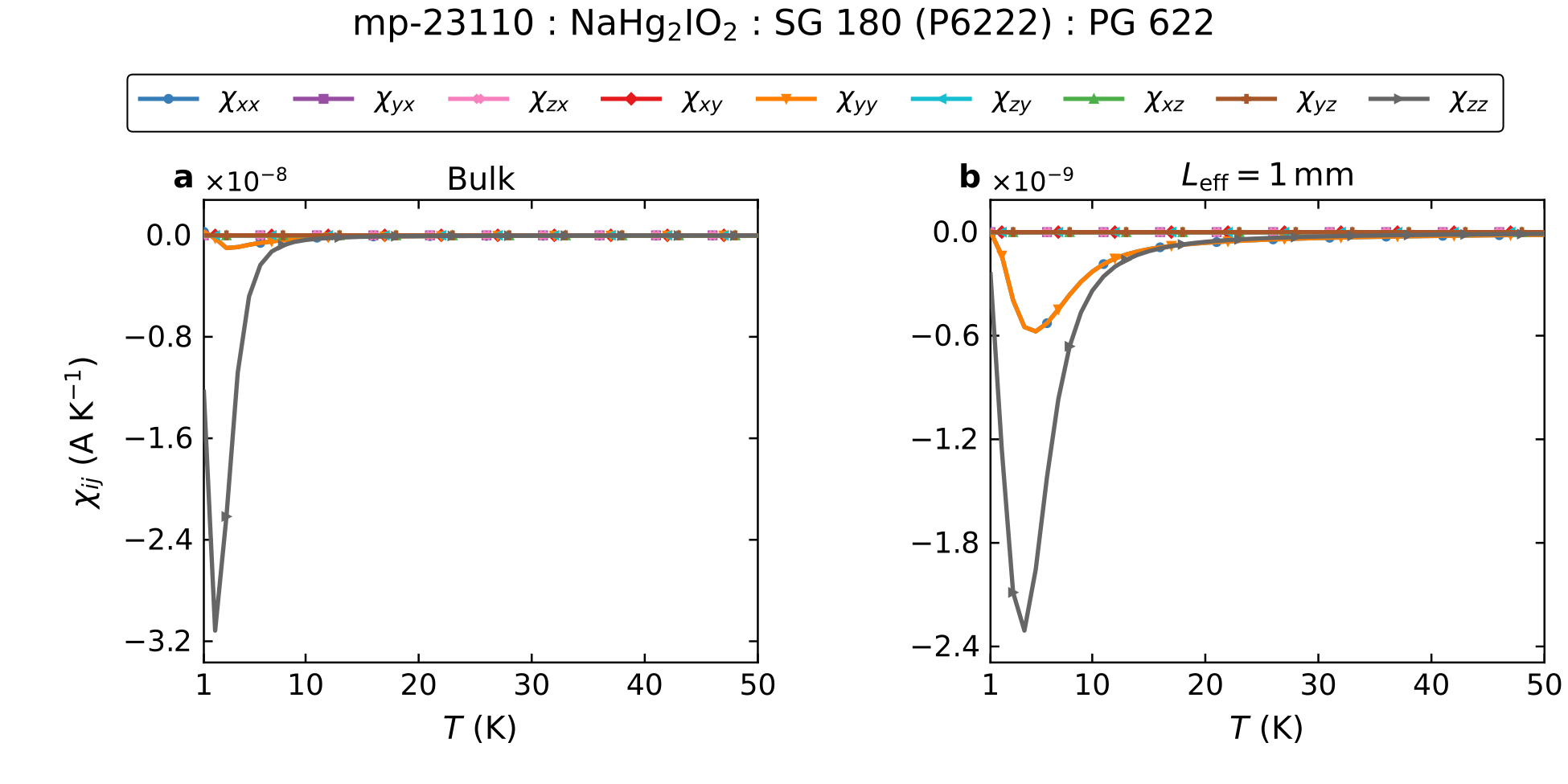}
  \caption{Temperature dependence of the phonon magnetic  susceptibility  of $\mathrm{NaHg_{2}IO_{2}}$ (\texttt{mp-23110}) in SG 180 (see Table~\ref{tab:ideal-transport}). The left and right panels show the nine signed components of $\chi_{ij}$ for bulk and $L_{\rm eff} = 1$\,mm, respectively. Colors and markers distinguish the tensor components.}
  \label{fig:ideal-chi-mp-23110}
  \end{figure}

\begin{figure}[!p]
  \centering
  \includegraphics[width=\linewidth]{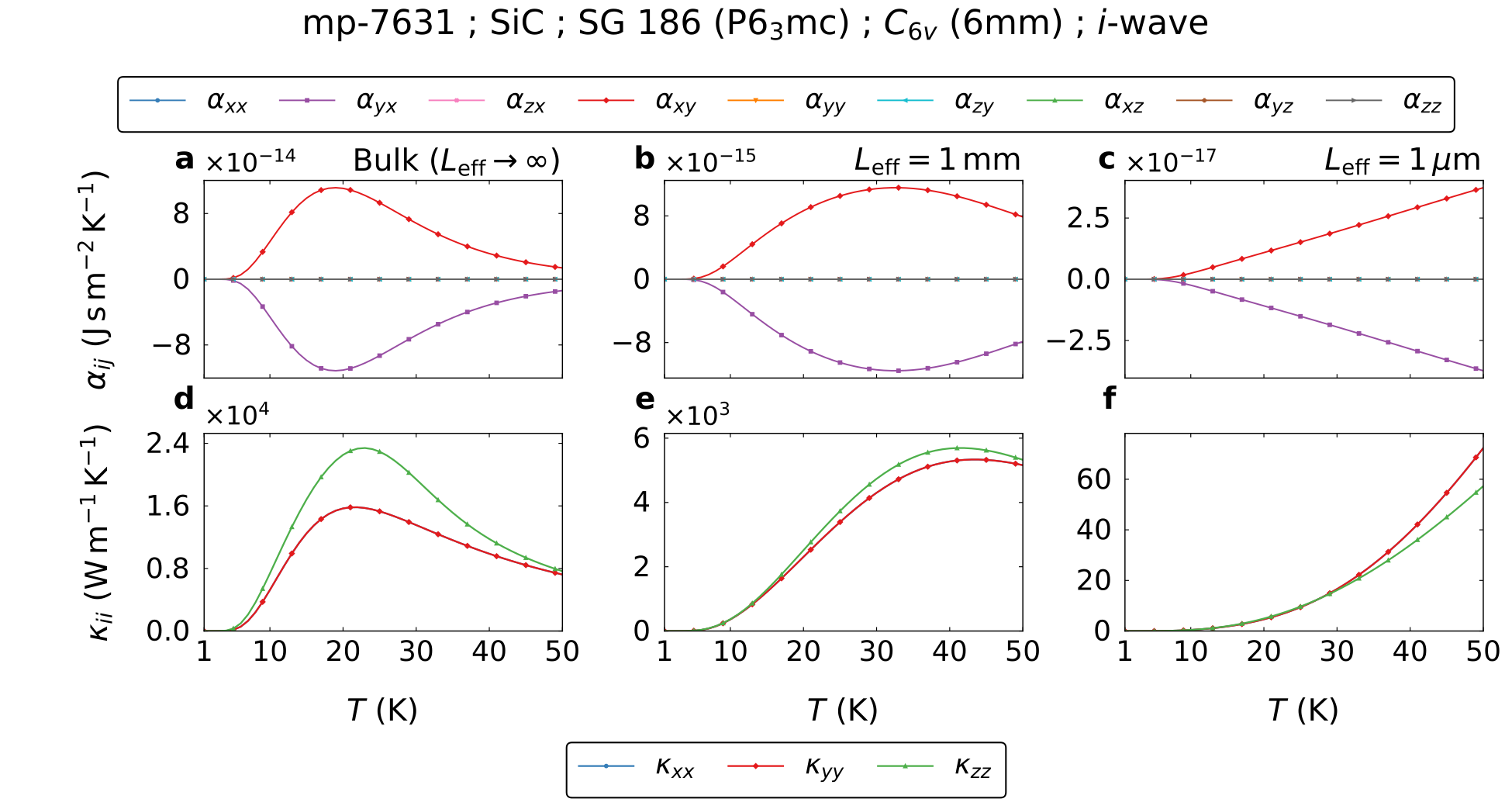}
  \caption{Temperature dependence of the phonon Edelstein susceptibility and lattice thermal conductivity of $\mathrm{SiC}$ (\texttt{mp-7631}) in SG 186 (see Table~\ref{tab:ideal-transport}). (a)--(c) Signed components of the phonon Edelstein tensor $\alpha_{ij}$ for bulk, $L_{\rm eff} = 1$\,mm, and $L_{\rm eff} = 1$\,$\mu$m, respectively. (d)--(f) Diagonal lattice thermal conductivity components $\kappa_{xx}$, $\kappa_{yy}$, and $\kappa_{zz}$ for the same sizes. Colors and markers distinguish the tensor components.}
  \label{fig:response-mp-7631}
  \end{figure}

\begin{figure}[!p]
  \centering
  \includegraphics[width=\linewidth]{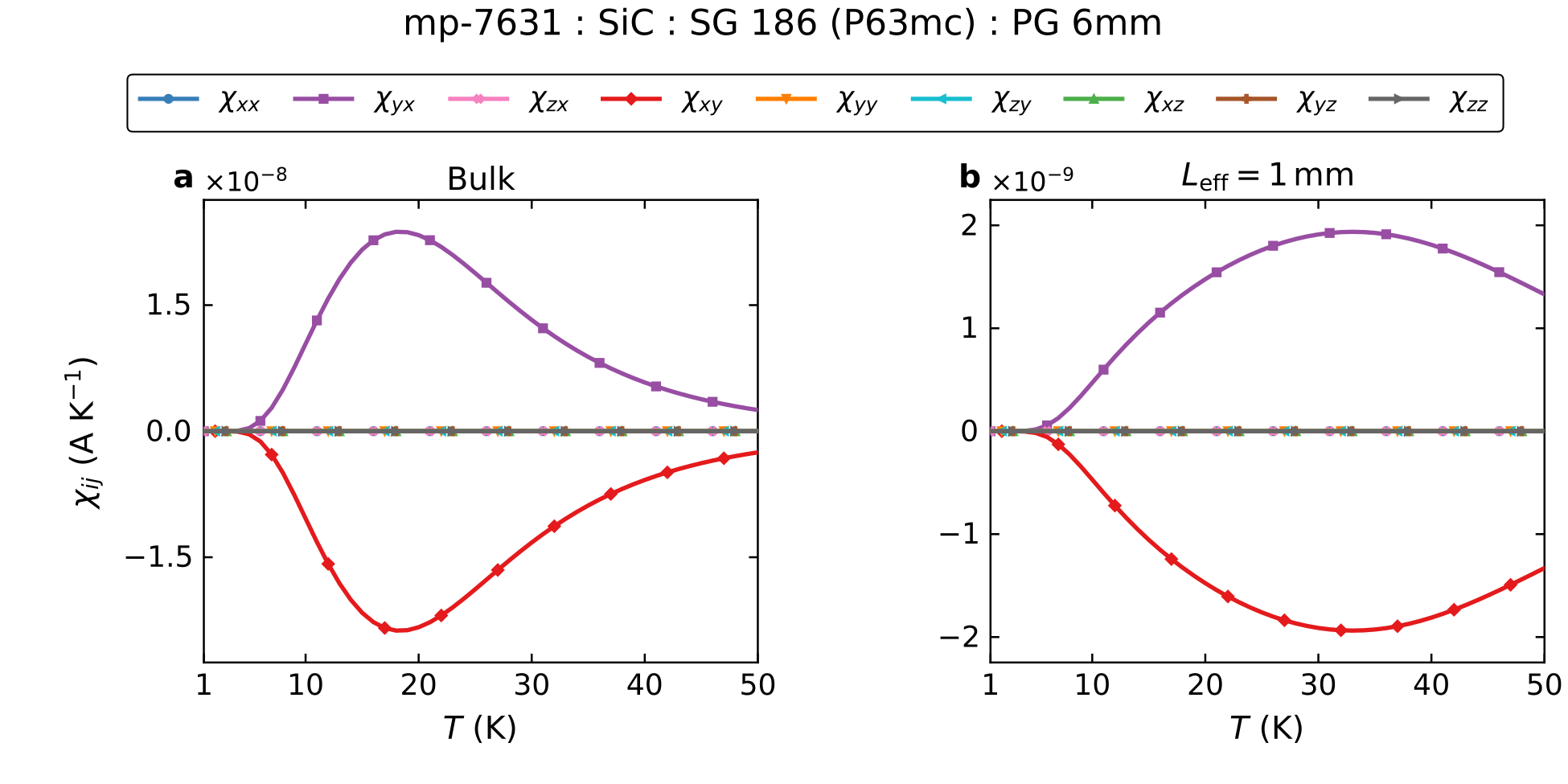}
  \caption{Temperature dependence of the phonon magnetic  susceptibility  of $\mathrm{SiC}$ (\texttt{mp-7631}) in SG 186 (see Table~\ref{tab:ideal-transport}). The left and right panels show the nine signed components of $\chi_{ij}$ for bulk and $L_{\rm eff} = 1$\,mm, respectively. Colors and markers distinguish the tensor components.}
  \label{fig:ideal-chi-mp-7631}
  \end{figure}

\begin{figure}[!p]
  \centering
  \includegraphics[width=\linewidth]{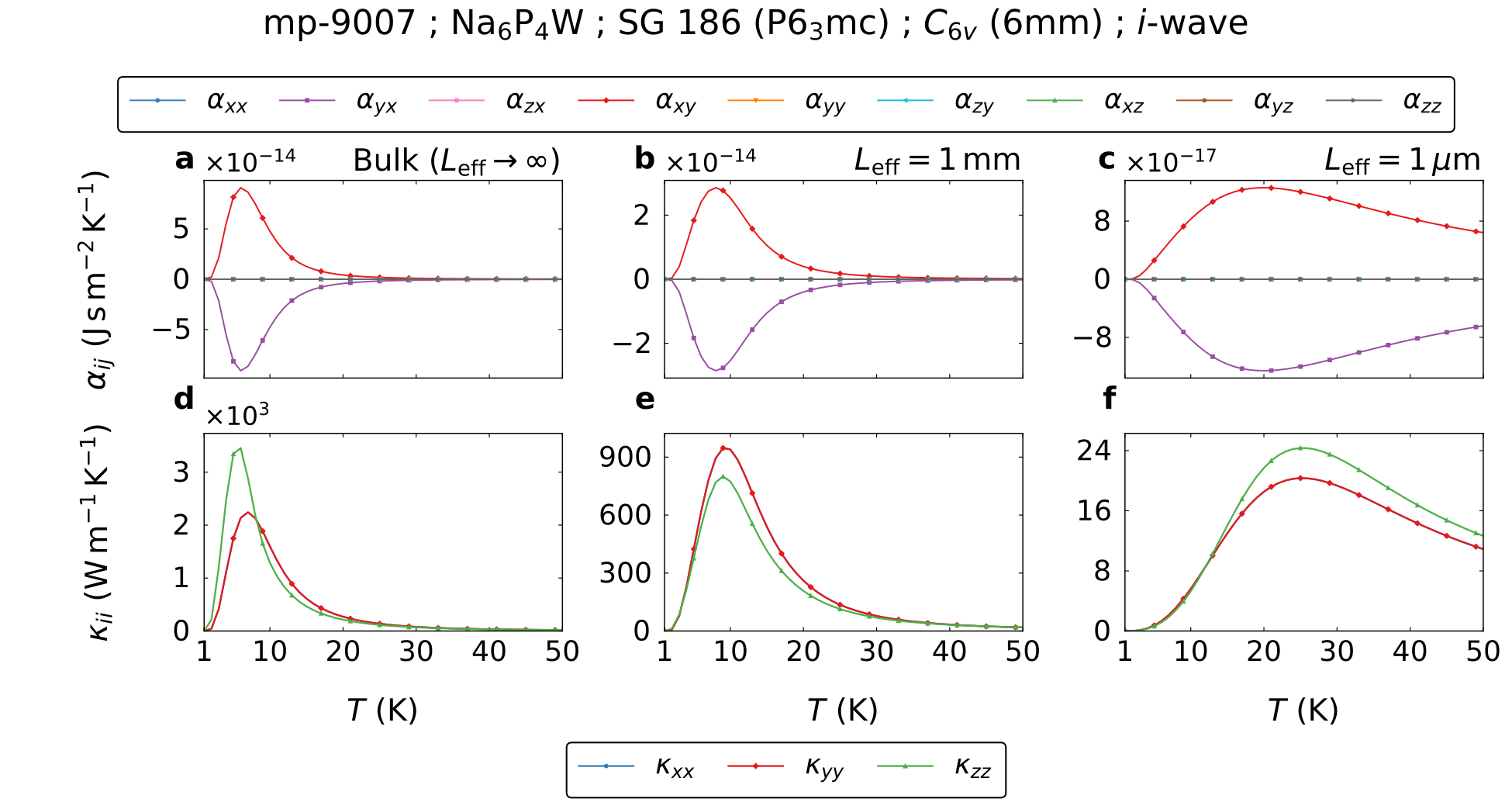}
  \caption{Temperature dependence of the phonon Edelstein susceptibility and lattice thermal conductivity of $\mathrm{Na_{6}P_{4}W}$ (\texttt{mp-9007}) in SG 186 (see Table~\ref{tab:ideal-transport}). (a)--(c) Signed components of the phonon Edelstein tensor $\alpha_{ij}$ for bulk, $L_{\rm eff} = 1$\,mm, and $L_{\rm eff} = 1$\,$\mu$m, respectively. (d)--(f) Diagonal lattice thermal conductivity components $\kappa_{xx}$, $\kappa_{yy}$, and $\kappa_{zz}$ for the same sizes. Colors and markers distinguish the tensor components.}
  \label{fig:response-mp-9007}
  \end{figure}

\begin{figure}[!p]
  \centering
  \includegraphics[width=\linewidth]{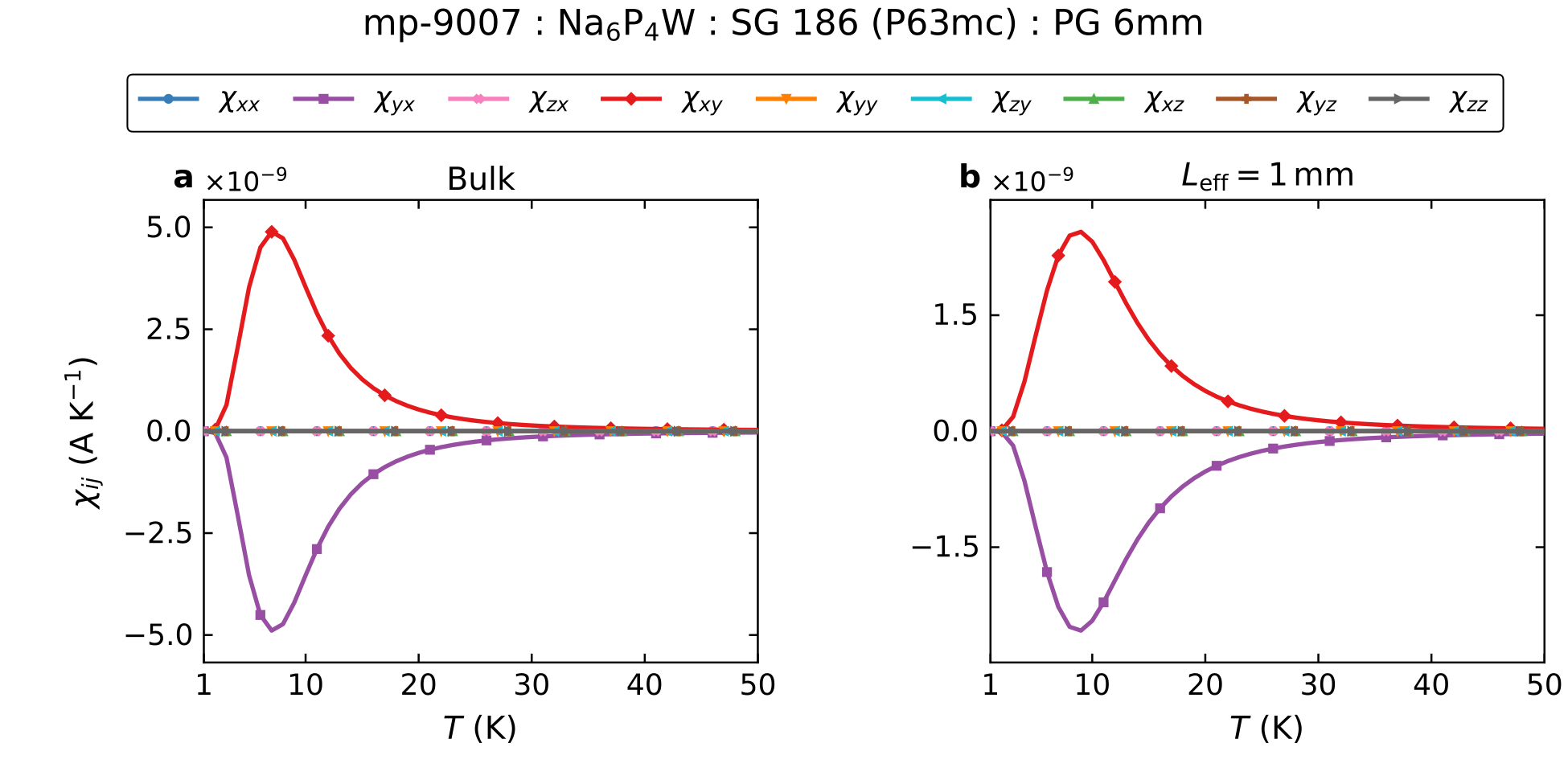}
  \caption{Temperature dependence of the phonon magnetic  susceptibility  of $\mathrm{Na_{6}P_{4}W}$ (\texttt{mp-9007}) in SG 186 (see Table~\ref{tab:ideal-transport}). The left and right panels show the nine signed components of $\chi_{ij}$ for bulk and $L_{\rm eff} = 1$\,mm, respectively. Colors and markers distinguish the tensor components.}
  \label{fig:ideal-chi-mp-9007}
  \end{figure}

\begin{figure}[!p]
  \centering
  \includegraphics[width=\linewidth]{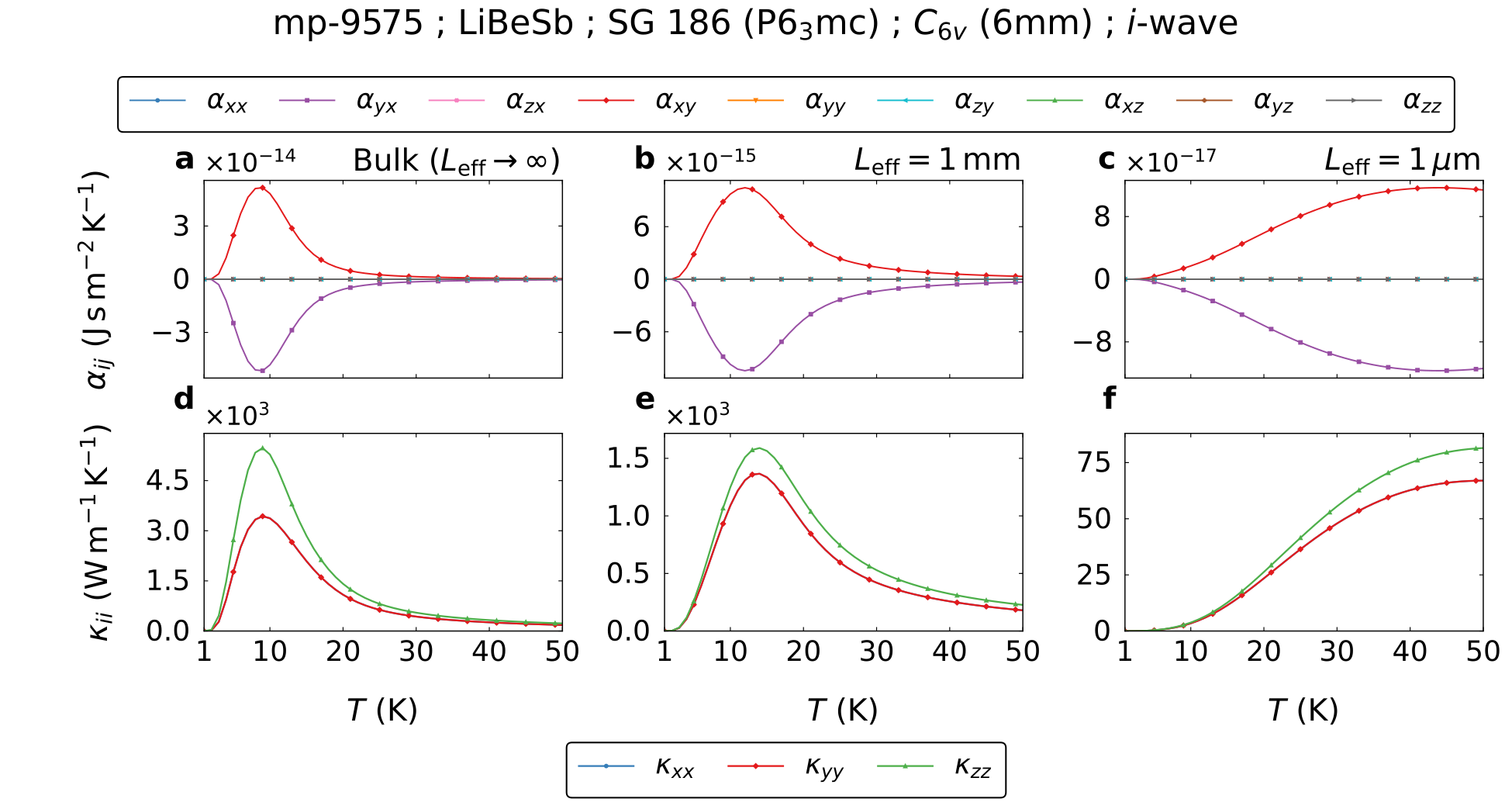}
  \caption{Temperature dependence of the phonon Edelstein susceptibility and lattice thermal conductivity of $\mathrm{LiBeSb}$ (\texttt{mp-9575}) in SG 186 (see Table~\ref{tab:ideal-transport}). (a)--(c) Signed components of the phonon Edelstein tensor $\alpha_{ij}$ for bulk, $L_{\rm eff} = 1$\,mm, and $L_{\rm eff} = 1$\,$\mu$m, respectively. (d)--(f) Diagonal lattice thermal conductivity components $\kappa_{xx}$, $\kappa_{yy}$, and $\kappa_{zz}$ for the same sizes. Colors and markers distinguish the tensor components.}
  \label{fig:response-mp-9575}
  \end{figure}

\begin{figure}[!p]
  \centering
  \includegraphics[width=\linewidth]{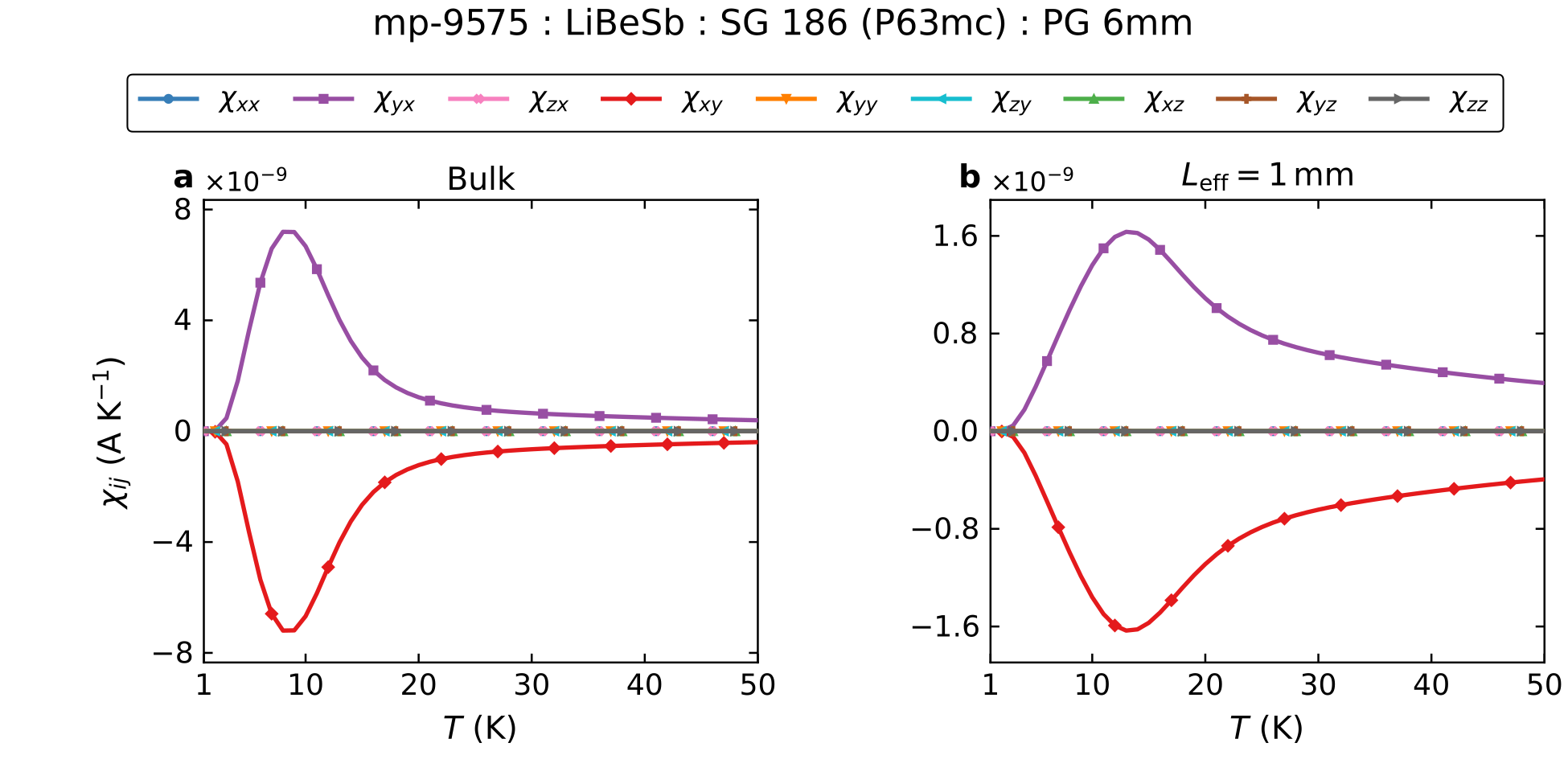}
  \caption{Temperature dependence of the phonon magnetic  susceptibility  of $\mathrm{LiBeSb}$ (\texttt{mp-9575}) in SG 186 (see Table~\ref{tab:ideal-transport}). The left and right panels show the nine signed components of $\chi_{ij}$ for bulk and $L_{\rm eff} = 1$\,mm, respectively. Colors and markers distinguish the tensor components.}
  \label{fig:ideal-chi-mp-9575}
  \end{figure}

\begin{figure}[!p]
  \centering
  \includegraphics[width=\linewidth]{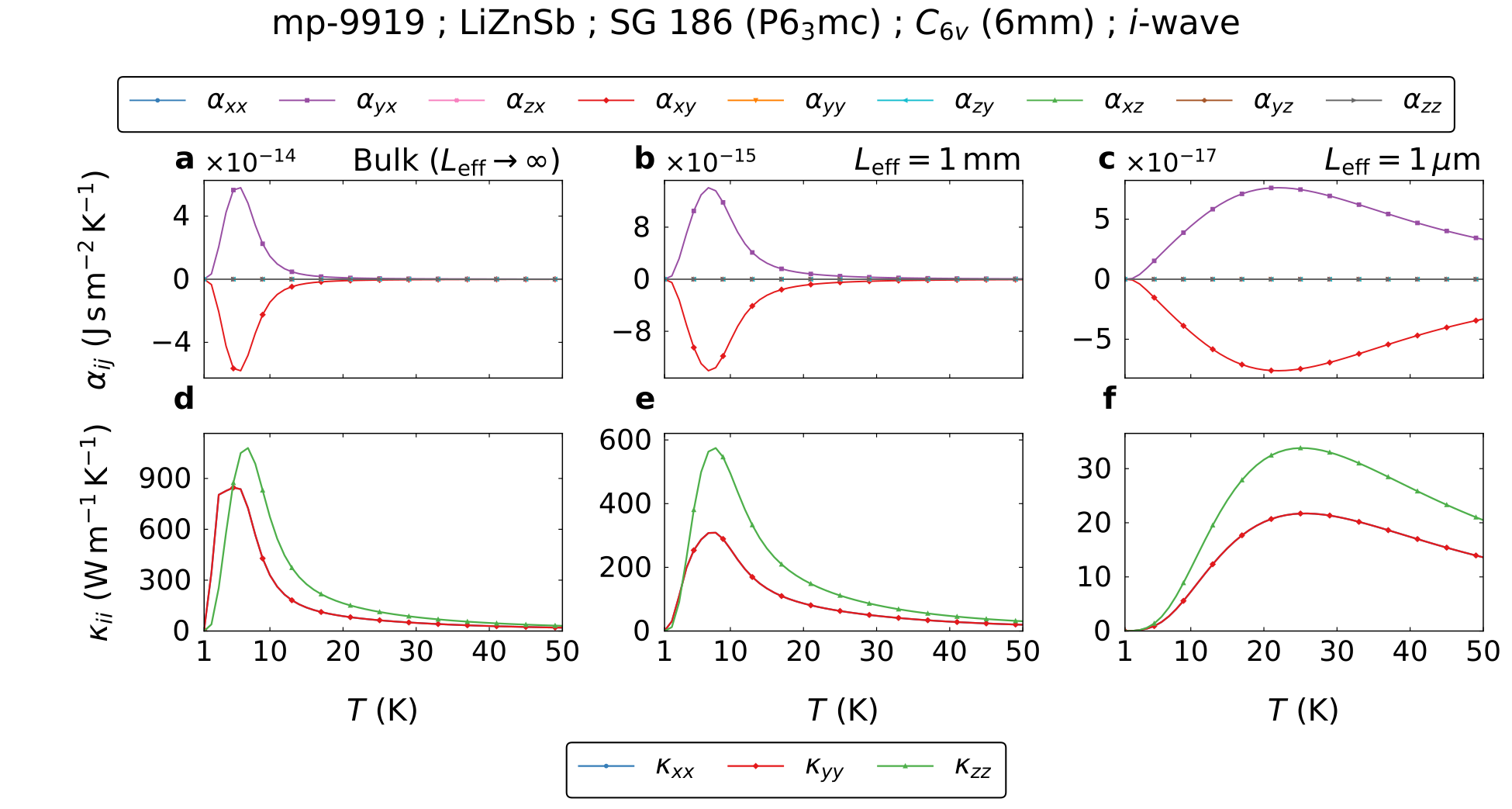}
  \caption{Temperature dependence of the phonon Edelstein susceptibility and lattice thermal conductivity of $\mathrm{LiZnSb}$ (\texttt{mp-9919}) in SG 186 (see Table~\ref{tab:ideal-transport}). (a)--(c) Signed components of the phonon Edelstein tensor $\alpha_{ij}$ for bulk, $L_{\rm eff} = 1$\,mm, and $L_{\rm eff} = 1$\,$\mu$m, respectively. (d)--(f) Diagonal lattice thermal conductivity components $\kappa_{xx}$, $\kappa_{yy}$, and $\kappa_{zz}$ for the same sizes. Colors and markers distinguish the tensor components.}
  \label{fig:response-mp-9919}
  \end{figure}

\begin{figure}[!p]
  \centering
  \includegraphics[width=\linewidth]{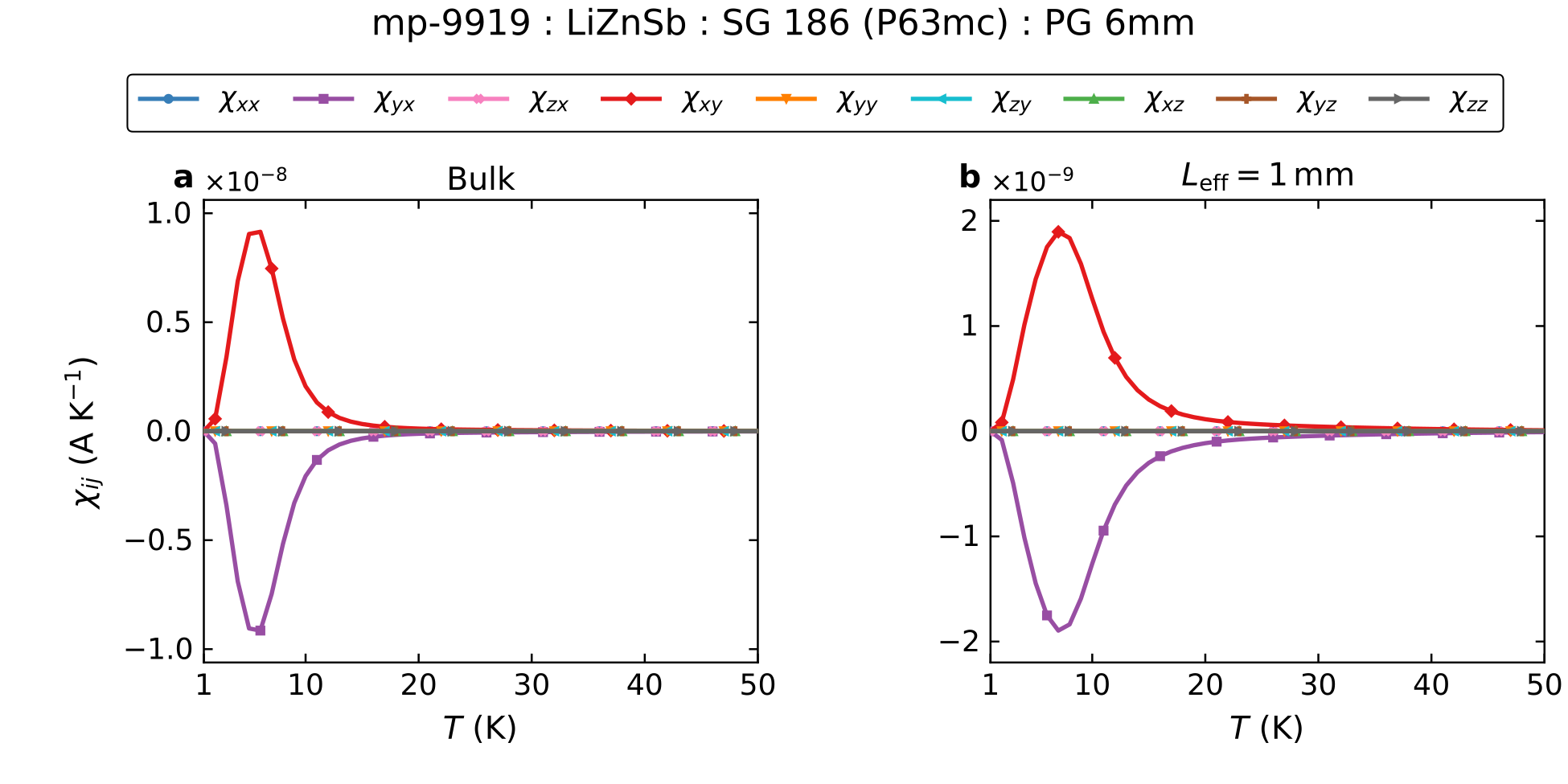}
  \caption{Temperature dependence of the phonon magnetic  susceptibility  of $\mathrm{LiZnSb}$ (\texttt{mp-9919}) in SG 186 (see Table~\ref{tab:ideal-transport}). The left and right panels show the nine signed components of $\chi_{ij}$ for bulk and $L_{\rm eff} = 1$\,mm, respectively. Colors and markers distinguish the tensor components.}
  \label{fig:ideal-chi-mp-9919}
  \end{figure}

\begin{figure}[!p]
  \centering
  \includegraphics[width=\linewidth]{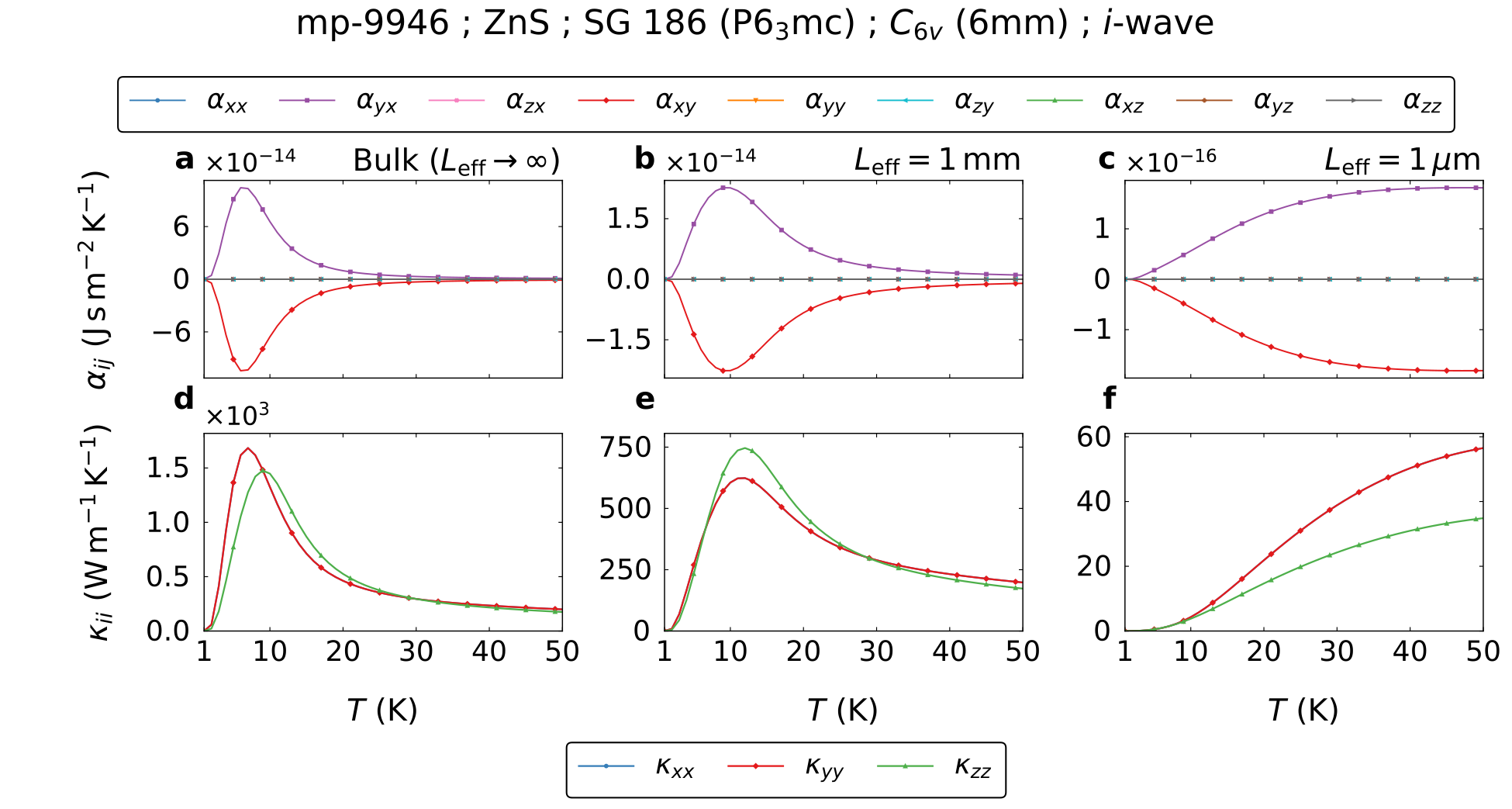}
  \caption{Temperature dependence of the phonon Edelstein susceptibility and lattice thermal conductivity of $\mathrm{ZnS}$ (\texttt{mp-9946}) in SG 186 (see Table~\ref{tab:ideal-transport}). (a)--(c) Signed components of the phonon Edelstein tensor $\alpha_{ij}$ for bulk, $L_{\rm eff} = 1$\,mm, and $L_{\rm eff} = 1$\,$\mu$m, respectively. (d)--(f) Diagonal lattice thermal conductivity components $\kappa_{xx}$, $\kappa_{yy}$, and $\kappa_{zz}$ for the same sizes. Colors and markers distinguish the tensor components.}
  \label{fig:response-mp-9946}
  \end{figure}

\begin{figure}[!p]
  \centering
  \includegraphics[width=\linewidth]{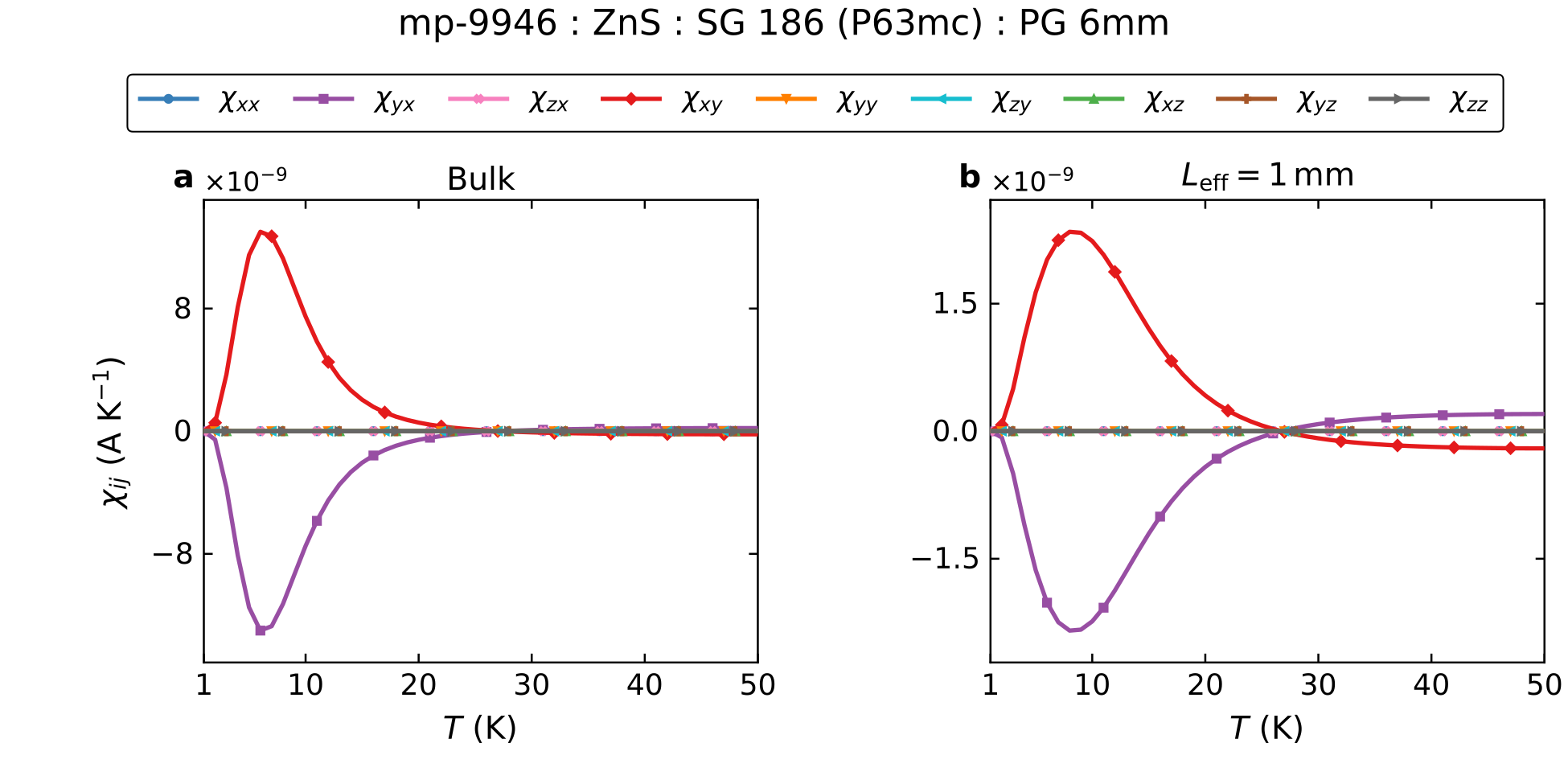}
  \caption{Temperature dependence of the phonon magnetic  susceptibility  of $\mathrm{ZnS}$ (\texttt{mp-9946}) in SG 186 (see Table~\ref{tab:ideal-transport}). The left and right panels show the nine signed components of $\chi_{ij}$ for bulk and $L_{\rm eff} = 1$\,mm, respectively. Colors and markers distinguish the tensor components.}
  \label{fig:ideal-chi-mp-9946}
  \end{figure}

\begin{figure}[!p]
  \centering
  \includegraphics[width=\linewidth]{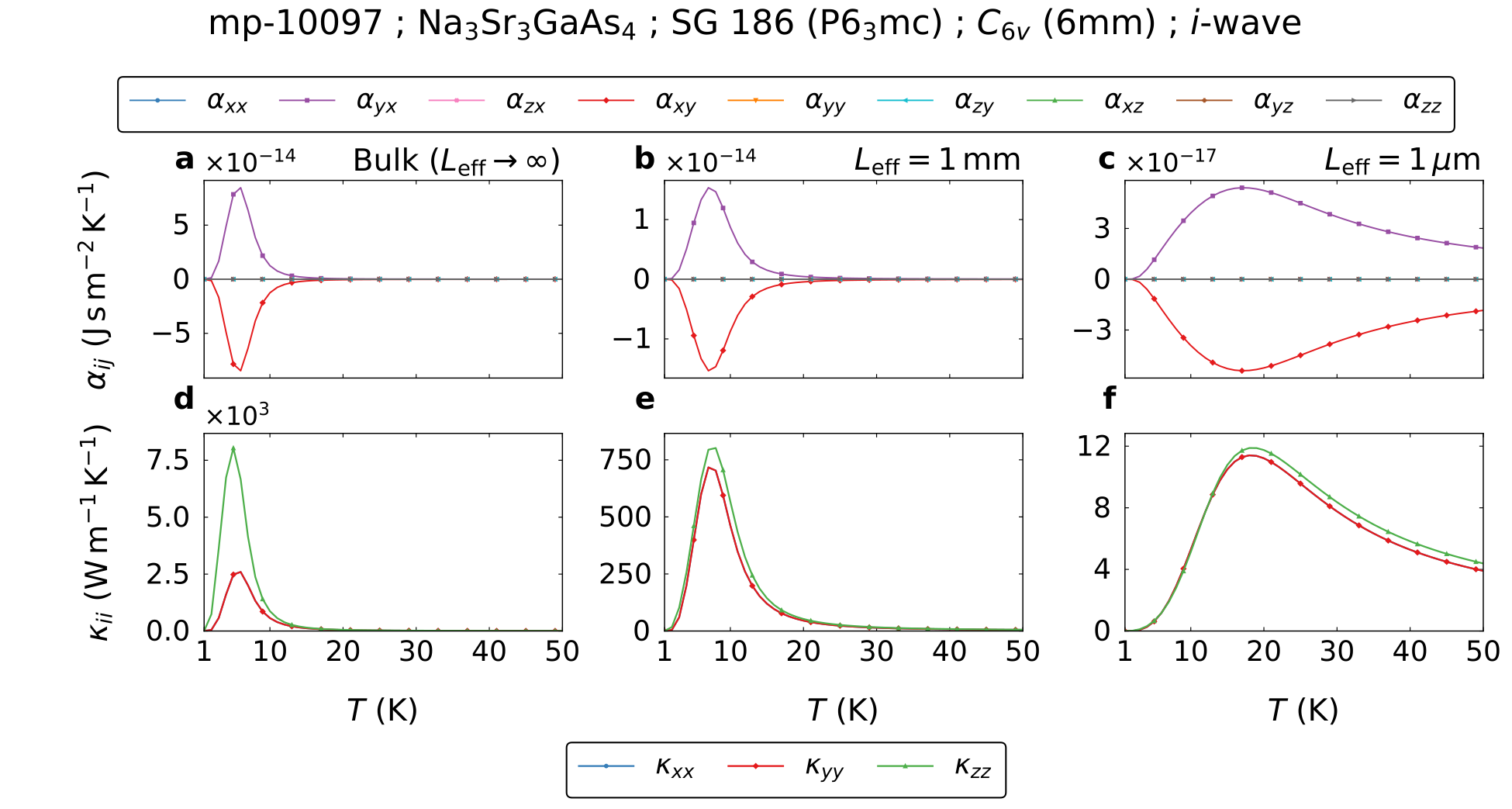}
  \caption{Temperature dependence of the phonon Edelstein susceptibility and lattice thermal conductivity of $\mathrm{Na_{3}Sr_{3}GaAs_{4}}$ (\texttt{mp-10097}) in SG 186 (see Table~\ref{tab:ideal-transport}). (a)--(c) Signed components of the phonon Edelstein tensor $\alpha_{ij}$ for bulk, $L_{\rm eff} = 1$\,mm, and $L_{\rm eff} = 1$\,$\mu$m, respectively. (d)--(f) Diagonal lattice thermal conductivity components $\kappa_{xx}$, $\kappa_{yy}$, and $\kappa_{zz}$ for the same sizes. Colors and markers distinguish the tensor components.}
  \label{fig:response-mp-10097}
  \end{figure}

\begin{figure}[!p]
  \centering
  \includegraphics[width=\linewidth]{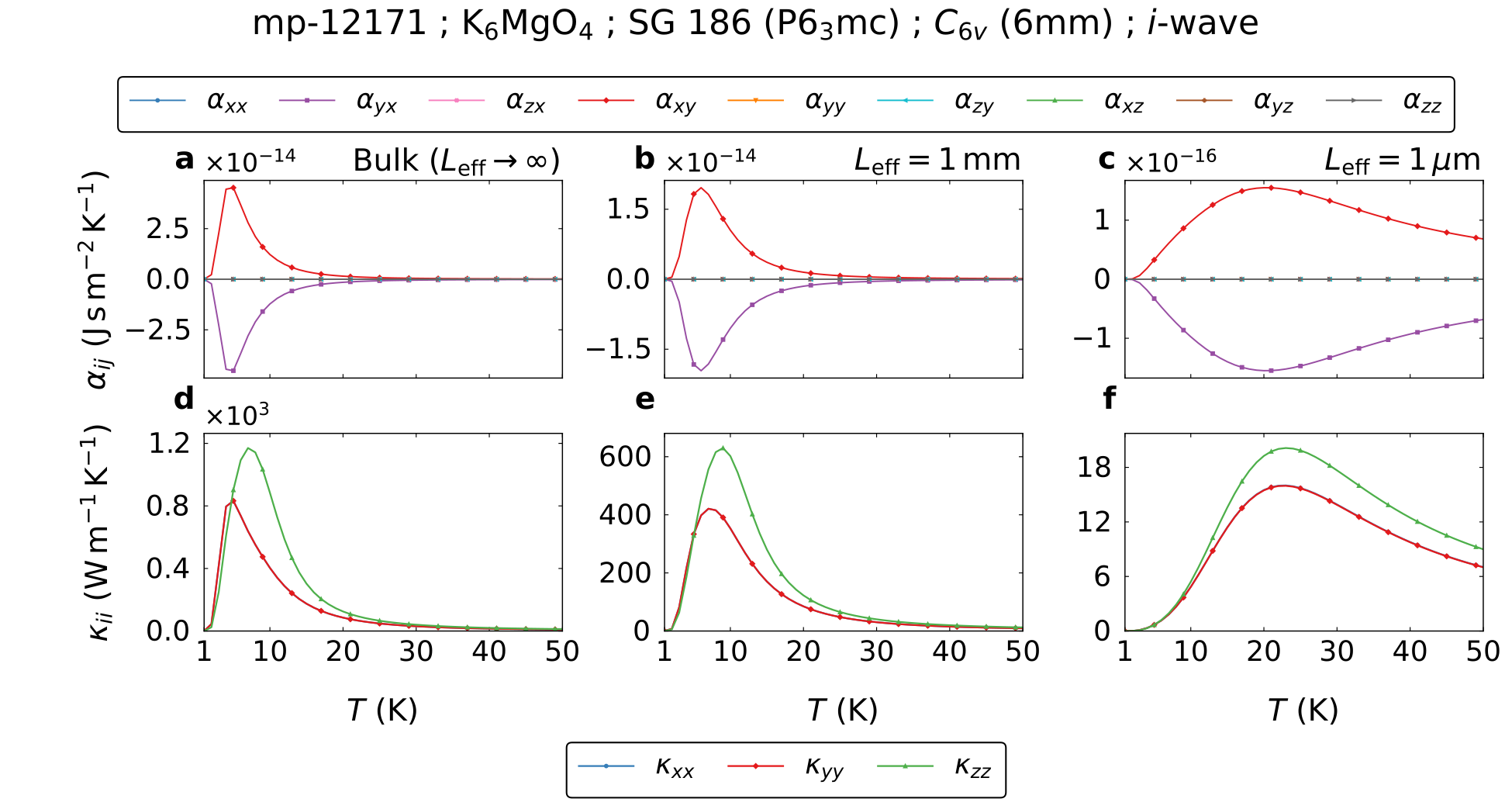}
  \caption{Temperature dependence of the phonon Edelstein susceptibility and lattice thermal conductivity of $\mathrm{K_{6}MgO_{4}}$ (\texttt{mp-12171}) in SG 186 (see Table~\ref{tab:ideal-transport}). (a)--(c) Signed components of the phonon Edelstein tensor $\alpha_{ij}$ for bulk, $L_{\rm eff} = 1$\,mm, and $L_{\rm eff} = 1$\,$\mu$m, respectively. (d)--(f) Diagonal lattice thermal conductivity components $\kappa_{xx}$, $\kappa_{yy}$, and $\kappa_{zz}$ for the same sizes. Colors and markers distinguish the tensor components.}
  \label{fig:response-mp-12171}
  \end{figure}

\begin{figure}[!p]
  \centering
  \includegraphics[width=\linewidth]{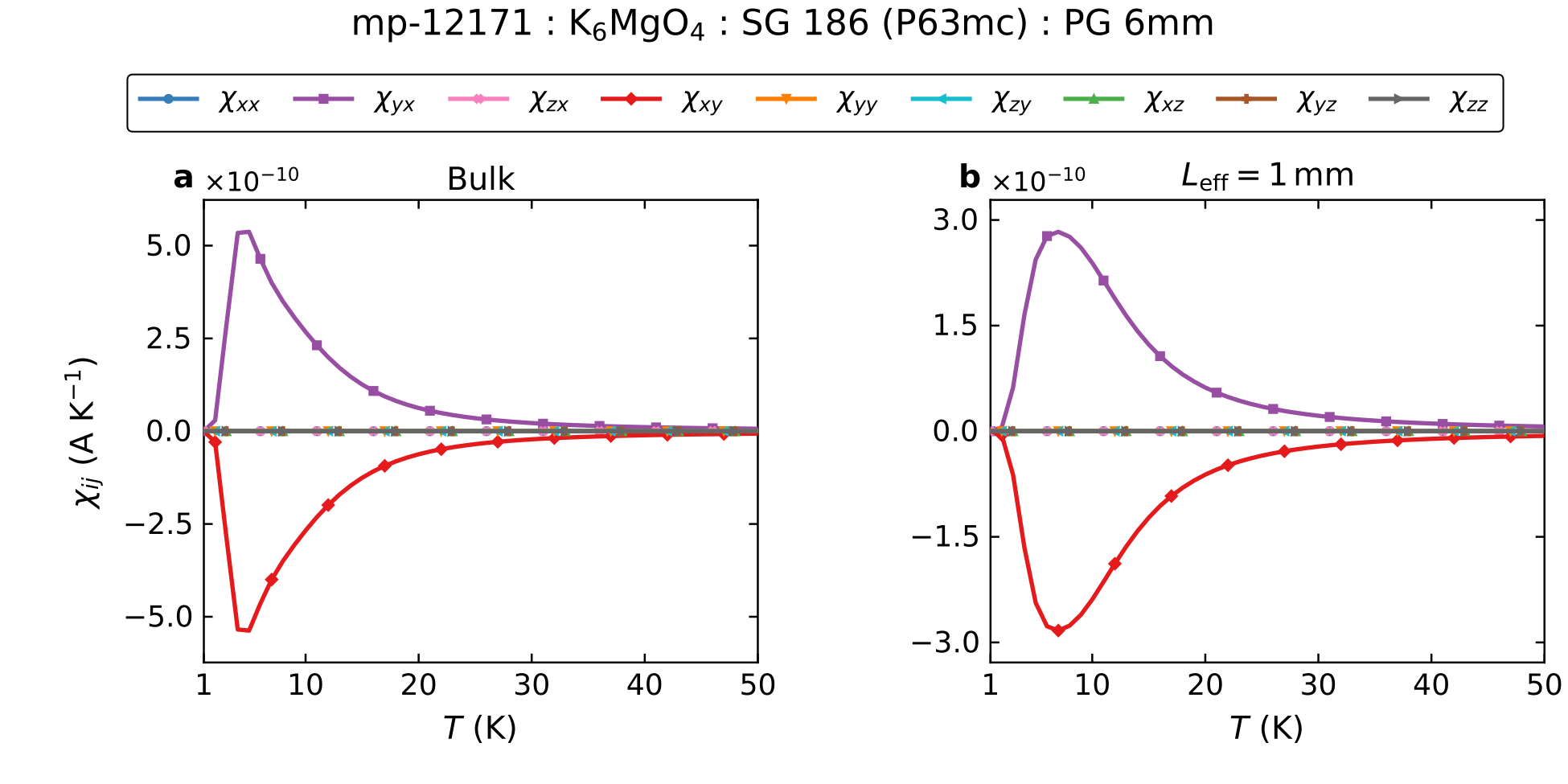}
  \caption{Temperature dependence of the phonon magnetic  susceptibility  of $\mathrm{K_{6}MgO_{4}}$ (\texttt{mp-12171}) in SG 186 (see Table~\ref{tab:ideal-transport}). The left and right panels show the nine signed components of $\chi_{ij}$ for bulk and $L_{\rm eff} = 1$\,mm, respectively. Colors and markers distinguish the tensor components.}
  \label{fig:ideal-chi-mp-12171}
  \end{figure}

\begin{figure}[!p]
  \centering
  \includegraphics[width=\linewidth]{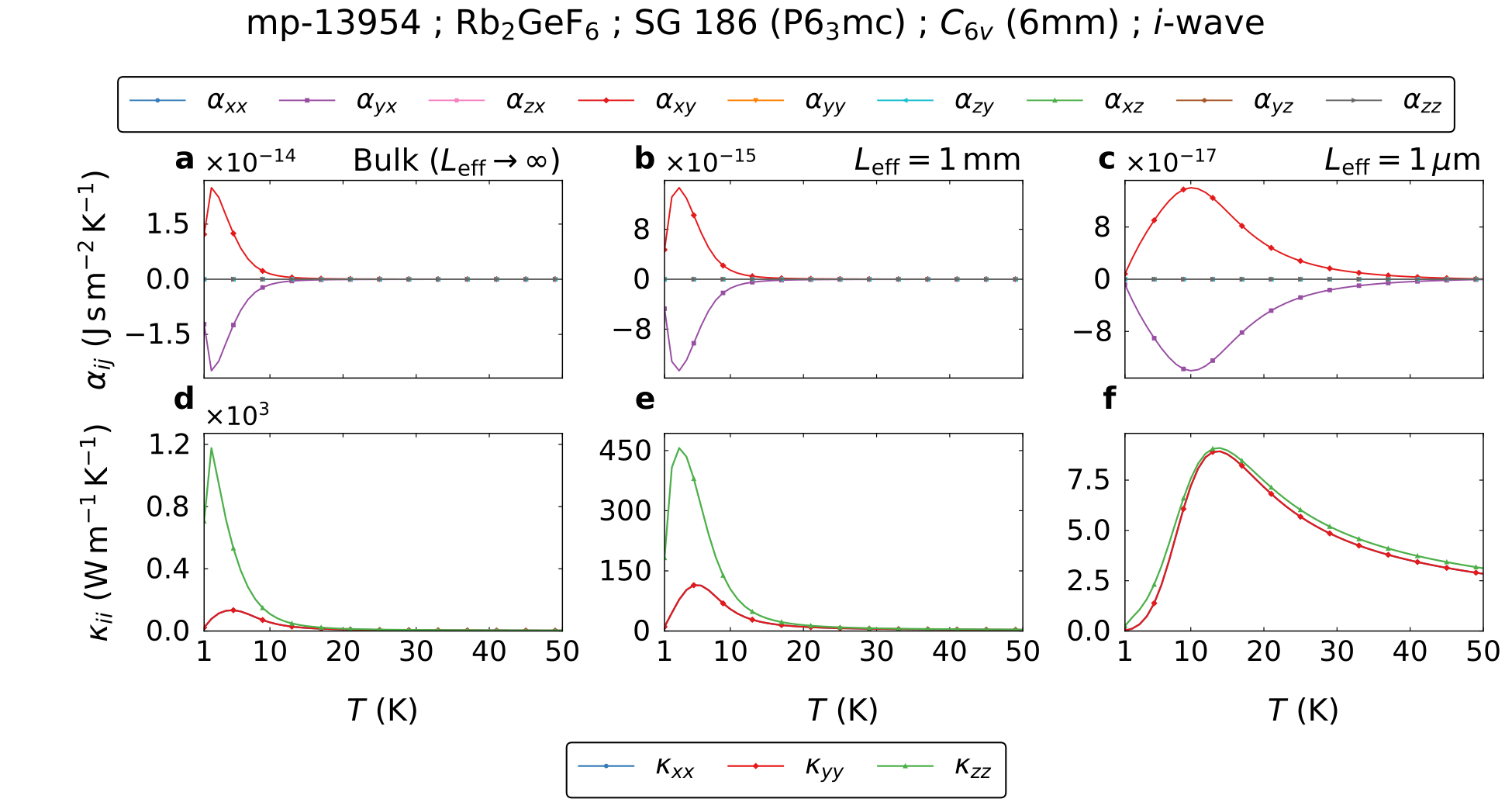}
  \caption{Temperature dependence of the phonon Edelstein susceptibility and lattice thermal conductivity of $\mathrm{Rb_{2}GeF_{6}}$ (\texttt{mp-13954}) in SG 186 (see Table~\ref{tab:ideal-transport}). (a)--(c) Signed components of the phonon Edelstein tensor $\alpha_{ij}$ for bulk, $L_{\rm eff} = 1$\,mm, and $L_{\rm eff} = 1$\,$\mu$m, respectively. (d)--(f) Diagonal lattice thermal conductivity components $\kappa_{xx}$, $\kappa_{yy}$, and $\kappa_{zz}$ for the same sizes. Colors and markers distinguish the tensor components.}
  \label{fig:response-mp-13954}
  \end{figure}

\begin{figure}[!p]
  \centering
  \includegraphics[width=\linewidth]{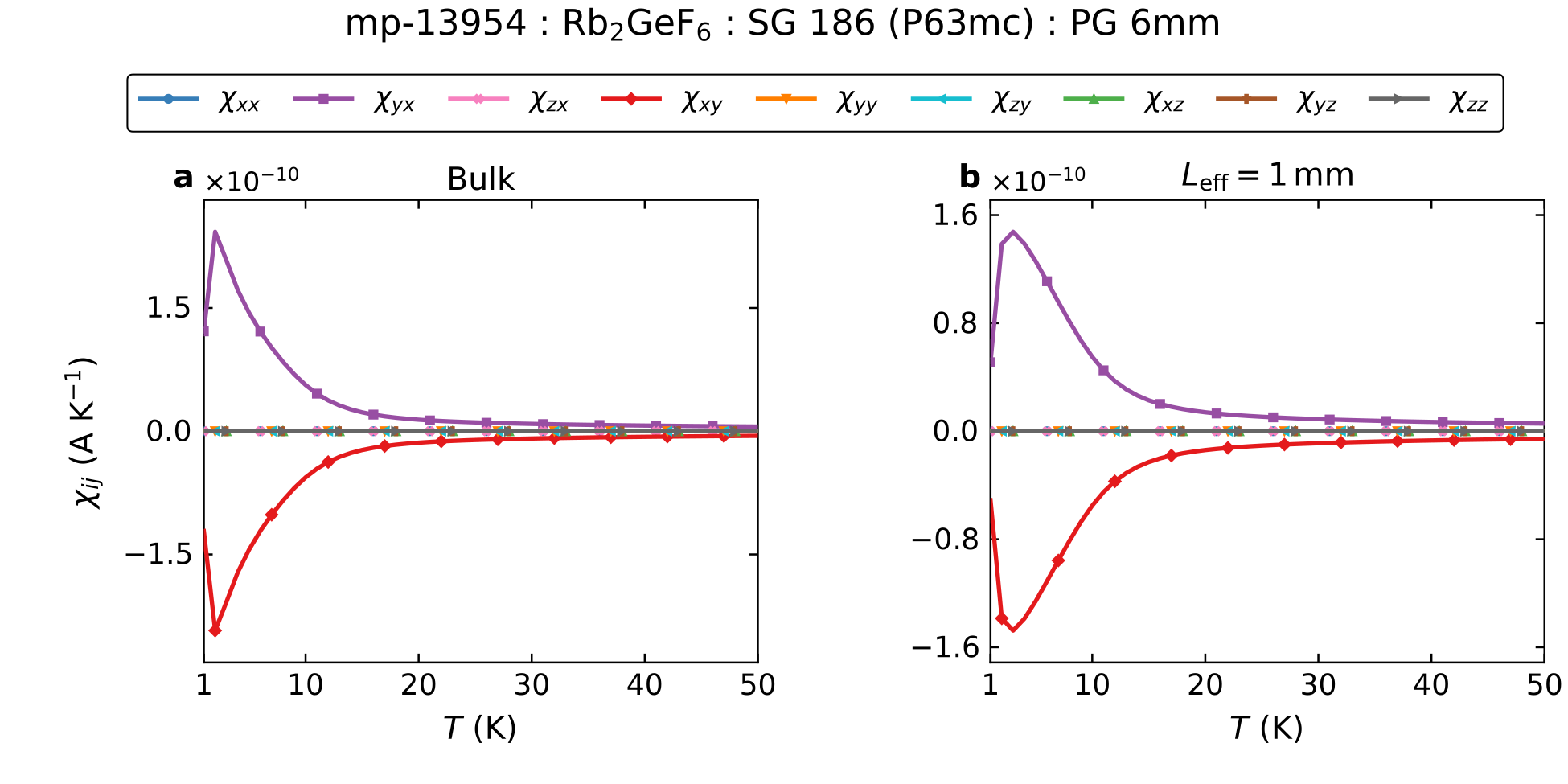}
  \caption{Temperature dependence of the phonon magnetic  susceptibility  of $\mathrm{Rb_{2}GeF_{6}}$ (\texttt{mp-13954}) in SG 186 (see Table~\ref{tab:ideal-transport}). The left and right panels show the nine signed components of $\chi_{ij}$ for bulk and $L_{\rm eff} = 1$\,mm, respectively. Colors and markers distinguish the tensor components.}
  \label{fig:ideal-chi-mp-13954}
  \end{figure}

\begin{figure}[!p]
  \centering
  \includegraphics[width=\linewidth]{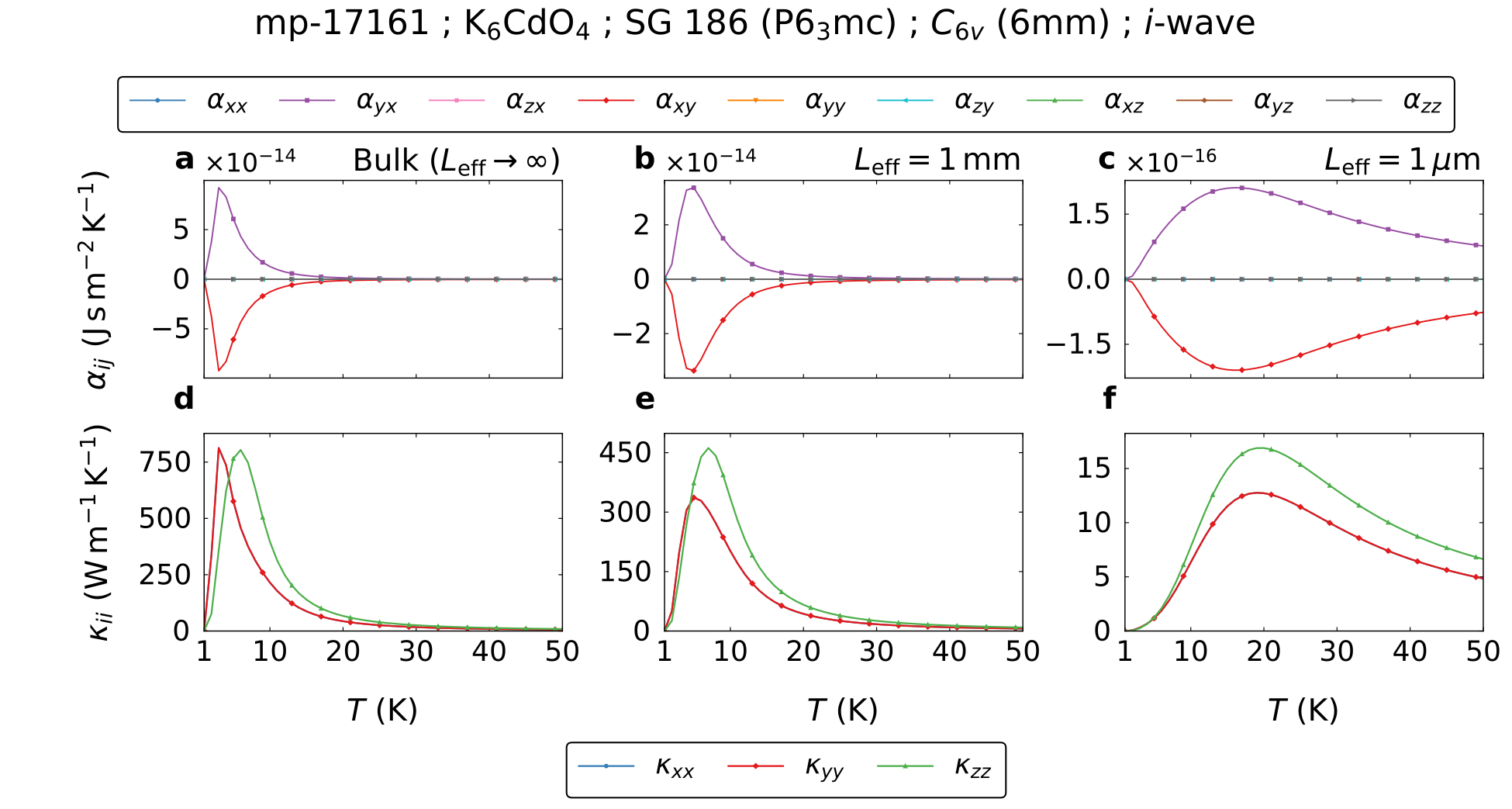}
  \caption{Temperature dependence of the phonon Edelstein susceptibility and lattice thermal conductivity of $\mathrm{K_{6}CdO_{4}}$ (\texttt{mp-17161}) in SG 186 (see Table~\ref{tab:ideal-transport}). (a)--(c) Signed components of the phonon Edelstein tensor $\alpha_{ij}$ for bulk, $L_{\rm eff} = 1$\,mm, and $L_{\rm eff} = 1$\,$\mu$m, respectively. (d)--(f) Diagonal lattice thermal conductivity components $\kappa_{xx}$, $\kappa_{yy}$, and $\kappa_{zz}$ for the same sizes. Colors and markers distinguish the tensor components.}
  \label{fig:response-mp-17161}
  \end{figure}

\begin{figure}[!p]
  \centering
  \includegraphics[width=\linewidth]{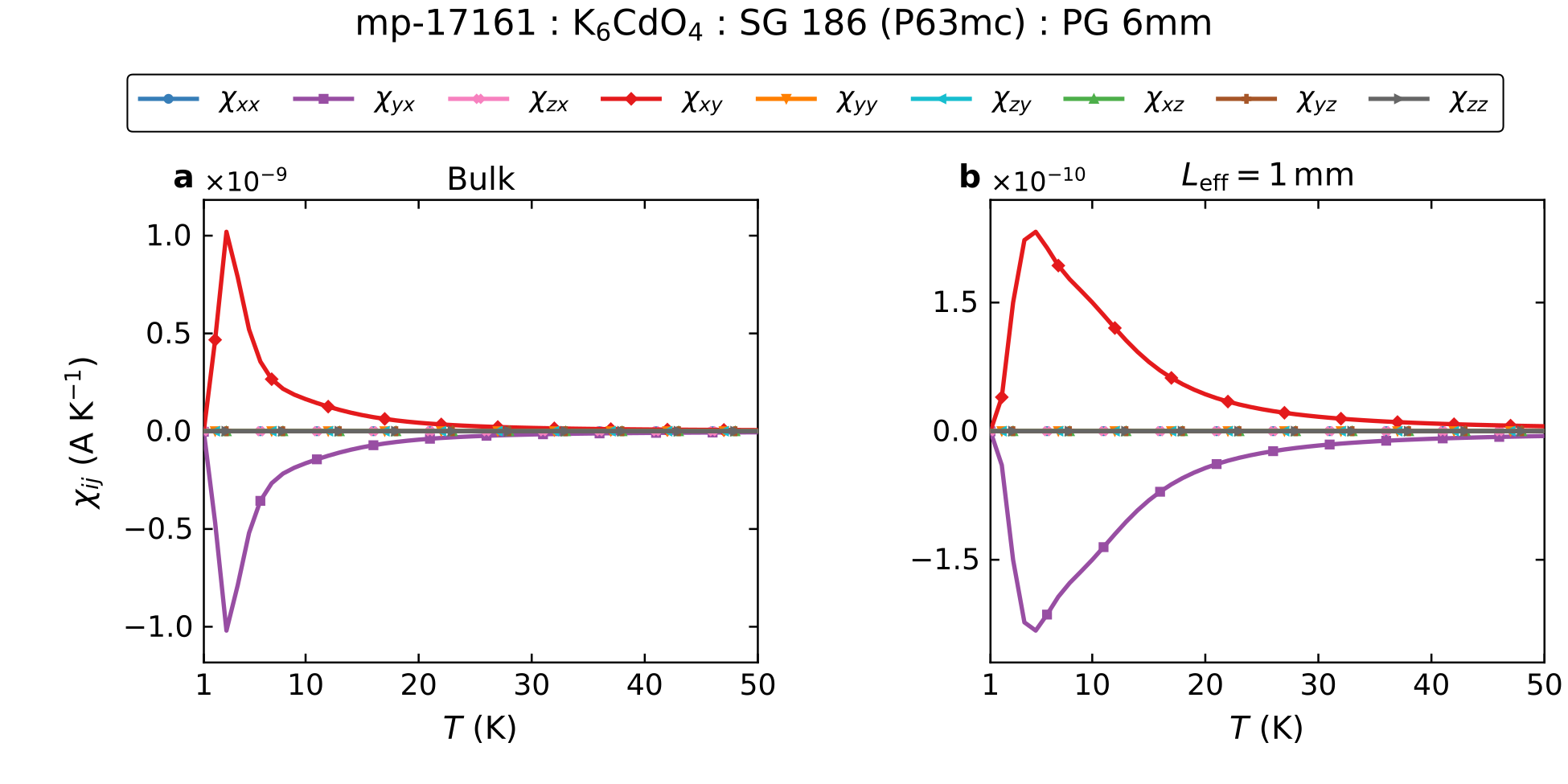}
  \caption{Temperature dependence of the phonon magnetic  susceptibility  of $\mathrm{K_{6}CdO_{4}}$ (\texttt{mp-17161}) in SG 186 (see Table~\ref{tab:ideal-transport}). The left and right panels show the nine signed components of $\chi_{ij}$ for bulk and $L_{\rm eff} = 1$\,mm, respectively. Colors and markers distinguish the tensor components.}
  \label{fig:ideal-chi-mp-17161}
  \end{figure}

\begin{figure}[!p]
  \centering
  \includegraphics[width=\linewidth]{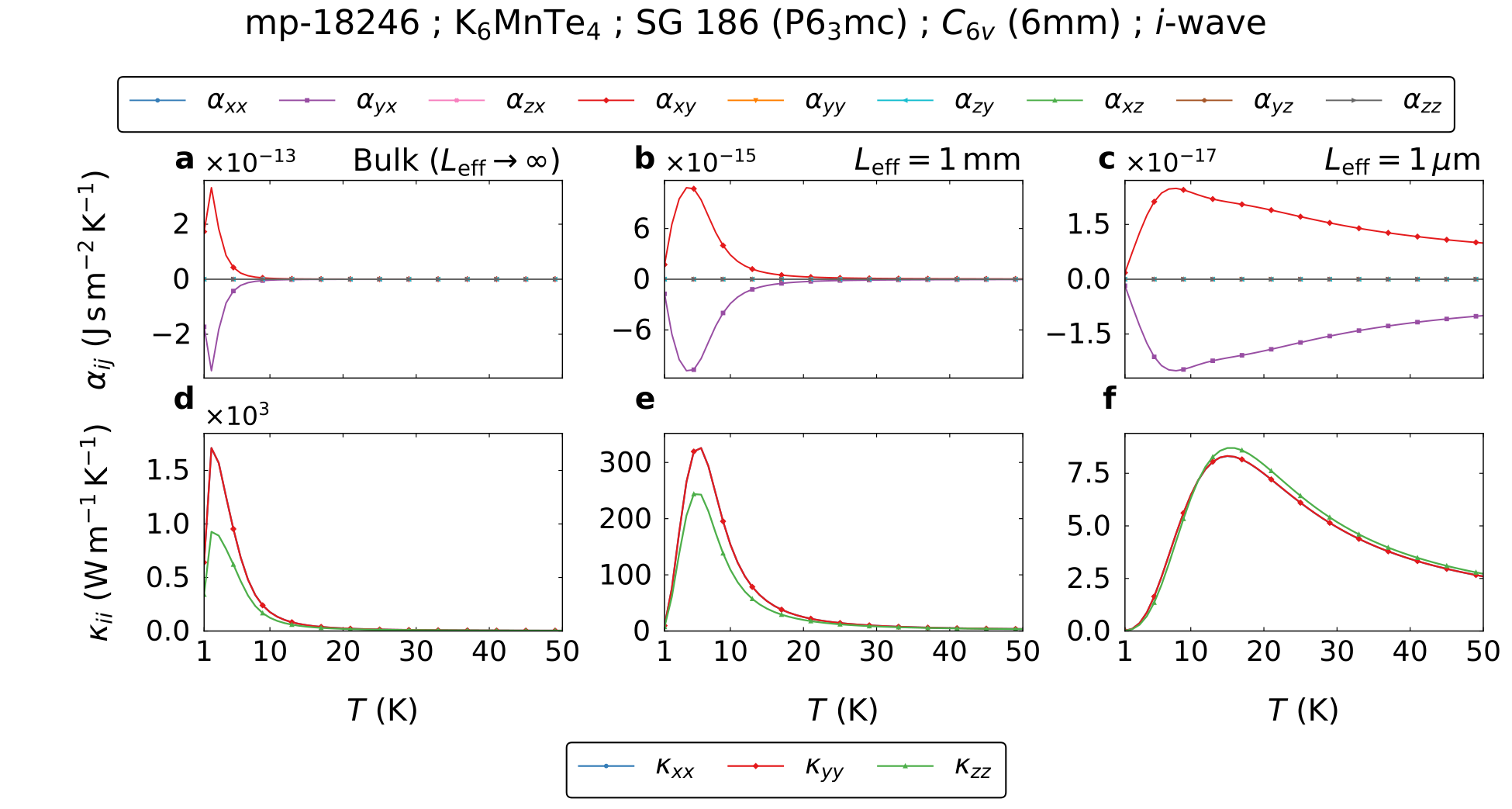}
  \caption{Temperature dependence of the phonon Edelstein susceptibility and lattice thermal conductivity of $\mathrm{K_{6}MnTe_{4}}$ (\texttt{mp-18246}) in SG 186 (see Table~\ref{tab:ideal-transport}). (a)--(c) Signed components of the phonon Edelstein tensor $\alpha_{ij}$ for bulk, $L_{\rm eff} = 1$\,mm, and $L_{\rm eff} = 1$\,$\mu$m, respectively. (d)--(f) Diagonal lattice thermal conductivity components $\kappa_{xx}$, $\kappa_{yy}$, and $\kappa_{zz}$ for the same sizes. Colors and markers distinguish the tensor components.}
  \label{fig:response-mp-18246}
  \end{figure}

\begin{figure}[!p]
  \centering
  \includegraphics[width=\linewidth]{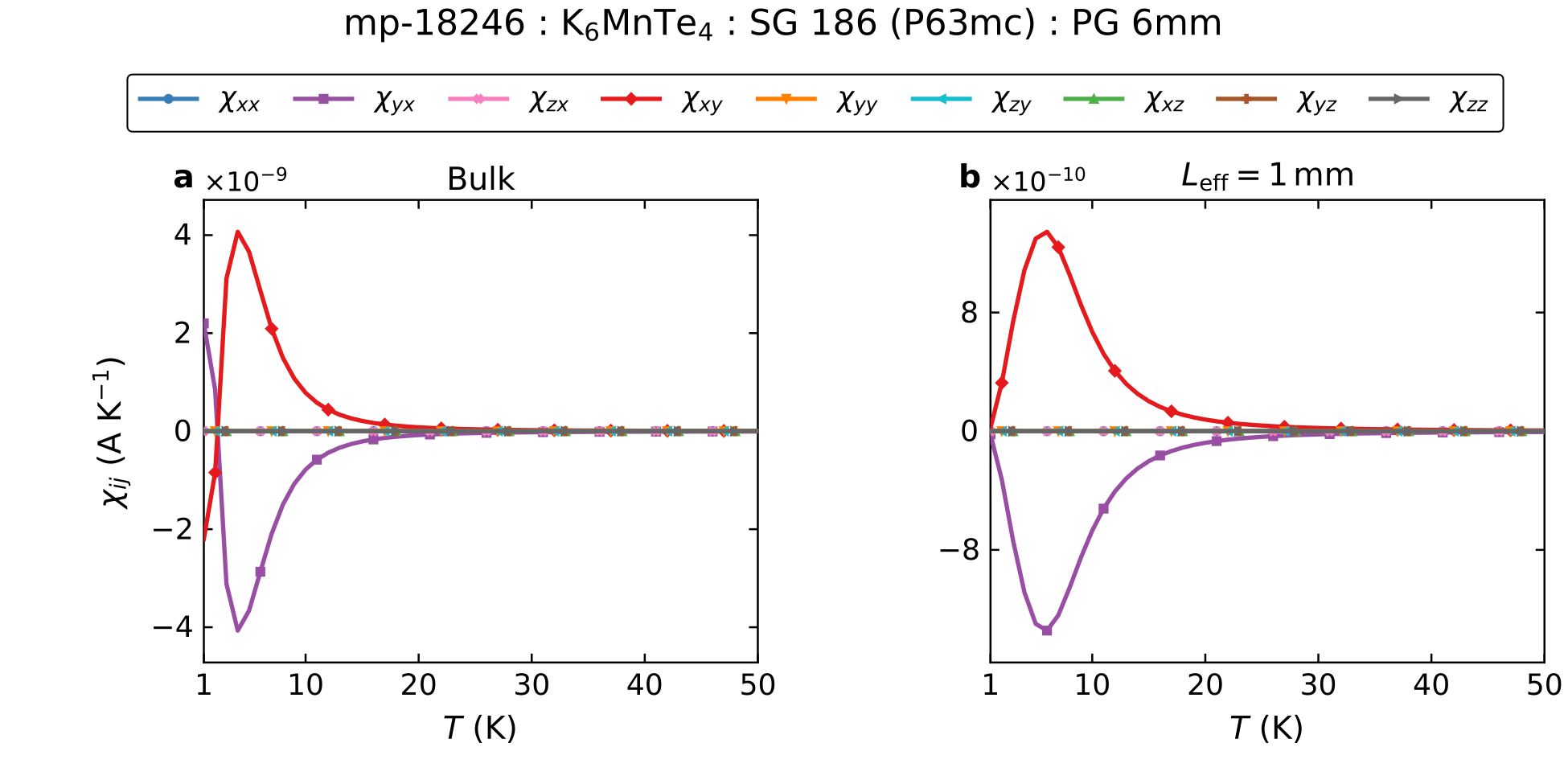}
  \caption{Temperature dependence of the phonon magnetic  susceptibility  of $\mathrm{K_{6}MnTe_{4}}$ (\texttt{mp-18246}) in SG 186 (see Table~\ref{tab:ideal-transport}). The left and right panels show the nine signed components of $\chi_{ij}$ for bulk and $L_{\rm eff} = 1$\,mm, respectively. Colors and markers distinguish the tensor components.}
  \label{fig:ideal-chi-mp-18246}
  \end{figure}

\begin{figure}[!p]
  \centering
  \includegraphics[width=\linewidth]{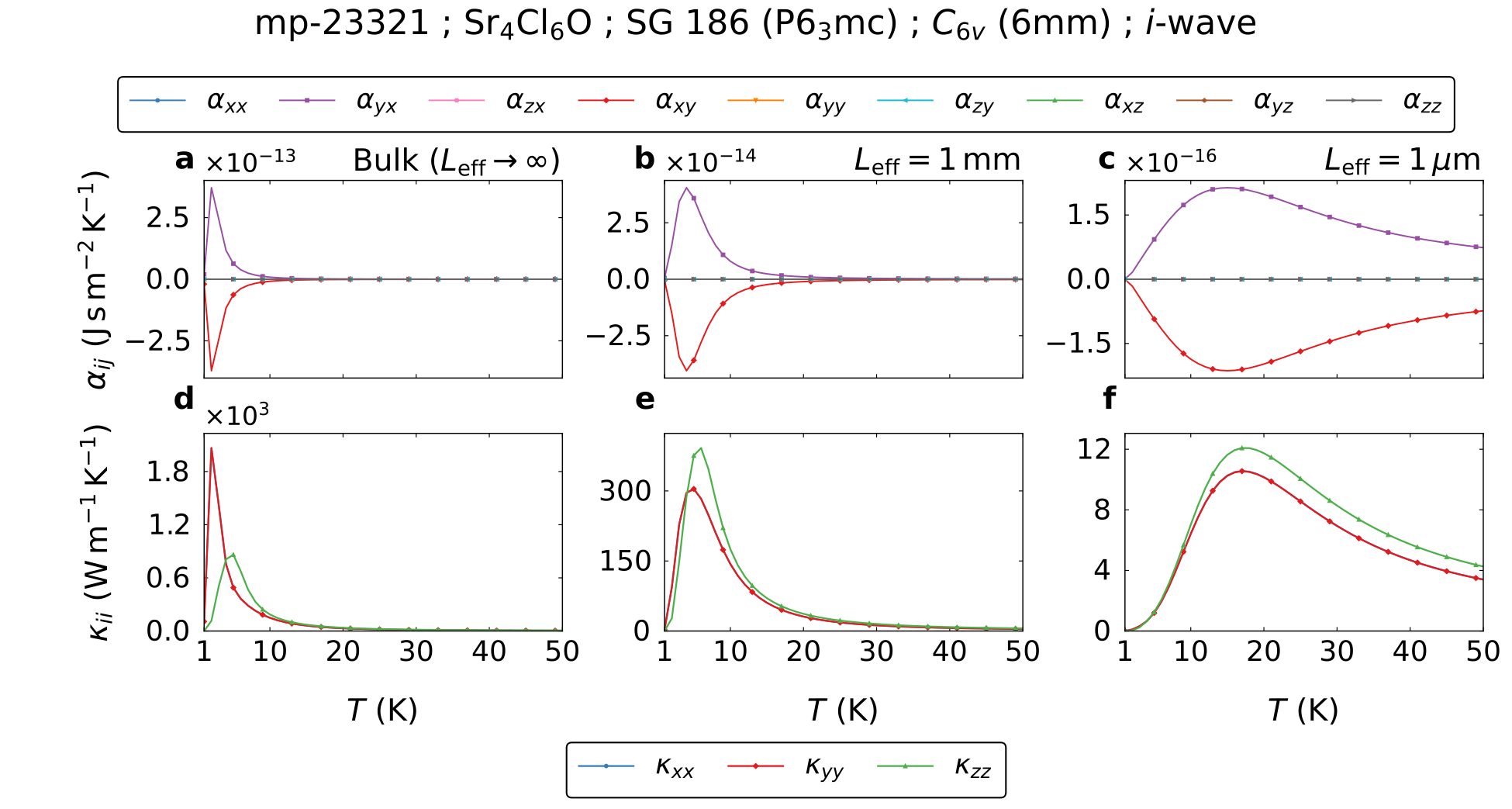}
  \caption{Temperature dependence of the phonon Edelstein susceptibility and lattice thermal conductivity of $\mathrm{Sr_{4}Cl_{6}O}$ (\texttt{mp-23321}) in SG 186 (see Table~\ref{tab:ideal-transport}). (a)--(c) Signed components of the phonon Edelstein tensor $\alpha_{ij}$ for bulk, $L_{\rm eff} = 1$\,mm, and $L_{\rm eff} = 1$\,$\mu$m, respectively. (d)--(f) Diagonal lattice thermal conductivity components $\kappa_{xx}$, $\kappa_{yy}$, and $\kappa_{zz}$ for the same sizes. Colors and markers distinguish the tensor components.}
  \label{fig:response-mp-23321}
  \end{figure}

\begin{figure}[!p]
  \centering
  \includegraphics[width=\linewidth]{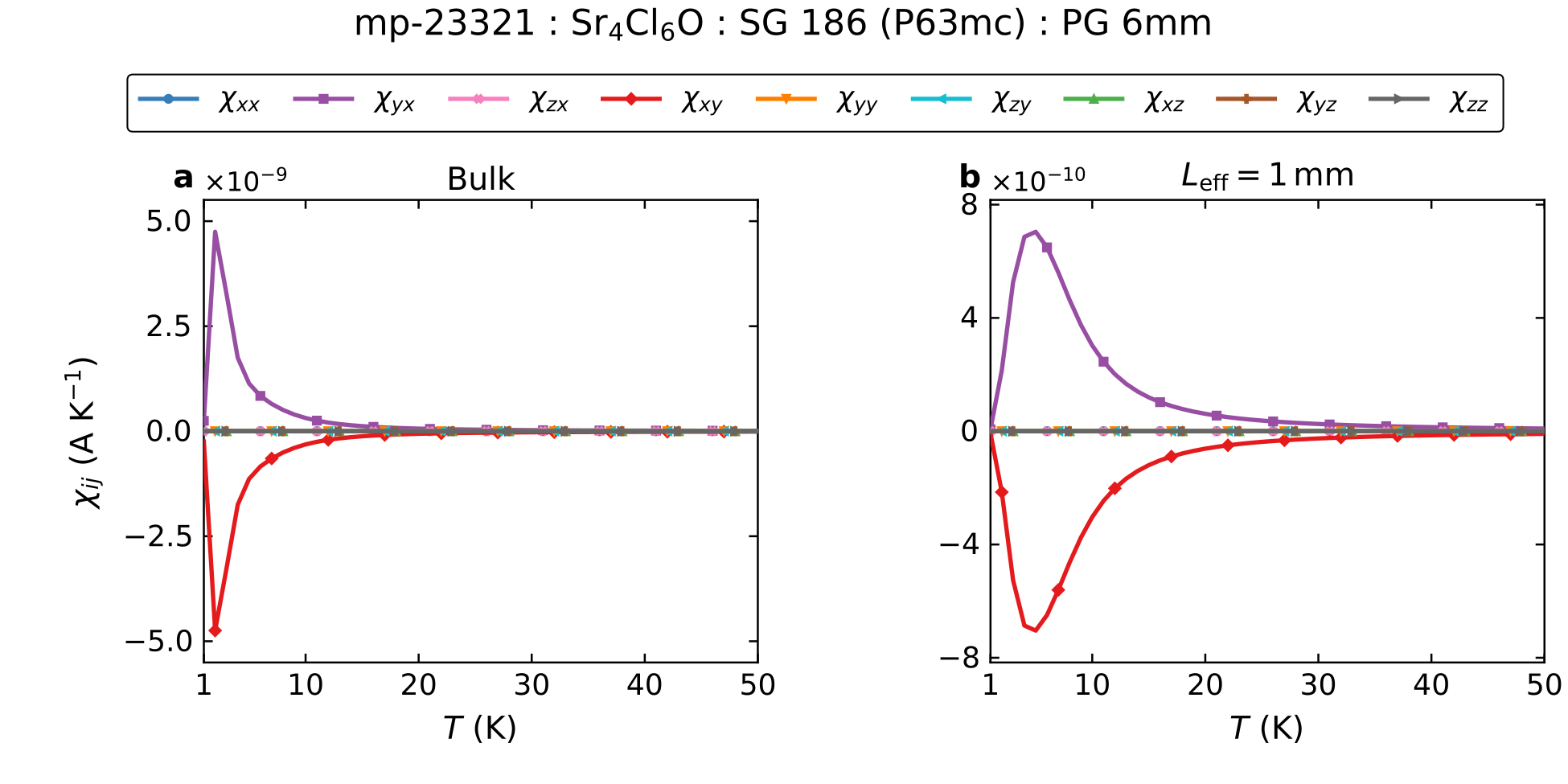}
  \caption{Temperature dependence of the phonon magnetic  susceptibility  of $\mathrm{Sr_{4}Cl_{6}O}$ (\texttt{mp-23321}) in SG 186 (see Table~\ref{tab:ideal-transport}). The left and right panels show the nine signed components of $\chi_{ij}$ for bulk and $L_{\rm eff} = 1$\,mm, respectively. Colors and markers distinguish the tensor components.}
  \label{fig:ideal-chi-mp-23321}
  \end{figure}

\begin{figure}[!p]
  \centering
  \includegraphics[width=\linewidth]{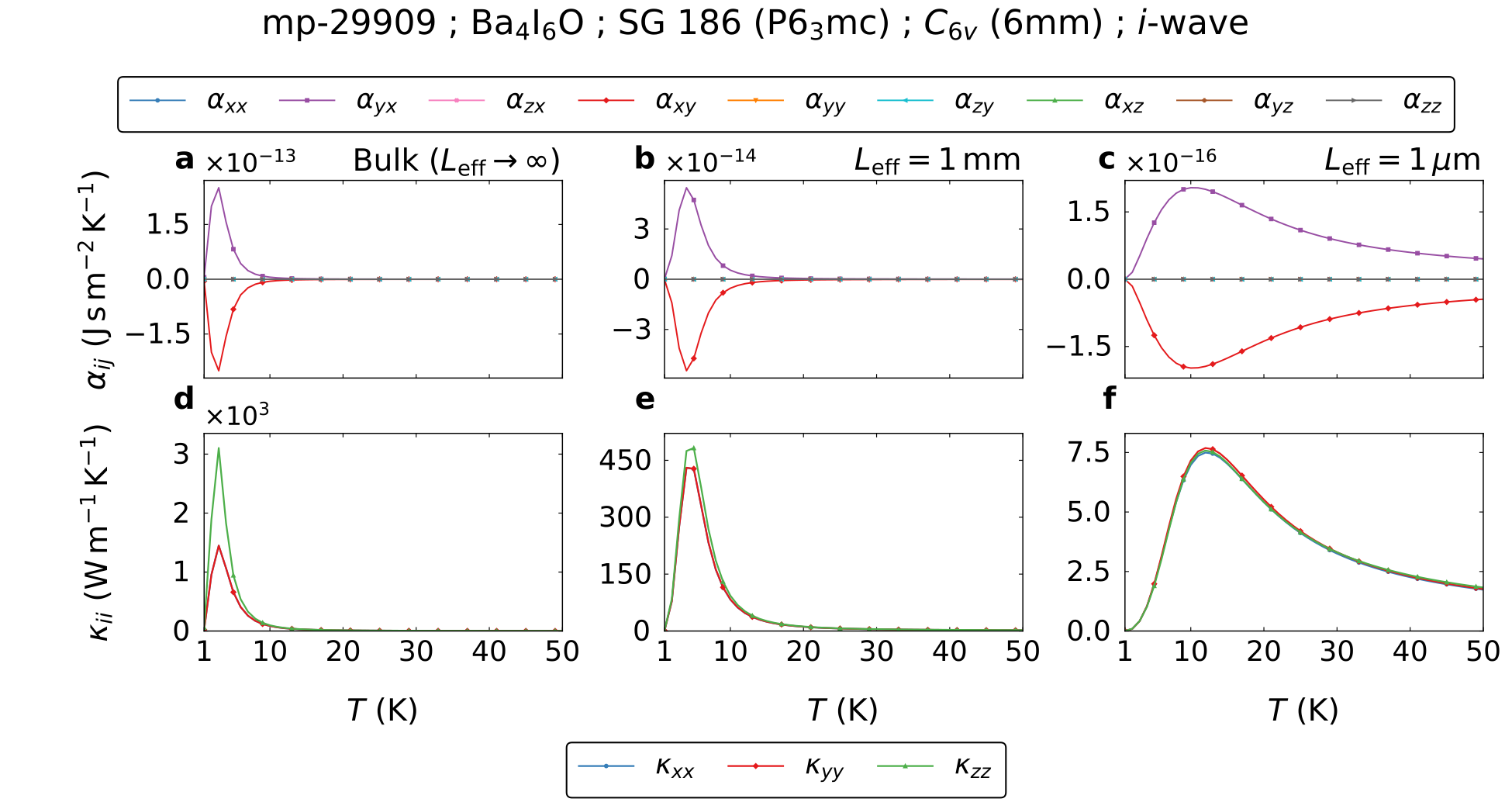}
  \caption{Temperature dependence of the phonon Edelstein susceptibility and lattice thermal conductivity of $\mathrm{Ba_{4}I_{6}O}$ (\texttt{mp-29909}) in SG 186 (see Table~\ref{tab:ideal-transport}). (a)--(c) Signed components of the phonon Edelstein tensor $\alpha_{ij}$ for bulk, $L_{\rm eff} = 1$\,mm, and $L_{\rm eff} = 1$\,$\mu$m, respectively. (d)--(f) Diagonal lattice thermal conductivity components $\kappa_{xx}$, $\kappa_{yy}$, and $\kappa_{zz}$ for the same sizes. Colors and markers distinguish the tensor components.}
  \label{fig:response-mp-29909}
  \end{figure}

\begin{figure}[!p]
  \centering
  \includegraphics[width=\linewidth]{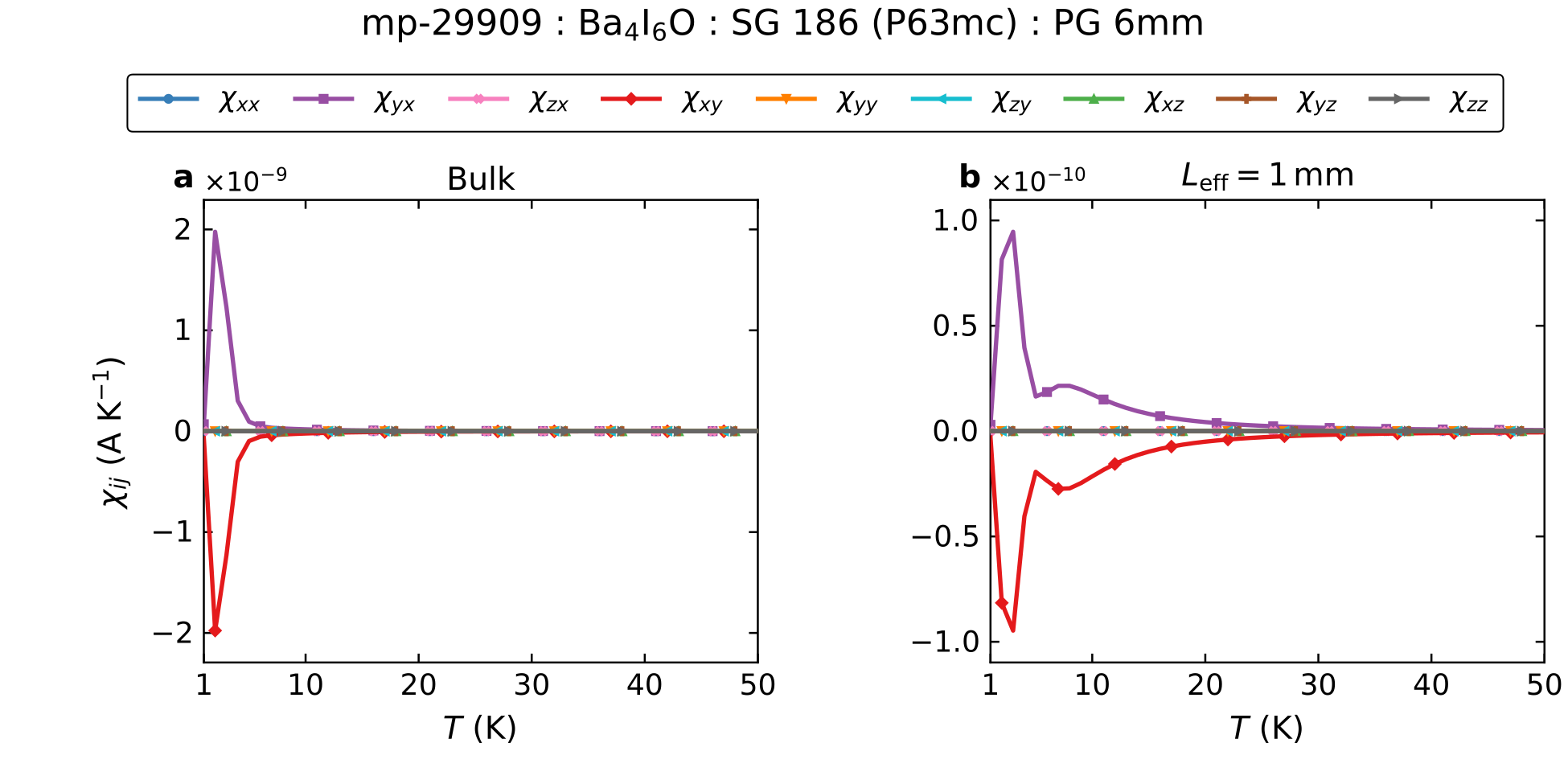}
  \caption{Temperature dependence of the phonon magnetic  susceptibility  of $\mathrm{Ba_{4}I_{6}O}$ (\texttt{mp-29909}) in SG 186 (see Table~\ref{tab:ideal-transport}). The left and right panels show the nine signed components of $\chi_{ij}$ for bulk and $L_{\rm eff} = 1$\,mm, respectively. Colors and markers distinguish the tensor components.}
  \label{fig:ideal-chi-mp-29909}
  \end{figure}

\begin{figure}[!p]
  \centering
  \includegraphics[width=\linewidth]{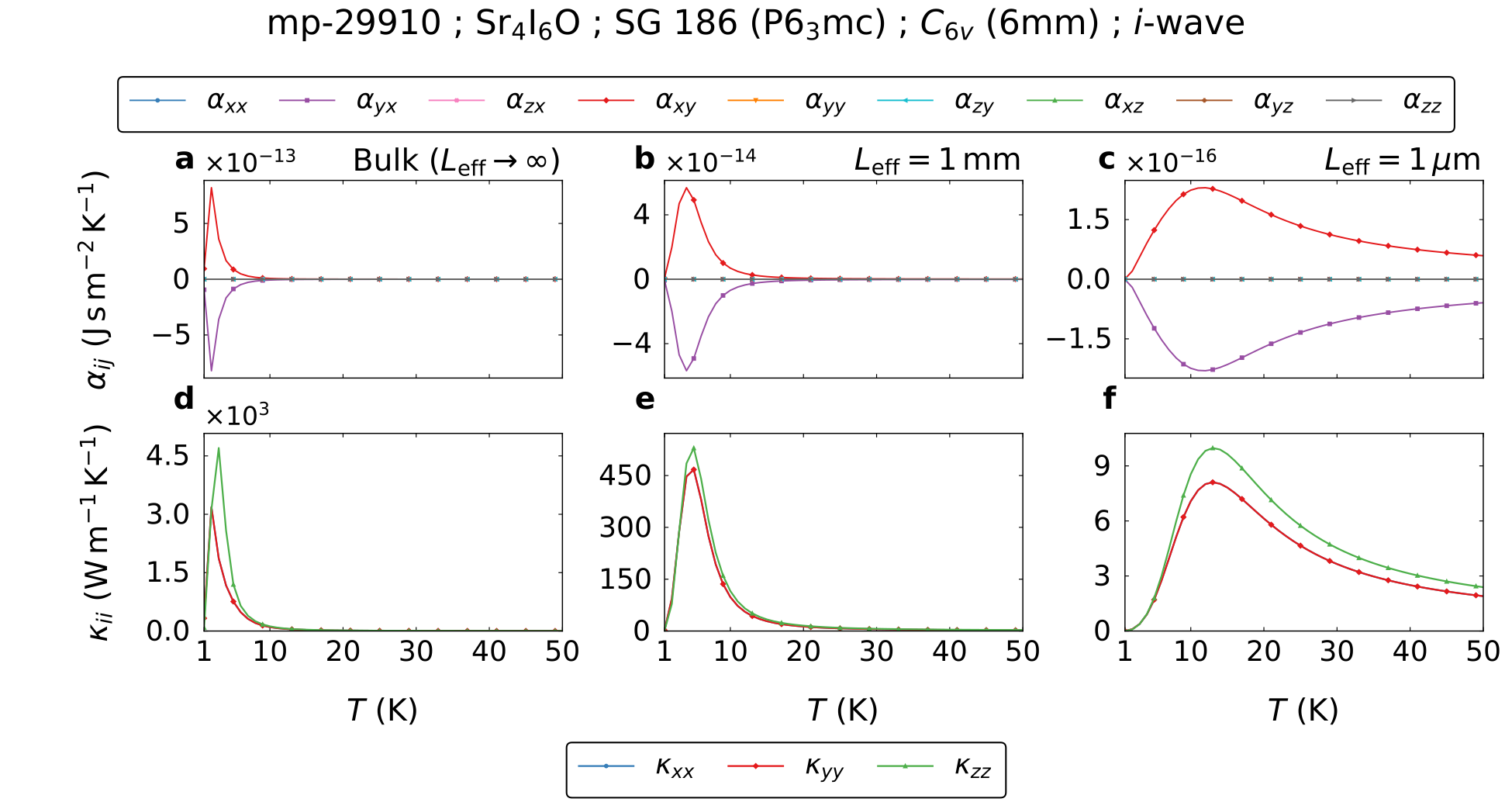}
  \caption{Temperature dependence of the phonon Edelstein susceptibility and lattice thermal conductivity of $\mathrm{Sr_{4}I_{6}O}$ (\texttt{mp-29910}) in SG 186 (see Table~\ref{tab:ideal-transport}). (a)--(c) Signed components of the phonon Edelstein tensor $\alpha_{ij}$ for bulk, $L_{\rm eff} = 1$\,mm, and $L_{\rm eff} = 1$\,$\mu$m, respectively. (d)--(f) Diagonal lattice thermal conductivity components $\kappa_{xx}$, $\kappa_{yy}$, and $\kappa_{zz}$ for the same sizes. Colors and markers distinguish the tensor components.}
  \label{fig:response-mp-29910}
  \end{figure}

\begin{figure}[!p]
  \centering
  \includegraphics[width=\linewidth]{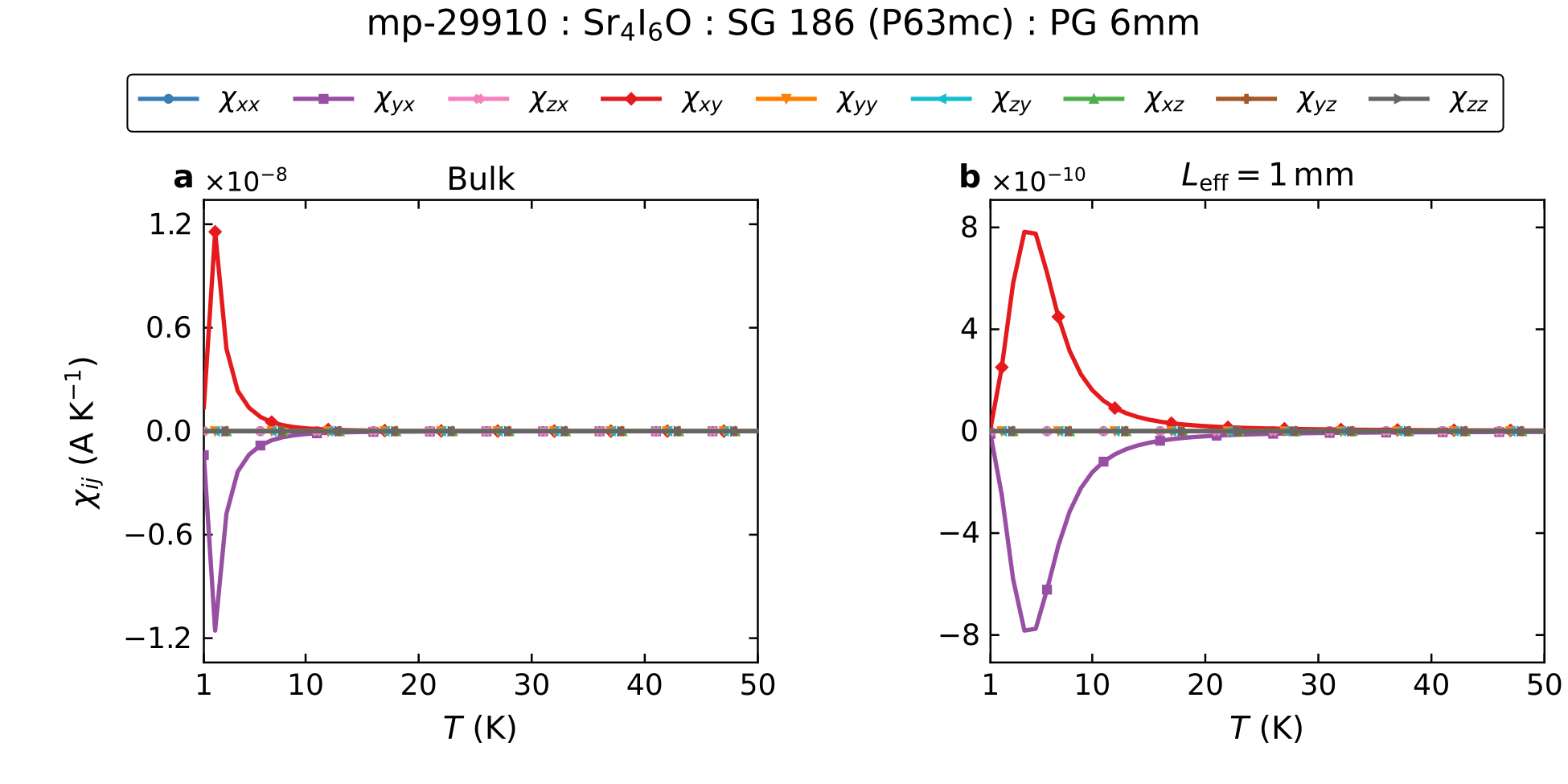}
  \caption{Temperature dependence of the phonon magnetic  susceptibility  of $\mathrm{Sr_{4}I_{6}O}$ (\texttt{mp-29910}) in SG 186 (see Table~\ref{tab:ideal-transport}). The left and right panels show the nine signed components of $\chi_{ij}$ for bulk and $L_{\rm eff} = 1$\,mm, respectively. Colors and markers distinguish the tensor components.}
  \label{fig:ideal-chi-mp-29910}
  \end{figure}

\begin{figure}[!p]
  \centering
  \includegraphics[width=\linewidth]{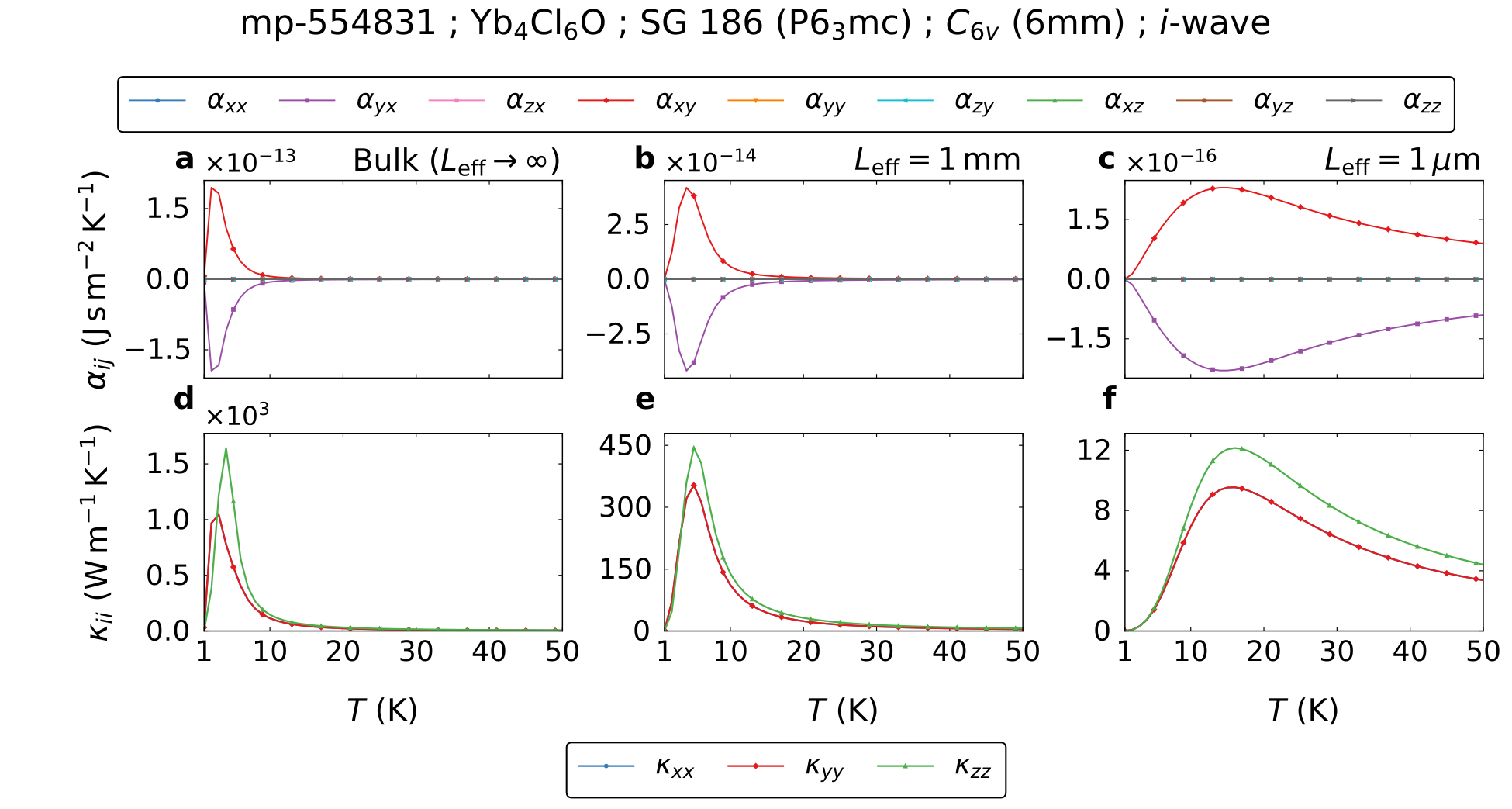}
  \caption{Temperature dependence of the phonon Edelstein susceptibility and lattice thermal conductivity of $\mathrm{Yb_{4}Cl_{6}O}$ (\texttt{mp-554831}) in SG 186 (see Table~\ref{tab:ideal-transport}). (a)--(c) Signed components of the phonon Edelstein tensor $\alpha_{ij}$ for bulk, $L_{\rm eff} = 1$\,mm, and $L_{\rm eff} = 1$\,$\mu$m, respectively. (d)--(f) Diagonal lattice thermal conductivity components $\kappa_{xx}$, $\kappa_{yy}$, and $\kappa_{zz}$ for the same sizes. Colors and markers distinguish the tensor components.}
  \label{fig:response-mp-554831}
  \end{figure}

\begin{figure}[!p]
  \centering
  \includegraphics[width=\linewidth]{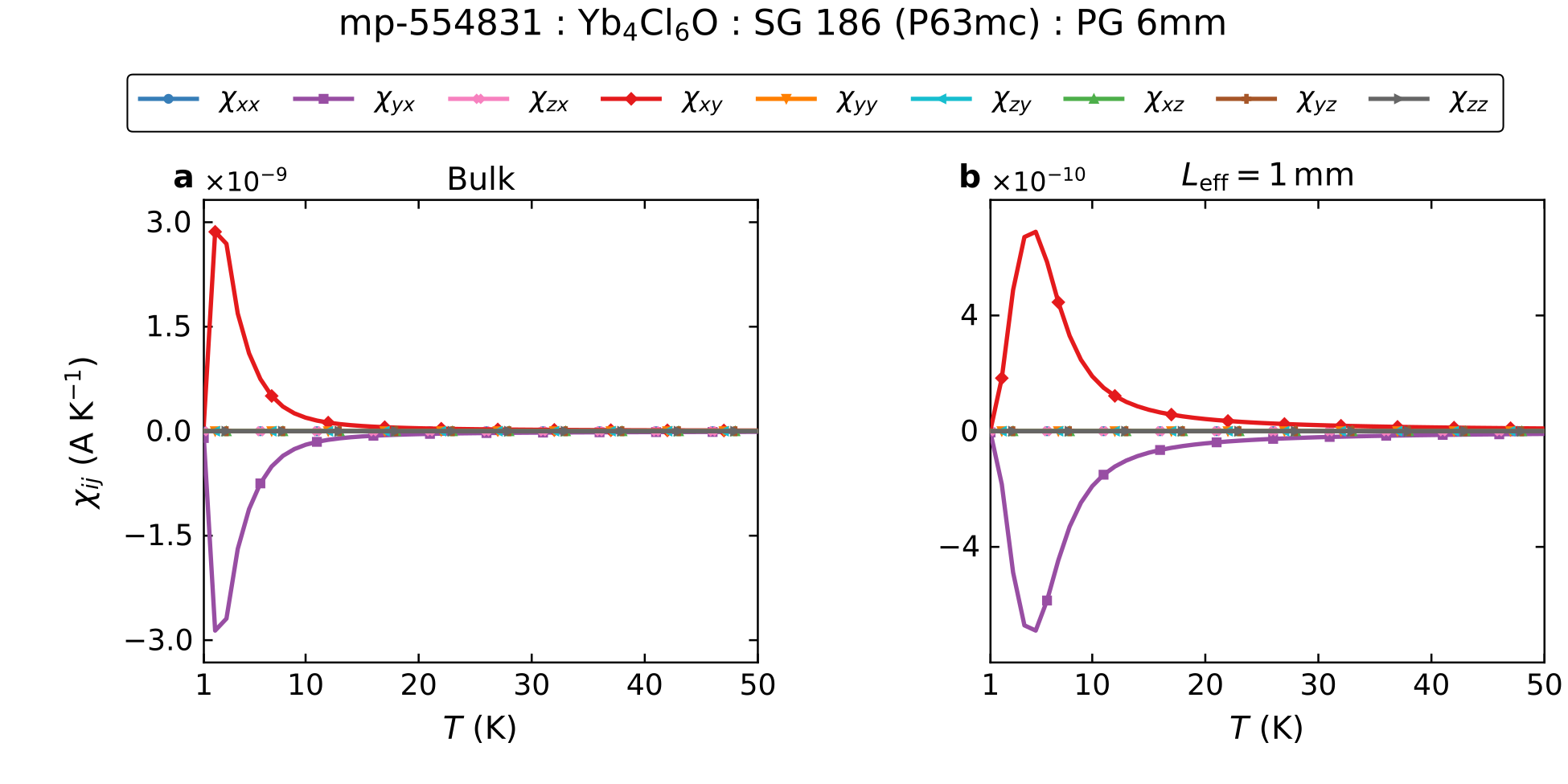}
  \caption{Temperature dependence of the phonon magnetic  susceptibility  of $\mathrm{Yb_{4}Cl_{6}O}$ (\texttt{mp-554831}) in SG 186 (see Table~\ref{tab:ideal-transport}). The left and right panels show the nine signed components of $\chi_{ij}$ for bulk and $L_{\rm eff} = 1$\,mm, respectively. Colors and markers distinguish the tensor components.}
  \label{fig:ideal-chi-mp-554831}
  \end{figure}

\begin{figure}[!p]
  \centering
  \includegraphics[width=\linewidth]{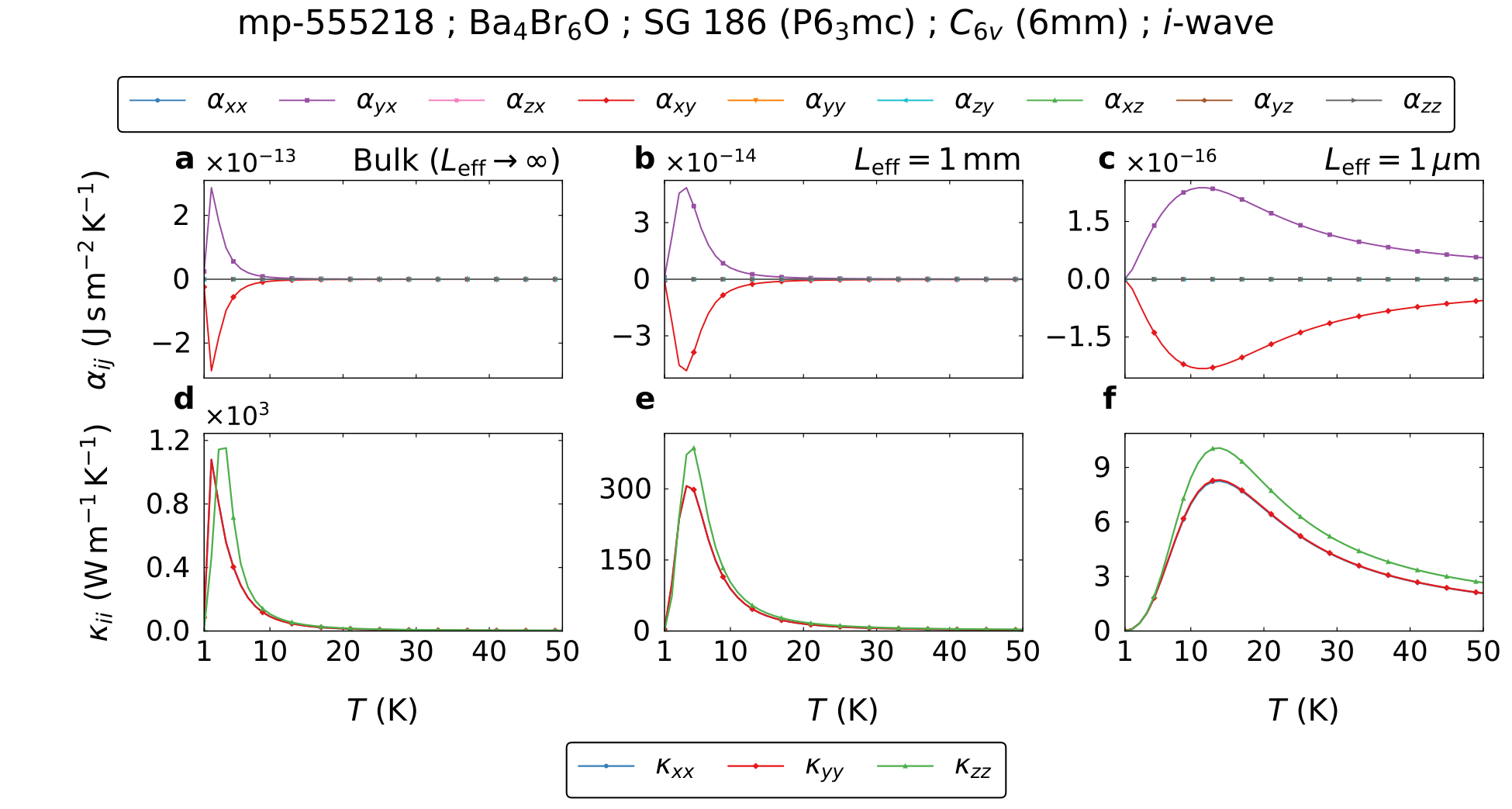}
  \caption{Temperature dependence of the phonon Edelstein susceptibility and lattice thermal conductivity of $\mathrm{Ba_{4}Br_{6}O}$ (\texttt{mp-555218}) in SG 186 (see Table~\ref{tab:ideal-transport}). (a)--(c) Signed components of the phonon Edelstein tensor $\alpha_{ij}$ for bulk, $L_{\rm eff} = 1$\,mm, and $L_{\rm eff} = 1$\,$\mu$m, respectively. (d)--(f) Diagonal lattice thermal conductivity components $\kappa_{xx}$, $\kappa_{yy}$, and $\kappa_{zz}$ for the same sizes. Colors and markers distinguish the tensor components.}
  \label{fig:response-mp-555218}
  \end{figure}

\begin{figure}[!p]
  \centering
  \includegraphics[width=\linewidth]{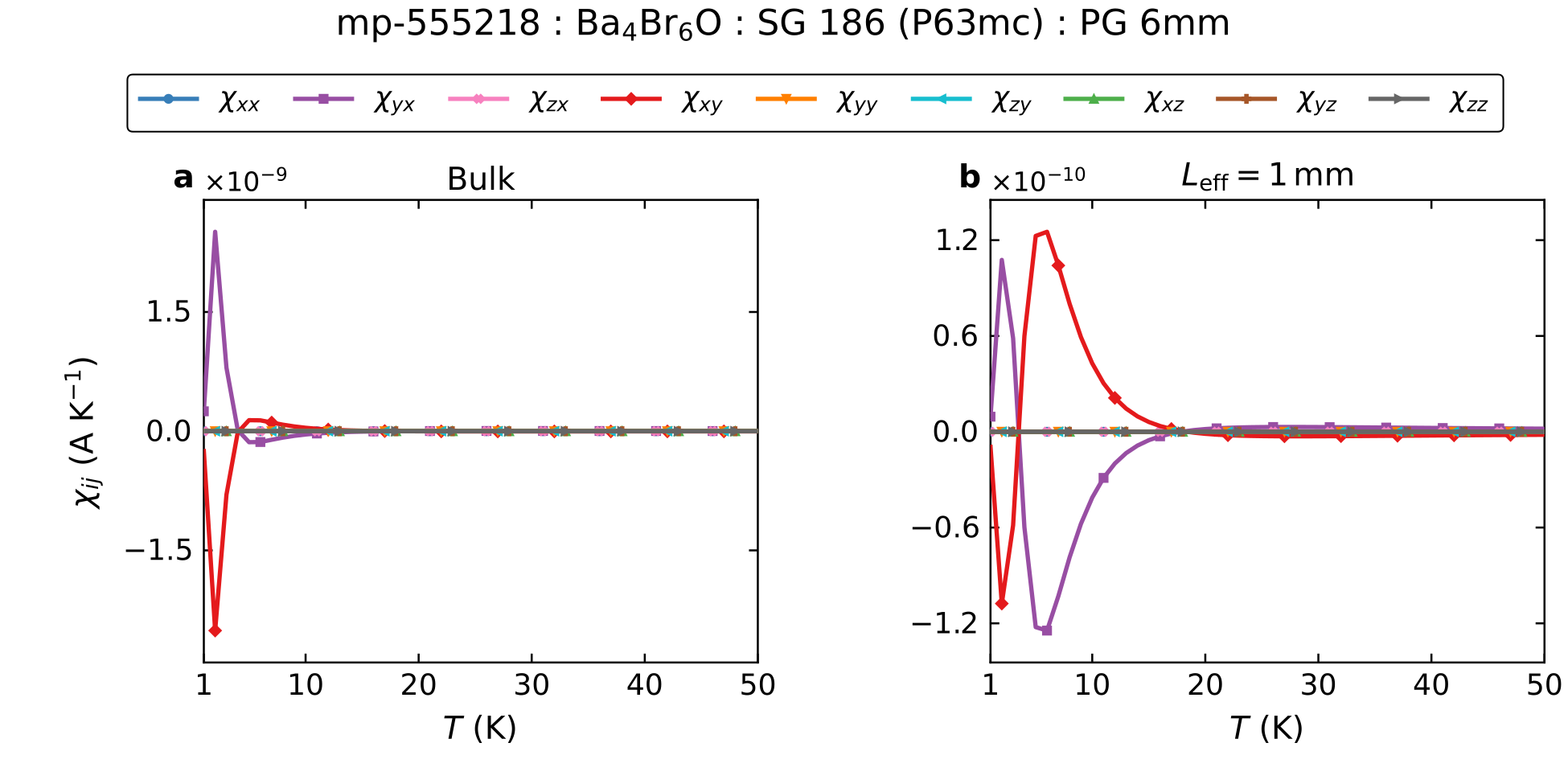}
  \caption{Temperature dependence of the phonon magnetic  susceptibility  of $\mathrm{Ba_{4}Br_{6}O}$ (\texttt{mp-555218}) in SG 186 (see Table~\ref{tab:ideal-transport}). The left and right panels show the nine signed components of $\chi_{ij}$ for bulk and $L_{\rm eff} = 1$\,mm, respectively. Colors and markers distinguish the tensor components.}
  \label{fig:ideal-chi-mp-555218}
  \end{figure}

\begin{figure}[!p]
  \centering
  \includegraphics[width=\linewidth]{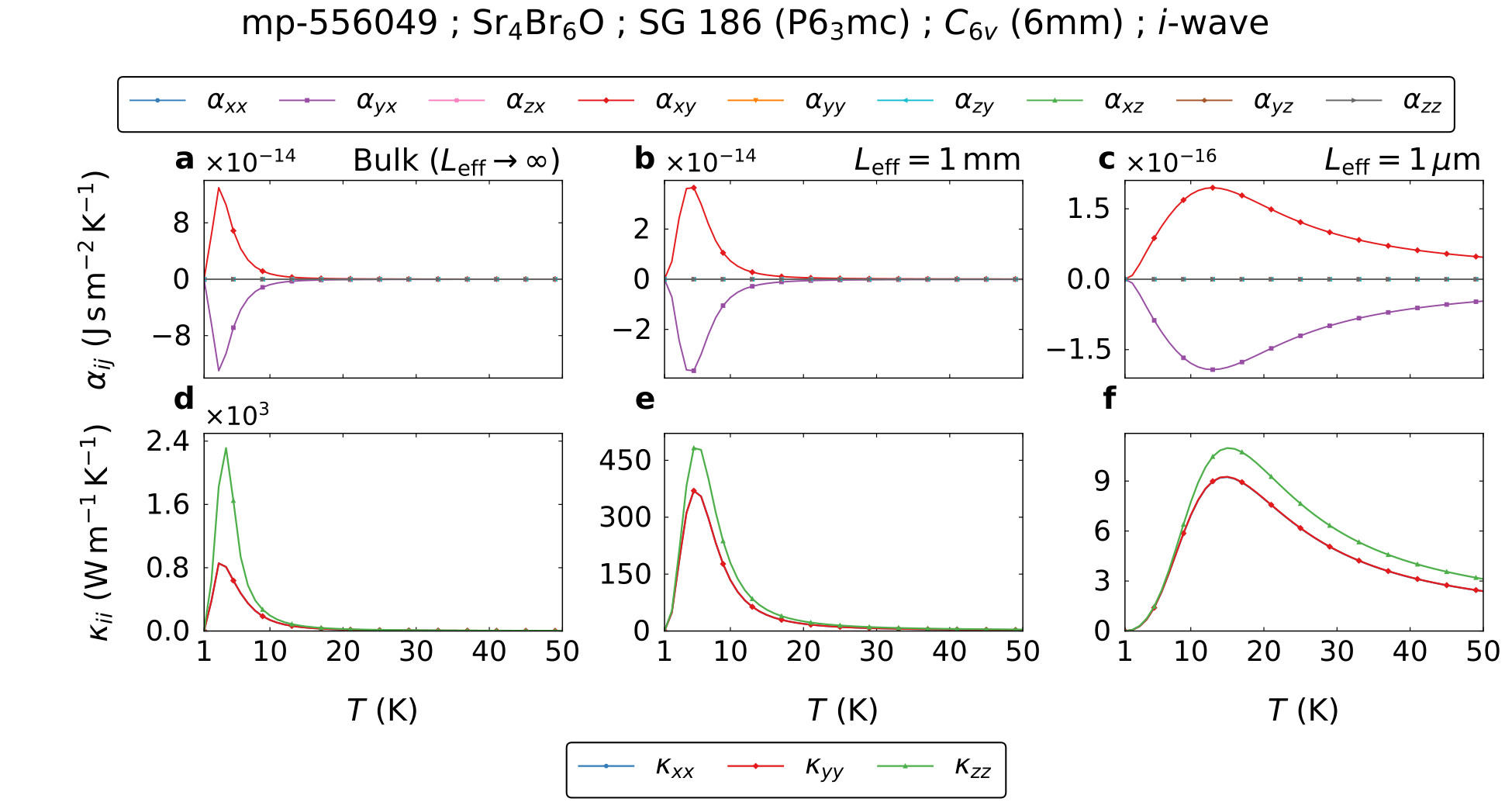}
  \caption{Temperature dependence of the phonon Edelstein susceptibility and lattice thermal conductivity of $\mathrm{Sr_{4}Br_{6}O}$ (\texttt{mp-556049}) in SG 186 (see Table~\ref{tab:ideal-transport}). (a)--(c) Signed components of the phonon Edelstein tensor $\alpha_{ij}$ for bulk, $L_{\rm eff} = 1$\,mm, and $L_{\rm eff} = 1$\,$\mu$m, respectively. (d)--(f) Diagonal lattice thermal conductivity components $\kappa_{xx}$, $\kappa_{yy}$, and $\kappa_{zz}$ for the same sizes. Colors and markers distinguish the tensor components.}
  \label{fig:response-mp-556049}
  \end{figure}

\begin{figure}[!p]
  \centering
  \includegraphics[width=\linewidth]{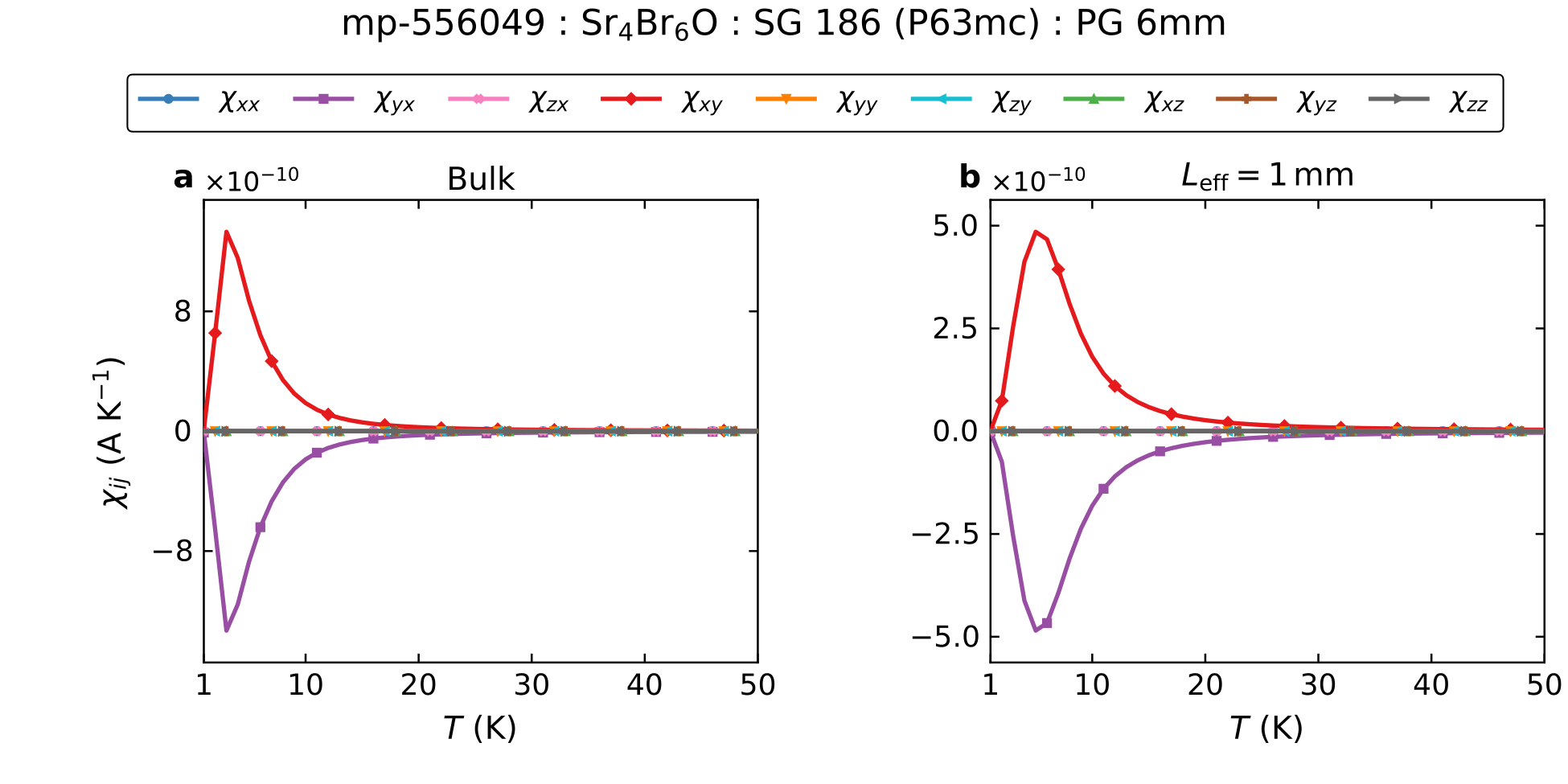}
  \caption{Temperature dependence of the phonon magnetic  susceptibility  of $\mathrm{Sr_{4}Br_{6}O}$ (\texttt{mp-556049}) in SG 186 (see Table~\ref{tab:ideal-transport}). The left and right panels show the nine signed components of $\chi_{ij}$ for bulk and $L_{\rm eff} = 1$\,mm, respectively. Colors and markers distinguish the tensor components.}
  \label{fig:ideal-chi-mp-556049}
  \end{figure}

\begin{figure}[!p]
  \centering
  \includegraphics[width=\linewidth]{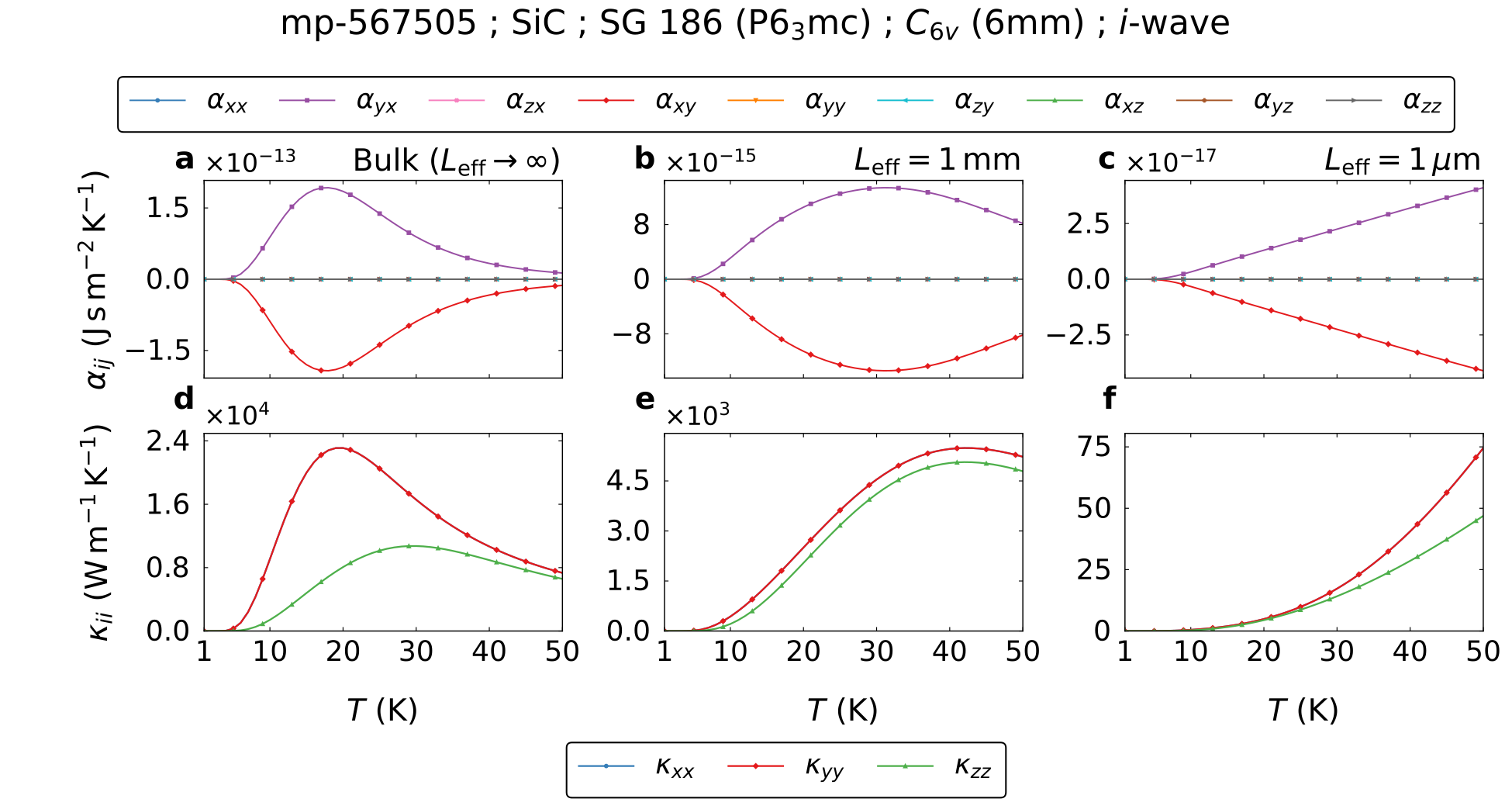}
  \caption{Temperature dependence of the phonon Edelstein susceptibility and lattice thermal conductivity of $\mathrm{SiC}$ (\texttt{mp-567505}) in SG 186 (see Table~\ref{tab:ideal-transport}). (a)--(c) Signed components of the phonon Edelstein tensor $\alpha_{ij}$ for bulk, $L_{\rm eff} = 1$\,mm, and $L_{\rm eff} = 1$\,$\mu$m, respectively. (d)--(f) Diagonal lattice thermal conductivity components $\kappa_{xx}$, $\kappa_{yy}$, and $\kappa_{zz}$ for the same sizes. Colors and markers distinguish the tensor components.}
  \label{fig:response-mp-567505}
  \end{figure}

\begin{figure}[!p]
  \centering
  \includegraphics[width=\linewidth]{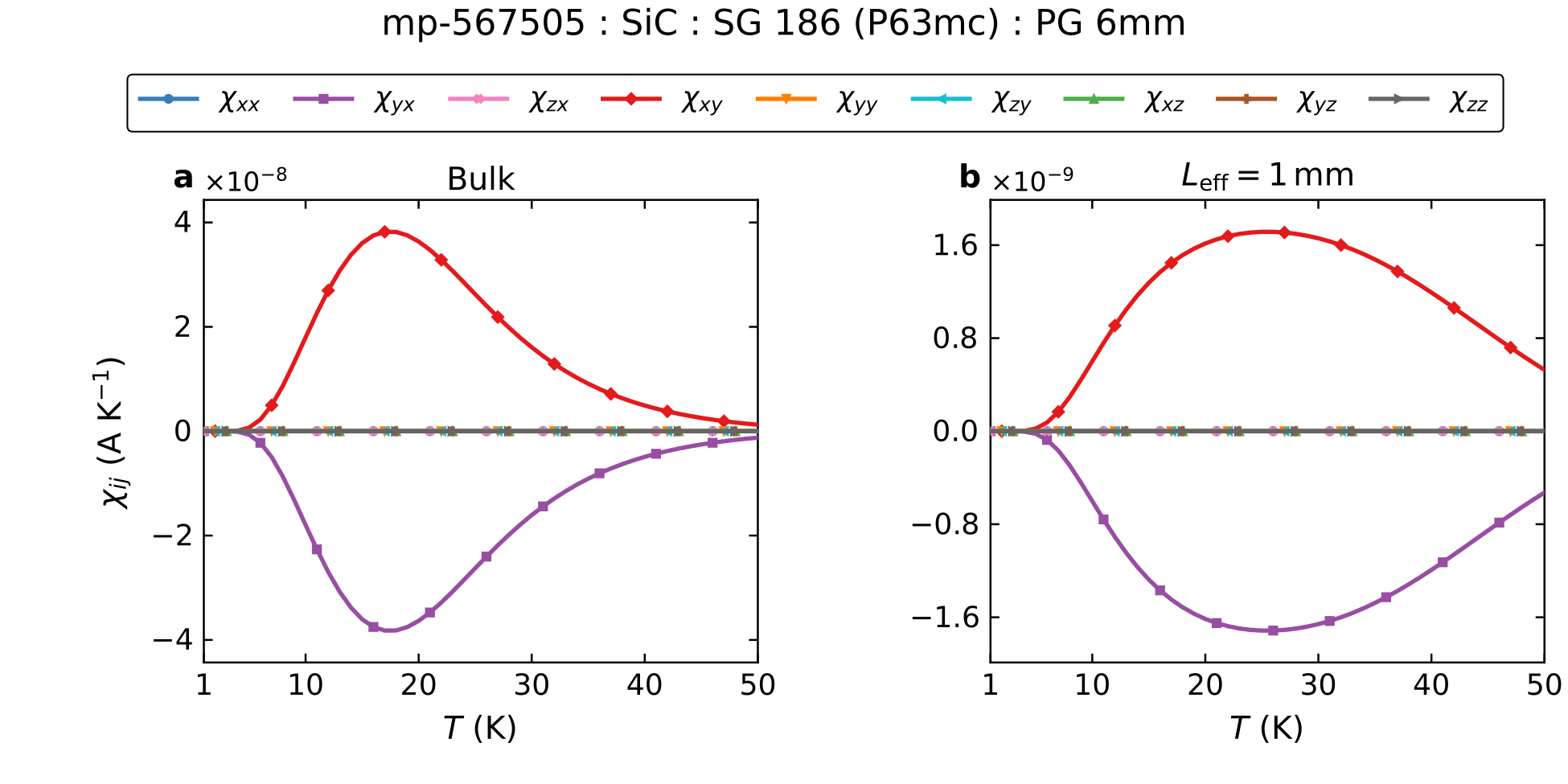}
  \caption{Temperature dependence of the phonon magnetic  susceptibility  of $\mathrm{SiC}$ (\texttt{mp-567505}) in SG 186 (see Table~\ref{tab:ideal-transport}). The left and right panels show the nine signed components of $\chi_{ij}$ for bulk and $L_{\rm eff} = 1$\,mm, respectively. Colors and markers distinguish the tensor components.}
  \label{fig:ideal-chi-mp-567505}
  \end{figure}

\begin{figure}[!p]
  \centering
  \includegraphics[width=\linewidth]{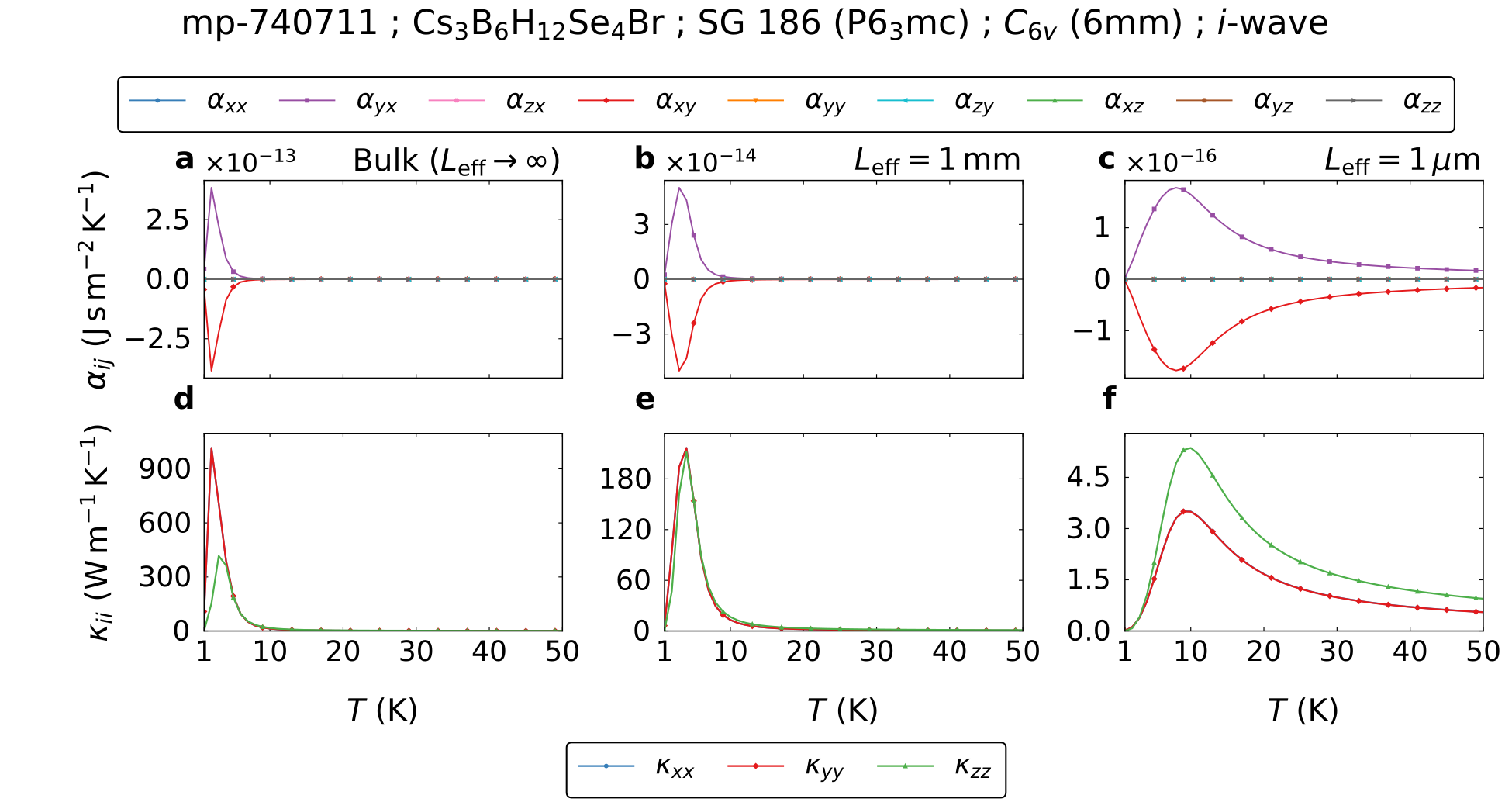}
  \caption{Temperature dependence of the phonon Edelstein susceptibility and lattice thermal conductivity of $\mathrm{Cs_{3}B_{6}H_{12}Se_{4}Br}$ (\texttt{mp-740711}) in SG 186 (see Table~\ref{tab:ideal-transport}). (a)--(c) Signed components of the phonon Edelstein tensor $\alpha_{ij}$ for bulk, $L_{\rm eff} = 1$\,mm, and $L_{\rm eff} = 1$\,$\mu$m, respectively. (d)--(f) Diagonal lattice thermal conductivity components $\kappa_{xx}$, $\kappa_{yy}$, and $\kappa_{zz}$ for the same sizes. Colors and markers distinguish the tensor components.}
  \label{fig:response-mp-740711}
  \end{figure}

\begin{figure}[!p]
  \centering
  \includegraphics[width=\linewidth]{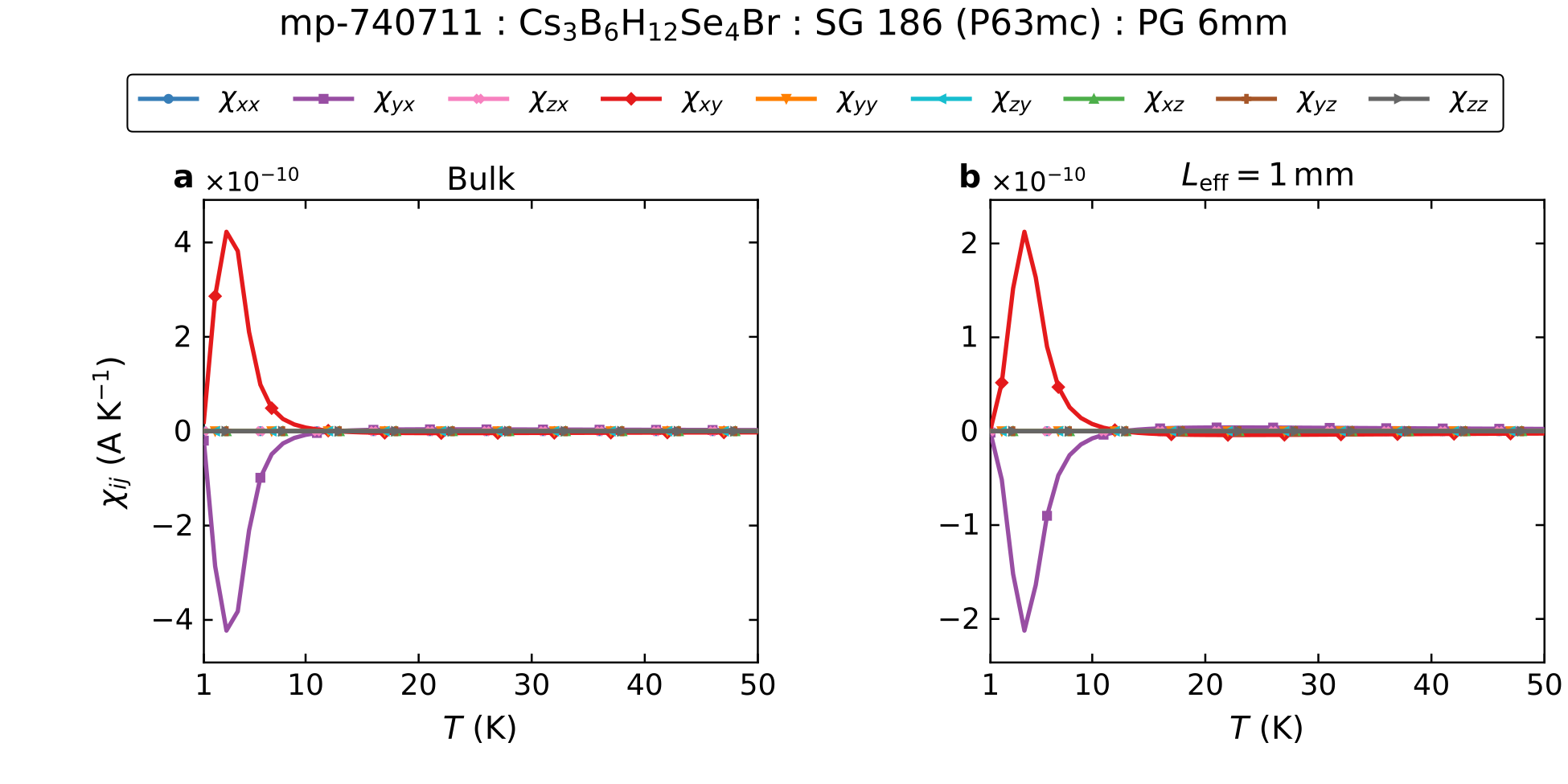}
  \caption{Temperature dependence of the phonon magnetic  susceptibility  of $\mathrm{Cs_{3}B_{6}H_{12}Se_{4}Br}$ (\texttt{mp-740711}) in SG 186 (see Table~\ref{tab:ideal-transport}). The left and right panels show the nine signed components of $\chi_{ij}$ for bulk and $L_{\rm eff} = 1$\,mm, respectively. Colors and markers distinguish the tensor components.}
  \label{fig:ideal-chi-mp-740711}
  \end{figure}

\begin{figure}[!p]
  \centering
  \includegraphics[width=\linewidth]{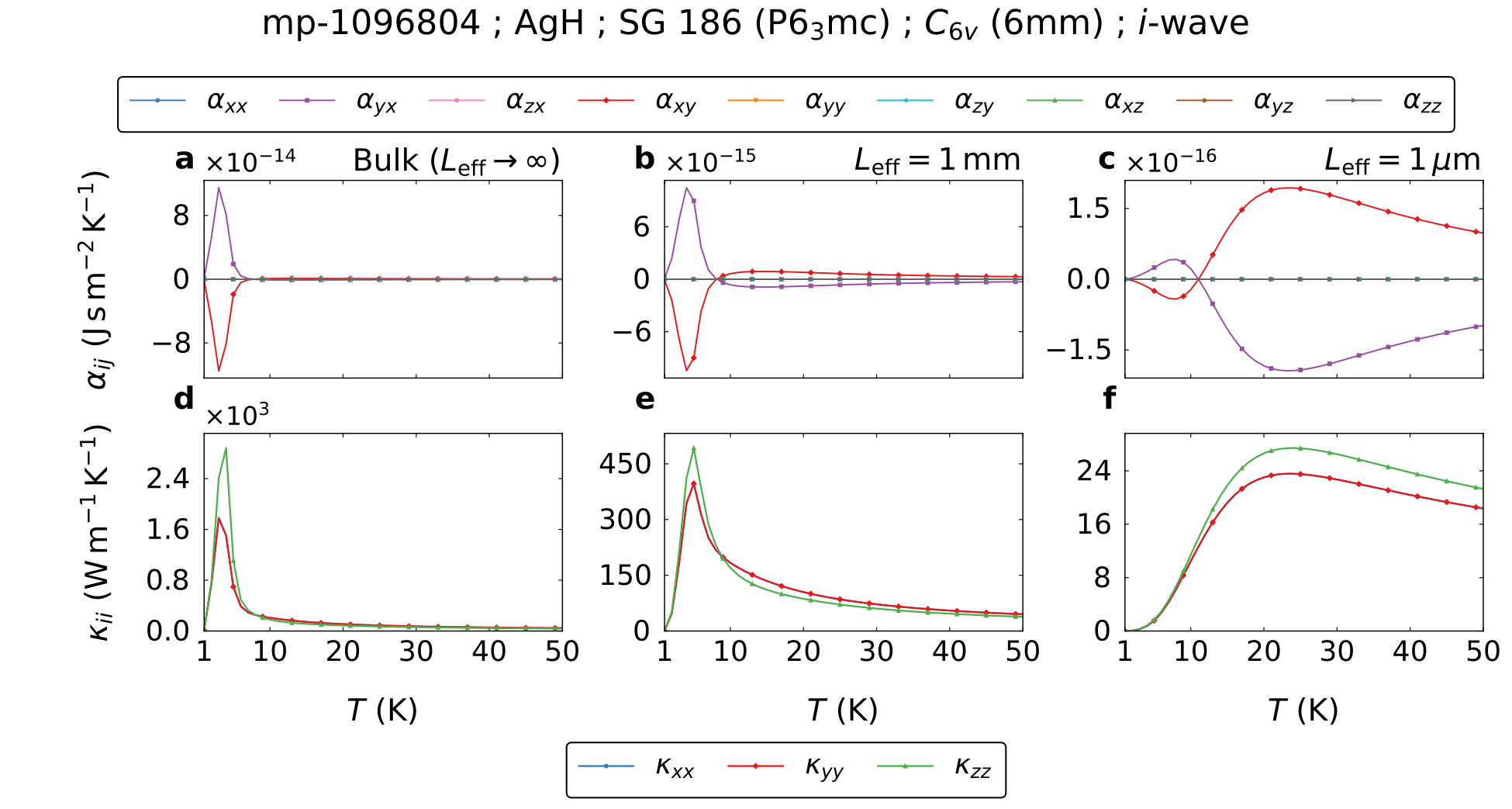}
  \caption{Temperature dependence of the phonon Edelstein susceptibility and lattice thermal conductivity of $\mathrm{AgH}$ (\texttt{mp-1096804}) in SG 186 (see Table~\ref{tab:ideal-transport}). (a)--(c) Signed components of the phonon Edelstein tensor $\alpha_{ij}$ for bulk, $L_{\rm eff} = 1$\,mm, and $L_{\rm eff} = 1$\,$\mu$m, respectively. (d)--(f) Diagonal lattice thermal conductivity components $\kappa_{xx}$, $\kappa_{yy}$, and $\kappa_{zz}$ for the same sizes. Colors and markers distinguish the tensor components.}
  \label{fig:response-mp-1096804}
  \end{figure}

\begin{figure}[!p]
  \centering
  \includegraphics[width=\linewidth]{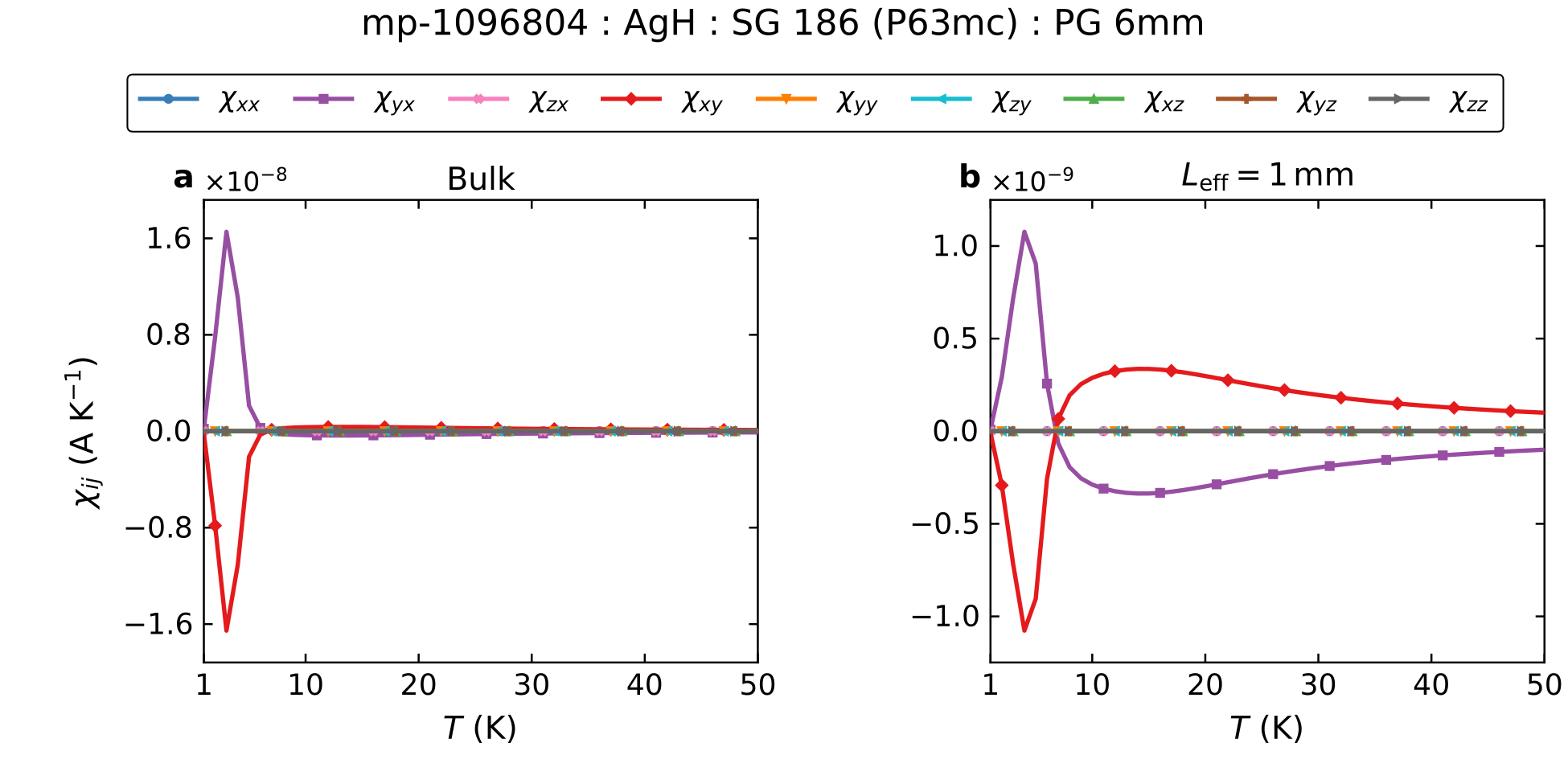}
  \caption{Temperature dependence of the phonon magnetic  susceptibility  of $\mathrm{AgH}$ (\texttt{mp-1096804}) in SG 186 (see Table~\ref{tab:ideal-transport}). The left and right panels show the nine signed components of $\chi_{ij}$ for bulk and $L_{\rm eff} = 1$\,mm, respectively. Colors and markers distinguish the tensor components.}
  \label{fig:ideal-chi-mp-1096804}
  \end{figure}

\begin{figure}[!p]
  \centering
  \includegraphics[width=\linewidth]{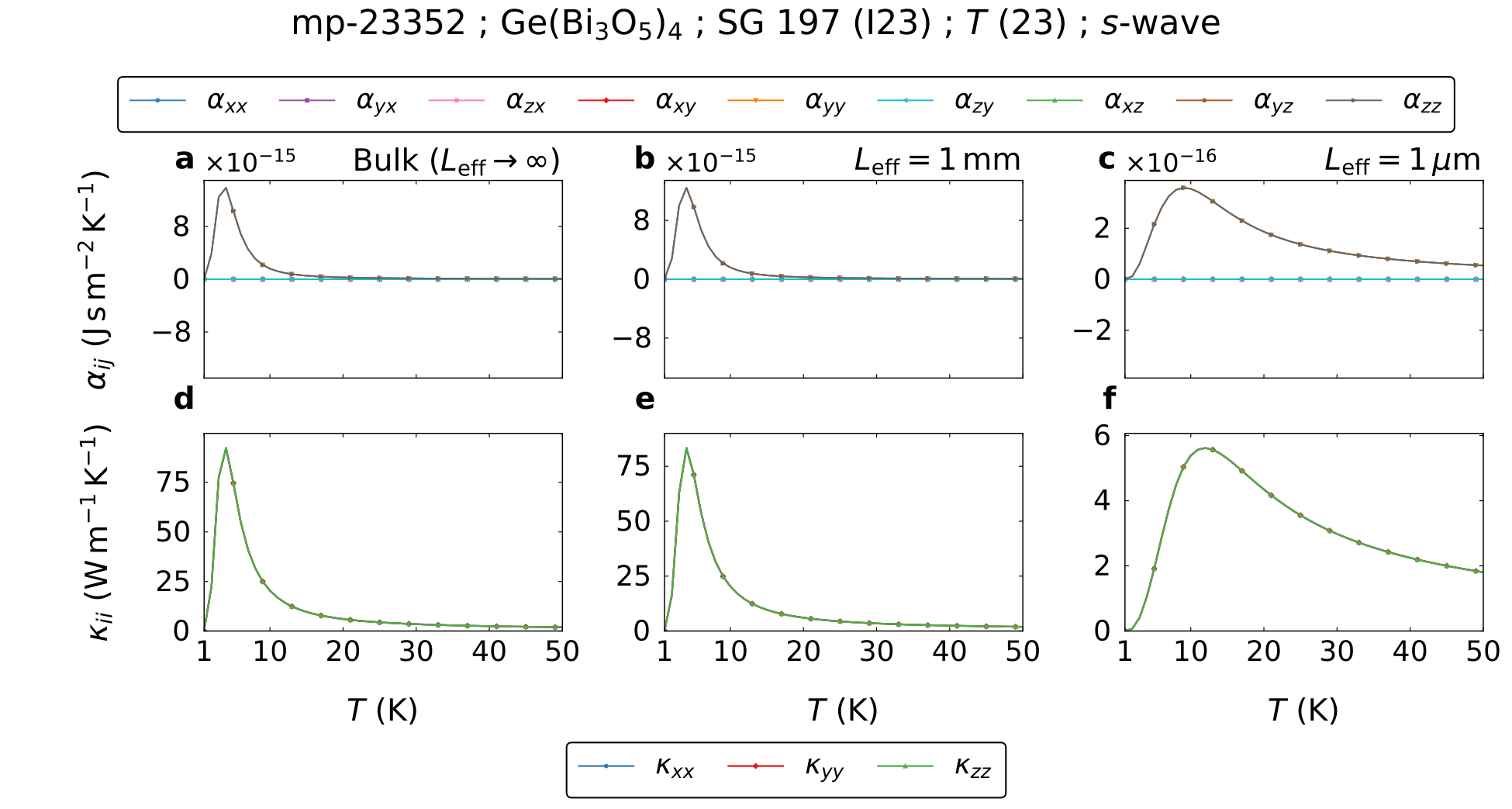}
  \caption{Temperature dependence of the phonon Edelstein susceptibility and lattice thermal conductivity of $\mathrm{Ge(Bi_{3}O_{5})_{4}}$ (\texttt{mp-23352}) in SG 197 (see Table~\ref{tab:ideal-transport}). (a)--(c) Signed components of the phonon Edelstein tensor $\alpha_{ij}$ for bulk, $L_{\rm eff} = 1$\,mm, and $L_{\rm eff} = 1$\,$\mu$m, respectively. (d)--(f) Diagonal lattice thermal conductivity components $\kappa_{xx}$, $\kappa_{yy}$, and $\kappa_{zz}$ for the same sizes. Colors and markers distinguish the tensor components.}
  \label{fig:response-mp-23352}
  \end{figure}

\begin{figure}[!p]
  \centering
  \includegraphics[width=\linewidth]{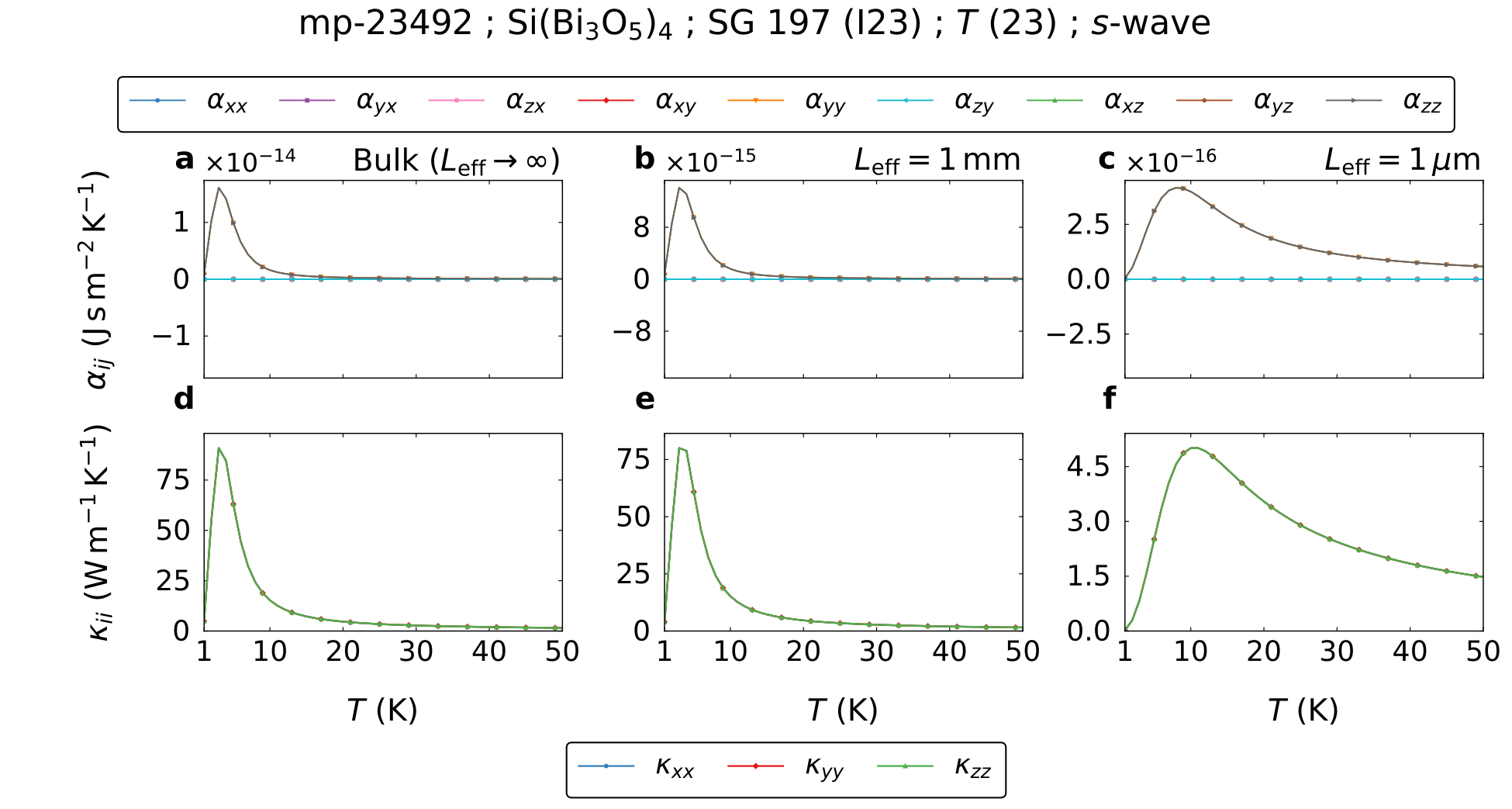}
  \caption{Temperature dependence of the phonon Edelstein susceptibility and lattice thermal conductivity of $\mathrm{Si(Bi_{3}O_{5})_{4}}$ (\texttt{mp-23492}) in SG 197 (see Table~\ref{tab:ideal-transport}). (a)--(c) Signed components of the phonon Edelstein tensor $\alpha_{ij}$ for bulk, $L_{\rm eff} = 1$\,mm, and $L_{\rm eff} = 1$\,$\mu$m, respectively. (d)--(f) Diagonal lattice thermal conductivity components $\kappa_{xx}$, $\kappa_{yy}$, and $\kappa_{zz}$ for the same sizes. Colors and markers distinguish the tensor components.}
  \label{fig:response-mp-23492}
  \end{figure}

\begin{figure}[!p]
  \centering
  \includegraphics[width=\linewidth]{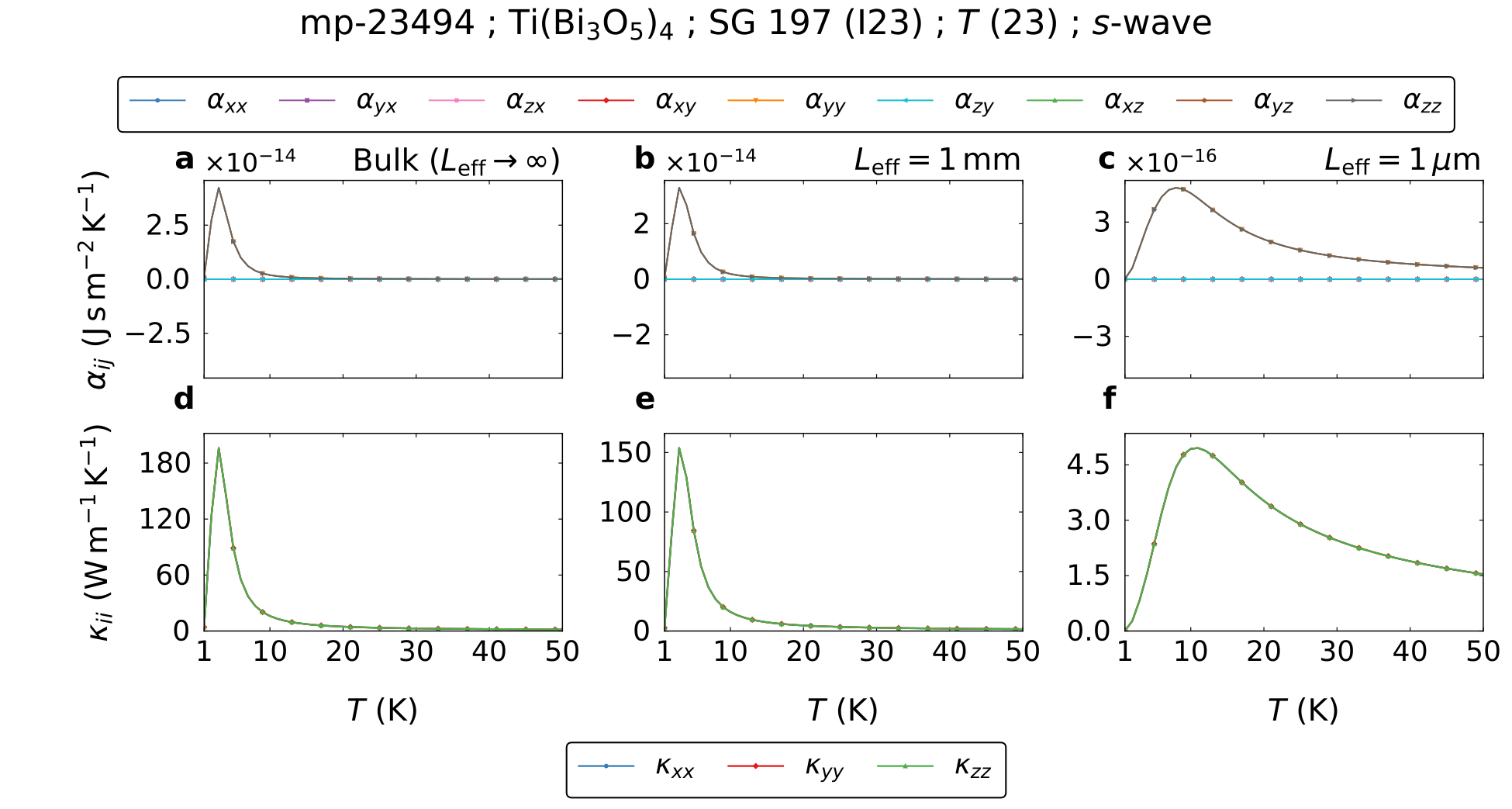}
  \caption{Temperature dependence of the phonon Edelstein susceptibility and lattice thermal conductivity of $\mathrm{Ti(Bi_{3}O_{5})_{4}}$ (\texttt{mp-23494}) in SG 197 (see Table~\ref{tab:ideal-transport}). (a)--(c) Signed components of the phonon Edelstein tensor $\alpha_{ij}$ for bulk, $L_{\rm eff} = 1$\,mm, and $L_{\rm eff} = 1$\,$\mu$m, respectively. (d)--(f) Diagonal lattice thermal conductivity components $\kappa_{xx}$, $\kappa_{yy}$, and $\kappa_{zz}$ for the same sizes. Colors and markers distinguish the tensor components.}
  \label{fig:response-mp-23494}
  \end{figure}

\begin{figure}[!p]
  \centering
  \includegraphics[width=\linewidth]{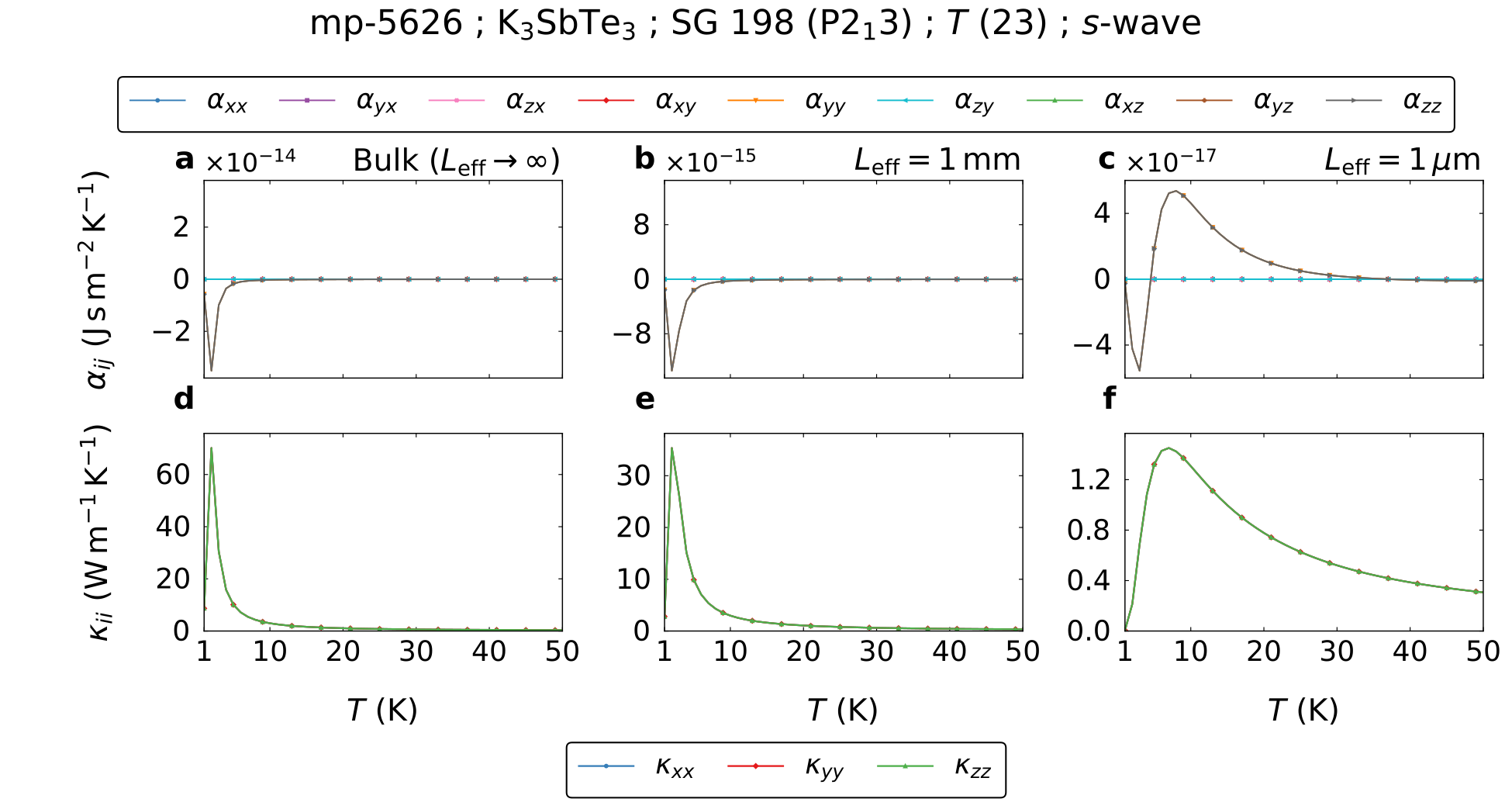}
  \caption{Temperature dependence of the phonon Edelstein susceptibility and lattice thermal conductivity of $\mathrm{K_{3}SbTe_{3}}$ (\texttt{mp-5626}) in SG 198 (see Table~\ref{tab:ideal-transport}). (a)--(c) Signed components of the phonon Edelstein tensor $\alpha_{ij}$ for bulk, $L_{\rm eff} = 1$\,mm, and $L_{\rm eff} = 1$\,$\mu$m, respectively. (d)--(f) Diagonal lattice thermal conductivity components $\kappa_{xx}$, $\kappa_{yy}$, and $\kappa_{zz}$ for the same sizes. Colors and markers distinguish the tensor components.}
  \label{fig:response-mp-5626}
  \end{figure}

\begin{figure}[!p]
  \centering
  \includegraphics[width=\linewidth]{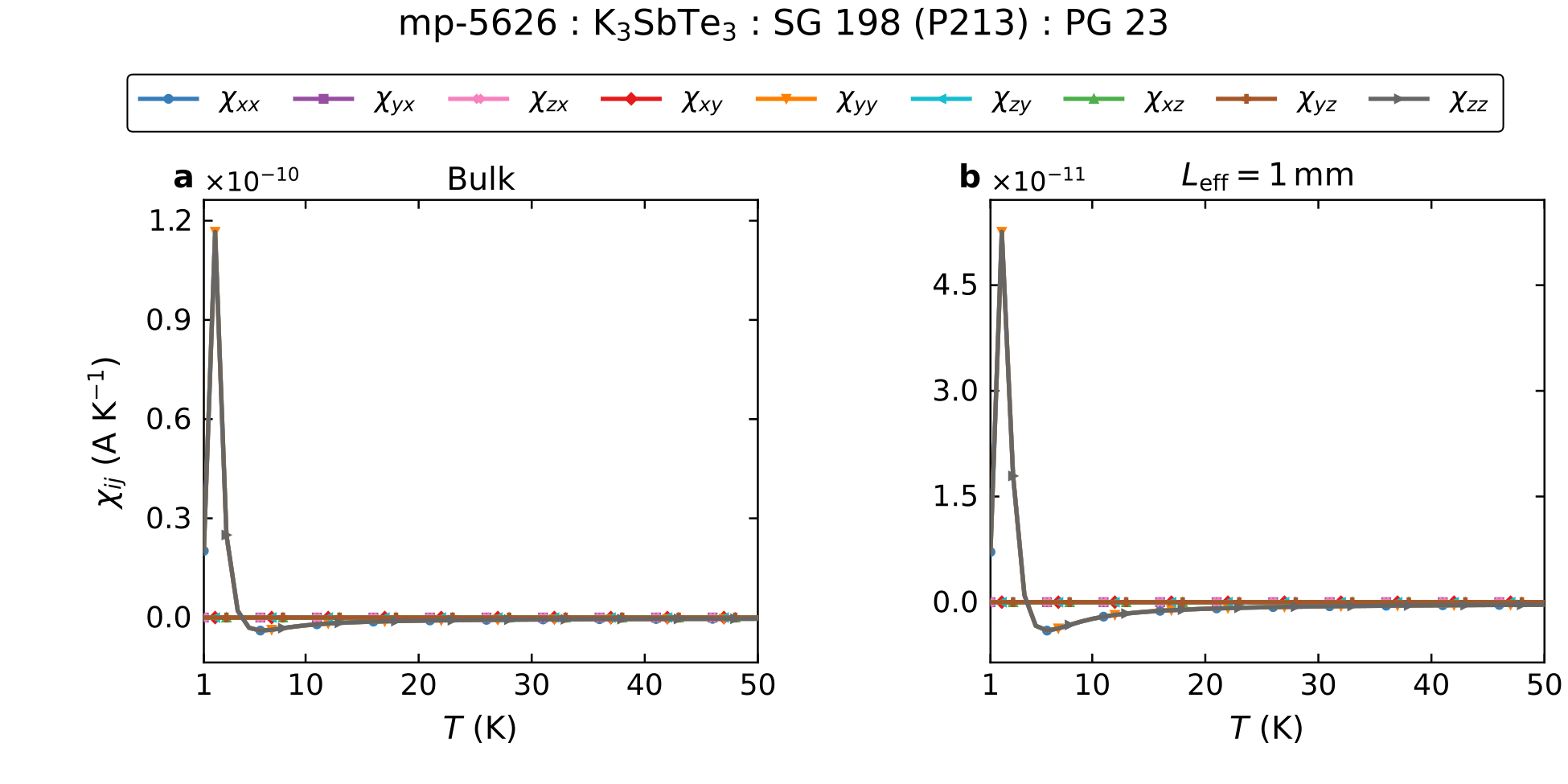}
  \caption{Temperature dependence of the phonon magnetic  susceptibility  of $\mathrm{K_{3}SbTe_{3}}$ (\texttt{mp-5626}) in SG 198 (see Table~\ref{tab:ideal-transport}). The left and right panels show the nine signed components of $\chi_{ij}$ for bulk and $L_{\rm eff} = 1$\,mm, respectively. Colors and markers distinguish the tensor components.}
  \label{fig:ideal-chi-mp-5626}
  \end{figure}

\begin{figure}[!p]
  \centering
  \includegraphics[width=\linewidth]{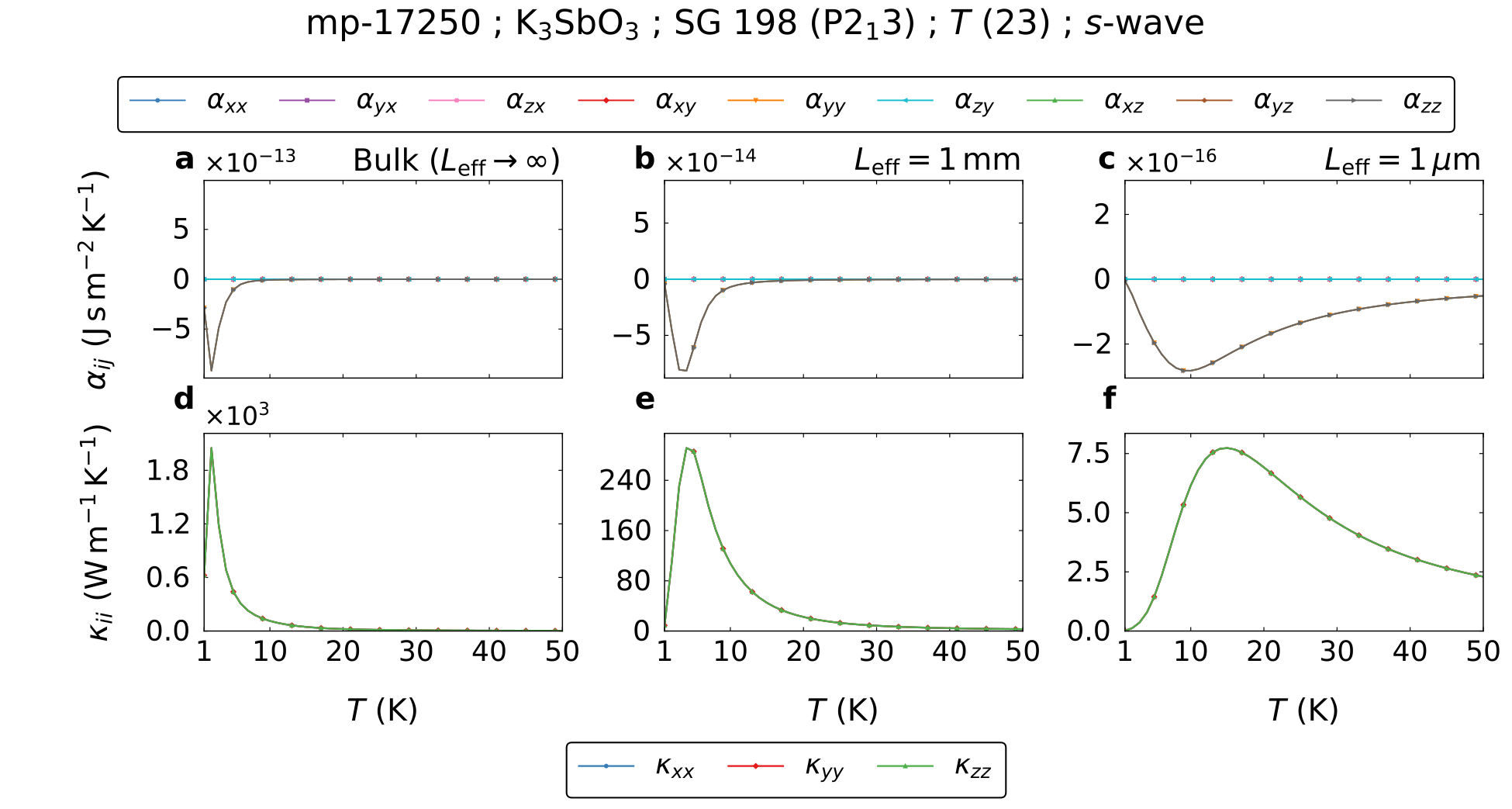}
  \caption{Temperature dependence of the phonon Edelstein susceptibility and lattice thermal conductivity of $\mathrm{K_{3}SbO_{3}}$ (\texttt{mp-17250}) in SG 198 (see Table~\ref{tab:ideal-transport}). (a)--(c) Signed components of the phonon Edelstein tensor $\alpha_{ij}$ for bulk, $L_{\rm eff} = 1$\,mm, and $L_{\rm eff} = 1$\,$\mu$m, respectively. (d)--(f) Diagonal lattice thermal conductivity components $\kappa_{xx}$, $\kappa_{yy}$, and $\kappa_{zz}$ for the same sizes. Colors and markers distinguish the tensor components.}
  \label{fig:response-mp-17250}
  \end{figure}

\begin{figure}[!p]
  \centering
  \includegraphics[width=\linewidth]{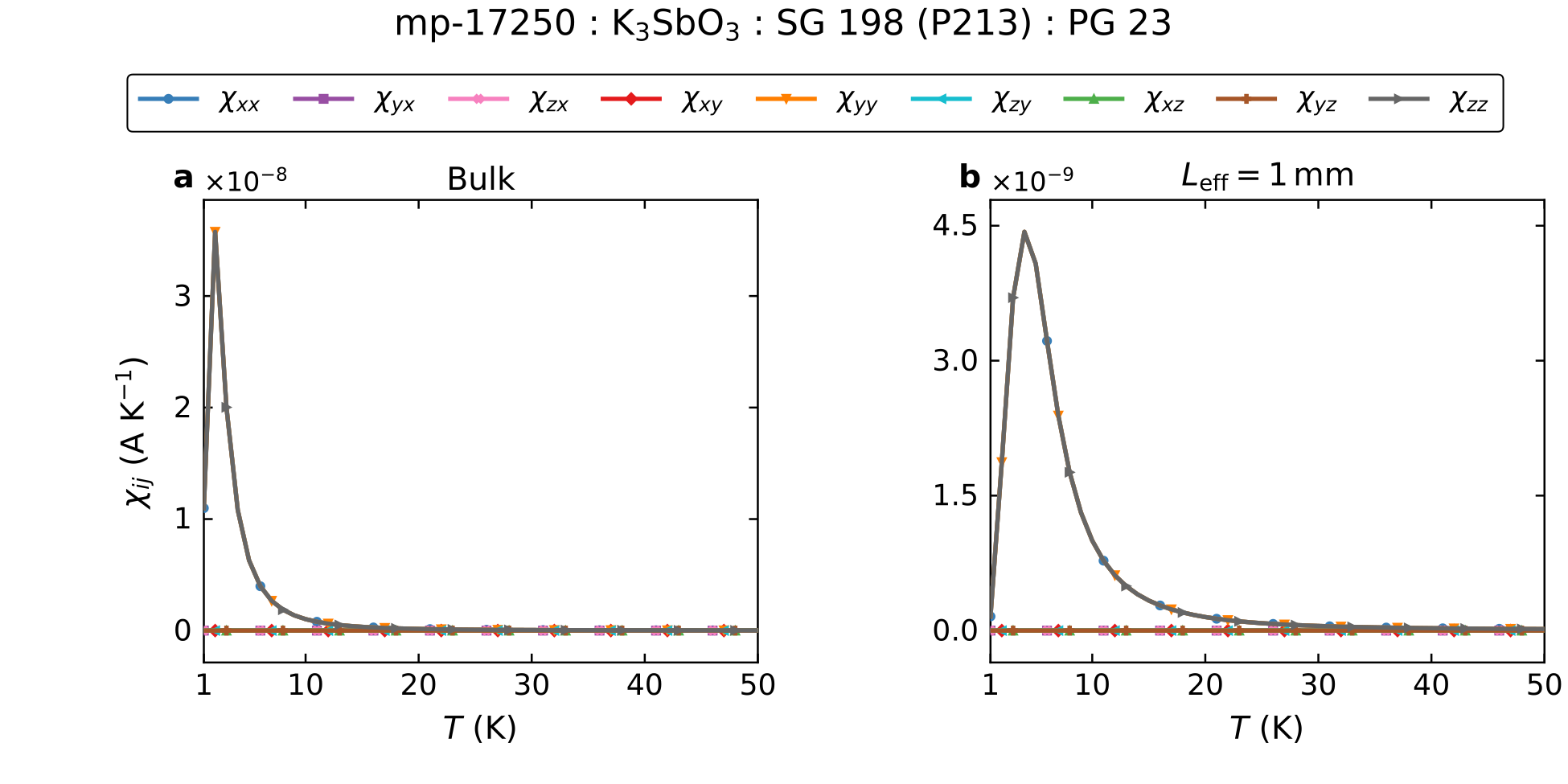}
  \caption{Temperature dependence of the phonon magnetic  susceptibility  of $\mathrm{K_{3}SbO_{3}}$ (\texttt{mp-17250}) in SG 198 (see Table~\ref{tab:ideal-transport}). The left and right panels show the nine signed components of $\chi_{ij}$ for bulk and $L_{\rm eff} = 1$\,mm, respectively. Colors and markers distinguish the tensor components.}
  \label{fig:ideal-chi-mp-17250}
  \end{figure}

\begin{figure}[!p]
  \centering
  \includegraphics[width=\linewidth]{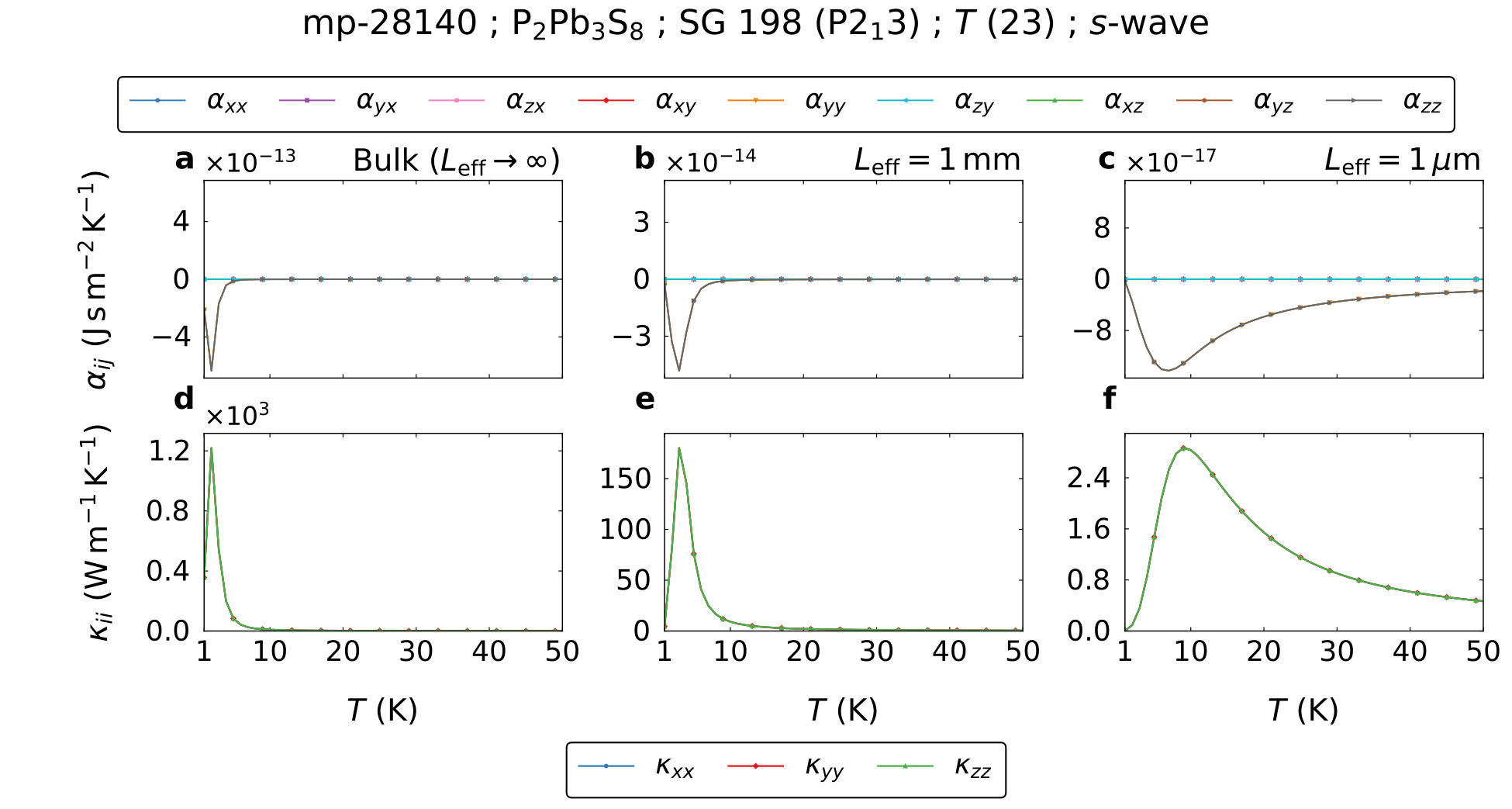}
  \caption{Temperature dependence of the phonon Edelstein susceptibility and lattice thermal conductivity of $\mathrm{P_{2}Pb_{3}S_{8}}$ (\texttt{mp-28140}) in SG 198 (see Table~\ref{tab:ideal-transport}). (a)--(c) Signed components of the phonon Edelstein tensor $\alpha_{ij}$ for bulk, $L_{\rm eff} = 1$\,mm, and $L_{\rm eff} = 1$\,$\mu$m, respectively. (d)--(f) Diagonal lattice thermal conductivity components $\kappa_{xx}$, $\kappa_{yy}$, and $\kappa_{zz}$ for the same sizes. Colors and markers distinguish the tensor components.}
  \label{fig:response-mp-28140}
  \end{figure}

\begin{figure}[!p]
  \centering
  \includegraphics[width=\linewidth]{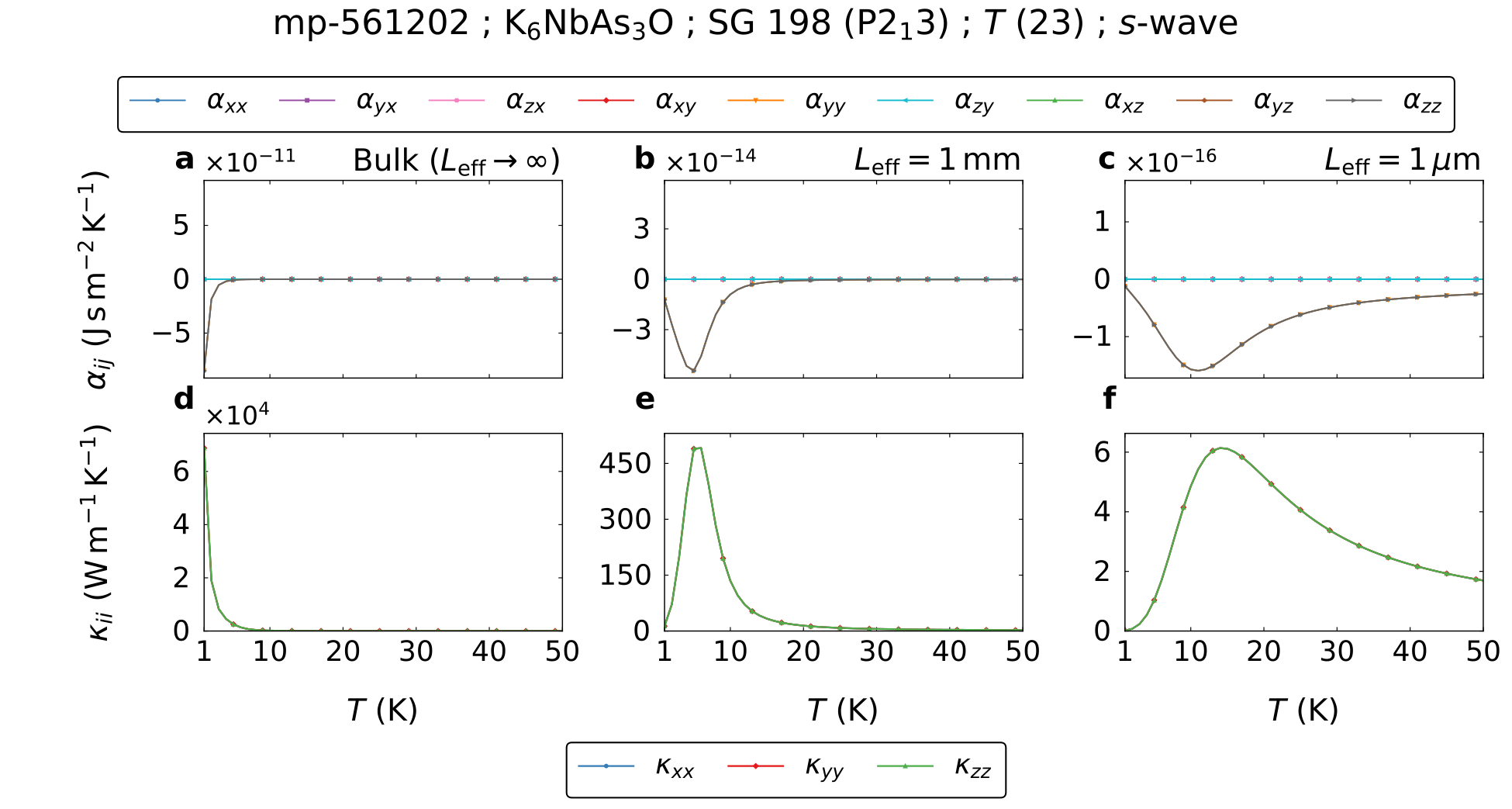}
  \caption{Temperature dependence of the phonon Edelstein susceptibility and lattice thermal conductivity of $\mathrm{K_{6}NbAs_{3}O}$ (\texttt{mp-561202}) in SG 198 (see Table~\ref{tab:ideal-transport}). (a)--(c) Signed components of the phonon Edelstein tensor $\alpha_{ij}$ for bulk, $L_{\rm eff} = 1$\,mm, and $L_{\rm eff} = 1$\,$\mu$m, respectively. (d)--(f) Diagonal lattice thermal conductivity components $\kappa_{xx}$, $\kappa_{yy}$, and $\kappa_{zz}$ for the same sizes. Colors and markers distinguish the tensor components.}
  \label{fig:response-mp-561202}
  \end{figure}

\begin{figure}[!p]
  \centering
  \includegraphics[width=\linewidth]{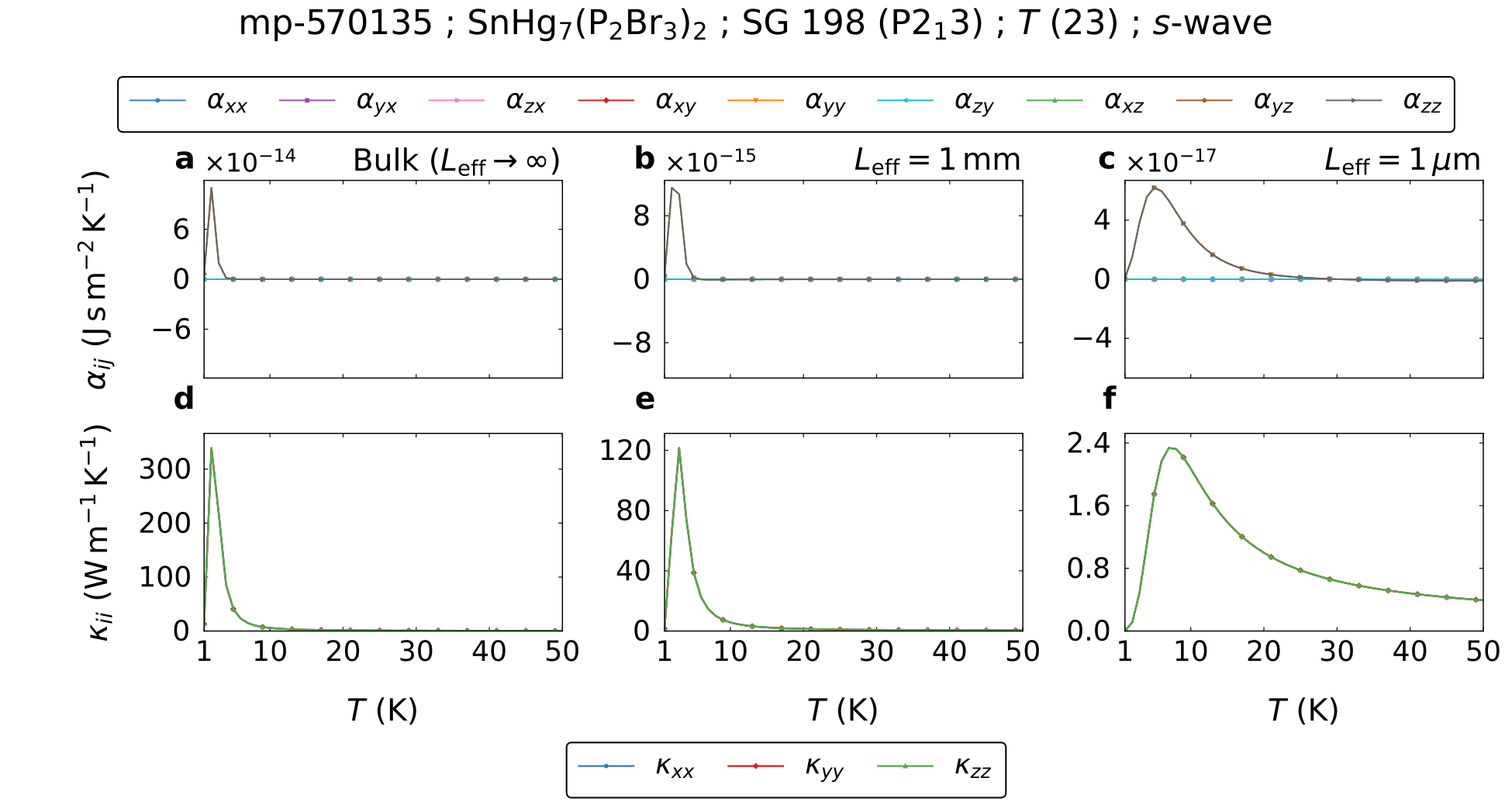}
  \caption{Temperature dependence of the phonon Edelstein susceptibility and lattice thermal conductivity of $\mathrm{SnHg_{7}(P_{2}Br_{3})_{2}}$ (\texttt{mp-570135}) in SG 198 (see Table~\ref{tab:ideal-transport}). (a)--(c) Signed components of the phonon Edelstein tensor $\alpha_{ij}$ for bulk, $L_{\rm eff} = 1$\,mm, and $L_{\rm eff} = 1$\,$\mu$m, respectively. (d)--(f) Diagonal lattice thermal conductivity components $\kappa_{xx}$, $\kappa_{yy}$, and $\kappa_{zz}$ for the same sizes. Colors and markers distinguish the tensor components.}
  \label{fig:response-mp-570135}
  \end{figure}

\begin{figure}[!p]
  \centering
  \includegraphics[width=\linewidth]{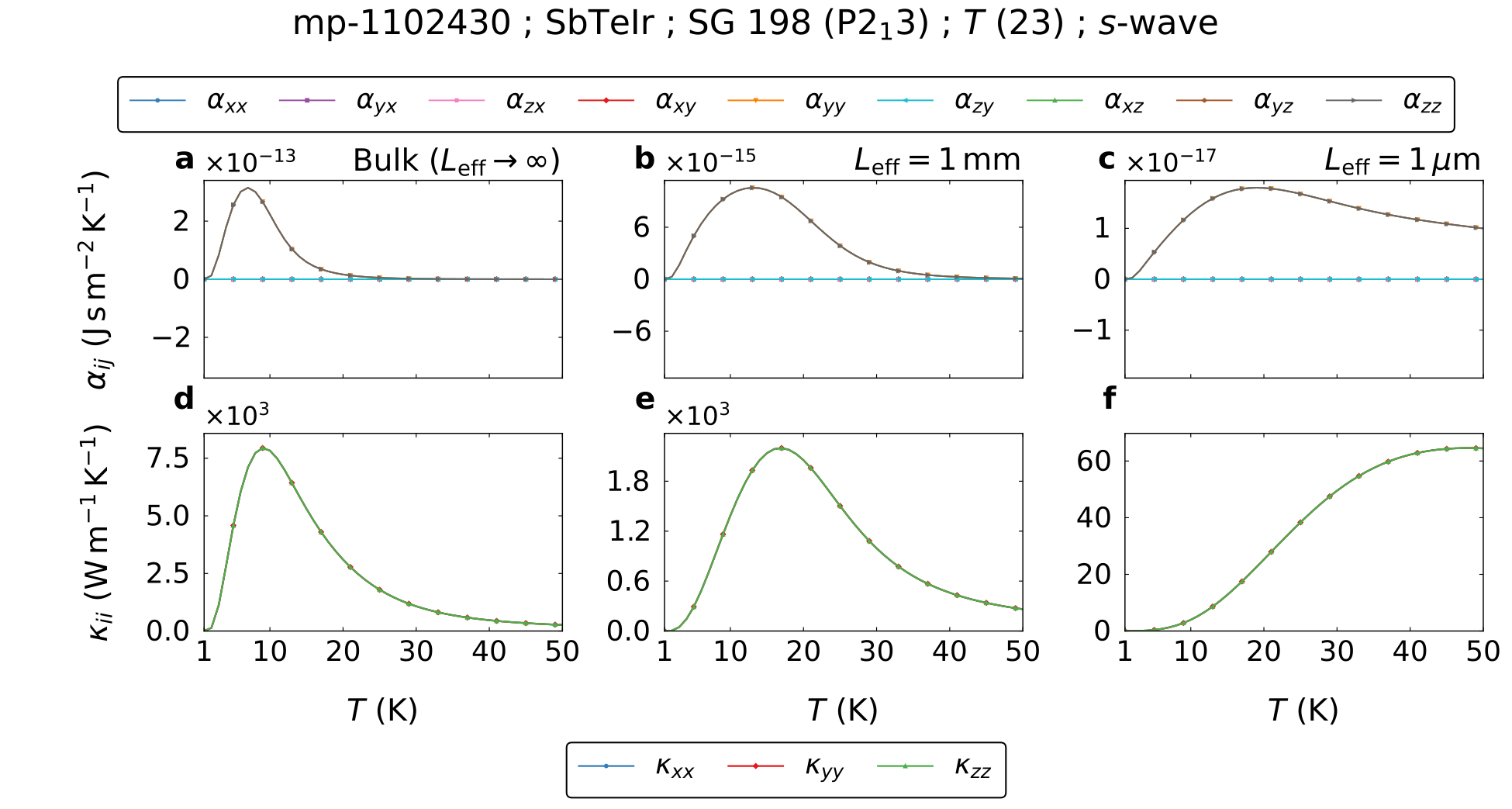}
  \caption{Temperature dependence of the phonon Edelstein susceptibility and lattice thermal conductivity of $\mathrm{SbTeIr}$ (\texttt{mp-1102430}) in SG 198 (see Table~\ref{tab:ideal-transport}). (a)--(c) Signed components of the phonon Edelstein tensor $\alpha_{ij}$ for bulk, $L_{\rm eff} = 1$\,mm, and $L_{\rm eff} = 1$\,$\mu$m, respectively. (d)--(f) Diagonal lattice thermal conductivity components $\kappa_{xx}$, $\kappa_{yy}$, and $\kappa_{zz}$ for the same sizes. Colors and markers distinguish the tensor components.}
  \label{fig:response-mp-1102430}
  \end{figure}

\begin{figure}[!p]
  \centering
  \includegraphics[width=\linewidth]{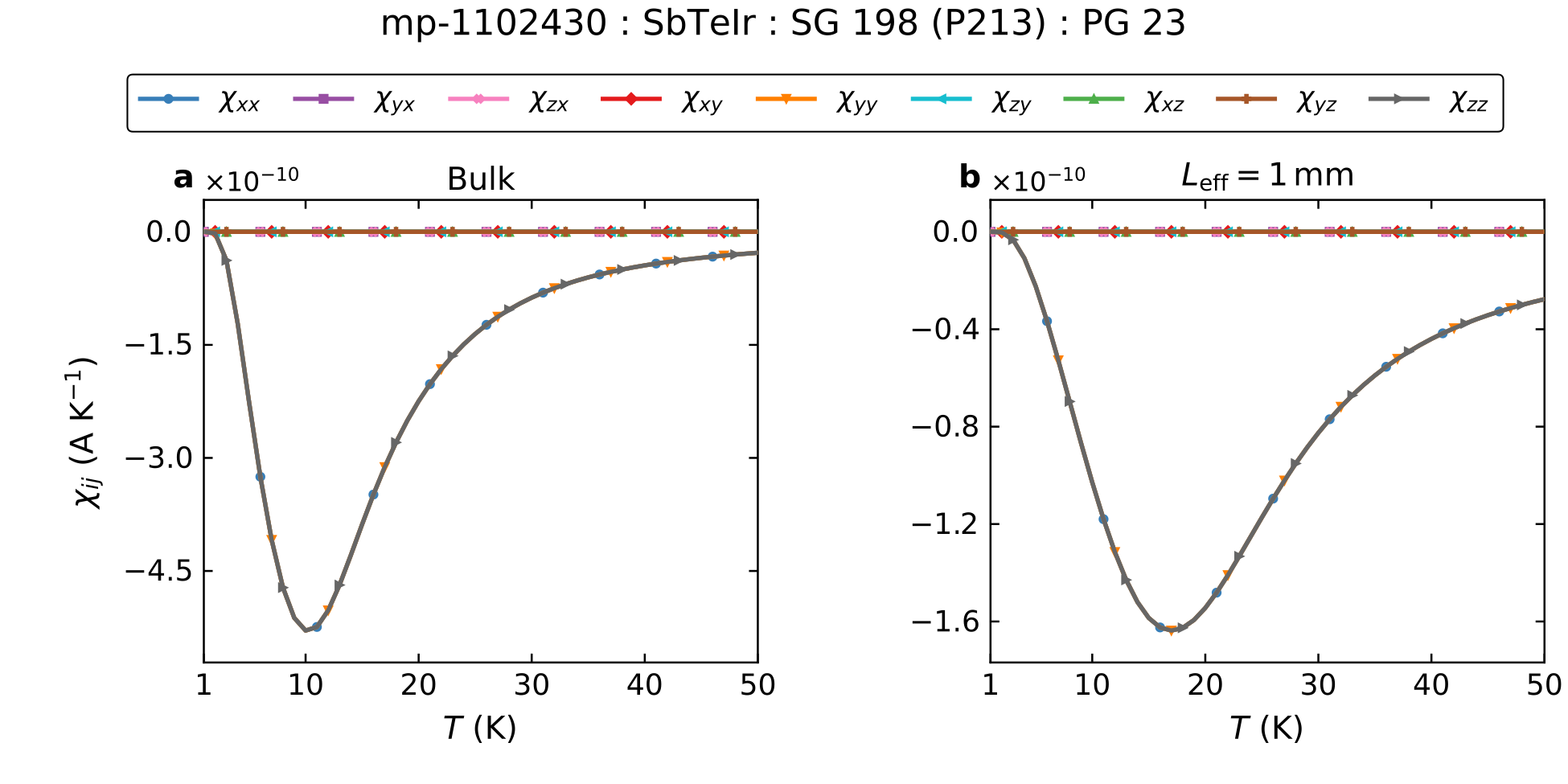}
  \caption{Temperature dependence of the phonon magnetic  susceptibility  of $\mathrm{SbTeIr}$ (\texttt{mp-1102430}) in SG 198 (see Table~\ref{tab:ideal-transport}). The left and right panels show the nine signed components of $\chi_{ij}$ for bulk and $L_{\rm eff} = 1$\,mm, respectively. Colors and markers distinguish the tensor components.}
  \label{fig:ideal-chi-mp-1102430}
  \end{figure}

\begin{figure}[!p]
  \centering
  \includegraphics[width=\linewidth]{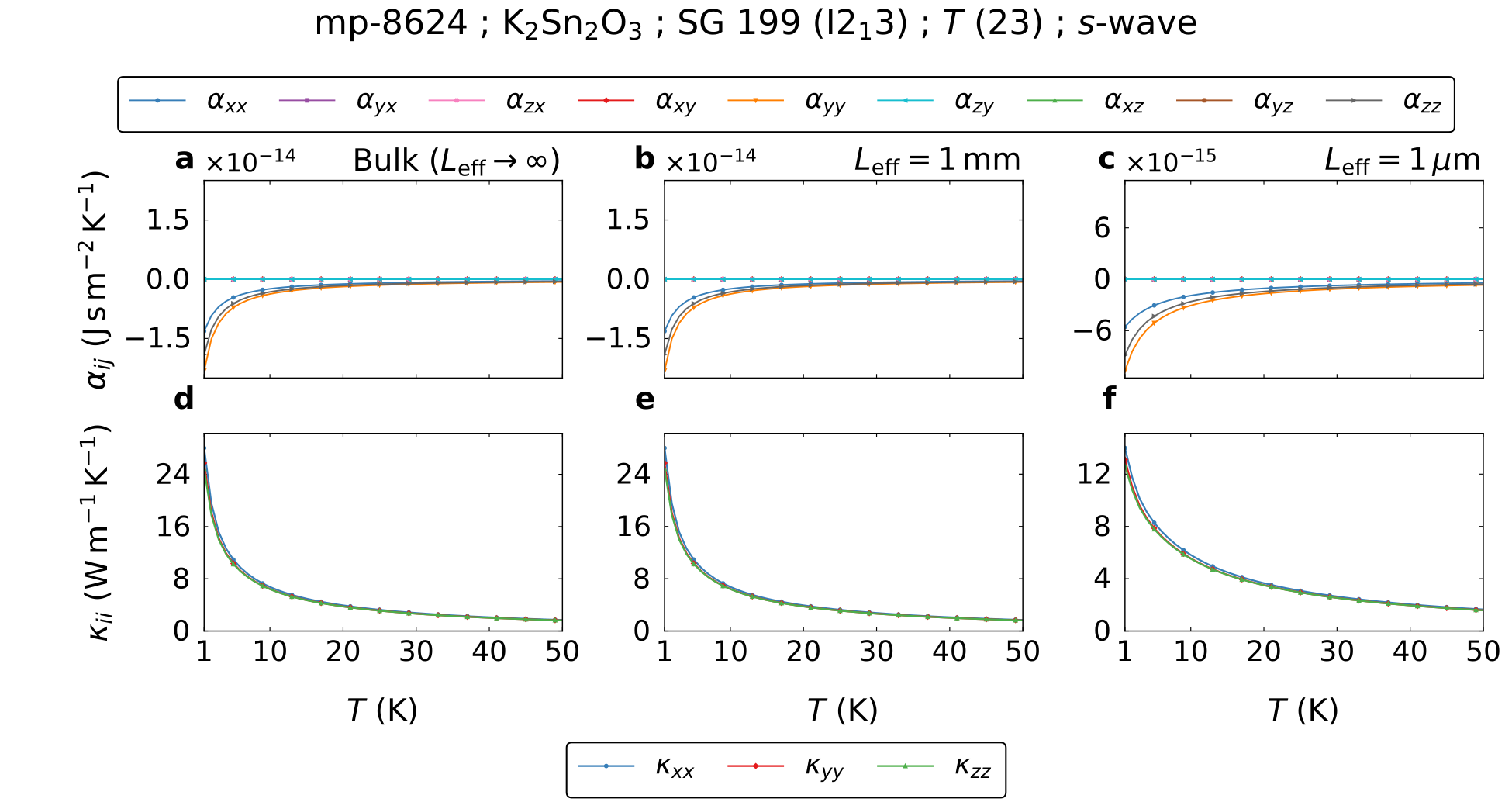}
  \caption{Temperature dependence of the phonon Edelstein susceptibility and lattice thermal conductivity of $\mathrm{K_{2}Sn_{2}O_{3}}$ (\texttt{mp-8624}) in SG 199 (see Table~\ref{tab:ideal-transport}). (a)--(c) Signed components of the phonon Edelstein tensor $\alpha_{ij}$ for bulk, $L_{\rm eff} = 1$\,mm, and $L_{\rm eff} = 1$\,$\mu$m, respectively. (d)--(f) Diagonal lattice thermal conductivity components $\kappa_{xx}$, $\kappa_{yy}$, and $\kappa_{zz}$ for the same sizes. Colors and markers distinguish the tensor components.}
  \label{fig:response-mp-8624}
  \end{figure}

\begin{figure}[!p]
  \centering
  \includegraphics[width=\linewidth]{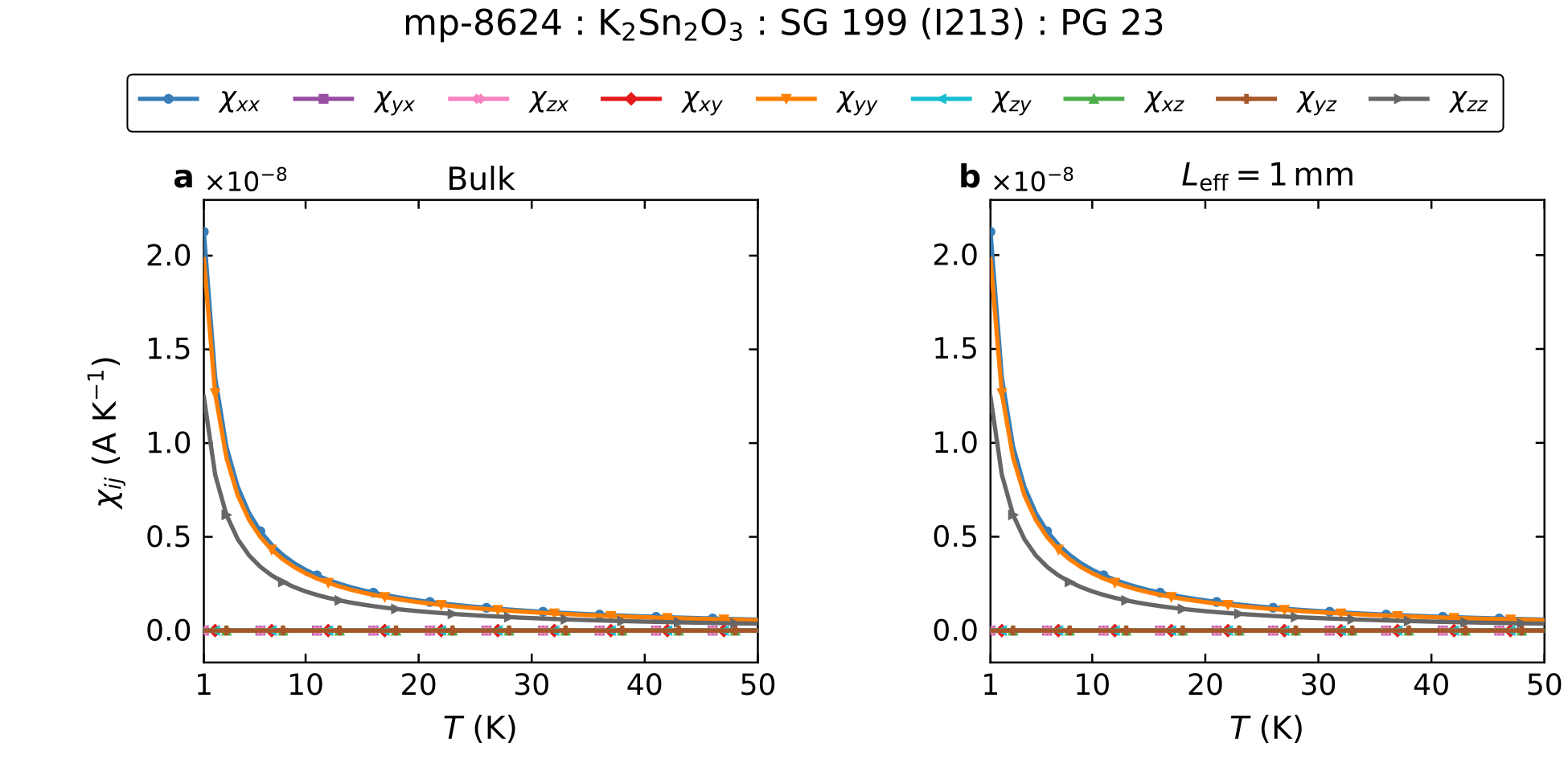}
  \caption{Temperature dependence of the phonon magnetic  susceptibility  of $\mathrm{K_{2}Sn_{2}O_{3}}$ (\texttt{mp-8624}) in SG 199 (see Table~\ref{tab:ideal-transport}). The left and right panels show the nine signed components of $\chi_{ij}$ for bulk and $L_{\rm eff} = 1$\,mm, respectively. Colors and markers distinguish the tensor components.}
  \label{fig:ideal-chi-mp-8624}
  \end{figure}

\begin{figure}[!p]
  \centering
  \includegraphics[width=\linewidth]{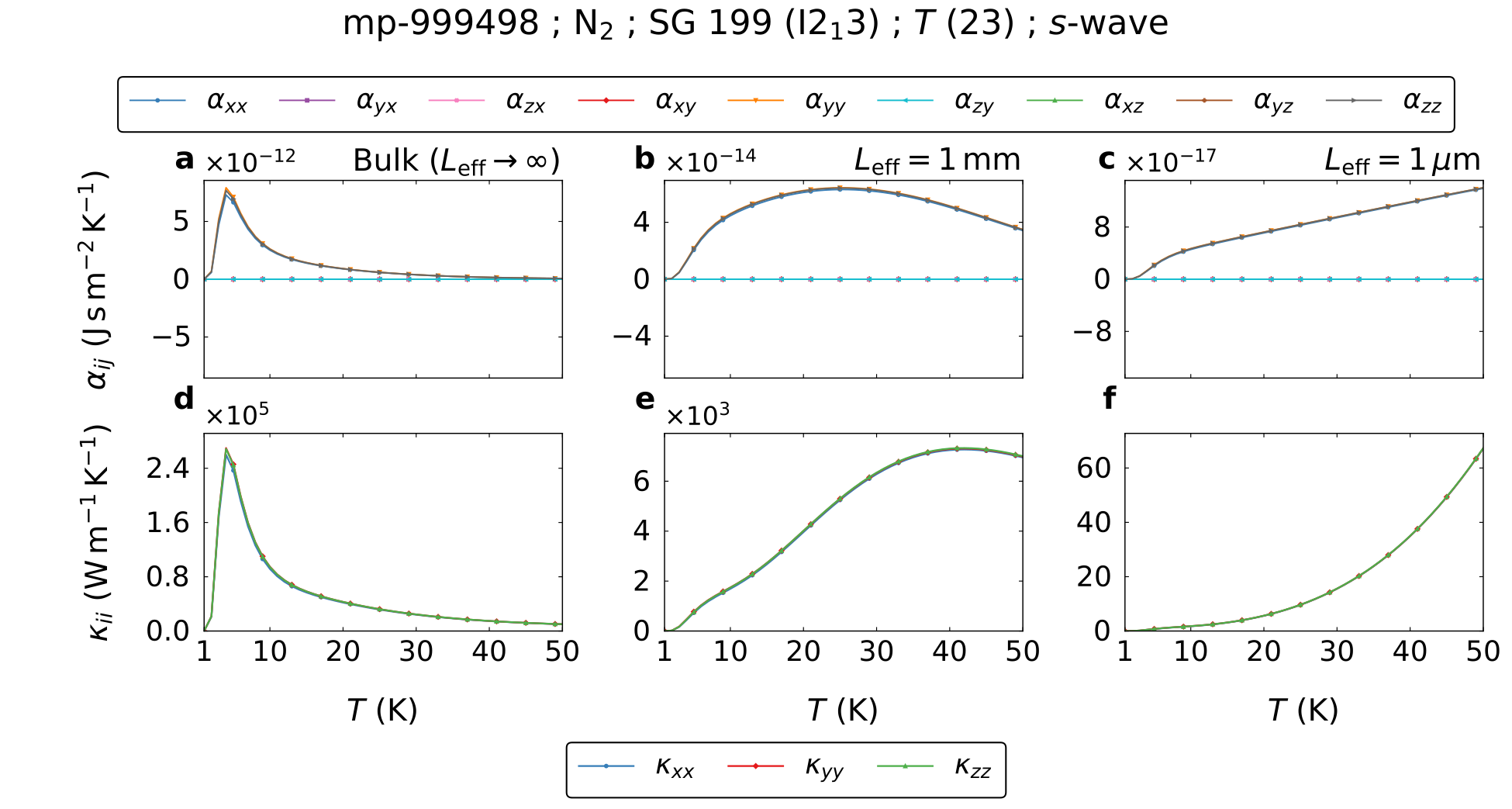}
  \caption{Temperature dependence of the phonon Edelstein susceptibility and lattice thermal conductivity of $\mathrm{N_{2}}$ (\texttt{mp-999498}) in SG 199 (see Table~\ref{tab:ideal-transport}). (a)--(c) Signed components of the phonon Edelstein tensor $\alpha_{ij}$ for bulk, $L_{\rm eff} = 1$\,mm, and $L_{\rm eff} = 1$\,$\mu$m, respectively. (d)--(f) Diagonal lattice thermal conductivity components $\kappa_{xx}$, $\kappa_{yy}$, and $\kappa_{zz}$ for the same sizes. Colors and markers distinguish the tensor components.}
  \label{fig:response-mp-999498}
  \end{figure}

\begin{figure}[!p]
  \centering
  \includegraphics[width=\linewidth]{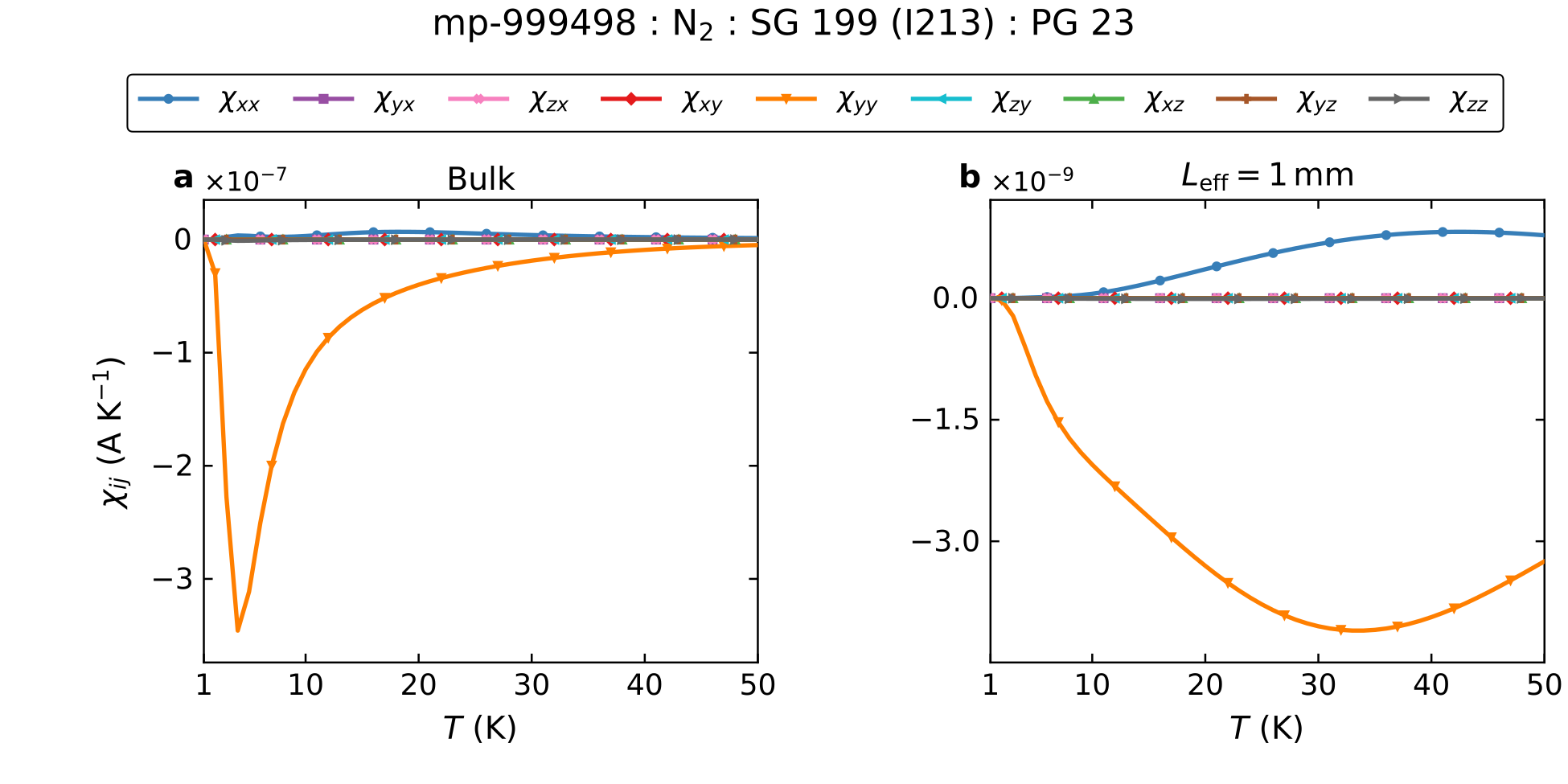}
  \caption{Temperature dependence of the phonon magnetic  susceptibility  of $\mathrm{N_{2}}$ (\texttt{mp-999498}) in SG 199 (see Table~\ref{tab:ideal-transport}). The left and right panels show the nine signed components of $\chi_{ij}$ for bulk and $L_{\rm eff} = 1$\,mm, respectively. Colors and markers distinguish the tensor components.}
  \label{fig:ideal-chi-mp-999498}
  \end{figure}

\begin{figure}[!p]
  \centering
  \includegraphics[width=\linewidth]{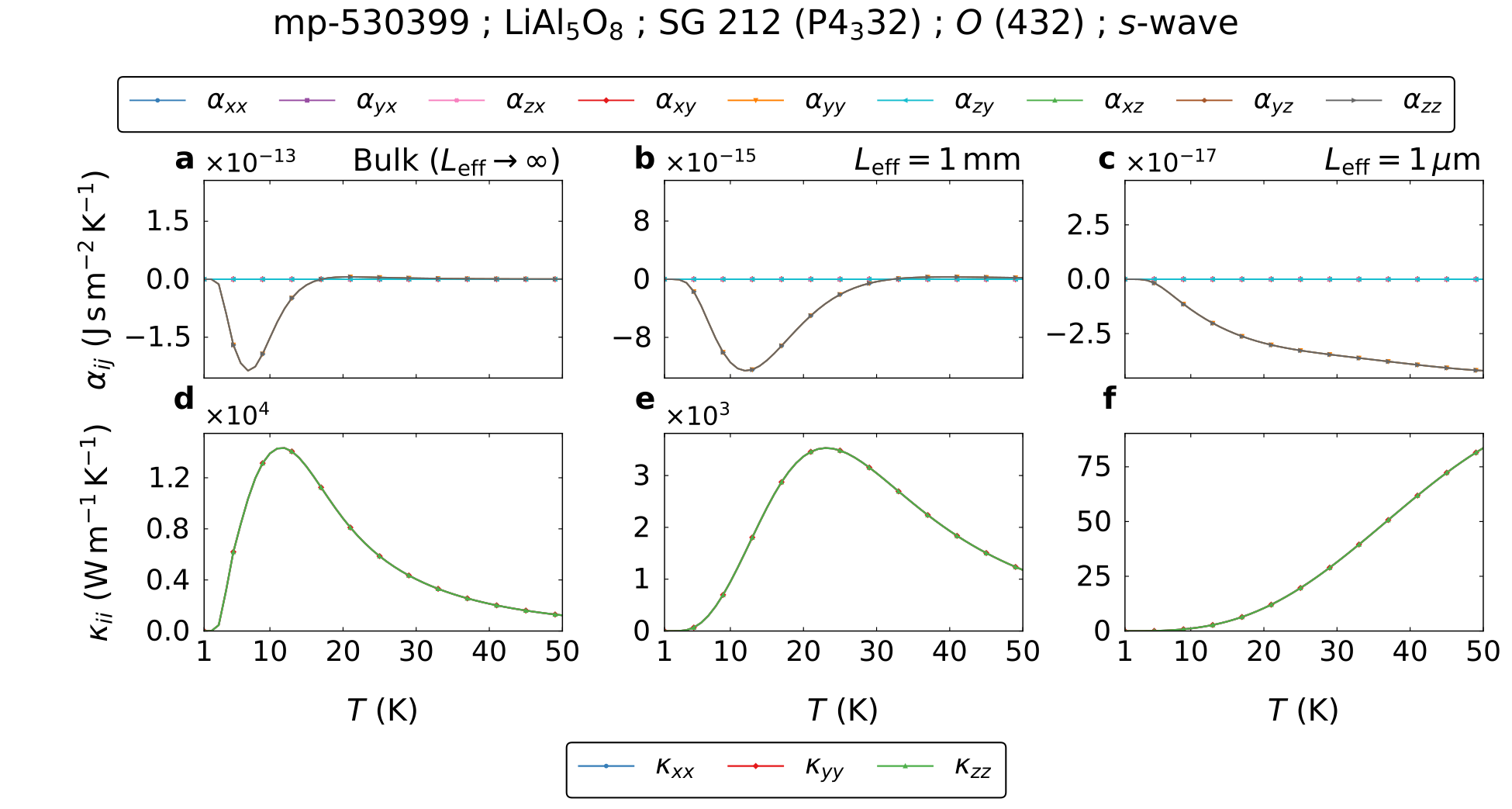}
  \caption{Temperature dependence of the phonon Edelstein susceptibility and lattice thermal conductivity of $\mathrm{LiAl_{5}O_{8}}$ (\texttt{mp-530399}) in SG 212 (see Table~\ref{tab:ideal-transport}). (a)--(c) Signed components of the phonon Edelstein tensor $\alpha_{ij}$ for bulk, $L_{\rm eff} = 1$\,mm, and $L_{\rm eff} = 1$\,$\mu$m, respectively. (d)--(f) Diagonal lattice thermal conductivity components $\kappa_{xx}$, $\kappa_{yy}$, and $\kappa_{zz}$ for the same sizes. Colors and markers distinguish the tensor components.}
  \label{fig:response-mp-530399}
  \end{figure}

\begin{figure}[!p]
  \centering
  \includegraphics[width=\linewidth]{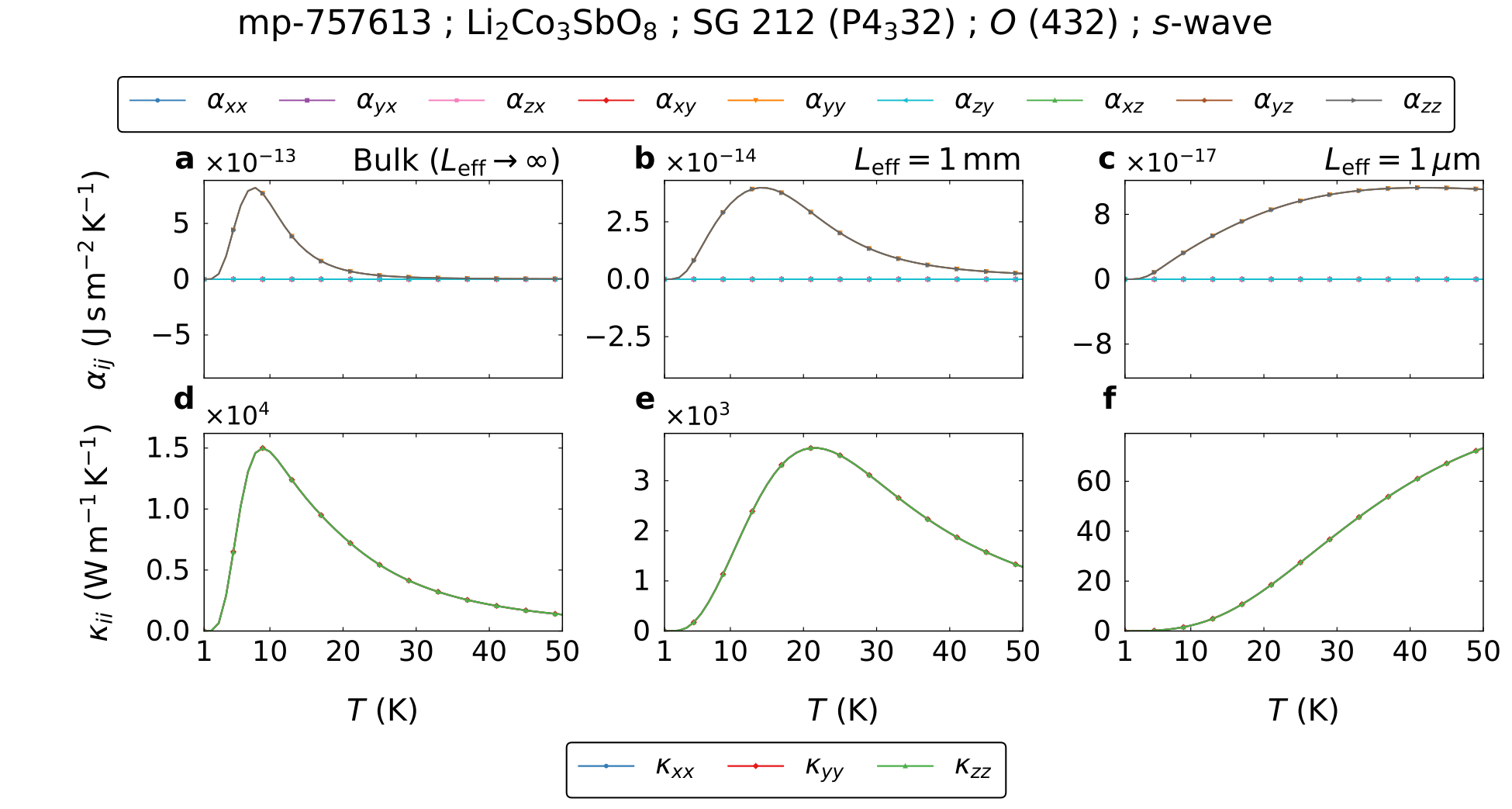}
  \caption{Temperature dependence of the phonon Edelstein susceptibility and lattice thermal conductivity of $\mathrm{Li_{2}Co_{3}SbO_{8}}$ (\texttt{mp-757613}) in SG 212 (see Table~\ref{tab:ideal-transport}). (a)--(c) Signed components of the phonon Edelstein tensor $\alpha_{ij}$ for bulk, $L_{\rm eff} = 1$\,mm, and $L_{\rm eff} = 1$\,$\mu$m, respectively. (d)--(f) Diagonal lattice thermal conductivity components $\kappa_{xx}$, $\kappa_{yy}$, and $\kappa_{zz}$ for the same sizes. Colors and markers distinguish the tensor components.}
  \label{fig:response-mp-757613}
  \end{figure}

\begin{figure}[!p]
  \centering
  \includegraphics[width=\linewidth]{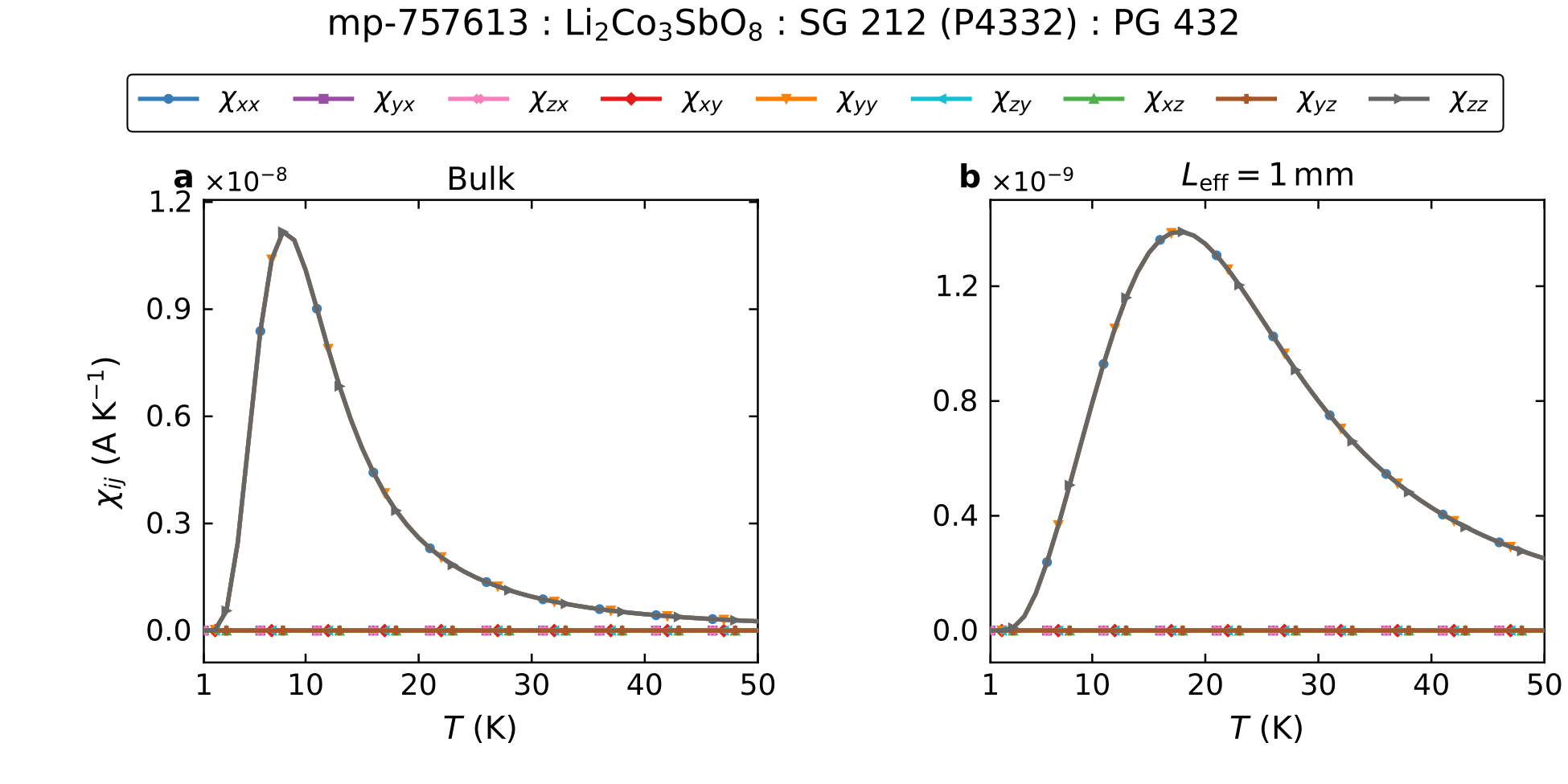}
  \caption{Temperature dependence of the phonon magnetic  susceptibility  of $\mathrm{Li_{2}Co_{3}SbO_{8}}$ (\texttt{mp-757613}) in SG 212 (see Table~\ref{tab:ideal-transport}). The left and right panels show the nine signed components of $\chi_{ij}$ for bulk and $L_{\rm eff} = 1$\,mm, respectively. Colors and markers distinguish the tensor components.}
  \label{fig:ideal-chi-mp-757613}
  \end{figure}

\clearpage
\endgroup

\clearpage
\end{document}